\RequirePackage[l2tabu,orthodox]{nag}
\documentclass[letterpaper,11pt]{article}
\usepackage{etex}
\usepackage{verbatim}
\usepackage{xspace}
\usepackage{enumerate}
\usepackage[dvipsnames]{xcolor}
\usepackage[T1]{fontenc}
\usepackage[full]{textcomp}
\usepackage{pifont}
\usepackage[american]{babel}

\usepackage{amsmath}
\usepackage{amssymb}
\usepackage{mathtools}
\usepackage{amsthm}
\usepackage{thmtools}
\usepackage{thm-restate}

\usepackage[letterpaper,margin=1in]{geometry}
\usepackage{newpxtext}
\usepackage[varg,bigdelims]{newpxmath}
\usepackage[scr=rsfso]{mathalfa}
\usepackage{microtype}

\usepackage{paralist}
\usepackage{turnstile}
\usepackage{mdframed}
\usepackage{tikz}
\usepackage{booktabs}
\usepackage{caption}
\usepackage{newfloat}
\usepackage{xparse}
\usepackage{boxedminipage}

\usepackage[pagebackref,colorlinks=true,urlcolor=blue,linkcolor=blue,citecolor=OliveGreen]{hyperref}
\usepackage[capitalise,nameinlink,noabbrev]{cleveref}

\usepackage{macros}
\usepackage{bm}

\numberwithin{equation}{section}
\allowdisplaybreaks
\title{Pure privacy for structured problems in polynomial time}

\author{
  Hongjie Chen\thanks{ETH Z\"urich.}
  \and
  Deepak Narayanan Sridharan\footnotemark[1]
  \and 
  David Steurer\footnotemark[1]\\
}

\date{}

\begin{document}

\maketitle
\thispagestyle{empty}

\begin{abstract}
  
We study pure differentially private (DP) estimation and optimization problems with low-rank or sparse structure.
Information-theoretically, the privacy cost of these problems scales with the small intrinsic dimension of the underlying structure.
Existing algorithms face a tension: higher-dimensional convex relaxations enable efficient computation but incur privacy costs scaling with the larger ambient dimension, whereas working directly in the intrinsic dimension loses convexity.
We resolve this tension with polynomial-time algorithms whose privacy cost scales with the intrinsic dimension, obtaining the following results.
\begin{enumerate}
    \item For the two-community stochastic block model, we achieve polynomial-time $\varepsilon$-edge-DP weak recovery for every fixed $\varepsilon>0$ above the Kesten--Stigum threshold, and strong recovery whenever the signal-to-noise ratio diverges.

    \item For MaxCut on $m$-edge graphs whose normalized adjacency matrix has at most $r$ eigenvalues of magnitude above $\tau$, we achieve additive error $O(\tau)m$ under $\varepsilon$-edge-DP in time $n^{O(r/\tau^2)}$ whenever the average degree $d$ satisfies $\varepsilon d\ge\Omega(r/\tau^3)$, matching the best known nonprivate guarantee.

    \item For Gaussian mean estimation with a $k$-sparse mean of norm at most $R$, we achieve error $\alpha$ under $\varepsilon$-DP with $\widetilde O(k^2/\alpha^2+k/(\alpha\varepsilon)+k\log R/\varepsilon)$ samples.
    The privacy cost is linear in $k$ and optimal up to logarithmic factors, whereas it grows superlinearly in $k$ or linearly in the ambient dimension for previous polynomial-time pure-DP algorithms.

    \item For list-decodable mean estimation in $\mathbb R^d$ with an $\alpha<1/2$ inlier fraction and mean norm at most $R$, we output $O(1/\alpha)$ candidates under $\varepsilon$-DP with optimal error and linear-in-$d$ privacy cost, using $\widetilde O(d/\alpha+d\log R/(\varepsilon\alpha^5))$ samples for bounded-covariance inliers, with extensions to other distributions.
\end{enumerate}
Our key ingredient is a general \emph{sketch-and-decode} framework: we run the exponential mechanism over low-dimensional linear sketches of a convex relaxation---so linearity preserves convexity while privacy scales with the sketch dimension---and apply a public decoder using geometric properties such as the \emph{restricted isometry property}.
The same framework also recovers optimal pure-DP guarantees for query release, including polynomial-time two-way marginals.

For the stochastic block model, sketch-and-decode alone achieves weak recovery above the Kesten--Stigum threshold only for sufficiently large constant $\varepsilon$; extending weak recovery to every fixed $\varepsilon>0$ uses two techniques that might be of independent interest:
(i) a correlation-preserving privacy amplification method via Gaussian smoothing followed by density flattening, and
(ii) a privacy extension lemma that mixes with a dominating reference distribution to extend privacy from good inputs to all inputs.

\end{abstract}
\newpage 

\tableofcontents
\newpage
\section{Introduction}\label{sec:intro}
Many estimation problems in statistics and machine learning ask for a hidden object with low-rank structure.
A community bipartition in a network can be encoded by a rank-one matrix, a low-rank covariance matrix is determined by a few principal directions and their associated eigenvalues, and, in the closely related setting of sparse estimation, the unknown vector has only a few nonzero entries.
Such structured objects have far fewer degrees of freedom than the ambient dimension in which they live.
In many applications, the data from which we estimate these objects are also sensitive.
They may be graphs representing connections between individuals, or individuals' medical records. Given such sensitive information, it is imperative that the estimate limit what it reveals about any single protected record, such as one observation or one edge of a network.

Differential privacy (DP) \cite{dwork2006calibrating} formally limits what the output of an algorithm reveals about each individual data point. More concretely, we say that 
an algorithm is $\varepsilon$-DP if, for every pair of inputs differing in one data point, the probability of every set of outputs changes by at most a factor of $e^{\varepsilon}$. 

Information-theoretically, the additional error or sample complexity required by privacy, which we call the \emph{privacy cost}, typically scales only with the \emph{intrinsic dimension} of the structured parameter space. This follows from applying the exponential mechanism over a finite candidate set or a suitable cover \cite{bun2019private}: its utility loss is governed by the sensitivity of the score function and the log-covering number (metric entropy) of the candidate set \cite{mcsherry2007mechanism,dwork2014algorithmic}, which scales linearly with the intrinsic dimension rather than the ambient dimension. 
In several settings, packing lower bounds show that this dimensional dependence is necessary up to constants or logarithmic factors \cite{bun2019private,georgiev2022privacy,chen2023private}. However, the direct constructions achieving these guarantees often take exponential time \cite{chen2023private,georgiev2022privacy} because of non-convexity.

A recent line of work makes the exponential mechanism efficient for mean and covariance estimation using convex relaxations. These relaxations are used to define statistically informative scores with bounded sensitivity that are concave or, more generally, have convex superlevel sets, enabling efficient sampling \cite{hopkins2022efficient,hopkins2023robustness}. In their applications, the intrinsic dimension and the ambient dimension coincide and hence the exponential mechanism incurs the correct privacy cost. 
For the structured problems that we study, utilizing these convex relaxations in a straightforward manner forces us to run the exponential mechanism in a space of much higher dimension than the intrinsic dimension.

To make this gap concrete, we turn to community detection in the two-community stochastic block model (SBM).
Community detection in the SBM is a foundational problem in statistics and network analysis \cite{abbe2018community}. In this model we are given as input a single graph on $n$ vertices with each vertex having an unknown label in $\{-1,1\}$. 
Conditioned on these labels, edges appear independently with probability $(1+\gamma)d/n$ between vertices with the same label and $(1-\gamma)d/n$ between vertices with different labels. Here $d$ is the average degree parameter and $\gamma\in(0,1]$ is the bias parameter. 
Given the graph as input, the goal in this problem is to recover the hidden labeling $x^* \in \{-1,1\}^n$ up to a global sign flip.
We use $G\sim\operatorname{SBM}(d,\gamma,x^*)$ to denote a graph drawn from this model. %

A basic goal in the SBM is \emph{weak recovery}: finding a labeling that  agrees with the planted labels on at least a $1/2+c$ fraction of the vertices with high probability, for some constant $c>0$ independent of $n$. 
For uniformly random labels and parameters $d,\gamma$ fixed as $n\to\infty$, this problem has a sharp threshold at $\gamma^2 d=1$, known as the \emph{Kesten--Stigum (KS) threshold}. Below this threshold, weak recovery is information-theoretically impossible~\cite{mossel2015reconstruction}. Above it, polynomial-time algorithms achieve weak recovery \cite{massoulie2014community,mossel2018proof}. A stronger accuracy requirement is strong recovery, which permits only $o(n)$ misclassified vertices. For balanced communities (i.e., $\sum_{i=1}^n x_i^* = 0$), the semidefinite programming (SDP) relaxation of \cite{MR3520025-Guedon16} efficiently achieves any specified constant error provided $\gamma^2 d$ is sufficiently large.

A natural question is what recovery guarantees can be achieved under differential privacy.
In this paper we consider \emph{edge} differential privacy, where neighboring graphs differ by the addition or deletion of a single edge.
While establishing weak recovery under DP right above the KS threshold is the natural goal, we face a key obstacle even when $\gamma^2 d$ is sufficiently large.
In this regime, \cite{chen2023private} introduced an exponential-time algorithm that achieves a privacy cost of $O(n/\varepsilon)$ by running the exponential mechanism directly over $\{-1,+1\}^n$.
The mechanism scores each $x \in \{\pm 1\}^n$ by a quadratic function that weights each product $x_i x_j$ by the corresponding entry of the centered adjacency matrix.
Standard recovery arguments require this privacy cost to be at most a small constant fraction of $\gamma d n$.
Therefore, when $\varepsilon \gamma d$ is a sufficiently large constant, their exponential-time algorithm gives good utility.

A natural first attempt to make their algorithm efficient is to relax $\{\pm 1\}^n$ to the box $[-1,1]^n$.
Although the box is convex, the quadratic score need not be concave on it, so the resulting density need not be log-concave.
The SDP relaxation of \cite{MR3520025-Guedon16} represents each labeling $x$ by the rank-one matrix $xx^\top$ and relaxes the set of these matrices to the \emph{elliptope}, the convex set of positive semidefinite matrices $X$ with unit diagonal.
Replacing each product $x_i x_j$ by the entry $X_{ij}$ makes the score linear in $X$, so the exponential mechanism has a log-concave density that can be sampled efficiently.
The price is that the mechanism now samples a matrix with $\Theta(n^2)$ off-diagonal entries in place of a labeling with $n$ signs.
The standard utility analysis of the exponential mechanism therefore gives an additive score loss of $O(n^2/\varepsilon)$, compared with $O(n/\varepsilon)$ for labelings, which requires $\varepsilon\gamma d \geq \Omega(n)$ for recovery.
Moreover, this barrier is not an artifact of the analysis: matrices correlated with $x^*(x^*)^\top$ occupy at most an $e^{-\Omega(n^2)}$ volume fraction of the elliptope, whereas on a typical graph the sampling weights vary by at most $e^{O(\varepsilon nd)}$.
Indeed, we prove that for every fixed $\varepsilon > 0$ and sublinear degree $d = o(n)$, rounding a leading eigenvector of the sampled matrix fails even to achieve weak recovery (\cref{sha:prop:elliptope-overlap}).

The related problem of private MaxCut shows that this obstacle extends beyond recovering a planted object.
Given an $n$-vertex graph with $m$ edges and adjacency matrix $A$, the goal in MaxCut is to find a partition $x \in \{-1,1\}^n$ maximizing the number of crossing edges, $m/2 - \iprod{A, xx^\top}/4$.
For every graph, the exponential mechanism over the $2^n$ cuts gives additive error $O(n/\varepsilon)$, but its direct implementation takes exponential time. The standard SDP relaxation replaces the rank-one matrix $xx^\top$ by a matrix in the elliptope~\cite{goemans1995improved}. Efficiently sampling over the $\Theta(n^2)$-dimensional elliptope instead gives the standard additive loss of $O(n^2/\varepsilon)$. At constant average degree and privacy, this bound gives no useful guarantee. 

Unlike in the SBM, where the planted matrix has rank one and the near-optimal solutions correlate with the planted solution, a worst-case MaxCut instance offers no such structure. The adjacency matrix is arbitrary, and the near-optimal
solutions of the relaxation need not concentrate near a low-rank matrix. One can instead ask whether we can do better on structured instances. A natural family of structured graphs consists of those with low \emph{threshold rank}, whose degree-normalized adjacency matrices have at most $r$ eigenvalues of magnitude exceeding a threshold $\tau$~\cite{arora2010subexponential}. Truncating to these eigenvalues and undoing the normalization yields an approximation to $A$ of rank at most $r$ that preserves the value of every cut and every feasible SDP solution up to additive error $m\tau/2$. While this spectral structure underpins nonprivate approximation algorithms based on SDP hierarchies and regularity methods~\cite{barak2011rounding,guruswami2011lasserre,oveisgharan2012regularity}, it does not force the feasible SDP matrices to have low rank.
Nevertheless, we can ask if private MaxCut on graphs of low threshold rank admits efficient approximation algorithms without the $O(n^2/\varepsilon)$ utility loss of the SDP relaxation.
\par

Sparsity creates a similar gap in statistical estimation. Given samples from the Gaussian $\cN(\mu^*,I_d)$, where the unknown mean $\mu^* \in \R^d$ is $k$-sparse with $k \ll d$ and satisfies $\norm{\mu^*}_2 \leq R$, the goal is to privately estimate $\mu^*$ in Euclidean distance. Information-theoretically, the privacy cost is linear in $k$, up to logarithmic factors, and this dependence can be attained by exponential-time algorithms~\cite{bun2019private,georgiev2022privacy}. Known efficient algorithms under pure DP do not attain this dependence throughout the sparsity range; their privacy costs depend superlinearly on $k$ or scale with the ambient dimension $d$~\cite{georgiev2022privacy,cai2021cost,hopkins2023robustness}. These examples motivate seeking efficient algorithms whose privacy cost reflects the intrinsic dimension. This leads us to the following question.
\begin{itemize}
  \item[] \emph{Do there exist efficient pure differentially private algorithms that achieve a privacy cost scaling with the intrinsic dimension of the underlying structure?}
\end{itemize}

In this paper, we answer the above question in the affirmative for a variety of problems, achieving computational efficiency while incurring a privacy cost that scales only with the intrinsic dimension.
A key ingredient behind our results is a general \emph{sketch-and-decode} framework: we run the exponential mechanism in a \emph{low-dimensional} space of linear sketches, with scores defined through an underlying convex relaxation, and then apply an efficient public decoder to extract the desired output without further access to the private input.
This framework is central to all of our results; beyond the new guarantees below, it also recovers optimal pure-DP bounds for private query release, including polynomial-time release of two-way marginals.

For weak recovery above the Kesten--Stigum threshold in the SBM, however, eliminating the dimensional mismatch is not enough on its own.
Even with a sketch of dimension $O(n)$, the exponential mechanism still incurs an additive score loss of $O(n/\varepsilon)$, whereas near the threshold the separation between informative and uninformative solutions is only $c(d,\gamma)\,n$ for a constant $c(d,\gamma) > 0$ that can be arbitrarily small.
As a result, sketch-and-decode alone yields weak recovery throughout $\gamma^2 d > 1$ only when $\varepsilon$ is a sufficiently large constant depending on $d$ and $\gamma$.
To extend weak recovery to every fixed $\varepsilon > 0$, we develop a correlation-preserving privacy amplification technique---based on Gaussian smoothing followed by density flattening---and make it efficient by exploiting the structure of the SBM relaxation together with a general privacy-extension lemma.
We expect these tools to be of independent interest.
We now state our main results.

\subsection{Main Results}

\paragraph{Weak recovery above the Kesten--Stigum threshold.}\label{sec:results-ks}

Our first result is an efficient algorithm that achieves weak recovery for every fixed choice of parameters above the Kesten--Stigum threshold, \(\gamma^2 d>1\), and every fixed privacy parameter \(\varepsilon>0\).

\begin{theorem}[Private weak recovery above the Kesten--Stigum threshold]
\torestate{
  \label{thm:weak-recovery-ks}
  Fix public constants $d>0$, $\gamma\in(0,1)$, and $\varepsilon>0$ satisfying $\gamma^2 d>1$.
  There is an $\varepsilon$-edge-DP algorithm that, given an $n$-vertex graph, outputs $\widehat{x}\in\{-1,1\}^n$.
  There exist constants $c_0,c_1>0$ and a positive integer $n_0$, all depending only on $d,\gamma,\varepsilon$, such that for every even $n\geq n_0$ and every balanced labeling $x^*\in\{-1,1\}^n$ (i.e., $\sum_{i=1}^n x^*_i = 0$), on input $G\sim\operatorname{SBM}(d,\gamma,x^*)$,
  \begin{equation}\label{eq:ks-result}
    \Pr\bigl[ \tfrac{1}{n}\abs{\iprod{\widehat{x}, x^*}} \geq c_0\bigr]\geq 1 - e^{-c_1 n}.
  \end{equation}
  The algorithm runs in time polynomial in $n$.
  The degree and coefficients of the polynomial may depend only on $\gamma, d, \varepsilon$.
}
\end{theorem}

To our knowledge, this is the first $\varepsilon$-DP weak-recovery guarantee for balanced communities that holds for every fixed choice of parameters above the Kesten--Stigum threshold and every fixed privacy parameter $\varepsilon>0$.
This guarantee is new even when allowing a constant privacy budget $\varepsilon=O(1)$ and without requiring computational efficiency.

We state \cref{thm:weak-recovery-ks} for balanced communities because the trivial all-ones labeling already achieves constant overlap in~\eqref{eq:ks-result} whenever the community sizes differ by a constant fraction of $n$.
Exact balance (and even $n$) is not essential, however: as we show in~\cref{ks:rem:nearly-balanced}, our guarantee extends to all sufficiently large $n$ and every planted labeling satisfying $\abs{\sum_{i=1}^n x_i^*} \leq \delta n$, for a sufficiently small constant $\delta>0$ depending only on $d,\gamma,\varepsilon$, with overlap strictly exceeding $\delta$.
In particular, it holds when the planted labels are independent uniform signs.

\paragraph{High-accuracy recovery at large signal.}
Our next result efficiently achieves any prescribed constant error at sufficiently large signal $\gamma^2 d$ and yields strong recovery for every fixed privacy parameter $\varepsilon>0$.

\begin{theorem}[Private high-accuracy recovery, informal version of \cref{thm:sbm-partial}]\label{thm:intro-sbm}
  For every target error $\alpha\in(0,1/2)$ and privacy parameter $\varepsilon>0$, there is an $\varepsilon$-edge-DP algorithm that, given an $n$-vertex graph, outputs $\widehat{x}\in\{-1,1\}^n$.
  There is a constant $C_\alpha>0$, depending only on $\alpha$, such that the following holds.
  Suppose $d>0$ and $\gamma\in(0,1]$ satisfy \[ \gamma^2 d\geq C_\alpha \qquad\text{and}\qquad \varepsilon\gamma d\geq C_\alpha. \]
  For every planted labeling $x^*\in\{-1,1\}^n$, on input $G\sim\operatorname{SBM}(d,\gamma,x^*)$, the algorithm misclassifies at most $\alpha n$ vertices, up to a global sign, with probability $1-e^{-\Omega(n)}$ over the graph and the algorithm's randomness.
  For fixed $\varepsilon$, its running time is polynomial in $n$ and $1/\alpha$ on every input graph.
  The degree and coefficients of the polynomial may depend only on \(\varepsilon\).
\end{theorem}

No balance assumption is needed, and the algorithm does not require $d$, $\gamma$, or the community sizes as input.
In particular, for every fixed $\varepsilon>0$, a suitable choice of the accuracy parameter yields polynomial-time \emph{strong recovery} whenever $\gamma^2 d\to\infty$; see~\cref{cor:sbm-strong-recovery}.
Our algorithm achieves $\varepsilon$-DP, whereas the closest prior polynomial-time algorithm guarantees only $(\varepsilon,\delta)$-DP~\cite{chen2023private}.

\paragraph{MaxCut on graphs of low threshold rank.}
For a graph $G$ with $m$ edges, let $\OPT(G)$ be its maximum cut value. Its two-sided threshold rank $r_\tau(G)$ is the number of eigenvalues of $D^{-1/2}AD^{-1/2}$ with absolute value exceeding $\tau$, where $A$ is the adjacency matrix and $D$ the diagonal degree matrix.

\begin{theorem}[Private MaxCut, informal version of~\cref{thm:maxcut}]\label{thm:intro-maxcut}
Fix a sufficiently small constant $\tau>0$, an integer $r\geq2$, and a privacy parameter $\varepsilon>0$.
There is an algorithm that is $\varepsilon$-edge-DP on every graph and outputs a cut in $\{-1,1\}^n$.
For every graph $G$ on $n\geq2$ vertices with $m$ edges and average degree $d=2m/n$, if
\[
 r_\tau(G)\leq r
 \qquad\text{and}\qquad
 \varepsilon d\geq\Omega\left(\frac{r}{\tau^3}\right),
\]
the output cut has value at least
\[
 \OPT(G)-16\tau m
\]
with probability at least $0.99$.
The algorithm runs in time $n^{O(r/\tau^2)}$ on every input graph, which is polynomial in $n$ for fixed parameters.
\end{theorem}

Our algorithm matches the best known nonprivate additive approximation guarantee $O(\tau)m$ for this graph class under pure DP~\cite{oveisgharan2012regularity,anderson2025faster}.
The closest prior result is the approximate-DP algorithm of \cite{dorsi2025tight}, which exploits a small spectral tail but additionally requires a minimum-degree bound depending on coherence and a spectral gap.

\paragraph{Private sparse mean estimation.}
Next, we give a polynomial-time DP estimator for $k$-sparse Gaussian means whose privacy cost scales linearly with the sparsity $k$.

\begin{theorem}[Private sparse mean estimation, informal version of~\cref{thm:sparse-main}]\label{thm:intro-sparse}
Let $d\geq2$, $1\leq k\leq d$, $R\geq2$, a privacy parameter $\varepsilon\in(0,1]$, and a sufficiently small accuracy parameter $\alpha>0$.
There is a polynomial-time algorithm that is $\varepsilon$-DP on every dataset under replacement of one sample.
For any $k$-sparse mean $\mu^*\in\R^d$ with $\norm{\mu^*}_2\leq R$, the algorithm estimates $\mu^*$ to Euclidean error at most $\alpha$, with probability at least $0.99$, using
\[
 \widetilde{O}\left(
 \frac{k^2}{\alpha^2}
 +\frac{k}{\alpha\varepsilon}
 +\frac{k\log R}{\varepsilon}
 \right)
\]
independent samples from $\cN(\mu^*,I_d)$, where $\widetilde{O}$ hides factors polylogarithmic in $d$ and $1/\alpha$.
The guarantee remains valid if an adversary observes the samples and replaces up to a $c\alpha/\sqrt{\log(1/\alpha)}$ fraction by arbitrary points, for an absolute constant $c>0$.
\end{theorem}

Our privacy cost is linear in $k$ and optimal up to logarithmic factors~\cite{acharya2021differentially,bun2019private}.
For constant accuracy, in the regime $\varepsilon=\Theta(1/k)$ and $R = d^C$ for some constant $C > 0$, we obtain \emph{privacy for free}: our $\widetilde{O}(k^2)$ sample bound matches efficient nonprivate robust estimation~\cite{diakonikolas2019outlier}, whereas previous efficient pure-DP algorithms require $\widetilde{O}(k^{5/2})$ or $\widetilde{O}(k^3)$, including methods without robustness guarantees~\cite{georgiev2022privacy}.
The quadratic dependence on $k$ is supported by computational lower bounds~\cite{diakonikolas2017statistical, brennan2020reducibility} for robust estimation in regimes with $k=o(\sqrt d)$.
We emphasize that this quadratic barrier applies even without an explicit robustness requirement. Pure DP with sufficiently small failure probability automatically implies robustness~\cite[Theorem~3.1]{georgiev2022privacy}.
As a result, in their applicable regimes, these lower bounds give evidence that replacing $k^2$ by $k$ \emph{uniformly} over confidence levels might be computationally hard for efficient algorithms.

\paragraph{Private list-decodable mean estimation.}
We also consider private mean estimation in the presence of a majority of outliers.
When only an unknown $\alpha < 1/2$ fraction of the data comes from the distribution $\cD$ of interest on $\R^d$, several well-separated clusters can mimic the inliers, making a single accurate estimate impossible.
\emph{List-decodable mean estimation} instead asks for a list of $O(1/\alpha)$ candidates containing one vector close to the mean $\mu^*$ of $\cD$~\cite{charikar2017learning,cherapanamjeri2020list}.
We consider two standard corruption models: under \emph{additive contamination}, an adversary observes $\alpha n$ i.i.d.\ samples from $\cD$ and adds $(1-\alpha)n$ arbitrary points; under \emph{strong contamination}, the adversary inspects $n$ i.i.d.\ samples from $\cD$ and \emph{replaces} $(1-\alpha)n$ of them, leaving a potentially biased subset of inliers.

\begin{theorem}[Private list decoding with bounded covariance, informal version of~\cref{cor:ldme-boundedcov}]\label{thm:intro-ldme-covariance}
Fix $\alpha,\varepsilon\in(0,1]$ and $R\geq2$.
For each contamination model, there is a polynomial-time algorithm that is $\varepsilon$-DP on every input dataset under replacement of one point.
For any distribution $\cD$ with covariance at most $I_d$ and mean $\mu^*$ satisfying $\norm{\mu^*}_2\leq R$, under additive contamination the algorithm uses
\[
  \widetilde{O}\left(\frac{d}{\alpha}+\frac{d\log R}{\varepsilon\alpha^5}\right)
\]
total samples and outputs a list of $O(1/\alpha)$ vectors that, with probability at least $0.99$, contains an estimate within Euclidean distance $O(\alpha^{-1/2})$ of $\mu^*$.
Under strong contamination, the same sample bound gives error $O(\alpha^{-1})$.
Here $\widetilde{O}$ hides factors polylogarithmic in $d$, $\log R$, $1/\alpha$, and $1/\varepsilon$.
\end{theorem}

Our nonprivate sample complexity $d/\alpha$, error rate $O(\alpha^{-1/2})$, and list size $O(1/\alpha)$ match the best known nonprivate algorithm~\cite{cherapanamjeri2020list}.
For sufficiently small $\alpha$, sufficiently large $d$, and $R\geq C/\alpha$ for a large enough absolute constant $C$, the error rates in both contamination models and the list size are information-theoretically optimal up to constant factors (\cite{diakonikolas2018list} and \cref{prop:errorlb}).
Moreover, a packing lower bound (\cref{prop:packinglb}) shows that our privacy cost has optimal dependence on $d$, $\log R$, and $1/\varepsilon$ for constant $\alpha$.
For any fixed even $t \ge 2$, our approach extends to distributions with certifiably bounded $t$-th moments, matching the corresponding nonprivate error rates in polynomial time with an additive privacy cost linear in $d$, $\log R$, and $1/\varepsilon$; see \cref{sec:ldme} (which also covers Gaussian and sub-Gaussian inliers).

This is a non-obvious application of our sketch-and-decode framework.
We show that a low-dimensional subspace extracted from a matrix variable in a sum-of-squares relaxation uniformly approximates every plausible mean.
Sampling the full $d\times d$ matrix would incur an $\Omega(d^2)$ privacy cost in the standard analysis; privately sampling a linear sketch instead recovers this subspace at an $O(d)$ privacy cost, after which we build the candidate list inside the subspace.
Along the way, we introduce a privacy-amenable subspace rounding scheme and a general method extending~\cite{hopkins2022efficient,hopkins2023robustness} to make entropy-regularized convex relaxations amenable to privacy.

\paragraph{Private query release.}
Finally, to illustrate the generality of our framework, we show in \cref{sec:query-release} that sketch-and-decode recovers Nikolov's minimax-optimal pure-DP guarantees for private query release~\cite{nikolov2023private}.
For any workload of $k$ bounded queries on a universe of size $m$ and an $n$-record dataset, sketch-and-decode with a sensitivity-adapted norm score and decoding via a dictionary restricted isometry property (RIP) recovers the optimal expected root mean squared error $O\bigl(\min\bigl\{\tfrac{k}{n\varepsilon}, \tfrac{\sqrt{k\log m}}{n\varepsilon}, \sqrt{\tfrac{\log m}{n\varepsilon}}\bigr\}\bigr)$ in $\poly(k,m,n,1/\varepsilon)$ time (\cref{sad:thm:query-release}).
For all $\binom{d}{2}$ two-way marginals on $\{0,1\}^d$, relaxing to the symmetric nuclear-norm ball and applying matrix RIP with minimum-nuclear-norm decoding recovers the optimal error $O\bigl(\min\bigl\{\tfrac{d^{3/2}}{n\varepsilon}, \sqrt{\tfrac{d}{n\varepsilon}}\bigr\}\bigr)$ in $\poly(d,n,1/\varepsilon)$ time (\cref{qr:thm:two-way}).

\paragraph{Formal verification.}
We formally verify finite-bit versions of our main SBM, MaxCut, and mean-estimation results in Lean~4 (\cref{app:formal}).
Unlike $(\eps,\delta)$-DP, $\eps$-DP leaves no failure probability $\delta$ to absorb numerical rounding or sampling error, so even an arbitrarily small error in total variation can break privacy.
For our SBM theorems, we formalize polynomial bit-time via an inductively defined class of string functions ($\mathsf{PolyBit}$) equipped with fair-coin tapes ($\mathsf{RandAlg}$).
We prove in \cref{app:formal:turing} that this model is equivalent to polynomial-time fair-coin Turing machines.
For MaxCut and mean estimation, we work directly with multitape Turing machines and the verified sum-of-squares solver of~\cite{buhai2026soslean}.
Under the explicit hypotheses detailed in \cref{app:formal}, Lean checks $\eps$-DP directly for the exact output distributions of these machines, together with their accuracy and running-time guarantees.

Several components of our formalization are generic and might be of independent interest.
Beyond proofs requiring no external hypotheses for our privacy amplification and extension lemmas (\cref{lem:privacy_amplification,lem:privacy-extension}), our libraries formalize mixing from $s$-conductance on $\R^n$, conductance of the Metropolis ball walk from log-concave isoperimetry, robust recovery via basis pursuit under RIP, and sum-of-squares moment certificates for identity-covariance Gaussians.
These building blocks are designed for reuse across problems; for example, the same finite-grid Metropolis sampler underlies our formal implementations of both SBM partial recovery and MaxCut.
The complete Lean~4 repository is available at \url{https://github.com/sdeepaknarayanan/pure-privacy-lean/}.

\section{Technical overview}\label{sec:overview}

\subsection{Sketch-and-decode through the lens of the SBM}\label{sec:sketchdecodeoverview}

We illustrate our sketch-and-decode approach on the high-accuracy SBM recovery problem (\cref{thm:intro-sbm}).
Recall that $G \sim \operatorname{SBM}(d, \gamma, x^*)$ has adjacency matrix $A$ with independent entries $\Pr[A_{ij} = 1] = \frac{d}{n}(1 + \gamma x_i^* x_j^*)$ for $i < j$.
For a labeling $x \in \{\pm 1\}^n$, let $\err(x, x^*) \seteq \tfrac{1}{2}(1 - |x^\top x^*|/n)$ denote the \emph{misclassification error}, the fraction of vertices misclassified up to a global sign.
Given $G$ and a target error $\alpha \in (0, 1/2)$, our goal is an $\varepsilon$-DP estimator $\widehat x \in \{\pm 1\}^n$ satisfying $\err(\widehat x, x^*) \leq \alpha$ with high probability.
To focus on the main ideas, we assume here that $d$ is known to the algorithm (\cref{sec:sbm-high-accuracy} removes this assumption), and start from the exponential-time baseline of~\cite{chen2023private}.

\paragraph{Exponential mechanism over labelings.}
A key observation in prior work is that, in expectation, the off-diagonal entries of the centered adjacency matrix are proportional to those of the planted matrix $x^* (x^*)^\top$.
Indeed, conditioned on the planted labels,
\[
  \E[A_{ij} - d/n] = \frac{\gamma d}{n} x_i^* x_j^*,
  \qquad i \ne j.
\]
This motivates scoring a candidate labeling $x \in \{\pm 1\}^n$ by the agreement of the off-diagonal entries of $x x^\top$ with the centered adjacency matrix: %
\begin{equation}\label{eq:sbm-first-labeling-score}
  q_G(x) = \sum_{i < j} (A_{ij} - d/n) x_i x_j \,.
\end{equation}
The exponential mechanism draws a labeling $\widehat x$ by assigning each candidate $x$ probability proportional to $\exp(\varepsilon q_G(x)/2)$.
Adding or removing one edge changes $q_G(x)$ by at most one for every labeling $x$.
Thus the score has sensitivity one, and the exponential mechanism is $\varepsilon$-DP.

To analyze its utility, let $q_G^* = \max_x q_G(x)$.
The normalization factor is at least $\exp(\varepsilon q_G^*/2)$, since it includes the weight of a maximizing labeling, whereas each labeling with score at most $q_G^* - \xi$ has weight at most $\exp(\varepsilon (q_G^* - \xi)/2)$.
Summing over all $2^n$ labelings gives
\begin{equation}\label{eq:sbm-first-labeling-tail}
  \Pr[q_G^* - q_G(\widehat x) \geq \xi]
  \leq 2^n e^{-\varepsilon \xi/2} \,.
\end{equation}
We now turn this score guarantee into a recovery guarantee for the SBM.
For a fixed labeling $x$, only pairs with one misclassified vertex and one correctly classified vertex contribute to the expected score gap, each by $2\gamma d/n$. Thus,
\[
  \E q_G(x^*) - \E q_G(x) = 2\gamma d n\,\err(x, x^*)\bigl(1 - \err(x, x^*)\bigr) \geq \gamma d n\,\err(x, x^*).
\]
Bernstein's inequality and a union bound give \(\max_x |q_G(x) - \mathbb E q_G(x)| = O(n \sqrt d)\) with probability \(1 - e^{-\Omega(n)}\) over the randomness of $G$.
On this event, every labeling whose score is at least \(q_G(x^*) - \xi\) satisfies ${\err(x, x^*) \leq O\left(\frac 1{\gamma \sqrt d} + \frac{\xi}{\gamma d n}\right)}$.
Combining this and \cref{eq:sbm-first-labeling-tail} with $\xi = 4n/\varepsilon$ gives the following error bound with probability $1 - e^{-\Omega(n)}$ over the graph and the mechanism,
\[
  \err(\widehat x, x^*) \leq
  O\left(\frac 1{\gamma \sqrt d}
  + \frac 1{\varepsilon \gamma d}\right) \,.
\]
For our fixed target error $\alpha$, it therefore suffices that $\gamma^2 d \geq C_\alpha$ and $\varepsilon \gamma d \geq C_\alpha$, for a sufficiently large constant $C_\alpha$ depending only on $\alpha$.
However, implementing this mechanism by enumerating all labelings takes time exponential in $n$.

\paragraph{Exponential mechanism over SDP relaxation.}
To avoid enumerating labelings, we use the SDP relaxation discussed in \cref{sec:intro}.
Every labeling $x$ gives a rank-one matrix $x x^\top$ in the elliptope $\cK = \{X \in \R^{n \times n} : X \succeq 0, \ X_{ii} = 1\, \forall \, i\}$ of correlation matrices, and the relaxation allows any $X \in \cK$~\cite{MR3520025-Guedon16}.
Replacing each product $x_i x_j$ in \cref{eq:sbm-first-labeling-score} by $X_{ij}$ gives the linear score
\begin{equation}
  s_G(X) = \sum_{i < j} (A_{ij} - d/n) X_{ij} \,.
\end{equation}
Without privacy, one solves the SDP $s_G^* = \max_{X \in \cK} s_G(X)$ in polynomial time and estimates the labels from the signs of a leading eigenvector of an optimizer.
The score $s_G(X)$ still has sensitivity one, since $|X_{ij}| \leq 1$ for $X \in \cK$.
The exponential mechanism privately approximates this maximization by sampling a matrix $X \in \cK$ with density proportional to $\exp(\varepsilon s_G(X)/2)$.
Since the elliptope $\cK$ is convex and the score $s_G$ is linear, the density is log-concave, so we can use standard algorithms for log-concave sampling.

To analyze the utility of this mechanism, we first relate the score of the sampled matrix to the accuracy of the labels obtained by rounding its leading eigenvector.
For every $X \in \cK$,
\[
  s_G(X) = \frac{\gamma d}{2 n}
  \bigl((x^*)^\top X x^* - n\bigr)
  + \sum_{i < j} \paren{A_{ij} - \E A_{ij}} X_{ij} \,.
\]
The noise term satisfies the uniform bound $\sup_{X \in \cK} \abs{\sum_{i < j} \paren{A_{ij} - \E A_{ij}} X_{ij}} \leq O(n \sqrt d)$ with probability $1 - e^{-\Omega(n)}$~\cite{MR3520025-Guedon16}.
Comparing any feasible $X$ with the planted matrix $x^* (x^*)^\top$, we see from this uniform noise bound that a score close to the planted score guarantees high correlation:
\begin{equation}\label{eq:sbm-first-score-correlation}
  s_G(X) \geq s_G(x^* (x^*)^\top) - \xi
  \quad \Longrightarrow \quad
  1 - \frac{(x^*)^\top X x^*}{n^2}
  \leq O\left(\frac 1{\gamma \sqrt d}
  + \frac{\xi}{\gamma d n}\right).
\end{equation}
If \((x^*)^\top X x^* \geq (1 - \alpha) n^2\), rounding a leading eigenvector of \(X\) by sign gives misclassification error at most \(\alpha\) (\cref{sha:lem:ideal-rounding}).
However, the set of matrices $X \in \cK$ satisfying $(x^*)^\top X x^* \geq (1 - \alpha)n^2$ occupies at most an $e^{-\Omega(n^2)}$ fraction of the elliptope (\cref{sha:lem:elliptope-volume}).
Since a typical graph has $O(nd)$ edges and $|X_{ij}|\leq 1$, the weight $e^{\eps s_G(X)/2}$ varies by at most a factor of $e^{O(\varepsilon nd)}$ across the elliptope.
For fixed $\varepsilon>0$ and $d=o(n)$, this factor is $e^{o(n^2)}$, so on such a graph the exponential mechanism draws a matrix in this set with probability at most $e^{-\Omega(n^2)}$ (\cref{sha:lem:elliptope-volume}).\footnote{
  Matrices with $(x^*)^\top X x^* < (1 - \alpha)n^2$ can still round to labels with error at most \(\alpha\), but the proof of \cref{sha:prop:elliptope-overlap} shows that the sampled matrix rounds to such a labeling with probability at most $e^{-\Omega_\alpha(n)}$ for every fixed $\alpha<1/2$.
}

Lifting each labeling \(x\) to the matrix \(xx^\top\) and relaxing to the elliptope gives us a linear score on a convex domain, which makes efficient sampling possible.
The difficulty is that matrices with enough planted correlation to guarantee accurate rounding occupy an exponentially small fraction of this domain.
Yet the planted matrix \(x^*(x^*)^\top\) is determined by only \(n\) labels. 
Can we sample directly in a space of \(O(n)\) linear measurements while preserving enough information to recover those labels?

\paragraph{Exponential mechanism over sketches.}
We represent each matrix by a linear sketch and give each sketch the best score of any matrix consistent with its measurements.
More concretely, fix a public linear map $\scrA : \R^{n \times n} \to \R^p$, chosen independently of the graph.
Let $Q \coloneqq \scrA(\cK)$ be the set of feasible sketches, and score each $y \in Q$ by
\begin{equation}
  f_G(y) \coloneqq \max\{s_G(X) : X \in \cK, \ \scrA(X) = y\} \,.
\end{equation}
We call any maximizing matrix $X_y$ a \emph{witness} for $y$, and sample $y \in Q$ with density proportional to $e^{\eps f_G(y)/2}$.
This mechanism keeps both privacy and computational tractability.
First, since $\scrA$ is public, both $Q$ and each constraint set $\{X \in \cK : \scrA(X) = y\}$ are independent of $G$, so $f_G$ has sensitivity at most one and releasing $y$ is $\varepsilon$-DP.
Second, by linearity of $\scrA$, the domain $Q$ is convex and the score $f_G$ is concave.
To see why, let $X$ and $X'$ be witnesses for $y$ and $y'$, respectively.
For any $\lambda \in [0, 1]$, their convex combination $\lambda X + (1 - \lambda) X'$ lies in $\cK$ and, by linearity of $\scrA$, has measurements $\lambda y + (1 - \lambda) y'$.
Thus, $f_G(\lambda y + (1 - \lambda) y') \geq \lambda f_G(y) + (1 - \lambda) f_G(y')$.
Evaluating $f_G$ is a convex optimization problem, and the resulting log-concave density admits efficient sampling.

Unlike sampling over $\cK$, sampling in sketch space puts high probability on near-optimal witnesses.
For $\delta > 0$, let $\cK_\delta = \{X \in \cK : s_G(X) \geq s_G^* - \delta\}$ be the set of $\delta$-near-optimal matrices.
When $\delta = O(n/\eps)$, \cref{eq:sbm-first-score-correlation} implies that rounding any matrix in $\cK_\delta$ gives misclassification error at most $\alpha$ once $\gamma^2 d \geq C_\alpha$ and $\eps \gamma d \geq C_\alpha$, matching the exponential mechanism over labelings.
Whereas the mechanism over $\cK$ assigns $\cK_\delta$ only $e^{-\Omega(n^2)}$ probability mass, the sketch mechanism outputs $y \in \scrA(\cK_\delta)$ with probability at least $1 - 2^p e^{-\varepsilon\delta/4}$ (\cref{sad:lem:sketch-score-loss}).
For $p = O(n)$ and a suitable $\delta = \Theta(n/\eps)$, this probability is $1 - e^{-\Omega(n)}$, so the released sketch $y$ admits a witness $X_y \in \cK_\delta$ with high probability.
How can we recover the planted labels given only $y$ and the public map $\scrA$?

\paragraph{Decoding the sketch using expanders.}
For the planted matrix $x^*(x^*)^\top$, the entry $x_i^* x_j^*$ tells us whether vertices $i$ and $j$ have the same label.
Knowing these products on a spanning tree determines all labels up to a global sign.
To make recovery stable when the observed products are approximate, we use a public expander $H$ on $[n]$ as the measurement graph.\footnote{
  Related uses of expanders include stable recovery from noisy pairwise products~\cite{demanet2017convex} and low-rank matrix completion from entries sampled along expander edges~\cite{bhojanapalli2014universal}.
}
For every sufficiently large $n$, we can construct a $64$-regular $H$ deterministically in polynomial time with normalized Laplacian gap $\kappa > 2/3$~\cite[Theorem~1.3]{alon2021explicit}.
The sketch $\scrA(X) = (X_{ij})_{\{i,j\} \in E(H)}$ thus records exactly $32n$ entries.

For a correlation matrix $X$, the loss in planted correlation $h(X) \seteq 1 - (x^*)^\top X x^*/n^2$ is the average of $1 - x_i^* x_j^* X_{ij}$ over all ordered pairs $(i,j)$.
Let $e_H(X) \seteq \tfrac{1}{|E(H)|} \sum_{\{i,j\} \in E(H)} (1 - x_i^* x_j^* X_{ij})$ be the average of the same disagreement over the measured edges.
For every $X \in \cK$, the spectral gap of $H$ gives $\kappa h(X) \leq e_H(X) \leq 2h(X)$ (\cref{lem:edge-global-disagreement}).
Any $\widehat X \in \cK$ with $\scrA(\widehat X) = y$ agrees with the witness $X_y$ on every measured edge, so \[ \kappa h(\widehat X) \leq e_H(\widehat X) = e_H(X_y) \leq 2h(X_y) \qquad \implies \qquad h(\widehat X) \leq \frac{2}{\kappa} h(X_y) \leq 3h(X_y) \,. \]
Given $y$, the decoder finds any such $\widehat X$ by semidefinite programming and outputs the signs of a leading eigenvector of $\widehat X$.
Since $p = 32n$, under $\gamma^2 d \geq C_\alpha$ and $\varepsilon\gamma d \geq C_\alpha$ we have $h(X_y) \leq \alpha/3$ with probability $1 - e^{-\Omega(n)}$, which gives $h(\widehat X) \leq \alpha$ and misclassification error at most $\alpha$ (\cref{sha:lem:ideal-rounding}).

\paragraph{A general sketch via the restricted isometry property.}
The expander sketch exploits the fact that entries of the planted matrix encode pairwise label agreements.
There is a more general reason why $O(n)$ measurements suffice for the SBM, which also underlies other applications considered in this paper.
A witness $X_y$ with high planted correlation has almost all of its trace in a single eigenvalue.
If the measurements allow us to approximate such a witness in Frobenius norm, we can recover the labels by rounding as before.
Linear maps satisfying the \emph{restricted isometry property} (RIP) give this guarantee.
Such maps approximately preserve the norms of a structured class of vectors or matrices.
In our applications, this class consists of low-rank matrices for the SBM, MaxCut, and list-decodable mean estimation, and sparse vectors for sparse mean estimation and private query release.

A linear map $\scrA$ satisfies RIP at rank $r$ with constant $\rho \in (0,1)$ if every symmetric matrix $M$ of rank at most $r$ satisfies
\begin{equation}\label{eq:sbm-first-matrix-rip}
  (1-\rho)\norm{M}_F^2 \leq \norm{\scrA(M)}_2^2 \leq (1+\rho)\norm{M}_F^2 \,.
\end{equation}
This property also lets us recover a matrix whose largest $r$ singular values account for most of its nuclear norm $\norm{M}_*$, the sum of its singular values~\cite{recht2010guaranteed,candes2011tight}.
Specifically, if $\scrA$ satisfies RIP at rank $4r$ with constant $1/10$, then any symmetric matrices $M$ and $\widehat M$ with $\scrA(\widehat M) = \scrA(M)$ and $\norm{\widehat M}_* \leq \norm{M}_*$ satisfy
\begin{equation}\label{eq:sbm-first-stable-recovery}
  \norm{\widehat M-M}_F \leq \frac{2\norm{M-M_r}_*}{\sqrt r} \,,
\end{equation}
where $M_r$ is a best rank-$r$ approximation of $M$ (\cref{lem:stablerecovery}).\footnote{
  More generally, if $\norm{\scrA(\widehat M) - \scrA(M)}_2 \leq \eta$, \cref{eq:sbm-first-stable-recovery} still holds with an additional $O(\eta)$ term on the right-hand side.
}

For the SBM, take the public measurements to be $\scrA(X)=(\iprod{G_i,X})_{i=1}^p$, where the entries of the $G_i$ are independent uniform signs scaled by $1/\sqrt p$.
With $p=Cn$ for a sufficiently large constant $C$, the map satisfies RIP at rank $4$ with constant $1/10$ with probability $1-e^{-\Omega(n)}$ (\cref{fact:rademacherrip}).
To apply the recovery lemma, observe that $\lambda_1(X_y) \geq (x^*)^\top X_y x^*/n = n(1-h(X_y))$.
Since $X_y$ is positive semidefinite with trace $n$, its remaining eigenvalues sum to $\norm{X_y-(X_y)_1}_* \leq n h(X_y)$.
As in the expander case, the decoder finds any correlation matrix $\widehat X \in \cK$ with $\scrA(\widehat X)=y$.
Both $\widehat X$ and $X_y$ have nuclear norm $n$ and sketch $y$, so \cref{eq:sbm-first-stable-recovery} with $r=1$ gives $\norm{\widehat X-X_y}_F \leq 2n h(X_y)$.
Cauchy--Schwarz then gives $h(\widehat X) \leq 3h(X_y)$.
Under the same conditions $\gamma^2 d \geq C_\alpha$ and $\varepsilon\gamma d \geq C_\alpha$ as before, the RIP event and the event $h(X_y)\leq\alpha/3$ hold together with probability $1-e^{-\Omega(n)}$.
On this event, rounding a leading eigenvector of $\widehat X$ by sign gives misclassification error at most $\alpha$.

In both constructions, we privately sample a low-dimensional linear sketch of a convex relaxation and decode an estimate from the sketch alone without further access to the data.
The relaxation provides the convexity needed for efficient sampling, while sketching keeps the privacy cost proportional to the sketch dimension.
\Cref{sad:section} develops this general sketch-and-decode framework across our applications (summarized in \cref{sad:tab:applications}).

\subsection{Weak Recovery above the Kesten--Stigum Threshold}
\label{sec:tech-overview:sbm-ks}

We have seen in \cref{sec:sketchdecodeoverview} that sketch-and-decode achieves recovery when both $\gamma^2 d$ and $\eps \gamma d$ are sufficiently large constants.
As $\gamma^2 d \to 1$, however, existing guarantees for the centered-adjacency SDP of \cref{sec:sketchdecodeoverview} no longer reach the Kesten--Stigum threshold.
We overcome this barrier by replacing the centered-adjacency SDP with a more informative, low-sensitivity SDP based on the Bethe--Hessian.\footnote{We construct this SDP in \cref{sec:ks-constant-privacy} using ingredients from \cite{saade2014spectral, bordenave2015nonbacktracking, mohanty2024robustrecovery}.}
Applying sketch-and-decode to this SDP achieves weak recovery for balanced communities with exponentially small failure probability whenever $\gamma^2 d > 1$, provided the privacy parameter satisfies $\eps \ge \eps_0(\gamma, d)$ for a sufficiently large constant $\eps_0(\gamma, d)$.

Reaching arbitrarily small fixed $\eps > 0$, however, faces a new barrier.
After appropriate normalization, the exponential mechanism over an $O(n)$-dimensional sketch still incurs an additive score loss of $O_{\gamma, d}(1/\eps)$, whereas near the KS threshold this loss must stay below a small constant depending on $d$ and $\gamma$ to guarantee correlation with the planted labels.\footnote{In fact, for a class of matrices $M$ that can be constructed using only the input graph and public parameters, and have bounded sensitivity, the one-shot exponential mechanism with score $x^\top M x$ over $\signs^n$ will fail; see \cref{ks:prop:quadratic-failure}.}
To achieve weak recovery for every fixed $\eps > 0$, we need to amplify the privacy of our $\eps_0$-DP base estimator while preserving constant correlation with the planted labels.
Below, we first examine two natural privacy amplification strategies and see why both fail to preserve correlation, and we then introduce our smoothing-and-flattening transformation that succeeds.

\subsubsection{Privacy Amplification by Smoothing and Flattening}

\paragraph{Privacy amplification attempt 1: Randomized response.}
A natural question is whether we can trade a constant factor in correlation for a boost in privacy by interpolating between our $\eps_0$-DP base output $\widehat x \in \signs^n$ and a $0$-DP uniformly random sign vector.
Concretely, we apply randomized response to $\widehat x$, independently flipping each coordinate with probability $(1 - \rho)/2$ for some $\rho \in (0, 1)$, and denote the result by $\widetilde x$; one can view this coordinatewise noise as \emph{smoothing} the discrete output distribution on $\signs^n$.
For fixed $0 < \eps < \eps_0$, achieving $\eps$-DP \emph{uniformly} over all $\eps_0$-DP base mechanisms requires $\rho = O_{\eps,\eps_0}(1/n)$~\cite[Lemma~3.4]{feldman2020hiding}, pushing the interpolation almost all the way to uniform noise.
At this noise level, for every planted labeling $x^* \in \signs^n$, the expected squared correlation satisfies $\E[(\iprod{\widetilde x, x^*}/n)^2] \le \rho^2 + 1/n = O_{\eps,\eps_0}(1/n)$, so weak recovery is lost even if the base estimator is highly accurate.
To get around this worst-case limitation of randomized response, we must therefore use additional properties of the base mechanism's output distribution.
For our base weak-recovery mechanism, however, this distribution can be difficult to analyze, as we first sample a sketch from the exponential mechanism and then apply a \emph{nonlinear} decoding step to obtain the labels.
Rather than adding independent noise to a single output sample, we next consider transformations that reshape the output distribution as a whole.

\paragraph{Privacy amplification attempt 2: Flattening.}
We analyze our second attempt in a general setting. Let $\{P_D\}$ be a family of distributions supported on the unit ball $\B_n$, where $P_D$ is the output distribution of an $\eps_0$-DP mechanism on input dataset $D$ (for the SBM, scaling a sign vector $\widehat x \in \signs^n$ by $1/\sqrt{n}$ places it in $\B_n$, with hidden unit vector $v_0 = x^*/\sqrt{n}$).
When clear from context, we omit the subscript and write $P$ for $P_D$, with density or probability mass function $p$.
One straightforward (information-theoretic) approach to amplify the privacy of $P$ is to flatten its density by raising it to a power $\theta \in (0, 1)$, defining a new distribution $P^\theta$ with density proportional to $p^\theta$.
Because raising densities on neighboring datasets to the power $\theta$ reduces their pointwise ratio from at most $e^{\eps_0}$ to at most $e^{\theta \eps_0}$ (and changes the normalizing constants by at most another factor $e^{\theta \eps_0}$), the flattened distribution $P^\theta$ is $2\theta \eps_0$-DP.
To achieve a target privacy parameter $0 < \eps \le \eps_0$, it therefore suffices to set $\theta = \eps/(2\eps_0)$.
We now examine how much of the utility of $P$ survives in $P^\theta$.

To study the effect of flattening on utility, we consider a recovery problem whose goal is to output a vector $v \in \B_n$ having constant absolute correlation $\abs{\iprod{v, v_0}} \ge a$ with a hidden unit vector $v_0$, for a constant $a \in (0, 1)$.
We partition $\B_n$ into the good region $S_g = \{v \in \B_n : \abs{\iprod{v, v_0}} \ge a\}$ (the two opposite caps of $\B_n$ inside the symmetric double cone around $v_0$ and $-v_0$) and its complement $S_b = \B_n \setminus S_g$.
Let $G$ and $B$ denote the conditional distributions of $P$ restricted to $S_g$ and $S_b$, with densities $g$ and $b$.
Assuming that the base mechanism outputs a vector in $S_g$ with probability $1 - \delta$ where $\delta = e^{-\Omega(n)}$, we can write $p = (1-\delta)g + \delta b$.\footnote{Such exponential-confidence guarantees are standard for exponential mechanisms, where a large score advantage overcomes an exponentially small good region to output a good vector with probability $1 - e^{-\Omega(n)}$.}
Crucially, in high dimensions, $S_g$ occupies only an exponentially small fraction of $\B_n$, so the volume (Lebesgue measure) of $S_b$ is exponentially larger than that of $S_g$, namely $\vol(S_b)/\vol(S_g) \ge e^{\Omega(n)}$.

A simple example illustrates why flattening destroys utility when $\theta$ is small.
Suppose $G$ is uniform on $S_g$ and $B$ is uniform on $S_b$, so $g(x) = \frac{1}{\vol(S_g)} \, \one_{S_g}(x)$ and $b(x) = \frac{1}{\vol(S_b)} \, \one_{S_b}(x)$.
Since $S_g$ and $S_b$ are disjoint, the flattened distribution $P^\theta$ has density proportional to $p^\theta = (1-\delta)^\theta g^\theta + \delta^\theta b^\theta$, and the ratio of bad to good probability mass under $P^\theta$ is
\begin{equation}
  \label{eq:flattened_ratio}
  \frac{\Pr_{P^\theta}(S_b)}{\Pr_{P^\theta}(S_g)} = \Paren{\frac{\delta}{1-\delta}}^\theta \Paren{\frac{\vol(S_b)}{\vol(S_g)}}^{1-\theta} \,.
\end{equation}
When $\delta/(1-\delta) = e^{-\Theta(n)}$ and $\vol(S_b)/\vol(S_g) \ge e^{\Omega(n)}$, this ratio is at least $e^{(\Omega(1) - O(\theta))n}$ and becomes exponentially large in $n$ once $\theta$ drops below a fixed threshold.
Thus flattening alone loses correlation once the target privacy parameter $\eps$ is sufficiently small.
To fix this volume issue, we first smooth $P$ by convolving it with a Gaussian distribution before flattening.

\paragraph{Smoothing followed by flattening amplifies privacy while preserving correlation.}
We choose a smoothing parameter $\sigma > 0$ and consider the smoothed distribution $P_\sigma = P * \cN(0, \tfrac{\sigma^2}{n} \id)$.
For any distribution $F$ on $\R^n$, we write $f_\sigma$ for the density of $F * \cN(0, \tfrac{\sigma^2}{n} \id)$, and let $\phi_\sigma$ denote the density of $\cN(0, \tfrac{\sigma^2}{n} \id)$.
Then $P_\sigma$ has density $p_\sigma = (1-\delta) g_\sigma + \delta b_\sigma$.
We then flatten $P_\sigma$ with exponent $\theta \in (0, 1)$, obtaining the distribution $P^\theta_\sigma$ with density proportional to $p_\sigma^\theta$.
By post-processing, Gaussian smoothing preserves $\eps_0$-DP for $P_\sigma$, so $P^\theta_\sigma$ remains $2\theta \eps_0$-DP for every choice of $\sigma > 0$.

For $\theta \in (0, 1)$, monotonicity and subadditivity of $t \mapsto t^\theta$ give
\[
  (1-\delta)^\theta g^\theta_\sigma
  \le p_\sigma^\theta
  = \bigparen{(1-\delta) g_\sigma + \delta b_\sigma}^\theta
  \le (1-\delta)^\theta g^\theta_\sigma + \delta^\theta b^\theta_\sigma \,.
\]
Using the upper bound in the numerator and the lower bound in the denominator, we bound the probability of any bad event $E$ under $P^\theta_\sigma$ by
\begin{equation}
  \label{eq:flattened_smoothed_bad_event_bound}
  \Pr_{P^\theta_\sigma}(E)
  = \frac{\int_E p_\sigma^\theta}{\int p_\sigma^\theta}
  \le \frac{\int_E g_\sigma^\theta}{\int g_\sigma^\theta} + \Paren{\frac{\delta}{1-\delta}}^\theta \frac{\int b_\sigma^\theta}{\int g_\sigma^\theta}
  = \Pr_{g^\theta_\sigma}(E) + \Paren{\frac{\delta}{1-\delta}}^\theta \frac{\int b_\sigma^\theta}{\int g_\sigma^\theta} \,.
\end{equation}
The first term is the failure probability under the distribution proportional to $g_\sigma^\theta$, while the second term captures the amplification of the rare bad component.\footnote{Without smoothing ($\sigma = 0$), the first term vanishes for $E = S_b$, and in the uniform example above the second term is $\Paren{\frac{\delta}{1-\delta}}^\theta \Paren{\frac{\vol(S_b)}{\vol(S_g)}}^{1-\theta}$, recovering \cref{eq:flattened_ratio}.}

We now bound the two terms separately.
To understand the first term, it helps to consider the simple case where $G$ is supported on a single unit vector $v$ satisfying $\iprod{v, v_0} \ge a$ (for general $G$ supported on $S_g$, the same tail bound holds for $\abs{\iprod{X/\norm{X}, v_0}}$ up to absolute constants, as shown in \cref{sec:priv-amp}).
In this case, the density proportional to $g_\sigma^\theta$ is Gaussian with mean $v$ and covariance $\frac{\sigma^2}{\theta n} \id$, so standard Gaussian tail bounds give
\begin{align}
  \label{eq:first_term_bound}
  \Pr_{X \sim g_\sigma^\theta} \Paren{\bigiprod{X/\norm{X}, v_0} < \frac{a}{2(1 + 2\sigma/\sqrt\theta)}}
  \le e^{-\frac{a^2 n}{8 (\sigma/\sqrt{\theta})^2}} + e^{-n/2} \,.
\end{align}
To control the amplification factor $\int b_\sigma^\theta / \int g_\sigma^\theta$ in the second term, we use a general fact following from Gaussian \Renyi-entropy bounds.
For every distribution $F$ supported on the radius-$R$ ball $R\B_n$,
\[
  1 \le \frac{\int f_\sigma^\theta}{\int \phi_\sigma^\theta} \le e^{\frac{(1-\theta) R^2}{2 \sigma^2} n} \,.
\]
Applying the upper bound to $b$ and the lower bound to $g$ with $R = 1$, and recalling $\delta = e^{-\Omega(n)}$, we bound the second term in \cref{eq:flattened_smoothed_bad_event_bound} by
\begin{align}
  \label{eq:second_term_bound}
  \Paren{\frac{\delta}{1-\delta}}^\theta \frac{\int b_\sigma^\theta}{\int g_\sigma^\theta}
  \le
  e^{\Paren{-\Omega(\theta) + \frac{1-\theta}{2 \sigma^2}} n} \,.
\end{align}

Combining \cref{eq:first_term_bound,eq:second_term_bound} with \cref{eq:flattened_smoothed_bad_event_bound} shows that if $X \sim P$ on $\B_n$ satisfies $\abs{\iprod{X, v_0}} \ge a$ except with probability $\delta = e^{-\Omega(n)}$, then for any $\sigma > 0$ and $\theta \in (0, 1)$, the smoothed and flattened distribution $P^\theta_\sigma$ satisfies
\begin{equation}
  \label{eq:final_bound}
  \Pr_{X \sim P_\sigma^\theta} \Paren{\Abs{\bigiprod{X/\norm{X}, v_0}} < \Omega\Paren{\frac{a}{1 + \sigma/\sqrt\theta}}}
  \le
  O(1) \cdot e^{-\Omega\Paren{\frac{\theta a^2}{\sigma^2} n}} + e^{-\Omega(n)} + e^{\Paren{-\Omega(\theta) + \frac{1-\theta}{2 \sigma^2}} n} \,.
\end{equation}
The last term in \cref{eq:final_bound} shows that for a fixed flattening parameter $\theta$, taking $\sigma \ge \Omega(1/\sqrt{\theta})$ keeps the amplified bad component exponentially small.
On the other hand, the preserved correlation scales as $\Omega\bigl(\frac{a}{1 + \sigma/\sqrt\theta}\bigr)$.
Balancing this tradeoff by setting $\sigma = c_* / \sqrt{\theta}$ for a sufficiently large constant $c_* > 0$ (depending on the failure exponent in $\delta = e^{-\Omega(n)}$) makes $\sigma/\sqrt{\theta} = c_*/\theta$, so normalizing a draw from $P^\theta_\sigma$ preserves correlation $\Omega(a\theta / c_*)$ with the hidden vector $v_0$ while keeping the failure probability at $e^{-\Omega(a^2 \theta^2 n / c_*^2)}$ (see \cref{lem:privacy_amplification} in \cref{sec:priv-amp} for the formal statement and proof).
Thus, while smoothing alone (randomized response) cannot amplify privacy without destroying correlation, and flattening alone can destroy correlation even when the base mechanism is accurate, applying constant-scale Gaussian smoothing \emph{before} flattening amplifies privacy to any fixed $\eps > 0$ while retaining constant correlation! Moreover, the privacy guarantee holds for every $\eps_0$-DP base mechanism, while the utility analysis only uses that the base mechanism outputs a vector with constant correlation except with probability $e^{-\Omega(n)}$.

For the SBM above the KS threshold, the base privacy parameter $\eps_0$, the correlation $a$, and the smoothing constant $c_*$ depend only on $d$ and $\gamma$.
For any fixed $\eps>0$, we set $\theta=\tfrac12\min\{1,\eps/\eps_0\}$ and $\sigma=c_*/\sqrt\theta$.
After rounding, we obtain $\eps$-DP weak recovery with exponentially small failure probability.
Randomized response with a suitable constant $\rho$ followed by flattening gives the same guarantee on $\signs^n$ (\cref{amp:lem:randomized-response}).
We use Gaussian smoothing because, as we show next, it lets us implement privacy amplification in polynomial time for the SBM.

\subsubsection{Computationally Efficient Privacy Amplification for the SBM}
\label{sec:tech-overview:sbm-ks-efficient}

The smoothing-and-flattening construction above is information-theoretic.
In our SBM application, the base mechanism draws a sketch $z$ from a log-concave density $q_G(z)$ and decodes $z$ to a unit top eigenvector $u(z)$ of $\scrA^* z$, where $\scrA^*$ is the adjoint of $\scrA$.
Adding isotropic Gaussian noise with density $\phi_\sigma$ produces the smoothed output density
\[
  p_\sigma(y) = \int q_G(z)\,\phi_\sigma\bigl(y - u(z)\bigr)\,dz \,.
\]
Whenever $p_\sigma$ is the marginal of an efficiently evaluable, jointly log-concave integrand on a convex domain (under suitable regularity bounds), we can evaluate $p_\sigma$ by log-concave integration~\cite{lovasz2006volume}.
By the Pr\'ekopa--Leindler inequality~\cite{prekopa1973logarithmic,leindler1972certain}, both $p_\sigma$ and its flattened power $p_\sigma^\theta$ are then log-concave as well, which allows us to sample from $p_\sigma^\theta$ efficiently via log-concave sampling~\cite{lovasz2007geometry}.

Here, however, eigenvector decoding is \emph{nonlinear} and ambiguous up to a global sign, so the integrand $q_G(z)\,\phi_\sigma\bigl(y - u(z)\bigr)$ need not be jointly log-concave in $(z, y)$.
Our key observation is that we only need to control this nonlinearity where the sketch distribution concentrates.

\paragraph{Restoring log-concavity on certified graphs.}
First, we efficiently identify \emph{certified graphs} by measuring the SDP objective gap obtained when nearly rank-one solutions (matrices whose largest eigenvalue accounts for nearly all of their trace) are excluded from the feasible set.
When this gap exceeds a constant threshold, every nearly optimal SDP matrix concentrates around one common rank-one direction.
Under RIP and a suitably penalized sketch score,\footnote{We can also view sketch-and-decode through a penalized score formulation, subtracting a graph-independent sketch-residual penalty from the SDP objective rather than imposing a hard measurement constraint.} this concentration places all but an $e^{-\Omega(n)}$ fraction of the sketch mass inside a small ball $B_G$ around that direction's sketch where $\scrA^* z$ has a constant top eigengap.
On this localized ball $B_G$, the unit top eigenvector $u(z)$ is smooth up to a global sign, with bounded curvature, and we restrict the sketch distribution to $B_G$.

Second, we add a graph-independent strongly concave quadratic term to the normalized sketch score (denoting the resulting score by $F_G$), restrict the output $y$ to a fixed public ball of radius $R = O_\theta(\sigma)$, and choose a sufficiently wide Gaussian smoothing $\sigma$.
For a fixed smooth orientation $u_G$ of the decoder on $B_G$, this defines the unnormalized smoothed component density
\[
  J_G^+(y) = \int_{B_G} e^{n F_G(z)}\,\phi_\sigma\bigl(y - u_G(z)\bigr)\,dz \,.
\]
Bounding $\norm{y}_2 \le R$ keeps the decoder's contribution to the Hessian of the normalized log-integrand bounded by $O(R/\sigma^2) = O_\theta(1/\sigma)$, allowing the $-\Omega(1)$ strong concavity of $F_G$ to dominate it for large $\sigma$.
The resulting integrand is therefore jointly log-concave in $(z, y)$ and efficiently evaluable via an SDP and a top eigenvector computation, so $J_G^+$ is both efficiently evaluable and log-concave.

Third, we sample a vector $y$ from the density proportional to $(J_G^+)^\theta$ on the public output ball, and round $y$ to a labeling $\widehat x \in \signs^n$ using a randomized rounding rule that is symmetric under flipping all signs.
We then fix the global sign of $\widehat x$ by flipping all its entries whenever $\widehat x_1 = -1$.
Because negating $y$ simply flips all signs of $\widehat x$ and this final step discards the global sign, the output has the same distribution as if we had instead sampled $y$ from the \emph{symmetrized} density proportional to $(J_G^+)^\theta + (J_G^-)^\theta$, where $J_G^-(y) = J_G^+(-y)$ corresponds to the opposite eigenvector choice $-u_G$.

\paragraph{Utility and privacy on certified graphs.}
Our efficient construction flattens each orientation separately rather than flattening their sum, giving the comparison
\[
  \underbrace{(J_G^+ + J_G^-)^\theta}_{\text{information-theoretic}}
  \qquad\text{vs.}\qquad
  \underbrace{(J_G^+)^\theta + (J_G^-)^\theta}_{\text{efficient}} \,.
\]
For utility, these two expressions differ pointwise by at most a factor of two, so the symmetrized density stays within a constant factor of the localized smoothed-and-flattened density on the output ball.
Together with the exponentially small effect of localizing to the ball $B_G$ and restricting to the public output ball, this transfers the correlation guarantee of the smoothing-and-flattening analysis above to typical SBM graphs.

While a factor-of-two discrepancy is harmless for utility, it is too large to establish privacy for arbitrarily small $\eps$.
We therefore compare the symmetrized output densities of neighboring certified graphs $G$ and $G'$ directly on the intersection $B_G \cap B_{G'}$ of their localization balls in sketch space.
Because each localization ball is Euclidean, $B_G \cap B_{G'}$ is convex and hence connected, and it carries all but an $e^{-\Omega(n)}$ fraction of both sketch distributions.
On this connected overlap, $u_G$ and $u_{G'}$ can only differ by a single global sign, which at most swaps the two terms of $(J_G^+)^\theta + (J_G^-)^\theta$.
Once the two orientations are aligned, bounded edge sensitivity of the sketch score changes each component by at most a constant factor, and flattening shrinks this multiplicative ratio to $e^{O(\theta)}$.
Meanwhile, wide smoothing keeps the leftover tails outside $B_G \cap B_{G'}$ negligible pointwise on the public output ball.

\paragraph{Upgrading to $\eps$-DP on every graph.}
Two final steps turn this certified-graph mechanism into a polynomial-time $\eps$-DP algorithm on every graph.
First, we do not know how to test efficiently whether the random map $\scrA$ satisfies RIP, yet $\scrA$ fails RIP with probability at most $e^{-Cn}$ for a sufficiently large constant $C$.
Conditioned on RIP, the idealized distribution is private on certified graphs, so the implemented distribution lies within total variation distance $O(e^{-Cn})$ of a private comparison distribution.
Total variation closeness alone can violate pure privacy by shifting individual output probabilities additively.
We repair this error on the finite label space $\signs^n$ using the construction of Balcer and Vadhan~\cite[Lemma~3.2]{balcer2019finite}, mixing in uniform labels with weight $O_\eps(2^n e^{-Cn})$ to absorb the additive error into a multiplicative privacy bound while losing only exponentially small utility for large $C$, without ever testing for RIP.\footnote{The same uniform-mixture repair simultaneously absorbs the exponentially small total variation error from failed log-concave integration estimates and finite-time sampling, while small pointwise integration errors $e^{\pm \xi}$ add at most $O(\xi)$ to the privacy parameter of the comparison distribution.}

Second, we extend privacy from certified graphs to \emph{all} graphs via a general privacy extension lemma (\cref{lem:privacy-extension}).
This extension uses two ingredients, namely a common public reference distribution $U$ satisfying $P_G \le K_n U$ for every repaired certified distribution $P_G$, and a \emph{stable depth} function $\dep(G)$ that vanishes outside the certified class and has edge sensitivity at most one.
We obtain $\dep(G)$ directly by rescaling our SDP gap certificate, which gives $\dep(G) = \Omega(n)$ on typical SBM graphs.
On certified graphs, the extended mechanism outputs the mixture
\[
  \widetilde P_G = \bigl(1 - w(\dep(G))\bigr)\,U + w(\dep(G))\,P_G,
  \qquad
  1 - w(\dep(G)) \le K_n e^{-s\,\dep(G)},
\]
and falls back to $U$ outside the certified class, where $s = \Theta(\eps)$ is the privacy budget allocated to the extension.
This smooth interpolation eliminates any jump across the boundary of the certified class and gives $\eps$-DP on every graph.
On typical SBM graphs, we have $s\,\dep(G) \ge c_\eps n$ for a constant $c_\eps > 0$.
By building $U$ from a centered Gaussian on the public output ball and choosing a sufficiently wide smoothing scale $\sigma$, we obtain $K_n \le e^{c_\eps n / 2}$, which keeps the fallback probability exponentially small and preserves weak recovery.
Putting these pieces together gives our polynomial-time $\eps$-DP weak-recovery algorithm for every fixed $\eps > 0$ and every choice of $d, \gamma$ above the Kesten--Stigum threshold.
We present the full construction and proofs in \cref{sec:sbm-ks-efficient}.

\subsection{Organization and notation}
\label{sec:org-notation}

\paragraph{Paper organization.}
In \cref{sec:sketchdecodeoverview,sec:tech-overview:sbm-ks}, we illustrated our main ideas through the two SBM regimes, namely high-accuracy recovery with a known degree parameter and weak recovery above the Kesten--Stigum threshold.
We omitted several components from this overview, including the general formulations of our three algorithmic tools, the degree-free high-accuracy SBM algorithm and the Bethe--Hessian construction, our four non-SBM applications (MaxCut, sparse mean estimation, list-decodable mean estimation, and private query release), our lower bounds, and the finite-bit implementations verified in Lean~4.
We organize the remainder of the paper as follows.

\begin{itemize}
  \item \textbf{General tools and shared preliminaries (\cref{sad:section,sec:priv-amp,sec:privacy_extension,app:prelims}).}
  In \cref{sad:section}, we formulate the general sketch-and-decode framework across all six applications (summarized in \cref{sad:tab:applications}).
  In \cref{sec:priv-amp}, we prove the general correlation-preserving privacy amplification lemma via Gaussian smoothing and flattening (\cref{lem:privacy_amplification}), together with its hypercube randomized-response analogue (\cref{amp:lem:randomized-response}).
  In \cref{sec:privacy_extension}, we prove the privacy extension lemma via a dominating reference distribution and a stable depth function (\cref{lem:privacy-extension}).
  In \cref{app:prelims}, we present our shared preliminaries on differential privacy (including the concave exponential-mechanism tail bound \cref{lem:concave-em-tail}), sum-of-squares proofs and pseudoexpectations, matrix and vector RIP with stable recovery, expander disagreement bounds, and rounding correlated vectors to labelings.

  \item \textbf{Stochastic block model (\cref{sec:sbm-high-accuracy,sec:sbm-ks}).}
  In \cref{sec:sbm-high-accuracy}, we remove the known-degree assumption of \cref{sec:sketchdecodeoverview} via empirical centering and a private degree-and-signal test, proving our partial and strong recovery guarantees (\cref{thm:sbm-partial,cor:sbm-strong-recovery}) for arbitrary community sizes.
  We also prove that directly running the exponential mechanism over the full elliptope fails even to achieve weak recovery at sublinear degree (\cref{sha:sec:elliptope-lower-bounds}).
  In \cref{sec:sbm-ks}, we construct the low-sensitivity Bethe--Hessian matrix (\cref{bhc:prop:certificate}), give the constant-privacy sketch-and-decode algorithm (\cref{sec:ks-constant-privacy}), carry out the full polynomial-time weak-recovery algorithm and analysis for every fixed $\eps > 0$ (\cref{sec:sbm-ks-efficient}), and prove that one-shot quadratic exponential mechanisms over $\signs^n$ fail below a constant privacy parameter (\cref{ks:sec:quadratic-failure}).

  \item \textbf{Applications beyond the SBM (\cref{mc:section,sec:sparse,sec:ldme,sec:query-release}).}
  Because \cref{sec:overview} focuses on the SBM, each of the next three application sections opens with its own self-contained technical overview.
  In \cref{mc:section} (overview in \cref{mc:overview}), we present our private MaxCut algorithm on low threshold-rank graphs via degree-weighted SoS pseudomoment sketching and propagation rounding, together with a matching privacy--degree lower bound (\cref{mc:lower-bound}).
  In \cref{sec:sparse} (overview in \cref{sec:overview-sparse}), we present our robust $k$-sparse Gaussian mean estimator via a constant degree SoS program, private $\ell_1$-radius selection, vector-RIP sketching, and basis-pursuit decoding.
  In \cref{sec:ldme} (overview in \cref{sec:techniques}), we present our private list-decodable mean estimation algorithms (under both additive and strong contamination, for bounded covariance, certifiably bounded $t$-th moments, and Gaussian and sub-Gaussian inliers) via an entropy-regularized SoS relaxation, matrix-RIP subspace sketching, privacy-amenable subspace rounding, and private list construction, together with error and packing lower bounds.
  In \cref{sec:query-release}, we show that sketch-and-decode recovers Nikolov's optimal pure-DP bounds for general query workloads (via dictionary RIP) and polynomial-time release of two-way marginals (via matrix RIP and minimum-nuclear-norm decoding).

  \item \textbf{Computational model and formal verification (\cref{app:formal}).}
  Throughout the main text, we analyze our algorithms in an idealized real-number model (exact real arithmetic, exact convex and eigenvector optimization, and exact continuous sampling).
  In \cref{app:formal}, we specify the finite bit-complexity computational models, summarize the implemented rational-arithmetic and fair-coin machines together with their external hypotheses, and document the Lean~4 formalization of our main theorems.
\end{itemize}

\paragraph{Notation.}
We summarize the notation shared across the paper; we introduce additional notation local to a single application where it is used.

\begin{itemize}
  \item \textbf{Sets, balls, and spaces.}
  For $n \in \N$, we write $[n] = \{1, \dots, n\}$ and $\signs^n = \{-1, 1\}^n$.
  We write $\B_p = \{x \in \R^p : \norm{x}_2 \le 1\}$ for the centered Euclidean unit ball in $\R^p$, $R\B_p$ for the ball of radius $R > 0$, and $\mathbb S^n$ for the space of real symmetric $n \times n$ matrices.

  \item \textbf{Vectors, matrices, and norms.}
  We write $\iprod{u, v} = u^\top v$ for the Euclidean inner product on $\R^p$ and $\iprod{A, B} = \Tr(A^\top B)$ for the Frobenius inner product on matrices.
  For a vector $x$, $\norm{x}_p$ denotes its $\ell_p$-norm (with bare $\norm{x}$ denoting $\norm{x}_2$) and $\norm{x}_0$ denotes its number of nonzero entries.
  For a matrix $M$, $\norm{M}_F = \sqrt{\iprod{M, M}}$ denotes the Frobenius norm, $\norm{M}_{\mathrm{op}}$ the spectral (operator) norm, $\norm{M}_*$ the nuclear (trace) norm, $\norm{M}_{\infty \to \infty} = \max_i \sum_j \abs{M_{ij}}$ the maximum absolute row sum, and $\norm{M}_{1,1} = \sum_{i,j} \abs{M_{ij}}$ the entrywise $\ell_1$-norm.
  For symmetric matrices $A, B \in \mathbb S^n$, $A \succeq B$ means that $A - B$ is positive semidefinite (PSD), and $\lambda_1(A) \ge \cdots \ge \lambda_n(A)$ denote the eigenvalues of $A$ in nonincreasing order.

  \item \textbf{Graphs and the SBM.}
  Graphs are simple and undirected on vertex set $[n]$, with adjacency matrix $A$ (or $\operatorname{Adj}(G)$) and diagonal degree matrix $D$ (or $D_G$).
  In the two-community stochastic block model $G \sim \operatorname{SBM}(d, \gamma, x^*)$ with average degree parameter $d > 0$, bias $\gamma \in (0, 1]$, and planted labeling $x^* \in \signs^n$, edges appear independently with probability $(1 + \gamma x_i^* x_j^*) d / n$ for $i < j$; the labeling $x^*$ is \emph{balanced} if $\sum_{i=1}^n x_i^* = 0$.
  For labelings $x, x^* \in \signs^n$, the misclassification error is $\err(x, x^*) = \tfrac{1}{2}(1 - \abs{\iprod{x, x^*}} / n)$ and the normalized overlap is $\abs{\iprod{x, x^*}} / n$.

  \item \textbf{Privacy, sketches, and asymptotics.}
  We write $D \sim D'$ for neighboring inputs (differing by the addition or deletion of one edge for graphs, and by replacement of one record for fixed-size datasets) and write $\eps$-DP for pure $\eps$-differential privacy (\cref{def:dp}).
  We denote public linear sketch maps by $\scrA$ (with adjoint $\scrA^*$).
  We use standard asymptotic notation $O(\cdot), \Omega(\cdot), \Theta(\cdot)$ (with subscripts indicating parameter dependence), and $\widetilde{O}(\cdot)$ hides polylogarithmic factors as specified in each statement.

  \item \textbf{Domain-specific parameter conventions.}
  Because the paper spans both graph problems and statistical estimation, the symbols $n$ and $d$ follow the standard convention of each area.
  In the graph sections (\cref{sec:sbm-high-accuracy,sec:sbm-ks,mc:section}), $n$ denotes the number of vertices and $d$ denotes the average degree.
  In the mean-estimation sections (\cref{sec:sparse,sec:ldme}) and for two-way marginals (\cref{qr:sec:two-way-marginals}), $n$ denotes the number of records (sample size) and $d$ denotes the ambient dimension (and in \cref{sec:query-release}, $n$ likewise denotes the number of records).
\end{itemize}

\section{Sketch-and-decode}\label{sad:section}

In \cref{sec:sketchdecodeoverview}, we saw that running the exponential mechanism over a low-dimensional sketch of the SDP relaxation reduces the score loss from \(O(n^2/\varepsilon)\) to \(O(n/\varepsilon)\).
The challenge is to preserve enough information in the sketch to recover the planted labels.
In particular, while the sampled sketch admits a high-scoring matrix with high probability, finding such a matrix may require access to the private graph.
We overcame this difficulty by choosing a sketch for which any correlation matrix consistent with the sampled sketch suffices for recovery.

The same idea underlies all the applications in this paper.
Let \(\mathscr A\) be a public linear map chosen independently of the input dataset \(D\).
Given \(D\), we privately sample a point \(Y\) in the sketch space of \(\mathscr A\).
The decoder uses only \(Y\) and public information, so decoding incurs no additional privacy cost.

To establish utility, each application identifies a property of the higher-dimensional object that is useful for recovery and proves the following two guarantees.
\begin{itemize}
  \item \textbf{Sampling.} With high probability, \(Y\) lies within a prescribed distance of \(\mathscr A(Z)\) for some object \(Z\) with the desired property.
  \item \textbf{Decoding.} The public decoder succeeds on every such sketch.
\end{itemize}
For example, in the high-accuracy SBM, the desired property is high correlation with the planted label matrix.
For query release, it is small root mean squared error relative to the empirical query answers.
\Cref{sad:tab:applications} summarizes the objects we sketch, the sketch dimensions, and the public decoding algorithms across our applications.

\begin{table}[htb]
\small
\setlength{\tabcolsep}{4pt}
\noindent\begin{tabular}{@{}p{.19\linewidth}p{.22\linewidth}p{.18\linewidth}p{\dimexpr.41\linewidth-6\tabcolsep\relax}@{}}
\toprule
\raggedright \textbf{Application} & \raggedright \textbf{Object sketched} & \raggedright \textbf{Sketch dimension} & \raggedright \textbf{Public decoding step} \tabularnewline
\midrule

\raggedright \hyperref[sec:sbm-high-accuracy]{High-accuracy SBM} & \raggedright $n\times n$ correlation matrix & $\Theta(n)$ & \raggedright Find a correlation matrix whose sketch is close to \(Y\), and round a leading eigenvector by sign. \tabularnewline[5pt]

\raggedright \hyperref[sec:sbm-ks]{SBM above KS\newline (base estimator)} & \raggedright $n\times n$ trace-one PSD matrix & $\Theta(n)$ & \raggedright Compute a leading eigenvector of $\scrA^*(Y)$ and round its coordinates randomly to labels. \tabularnewline[5pt]

\raggedright \hyperref[mc:section]{MaxCut} & \raggedright degree-weighted $n\times n$ pseudomoment matrix & $O(nr/\tau^2)$ & \raggedright Fit a pseudoexpectation to $Y$ and apply Barak--Raghavendra--Steurer's propagation rounding~\cite{barak2011rounding}. \tabularnewline[5pt]

\raggedright \hyperref[sec:sparse]{Sparse mean estimation} & \raggedright certifiable mean vector in $\R^d$ & $O(\min\{d,k\log d\})$ & \raggedright Find a vector of minimum \(\ell_1\)-norm whose sketch is close to \(Y\). \tabularnewline[5pt]

\raggedright \hyperref[sec:ldme]{List-decodable mean estimation} & \raggedright $d\times d$ pseudomoment matrix & $O(d\alpha^{-4+4/t})$ & \raggedright Find a symmetric $X$ of minimum nuclear norm whose sketch is close to $Y$, and return the span of its leading eigenvectors. \tabularnewline[5pt]

\raggedright \hyperref[qr:sec:general-workloads]{Query release\newline (general workloads)} & \raggedright feasible answer vector in $\R^k$ & $O((\log m)/\alpha^2)$ & \raggedright Find any feasible answer vector whose sketch is close to $Y$. \tabularnewline[5pt]

\raggedright \hyperref[qr:sec:two-way-marginals]{Query release\newline (two-way marginals)} & \raggedright $d\times d$ second-moment matrix & $O(d / \alpha^2)$ & \raggedright Find a symmetric matrix of minimum nuclear norm whose sketch is close to $Y$, and return its off-diagonal entries. \tabularnewline
\bottomrule
\end{tabular}\par
\captionsetup{position=bottom,skip=6pt,font=footnotesize,justification=raggedright,singlelinecheck=false,labelsep=period}
\caption[Objects sketched, sketch dimensions, and public decoding steps.]{%
The object being sketched can be only a part of the witness.
In MaxCut, for example, the witness is a pseudoexpectation, while the sketch uses only its degree-weighted second-moment matrix.
For high-accuracy SBM, the constant hidden in $\Theta(n)$ is absolute; for SBM above KS, it depends on the SBM parameters $d,\gamma$.
For MaxCut, $\tau$ is the spectral threshold and $r$ bounds the threshold rank $r_\tau(G)$.
For sparse mean estimation, $k$ bounds the number of nonzero coordinates of the mean.
For list-decodable mean estimation, $\alpha$ is the inlier fraction and $t$ is the moment order.
Both mean-estimation bounds are stated for constant failure probability.
For query release, $\alpha$ is the target error: general workloads have $k$ bounded queries on a universe of size $m$, and two-way marginals are on $d$ Boolean attributes.
}
\label{sad:tab:applications}
\end{table}

\subsection{Sampling sketches of near-optimal witnesses}\label{sad:sec:near-optimal-sketches}

How can we privately sample a sketch satisfying the first guarantee?
Suppose we have a concave score on a convex set of feasible witnesses, and every near-optimal witness has the property needed for recovery.
We assign each candidate sketch the highest score of any feasible witness consistent with it, up to a prescribed tolerance, and apply the exponential mechanism in sketch space.

The advantage of this construction is that the score loss depends only on the sketch dimension, even though we evaluate the score on the original high-dimensional witnesses.
The difficulty is that the decoder may find a different witness consistent with the sampled sketch.
We therefore need to ensure that every such choice rounds successfully.

\begin{theorem}[Private recovery from a concave score]\label{sad:thm:concave-sketch}
  Fix a nonempty public compact convex set $\cK \subseteq \R^N$.
  For each input dataset $D$, let $s_{D} : \cK \to \R$ be a continuous concave score function, suppose $(D, X) \mapsto s_D(X)$ has sensitivity at most one, and define ${s_{D}^* = \max_{X \in \cK} s_{D}(X)}$.
  Let $\scrA\colon\R^N\to\R^p$ be a public linear map.
  Fix a tolerance $\eta \ge 0$.
  Let $Q = \scrA(\cK) + \eta\B_p$.
  For each sketch $y \in Q$, define its score
  \begin{equation}
    f_D(y) = \max \big\{s_D(X) : X\in\cK,\ \norm{\scrA(X) - y}_2 \le \eta \big\} \,.
  \end{equation}
  For $\eps > 0$, draw $Y$ on $Q$ with density proportional to $e^{\eps f_D(y)/2}$.\footnote{When $\eta=0$, we take volume on the affine hull of $Q$.}
  Let $\scrR$ be a public rounding map on $\cK$, and let $\mathcal U_D$ be the set of successful outputs for $D$.
  Given $Y$, use a public rule to choose any $\widehat X \in \cK$ satisfying $\norm{\scrA(\widehat X) - Y}_2 \le \eta$, and output $\scrR(\widehat X)$.
  This output is $\eps$-differentially private.

  Fix $\delta \ge 0$ and call a witness $X \in \cK$ $\delta$-near-optimal if $s_D(X) \ge s_D^* - \delta$.
  Suppose every $Z \in \cK$ whose sketch lies within distance $2\eta$ of the sketch of a $\delta$-near-optimal witness satisfies $\scrR(Z) \in \mathcal U_D$.
  Then the released answer satisfies \[ \Pr\bigl[\scrR(\widehat X) \in \mathcal U_D\bigr] \ge 1 - 2^p e^{-\eps\delta/4} \,. \]
\end{theorem}

The parameter $\delta$ enters only the utility analysis and measures how much score loss the decoder must tolerate.
A larger $\delta$ makes it more likely that the sampled sketch admits a $\delta$-near-optimal witness, but it also enlarges the set of witnesses covered by the rounding condition.
Thus, for a target failure probability $\beta \in (0,1)$, it suffices to verify the rounding condition at \[ \delta = \frac{4}{\eps}\left(p \log 2 + \log(1/\beta)\right) \,. \]
In particular, for constant failure probability, the score loss is $O(p/\eps)$, regardless of the dimension $N$ of the original relaxation.

Our high-accuracy SBM algorithm applies \cref{sad:thm:concave-sketch} directly.
For weak recovery above the Kesten--Stigum threshold and for MaxCut, we use a penalized variant of the sketch score.
For private query release, we use the same sketch score but obtain a sharper utility guarantee by exploiting the Gaussian width of the feasible answer set.
For sparse and list-decodable mean estimation, we establish the sampling guarantee through application-specific volume bounds (\cref{lem:sparse-volume,lem:badpoints}).

\paragraph{Proof of the sampling guarantee.}
To prove \cref{sad:thm:concave-sketch}, we show that the sampled sketch admits a near-optimal witness with high probability.
We allow a tolerance $\eta \ge 0$ in the sketch constraint.
When $\eta = 0$, the sampling domain $\scrA(\cK)$ may have dimension less than $p$.
Allowing $\eta > 0$ lets each witness $X$ certify a score of at least $s(X)$ throughout the $p$-dimensional ball of radius $\eta$ around $\scrA(X)$.
In our list-decoding application, integrating over just one such ball around the sketch of a maximizing witness gives a useful lower bound on the normalizing constant (\cref{lem:badpoints}).

\begin{lemma}[Sampling near-optimal sketches]\label{sad:lem:sketch-score-loss}
  Let $s$ be a continuous concave score on a nonempty compact convex set $\cK \subseteq \R^N$, and let $s^* = \max_{X \in \cK} s(X)$.
  Let $\scrA \colon \R^N \to \R^p$ be linear and fix $\eta \ge 0$.
  For each $y \in Q = \scrA(\cK) + \eta \B_p$, define \[ f(y) = \max \big\{s(X) : X \in \cK,\ \norm{\scrA(X) - y}_2 \le \eta \big\} \,. \]
  For $\delta \ge 0$, let $\cK_\delta = \{X \in \cK : s(X) \ge s^* - \delta\}$.
  Then \begin{equation}\label{sad:eq:projected-superlevel} \{y \in Q : f(y) \ge s^* - \delta\} = \scrA(\cK_\delta) + \eta \B_p \,. \end{equation}
  For $\lambda > 0$, draw $Y$ on $Q$ with density proportional to $e^{\lambda f(y)}$ with respect to volume on its $r$-dimensional affine hull, where $r = p$ whenever $\eta > 0$.
  Then \begin{equation}\label{sad:eq:projected-witness-tail} \Pr\bigl[Y \notin \scrA(\cK_\delta) + \eta \B_p\bigr] = \Pr\bigl[f(Y) < s^* - \delta\bigr] \le 2^r e^{-\lambda \delta/2} \,. \end{equation}
\end{lemma}

\begin{proof}
  For every $y \in Q$, the feasible witnesses form a nonempty compact set, so the maximum defining $f(y)$ is attained.
  Thus $f(y) \ge s^* - \delta$ exactly when $y$ lies within distance $\eta$ of the sketch of some $X \in \cK_\delta$, proving \eqref{sad:eq:projected-superlevel}.
  Moreover, the sketch of any maximizer of $s$ attains the maximum value $s^*$ of $f$.

  We claim that $f$ is concave.
  Let $X_1, X_2$ be maximizing witnesses for $y_1, y_2$, respectively.
  For any $\theta \in [0,1]$, linearity of $\scrA$ and the triangle inequality give \[ \bigl\|\scrA(\theta X_1 + (1 - \theta) X_2) - (\theta y_1 + (1 - \theta) y_2)\bigr\|_2 \le \eta \,. \]
  By convexity of $\cK$, $\theta X_1 + (1 - \theta) X_2$ is therefore feasible for the corresponding convex combination of sketches.
  Concavity of $s$ now gives \[ f(\theta y_1 + (1 - \theta) y_2) \ge \theta f(y_1) + (1 - \theta) f(y_2) \,. \]

  If $r = 0$, the only sketch has score $s^*$, so the failure probability is zero.
  Otherwise, $Q$ is a compact convex set of positive volume in its $r$-dimensional affine hull.
  Let $t = \lambda \delta/2 - r \log 2$.
  If $t \le 0$, the bound in \eqref{sad:eq:projected-witness-tail} is trivial.
  If $t > 0$, applying \cref{lem:concave-em-tail} to $f$ on $Q$ in dimension $r$ with this choice of $t$ gives \[ \Pr[f(Y) < s^* - \delta] \le \Pr[s^* - f(Y) \ge \delta] \le e^{-t} = 2^r e^{-\lambda \delta/2} \,. \qedhere \]
\end{proof}

\begin{proof}[Proof of \cref{sad:thm:concave-sketch}]
  For each $y\in Q$, the set of feasible witnesses is the same on every dataset.
  For neighboring datasets $D,D'$, the scores $s_D$ and $s_{D'}$ differ by at most one on this set, so their maxima satisfy $\abs{f_D(y)-f_{D'}(y)}\le 1$.
  Thus $Y$ is $\eps$-differentially private, by \cref{cor:exponential-mechanism}.
  Choosing $\widehat X$ from $Y$ by the public rule and rounding it preserve privacy by post-processing.

  Fix $D$ and let $r$ be the dimension of the affine hull of $Q$.
  Applying \cref{sad:lem:sketch-score-loss} with $s = s_D$ and $\lambda = \eps/2$ shows that, with probability at least $1 - 2^r e^{-\eps \delta/4}$, there is a $\delta$-near-optimal witness $X$ satisfying $\norm{\scrA(X) - Y}_2 \le \eta$.
  On this event, the decoder's choice of $\widehat X$ satisfies \[ \norm{\scrA(\widehat X)-\scrA(X)}_2 \le \norm{\scrA(\widehat X)-Y}_2 + \norm{Y-\scrA(X)}_2 \le 2\eta \,. \]
  The assumption on the rounding map $\scrR$ therefore gives $\scrR(\widehat X)\in\mathcal U_D$, and $r\le p$ yields the stated success probability.
\end{proof}

Sampling directly in sketch space can dramatically increase the probability that the sampled sketch admits a near-optimal witness.
To see why, consider two ways of generating a sketch.
We could sample a witness from the exponential mechanism on $\cK$ and then compute its sketch.
Alternatively, we could run the exponential mechanism directly in sketch space, as in \cref{sad:lem:sketch-score-loss}.
In the first case, the density of a sketch depends on both the volume of the set of witnesses mapping to it and their scores.
In the second case, its density is proportional to $e^{\lambda f(y)}$, where $f(y)$ is the score of the best witness compatible with the sketch $y$.

The following two examples illustrate the difference.

\paragraph{Example 1: a simplex projected onto a line.}

Consider the simplex $\cK = \{x \in \R^N : x_i \ge 0,\ \sum_i x_i \le N\}$ with score $s(x) = x_1$ and linear map $\scrA(x) = x_1$.
Set $\eta = 0$ and $\lambda = 1$.
Fixing $x_1=t$ leaves a budget of $N-t$ for the sum of the remaining $N-1$ coordinates, so the slice of $\cK$ at $x_1 = t$ has volume proportional to $(N-t)^{N-1}$.
Thus the density of $t$ obtained by sampling from the full simplex and the density obtained by sampling the sketch directly satisfy \[ q_{\mathrm{full}}(t)\propto e^t(N-t)^{N-1}, \qquad q_{\mathrm{sketch}}(t)\propto e^t, \qquad 0\le t\le N. \]
Moving from $t=N/2$ to $t=3N/4$ increases the score weight by a factor of $e^{N/4}$ under both rules.
Halving the remaining budget scales the slice by $1/2$ in each of its $N-1$ directions, so the full sampler's density changes by a factor of $e^{N/4}2^{-(N-1)}$.

The maximum score is $N$, so for $\delta=N/4$ the near-optimal set is the corner $\cK_\delta=\{x\in\cK:x_1\ge 3N/4\}$.
Contracting the entire simplex toward its maximizer $Ne_1$ by a factor of $1/4$ gives exactly this corner, so it occupies a fraction $4^{-N}$ of the volume.
Since $1\le e^{s(x)}\le e^N$, a draw $X$ from the full exponential mechanism satisfies $\Pr[X\in\cK_\delta]\le(e/4)^N$.
In sketch space, the same corner projects to the interval $[3N/4,N]$, and the score is simply $f(y)=y$ on $[0,N]$.
Integrating the sketch density gives \[ \Pr[Y\in\scrA(\cK_\delta)]=\frac{\int_{3N/4}^N e^y\,dy}{\int_0^N e^y\,dy}=\frac{1-e^{-N/4}}{1-e^{-N}}\ge 1-e^{-N/4}. \]

In the simplex example, the sketch determines the score, whereas in the SBM many matrices with very different scores share the same sketch.
Even so, sampling in sketch space still concentrates on sketches of near-optimal matrices.

\paragraph{Example 2: stochastic block model.}
Returning to the known-degree SBM setting of \cref{sec:sketchdecodeoverview}, consider $s_G(X)=\sum_{i<j}(A_{ij}-d/n)X_{ij}$ on the elliptope $\cK = \{X \succeq 0 : X_{ii} = 1 \text{ for all } i\}$, where $A$ is the adjacency matrix of $G\sim\operatorname{SBM}(d,\gamma,x^*)$.
Fix $\varepsilon>0$, $\gamma\in(0,1]$, and $c>0$, and take $d$ to be a sufficiently large constant depending on these parameters.
Let $\scrA$ be a linear map with $p=\lceil cn\rceil$ measurements, and set $\lambda=\varepsilon/2$ and $\delta=4(p\log 2+n)/\varepsilon$.
Since the planted matrix is feasible, every $X\in\cK_\delta$ satisfies $s_G(X)\ge s_G^*-\delta\ge s_G(x^*(x^*)^\top)-\delta$.
Applying \eqref{eq:sbm-first-score-correlation} with $\xi=\delta$ gives, with probability $1-e^{-\Omega(n)}$ over $G$,
\[
  1-\frac{(x^*)^\top Xx^*}{n^2}\le O\left(\frac{1}{\gamma\sqrt d}+\frac{1+c}{\varepsilon\gamma d}\right)\le\frac14 \qquad\text{for every }X\in\cK_\delta \,,
\]
where the last inequality holds by our choice of $d$.
By \cref{sha:lem:elliptope-volume} with correlation threshold $3/4$, with probability $1-e^{-\Omega(n)}$ over $G$ the full-elliptope exponential mechanism assigns $\cK_\delta$ probability at most $e^{-\Omega(n^2)}$.
On the other hand, applying \cref{sad:lem:sketch-score-loss} with $\lambda = \varepsilon/2$ and using $r \le p$ gives \[ \Pr\bigl[Y \in \scrA(\cK_\delta) + \eta \B_p\bigr] \ge 1 - 2^p e^{-\varepsilon \delta/4} = 1 - e^{-n} \,. \]
This guarantee holds for every fixed graph $G$, every linear map $\scrA$ with $p$ measurements, and every tolerance $\eta \ge 0$.

Even the zero map satisfies this guarantee.
In that case, every sketch in the sampling domain is compatible with an optimal matrix, yet the distribution of the sketch is independent of the graph.
The choice of the sketch becomes crucial in the decoding step.
As we saw in \cref{sec:sketchdecodeoverview}, for exact sketches both expander measurements and random measurements satisfying the restricted isometry property allow us to recover the planted labels up to the target error from the mere existence of a sufficiently correlated compatible matrix.

\subsection{Related work}\label{sec:related-sketching}

\paragraph{Dimension reduction and public decoding.}
A broad line of work reduces the privacy cost by linearly compressing the private data or an empirical statistic and then decoding publicly.
Early work by Li et al.~\cite{li2011compressive} adds Laplace noise to random linear measurements of a sparse or compressible database vector and reconstructs it via compressed sensing.
For private query release, Nikolov~\cite{nikolov2023private} adds calibrated $K$-norm noise to a random linear projection of the empirical query answers and publicly projects back onto the feasible answer body.
For two-way marginals, the projected object is the empirical second-moment matrix.

Similar approaches appear in structured statistical estimation.
Chatalic et al.~\cite{chatalic2022compressive} release noisy measurements of the empirical second-moment matrix for principal component analysis.
Chen et al.~\cite{chen2022fundamental} combine Gaussian sketches, distributed discrete Gaussian noise, and $\ell_1$-regularized recovery to estimate a sparse empirical mean under secure aggregation.
Ghazi et al.~\cite{ghazi2024differentially} use Gaussian sketching and $\ell_1$-minimization under approximate DP when individual records are sparse, even though their empirical mean may be dense.

Other works exploit dimension reduction before privatization or optimization.
Blocki et al.~\cite{blocki2012johnson} show that a Gaussian projection of a suitably regularized input can itself provide approximate DP.
Kasiviswanathan and Jin~\cite{kasiviswanathan2016efficient} use the same public random projection to compress the input dataset and the parameter domain, privately minimize a generalized linear loss in the projected space, and publicly lift the estimate back to the original domain.

\paragraph{Scoring candidates by compatible witnesses.}
A second line of work runs the exponential mechanism with scores defined through higher-dimensional witnesses.
Mir et al.~\cite{mir2011pan} score a candidate sketch by the minimum number of frequency coordinates whose bounded changes would produce that sketch.
For statistical estimation, Hopkins, Kamath, and Majid~\cite{hopkins2022efficient} and the subsequent framework of Hopkins et al.~\cite{hopkins2023robustness} score a candidate mean $y$ using a sum-of-squares pseudoexpectation satisfying $\pE[v] = y$, where $v$ is the program variable representing the mean.

\paragraph{Our framework.}
Our sketch-and-decode framework combines these two ideas.
We run the exponential mechanism over low-dimensional linear sketches of feasible witnesses.
Each sketch is scored by optimizing a low-sensitivity objective on the original private data over compatible witnesses in a convex relaxation (similar to~\cite{hopkins2022efficient,hopkins2023robustness}).
A public decoder then recovers the desired output from the sampled sketch.

The advantage of sketching witnesses is that they can exhibit structure that is difficult to exploit directly in the private data.
For example, in the high-accuracy SBM with $d = o(n)$, the centered adjacency matrix is typically dominated in Frobenius norm by high-rank noise, whereas near-optimal solutions of the SDP relaxation are close to the planted rank-one matrix.
This allows us to reduce the sampling dimension from $\Theta(n^2)$ to $O(n)$ while preserving enough information to recover the planted labels.

The same framework also recovers Nikolov's optimal guarantees for private query release~\cite{nikolov2023private} (\cref{sec:query-release}).

\section{Privacy Amplification by Smoothing and Flattening}
\label{sec:priv-amp}

Given an $\eps_0$-differentially private mechanism outputting a vector in the unit ball $\B_n = \set{x \in \R^n \,:\, \norm{x}_2 \le 1}$ that achieves constant correlation with a hidden unit vector $v_0$ except with exponentially small failure probability, can we amplify its privacy while preserving constant correlation?
In the following lemma, we present a generic transformation that, for any $\alpha \in (0, 1]$, amplifies the privacy parameter to $\alpha \eps_0$ while preserving $\Omega(\alpha)$ correlation with $v_0$, again except with exponentially small failure probability.

\begin{lemma}[Privacy amplification by smoothing and flattening]
  \label{lem:privacy_amplification}
  There exist universal constants $c_0, c_1>0$ such that the following holds:
  Let $\eps_0 > 0, \alpha \in (0, 1]$, and $\beta \in (0, 1/2]$.
  Let $\cD$ be a dataset space and $\{P_D\}_{D \in \cD}$ be a family of probability distributions on the unit ball $\B_n$ defining an $\eps_0$-differentially private mechanism on $\cD$.
  There is a transformation mapping each $P_D$ to a probability distribution $\tilde{P}_D = \mathsf{Amp}_{\alpha, \beta}(P_D)$ on the unit ball $\B_n$ with the following properties:
  \begin{enumerate}
    \item \textbf{Privacy.} The family $\{\tilde{P}_D\}_{D \in \cD}$ defines an $\alpha \eps_0$-differentially private mechanism.
    \item \textbf{Utility.} For every dataset $D \in \cD$, unit vector $v_0 \in \R^n$, and $a \in (0, 1]$, satisfying 
    \[
      \Pr_{v \sim P_D} \bigparen{\abs{\iprod{v, v_0}} \ge a} \ge 1 - \beta \,,
    \]
    we have
    \[
      \Pr_{v \sim \tilde{P}_D} \Paren{
        \abs{\iprod{v, v_0}} \ge c_0 a \alpha \cdot \min\Set{1, \tfrac{\log(1/\beta)}{n}}
      } \ge 
      1 - e^{-n} - 4\exp\Paren{-c_1 a^2 \alpha^2 n \cdot \min\Set{1, \tfrac{\log^2(1/\beta)}{n^2}}} \,.
    \]
    In particular, if $\beta = e^{-bn}$ and $n$ is sufficiently large (depending on $a, b, \alpha$), then
    \[
      \Pr_{v \sim \tilde{P}_D} \bigparen{\abs{\iprod{v, v_0}} \ge \Omega_{a, b}(\alpha)}
      \ge
      1 - e^{-\Omega_{a, b}(\alpha^2 n)} \,.
    \]
    
  \end{enumerate}
\end{lemma}

Before proving \cref{lem:privacy_amplification}, we briefly describe the transformation and compare it with prior work.
Given a base distribution $P_D$ on $\B_n$, the transformation $\mathsf{Amp}_{\alpha,\beta}$ first adds isotropic Gaussian noise to obtain a smooth density $q_D$, then samples from the flattened density proportional to $q_D^\theta$ (with $\theta = \alpha/2$), and finally normalizes to the unit sphere.
Because $\log q_D$ has sensitivity at most $\eps_0$, the privacy reduction to $2\theta\eps_0 = \alpha\eps_0$ follows immediately from the exponential mechanism, with no structural assumptions on $P_D$.
The substantive question is how much correlation with $v_0$ survives flattening: without smoothing, raising $q_D$ to a small power $\theta$ can inflate rare poorly correlated outputs enough to destroy utility.
Dziugaite and Roy~\cite{dziugaite2018entropy} use the same combination of Gaussian smoothing and flattening to construct private PAC-Bayes priors, but do not establish the correlation-preservation guarantee of \cref{lem:privacy_amplification}.

Other standard privacy amplification methods rely on additional structure in the underlying computation rather than acting on an arbitrary output distribution.
\emph{Privacy amplification by subsampling} runs a private mechanism on a random subset of the data~\cite{kasiviswanathan2011learn,abadi2016deep,balle2018subsampling,wang2019subsampled}, so preserving utility requires the subsampled dataset to remain informative.
\emph{Privacy amplification by iteration} relies on noisy nonexpansive updates with unreleased intermediate states~\cite{feldman2018iteration,balle2019mixing,altschuler2022privacy}.
By contrast, \cref{lem:privacy_amplification} is a black-box transformation of the output law that preserves pure differential privacy and constant directional correlation whenever the base mechanism has exponentially small failure probability.

\subsection{Proof of \texorpdfstring{\cref{lem:privacy_amplification}}{the privacy amplification lemma}}

\paragraph{Mechanism $\mathsf{Amp}_{\alpha, \beta}$.}
We set the flattening parameter $\theta$ and the smoothing parameter $\sigma$ as follows,\footnote{
  Smaller $\theta$ means stronger flattening and greater privacy amplification, while larger $\sigma$ means stronger Gaussian smoothing.
  These parameter choices require the transformation $\mathsf{Amp}_{\alpha, \beta}$ to know $\alpha$ and $\beta$.
}
\begin{equation*}
  \theta = \frac{\alpha}{2} \,,
  \qquad
  \sigma = \frac{16}{\sqrt{\theta}} \max\Set{1, \frac{n}{\log(1/\beta)}} \,.
\end{equation*}
\begin{itemize}
  \item \textbf{Smoothing.} Draw $U \sim P_D$ and $W \sim \cN(0, \frac{\sigma^2}{n} \id_n)$ independently.
  Let $q_D$ be the density of $U + W$.
  \item \textbf{Flattening.} Draw $Y$ from the density $p_D(y) \propto q_D(y)^\theta$ on $\R^n$.
  Let $\tilde{P}_D$ be the distribution of $Y/\|Y\|_2$.
\end{itemize}

\paragraph{Privacy analysis.}

For $U \sim P_D$, $U + W$ is a post-processing of $U$ and hence is $\eps_0$-differentially private.
Thus, for adjacent datasets $D, D'$,
\[
  e^{-\eps_0} \le \frac{q_D(y)}{q_{D'}(y)} \le e^{\eps_0} \,.
\]
Raising to the power $\theta$ changes both $q_D(y)^\theta$ and its normalizing integral $\int_{\R^n} q_D(z)^\theta\,dz$ (which is finite since $P_D$ is supported on $\B_n$) by a factor of at most $e^{\theta\eps_0}$, so
\[
  e^{-2\theta\eps_0} \le \frac{p_D(y)}{p_{D'}(y)} \le e^{2\theta\eps_0} = e^{\alpha\eps_0} \,.
\]
Hence $Y$ is $\alpha\eps_0$-differentially private, and so is $\tilde{P}_D$ (the law of $Y/\|Y\|_2$) by post-processing.

\paragraph{Utility analysis.}
With $\theta=\alpha/2$, the $\alpha\eps_0$-privacy guarantee holds for every smoothing parameter $\sigma>0$, so the choice of $\sigma$ governs a trade-off in utility.
Call a draw $U \sim P_D$ \emph{good} if $\abs{\iprod{U, v_0}} \ge a$, and \emph{bad} otherwise.
After flattening, the Gaussian noise scale becomes $\sigma/\sqrt{\theta}$, so smaller $\sigma$ preserves stronger correlation on good draws.
On the other hand, flattening can amplify the relative weight of bad draws; choosing $\sigma$ large enough controls this amplification by bounding the density ratio between the bad and good components.
The following lemma quantifies this trade-off for general $\theta \in (0, 1]$ and $\sigma > 0$, before we substitute the parameters of $\mathsf{Amp}_{\alpha,\beta}$.

\begin{lemma}%
  \label{amp:lem:utility-sigma}
  Fix a dataset $D \in \cD$, a unit vector $v_0 \in \R^n$, $a \in (0,1]$, and $\beta \in (0, 1/2]$ satisfying $\Pr_{v \sim P_D}(\abs{\iprod{v, v_0}} \ge a) \ge 1 - \beta$.
  Apply the smoothing and flattening construction above with parameters $\theta\in(0,1]$ and $\sigma>0$, and let $Y$ denote the sample before normalization.
  Then
  \begin{equation}\label{amp:eq:utility-sigma}
    \begin{aligned}
      &\Pr\Paren{\bigabs{\bigiprod{Y/\|Y\|_2,v_0}} \ge\frac{a}{8}\min\Set{1,\tfrac{\sqrt\theta}{\sigma}}}\\
      &\quad\ge 1-e^{-n}-2\Paren{1+\frac{\beta}{1-\beta}\exp\Paren{\frac{8n}{\sigma^2}\max\Set{1,\tfrac{\sigma}{\sqrt\theta}}}}^\theta\exp\Paren{-\frac{\theta n a^2}{8\sigma^2}} \,.
    \end{aligned}
  \end{equation}
\end{lemma}

\begin{proof}
  We suppress subscript $D$ in $P_D, p_D, q_D$ in the following.
  Let $U \sim P$.
  We use $\varphi_\sigma$ to denote the Gaussian density and $C_\sigma$ to denote its normalizing constant, i.e.,
  \[
    \varphi_\sigma(w)=C_\sigma\exp\Paren{-\frac{n\|w\|_2^2}{2\sigma^2}},
    \qquad C_\sigma=\Paren{\frac{n}{2\pi\sigma^2}}^{n/2} \,.
  \]
  Note $q(y) = \E_{U}[\varphi_\sigma(y-U)]$.
  Also note $\int q(y)^\theta dy < \infty$, so the density $p(y) \propto q(y)^\theta$ is well-defined.

  \paragraph{Bounding $\norm{Y}_2$.}
  We first bound the norm of $Y$, which determines the loss when we normalize the output.
  Since $0<\theta\le1$, concavity of $x \mapsto x^\theta$ and Jensen's inequality give
  \begin{equation}\label{amp:eq:normalizer-lower}
    Z:=\int_{\R^n}q(y)^\theta\,dy
    \ge\E\int_{\R^n}\varphi_\sigma(y-U)^\theta\,dy
    =C_\sigma^\theta\Paren{\frac{2\pi\sigma^2}{\theta n}}^{n/2}.
  \end{equation}
  Since $U$ is supported on the unit ball, i.e., $\|U\|_2 \le 1$, for $\|y\|_2\ge4$, we have
  \[
    \varphi_\sigma(y - U)
    = C_\sigma \exp\Paren{-\frac{n \|y - U\|_2^2}{2 \sigma^2}}
    \le C_\sigma \exp\Paren{-\frac{n (\|y\|_2 - 1)^2}{2 \sigma^2}}
    \le C_\sigma \exp\Paren{-\frac{n \|y\|_2^2}{4\sigma^2}} \,.
  \]
  Then,
  \begin{equation}\label{amp:eq:prob_upper}
    q(y)^\theta
    = \Paren{\E_{U}[\varphi_\sigma(y-U)]}^\theta
    \le C_\sigma^\theta\exp\Paren{-\frac{\theta n\|y\|_2^2}{4\sigma^2}} \,.
  \end{equation}
  For $\|y\|_2 \ge 4$, combining \cref{amp:eq:normalizer-lower} and \cref{amp:eq:prob_upper},
  \[
    p(y) = \frac{q(y)^\theta}{Z}
    \le \Paren{\frac{\theta n}{2\pi\sigma^2}}^{n/2}\exp\Paren{-\frac{\theta n\|y\|_2^2}{4\sigma^2}} \,.
  \]
  Comparing the right-hand side with the density of $G \sim \cN(0, 2\sigma^2/(\theta n) \cdot \id_n)$ yields $p(y) \le 2^{n/2} \varphi_{\sqrt{2} \sigma / \sqrt{\theta}}(y)$ for every $\|y\|_2 \ge 4$.
  Thus,
  \begin{equation}\label{amp:eq:norm-tail}
    \begin{aligned}
      \Pr_p\Paren{\|Y\|_2>4\max\Set{1, \tfrac{\sigma}{\sqrt\theta}}}
      &\le 2^{n/2} \Pr_{\varphi_{\sqrt{2} \sigma / \sqrt{\theta}}} \Paren{\|G\|_2>4\max\Set{1,\frac{\sigma}{\sqrt\theta}}}\\
      &\le 2^{n/2}\Pr(\chi_n^2>8n)
      \le 2^n e^{-2n}
      \le e^{-n}.
    \end{aligned}
  \end{equation}
  Here the third inequality follows from Markov's inequality applied to $e^{\chi_n^2/4}$ together with $\E[e^{\chi_n^2/4}]=2^{n/2}$.

  \paragraph{Good draws.}
  Next, we analyze the component arising from good draws.
  Let $\mathcal G=\{\abs{\iprod{U,v_0}}\ge a\}$ be the event that $U$ is a good draw.
  Let $q_g$ be the density of $U+W$ conditional on $\mathcal G$.
  We split the good draws according to the sign of their overlap with $v_0$.
  Let $\lambda=\Pr(\iprod{U,v_0}\ge a\mid\mathcal G)$, and let $q_+$ and $q_-$ be the smoothed conditional densities given $\iprod{U,v_0}\ge a$ and $\iprod{U,v_0}\le-a$, respectively.
  (If $\lambda=0$ or $\lambda=1$, simply omit the component of zero weight throughout the argument.)
  Then $q_g=\lambda q_++(1-\lambda)q_-$.
  Define $h=(\lambda q_+)^\theta+((1-\lambda)q_-)^\theta$.
  Concavity and subadditivity of $x \mapsto x^\theta$ give the pointwise inequalities
  \[
    2^{\theta-1}h
    \le q_g^\theta
    \le h \,.
  \]
  Let $p_g$ be the probability density proportional to $q_g^\theta$.
  Integrating the lower bound and using the upper bound gives
  \begin{equation}\label{amp:eq:phase-comparison}
    p_g(y)
    = \frac{q_g^\theta(y)}{\int q_g^\theta}
    \le 2^{1-\theta} \frac{h(y)}{\int h} \,.
  \end{equation}
  Let $p_\pm$ be the probability densities proportional to $q_\pm^\theta$.
  The density $h/\int h$ is a mixture of $p_+$ and $p_-$.

  Now consider the positive component.
  Let $\mu_+$ be the conditional distribution of $U$ given $\iprod{U,v_0}\ge a$, so that
  \[
    q_+(y)=\int \varphi_\sigma(y-u)\,\mu_+(du) \,.
  \]
  Fix an arbitrary $z\perp v_0$ and write $y=tv_0+z$ as $t$ varies over $\R$.
  For each fixed center $u$, the identities $\|v_0\|_2=1$ and $\iprod{z,v_0}=0$ give
  \[
    \frac{d}{dt}\|tv_0+z-u\|_2^2
    =2\iprod{tv_0+z-u,v_0}
    =2\Paren{t-\iprod{u,v_0}} \,.
  \]
  Differentiating the Gaussian density therefore yields
  \[
    \frac{d}{dt}\varphi_\sigma(tv_0+z-u)
    =\frac{n}{\sigma^2}\Paren{\iprod{u,v_0}-t}\varphi_\sigma(tv_0+z-u) \,.
  \]
  Since $\|u\|_2\le1$, this derivative is bounded uniformly over the centers $u$ when $t$ ranges over a bounded interval, which justifies differentiation under the integral.
  Dividing the resulting derivative of $q_+$ by $q_+$ gives
  \[
    \begin{aligned}
      \frac{d}{dt}\log q_+(tv_0+z)
      &=\frac{\int \frac{d}{dt}\varphi_\sigma(tv_0+z-u)\,\mu_+(du)}{q_+(tv_0+z)}\\
      &=\frac{n}{\sigma^2}\Paren{
        \frac{\int \iprod{u,v_0}\varphi_\sigma(y-u)\,\mu_+(du)}{\int \varphi_\sigma(y-u)\,\mu_+(du)}-t
      } \,.
    \end{aligned}
  \]
  The ratio inside the parentheses is a weighted average of $\iprod{u,v_0}$, with nonnegative weights proportional to $\varphi_\sigma(y-u)$.
  Equivalently, it is the posterior mean of $\iprod{U,v_0}$ after observing $U+W=y$ in the positive-component Gaussian mixture.
  Every center in the support of $\mu_+$ has $\iprod{u,v_0}\ge a$, so this weighted average is at least $a$.
  Using $\log(q_+^\theta)=\theta\log q_+$, we obtain
  \[
    \frac{d}{dt}\log q_+(tv_0+z)^\theta
    =\theta\frac{d}{dt}\log q_+(tv_0+z)
    \ge\frac{\theta n}{\sigma^2}(a-t) \,.
  \]
  Thus the likelihood ratio of the conditional density of $t$ under $p_+$ to the density of $\cN(a,\sigma^2/(\theta n))$ is nondecreasing.
  This implies stochastic domination of that Gaussian, since the difference of the two conditional densities can change sign only from negative to positive.
  Applying the Gaussian lower-tail bound for every $z$ and then integrating over $z$ gives
  \[
    \Pr_{p_+}(\iprod{Y,v_0}<a/2)
    \le\exp\Paren{-\frac{\theta n a^2}{8\sigma^2}} \,.
  \]
  Applying the same argument to the negative component with direction $-v_0$ gives 
  \[
    \Pr_{p_-}(\iprod{Y,v_0}>-a/2)
    \le\exp\Paren{-\frac{\theta n a^2}{8\sigma^2}} \,.
  \]
  Consequently, \cref{amp:eq:phase-comparison} implies
  \begin{equation}\label{amp:eq:good-alignment}
    \Pr_{p_g}(\abs{\iprod{Y,v_0}}<a/2)
    \le2\exp\Paren{-\frac{\theta n a^2}{8\sigma^2}}.
  \end{equation}

  \paragraph{Bad draws.}
  It remains to control how bad draws change this estimate after flattening.
  Let $\eta=\Pr(\mathcal G^c)\le\beta$ be the probability of a bad draw.
  If $\eta = 0$, then $p = p_g$ and \cref{amp:eq:bad-mass-comparison} below holds trivially with factor $1 \le A_\sigma$; assume therefore that $\eta > 0$, and let $q_b$ be the density of $U+W$ conditional on $\mathcal G^c$, so that $q=(1-\eta)q_g+\eta q_b$.
  Every center in these Gaussian mixtures lies in the unit ball $\B_n$, so the triangle inequality gives
  \[
    \begin{aligned}
      q_g(y)&\ge C_\sigma\exp\Paren{-\frac{n(\|y\|_2+1)^2}{2\sigma^2}},\\
      q_b(y)&\le C_\sigma\exp\Paren{-\frac{n(\|y\|_2-1)_+^2}{2\sigma^2}}.
    \end{aligned}
  \]
  Here $r_+=\max\{r,0\}$.
  The difference $(\|y\|_2+1)^2-(\|y\|_2-1)_+^2$ equals $4\|y\|_2$ when $\|y\|_2\ge1$, and is at most $4$ when $\|y\|_2\le1$.
  Therefore, for $\|y\|_2\le4\max\{1,\sigma/\sqrt\theta\}$,
  \begin{equation}\label{amp:eq:bad-good-ratio}
    \frac{q_b(y)}{q_g(y)}
    \le\exp\Paren{\frac{n((\|y\|_2+1)^2-(\|y\|_2-1)_+^2)}{2\sigma^2}}
    \le\exp\Paren{\frac{8n}{\sigma^2}\max\Set{1,\tfrac{\sigma}{\sqrt\theta}}}.
  \end{equation}
  Let $Z_g=\int q_g^\theta$ be the normalizing constant of $p_g$.
  Then $Z\ge(1-\eta)^\theta Z_g$ because $q\ge(1-\eta)q_g$ pointwise.
  To abbreviate the resulting comparison factor, let
  \[
    A_\sigma=\Paren{1+\frac{\beta}{1-\beta}\exp\Paren{\frac{8n}{\sigma^2}\max\Set{1,\frac{\sigma}{\sqrt\theta}}}}^\theta \,.
  \]
  Hence, for $\|y\|_2\le4\max\{1,\sigma/\sqrt\theta\}$,
  \begin{equation}\label{amp:eq:bad-mass-comparison}
    p(y)
    \le\Paren{1+\frac{\eta}{1-\eta}\frac{q_b(y)}{q_g(y)}}^\theta p_g(y)
    \le A_\sigma p_g(y).
  \end{equation}

  \paragraph{Putting things together.}
  Finally, if $\|Y\|_2\le4\max\{1,\sigma/\sqrt\theta\}$ and $\abs{\iprod{Y,v_0}}\ge a/2$, then $\abs{\iprod{Y/\|Y\|_2,v_0}}\ge(a/8)\min\{1,\sqrt\theta/\sigma\}$.
  Combining \cref{amp:eq:norm-tail,amp:eq:good-alignment,amp:eq:bad-mass-comparison} gives
  \[
    \begin{aligned}
      &\Pr_p\Paren{\abs{\iprod{Y/\|Y\|_2,v_0}}<\frac{a}{8}\min\Set{1,\frac{\sqrt\theta}{\sigma}}}\\
      &\quad\le\Pr_p\Paren{\|Y\|_2>4\max\Set{1,\frac{\sigma}{\sqrt\theta}}}
        +A_\sigma\Pr_{p_g}(\abs{\iprod{Y,v_0}}<a/2)\\
      &\quad\le e^{-n}+2A_\sigma\exp\Paren{-\frac{\theta n a^2}{8\sigma^2}},
    \end{aligned}
  \]
  as claimed.
\end{proof}

For fixed $\theta$, decreasing $\sigma$ improves the correlation and tail bounds for the good component, but increases the comparison factor $A_\sigma$ used to account for bad draws.
For $\theta \in (0, 1/2]$ and $\beta \in (0, 1/2]$, a sufficient condition for $A_\sigma<2$ is $(8n/\sigma^2)\max\{1,\sigma/\sqrt\theta\}\le\frac12\log(1/\beta)$.
Indeed, under this condition, $\frac{\beta}{1-\beta}\exp(\frac12\log(1/\beta)) = \frac{\sqrt\beta}{1-\beta} \le 2\sqrt\beta \le \sqrt2$, so
\[
  A_\sigma\le(1+2\sqrt\beta)^\theta
  \le\sqrt{1+\sqrt2}<2.
\]
We therefore choose enough smoothing to control the component arising from bad draws, while smaller noise within this sufficient constraint gives better guaranteed utility.

We now verify this condition for the flattening and smoothing parameters of $\mathsf{Amp}_{\alpha, \beta}$ and complete the utility proof of \cref{lem:privacy_amplification}.
Using $\theta = \alpha/2$ and $\sigma=(16/\sqrt\theta)\max\{1,n/\log(1/\beta)\}$, we obtain
\[
  \frac{8n}{\sigma^2}\max\Set{1,\frac{\sigma}{\sqrt\theta}}
  =\frac12\min\Set{n,\log(1/\beta)}
  \le\frac12\log(1/\beta).
\]
Moreover,
\[
  \begin{aligned}
    \frac{a}{8}\min\Set{1,\frac{\sqrt\theta}{\sigma}}
    &=\frac{a\alpha}{256}\min\Set{1,\frac{\log(1/\beta)}{n}},\\
    \frac{\theta n a^2}{8\sigma^2}
    &=\frac{a^2\alpha^2}{8192}\min\Set{n,\frac{\log^2(1/\beta)}{n}}.
  \end{aligned}
\]
Substituting these identities and $A_\sigma<2$ into \cref{amp:eq:utility-sigma} proves the claimed utility bound with $c_0=1/256$ and $c_1=1/8192$.
In particular, when $\beta=e^{-bn}$, the correlation lower bound is $\Omega_{a,b}(\alpha)$ and the failure probability is at most $e^{-\Omega_{a,b}(\alpha^2 n)}$ for sufficiently large $n$ (depending on $a,b,\alpha$).
This completes the proof of \cref{lem:privacy_amplification}.

\subsection{Randomized response on the hypercube}
\label{amp:sec:randomized-response}

When the base mechanism outputs sign vectors, as our SBM mechanisms do, we can smooth directly on the hypercube instead of convolving with a Gaussian.
The natural hypercube analogue of Gaussian smoothing is randomized response, which flips each coordinate independently.
We saw in \cref{sec:tech-overview:sbm-ks} that randomized response alone cannot amplify privacy without destroying correlation.
The next lemma shows that randomized response followed by flattening gives a comparable guarantee to \cref{lem:privacy_amplification}.

\begin{lemma}[Privacy amplification by randomized response and flattening]
  \label{amp:lem:randomized-response}
  Let $\eps_0>0$, $\alpha,a\in(0,1]$, and $\beta\in(0,1/2]$.
  Let $\cD$ be a dataset space and let $\{P_D\}_{D\in\cD}$ be a family of probability distributions on $\signs^n$ defining an $\eps_0$-differentially private mechanism.
  There is a transformation mapping each $P_D$ to a probability distribution $\tilde P_D=\mathsf{Amp}^{\mathrm{RR}}_{\alpha,\beta,a}(P_D)$ on $\signs^n$ with the following properties.
  \begin{enumerate}
    \item \textbf{Privacy.} The family $\{\tilde P_D\}_{D\in\cD}$ defines an $\alpha\eps_0$-differentially private mechanism.
    \item \textbf{Utility.} For every dataset $D\in\cD$ and unit vector $v_0\in\R^n$ satisfying
    \[
      \Pr_{U\sim P_D}\Paren{\bigabs{\bigiprod{U/\sqrt n,v_0}}\ge a}\ge 1-\beta \,,
    \]
    we have
    \[
      \Pr_{Y\sim\tilde P_D}\Paren{\bigabs{\bigiprod{Y/\sqrt n,v_0}}\ge c}\ge 1-3e^{-c^2 n},
      \qquad
      c=\frac{a\alpha}{128}\min\Set{a,\frac{4\log(1/\beta)}{n}} \,.
    \]
    The same implication holds when both probabilities are also averaged over any common distribution on $D$.
    In particular, if $\beta=e^{-bn}$ and $n$ is sufficiently large (depending on $a,b,\alpha$), the correlation is $\Omega_{a,b}(\alpha)$ except with probability at most $e^{-\Omega_{a,b}(\alpha^2 n)}$.
  \end{enumerate}
\end{lemma}

The two constructions differ in how they depend on the privacy factor $\alpha$.
In \cref{lem:privacy_amplification}, both the Gaussian noise level and the flattening exponent depend on $\alpha$.
Here, the flip probability of randomized response only depends on $n$, the correlation lower bound $a$, and the failure probability bound $\beta$, so we can reach any $\alpha\in(0,1]$ by varying the flattening exponent alone.
For the SBM, we nevertheless use Gaussian smoothing, because it lets us implement privacy amplification in polynomial time (\cref{sec:sbm-ks-efficient}).

\begin{proof}
  \textbf{Mechanism $\mathsf{Amp}^{\mathrm{RR}}_{\alpha,\beta,a}$.} We set the flattening exponent and the bias of randomized response to
  \[
    \theta=\frac{\alpha}{2},\qquad
    \lambda=\min\Set{\frac{a}{16},\frac{\log(1/\beta)}{4n}},\qquad
    \rho=\tanh\lambda \,.
  \]
  \begin{itemize}
    \item \textbf{Smoothing.} Draw $U\sim P_D$ and independently flip each sign of $U$ with probability $(1-\rho)/2$.
    Let $q_D$ be the probability mass function of the resulting vector.
    \item \textbf{Flattening.} Draw $Y$ from the probability mass function $p_D(y)\propto q_D(y)^\theta$ on $\signs^n$, and let $\tilde P_D$ be the law of $Y$.
  \end{itemize}

  \paragraph{Privacy analysis.}
  Randomized response is a post-processing of $U$, so $q_D$ is $\eps_0$-differentially private.
  Hence, for adjacent datasets $D,D'$, the weights $q_D(y)^\theta$ and $q_{D'}(y)^\theta$ differ by a factor of at most $e^{\theta\eps_0}$, and so do their sums over $y$.
  The privacy parameter of $\tilde P_D$ is therefore at most $2\theta\eps_0=\alpha\eps_0$.

  \paragraph{Utility analysis.}
  We fix $D$ and $v_0$.
  We measure correlation through $w=\sqrt n\,v_0$ and $S(x)=\iprod{x,w}$, so that $S(x)/n=\iprod{x/\sqrt n,v_0}$.
  The hypothesis then reads $\Pr(\abs{S(U)}\ge an)\ge1-\beta$, and we need to show that $\abs{S(Y)}\ge cn$ with high probability.
  Since $\rho=\tanh\lambda$, the transition probabilities of randomized response take the exponential form
  \[
    K(y\mid u)=\frac{e^{\lambda\iprod{u,y}}}{(2\cosh\lambda)^n} \,.
  \]
  As in the proof of \cref{lem:privacy_amplification}, we separate good draws from bad ones.
  We split $q_D(y)=\E_{U\sim P_D}[K(y\mid U)]$ into the contributions $q_+$, $q_-$, and $q_b$ of the draws with $S(U)\ge an$, $S(U)\le-an$, and $\abs{S(U)}<an$, respectively, and let $p_\pm\propto q_\pm^\theta$ be the flattened good components.
  For any event $E$, subadditivity of $t\mapsto t^\theta$ in the numerator and $q_D\ge q_\pm$ in the denominator give
  \begin{equation}\label{amp:eq:rr-split}
    \Pr_{Y\sim\tilde P_D}(E)
    \le\Pr_{p_+}(E)+\Pr_{p_-}(E)+\frac{\sum_y q_b(y)^\theta}{\sum_y q_D(y)^\theta} \,,
  \end{equation}
  where we omit the term of a good component that is identically zero.
  We apply this bound to the failure event $E=\{\abs{S(Y)}<cn\}$ and bound the good and bad terms separately.

  \paragraph{Good draws.}
  We analyze the positive component; the negative component is symmetric.
  The flattened weights $q_+(y)^\theta$ are proportional to $e^{F(y)}$, where
  \[
    F(z)=\theta\log\E\!\left[e^{\lambda\iprod{U,z}}\mid S(U)\ge an\right],
    \qquad z\in[-1,1]^n \,.
  \]
  Thus $p_+$ is a Gibbs distribution on the hypercube, and conditioning on $S(U)\ge an$ makes its log-weight $F$ increase in the direction $w$.
  To make this precise, we consider the conditional law of $U$ given $S(U)\ge an$, tilted by $e^{\lambda\iprod{U,z}}$.
  Differentiating $F$ shows that $\partial_i F$ is $\theta\lambda$ times the tilted mean of $U_i$, and $\partial_{ii}F$ is $\theta\lambda^2$ times its tilted variance.
  Since every draw in the conditioning event has $S(U)\ge an$, and $c=a\theta\lambda/4$, we obtain
  \[
    \iprod{\nabla F,w}\ge 4cn,\qquad
    \abs{\partial_i F}\le\theta\lambda,\qquad
    0\le\partial_{ii} F\le\theta\lambda^2 \,.
  \]

  We turn this drift into a tail bound on $S(Y)$ by exponential tilting.
  For $0\le s\le c$, let $\Pr_s(Y=y)=e^{F(y)-sS(y)}/Z(s)$, so that $\Pr_0=p_+$ and $-(\log Z)'(s)=\E_s S(Y)$.
  We show that the tilt $e^{-sS}$ cannot push the mean of $S(Y)$ below $2cn$.
  We let $y^{i,\pm}$ denote $y$ with coordinate $i$ set to $\pm1$, and set $h_i := (F(y^{i,+})-F(y^{i,-}))/2$, so that $\E_s[Y_i\mid Y_{-i}=y_{-i}]=\tanh(h_i-sw_i)$.
  Since $h_i$ is the average of $\partial_i F$ along the edge from $y^{i,-}$ to $y^{i,+}$, the derivative bounds give $\abs{h_i}\le\theta\lambda$ and $\abs{h_i-\partial_i F(y)}\le\theta\lambda^2$.
  Because $\tanh$ is $1$-Lipschitz and $\abs{\tanh u-u}\le u^2$ (giving $\abs{\tanh h_i - h_i} \le h_i^2 \le \theta^2\lambda^2 \le \theta\lambda^2$), the conditional means stay close to the gradient, namely
  \[
    \Abs{\E_s[Y_i\mid Y_{-i}=y_{-i}]-\partial_i F(y)}
    \le s\abs{w_i}+2\theta\lambda^2 \,.
  \]
  Multiplying by $w_i$, summing over $i$, and taking expectations via the tower property, we obtain
  \[
    -(\log Z)'(s)=\E_s S(Y)
    \ge 4cn-s\norm{w}_2^2-2\theta\lambda^2\norm{w}_1
    \ge 2cn \,,
  \]
  since $\norm{w}_2^2=n$, $\norm{w}_1\le n$, $s\le c$, and $\lambda\le a/16$.
  Integrating from $0$ to $c$ gives $Z(c)\le e^{-2c^2n}Z(0)$, and Markov's inequality applied to $e^{-cS(Y)}$ under $\Pr_0$ gives
  \[
    \Pr_{p_+}(S(Y)<cn)\le e^{c^2n}\frac{Z(c)}{Z(0)}\le e^{-c^2n} \,.
  \]
  Replacing $w$ by $-w$ gives $\Pr_{p_-}(S(Y)>-cn)\le e^{-c^2n}$, so each good term in \cref{amp:eq:rr-split} is at most $e^{-c^2n}$.

  \paragraph{Bad draws.}
  It remains to bound how much flattening amplifies the bad draws.
  We let $\delta_D := \Pr_{U\sim P_D}(\abs{S(U)}<an)$.
  Changing the input of randomized response alters each transition probability by a factor of at most $e^{2\lambda n}$, so every $K(y\mid u)$ is at most $e^{2\lambda n}$ times the average $q_D(y)=\E_U[K(y\mid U)]$.
  Hence $q_b(y)\le\delta_D e^{2\lambda n}q_D(y)$, and the last term in \cref{amp:eq:rr-split} is at most $e^{2\theta\lambda n}\delta_D^\theta$.
  Altogether,
  \[
    \Pr_{Y\sim\tilde P_D}(\abs{S(Y)}<cn)
    \le 2e^{-c^2n}+e^{2\theta\lambda n}\delta_D^\theta \,.
  \]
  If $\delta_D\le\beta$, our choice $\lambda\le\log(1/\beta)/(4n)$ makes the last term at most $\beta^{\theta/2}$, which is at most $e^{-c^2n}$ because $c=a\theta\lambda/4$, $\lambda n\le\log(1/\beta)/4$, and $a,\theta,\lambda\le1$ imply $c^2n\le\theta\log(1/\beta)/2$.
  For random $D$ with $\E_D\delta_D\le\beta$, averaging the bound and using Jensen's inequality $\E_D[\delta_D^\theta]\le(\E_D\delta_D)^\theta$ gives the same conclusion.
\end{proof}

\section{Privacy Extension via a Dominating Reference}
\label{sec:privacy_extension}

Suppose a mechanism is private only on neighboring datasets inside a certified subset $\cD_{\mathrm{cert}} \subseteq \cD$.
Simply switching to a fixed fallback distribution outside $\cD_{\mathrm{cert}}$ violates pure differential privacy across the boundary, where the mechanism and the fallback can have a large likelihood ratio.
The following lemma avoids this jump by smoothly mixing the mechanism with a dominating reference distribution, using a stable depth certificate to control the mixing weight.

\begin{lemma}[Privacy extension by a dominating reference]
  \label{lem:privacy-extension}
  Let $\cD$ be a dataset space with a symmetric adjacency relation $\sim$, let $\cD_{\mathrm{cert}} \subseteq \cD$, and let $\Omega$ be a measurable output space.
  For each $D \in \cD_{\mathrm{cert}}$, let $P_D$ be a probability distribution on $\Omega$.
  Suppose the following conditions hold for parameters $\eps_0 \ge 0$ and $1 \le R < \infty$:
  \begin{enumerate}
    \item \textbf{Privacy on certified neighbors.}
    For every $D, D' \in \cD_{\mathrm{cert}}$ with $D \sim D'$ and every measurable $A \subseteq \Omega$,
    \[
      P_D(A) \le e^{\eps_0} P_{D'}(A) \,.
    \]
    \item \textbf{Dominating reference distribution.}
    There is a probability distribution $U$ on $\Omega$ such that, for every $D \in \cD_{\mathrm{cert}}$ and every measurable $A \subseteq \Omega$,
    \[
      P_D(A) \le R U(A) \,.
    \]
    \item \textbf{Stable depth certificate.}
    There is a function $\dep : \cD \to [0, \infty)$ satisfying
    \[
      \dep(D) = 0 \quad \text{for } D \notin \cD_{\mathrm{cert}} \,,
      \qquad \text{and} \qquad
      \abs{\dep(D) - \dep(D')} \le 1 \quad \text{for } D \sim D' \,.
    \]
  \end{enumerate}
  Fix $s > 0$ and define
  \[
    w(t) = \frac{e^{st} - 1}{e^{st} + R - 1} \,, \qquad t \ge 0 \,.
  \]
  Define
  \begin{equation}\label{eq:privacy-extension-mixture}
    \widetilde P_D =
    \begin{cases}
      \Paren{1 - w\bigparen{\dep(D)}} U + w\bigparen{\dep(D)} P_D, & D \in \cD_{\mathrm{cert}}, \\
      U, & D \notin \cD_{\mathrm{cert}}.
    \end{cases}
  \end{equation}
  Then $\{\widetilde P_D\}_{D \in \cD}$ is an $(\eps_0 + s)$-differentially private mechanism on all of $\cD$.
  Moreover, for every $D \in \cD_{\mathrm{cert}}$,
  \begin{equation}\label{eq:privacy-extension-utility}
    \normtv{\widetilde P_D - P_D}
    \le \frac{R}{e^{s \dep(D)} + R - 1}
    \le R e^{-s \dep(D)} \,.
  \end{equation}
  In particular, for any $\eta \in (0, 1)$, whenever $\dep(D) \ge s^{-1}(\log R + \log(1/\eta))$ the total variation error is at most $\eta$.
\end{lemma}

Intuitively, the mixing weight $w(t)$ vanishes at depth $t = 0$ (falling back to $U$ on uncertified inputs), scales as $(e^{st}-1)/R$ near the boundary to offset the domination factor $R$ between $P_D$ and $U$, and approaches $1$ with residual $1 - w(t) \le R e^{-st}$ once $e^{st} \gg R$.

\begin{proof}
  We first bound the effect of changing the depth parameter while keeping both mixture components fixed.
  For any probability distribution $P$ satisfying $P(A) \le R U(A)$ for every measurable $A \subseteq \Omega$, define $K_t(P) = (1 - w(t)) U + w(t) P$ for $t \ge 0$.
  The mixture weight satisfies $0 \le w(t) < 1$ for $t \ge 0$, and $w(0)=0$.
  By the Radon--Nikodym theorem and the domination assumption, $P$ has a density $r = dP/dU$ satisfying $0 \le r \le R$, $U$-almost everywhere.
  For $U$-almost every $x \in \Omega$, the density of $K_t(P)$ relative to $U$ is
  \[
    f_t(x) = 1 - w(t) + w(t) r(x)
    = \frac{R - r(x) + e^{st} r(x)}{R - 1 + e^{st}}.
  \]
  This density is strictly positive for every finite $t \ge 0$, including when $r(x)=0$.
  Differentiating its logarithm gives
  \[
    \frac{\partial}{\partial t} \log f_t(x)
    = \frac{s e^{st} r(x)}{R - r(x) + e^{st} r(x)}
      - \frac{s e^{st}}{R - 1 + e^{st}} \,.
  \]
  Since $0 \le r(x) \le R$ and $R \ge 1$, each of the two fractions lies in $[0,s]$, so the absolute value of the derivative is at most $s$.
  Fix $t,t' \ge 0$ and an output $x$ with $0 \le r(x) \le R$.
  By the fundamental theorem of calculus and the derivative bound,
  \[
    \begin{aligned}
      \bigabs{\log f_t(x) - \log f_{t'}(x)}
      = \Abs{\int_{t'}^t \frac{\partial}{\partial u} \log f_u(x)\,du}
      \le s\abs{t-t'} \,.
    \end{aligned}
  \]
  Exponentiating yields, for $U$-almost every $x$,
  \[
    f_t(x) \le e^{s\abs{t-t'}} f_{t'}(x) \,.
  \]
  Integrating this density bound over any measurable event $A \subseteq \Omega$ gives
  \begin{equation}\label{eq:privacy-extension-depth}
    \begin{aligned}
      K_t(P)(A)
      &= \int_A f_t(x)\,dU(x) \\
      &\le e^{s\abs{t-t'}} \int_A f_{t'}(x)\,dU(x) \\
      &= e^{s\abs{t-t'}} K_{t'}(P)(A) \,.
    \end{aligned}
  \end{equation}

  Now fix adjacent datasets $D \sim D'$ and a measurable event $A \subseteq \Omega$.
  Note that $\widetilde P_D = K_{\dep(D)}(P_D)$ for every $D \in \cD_{\mathrm{cert}}$.
  We consider three cases according to which datasets are certified.

  \emph{Case 1.}
  Suppose both datasets belong to $\cD_{\mathrm{cert}}$.
  Privacy on certified neighbors gives $P_D(A) \le e^{\eps_0}P_{D'}(A)$, and hence
  \[
    \begin{aligned}
      K_{\dep(D)}(P_D)(A)
      &= (1-w(\dep(D)))U(A) + w(\dep(D))P_D(A) \\
      &\le (1-w(\dep(D)))U(A) + w(\dep(D))e^{\eps_0}P_{D'}(A) \\
      &\le e^{\eps_0}\bigparen{(1-w(\dep(D)))U(A) + w(\dep(D))P_{D'}(A)} \\
      &= e^{\eps_0}K_{\dep(D)}(P_{D'})(A) \,.
    \end{aligned}
  \]
  This comparison keeps the depth parameter fixed at $\dep(D)$.
  We now apply \cref{eq:privacy-extension-depth} to $P_{D'}$ with $t=\dep(D)$ and $t'=\dep(D')$.
  Since $\abs{\dep(D)-\dep(D')} \le 1$, we obtain
  \[
    \begin{aligned}
      \widetilde P_D(A)
      &\le e^{\eps_0}K_{\dep(D)}(P_{D'})(A) \\
      &\le e^{\eps_0+s\abs{\dep(D)-\dep(D')}}K_{\dep(D')}(P_{D'})(A) \\
      &\le e^{\eps_0+s}\widetilde P_{D'}(A) \,.
    \end{aligned}
  \]
  Interchanging $D$ and $D'$ gives $\widetilde P_{D'}(A) \le e^{\eps_0+s}\widetilde P_D(A)$.

  \emph{Case 2.}
  If neither dataset is certified, both output distributions equal $U$.

  \emph{Case 3.}
  Suppose exactly one dataset is certified; by symmetry, assume $D \in \cD_{\mathrm{cert}}$ and $D' \notin \cD_{\mathrm{cert}}$.
  Then $\dep(D') = 0$ and $\dep(D) \le 1$.
  Since $K_0(P_D) = U = \widetilde P_{D'}$, applying \cref{eq:privacy-extension-depth} to $P_D$ with $t=\dep(D)$ and $t'=0$, and then with $t,t'$ interchanged, gives $\widetilde P_D(A) \le e^s \widetilde P_{D'}(A)$ and $\widetilde P_{D'}(A) \le e^s \widetilde P_D(A)$, which implies the desired $e^{\eps_0+s}$ bound since $\eps_0 \ge 0$.

  These cases prove $(\eps_0 + s)$-differential privacy on all of $\cD$.

  \paragraph{Utility.}
  For a certified dataset $D$, the mixture identity gives
  \[
    \begin{aligned}
      \normtv{\widetilde P_D - P_D}
      &= (1 - w(\dep(D))) \normtv{U - P_D} \\
      &\le 1 - w(\dep(D))
        = \frac{R}{e^{s \dep(D)} + R - 1} \le R e^{-s \dep(D)} \,.
    \end{aligned}
  \]
  The first inequality uses $\normtv{U-P_D} \le 1$, and the last uses $R \ge 1$.
  Substituting the stated lower bound on $\dep(D)$ proves the final claim.
\end{proof}

\subsection{Related work}
\paragraph{Generalized Propose-Test-Release.}
The stable depth certificate already suffices to extend privacy on certified neighbors to approximate differential privacy on all datasets, without a dominating reference distribution.
This is a form of generalized propose-test-release (PTR)~\cite[Theorem~4.3]{redberg2023generalized}.
Assume only the privacy and stable-depth conditions of \cref{lem:privacy-extension}, and fix $s>0$ and $0<\delta<1/2$.
Choose a failure symbol $\bot\notin\Omega$ and set $T=1+\frac1s\log\frac1{2\delta}$.
On input $D$, return $\bot$ if $\dep(D)=0$.
Otherwise, draw $Z\sim\operatorname{Lap}(1/s)$ and release an independent sample from $P_D$ if $\dep(D)+Z>T$; return $\bot$ if the test fails.

Let $Q_D$ denote the resulting distribution on $\Omega\cup\{\bot\}$.
It is not difficult to show $\{Q_D\}_{D\in\cD}$ is $(\eps_0+s,\delta)$-differentially private on all of $\cD$.
Moreover, viewing each certified distribution $P_D$ on $\Omega\cup\{\bot\}$ with zero mass on $\bot$, for every $D$ with $\dep(D)\ge T$ we have
\[
  \normtv{Q_D-P_D}
  =\Pr\bigl[\dep(D)+Z\le T\bigr]
  =\frac12 e^{-s(\dep(D)-T)}
  =\frac{e^{-s(\dep(D)-1)}}{4\delta} \,.
\]
Thus, for $0<\eta<1/2$, the total variation distance is at most $\eta$ whenever
\[
  \dep(D)\ge
  1+\frac{\log(1/(2\delta))+\log(1/(2\eta))}{s} \,.
\]
In this depth requirement, the domination constant $R$ in \cref{lem:privacy-extension} plays the same role as $1/\delta$ in PTR, trading approximate privacy for pure privacy.

This PTR mechanism generally does not satisfy pure differential privacy.
If a zero-depth input has a positive-depth neighbor, the event that the output belongs to $\Omega$ has probability zero at the former and positive probability at the latter.
The reference mixture in \cref{lem:privacy-extension} instead outputs a sample from $U$ at depth zero, and the domination assumption controls the likelihood ratios, thereby obtaining pure privacy while preserving utility on deep certified inputs.

\paragraph{Pure-DP Propose-Test-Release.}
Lin, Wang, Ma, and Wang (LWMW)~\cite{lin2025purifying} obtain pure differential privacy by purifying the output of an approximately private mechanism.
Combined with generalized PTR, their methods already give pure privacy on all inputs and can be efficient given efficient algorithms for evaluating $\dep(D)$ and sampling from $P_D$ on certified inputs.

\emph{Continuous outputs.}
Given an $(\eps,\delta)$-differentially private mechanism with outputs in a bounded ball $\Theta \subseteq \R^d$, LWMW first mix its output with a uniform draw from $\Theta$ and then add independent coordinate-wise Laplace noise~\cite[Theorem~1]{lin2025purifying}.
Mixing with the uniform distribution ensures a lower density bound on $\Theta$, which allows LWMW to convert the total variation error arising from approximate privacy into a bound on the $\infty$-Wasserstein distance with respect to the $\ell_1$ norm~\cite[Lemma~6]{lin2025purifying}.
Adding Laplace noise calibrated to this Wasserstein distance then yields pure differential privacy at an additional privacy cost~\cite[Lemma~15]{lin2025purifying}.
As a result, their utility guarantee bounds expected distance from the original output rather than total variation distance between distributions.
By contrast, \cref{lem:privacy-extension} assumes an upper domination bound $P_D \le R U$ and controls likelihood ratios directly as the mixture weight varies with depth (see \cref{eq:privacy-extension-depth}).
It therefore gives a total variation utility guarantee without perturbing outputs or imposing any geometry on $\Omega$.
The structures exploited by the two methods are thus incomparable: bounded geometry does not yield a small domination constant, and domination requires no geometric regularity.

\emph{Finite outputs.}
For finite output spaces, LWMW introduce geometry through a binary encoding, then purify and round back to the original output space.
This preserves the output with high probability when the approximate-privacy parameter $\delta$ is sufficiently small~\cite[Theorem~2]{lin2025purifying}.
A simpler alternative, discussed in their Appendix~C, repairs privacy by mixing with the uniform distribution over the output space.
This uniform repair requires a less stringent condition on $\delta$ than binary-encoding purification, but its utility cost scales with the number $|\Omega|$ of possible outputs.
With a uniform reference, one may always take $R = |\Omega|$ on a finite output space, whereas a suitable dominating reference in \cref{lem:privacy-extension} can have $R \ll |\Omega|$.

\emph{Application to the SBM.}
In our SBM weak-recovery application (\cref{sec:sbm-ks-efficient}), applying these purification guarantees directly at the target privacy budget $\eps>0$ gives pure privacy on all graphs, but their stated utility bounds do not establish weak recovery for every fixed $\eps>0$ using our linear-depth certificate.
Mapping the PTR failure symbol $\bot$ to a fixed public label gives the output space $\{\pm1\}^n$, and our certificate guarantees depth at least $cn$ on useful graphs, where $c>0$ depends only on the SBM parameters (see \cref{eff:lem:graph-event}).
Let $\eps_1>0$ be the privacy parameter before purification.
Theorem~2 of LWMW requires $\delta < \eps_1^n/(2n)^{3n}$, so for fixed $\eps_1$ the stated PTR utility bound requires depth $\Omega(n\log n/s)$, beyond our linear-depth guarantee~\cite[Theorem~2]{lin2025purifying}.
Uniform repair allows a less restrictive choice of $\delta$, but its sufficient bound requires $\delta 2^n$ to be exponentially small to achieve exponentially small failure probability at fixed privacy budgets~\cite[Appendix~C]{lin2025purifying}.
Combining this condition with the PTR utility bound and the guaranteed depth $cn$ requires $sc$ to be bounded below by a positive absolute constant.
Since $s\le\eps$ and $c$ is independent of $\eps$, this direct bound does not cover arbitrarily small target privacy budgets.
Our extension instead tunes the dominating reference so that $s\dep(G)-\log R=\Omega(n)$ on useful graphs, giving exponentially small total variation loss for every fixed $\eps>0$ (see \cref{eff:lem:graph-event,eff:eq:scale-conditions,eff:eq:outer-envelope-rate}).
(This comparison concerns only these direct bounds and does not rule out other adaptations or purification at a larger privacy budget followed by additional amplification.)

\paragraph{BCSZ privacy extension.}
Borgs, Chayes, Smith, and Zadik~\cite[Proposition~2.1]{borgs2018private} show that a purely private mechanism on a subset of a metric input space can be extended to the entire space with twice the privacy parameter, while preserving every original output distribution exactly.
Their privacy assumption compares every pair of inputs in the subset, with privacy loss proportional to their distance in the ambient space.
This condition need not follow from privacy on certified neighbors, which only controls chains that remain within the certified class.
Their theorem requires neither a stable depth certificate nor a dominating reference, but does not by itself provide an efficient implementation.
In comparison, \cref{lem:privacy-extension} combines privacy on certified neighbors with a dominating reference and a stable depth certificate.
It allows a total variation error that decreases with depth and gives an explicit mixture whose implementation reduces to evaluating the depth and sampling from the two component distributions.

\section{Preliminaries}\label{app:prelims}

In this section, we present the differential privacy, sum-of-squares, sketching, and rounding tools used throughout the paper.
\Cref{sec:privacy-prelims} recalls the definitions, standard mechanisms, and closure properties of differential privacy.
\Cref{app:sos,app:pEtool,app:sostool} review sum-of-squares proofs, pseudoexpectations, and the polynomial inequalities we rely on.
\Cref{sec:rip-prelims} gathers our sketching tools: the restricted isometry property (RIP) and stable recovery for low-rank matrices and sparse vectors, together with an expander disagreement bound for correlation matrices.
\Cref{sec:vector-rounding} gives a common analysis of the two rounding rules we use for the SBM.

\subsection{Differential privacy}\label{sec:privacy-prelims}

We formulate differential privacy with respect to an abstract adjacency relation so that the same facts apply to all of our settings.
For graphs, adjacency means the addition or deletion of one edge, and we call the resulting guarantee \emph{edge differential privacy}.
For data sets of a fixed size, adjacency means replacement of one record.
When we invoke a mechanism defined under addition--deletion adjacency, we say so explicitly.

\subsubsection{Definitions and closure properties}

\begin{definition}[Differential privacy]\label{def:dp}
Let $\cD$ be a data domain equipped with a symmetric adjacency relation $\sim$, and let $\cM$ be a randomized algorithm with measurable output space $\Omega$.
For $\eps \ge 0$ and $\delta \in [0, 1)$, the algorithm $\cM$ is \emph{$(\eps, \delta)$-differentially private} (or \emph{$(\eps, \delta)$-DP}) if, for every $D \sim D'$ and every measurable $E \subseteq \Omega$,
\begin{align}\label{eq:dp-definition}
\Pr[\cM(D) \in E] \leq e^\eps \Pr[\cM(D') \in E] + \delta.
\end{align}
When $\delta = 0$, we say that $\cM$ is \emph{pure $\eps$-differentially private} (or \emph{$\eps$-DP}).
\end{definition}
Since adjacency is symmetric, \eqref{eq:dp-definition} also holds with $D$ and $D'$ interchanged.

\begin{definition}[Sensitivity]\label{def:dp-sensitivity}
Let $(V,\norm{\cdot})$ be a normed space and let $f \colon \cD \to V$.
The sensitivity of $f$ with respect to $\norm{\cdot}$ is
\[
\Delta_{\norm{\cdot}}(f) \coloneqq \sup_{D \sim D'} \norm{f(D)-f(D')}.
\]
For a measurable score $s \colon \cD \times \Omega \to \R$, its sensitivity is
\[
\Delta(s) \coloneqq \sup_{\substack{D \sim D'\\y \in \Omega}} \abs{s(D,y)-s(D',y)}.
\]
Thus, any auxiliary argument of a score is held fixed when its sensitivity is evaluated.
For scalar functions, sensitivity always refers to absolute value unless another norm is specified.
\end{definition}

We repeatedly use the following standard properties; see, for example, \cite{dwork2014algorithmic}.

\begin{fact}[Postprocessing, public randomness, and preprocessing]\label{fact:dp-closure}
The following statements hold.
\begin{enumerate}
\item If $\cM$ is $(\eps, \delta)$-DP and $K$ is a randomized map that does not otherwise access the input, then $K \circ \cM$ is $(\eps, \delta)$-DP.
\item Let $R$ be independent of the input. If, for every fixed $r$, the conditional algorithm $\cM_r$ is $(\eps, \delta)$-DP, then both $(R, \cM_R(D))$ and $\cM_R(D)$ are $(\eps, \delta)$-DP.
\item If $T$ maps adjacent inputs to adjacent inputs and $\cM$ is $(\eps, \delta)$-DP on the range of $T$, then $D \mapsto \cM(T(D))$ is $(\eps, \delta)$-DP.
\end{enumerate}
\end{fact}
\begin{proof}
For the first statement, we let $P_D$ denote the law of $\cM(D)$ and set $h(y) := \Pr[K(y) \in E]$ for a measurable output event $E$.
Integrating the privacy inequality \eqref{eq:dp-definition} for the level sets $\{h > t\}$ over $t \in [0, 1]$ extends it to every measurable $h \colon \Omega \to [0, 1]$, giving $\int h\,dP_D \le e^\eps \int h\,dP_{D'} + \delta$.
For the second statement, we condition on $R = r$, apply $(\eps, \delta)$-DP to the corresponding slice of the output event, and integrate over the input-independent law of $R$.
The third statement follows directly from \cref{def:dp}.
\end{proof}

\begin{fact}[Adaptive composition]\label{fact:dp-composition}
Suppose that an algorithm produces a transcript $Y_1,\dots,Y_k$.
For each $i$ and every fixed preceding transcript $y_{<i}$, suppose that the conditional mechanism producing $Y_i$ is $(\eps_i, \delta_i)$-DP, and assume that $\sum_{i=1}^k \delta_i < 1$.
Then the full transcript, and every postprocessing of it, is $\bigl(\sum_{i=1}^k \eps_i,\, \sum_{i=1}^k \delta_i\bigr)$-DP.
In particular, the adaptive composition of pure $\eps_i$-DP mechanisms is $\bigl(\sum_{i=1}^k \eps_i\bigr)$-DP.
\end{fact}
For pure privacy, the joint density or probability mass function of the transcript factors into conditional laws whose likelihood ratios multiply to at most $e^{\sum_i \eps_i}$; the approximate statement is the standard basic adaptive-composition theorem~\cite{dwork2014algorithmic}.
This covers branching and stopping decisions determined by the preceding transcript and input-independent public randomness: after conditioning on these quantities, we incur only the privacy cost of the branch that is executed.

For $D,D'\in\cD$, let $d_\sim(D,D')$ be the length of a shortest adjacency path between them.

\begin{fact}[Group privacy]\label{fact:group-privacy}
If $\cM$ is $(\eps, \delta)$-DP, $k \ge 1$ is an integer, and $d_\sim(D, D') \le k$, then for every measurable event $E$,
\[
\Pr[\cM(D)\in E]
\leq e^{k\eps}\Pr[\cM(D')\in E]
+\delta\sum_{j=0}^{k-1}e^{j\eps}.
\]
In particular, an $\eps$-DP mechanism is $k\eps$-DP on pairs at adjacency distance at most $k$.
\end{fact}
\begin{proof}
We let $\ell := d_\sim(D, D') \le k$, choose a path $D = D_0 \sim D_1 \sim \cdots \sim D_\ell = D'$, and apply \eqref{eq:dp-definition} inductively along the path.
This gives the claimed expression with $\ell$ in place of $k$; since $\eps,\delta\geq0$ and $\ell\leq k$, it is at most the displayed bound.
\end{proof}

The following elementary observation repeatedly turns pointwise sensitivity into sensitivity of an optimized score.

\begin{lemma}[Sensitivity under optimization]\label{lem:optimization-sensitivity}
Let $\Delta\geq0$, let $\cY$ be a common nonempty feasible set, and suppose that, for every adjacent $D,D'$,
\[
\abs{f_D(y)-f_{D'}(y)}\leq\Delta
\qquad\text{for every }y\in\cY.
\]
Whenever the relevant optima are finite,
\[
\abs{\sup_{y\in\cY}f_D(y)-\sup_{y\in\cY}f_{D'}(y)}\leq\Delta,
\qquad
\abs{\inf_{y\in\cY}f_D(y)-\inf_{y\in\cY}f_{D'}(y)}\leq\Delta.
\]
\end{lemma}
\begin{proof}
The pointwise hypothesis gives $f_D(y)\leq f_{D'}(y)+\Delta$.
We take suprema over $y \in \cY$ and interchange $D$ and $D'$ to obtain the first bound; the argument for infima is identical.
\end{proof}

\subsubsection{Laplace and exponential mechanisms}

For $b>0$, let $\operatorname{Lap}(b)$ denote the distribution on $\R$ with density $z\mapsto e^{-\abs{z}/b}/(2b)$.

\begin{fact}[Laplace mechanism]\label{fact:laplace-mechanism}
Let $\eps>0$, let $m\geq1$ be an integer, let $f\colon\cD\to\R^m$ have $\ell_1$-sensitivity at most $\Delta_1>0$, and let $Z_1,\dots,Z_m$ be independent $\operatorname{Lap}(\Delta_1/\eps)$ random variables.
Then
\[
\cM(D)=f(D)+(Z_1,\dots,Z_m)
\]
is $\eps$-DP.
Moreover, if $Z\sim\operatorname{Lap}(b)$, then $\Pr[\abs{Z}\geq bt]=e^{-t}$ for every $t\geq0$, and consequently
\[
\Pr\left[\max_{i\in[m]}\abs{Z_i}\geq\frac{\Delta_1}{\eps}(\log m+t)\right]\leq e^{-t}.
\]
\end{fact}
\begin{proof}
The output density on input $D$ is proportional to $\exp(-\eps\norm{y-f(D)}_1/\Delta_1)$.
For adjacent $D,D'$, the triangle inequality bounds its ratio to the density on $D'$ by
\[
\exp\left(\frac{\eps}{\Delta_1}\norm{f(D)-f(D')}_1\right)\leq e^\eps.
\]
The scalar tail identity follows by integrating the density, and the last assertion follows from a union bound.
\end{proof}

\begin{corollary}[Exponential mechanism]\label{cor:exponential-mechanism}
Let $\mu$ be a data-independent base measure on $\Omega$, and let $s\colon\cD\times\Omega\to\R$ have sensitivity at most $\Delta\geq0$.
Assume that the normalizing constant below is positive and finite.
For $\lambda>0$, the Gibbs mechanism
\[
p_D(y)=\frac{\exp(\lambda s(D,y))}{\int_\Omega\exp(\lambda s(D,u))\,d\mu(u)}
\]
is $2\lambda\Delta$-DP.
If $\Delta > 0$, then setting $\lambda = \eps / (2\Delta)$ gives the $\eps$-DP exponential mechanism; if $\Delta = 0$, the mechanism is $0$-DP for every $\lambda > 0$.
\end{corollary}
\begin{proof}
We let $Z_D := \int_\Omega \exp(\lambda s(D, u))\,d\mu(u)$ denote the normalizing constant.
If $D\sim D'$, sensitivity gives $s(D,y)\leq s(D',y)+\Delta$ for every $y$, while the reverse inequality gives $Z_D\geq e^{-\lambda\Delta}Z_{D'}$.
Consequently,
\[
p_D(y)=\frac{e^{\lambda s(D,y)}}{Z_D}
\leq\frac{e^{\lambda\Delta}e^{\lambda s(D',y)}}{e^{-\lambda\Delta}Z_{D'}}
=e^{2\lambda\Delta}p_{D'}(y).
\]
Integrating over an arbitrary measurable event proves that the mechanism is $2\lambda\Delta$-DP.
\end{proof}

\begin{lemma}[Finite exponential-mechanism utility]\label{lem:finite-em-utility}
Let $\lambda>0$, let $\Omega$ be a nonempty finite set, let $s_D^*=\max_{y\in\Omega}s(D,y)$, and let $Y$ have probability proportional to $\exp(\lambda s(D,y))$.
Then, for every $t\geq0$,
\[
\Pr\left[s_D^*-s(D,Y)\geq\frac{\log\abs{\Omega}+t}{\lambda}\right]\leq e^{-t}.
\]
Equivalently, for every $\beta\in(0,1]$, with probability at least $1-\beta$,
\[
s(D,Y)\geq s_D^*-\frac{\log\abs{\Omega}+\log(1/\beta)}{\lambda}.
\]
\end{lemma}
\begin{proof}
For $r=(\log\abs{\Omega}+t)/\lambda$, the total unnormalized weight of the points with score at most $s_D^*-r$ is at most $\abs{\Omega}e^{\lambda(s_D^*-r)}$.
One maximizer contributes $e^{\lambda s_D^*}$ to the normalizer, giving probability at most $\abs{\Omega}e^{-\lambda r}=e^{-t}$.
\end{proof}

For an exponential mechanism with a concave score on a continuous domain, the dimension of the domain replaces the logarithm of its cardinality.
\Cref{lem:concave-em-tail} is a variant of the tail bound in the proof of Theorem~3.2 of \cite{bassily2014differentially}, with smaller constants.
In our normalization, their peeling argument over cones around a maximizer proves the threshold $(4/\lambda)((p+1)\log 3 + t)$ in place of $(2/\lambda)(p\log 2 + t)$.
In expectation, the bound goes back to \cite{kalai2006simulated} for linear functions and to \cite{deklerk2018comparison} for concave functions.
We include a short proof for completeness, contracting the domain halfway toward a maximizer.

\begin{lemma}[Exponential mechanism with a concave score]\label{lem:concave-em-tail}
  Let $Q \subseteq \R^p$ be a compact convex set of positive volume, and let $F \colon Q \to \R$ be a concave function that attains its maximum $F^*$. 
  Let $\lambda > 0$, and let $Y$ be drawn from the distribution on $Q$ with density proportional to $e^{\lambda F}$.
  Then, for every $t > 0$,
  \[
    \Pr\Bigl[F^* - F(Y) \geq \frac{2}{\lambda}\,(p\log 2 + t)\Bigr] \leq e^{-t} \,.
  \]
\end{lemma}
\begin{proof}
  Let $y^* \in Q$ be a point with $F(y^*) = F^*$, and fix $t > 0$.
  By Markov's inequality,
  \[
    \Pr\Bigl[F^* - F(Y) \geq \frac{2}{\lambda}\,(p\log 2 + t)\Bigr]
    = \Pr\Bigl[e^{\lambda(F^* - F(Y))/2} \geq 2^p e^{t}\Bigr]
    \leq \frac{\E\, e^{\lambda(F^* - F(Y))/2}}{2^p e^{t}} \,.
  \]
  Next, we bound $\E\, e^{\lambda(F^* - F(Y))/2}$.
  By definition,
  \[
    \E\, e^{\lambda(F^* - F(Y))/2}
    = \frac{\int_Q e^{\lambda(F^* - F(v))/2}\, e^{-\lambda(F^* - F(v))}\,dv}{\int_Q e^{-\lambda(F^* - F(u))}\,du}
    = \frac{\int_Q e^{-\lambda(F^* - F(v))/2}\,dv}{\int_Q e^{-\lambda(F^* - F(u))}\,du} \,.
  \]
  Since $Q$ is convex and contains $y^*$, it contains $(v + y^*) / 2$ for every $v \in Q$.
  Thus,
  \[
    \int_Q e^{-\lambda(F^* - F(u))}\,du
    \geq \int_{(Q + y^*)/2} e^{-\lambda(F^* - F(u))}\,du
     = 2^{-p}\int_Q e^{-\lambda(F^* - F((v + y^*)/2))}\,dv \,,
  \]
  where the equality follows by substituting $u = (v + y^*)/2$.
  As $F$ is concave, 
  \[
    F\Bigl(\frac{v + y^*}{2}\Bigr) \geq \frac{F(v) + F^*}{2}
    \implies
    F^* - F\Bigl(\frac{v + y^*}{2}\Bigr) \leq \frac{F^* - F(v)}{2} \,.
  \]
  Therefore,
  \[
    \int_Q e^{-\lambda(F^* - F(u))}\,du
    \ge 2^{-p}\int_Q e^{-\lambda(F^* - F(v))/2}\,dv \,,
  \]
  which implies
  \[
    \E\, e^{\lambda(F^* - F(Y))/2}
    = \frac{\int_Q e^{-\lambda(F^* - F(v))/2}\,dv}{\int_Q e^{-\lambda(F^* - F(u))}\,du}
    \le 2^{p} \,,
  \]
  and hence
  \[
    \Pr\Bigl[F^* - F(Y) \geq \frac{2}{\lambda}\,(p\log 2 + t)\Bigr]
    \leq \frac{\E\, e^{\lambda(F^* - F(Y))/2}}{2^p e^{t}} 
    \le e^{-t} \,. \qedhere
  \]
\end{proof}

\subsection{Sum-of-squares proofs and algorithms}\label{app:sos}
Let $X$ be a vector or matrix of $n$ indeterminates over $\R$, and let $p_1(X), \dots, p_m(X), q(X) \in \R[X]$ be polynomials with real coefficients; we denote by $\Pp$ the system $(p_1, \dots, p_m)$.
Let $S \coloneqq \{X \in \R^n : \Pp(X) \geqslant 0\}$ be the feasible set of $\Pp(X) \geqslant 0$.
To certify that $q(X) \geqslant 0$ for all $X \in S$, a \emph{degree-$\ell$ sum-of-squares (SoS) proof} of $q(X) \geqslant 0$ from the axioms $\Pp(X) \geqslant 0$ is a finite polynomial identity of the form
\[
    q(X) = \sum_i s_i(X)^2 \cdot \bar{p}_i(X),
\]
where each $s_i \in \R[X]$, each $\bar{p}_i(X)$ is a product of a subset of $\{p_1, \dots, p_m\}$ (with the empty product equal to $1$), and every term $s_i(X)^2 \cdot \bar{p}_i(X)$ has degree at most $\ell$.
We denote the existence of such a proof by
\[
    \left\{\Pp(X) \geqslant 0 \right\} \sststile{\ell}{X} \left\{q(X) \geqslant 0 \right\}.
\]

SoS proofs satisfy the following inference rules.
\begin{fact}[Inference rules~\cite{kothari2018robust, barak2016proofs}]\label{fact:inference}
Let $\cA, \cB, \cC$ be systems of polynomial constraints in the indeterminates $X$, and let $p, q \in \R[X]$. Then the following hold.
\begin{itemize}
    \item \emph{Addition:} If $\cA \sststile{\ell}{X} \{p(X) \geqslant 0\}$ and $\cB \sststile{\ell'}{X} \{q(X) \geqslant 0\}$, then $\cA \cup \cB \sststile{\max\{\ell, \ell'\}}{X} \{p(X) + q(X) \geqslant 0\}$.
    \item \emph{Multiplication:} If $\cA \sststile{\ell}{X} \{p(X) \geqslant 0\}$ and $\cB \sststile{\ell'}{X} \{q(X) \geqslant 0\}$, then $\cA \cup \cB \sststile{\ell + \ell'}{X} \{p(X) \cdot q(X) \geqslant 0\}$.
    \item \emph{Transitivity:} If $\cA \sststile{\ell}{X} \cB$ and $\cB \sststile{\ell'}{X} \cC$, then $\cA \sststile{\ell \cdot \ell'}{X} \cC$.
\end{itemize}
\end{fact}

The bridge between SoS proofs and efficient algorithms is the \emph{pseudoexpectation} operator.

\begin{definition}[Pseudoexpectation]
A degree-$\ell$ \emph{pseudoexpectation} satisfying $\Pp$ is a linear functional $\pE \colon \R[X]_{\leqslant \ell} \to \R$ over polynomials of degree at most $\ell$ such that:
\begin{enumerate}
    \item \emph{Normalization:} $\pE[1] = 1$.
    \item \emph{Satisfiability:} $\pE[s(X)^2 \cdot \bar{p}(X)] \geqslant 0$ for every polynomial $s$ and every product $\bar{p}$ of a subset of $\{p_1, \dots, p_m\}$ with $\deg(s^2 \cdot \bar{p}) \leqslant \ell$.
    \item \emph{Nonnegativity of squares:} $\pE[s(X)^2] \geqslant 0$ for every polynomial $s$ with $\deg(s^2) \leqslant \ell$.
\end{enumerate}
We denote by $\pE \models \Pp$ the statement that $\pE$ satisfies $\Pp$.
\end{definition}
In contrast to an actual expectation, a pseudoexpectation is required to be nonnegative only on squares and on squares multiplied by products of constraints.
Throughout the paper, we work directly with the linear functional $\pE$; informally, one often views $\pE$ as the expectation operator of a degree-$\ell$ \emph{pseudodistribution} that mimics a probability distribution on degree-$\ell$ polynomials.

\begin{fact}[Soundness of SoS proofs]\label{fact:pseudo}
    If $\cA \sststile{\ell}{X} \{ q(X) \geqslant 0\}$ and $\pE$ is a degree-$\ell$ pseudoexpectation satisfying $\cA$, then $\pE[q(X)] \geqslant 0$.
\end{fact}

We say that a system $\Pp$ is \emph{explicitly bounded} if it contains a constraint of the form $\norm{X}_2^2 \leqslant M$ for some $M > 0$. The following fact, which follows from \cite{shor1987quadratic, parrilo2000structured, nesterov2000squared, lasserre2001new} together with the ellipsoid method \cite{grotschel1981ellipsoid}, is the reason SoS proofs lead to efficient algorithms.

\begin{fact}[SoS algorithm, see e.g.~\cite{kothari2018robust}]\label{alg:sos}
There exists an $(m + n)^{O(\ell)}$-time algorithm that, given any explicitly bounded and satisfiable system $\Pp$ of $m$ polynomial constraints in $n$ variables with bit complexity $(m+n)^{O(1)}$, outputs a degree-$\ell$ pseudoexpectation that satisfies $\Pp$ approximately.
\end{fact}
Here approximate satisfaction means that each inequality in the definition of satisfiability holds up to an additive error of $2^{-n^{\ell}}$ times the Euclidean norms of the coefficient vectors of the polynomials involved (see~\cite{raghavendra2017bit, o2017sos} for bit-complexity aspects of SoS proofs).
In our estimation algorithms, we combine \cref{alg:sos} with a degree-$\ell$ SoS proof (\cref{fact:pseudo}) to relate program variables to the unknown parameter and extract an estimate from $\pE$.
We refer to \cite{barak2014sum, barak2016proofs, raghavendra2018high} for thorough expositions of SoS proofs, pseudoexpectations, and pseudodistributions.

\subsection{Properties of pseudoexpectations}\label{app:pEtool}
Many inequalities that hold for actual expectations continue to hold for pseudoexpectations whenever they admit low-degree SoS proofs. In this subsection, we present the ones we use: Cauchy--Schwarz, \Hoelder, and reweighting.

\begin{fact}[Pseudoexpectation Cauchy--Schwarz~\cite{barak2014rounding}]\label{fact:pE-CS}
Let $f$ and $g$ be polynomials of degree at most $r$. Then for every degree-$2r$ pseudoexpectation $\pE$,
\begin{align*}
    \pE[f g] \leqslant \sqrt{\pE[f^2]} \cdot \sqrt{\pE[g^2]}.
\end{align*}
In particular, $\pE[f]^2 \leqslant \pE[f^2]$, and if $\pE[f^2] = 0$ then $\pE[f g] = 0$ for every polynomial $g$ of degree at most $r$.
\end{fact}

\begin{fact}[Pseudoexpectation \Hoelder inequality~\cite{barak2014rounding}]\label{fact:pE-holder}
Let $c, k \in \N$, let $r = ck$ and $r' = (c+1)k$, and let $P$ be a sum-of-squares polynomial of degree $d$. Then for every pseudoexpectation $\pE$ of degree at least $10dck$,
\begin{align*}
    \pE\left[P^{r'}\right] \geqslant \left(\pE\left[P^{r}\right]\right)^{r'/r}.
\end{align*}
In particular, for every polynomial $h$ of degree at most $e$, every even $t \geqslant 2$, and every pseudoexpectation $\pE$ of degree at least $10et$,
\begin{align*}
    \pE\left[h^2\right] \leqslant \left(\pE\left[h^t\right]\right)^{2/t}.
\end{align*}
\end{fact}
The second statement follows from the first by taking $P = h^2$ and $k = 1$, and chaining the resulting inequalities $\pE[P^c]^{1/c} \leqslant \pE[P^{c+1}]^{1/(c+1)}$ for $c = 1, 2, \dots, t/2 - 1$.

\begin{fact}[Reweighting~\cite{barak2014rounding, bakshi2021list}]\label{fact:reweighting}
Let $\pE$ be a degree-$\ell$ pseudoexpectation satisfying a system of polynomial constraints $\cA$ in indeterminates $X$. Let $p$ be a sum-of-squares polynomial of degree $k \leqslant \ell$ such that $\pE[p] \neq 0$, and define the linear functional $\pE'$ on polynomials $f$ of degree at most $\ell - k$ by
\begin{align*}
    \pE'[f] = \frac{\pE[f \cdot p]}{\pE[p]}.
\end{align*}
Then $\pE'$ is a degree-$(\ell - k)$ pseudoexpectation satisfying $\cA$.
\end{fact}
Indeed, expressing $p = \sum_j q_j^2$, we have $\pE[p \cdot s^2 \cdot \bar{p}] = \sum_j \pE[(q_j s)^2 \cdot \bar{p}] \geqslant 0$ whenever $\deg(s^2 \cdot \bar{p}) \leqslant \ell - k$.

We will apply \cref{fact:reweighting} to polynomials of the form $p = \sum_{i \in T} w_i$ for a set $T$, where the indeterminates $w$ satisfy the Booleanity constraints $\{w_i^2 = w_i\}$. Such a $p$ is not a sum of squares. However, if $\pE$ satisfies these constraints, then $\pE[f \cdot p] = \pE\left[f \cdot \sum_{i \in T} w_i^2\right]$ for every polynomial $f$ of sufficiently low degree. Hence $\pE'$ coincides with the reweighting of $\pE$ by the sum-of-squares polynomial $\sum_{i \in T} w_i^2$, and the conclusion of \cref{fact:reweighting} holds up to a constant factor loss in the degree (cf.\ \cite{bakshi2021list}).

\subsection{Sum-of-squares toolkit}\label{app:sostool}
In this subsection, we present the polynomial SoS inequalities used across our algorithms. The first five are standard (see~\cite{barak2014sum, barak2016proofs}), and we include short proofs of the remaining three for completeness.

\begin{itemize}
  \item \textbf{Nonnegativity of squares:}
  \[
    \sststile{2}{a,b} 2ab \leqslant a^2 + b^2.
  \]
  \item \textbf{SoS Cauchy--Schwarz:} For vectors of variables $a = (a_1, \dots, a_n)$ and $b = (b_1, \dots, b_n)$,
  \[
    \sststile{4}{a,b} \iprod{a, b}^2 \leqslant \norm{a}_2^2 \cdot \norm{b}_2^2.
  \]
  \item \textbf{SoS \Hoelder inequality~\cite{hopkins2018mixture}:} Let $k$ be a power of~$2$. For vectors $w = (w_1, \dots, w_n)$ and $b = (b_1, \dots, b_n)$,
  \[
    \left\{ \forall i \in [n] : w_i^2 = w_i \right\}
    \sststile{O(k)}{w, b}
    \left(\sum_{i=1}^n w_i b_i \right)^k
    \leqslant \left(\sum_{i=1}^n w_i \right)^{k-1} \cdot \left(\sum_{i=1}^n b_i^k \right).
  \]
  \item \textbf{SoS AM--GM inequality~\cite{barak2015dictionary}:} For variables $w_1, \dots, w_t$,
  \[
    \left\{ w_1 \geqslant 0, \dots, w_t \geqslant 0 \right\}
    \sststile{t}{w_1, \dots, w_t}
    \prod_{i=1}^t w_i \leqslant \frac{1}{t}\sum_{i=1}^t w_i^t.
  \]
  \item \textbf{SoS triangle inequality~\cite{kothari2018robust}:} For every even $t \geqslant 2$,
  \[
    \sststile{t}{a, b} (a + b)^t \leqslant 2^{t-1} \left(a^t + b^t\right).
  \]
\end{itemize}

\begin{fact}[SoS cancellation]
  For every $C > 0$,
  \[
    \left\{ X^2 \leqslant C \cdot X \right\} \sststile{2}{X} \left\{ X \leqslant C \right\}.
  \]
\end{fact}
\begin{proof}
  Applying nonnegativity of squares followed by the axiom $X^2 \leqslant CX$, we obtain
  \[
    X = \frac{X}{\sqrt{C}} \cdot \sqrt{C}
    \leqslant \frac{1}{2}\left(\frac{X^2}{C} + C\right)
    \leqslant \frac{X}{2} + \frac{C}{2}.
  \]
  Rearranging and multiplying by~$2$ gives $X \leqslant C$.
\end{proof}

\begin{fact}[SoS square root, cf.~\cite{bakshi2021list}]
  For every $k \in \N$ and every $C > 0$,
  \[
    \left\{ X \geqslant 0,\ X^k \leqslant C \right\} \sststile{k}{X} \left\{ X \leqslant C^{1/k} \right\}.
  \]
  (In our applications, $X$ is a sum of squares, so $X \geqslant 0$ holds automatically.)
\end{fact}
\begin{proof}
  Setting $c := C^{1/k}$ and applying SoS AM--GM to the $k$ nonnegative quantities $X, c, \dots, c$, we have
  \[
    c^{k-1} \cdot X
    \leqslant \frac{1}{k}\left(X^k + (k - 1) c^k\right)
    \leqslant \frac{1}{k}\left(c^k + (k - 1) c^k\right)
    = c^k,
  \]
  where the second inequality uses the axiom $X^k \leqslant C = c^k$. Dividing by $c^{k-1} > 0$ yields $X \leqslant c$.
\end{proof}

\begin{fact}[SoS Jensen's inequality for Boolean weights]
  Let $S > 0$ and let $t \geqslant 2$ be even. For vectors of variables $w = (w_1, \dots, w_n)$ and $a = (a_1, \dots, a_n)$,
  \[
    \left\{ \forall i \in [n] : w_i^2 = w_i,\ \sum_{i=1}^n w_i \leqslant S \right\}
    \sststile{O(t)}{w, a}
    \left(\frac{1}{S}\sum_{i=1}^n w_i a_i\right)^t
    \leqslant \frac{1}{S}\sum_{i=1}^n w_i a_i^t.
  \]
\end{fact}
\begin{proof}
  Throughout the proof, we use the Booleanity constraints $w_i^2 = w_i$; in particular, every product $w_{i_1} \cdots w_{i_m}$ equals its own square and is therefore nonnegative in SoS, as is $\sum_{i=1}^n w_i$. Let $k := t/2$.

  First, applying SoS Cauchy--Schwarz to $(w_1, \dots, w_n)$ and $(w_1 a_1, \dots, w_n a_n)$ and using $\sum_{i=1}^n w_i \leqslant S$, we obtain
  \begin{align*}
    \left(\sum_{i=1}^n w_i a_i\right)^2
    = \left(\sum_{i=1}^n w_i \cdot w_i a_i\right)^2
    &\leqslant \left(\sum_{i=1}^n w_i^2\right) \cdot \left(\sum_{i=1}^n w_i^2 a_i^2\right) \\
    &= \left(\sum_{i=1}^n w_i\right) \cdot \left(\sum_{i=1}^n w_i a_i^2\right)
    \leqslant S \cdot \sum_{i=1}^n w_i a_i^2,
  \end{align*}
  where the last inequality uses that $\sum_{i=1}^n w_i a_i^2 = \sum_{i=1}^n (w_i a_i)^2$ is a sum of squares. Dividing by $S^2$ yields
  \[
    \left(\frac{1}{S}\sum_{i=1}^n w_i a_i\right)^2 \leqslant \frac{1}{S}\sum_{i=1}^n w_i a_i^2.
  \]
  Because both sides are sums of squares, the telescoping identity $B^k - A^k = (B - A)\sum_{j=0}^{k-1} A^j B^{k-1-j}$ lets us raise both sides to the $k$-th power:
  \[
    \left(\frac{1}{S}\sum_{i=1}^n w_i a_i\right)^t
    \leqslant \left(\frac{1}{S}\sum_{i=1}^n w_i a_i^2\right)^k
    = \frac{1}{S^k} \sum_{i_1, \dots, i_k \in [n]} w_{i_1} \cdots w_{i_k} \cdot a_{i_1}^2 \cdots a_{i_k}^2.
  \]
  Next, SoS AM--GM applied to the $k$ nonnegative quantities $a_{i_1}^2, \dots, a_{i_k}^2$ gives
  \[
    a_{i_1}^2 \cdots a_{i_k}^2
    \leqslant \frac{1}{k} \sum_{j=1}^k a_{i_j}^{2k}
    = \frac{1}{k} \sum_{j=1}^k a_{i_j}^t.
  \]
  Multiplying by the nonnegative product $w_{i_1} \cdots w_{i_k}$ and summing over all indices yields
  \begin{align*}
    \left(\frac{1}{S}\sum_{i=1}^n w_i a_i^2\right)^k
    &\leqslant \frac{1}{S^k} \cdot \frac{1}{k} \sum_{j=1}^k \sum_{i_1, \dots, i_k \in [n]} w_{i_1} \cdots w_{i_k} \cdot a_{i_j}^t \\
    &= \frac{1}{S^k} \left(\sum_{i=1}^n w_i\right)^{k-1} \cdot \left(\sum_{i=1}^n w_i a_i^t\right) \\
    &\leqslant \frac{1}{S^k} \cdot S^{k-1} \cdot \sum_{i=1}^n w_i a_i^t
    = \frac{1}{S}\sum_{i=1}^n w_i a_i^t,
  \end{align*}
  where the equality holds because for every fixed $j$ the inner sum factors as $\bigl(\sum_{i=1}^n w_i\bigr)^{k-1} \sum_{i=1}^n w_i a_i^t$, and the last inequality uses $0 \leqslant \sum_{i=1}^n w_i \leqslant S$ together with $\sum_{i=1}^n w_i a_i^t = \sum_{i=1}^n (w_i a_i^k)^2$ being a sum of squares. Every step has degree $O(t)$, completing the proof.
\end{proof}

\subsection{Sketching}\label{sec:rip-prelims}
In this subsection, we present the sketching tools used in our algorithms and overview: the restricted isometry property (RIP) and stable-recovery facts for random linear maps $\scrA$ on approximately low-rank symmetric matrices and approximately sparse vectors, followed by an expander-based disagreement bound for correlation matrices.

\subsubsection{Low-rank matrices via RIP}\label{sec:rip-matrices}
We denote by $\bbS^d$ the space of symmetric $d \times d$ matrices, and for $M \in \bbS^d$ and $s \in \N$ we denote by $M_s$ a best rank-$s$ approximation of $M$, obtained by keeping its $s$ eigenvalues of largest absolute value.

\begin{definition}[Restricted isometry property]\label{def:rip}
Let $r \in \N$ and $\delta \in (0,1)$. A linear map $\scrA \colon \bbS^d \to \R^p$ satisfies the restricted isometry property (RIP) at rank $r$ with constant $\delta$ if for every $M \in \bbS^d$ of rank at most $r$,
\[
(1 - \delta)\norm{M}_F^2 \leq \norm{\scrA(M)}_2^2 \leq (1 + \delta)\norm{M}_F^2.
\]
\end{definition}

Maps with independent random signs satisfy RIP with a number of measurements linear in the dimension and the rank.

\begin{fact}[Random-sign maps satisfy RIP {\cite[Theorem 2.3]{candes2011tight}}, see also \cite{recht2010guaranteed}]\label{fact:rademacherrip}
There are absolute constants $C_{\mathrm{RIP}}, c_{\mathrm{RIP}} > 0$ such that the following holds. Let $G_1, \dots, G_p \in \R^{d \times d}$ have independent entries, each equal to $1/\sqrt{p}$ or $-1/\sqrt{p}$ with probability $1/2$, and let $\scrA(M) = \left(\iprod{G_1, M}, \dots, \iprod{G_p, M}\right)$ for $M \in \bbS^d$. If $p \geq C_{\mathrm{RIP}} \cdot d r$, then $\scrA$ satisfies RIP at rank $r$ with constant $1/10$ with probability at least $1 - 2\exp(-c_{\mathrm{RIP}}\, p)$.
\end{fact}
Unlike Gaussian maps, random-sign maps also satisfy a deterministic norm bound: since each entry of $G_i$ has magnitude $1/\sqrt{p}$, we have $\norm{G_i}_F^2 = d^2/p$, and Cauchy--Schwarz gives, for every realization of the signs and every $M \in \bbS^d$,
\begin{align*}
\norm{\scrA(M)}_2^2 = \sum_{i=1}^p \iprod{G_i, M}^2 \leq \sum_{i=1}^p \norm{G_i}_F^2 \norm{M}_F^2 = d^2\norm{M}_F^2,
\end{align*}
and hence
\begin{align}\label{eqn:detbound}
\norm{\scrA(M)}_2 \leq d\norm{M}_F \leq d\norm{M}_* \qquad \text{for every } M \in \bbS^d.
\end{align}

Under RIP, the factor $d$ in \eqref{eqn:detbound} improves to a constant.

\begin{lemma}[Sketches under a nuclear norm bound]\label{lem:ripnuclear}
Let $\scrA \colon \bbS^d \to \R^p$ satisfy RIP at rank $1$ with constant $1/10$. Then $\norm{\scrA(M)}_2 \leq \sqrt{11/10}\,\norm{M}_*$ for every $M \in \bbS^d$.
\end{lemma}
\begin{proof}
We decompose $M = \sum_i \lambda_i u_i u_i^\top$ with orthonormal eigenvectors $u_i$. Since each $u_i u_i^\top$ has rank one and Frobenius norm one, rank-$1$ RIP and the triangle inequality give
\[
\norm{\scrA(M)}_2 \leq \sum_i |\lambda_i| \norm{\scrA(u_i u_i^\top)}_2 \leq \sqrt{\frac{11}{10}}\, \sum_i |\lambda_i| = \sqrt{\frac{11}{10}}\, \norm{M}_*. \qedhere
\]
\end{proof}

We recover approximately low-rank matrices stably from noisy sketches via nuclear-norm minimization, following the cone-and-block argument of~\cite{recht2010guaranteed, candes2011tight}.

\begin{lemma}[Stable recovery by nuclear norm minimization]\label{lem:stablerecovery}
Let $s \in \N$, and let $\scrA \colon \bbS^d \to \R^p$ satisfy RIP at rank $4s$ with constant $1/10$. Let $M \in \bbS^d$ and $\theta \in \R^p$ satisfy $\norm{\scrA(M) - \theta}_2 \leq \eta$. Let $\delta \geq 0$, and let $\widehat{M} \in \bbS^d$ satisfy $\norm{\scrA(\widehat{M}) - \theta}_2 \leq \eta + \delta$ and $\norm{\widehat{M}}_* \leq \norm{M}_* + \delta$. Then
\[
\norm{\widehat{M} - M}_F \leq 6\eta + 4\delta + \frac{2\norm{M - M_s}_*}{\sqrt{s}}.
\]
In particular, this holds with $\delta = 0$ for every minimizer $\widehat{M}$ of $\norm{X}_*$ over $X \in \bbS^d$ subject to $\norm{\scrA(X) - \theta}_2 \leq \eta$.
\end{lemma}

\begin{proof}[Proof of \cref{lem:stablerecovery}]
We set $\delta_0 := 1/10$, $D := \widehat{M} - M$, $\sigma := \norm{M - M_s}_*$, and $\sigma' := \sigma + \delta/2$.
Let $P$ be the orthogonal projector onto the span of the eigenvectors of $M$ kept in $M_s$, so that $M_s = PMP$ and $M - M_s = (I - P)M(I - P)$.
We split the error as $D = D_0 + D_\perp$, where
\[
D_\perp := (I - P)D(I - P)
\qquad\text{and}\qquad
D_0 := PD + (I - P)DP.
\]
Since $\rank(P) \leq s$, we have $\rank(D_0) \leq 2s$ and $\iprod{D_0, D_\perp} = 0$.

\paragraph{Step 1: Cone condition.}
By hypothesis and the triangle inequality, $\norm{\widehat{M}}_* \leq \norm{M}_* + \delta \leq \norm{M_s}_* + \sigma + \delta$.
Because $M_s$ and $D_\perp$ act on orthogonal subspaces, their nuclear norms add: $\norm{M_s + D_\perp}_* = \norm{M_s}_* + \norm{D_\perp}_*$.
Applying the reverse triangle inequality to $\widehat{M} = (M_s + D_\perp) + (M - M_s) + D_0$ gives
\[
\norm{M_s}_* + \sigma + \delta
\geq \norm{\widehat{M}}_*
\geq \norm{M_s}_* + \norm{D_\perp}_* - \sigma - \norm{D_0}_*,
\]
and rearranging yields the cone bound
\[
\norm{D_\perp}_* \leq \norm{D_0}_* + 2\sigma'.
\]

\paragraph{Step 2: Block decomposition of the tail.}
We decompose $D_\perp = \sum_i \gamma_i u_i u_i^\top$ with orthonormal eigenvectors $u_i$ ordered so that $|\gamma_1| \geq |\gamma_2| \geq \cdots$, and for each $j \geq 1$ we let $D_j$ be the sum of the terms with $2(j - 1)s < i \leq 2js$.
Then $D_0, D_1, D_2, \dots \in \bbS^d$ are pairwise orthogonal in the Frobenius inner product, and each block satisfies $\rank(D_j) \leq 2s$.

For every $j \geq 2$, each eigenvalue of $D_j$ has magnitude at most the average eigenvalue magnitude $\norm{D_{j-1}}_* / (2s)$ of $D_{j-1}$.
Since $D_j$ has at most $2s$ nonzero eigenvalues,
\[
\norm{D_j}_F
\leq \sqrt{2s} \cdot \frac{\norm{D_{j-1}}_*}{2s}
= \frac{\norm{D_{j-1}}_*}{\sqrt{2s}}.
\]
Let $a := \norm{D_0 + D_1}_F = \sqrt{\norm{D_0}_F^2 + \norm{D_1}_F^2} \geq \norm{D_0}_F$.
Summing the block bound over $j \geq 2$ and applying Step~1 together with $\norm{D_0}_* \leq \sqrt{2s}\,\norm{D_0}_F$, we obtain
\[
\sum_{j \geq 2} \norm{D_j}_F
\leq \frac{\norm{D_\perp}_*}{\sqrt{2s}}
\leq \frac{\norm{D_0}_* + 2\sigma'}{\sqrt{2s}}
\leq \norm{D_0}_F + \frac{\sqrt{2}\,\sigma'}{\sqrt{s}}
\leq a + \frac{\sqrt{2}\,\sigma'}{\sqrt{s}}.
\]

\paragraph{Step 3: Restricted orthogonality via polarization.}
We next note that any two orthogonal matrices $X, Y \in \bbS^d$ with $\rank(X) + \rank(Y) \leq 4s$ satisfy
\[
\abs{\iprod{\scrA(X), \scrA(Y)}} \leq \delta_0 \norm{X}_F \norm{Y}_F.
\]
Indeed, the bound is trivial if $X = 0$ or $Y = 0$, and otherwise by scaling we may assume $\norm{X}_F = \norm{Y}_F = 1$.
Then $X \pm Y$ each have rank at most $4s$ and $\norm{X \pm Y}_F^2 = 2$, so applying rank-$4s$ RIP to $X \pm Y$ yields
\[
\abs{\iprod{\scrA(X), \scrA(Y)}}
= \frac{1}{4}\abs{\norm{\scrA(X + Y)}_2^2 - \norm{\scrA(X - Y)}_2^2}
\leq \frac{1}{4}\bigl(2(1 + \delta_0) - 2(1 - \delta_0)\bigr)
= \delta_0.
\]

\paragraph{Step 4: Bounding the leading blocks via RIP}
Since $\rank(D_0 + D_1) \leq 4s$ and $\scrA(D_0 + D_1) = \scrA(D) - \sum_{j \geq 2} \scrA(D_j)$, rank-$4s$ RIP gives
\[
(1 - \delta_0)\, a^2
\leq \norm{\scrA(D_0 + D_1)}_2^2
= \iprod{\scrA(D_0 + D_1), \scrA(D)}
  - \sum_{j \geq 2}\bigl(\iprod{\scrA(D_0), \scrA(D_j)} + \iprod{\scrA(D_1), \scrA(D_j)}\bigr).
\]
We bound the two parts on the right-hand side separately:
\begin{itemize}
\item By Cauchy--Schwarz and RIP on $D_0 + D_1$,
\[
\iprod{\scrA(D_0 + D_1), \scrA(D)}
\leq \norm{\scrA(D_0 + D_1)}_2 \norm{\scrA(D)}_2
\leq \sqrt{1 + \delta_0}\, a\, \norm{\scrA(D)}_2.
\]
\item Since $\rank(D_0) + \rank(D_j) \leq 4s$ and $\rank(D_1) + \rank(D_j) \leq 4s$, Step~3, the inequality $\norm{D_0}_F + \norm{D_1}_F \leq \sqrt{2}\,a$, and Step~2 yield
\begin{align*}
\sum_{j \geq 2}\bigl(\abs{\iprod{\scrA(D_0), \scrA(D_j)}} + \abs{\iprod{\scrA(D_1), \scrA(D_j)}}\bigr)
&\leq \delta_0\bigl(\norm{D_0}_F + \norm{D_1}_F\bigr)\sum_{j \geq 2} \norm{D_j}_F \\
&\leq \sqrt{2}\,\delta_0\, a\left(a + \frac{\sqrt{2}\,\sigma'}{\sqrt{s}}\right).
\end{align*}
\end{itemize}
Combining these two bounds and dividing by $a$ (if $a = 0$, the next inequality holds trivially), we get
\[
\bigl(1 - (1 + \sqrt{2})\delta_0\bigr)\, a
\leq \sqrt{1 + \delta_0}\,\norm{\scrA(D)}_2 + \frac{2\delta_0 \sigma'}{\sqrt{s}}.
\]

\paragraph{Step 5: Concluding the bound.}
By the triangle inequality,
\[
\norm{\scrA(D)}_2
\leq \norm{\scrA(\widehat{M}) - \theta}_2 + \norm{\scrA(M) - \theta}_2
\leq 2\eta + \delta.
\]
For $\delta_0 = 1/10$, we have $1 - (1 + \sqrt{2})\delta_0 \geq 3/4$ and $\sqrt{1 + \delta_0} \leq 21/20$, so Step~4 implies
\[
a
\leq \frac{4}{3}\left(\frac{21}{20}(2\eta + \delta) + \frac{\sigma'}{5\sqrt{s}}\right)
= \frac{14}{5}\eta + \frac{7}{5}\delta + \frac{4}{15}\cdot\frac{\sigma'}{\sqrt{s}}.
\]
Finally, combining the leading blocks with the tail bound from Step~2 gives
\begin{align*}
\norm{D}_F
&\leq \norm{D_0 + D_1}_F + \sum_{j \geq 2}\norm{D_j}_F \\
&\leq 2a + \frac{\sqrt{2}\,\sigma'}{\sqrt{s}} \\
&\leq \frac{28}{5}\eta + \frac{14}{5}\delta + \left(\frac{8}{15} + \sqrt{2}\right)\frac{\sigma'}{\sqrt{s}} \\
&\leq 6\eta + 4\delta + \frac{2\sigma}{\sqrt{s}},
\end{align*}
where the last inequality uses $\sigma' = \sigma + \delta/2$, $\frac{8}{15} + \sqrt{2} \leq 2$, and $s \geq 1$.
\end{proof}

\subsubsection{Sparse vectors via RIP}\label{sec:rip-vectors}

For $x \in \R^d$, we denote by $\norm{x}_0$ the number of nonzero entries of $x$ (calling $x$ \emph{$s$-sparse} if $\norm{x}_0 \leq s$), by $x_S \in \R^d$ the vector agreeing with $x$ on a coordinate subset $S \subseteq [d]$ and vanishing on $S^c \coloneqq [d] \setminus S$, and by $\norm{x}_{2,k}$ ($k \in [d]$) the Euclidean norm of the $k$ entries of $x$ of largest absolute value.

\begin{definition}[Restricted isometry property for vectors]\label{def:sparse-rip}
Let $s \in \N$ and $\delta \in (0,1)$.
A linear map $\scrA \colon \R^d \to \R^m$ satisfies the restricted isometry property (RIP) at sparsity $s$ with constant $\delta$ if for every $s$-sparse $x \in \R^d$,
\[
(1 - \delta)\norm{x}_2^2 \leq \norm{\scrA(x)}_2^2 \leq (1 + \delta)\norm{x}_2^2.
\]
\end{definition}

\begin{fact}[Random-sign maps satisfy RIP {\cite[Theorem~5.2]{baraniuk2008simple}}]\label{fact:sparse-rip}
There is an absolute constant $C_A \geq 2$ such that the following holds.
Let $1 \leq s \leq d$ with $d \geq 2$, and let $\beta \in (0,1)$.
Let $g_1, \dots, g_m \in \R^d$ have independent entries, each equal to $1/\sqrt{m}$ or $-1/\sqrt{m}$ with probability $1/2$, and let $\scrA(x) \coloneqq (\iprod{g_1, x}, \dots, \iprod{g_m, x})$ for $x \in \R^d$.
If $m \geq C_A(s\log d + \log(1/\beta))$, then $\scrA$ satisfies RIP at sparsity $s$ with constant $1/10$ with probability at least $1 - \beta$.
\end{fact}

Similarly, we recover sparse vectors stably from noisy sketches via $\ell_1$-minimization (basis pursuit).

\begin{fact}[Stable recovery by basis pursuit~\cite{candes2008restricted}]\label{fact:sparse-bp}
There is an absolute constant $C_{\mathrm{BP}} > 0$ such that the following holds.
Let $\scrA \colon \R^d \to \R^m$ satisfy RIP at sparsity $2k$ with constant $1/10$, let $\mu \in \R^d$ be $k$-sparse, and let $\theta \in \R^m$ and $E \geq 0$ satisfy $\norm{\scrA(\mu) - \theta}_2 \leq E$.
\begin{enumerate}
\item Every minimizer $\widehat{\mu}$ of the basis-pursuit program
\[
\min_{z \in \R^d}\; \norm{z}_1
\qquad\text{subject to}\qquad
\norm{\scrA(z) - \theta}_2 \leq E
\]
satisfies
\[
\norm{\widehat{\mu} - \mu}_2 \leq C_{\mathrm{BP}}\, E.
\]
\item More generally, for every $\xi \geq 0$, any vector $z \in \R^d$ satisfying
\[
\norm{\scrA(z) - \theta}_2 \leq E + \xi
\qquad\text{and}\qquad
\norm{z}_1 \leq \norm{\mu}_1 + \xi
\]
satisfies
\[
\norm{z - \mu}_2 \leq C_{\mathrm{BP}}(E + 2\xi).
\]
\end{enumerate}
\end{fact}
The second assertion follows directly from the proof of the first in~\cite{candes2008restricted}, which uses only feasibility and the $\ell_1$-norm bound relative to $\mu$.

\subsubsection{Correlation matrices via expanders}\label{sec:expander-sketching}
When sketching correlation matrices along the edges of a regular expander graph (\cref{sec:sketchdecodeoverview}), the spectral gap relates the average disagreement on the measured edges to the global disagreement.

\begin{lemma}[Edge and global disagreement on a regular graph]\label{lem:edge-global-disagreement}
  Let $H=([n],E)$ be a $d$-regular graph, and let $\kappa$ be the second-smallest eigenvalue of its normalized Laplacian $L_H = \id - \tfrac{1}{d} A_H$, where $A_H$ is its adjacency matrix.
  Fix $x\in\{-1,1\}^n$ and a symmetric matrix $X\succeq 0$ with $X_{ii}=1$ for every $i$.
  Define the global and edge disagreements by
  \[ 
    h(X) \coloneqq 1-\frac{x^\top X x}{n^2}, \qquad 
    e_H(X) \coloneqq \frac{1}{|E|}\sum_{\{i,j\}\in E}(1-x_i x_j X_{ij}).
  \]
  Then $\kappa h(X)\leq e_H(X)\leq 2h(X)$.
\end{lemma}
\begin{proof}
  Since $X$ is positive semidefinite with unit diagonal, write $X_{ij}=\langle u_i,u_j\rangle$ for unit vectors $u_1,\ldots,u_n$.
  Set $v_i=x_i u_i$ and let $\bar v=n^{-1}\sum_i v_i$.
  Since $x^\top X x=\|\sum_i v_i\|_2^2$, the global disagreement equals the variance $h(X)=1-\|\bar v\|_2^2=n^{-1}\sum_i\|v_i-\bar v\|_2^2$.
  On each edge, $1-x_i x_j X_{ij}=\tfrac12\|v_i-v_j\|_2^2$, so $2|E|=nd$ gives $e_H(X)=(nd)^{-1}\sum_{\{i,j\}\in E}\|v_i-v_j\|_2^2$.
  For every mean-zero $a\in\R^n$, the eigenvalue bounds for $L_H$ give \[ \kappa\|a\|_2^2 \leq a^\top L_H a = \frac{1}{d}\sum_{\{i,j\}\in E}(a_i-a_j)^2 \leq 2\|a\|_2^2. \]
  For each coordinate $k$, apply this inequality to the mean-zero vector $a=((v_i-\bar v)_k)_{i=1}^n$.
  Summing over $k$ and dividing by $n$ gives $\kappa h(X)\leq e_H(X)\leq 2h(X)$.
\end{proof}

\subsection{Rounding vectors to labelings}\label{sec:vector-rounding}

In both SBM regimes, we need to round a real vector correlated with the planted labels into a labeling.
When the correlation is close to one, taking coordinate signs gives an accurate labeling.
For weaker correlations, this rule can fail because it treats small and large coordinates uniformly.
For example, let $n$ be even, fix $z\in\{\pm1\}^n$, and set $x_i=z_i/\sqrt n$ on half the coordinates and $x_i=-z_i/(2\sqrt n)$ on the rest.
Then $\norm{x}_2\leq1$ and $\iprod{x,z/\sqrt n}=1/4$, yet $\err(\operatorname{sign}(x),z)=1/2$.\footnote{
  Recall that for $\widehat z, z \in \{\pm1\}^n$, the misclassification error $\err(\widehat z, z) = \tfrac{1}{2}(1 - \abs{\iprod{\widehat z, z}}/n)$ is the fraction of disagreeing coordinates after the better global sign flip.
}
Clipped randomized rounding gives more weight to large coordinates by following their signs with higher probability.

\begin{lemma}[Rounding a correlated vector]\label{lem:vector-rounding}
Let $z\in\{\pm1\}^n$, $a\in[0,1]$, and $x\in\R^n$ satisfy $\norm{x}_2\leq1$ and $\abs{\iprod{x,z/\sqrt n}}\geq a$.
The following two rules produce a labeling $\widehat z\in\{\pm1\}^n$.
\begin{enumerate}
  \item \emph{Deterministic rounding.} Setting $\widehat z_i=\operatorname{sign}(x_i)$, with $\operatorname{sign}(0)=1$, gives $\err(\widehat z,z)\leq1-a^2$.
  \item \emph{Clipped randomized rounding.} Draw the signs $\widehat z_i$ independently with
  \[
    \Pr[\widehat z_i=1]=\frac{1+\clip(2a\sqrt n\,x_i)}{2},
  \]
  where $\clip(s)=\max\{-1,\min\{1,s\}\}$.
  Then $\E\err(\widehat z,z)\leq(1-a^2)/2$ and, for every $t>0$, \[ \Pr\left[\err(\widehat z,z)>\frac{1-a^2}{2}+t\right]\leq e^{-2nt^2}. \]
\end{enumerate}
\end{lemma}
\begin{proof}
For the analysis, choose the global sign of $z$ so that $\iprod{x,z}\geq a\sqrt n$.
We analyze both rules using the mean squared distance between $a\sqrt n\,x$ and $z$.
By the correlation and norm assumptions, 
\[ 
  \frac1n \norm{a\sqrt n\,x-z}_2^2
  = 1-\frac{2a}{\sqrt n}\iprod{x,z}+a^2\norm{x}_2^2
  \leq 1-2a^2+a^2=1-a^2 \,.
\]
For deterministic rounding, a mistake at coordinate $i$ implies $x_i z_i\leq0$, so $(a\sqrt n\,x_i-z_i)^2\geq1$.
Summing over the mistakes and dividing by $n$ gives the first bound.

For randomized rounding, the probability of a mistake at each coordinate is at most half its squared error.
Indeed, $\clip(2s)\geq\min\{2s,1\}\geq2s-s^2$ for every $s\in\R$ (since $s^2\geq0$ and $(1-s)^2\geq0$).
Since clipping is odd, taking $s=a\sqrt n\,x_i z_i$ gives \[ \Pr[\widehat z_i\neq z_i]=\frac{1-\clip(2a\sqrt n\,x_i z_i)}2\leq\frac{(1-a\sqrt n\,x_i z_i)^2}{2}=\frac{(a\sqrt n\,x_i-z_i)^2}{2}. \]
Thus the expected fraction of mistakes relative to this fixed orientation of $z$ is at most $(1-a^2)/2$.
Hoeffding's inequality for the independent mistake indicators bounds the probability that this fraction exceeds $(1-a^2)/2+t$ by $e^{-2nt^2}$.
Both bounds carry over to $\err(\widehat z,z)$, which minimizes the fraction of mistakes over the two orientations of $z$.
\end{proof}

In \cref{sec:sbm-high-accuracy}, we use deterministic rounding, which requires only $x$ and guarantees error below $1/2$ when $a>1/\sqrt2$.
In \cref{sec:sbm-ks}, we use clipped randomized rounding, which also requires the lower bound $a$ and guarantees expected error below $1/2$ for every $a>0$.

\section{Private Partial Recovery in the Stochastic Block Model}
\label{sec:sbm-high-accuracy}

We now present our main results for private partial recovery and strong recovery in the stochastic block model.
Recall that, for a planted labeling $x^*\in\{\pm 1\}^n$, a graph $G\sim\operatorname{SBM}(d,\gamma,x^*)$ with adjacency matrix $A$ has independent edges with
\begin{equation}\label{eq:sbm}
  \Pr[A_{ij}=1]=\frac dn(1+\gamma x_i^*x_j^*),\qquad i<j.
\end{equation}
For labelings $z,z'\in\{\pm 1\}^n$, the recovery error is the fraction of misclassified vertices after choosing the better global sign, defined as
\[
  \operatorname{err}(z,z')=\frac12\left(1-\frac{\abs{\iprod{z,z'}}}{n}\right).
\]

\begin{theorem}[Private partial recovery]\label{thm:sbm-partial}
  There exist an absolute constant $C>0$ and an algorithm that, given a target error $\alpha\in(0,1/2)$ and a privacy budget $\varepsilon>0$, is $\varepsilon$-DP on all graphs and, on input an $n$-vertex graph $G$, outputs a labeling $\widehat x\in\{\pm 1\}^n$ with the following properties.
  For all $d>0$ and $\gamma\in(0,1]$ satisfying
  \begin{equation}\label{sha:eq:partial-conditions}
    \gamma^2 d \ge \frac{C}{\alpha^4}
    \qquad\text{and}\qquad
    \varepsilon\gamma d\ge\frac{C}{\alpha^2} \,,
  \end{equation}
  and every $x^*\in\{\pm 1\}^n$, if $G\sim\operatorname{SBM}(d,\gamma,x^*)$, then
  \begin{equation}\label{sha:eq:partial-guarantee}
    \Pr\bigl[\operatorname{err}(\widehat x,x^*)\le\alpha\bigr]
    \ge 1 - 10 e^{-n} \,.
  \end{equation}
  On every $n$-vertex graph, the algorithm runs in time $\poly\bigl(n,1/\alpha,\log(1/\varepsilon)\bigr)$.
\end{theorem}

Our algorithm does not require the degree parameter $d$, the bias parameter $\gamma$, or the community sizes as input.
For any given target error $\alpha$ and privacy budget $\varepsilon$, a sufficiently large constant signal $\gamma^2 d$ suffices.

Strong recovery asks for $o(n)$ misclassified vertices with probability $1-o(1)$.
Applying \cref{thm:sbm-partial} with public target errors $\alpha_n\to0$ gives the following corollary.

\begin{corollary}[Private strong recovery]\label{cor:sbm-strong-recovery}
  Let $\varepsilon>0$ be the privacy budget, and let $(d_n,\gamma_n)$ be a sequence of SBM parameters with $d_n>0$, $\gamma_n\in(0,1]$, and $\gamma_n^2 d_n\to\infty$.
  There is a deterministic sequence of public target errors $\alpha_n\in(0,1/2)$, depending only on $\gamma_n^2 d_n$ and $\varepsilon$, with $\alpha_n\to0$ such that the $\varepsilon$-DP algorithm of \cref{thm:sbm-partial}, run with target error $\alpha_n$, outputs $\widehat x\in\{\pm 1\}^n$ satisfying the following guarantee.
  For sufficiently large $n$ and every $x^*\in\{\pm 1\}^n$, on input $G\sim\operatorname{SBM}(d_n,\gamma_n,x^*)$,
  \[
    \Pr\bigl[\operatorname{err}(\widehat x,x^*)\le\alpha_n\bigr]
    \ge 1 - 10 e^{-n} \,.
  \]
  On every $n$-vertex graph, the algorithm runs in time $\poly\bigl(n,\log(1/\varepsilon)\bigr)$.
\end{corollary}

\begin{proof}
Let $C$ be the constant in \cref{thm:sbm-partial}.
We set
\[
  a_n=\max\left\{
    \left(\frac{C}{\gamma_n^2 d_n}\right)^{1/4},
    \left(\frac{C}{\varepsilon\gamma_n^2 d_n}\right)^{1/2}
  \right\},
  \qquad \alpha_n=\min\{1/4,a_n\}.
\]
Since $\gamma_n^2 d_n\to\infty$ and $\varepsilon>0$, both terms tend to zero. For all sufficiently large $n$, $\alpha_n=a_n$ and
\[
  \gamma_n^2 d_n\ge\frac{C}{\alpha_n^4} \,,
  \qquad
  \varepsilon\gamma_n d_n\ge\varepsilon\gamma_n^2 d_n\ge\frac{C}{\alpha_n^2} \,.
\]
Therefore, \cref{thm:sbm-partial} gives the probability bound.
For every $n$, $\gamma_n^2 d_n\le n$ gives $1/\alpha_n\le\max\{4,(n/C)^{1/4}\}$. Substituting this bound on $1/\alpha_n$ into the running time of \cref{thm:sbm-partial} gives the claimed bound.
\end{proof}

For balanced communities in the sparse regime $d_n=o(n)$, the condition $\gamma_n^2 d_n\to\infty$ is also necessary for strong recovery \cite[Theorem~49]{abbe2018community}.
Therefore, for every fixed privacy budget $\varepsilon>0$, \cref{cor:sbm-strong-recovery} gives polynomial-time $\varepsilon$-DP strong recovery whenever strong recovery is information-theoretically possible in this regime.
Without a balance assumption, the condition $\gamma_n^2 d_n\to\infty$ is sufficient but not necessary.
For example, if one community has $o(n)$ vertices, assigning the same label to every vertex already makes only $o(n)$ mistakes, up to a global sign.

\paragraph{Handling an unknown degree.} When $d$ is known, the sketch-and-decode algorithm of \cref{sec:overview} achieves error at most $\alpha$ for arbitrary community sizes under $\gamma^2 d \gtrsim 1/\alpha^2$ and $\varepsilon\gamma d \gtrsim 1/\alpha$, without requiring knowledge of $\gamma$.
Recall that, for the adjacency matrix $A$ of $G$, with high probability the noise $W_{ij}=A_{ij}-\E A_{ij}$ contributes $O(n\sqrt d)$ to the SDP score uniformly over feasible matrices, and the exponential mechanism over sketches incurs a score loss of $O(n/\varepsilon)$.
Centering $A$ at $d/n$ yields expected off-diagonal entries $\frac{\gamma d}{n}x_i^*x_j^*$ regardless of community sizes, so the maximum expected SDP score is $\Theta(\gamma dn)$.
Certifying error at most $\alpha$ therefore only requires $n\sqrt d+n/\varepsilon$ to be at most a small constant multiple of $\alpha\gamma dn$.
When $d$ is unknown, the natural replacement is to center the adjacency matrix at the observed edge density $|E(G)|/\binom{n}{2}$ instead of $d/n$.
However, when the communities are imbalanced, most vertex pairs lie in the majority community, so the observed edge density shifts toward the within-community edge probability $\frac{d}{n}(1+\gamma)$ and cancels a large fraction of the planted signal.
As a result, while the planted matrix $x^*(x^*)^\top$ remains a maximizer of the expected SDP score, the uniform bound relating the score loss to the planted correlation weakens as the fraction $q$ of vertices in the smaller community decreases.
More precisely, our analysis certifies an error of at most $\alpha$ provided
\begin{equation}\label{sha:eq:overview-error-budget}
  \underbrace{n\sqrt d}_{\text{noise}}
  +\underbrace{n/\varepsilon}_{\text{sampling loss}}
  \le c\,\underbrace{\alpha\gamma dnq}_{\text{allowable score error}},
\end{equation}
for a sufficiently small absolute constant $c>0$.
As $q$ decreases, the allowable score error shrinks, while our bounds on the noise and the sampling loss do not.
The same approximation to the SDP optimal value may then no longer certify the desired recovery error.

We cannot check \eqref{sha:eq:overview-error-budget} directly, because $d$, $\gamma$, and $q$ are unknown.
Instead, we use the SDP optimal value as a proxy for the factor $\gamma dnq$ on the right-hand side of \eqref{sha:eq:overview-error-budget}.
We show that the maximum expected SDP score is of order $\gamma dnq$, and that the empirical SDP optimal value differs from this quantity by at most the noise contribution.
We use a private edge count to obtain a constant-factor estimate $\widetilde d$ of $d$, and we privately estimate the empirical SDP optimal value to within $O(n/\varepsilon)$.
We then test whether the estimated optimal value exceeds a sufficiently large multiple of $(n\sqrt{\,\widetilde d}+n/\varepsilon)/\alpha$, and run the sketch-and-decode algorithm with empirical centering only if the test accepts.
Since this threshold absorbs the $O(n/\varepsilon)$ estimation error, acceptance certifies \eqref{sha:eq:overview-error-budget} and hence the desired recovery error.
Conversely, under the signal assumptions of \cref{thm:sbm-partial}, we show that the test accepts with high probability whenever $q>\alpha$.
Rejection therefore permits us to return the all-ones labeling, whose error is then at most $\alpha$.
Note that when $q>\alpha$, the allowable score error $\alpha\gamma dnq$ in \eqref{sha:eq:overview-error-budget} is at least $\alpha^2\gamma dn$, which explains why \eqref{sha:eq:partial-conditions} requires $\gamma^2 d \gtrsim 1/\alpha^4$ and $\varepsilon\gamma d \gtrsim 1/\alpha^2$, compared to $1/\alpha^2$ and $1/\alpha$ when $d$ is known.

In \cref{sha:sec:known-degree}, we formalize the sketch-and-decode algorithm when the degree parameter $d$ is known, tracking the dependence on $\alpha$ explicitly. In \cref{sha:sec:unknown-degree}, we remove knowledge of $d$ and prove \cref{thm:sbm-partial}. In \cref{sha:sec:elliptope-lower-bounds}, we prove that sampling directly from the exponential mechanism over the full elliptope and rounding its leading eigenvector fails to achieve even weak recovery at sublinear degree. Finally, in \cref{sha:sec:deferred-proofs}, we prove the uniform noise bound.

\begingroup
\subsection{Recovery when the degree parameter is known}
\label{sha:sec:known-degree}

In this subsection, we assume the degree parameter $d$ is known to the algorithm.
The community sizes are arbitrary, and the algorithm does not require the bias parameter $\gamma$ as input.
We follow the steps of \cref{sec:sketchdecodeoverview}.
First, we show that nearly optimal SDP solutions are highly correlated with the planted matrix.
Next, we sample a sketch privately and show that its witness is nearly optimal.
Finally, we decode the sketch without accessing the graph and round the decoded matrix to a labeling.

\paragraph{The SDP relaxation and its score.}
Recall from \cref{sec:sketchdecodeoverview} the elliptope and the centered score,
\[
  \cK=\{X\in\bbS^n:X\succeq0,\ X_{ii}=1\text{ for every }i\},
  \qquad
  s_G(X)=\sum_{i<j}\Bigl(A_{ij}-\frac dn\Bigr)X_{ij},
\]
where $A$ is the adjacency matrix of the input graph $G$.
Let $s_G^*=\max_{X\in\cK}s_G(X)$ denote the SDP optimal value.
The elliptope $\cK$ is convex and compact, and contains the planted matrix $x^*(x^*)^\top$.
Every $X\in\cK$ has trace $n$ and satisfies $|X_{ij}|\leq\sqrt{X_{ii}X_{jj}}=1$, since every $2\times2$ principal submatrix of $X$ is positive semidefinite.
For $X\in\cK$, we call $(x^*)^\top Xx^*/n^2$ the \emph{planted correlation} of $X$. Note that the planted correlation lies in $[0,1]$ because $0\leq(x^*)^\top Xx^*\leq\lambda_1(X)\,n\leq\operatorname{tr}(X)\,n=n^2$.

Given $d>0$, $\gamma\in(0,1]$, and $x^*\in\{\pm1\}^n$, we define the noise matrix $W\in\bbS^n$ for any $n$-vertex graph $G$ with adjacency matrix $A$ by $W_{ij}=A_{ij}-\frac dn(1+\gamma x_i^*x_j^*)$ for $i\neq j$ and $W_{ii}=0$.
When $G\sim\operatorname{SBM}(d,\gamma,x^*)$, we have $W_{ij}=A_{ij}-\E A_{ij}$ for $i\neq j$ by \eqref{eq:sbm}, so the entries of $W$ above the diagonal are independent and centered.
We measure the largest noise contribution to the score over the relaxation by
\begin{equation}\label{sha:eq:known-noise-supremum}
  T_G=\max_{X\in\cK}\Bigl|\sum_{i<j}W_{ij}X_{ij}\Bigr|.
\end{equation}

\paragraph{Nearly optimal SDP solutions certify recovery.}
The following lemma formalizes \eqref{eq:sbm-first-score-correlation} from \cref{sec:sketchdecodeoverview}, which states that with high probability over \(G\), any feasible matrix whose score is at most $\xi$ below the score of the planted matrix $x^*(x^*)^\top$ has planted correlation at least $1-O\bigl(\frac1{\gamma\sqrt d}+\frac{\xi}{\gamma dn}\bigr)$.
Here we keep the noise contribution $T_G$ explicit.
The lemma holds for every graph, and the model enters only through the definition of $W$.

\begin{lemma}[From score to planted correlation]\label{sha:lem:score-correlation}
Let $\xi\geq0$, and let $X\in\cK$ satisfy $s_G(X)\geq s_G(x^*(x^*)^\top)-\xi$.
Then
\[
  1-\frac{(x^*)^\top Xx^*}{n^2}\leq\frac{2(\xi+2T_G)}{\gamma dn}.
\]
\end{lemma}
\begin{proof}
Since $A_{ij}-d/n=(\gamma d/n)x_i^*x_j^*+W_{ij}$ for $i<j$, multiplying by $X_{ij}$ and summing over $i<j$ gives
\[
  s_G(X)=\frac{\gamma d}{n}\sum_{i<j}x_i^*x_j^*X_{ij}+\sum_{i<j}W_{ij}X_{ij}.
\]
Because $X$ is symmetric with unit diagonal and $(x_i^*)^2=1$, we have $2\sum_{i<j}x_i^*x_j^*X_{ij}=(x^*)^\top Xx^*-n$, and hence for every $X\in\cK$,
\begin{equation}\label{sha:eq:score-identity}
  s_G(X)=\frac{\gamma d}{2n}\bigl((x^*)^\top Xx^*-n\bigr)+\sum_{i<j}W_{ij}X_{ij}.
\end{equation}
Subtracting \eqref{sha:eq:score-identity} at $X$ from the same identity at $x^*(x^*)^\top$ (whose planted correlation is one) yields
\[
  \frac{\gamma d}{2n}\bigl(n^2-(x^*)^\top Xx^*\bigr)
  =s_G(x^*(x^*)^\top)-s_G(X)-\sum_{i<j}W_{ij}\bigl(x_i^*x_j^*-X_{ij}\bigr).
\]
By assumption, the first difference on the right-hand side is at most $\xi$, while the definition \eqref{sha:eq:known-noise-supremum} bounds the last sum by $2T_G$ in absolute value since both $x^*(x^*)^\top$ and $X$ belong to $\cK$.
Thus $\frac{\gamma d}{2n}\bigl(n^2-(x^*)^\top Xx^*\bigr)\leq\xi+2T_G$, and dividing by $\gamma dn/2$ proves the claim.
\end{proof}

We next show that the noise contribution $T_G$ is small uniformly over $\cK$, which we need because the sketch witnesses below depend on $G$.

\begin{lemma}[Uniform noise bound]
\torestate{\label{sha:lem:concentration}
Let $d>0$, $\gamma\in(0,1]$, and $x^*\in\{\pm 1\}^n$.
If $G\sim\operatorname{SBM}(d,\gamma,x^*)$, then
\[
  T_G\leq1.8\,n\bigl(\sqrt{6d}+2\bigr)
\]
with probability at least $1-2e^{-(3-\log4)n}$.}
\end{lemma}
We prove the lemma in \cref{sha:sec:noise-proof}, at the end of this section.
The proof follows the argument of \cite{MR3520025-Guedon16} (see also the proof of \cite[Lemma~H.1]{chen2023private}), combining Bernstein's inequality with the real Grothendieck inequality.
When $d\geq1$, the bound is at most $9n\sqrt d$, which is the form we use below.

\paragraph{Sampling a sketch.}
Recall from \cref{fact:rademacherrip} that there exist absolute constants $C_{\mathrm{RIP}}, c_{\mathrm{RIP}}>0$ such that a random-sign map $\scrA:\bbS^n\to\R^p$ satisfies RIP at rank $r$ with constant $1/10$ whenever $p\geq C_{\mathrm{RIP}}rn$, except with probability at most $2e^{-c_{\mathrm{RIP}}p}$.
We set
\begin{equation}\label{sha:eq:known-parameters}
  C_0=\bigl\lceil\max\{4C_{\mathrm{RIP}},\,2/c_{\mathrm{RIP}}\}\bigr\rceil,
  \qquad p=C_0n,
\end{equation}
and draw such a random-sign map $\scrA:\bbS^n\to\R^p$ independently of $G$.
Applying this guarantee with $r=4$ (since $p\geq4C_{\mathrm{RIP}}n$ and $c_{\mathrm{RIP}}p\geq2n$), $\scrA$ satisfies RIP at rank $4$ with constant $1/10$ except with probability at most
\begin{equation}\label{sha:eq:known-rip-failure}
  2e^{-c_{\mathrm{RIP}}p}\leq2e^{-2n}\leq e^{-n}.
\end{equation}
To ensure that the sampling domain has positive $p$-dimensional volume, we relax the exact sketch constraint from \cref{sec:sketchdecodeoverview} by introducing a tolerance $\eta>0$.
We set $\eta=1$ and define
\[
  Q=\scrA(\cK)+\eta\B_p,
  \qquad
  f_G(y)=\max\bigl\{s_G(X):X\in\cK,\ \norm{\scrA(X)-y}_2\leq\eta\bigr\}
  \quad\text{for }y\in Q.
\]
A matrix attaining the maximum in $f_G(y)$ is a \emph{witness} for $y$.

\begin{lemma}[The sketch score]\label{sha:lem:sketch-score}
For any fixed realization of $\scrA$, the set $Q$ is convex and compact, and contains a Euclidean ball of radius $\eta$.
For every $n$-vertex graph $G$, every $y\in Q$ has a witness, the function $f_G$ is concave on $Q$, and $\max_{y\in Q}f_G(y)=s_G^*$.
For neighboring graphs $G$ and $G'$, we have $|f_G(y)-f_{G'}(y)|\leq1$ for every $y\in Q$.
\end{lemma}
\begin{proof}
\emph{The domain.} As the linear image of the convex compact set $\cK$, the set $\scrA(\cK)$ is convex and compact, and hence so is the Minkowski sum $Q=\scrA(\cK)+\eta\B_p$. Moreover, for any $X_0\in\cK$, the set $Q$ contains the ball $\scrA(X_0)+\eta\B_p$.

\emph{Witnesses and concavity.} We fix $y\in Q$. The matrices $X\in\cK$ with $\norm{\scrA(X)-y}_2\leq\eta$ form a closed, nonempty subset of the compact set $\cK$, so the linear function $s_G$ attains its maximum in $f_G(y)$. Now let $y,y'\in Q$ have witnesses $X,X'$, and let $\lambda\in[0,1]$. Then $\lambda X+(1-\lambda)X'\in\cK$, and by linearity of $\scrA$ and the triangle inequality, its sketch lies within distance $\eta$ of $\lambda y+(1-\lambda)y'$. Therefore,
\[
  f_G\bigl(\lambda y+(1-\lambda)y'\bigr)\geq s_G\bigl(\lambda X+(1-\lambda)X'\bigr)=\lambda f_G(y)+(1-\lambda)f_G(y').
\]

\emph{The maximum.} Because every witness belongs to $\cK$, we have $f_G(y)\leq s_G^*$ for every $y\in Q$. Conversely, let $X_{\mathrm{opt}}\in\cK$ attain $s_G^*$. Then the sketch $\scrA(X_{\mathrm{opt}})$ belongs to $Q$ with $X_{\mathrm{opt}}$ feasible for $\scrA(X_{\mathrm{opt}})$, so $f_G(\scrA(X_{\mathrm{opt}}))\geq s_G^*$.

\emph{Sensitivity.} Suppose that $G$ and $G'$ differ in the edge $\{a,b\}$, and let $A'$ be the adjacency matrix of $G'$. For every $X\in\cK$, we have $|s_G(X)-s_{G'}(X)|=|(A_{ab}-A'_{ab})X_{ab}|\leq|X_{ab}|\leq1$. Since the feasible set in $f_G(y)$ does not depend on the graph, any witness $X$ for $y$ under $G$ satisfies $f_{G'}(y)\geq s_{G'}(X)\geq s_G(X)-1=f_G(y)-1$. Exchanging the roles of $G$ and $G'$ proves the sensitivity bound.
\end{proof}

\Cref{sha:alg:known-degree} samples a sketch with the exponential mechanism over $f_G$, decodes it without accessing the graph, and rounds the decoded matrix.

\begin{algorithmbox}[Private recovery with a known degree parameter]\label{sha:alg:known-degree}
~\\
\textbf{Input:} An $n$-vertex graph $G$, the degree parameter $d>0$, and the privacy parameter $\varepsilon>0$.

\noindent\textbf{Operations:}
\begin{enumerate}
  \item \emph{Public map.} Draw a random-sign map $\scrA:\bbS^n\to\R^p$ with $p=C_0n$, independently of $G$.
  \item \emph{Private sketch.} Sample $y\in Q$ with density proportional to $\exp(\varepsilon f_G(y)/2)$.
  \item \emph{Decoding.} Compute a matrix $\widehat X\in\cK$ satisfying $\norm{\scrA(\widehat X)-y}_2\leq\eta$.
  \item \emph{Rounding.} Compute a leading eigenvector $u$ of $\widehat X$ and output $\widehat x\in\{\pm1\}^n$ with $\widehat x_i=\operatorname{sign}(u_i)$.
\end{enumerate}
\end{algorithmbox}

\begin{lemma}[Privacy]\label{sha:lem:known-privacy}
For every $d>0$ and $\varepsilon>0$, \cref{sha:alg:known-degree} is $\eps$-DP.
\end{lemma}
\begin{proof}
We condition on any realization of $\scrA$, which is independent of the graph.
By \cref{sha:lem:sketch-score}, the sampling domain $Q$ does not depend on the graph, and the score $f_G$ has edge sensitivity one.
By \cref{cor:exponential-mechanism} (the exponential mechanism with sensitivity $\Delta=1$ and multiplier $\lambda=\varepsilon/2$), the sample $y$ in step~2 is $\eps$-DP.
Steps~3 and~4 depend only on $\scrA$ and $y$, so by \cref{fact:dp-closure} (post-processing and input-independent public randomness), the final output is $\eps$-DP.
\end{proof}

We next use concavity of $f_G$ and the concave exponential-mechanism tail bound (\cref{lem:concave-em-tail}) to show that the sampled sketch has a nearly optimal witness.

\begin{lemma}[A nearly optimal witness]\label{sha:lem:sketch-witness}
For any $n$-vertex graph $G$ and any realization of $\scrA$, let $y$ be sampled as in step~2 of \cref{sha:alg:known-degree}.
With probability at least $1-e^{-n}$ over $y$, every witness $X_y$ for $y$ satisfies
\[
  s_G(X_y)\geq s_G^*-\frac4\varepsilon\,(p\log2+n)
  \qquad\text{and}\qquad
  \norm{\scrA(X_y)-y}_2\leq\eta.
\]
\end{lemma}
\begin{proof}
By \cref{sha:lem:sketch-score}, the set $Q$ is convex and compact with positive volume, and $f_G$ is concave on $Q$ with maximum $s_G^*$.
Recall from \cref{lem:concave-em-tail} that sampling with density proportional to $e^{\lambda F}$ on a compact convex body in $\R^p$ incurs score loss at most $\frac2\lambda(p\log2+t)$ with probability at least $1-e^{-t}$.
Applying this bound to $F=f_G$ with $\lambda=\varepsilon/2$ and $t=n$ gives $s_G^*-f_G(y)\leq\frac4\varepsilon(p\log2+n)$ with probability at least $1-e^{-n}$.
By definition, every witness $X_y$ for $y$ satisfies $s_G(X_y)=f_G(y)$ and $\norm{\scrA(X_y)-y}_2\leq\eta$.
\end{proof}

\paragraph{Decoding the sketch.}
The decoder uses only $y$ and $\scrA$, whereas the witness $X_y$ depends on the graph $G$.
On the RIP event of \eqref{sha:eq:known-rip-failure}, however, the stable recovery bound of \cref{lem:stablerecovery} holds uniformly over all pairs of feasible matrices, so it applies to $X_y$ and the decoded matrix $\widehat X$.
Specifically, whenever $\norm{\widehat M}_*\leq\norm{M}_*$ and both sketches lie within distance $\eta$ of $y$, it guarantees $\norm{\widehat M-M}_F\leq 6\eta+2\norm{M-M_1}_*$, where $M_1$ is a best rank-one approximation of $M$.
The next lemma combines this bound with the approximate rank-one structure of matrices with high planted correlation.

\begin{lemma}[Decoding preserves planted correlation]\label{sha:lem:rip-decoding}
Suppose that $\scrA$ satisfies RIP at rank $4$ with constant $1/10$.
Let $y\in\R^p$, and let $X,\widehat X\in\cK$ satisfy $\norm{\scrA(X)-y}_2\leq\eta$ and $\norm{\scrA(\widehat X)-y}_2\leq\eta$.
Then, for every $z\in\{\pm 1\}^n$,
\[
  1-\frac{z^\top\widehat Xz}{n^2}\leq3\Bigl(1-\frac{z^\top Xz}{n^2}\Bigr)+\frac{6\eta}n.
\]
\end{lemma}
\begin{proof}
Every matrix in $\cK$ is positive semidefinite with trace $n$, so $\norm{\widehat X}_*=n=\norm{X}_*$.
Since $\scrA$ satisfies RIP at rank $4$ with constant $1/10$ and both sketches lie within distance $\eta$ of $y$, applying \cref{lem:stablerecovery} with $s=1$, $M=X$, $\widehat M=\widehat X$, $\theta=y$, tolerance $\eta$, and slack $\delta=0$ yields
\begin{equation}\label{sha:eq:stable-witness}
  \norm{\widehat X-X}_F\leq6\eta+2\norm{X-X_1}_*,
\end{equation}
where $X_1$ is a best rank-one approximation of $X$.
Let $\lambda_1(X)\geq\dots\geq\lambda_n(X)\geq0$ be the eigenvalues of $X$.
Then $\norm{X-X_1}_*=\sum_{i\geq2}\lambda_i(X)=n-\lambda_1(X)$.
By the Rayleigh quotient, $\lambda_1(X)\geq z^\top Xz/\norm{z}_2^2=z^\top Xz/n$.
Therefore,
\begin{equation}\label{sha:eq:nuclear-tail}
  \norm{X-X_1}_*\leq n\Bigl(1-\frac{z^\top Xz}{n^2}\Bigr).
\end{equation}
By the Cauchy--Schwarz inequality, $|z^\top(\widehat X-X)z|=|\iprod{\widehat X-X,zz^\top}|\leq\norm{\widehat X-X}_F\norm{zz^\top}_F=n\norm{\widehat X-X}_F$.
Combining this inequality with \cref{sha:eq:stable-witness,sha:eq:nuclear-tail}, we get
\[
  1-\frac{z^\top\widehat Xz}{n^2}
  \leq1-\frac{z^\top Xz}{n^2}+\frac{\norm{\widehat X-X}_F}n
  \leq1-\frac{z^\top Xz}{n^2}+\frac{6\eta}n+2\Bigl(1-\frac{z^\top Xz}{n^2}\Bigr).
\]
Collecting terms on the right-hand side proves the claim.
\end{proof}

\paragraph{Recovering the labels.}
To apply deterministic rounding from \cref{lem:vector-rounding}, we show that high planted correlation of the decoded matrix implies high correlation of its leading eigenvector with the planted labeling.

\begin{lemma}[Spectral rounding]\label{sha:lem:ideal-rounding}
Let $h\geq0$, let $X\succeq0$ have trace $n$, and let $z\in\{\pm1\}^n$ satisfy $z^\top Xz/n^2\geq1-h$.
The coordinate signs of every leading eigenvector of $X$, with $\operatorname{sign}(0)=1$, have misclassification error at most $h$ with respect to $z$.
\end{lemma}
\begin{proof}
Since the misclassification error is at most $1/2$, we may assume $h<1/2$.
Let $u$ be a leading eigenvector of $X$ and normalize it to have unit length, which preserves its signs.
Let $\rho=\lambda_1(X)/n$ and $c=\abs{\iprod{u,z/\sqrt n}}$.
By the Rayleigh quotient and the trace constraint on $X\succeq0$, we have $1/2<1-h\leq z^\top Xz/n^2\leq\rho\leq1$.
The remaining eigenvalues of $X/n$ are nonnegative and sum to $1-\rho$, so each is at most $1-\rho$.
Expanding $z/\sqrt n$ in an orthonormal eigenbasis of $X$ containing $u$ gives \[ 1-h\leq\frac{z^\top Xz}{n^2}\leq\rho c^2+(1-\rho)(1-c^2). \]
Rearranging yields $1-2h\leq(2\rho-1)(2c^2-1)$.
Since $1-2h>0$ and $0<2\rho-1\leq1$, we get $2c^2-1\geq1-2h$, so $c^2\geq1-h$.
Applying the deterministic part of \cref{lem:vector-rounding} with $x=u$ and $a=\sqrt{1-h}$ gives $\err(\operatorname{sign}(u),z)\leq h$.
\end{proof}

We now combine the preceding lemmas to prove our recovery guarantee when $d$ is known.

\begin{proposition}[Recovery with a known degree parameter]\label{sha:prop:known-degree}
There is an absolute constant $C_1>0$ with the following property.
Let $\varepsilon>0$, $d>0$, $\gamma\in(0,1]$, and $x^*\in\{\pm 1\}^n$.
On input $G\sim\operatorname{SBM}(d,\gamma,x^*)$, $d$, and $\varepsilon$, \cref{sha:alg:known-degree} outputs a labeling $\widehat x$ with
\[
  \Pr\Bigl[\operatorname{err}(\widehat x,x^*)\leq C_1\Bigl(\frac1{\gamma\sqrt d}+\frac1{\varepsilon\gamma d}\Bigr)\Bigr]\geq1-3e^{-n}.
\]
The probability is over the graph, the map, and the sample.
In particular, for every $\alpha\in(0,1/2)$, if $\gamma^2 d\geq4C_1^2/\alpha^2$ and $\varepsilon\gamma d\geq2C_1/\alpha$, then $\operatorname{err}(\widehat x,x^*)\leq\alpha$ with probability at least $1-3e^{-n}$.
\end{proposition}
\begin{proof}
We consider three high-probability events.
The RIP event that $\scrA$ satisfies RIP at rank $4$ with constant $1/10$ fails with probability at most $e^{-n}$ by \eqref{sha:eq:known-rip-failure}.
The noise event that $T_G\leq1.8\,n(\sqrt{6d}+2)$ fails with probability at most $2e^{-(3-\log4)n}\leq e^{-n}$ for $n\geq2$ by \cref{sha:lem:concentration}.
Finally, letting $\xi=\frac4\varepsilon(p\log2+n)$, the sampling event of \cref{sha:lem:sketch-witness} that every witness $X_y$ of the sampled sketch satisfies $s_G(X_y)\geq s_G^*-\xi$ fails with probability at most $e^{-n}$ conditional on any graph and map.
By a union bound, all three events hold simultaneously with probability at least $1-3e^{-n}$, and we work on their intersection for the remainder of the proof.

\emph{The witness.} Let $X_y$ be a witness for the sampled sketch $y$.
By \cref{sha:lem:sketch-witness}, we have $s_G(X_y)\geq s_G^*-\xi$ and $\norm{\scrA(X_y)-y}_2\leq\eta$.
Since $x^*(x^*)^\top\in\cK$, we have $s_G^*\geq s_G(x^*(x^*)^\top)$.
Applying \cref{sha:lem:score-correlation} yields
\[
  1-\frac{(x^*)^\top X_yx^*}{n^2}\leq\frac{2(\xi+2T_G)}{\gamma dn}.
\]

\emph{The decoded matrix.} The witness $X_y$ shows that the decoding problem in step~3 is feasible.
Both $X_y$ and $\widehat X$ belong to $\cK$, and their sketches lie within distance $\eta$ of $y$.
On the RIP event, \cref{sha:lem:rip-decoding} with $z=x^*$ and $\eta=1$ yields
\begin{equation}\label{sha:eq:known-decoded}
  1-\frac{(x^*)^\top\widehat Xx^*}{n^2}\leq\frac{6(\xi+2T_G)}{\gamma dn}+\frac6n.
\end{equation}

\emph{Combining the bounds.} If $d<1$, then for any $C_1\geq1/2$ we have $C_1/(\gamma\sqrt d)>1/2$, so the claim holds trivially because the error never exceeds $1/2$.
Assume therefore that $d\geq1$.
Since $p=C_0n$ and $\log2<1$, we have $\xi\leq4(C_0+1)n/\varepsilon$, and on the noise event we have $T_G\leq9n\sqrt d$, as noted after \cref{sha:lem:concentration}.
Substituting these bounds into \eqref{sha:eq:known-decoded} shows that its right-hand side is at most
\[
  \frac{108}{\gamma\sqrt d}
  +\frac{24(C_0+1)}{\varepsilon\gamma d}
  +\frac6n.
\]
Moreover, since the SBM edge probabilities satisfy $d(1+\gamma)/n\leq1$, we have $d\leq n$, so $\gamma\sqrt d\leq\sqrt n\leq n$ and hence $6/n\leq6/(\gamma\sqrt d)$.
Combining these estimates and setting $C_1=\max\{114,\,24(C_0+1)\}$, the right-hand side of \eqref{sha:eq:known-decoded} is at most
\[
  \frac{114}{\gamma\sqrt d}
  +\frac{24(C_0+1)}{\varepsilon\gamma d}
  \leq C_1\Bigl(\frac1{\gamma\sqrt d}+\frac1{\varepsilon\gamma d}\Bigr).
\]

\emph{Rounding.} Since $\widehat X\succeq0$ has trace $n$, applying \cref{sha:lem:ideal-rounding} with $X=\widehat X$, $z=x^*$, and $h$ equal to the right-hand side of \eqref{sha:eq:known-decoded} gives $\operatorname{err}(\widehat x,x^*)\leq C_1\bigl(\frac1{\gamma\sqrt d}+\frac1{\varepsilon\gamma d}\bigr)$.

\emph{The target error.} Finally, if $\gamma^2 d\geq4C_1^2/\alpha^2$ and $\varepsilon\gamma d\geq2C_1/\alpha$, then each of $C_1/(\gamma\sqrt d)$ and $C_1/(\varepsilon\gamma d)$ is at most $\alpha/2$, so the error is at most $\alpha$.
\end{proof}

Up to absolute constants, this error bound matches the $O(1/(\gamma\sqrt d)+1/(\varepsilon\gamma d))$ guarantee of the exponential-time mechanism over labelings in \cref{sec:sketchdecodeoverview}, while replacing exponential-time discrete sampling with logconcave sampling in $p=O(n)$ dimensions followed by convex decoding and spectral rounding.
Moreover, privacy holds on every input graph without distributional assumptions (\cref{sha:lem:known-privacy}), and the algorithm requires no target error $\alpha$ as input.
For any fixed $\varepsilon>0$, the recovery error tends to zero whenever $\gamma^2 d\to\infty$, since $\varepsilon\gamma d\geq\varepsilon\gamma^2 d$.
\par\endgroup

\subsection{Removing knowledge of the degree parameter}
\label{sha:sec:unknown-degree}

\begingroup
We now remove the degree parameter from the input by replacing $d/n$ with the observed edge density $M/N$, where $M=|E(G)|$ is the number of edges of $G$ and $N=\binom n2$ is the number of vertex pairs.
We let $\widehat d$ denote $n$ times the observed edge density, so that
\begin{equation}\label{sha:eq:empirical-center}
  \widehat d=\frac{2M}{n-1}.
\end{equation}
The empirically centered score and its SDP optimal value are
\[
  s_G^{\mathrm{emp}}(X)=\sum_{i<j}\Bigl(A_{ij}-\frac MN\Bigr)X_{ij},
  \qquad S_G=\max_{X\in\cK}s_G^{\mathrm{emp}}(X).
\]
We keep the public map $\scrA$, the tolerance $\eta=1$, and the sampling domain $Q=\scrA(\cK)+\eta\B_p$ from \cref{sha:sec:known-degree}.
Replacing $s_G$ by $s_G^{\mathrm{emp}}$ in the sketch score, we get
\[
  f_G^{\mathrm{emp}}(y)
  =\max\bigl\{s_G^{\mathrm{emp}}(X):X\in\cK,
                  \ \norm{\scrA(X)-y}_2\leq\eta\bigr\},
  \qquad y\in Q.
\]
The feasible set in this maximization is unchanged.

\paragraph{Empirical centering weakens the score-to-correlation bound.}
The observed edge density depends on both $d$ and the community sizes.
Therefore, $\widehat d$ need not be close to $d$ when the communities are unequal.
To analyze the resulting score, we fix $x^*\in\{\pm 1\}^n$ and draw $G\sim\operatorname{SBM}(d,\gamma,x^*)$.
For each fixed $X\in\cK$, we define its population score and the population SDP optimal value by
\[
  \bar s(X)=\E\,s_G^{\mathrm{emp}}(X),
  \qquad \bar S=\max_{X\in\cK}\bar s(X).
\]
The expectation is over the graph, with the planted labels fixed.
Let $m$ be the average planted label, and let $q$ be the fraction of vertices in the smaller community,
\[
  m=\frac1n\sum_i x_i^*,\qquad q=\frac{1-|m|}{2}.
\]
Up to a global sign flip, the all-ones labeling has recovery error $q$.
We define
\[
  b=\frac1N\sum_{i<j}x_i^*x_j^*
    =\frac{nm^2-1}{n-1},
  \qquad \kappa=1-|b|.
\]
The identity for $b$ follows from $2\sum_{i<j}x_i^*x_j^*=(\sum_i x_i^*)^2-n$.
As we show below, empirical centering subtracts the average planted signal $\gamma db/n$ from each off-diagonal entry, leaving a population score gap proportional to $\kappa$.

The next lemma extends \cref{sha:lem:score-correlation} to empirical centering.
Recall that \cref{sha:lem:score-correlation} guarantees planted correlation at least $1-2(\xi+2T_G)/(\gamma dn)$ whenever the score loss with respect to the planted matrix is at most $\xi$.
Here $T_G=\max_{X\in\cK}|\sum_{i<j}W_{ij}X_{ij}|$ is the noise supremum from \eqref{sha:eq:known-noise-supremum}.
Under empirical centering, the planted matrix still maximizes the population score, but the lower bound on its score gap acquires a factor $\kappa$.
As $\kappa$ decreases, the population score loss must be proportionally smaller to guarantee the same planted correlation.
Moreover, $\bar S$ is of order $\gamma dnq$, and the empirical score and its optimal value differ from their population counterparts by at most $2T_G$.
Therefore, we can test whether the score accuracy suffices for recovery by checking whether $S_G$ is sufficiently large, and the sensitivity bound in \cref{sha:lem:empirical} lets us perform this test privately.

\begin{lemma}[Empirical centering]\label{sha:lem:empirical}
For any fixed realization of the public map $\scrA$ and every graph on $n\geq2$ vertices, the matrix score $s_G^{\mathrm{emp}}(X)$, the sketch score $f_G^{\mathrm{emp}}(y)$, and the SDP optimal value $S_G$ have edge sensitivity at most two, uniformly over their arguments.
Moreover, $0\leq S_G\leq N$.

Suppose now that $n\geq3$, $d>0$, $\gamma\in(0,1]$, and $n\geq d(1+\gamma)$, and fix $x^*\in\{\pm 1\}^n$.
With expectations taken under $G\sim\operatorname{SBM}(d,\gamma,x^*)$, we have
\[
  \E\widehat d=d(1+\gamma b).
\]
The planted matrix maximizes $\bar s$, and
\begin{equation}\label{sha:eq:population-optimum}
  \begin{aligned}
    \bar S&=\bar s\bigl(x^*(x^*)^\top\bigr)
       =\frac{\gamma d(n-1)}2(1-b^2),\\
    \frac{\gamma dnq}{2}&\leq\bar S
       \leq\min\{\gamma dn\kappa,\,4\gamma dnq\}.
  \end{aligned}
\end{equation}
For every $X\in\cK$, the population score gap satisfies
\begin{equation}\label{sha:eq:empirical-population-gap}
  \begin{aligned}
    \bar S-\bar s(X)
      &\geq\frac{\gamma dn\kappa}{2}
         \left(1-\frac{(x^*)^\top Xx^*}{n^2}\right)\\
      &\geq\frac{\bar S}{2}
         \left(1-\frac{(x^*)^\top Xx^*}{n^2}\right).
  \end{aligned}
\end{equation}
Finally, for every $n$-vertex graph $G$,
\[
  \sup_{X\in\cK}|s_G^{\mathrm{emp}}(X)-\bar s(X)|\leq2T_G,
  \qquad |S_G-\bar S|\leq2T_G.
\]
\end{lemma}
\begin{proof}
\emph{Sensitivity and range.}
Suppose that $G'$ is obtained from $G$ by adding the edge $\{a_1,a_2\}$.
Since the edge count increases by one, we have, for every fixed $X\in\cK$,
\[
  s_{G'}^{\mathrm{emp}}(X)-s_G^{\mathrm{emp}}(X)
  =X_{a_1a_2}-\frac1N\sum_{i<j}X_{ij}.
\]
Since every entry of $X$ has magnitude at most one, both terms on the right-hand side have magnitude at most one, and as a result the difference has magnitude at most two. By symmetry, the same bound holds when deleting an edge, so modifying a single edge changes $s_G^{\mathrm{emp}}(X)$ by at most two.
Whenever two functions differ by at most two at every point of a common feasible set, their maxima over that set also differ by at most two.
Applying this comparison to $\cK$ proves the sensitivity bound for $S_G$, and applying it to the feasible set in $f_G^{\mathrm{emp}}(y)$ proves the sensitivity bound for the sketch score.
Because the all-ones matrix belongs to $\cK$ with score $\sum_{i<j}(A_{ij}-M/N)=M-M=0$, we have $S_G\geq0$, while $M/N\in[0,1]$ and $|X_{ij}|\leq1$ imply $S_G\leq N$.

\emph{The population score.}
By \eqref{eq:sbm}, we have $\E A_{ij}=\frac dn(1+\gamma x_i^*x_j^*)$ for $i<j$.
Together with the identity $\sum_{i<j}x_i^*x_j^*=Nb$, we get
\[
  \frac{\E M}{N}
  =\frac1N\sum_{i<j}\frac dn(1+\gamma x_i^*x_j^*)
  =\frac dn(1+\gamma b).
\]
In particular, $\E\widehat d=d(1+\gamma b)$.
Taking the expectation of the empirical score at a fixed $X\in\cK$, we get
\begin{equation}\label{sha:eq:empirical-population-score}
  \bar s(X)=\frac{\gamma d}{n}
               \sum_{i<j}(x_i^*x_j^*-b)X_{ij}.
\end{equation}

\emph{The planted maximizer and the score gap.}
We subtract \eqref{sha:eq:empirical-population-score} at $X$ from the same identity at $x^*(x^*)^\top$.
Using $(x_i^*x_j^*)^2=1$, we get
\begin{align*}
  \bar s\bigl(x^*(x^*)^\top\bigr)-\bar s(X)
    &=\frac{\gamma d}{n}\sum_{i<j}
       (x_i^*x_j^*-b)(x_i^*x_j^*-X_{ij})\\
    &=\frac{\gamma d}{n}\sum_{i<j}
       (1-bx_i^*x_j^*)(1-x_i^*x_j^*X_{ij}).
\end{align*}
Note that $b$ is an average of elements in $\{\pm 1\}$. Therefore, $|b|\leq1$, and hence $1-bx_i^*x_j^*\geq1-|b|=\kappa\geq0$. Moreover, since $|X_{ij}|\leq1$, we also have $1-x_i^*x_j^*X_{ij}\geq0$.
Every summand is therefore nonnegative, showing that the planted matrix maximizes $\bar s$.
Since $X$ has unit diagonal, we also have
\[
  \sum_{i<j}(1-x_i^*x_j^*X_{ij})
  =\frac12\bigl(n^2-(x^*)^\top Xx^*\bigr).
\]
In each summand, the second factor is nonnegative and the first factor is at least $\kappa$.
Replacing the first factor by $\kappa$ therefore proves the first inequality in \eqref{sha:eq:empirical-population-gap}.

Evaluating \eqref{sha:eq:empirical-population-score} at the planted matrix yields
\[
  \bar S=\frac{\gamma d}{n}\sum_{i<j}(1-bx_i^*x_j^*)
        =\frac{\gamma dN}{n}(1-b^2)
        =\frac{\gamma d(n-1)}2(1-b^2).
\]
Since $1-b^2=(1-|b|)(1+|b|)\leq2\kappa$, we have $\bar S\leq\gamma d(n-1)\kappa\leq\gamma dn\kappa$.
The quantity $1-(x^*)^\top Xx^*/n^2$ is nonnegative, since the planted correlation is at most one.
Therefore, the second inequality in \eqref{sha:eq:empirical-population-gap} follows from the first.

We now express $\bar S$ in terms of the smaller community fraction $q$.
Since $|m|=1-2q$, we have
\[
  1-b=\frac{n(1-m^2)}{n-1}
      =\frac{4nq(1-q)}{n-1}.
\]
Consequently,
\[
  \bar S=2\gamma dnq(1-q)(1+b).
\]
Since $q\leq1/2$, we have $1-q\geq1/2$, and since $n\geq3$, we have $b\geq-1/(n-1)\geq-1/2$, so $1+b\geq1/2$.
Consequently, $\bar S\geq\gamma dnq/2$, while $1-q\leq1$ and $1+b\leq2$ give $\bar S\leq4\gamma dnq$.
Combining these bounds with $\bar S\leq\gamma dn\kappa$ proves \eqref{sha:eq:population-optimum}.

\emph{The noise contribution.}
Recall that $W_{ij}=A_{ij}-\E A_{ij}$ and that $T_G=\max_{X\in\cK}|\sum_{i<j}W_{ij}X_{ij}|$, by \eqref{sha:eq:known-noise-supremum}.
Since $M=\sum_{i<j}A_{ij}$, we have $M-\E M=\sum_{i<j}W_{ij}$.
Therefore, for every $X\in\cK$,
\[
  s_G^{\mathrm{emp}}(X)-\bar s(X)
   =\sum_{i<j}W_{ij}X_{ij}-\frac{M-\E M}{N}\sum_{i<j}X_{ij}.
\]
The first term on the right-hand side has magnitude at most $T_G$.
Because the all-ones matrix belongs to $\cK$, we also have $|M-\E M|=|\sum_{i<j}W_{ij}|\leq T_G$, and since $|\sum_{i<j}X_{ij}|\leq N$, the second term has magnitude at most $T_G$ as well.
Hence $|s_G^{\mathrm{emp}}(X)-\bar s(X)|\leq2T_G$ uniformly over $X\in\cK$.
Taking maxima over $\cK$ on both sides of $\bar s(X)-2T_G\leq s_G^{\mathrm{emp}}(X)\leq\bar s(X)+2T_G$ establishes $|S_G-\bar S|\leq2T_G$.
\end{proof}

On the noise event of \cref{sha:lem:concentration}, we have $T_G\leq9n\sqrt d$ whenever $d\geq1$, so both $\sup_{X\in\cK}|s_G^{\mathrm{emp}}(X)-\bar s(X)|$ and $|S_G-\bar S|$ are at most $18n\sqrt d$.
The uniform bound applies in particular to witnesses chosen after observing the graph and the public map.
\par\endgroup

\begingroup
\paragraph{From an empirical score guarantee to recovery.}
We first note down how large the population optimal value $\bar S$ must be for the sketch decoder to succeed. This requirement will guide our private test, as we use the resulting lower bound to choose the acceptance threshold. The only step we have to modify now is the step relating the score loss to the planted correlation. The witness, decoding, and rounding arguments from the known-degree case (\cref{sha:sec:known-degree}) carry over unchanged.

\begin{lemma}[Decoding with empirical centering]\label{sha:lem:empirical-decoding}
Let $n\geq3$, $d>0$, $\gamma\in(0,1]$, and $n\geq d(1+\gamma)$, fix $x^*\in\{\pm 1\}^n$ with $\bar S>0$, and let $G\sim\operatorname{SBM}(d,\gamma,x^*)$.
Let $\scrA$ satisfy RIP at rank $4$ with constant $1/10$, and let $y\in Q$ satisfy $f_G^{\mathrm{emp}}(y)\geq S_G-u$ for some $u\geq0$.
If $\widehat X\in\cK$ satisfies $\norm{\scrA(\widehat X)-y}_2\leq1$, then
\begin{equation}\label{sha:eq:empirical-decoded}
  1-\frac{(x^*)^\top\widehat Xx^*}{n^2}
  \leq\frac{6(u+4T_G)}{\bar S}+\frac6n.
\end{equation}
If the right-hand side is at most $\alpha\in(0,1/2)$, then the coordinate signs of a unit leading eigenvector of $\widehat X$ have error at most $\alpha$.
\end{lemma}
\begin{proof}
Because $s_G^{\mathrm{emp}}$ is linear and the feasible set in $f_G^{\mathrm{emp}}(y)$ is unchanged, the witness-existence assertion of \cref{sha:lem:sketch-score} applies to $s_G^{\mathrm{emp}}$ and $f_G^{\mathrm{emp}}$ as well.
Let $X_y\in\cK$ be a witness for $y$, so that $s_G^{\mathrm{emp}}(X_y)=f_G^{\mathrm{emp}}(y)\geq S_G-u$ and $\norm{\scrA(X_y)-y}_2\leq1$.
Combining the deviation bounds $\bar S\leq S_G+2T_G$ and $\bar s(X_y)\geq s_G^{\mathrm{emp}}(X_y)-2T_G$ from \cref{sha:lem:empirical} with $s_G^{\mathrm{emp}}(X_y)\geq S_G-u$ gives
\[
  \bar S-\bar s(X_y)
  \leq (S_G+2T_G)-\bigl(s_G^{\mathrm{emp}}(X_y)-2T_G\bigr)
  \leq u+4T_G.
\]
Since $\bar S>0$, the population score-gap bound $\bar S-\bar s(X_y)\geq\frac{\bar S}{2}\bigl(1-(x^*)^\top X_yx^*/n^2\bigr)$ from \eqref{sha:eq:empirical-population-gap} yields
\[
  1-\frac{(x^*)^\top X_yx^*}{n^2}
  \leq\frac{2(u+4T_G)}{\bar S}.
\]
Under RIP, \cref{sha:lem:rip-decoding} bounds the gap $1-(x^*)^\top\widehat Xx^*/n^2$ by three times $1-(x^*)^\top X_yx^*/n^2$ plus $6\eta/n$, since both sketches lie within distance $\eta$ of $y$.
Applying \cref{sha:lem:rip-decoding} with $\eta=1$ gives \eqref{sha:eq:empirical-decoded}.
Finally, since $\widehat X$ is positive semidefinite with trace $n$, the spectral rounding guarantee of \cref{sha:lem:ideal-rounding} with $h=\alpha$ shows that the coordinate signs of any unit leading eigenvector of $\widehat X$ have recovery error at most $\alpha$ whenever the right-hand side of \eqref{sha:eq:empirical-decoded} is at most $\alpha$.
\end{proof}

\paragraph{The private test.}
By \eqref{sha:eq:empirical-decoded}, certifying recovery error at most $\alpha$ requires the denominator $\bar S$ to exceed the noise and sampling loss by a factor of $\Omega(1/\alpha)$.
We cannot compute $\bar S$ or the noise scale $n\sqrt d$, so we estimate $S_G$ and the edge count privately.
Under the hypotheses of \cref{thm:sbm-partial}, the edge count yields an estimate of $d$ up to a constant factor.
 We note that a constant-factor estimate of $d$ suffices to set the test threshold, even though such an estimate is not accurate enough to replace $d$ in the known-degree centering.
The sketch score continues to use the observed density $M/N$.

For $a>0$, let $\operatorname{Lap}(a)$ denote the distribution on $\R$ with density $e^{-|t|/a}/(2a)$.
We use privacy budget $\varepsilon/4$ for each scalar estimate and $\varepsilon/2$ for the sketch.
As in \cref{sha:sec:known-degree}, we use the sketch dimension $p=C_0n$ from \eqref{sha:eq:known-parameters} and the tolerance $\eta=1$.

\begin{algorithmbox}[Private recovery without the degree parameter]\label{sha:alg:private-test}
~\\
\textbf{Input:} An $n$-vertex graph $G$ with $n\geq2$, a target error $\alpha\in(0,1/2)$, and a privacy parameter $\varepsilon>0$.

\noindent\textbf{Operations:}
\begin{enumerate}
  \item Compute $M=|E(G)|$ and $S_G=\max_{X\in\cK}s_G^{\mathrm{emp}}(X)$.
  Draw independent noises $Z_M\sim\operatorname{Lap}(4/\varepsilon)$ and $Z_S\sim\operatorname{Lap}(8/\varepsilon)$, and set
  \[
    \widetilde M=M+Z_M,\qquad \widetilde S=S_G+Z_S.
  \]
  \item Form the degree estimate and the estimated score-error scale
  \begin{equation}\label{sha:eq:test-scale}
    \widetilde d=\min\!\left\{n,\max\!\left\{1,\frac{2\widetilde M}{n-1}\right\}\right\},
    \qquad r=\sqrt{\widetilde d},\qquad
    B_n=n\left(r+\frac{C_0+1}{\varepsilon}\right).
  \end{equation}
  If $\widetilde S<2048B_n/\alpha$, return the all-ones labeling.
  \item Otherwise, draw the public map $\scrA$ as in \cref{sha:alg:known-degree}, independently of all preceding randomness.
  Sample $y\in Q$ with density proportional to $\exp(\varepsilon f_G^{\mathrm{emp}}(y)/8)$.
  Decode and round exactly as in steps 3 and 4 of \cref{sha:alg:known-degree}, and return the resulting labeling.
\end{enumerate}
\end{algorithmbox}

We call the test \emph{accepting} when the algorithm proceeds to step~3 and \emph{rejecting} when the algorithm returns the all-ones labeling.

\begin{lemma}[Privacy of the test and recovery]\label{sha:lem:test-privacy}
\Cref{sha:alg:private-test} is $\eps$-DP.
\end{lemma}
\begin{proof}
The edge count has sensitivity one, and $S_G$ has sensitivity at most two by \cref{sha:lem:empirical}.
With noise scales $4/\varepsilon$ and $8/\varepsilon$, the Laplace mechanism (\cref{fact:laplace-mechanism}) makes each scalar estimate $(\eps/4)$-DP, so by composition (\cref{fact:dp-composition}) the pair is $(\eps/2)$-DP.

We condition on any fixed pair of scalar outputs, which fixes the branch decision.
On rejection, the output is constant.
On acceptance, we condition on any realization of the fresh public map.
The domain $Q$ is independent of the graph, and $f_G^{\mathrm{emp}}$ has sensitivity at most two by \cref{sha:lem:empirical}.
By \cref{cor:exponential-mechanism} (the exponential mechanism with $\lambda=\varepsilon/8$ and $\Delta=2$), the sketch sample is $(\eps/2)$-DP.
Since the map is independent of the graph and decoding and rounding depend only on the map and the sample, adaptive composition (\cref{fact:dp-composition}) together with post-processing and public randomness (\cref{fact:dp-closure}) guarantee that the algorithm is $\eps$-DP (with total privacy parameter $\eps/2+\eps/2=\eps$).
\end{proof}

\paragraph{A constant-factor estimate of the degree parameter.}
To show that $B_n$ controls the errors in \eqref{sha:eq:empirical-decoded} and in our private estimate $\widetilde S$ of $\bar S$, we first verify that $\widetilde d$ estimates $d$ up to a constant factor.
If $Z\sim\operatorname{Lap}(a)$ and $t\geq0$, integrating the density yields $\Pr[|Z|>at]=e^{-t}$.
Consequently, conditional on every graph, the event
\begin{equation}\label{sha:eq:test-scalar-event}
  |\widetilde M-M|\leq\frac{4n}{\varepsilon},
  \qquad |\widetilde S-S_G|\leq\frac{8n}{\varepsilon}
\end{equation}
holds with probability at least $1-2e^{-n}$.
We use this event together with the noise event in \cref{sha:lem:concentration}.

\begin{lemma}[Accuracy of the degree scale]\label{sha:lem:test-degree}
Let $n\geq3$, $d\geq10^6$, $\gamma\in(0,1]$, $n\geq d(1+\gamma)$, and $\varepsilon d\geq10^6$, fix $x^*\in\{\pm 1\}^n$, and let $G\sim\operatorname{SBM}(d,\gamma,x^*)$.
On the noise event in \cref{sha:lem:concentration} and the scalar event in \eqref{sha:eq:test-scalar-event},
\begin{equation}\label{sha:eq:test-degree-bounds}
  \frac d4\leq\widetilde d\leq3d,
  \qquad \frac{\sqrt d}{2}\leq r\leq2\sqrt d.
\end{equation}
The bounds hold for every choice of planted labels.
\end{lemma}
\begin{proof}
By \cref{sha:lem:empirical}, we have $\E\widehat d=d(1+\gamma b)$.
Since $-1/(n-1)\leq b\leq1$, $\gamma\leq1$, and $n\geq3$, we have $d/2\leq\E\widehat d\leq2d$.
Since $M-\E M=\sum_{i<j}W_{ij}$ and the all-ones matrix belongs to $\cK$, we have $|M-\E M|\leq T_G$.
On the noise event, $T_G\leq9n\sqrt d$, because $d\geq1$.
Combining the triangle inequality and the scalar event \eqref{sha:eq:test-scalar-event} with $T_G\leq9n\sqrt d$, $n/(n-1)\leq3/2$, and our assumptions $d\geq10^6$ and $\varepsilon d\geq10^6$, we obtain
\[
  \left|\frac{2\widetilde M}{n-1}-\E\widehat d\right|
  \leq\frac{2}{n-1}\left(T_G+\frac{4n}{\varepsilon}\right)
  \leq27\sqrt d+\frac{12}{\varepsilon}
  \leq\frac d4.
\]
Since $d/2\leq\E\widehat d\leq2d$, we get $d/4\leq2\widetilde M/(n-1)\leq9d/4$.
Since $d/4\geq1$ and $d\leq n$, the definition of $\widetilde d$ yields $d/4\leq\widetilde d\leq9d/4\leq3d$.
Taking square roots, we get $\sqrt d/2\leq r\leq\sqrt{3d}\leq2\sqrt d$.
\end{proof}

\paragraph{Error at most $\alpha$ in both branches.}
On the accepting branch, we control the score loss as in \cref{sha:lem:sketch-witness}.
The concavity and maximum-value assertions of \cref{sha:lem:sketch-score} apply unchanged to the empirical score.
Therefore, applying the concave exponential-mechanism tail bound (\cref{lem:concave-em-tail}, which bounds the score loss by $\frac{2}{\lambda}(p\log 2+t)$ except with probability $e^{-t}$) with multiplier $\lambda=\varepsilon/8$ and $t=n$ yields
\begin{equation}\label{sha:eq:test-sampling-event}
  S_G-f_G^{\mathrm{emp}}(y)\leq v_n,
  \qquad v_n=\frac{16}{\varepsilon}(p\log2+n)
          \leq\frac{16(C_0+1)n}{\varepsilon},
\end{equation}
except with probability at most $e^{-n}$.
This bound holds conditional on every graph, every pair of scalar outputs for which the test accepts, and every realization of the fresh map.

\begin{lemma}[Recovery error in both branches]\label{sha:lem:test-outcomes}
Let $n\geq3$, $d\geq1$, $\gamma\in(0,1]$, and $n\geq d(1+\gamma)$, fix $x^*\in\{\pm 1\}^n$, and let $G\sim\operatorname{SBM}(d,\gamma,x^*)$.
Assume the noise event in \cref{sha:lem:concentration}, the scalar event in \eqref{sha:eq:test-scalar-event}, and the degree-scale bounds in \eqref{sha:eq:test-degree-bounds}.
Then the test in \cref{sha:alg:private-test} has the following properties.
\begin{enumerate}
  \item If the test accepts, then $\bar S\geq1024B_n/\alpha>0$.
  If also $n\geq12/\alpha$, $\scrA$ satisfies RIP at rank $4$ with constant $1/10$, and \eqref{sha:eq:test-sampling-event} holds, then the algorithm outputs a labeling with error at most $\alpha$.
  \item If the test rejects, then $\bar S<4096B_n/\alpha$.
  In particular, if
  \begin{equation}\label{sha:eq:test-signal-conditions}
    \gamma\sqrt d\geq\frac{32768}{\alpha^2},
    \qquad \varepsilon\gamma d\geq\frac{16384(C_0+1)}{\alpha^2},
  \end{equation}
  then $q\leq\alpha$, so the returned all-ones labeling has error at most $\alpha$.
\end{enumerate}
\end{lemma}
\begin{proof}
On the noise event, $T_G\leq9n\sqrt d$, because $d\geq1$.
Since $\sqrt d\leq2r$, we get $T_G\leq18nr$.
We claim that
\begin{equation}\label{sha:eq:test-error-bounds}
  6(v_n+4T_G)\leq432B_n,
  \qquad
  |\widetilde S-\bar S|
  \leq\frac{8n}{\varepsilon}+2T_G\leq36B_n.
\end{equation}
For the first bound, $v_n\leq16(C_0+1)n/\varepsilon$ yields $6v_n\leq96(C_0+1)n/\varepsilon$, and $24T_G\leq432nr$.
For the second bound, the scalar event and \cref{sha:lem:empirical} yield $|\widetilde S-\bar S|\leq|\widetilde S-S_G|+|S_G-\bar S|\leq8n/\varepsilon+2T_G$, and $2T_G\leq36nr$.
Both bounds then follow from $B_n=n(r+(C_0+1)/\varepsilon)$, since $C_0+1\geq1$.

\emph{Acceptance.}
If $\widetilde S\geq2048B_n/\alpha$, then
\[
  \bar S\geq\widetilde S-36B_n
  \geq\left(\frac{2048}{\alpha}-36\right)B_n
  \geq\frac{1024B_n}{\alpha}>0,
\]
since $\alpha<1/2$.
On the map and sampling events, \cref{sha:lem:empirical-decoding} with $u=v_n$ yields
\[
  1-\frac{(x^*)^\top\widehat Xx^*}{n^2}
  \leq\frac{432B_n}{1024B_n/\alpha}+\frac6n
  =\frac{27\alpha}{64}+\frac6n.
\]
If $n\geq12/\alpha$, the right-hand side is at most $59\alpha/64<\alpha$, so the rounding conclusion of \cref{sha:lem:empirical-decoding} proves the claim.

\emph{Rejection.}
If $\widetilde S<2048B_n/\alpha$, then
\[
  \bar S\leq\widetilde S+36B_n
  <\left(\frac{2048}{\alpha}+36\right)B_n
  \leq\frac{4096B_n}{\alpha}.
\]
Since $r\leq2\sqrt d$, it follows that
\[
  \bar S
  <\frac n\alpha\left(8192\sqrt d+
                       \frac{4096(C_0+1)}{\varepsilon}\right)
  \leq\frac{\alpha\gamma dn}{2},
\]
where each of the two summands contributes at most $\alpha\gamma dn/4$ by \eqref{sha:eq:test-signal-conditions}.
On the other hand, \eqref{sha:eq:population-optimum} gives $\bar S\geq\gamma dnq/2$, so $q\leq\alpha$, which is the error of the all-ones labeling up to a global sign.
\end{proof}

We now complete the privacy and utility argument.

\begin{proposition}[Recovery without model parameters]\label{sha:prop:parameter-free-ideal}
\Cref{sha:alg:private-test} is $\eps$-DP.
There is an absolute constant $C>0$ such that the following recovery guarantee holds.
Let $n\geq2$, $\alpha\in(0,1/2)$, and $\varepsilon>0$, and let $d>0$, $\gamma\in(0,1]$, and $n\geq d(1+\gamma)$ satisfy \eqref{sha:eq:partial-conditions}, namely $\gamma^2 d\geq C/\alpha^4$ and $\varepsilon\gamma d\geq C/\alpha^2$.
For every $x^*\in\{\pm 1\}^n$, on input $G\sim\operatorname{SBM}(d,\gamma,x^*)$, the algorithm outputs $\widehat x$ satisfying
\[
  \Pr\bigl[\operatorname{err}(\widehat x,x^*)\leq\alpha\bigr]
  \geq1-5e^{-n}.
\]
\end{proposition}
\begin{proof}
We take
\[
  C=\max\{2^{30},\,2^{14}(C_0+1)\}.
\]
Privacy follows directly from \cref{sha:lem:test-privacy}.
For utility, the signal conditions \eqref{sha:eq:partial-conditions} imply \eqref{sha:eq:test-signal-conditions}, and since $\gamma\leq1$, these signal conditions also imply $d\geq C/\alpha^4\geq10^6$ and $\varepsilon d\geq C/\alpha^2\geq10^6$.
Because $n\geq d\geq C/\alpha^4$, we automatically have $n\geq3$ and $n\geq12/\alpha$.

The noise event fails with probability at most $e^{-n}$ for $n\geq2$, by \cref{sha:lem:concentration}.
The scalar event fails with probability at most $2e^{-n}$, conditional on every graph.
On these events, \cref{sha:lem:test-degree} gives the degree-scale bounds.
If the test rejects, \cref{sha:lem:test-outcomes} gives error at most $\alpha$.
If the test accepts, the fresh map $\scrA$ fails the required RIP event with probability at most $e^{-n}$ by \eqref{sha:eq:known-rip-failure}, and the sampled sketch $y$ fails \eqref{sha:eq:test-sampling-event} with conditional probability at most $e^{-n}$.
When both events hold, \cref{sha:lem:test-outcomes} again gives error at most $\alpha$.
A union bound gives a total failure probability of at most $5e^{-n}$.
\end{proof}

Since $5e^{-n}\leq10e^{-n}$, \cref{sha:prop:parameter-free-ideal} establishes the privacy and recovery guarantees of \cref{thm:sbm-partial}.
To obtain the claimed running time for arbitrarily large $\varepsilon$, we run \cref{sha:alg:private-test} with the capped privacy budget $\bar\varepsilon=\min\{1,\varepsilon\}$.
Because $\bar\varepsilon\leq\varepsilon$, the resulting algorithm remains $\eps$-DP.
Moreover, when $\varepsilon>1$, the first condition in \eqref{sha:eq:partial-conditions} already implies $\bar\varepsilon\gamma d=\gamma d\geq\gamma^2 d\geq C/\alpha^4\geq C/\alpha^2$, so the recovery guarantee of \cref{sha:prop:parameter-free-ideal} continues to hold at budget $\bar\varepsilon$.
Capping the budget at $1$ keeps the range of the log-density $\bar\varepsilon f_G^{\mathrm{emp}}(y)/8$ over $Q$ bounded by $O(n^2)$ (since $|s_G^{\mathrm{emp}}(X)|\leq\binom{n}{2}$), independently of large $\varepsilon$, preventing the runtime of logconcave sampling from growing polynomially in $\varepsilon$.
The algorithm computes one SDP optimal value, draws two Laplace samples, and, on acceptance, runs the same random-sign map, sketch sampler, convex decoding, and spectral rounding as in \cref{sha:sec:known-degree}.
All optimization problems and sampling domains have dimension polynomial in $n$, with $p=C_0n$ independent of $\alpha$, and the algorithm runs in time $\poly\bigl(n,1/\alpha,\log(1/\varepsilon)\bigr)$.

\begin{remark}[Dependence on the target error]
When the degree parameter $d$ is known, \cref{sha:prop:known-degree} achieves error $\alpha$ with failure probability $e^{-\Omega(n)}$ under $\gamma^2 d \gtrsim 1/\alpha^2$ and $\varepsilon\gamma d \gtrsim 1/\alpha$.
Removing knowledge of $d$ in \cref{thm:sbm-partial} increases these requirements by factors of $1/\alpha^2$ and $1/\alpha$, respectively, which we believe to be an artifact of our analysis and not necessary information-theoretically.
Indeed, the exponential-time $\eps$-DP mechanism of \cite[Appendix~C.3 and Remark~C.23]{chen2023private} achieves the same known-degree scaling for arbitrary community sizes, whereas \cref{thm:sbm-partial} runs in polynomial time without knowing $d$, $\gamma$, or the community sizes, at what appears to be the cost of this weaker dependence on $\alpha$.
Finally, for $\varepsilon \in (0, 1]$ and $1/n \le \alpha \le 0.02$, the lower bound of \cite[Theorem~C.22]{chen2023private} shows that achieving error $\alpha$ with failure probability $e^{-\Omega(n)}$ requires $\varepsilon\gamma d \gtrsim 1/\alpha$, even for balanced communities.
Therefore, our known-degree privacy condition has optimal dependence on $\alpha$, while our unknown-degree guarantee leaves a factor-$1/\alpha$ gap.
\end{remark}
\par\endgroup

\subsection{Limits of the exponential mechanism over the elliptope}
\label{sha:sec:elliptope-lower-bounds}

Recall from \cref{sec:sketchdecodeoverview} that lifting labelings to the $\binom n2$-dimensional elliptope $\cK$ gives a linear score on a convex domain, enabling efficient logconcave sampling, but forces a linear-degree requirement $d=\Omega(n)$ at constant privacy $\varepsilon$ and signal $\gamma$.
Specifically, the generic concave-score tail bound (\cref{lem:concave-em-tail} with $p=\binom n2$ and $\lambda=\varepsilon/2$) yields an $O(n^2/\varepsilon)$ upper bound on the score loss; even for \emph{weak recovery}, this bound must be at most $O(\gamma dn)$ so that the score loss does not swamp the $\Theta(\gamma dn)$ planted signal, which forces $\varepsilon\gamma d=\Omega(n)$ and hence $d=\Omega(n)$ for fixed $\varepsilon$ and $\gamma$.
(Equivalently, as noted in \cref{sec:sketchdecodeoverview} and proved in \cref{sha:lem:elliptope-volume}, high-correlation matrices only occupy an $e^{-\Omega(n^2)}$ fraction of $\cK$, whereas the exponential weight varies by at most $e^{O(\varepsilon nd)}$.)
One might suspect that this $d=\Omega(n)$ barrier is merely an artifact of our analysis---either because the $O(n^2/\varepsilon)$ score-loss bound is loose, or because a matrix sampled from the full-elliptope mechanism could still round via its leading eigenvector to a correlated labeling without high matrix correlation---and that an improved analysis would succeed at sublinear degree $d=o(n)$.

We show in this subsection that this barrier is inherent to the full-elliptope mechanism itself.
For every fixed $\varepsilon>0$ and every sublinear degree $d=o(n)$, rounding a leading eigenvector of a matrix sampled from the exponential mechanism over $\cK$ only achieves $O((1+\varepsilon^2 d)/n)=o(1)$ expected squared overlap and therefore fails even to achieve weak recovery (\cref{sha:prop:elliptope-overlap}).

Let $\mu$ be uniform on the elliptope $\cK$ with respect to Lebesgue measure on its $\binom n2$ off-diagonal entries.
Given a graph $G$ with adjacency matrix $A$ and public degree parameter $d$, the mechanism samples $X$ from the law $P_G$ defined by
\begin{equation}\label{sha:eq:full-elliptope-law}
  s_G(X)=\sum_{i<j}(A_{ij}-d/n)X_{ij}, \qquad \frac{dP_G}{d\mu}(X)=\frac{\exp(\varepsilon s_G(X)/2)}{\E_\mu\exp(\varepsilon s_G(X)/2)} \,.
\end{equation}

\begin{proposition}[Failure of weak recovery on the elliptope]\label{sha:prop:elliptope-overlap}
  There is an absolute constant $C$ such that, for all $n\ge2$, $\varepsilon>0$, $d>0$, $\gamma\in(0,1]$ with $n\ge d(1+\gamma)$, and every $x^*\in\{\pm1\}^n$, drawing $G\sim\operatorname{SBM}(d,\gamma,x^*)$, sampling $X\sim P_G$, and letting $\widehat x\in\{\pm1\}^n$ be the coordinate signs of a leading eigenvector of $X$ gives
  \begin{equation}\label{sha:eq:elliptope-overlap}
    \E_{G,X}\left[\frac{\iprod{\widehat x,x^*}^2}{n^2}\right]\le C\,\frac{1+\varepsilon^2d}{n} \,.
  \end{equation}
  In particular, for fixed $\varepsilon>0$ and $d=o(n)$, the misclassification error $\operatorname{err}(\widehat x,x^*)$ converges in probability to $1/2$, uniformly over planted labelings.
\end{proposition}

\begin{proof}
  Let $R=|\iprod{\widehat x,x^*}|/n$.
  Under $\mu$, conjugating $X$ by any diagonal sign matrix preserves its law and flips the corresponding coordinates of its leading eigenvector.
  Almost surely the leading eigenvalue is simple and the eigenvector has no zero coordinates.%
  The signs are therefore uniform up to a global sign, so Hoeffding's inequality for a sum of $n$ independent uniform signs gives $\mu(R\ge a)\le 2e^{-na^2/2}$ for $a\ge0$.
  We bound how much the exponential weight in \eqref{sha:eq:full-elliptope-law} can increase this probability.

  We fix $G$ and let $B$ be the symmetric matrix with $B_{ij}=A_{ij}-d/n$ for $i\ne j$ and $B_{ii}=0$.
  We set $m=n+1$ and draw independent uniform unit vectors $u_1,\ldots,u_n$ in $\R^m$.
  Their Gram matrix has law $\mu$, since in ambient dimension $m$ its density on $\cK$ is proportional to $(\det X)^{(m-n-1)/2}$ (see, e.g.,~\cite[p.~148, Eq.~(7)]{muirhead1982aspects}).
  Thus under $\mu$ the score $s_G(X)$ has the law of $\sum_{i<j}B_{ij}\iprod{u_i,u_j}$.
  Comparing the spherical moments (see, e.g.,~\cite[p.~148, Eq.~(6)]{muirhead1982aspects}) with the corresponding Gaussian moments gives $\E\exp(\iprod{h,u_i})\leq\exp(\norm{h}_2^2/(2m))$ for every fixed $h\in\R^m$.
  The right-hand side is the exponential moment of $\iprod{h,g_i}$ for $g_i\sim\cN(0,I_m/m)$.
  Conditional on all the other vectors, the score is an affine function of $u_i$, so replacing the $u_i$ one at a time by independent $g_i$ can only increase the exponential moment of the score.

  After these replacements, the score has the law of $\tfrac{1}{2m}\sum_{k=1}^m z_k^\top Bz_k$ for independent ${z_k\sim\cN(0,I_n)}$.
  Consequently, whenever $|t|\normf{B}\le m/2$, the Gaussian integral gives \begin{equation}\label{sha:eq:elliptope-moment} \log\E_\mu e^{t s_G(X)}\le -\frac m2\log\det(I_n-tB/m)\le\frac{t^2\normf{B}^2}{2m}. \end{equation}
  For the last inequality, we apply $-\log(1-z)\le z+z^2$ to each eigenvalue of $tB/m$ and use $\operatorname{tr}B=0$.
  By sign symmetry $\E_\mu s_G(X)=0$, so the denominator in \eqref{sha:eq:full-elliptope-law} is at least one by Jensen's inequality.
  If $\varepsilon\normf{B}\le m/2$, Cauchy--Schwarz and \eqref{sha:eq:elliptope-moment} now give
  \[ 
    P_G(R\ge a)
    \le \Paren{\mu(R\ge a)\,\E_\mu e^{\varepsilon s_G(X)}}^{1/2}
    \le \sqrt2\,\exp\left(\frac{\varepsilon^2\normf{B}^2}{4m}-\frac{na^2}{4}\right).
  \]
  Setting $L = \log\sqrt2 + \varepsilon^2\normf{B}^2/(4m) > 0$ and integrating $P_G(R^2 \ge u) \le \min\{1, e^{L - nu/4}\}$ over $[0, 4L/n]$ and $[4L/n, \infty)$ gives
  \[
    \E[R^2 \mid G]
    \le \frac{4L}{n} + \frac{4}{n}
    \le \frac{6}{n} + \frac{\varepsilon^2\normf{B}^2}{n^2} \,,
  \]
  using $4(\log\sqrt2 + 1) < 6$ and $m = n+1 > n$.
  Otherwise, if $\varepsilon\normf{B} > m/2$, then $R^2 \le 1 < 4\varepsilon^2\normf{B}^2/n^2$.
  In either case, $\E[R^2 \mid G] \le 6/n + 4\varepsilon^2\normf{B}^2/n^2$.
  Finally, \eqref{eq:sbm} and $d \le n$ give $\E B_{ij}^2 \le \E A_{ij} + (d/n)^2 \le 3d/n$ for $i \ne j$, hence $\E\normf{B}^2 \le 3nd$.
  Averaging the conditional bound yields \eqref{sha:eq:elliptope-overlap} (with $C = 12$), and convergence in probability follows from Markov's inequality applied to $R^2$ together with $\operatorname{err}(\widehat x, x^*) = (1 - R)/2$.
\end{proof}

\begin{lemma}[Mass of high-correlation matrices on the elliptope]\label{sha:lem:elliptope-volume}
  For all $n\ge2$, $c\in(0,1]$, and $x^*\in\{\pm1\}^n$, the set $S_c=\{X\in\cK:(x^*)^\top Xx^*\ge cn^2\}$ satisfies
  \begin{equation}\label{sha:eq:elliptope-volume}
    \mu(S_c)\le\exp\left(-\frac{c}{4}n^2+\frac{3}{8}n\right) \,.
  \end{equation}
  Moreover, for every $\varepsilon>0$, $d>0$, and $\gamma\in(0,1]$ with $n\ge d(1+\gamma)$, if $G\sim\operatorname{SBM}(d,\gamma,x^*)$, then with probability at least $1-e^{-n}$ over $G$,
  \begin{equation}\label{sha:eq:elliptope-mass}
    P_G(S_c)\le\exp\left(-\frac{c}{4}n^2+\Bigl(\frac{3}{8}+5\varepsilon(d+1)\Bigr)n\right) \,.
  \end{equation}
  In particular, for fixed $c\in(0,1]$, fixed $\varepsilon>0$, and $d=o(n)$, the full-elliptope mechanism assigns $S_c$ probability at most $e^{-\Omega_c(n^2)}$ with probability at least $1-e^{-n}$ over $G$.
\end{lemma}

\begin{proof}
  Let $B = x^*(x^*)^\top - I_n$.
  Then $B$ is symmetric with zero diagonal, $\normf{B} = \sqrt{n(n-1)} < n$, and
  \[
    \sum_{i<j} B_{ij} X_{ij} = \frac{1}{2}\bigl((x^*)^\top X x^* - n\bigr) \,.
  \]
  The spherical-to-Gaussian argument proving \eqref{sha:eq:elliptope-moment} applies to $\sum_{i<j} B_{ij} X_{ij}$; taking $t = 1/2$ (so $t\normf{B} < (n+1)/2$) yields
  \[
    \log\E_\mu\exp\left(\frac{1}{4}\bigl((x^*)^\top Xx^*-n\bigr)\right)
    \le\frac{(1/2)^2 n(n-1)}{2(n+1)}
    <\frac{n}{8} \,.
  \]
  Markov's inequality therefore gives
  \[
    \mu(S_c)
    \le\exp\left(\frac{n}{8}-\frac{1}{4}(cn^2-n)\right)
    =\exp\left(-\frac{c}{4}n^2+\frac{3}{8}n\right) \,,
  \]
  proving \eqref{sha:eq:elliptope-volume}.

  For any graph $G$ with $\abs{E(G)}$ edges, every $X\in\cK$ satisfies $\abs{X_{ij}}\le1$, so $s_G(X)\le\abs{E(G)}+dn/2$.
  As noted in the proof of \cref{sha:prop:elliptope-overlap}, sign symmetry gives $\E_\mu s_G(X)=0$ and hence $\E_\mu e^{\varepsilon s_G(X)/2}\ge1$ by Jensen's inequality.
  Thus
  \[
    P_G(S_c)
    \le\exp\left(\frac{\varepsilon}{2}\Bigl(\abs{E(G)}+\frac{dn}{2}\Bigr)\right)\mu(S_c) \,.
  \]
  For $G\sim\operatorname{SBM}(d,\gamma,x^*)$, the edge count $\abs{E(G)}$ is a sum of independent Bernoulli random variables with mean $\nu=\sum_{i<j}\frac{d}{n}(1+\gamma x_i^*x_j^*)<dn$.
  Setting $M=8(d+1)n$, we have $e\nu/M<e/8<e^{-1}$, so the multiplicative Chernoff bound gives $\Pr[\abs{E(G)}\ge M]\le(e\nu/M)^M<e^{-M}<e^{-n}$.
  On the complementary event $\abs{E(G)}<M$, we have $\frac{\varepsilon}{2}(\abs{E(G)}+dn/2)<5\varepsilon(d+1)n$, which combines with \eqref{sha:eq:elliptope-volume} to give \eqref{sha:eq:elliptope-mass}.
\end{proof}

\begingroup
\subsection{Deferred proofs}
\label{sha:sec:noise-proof}\label{sha:sec:deferred-proofs}

In this subsection, we present the proof of the uniform noise bound (\cref{sha:lem:concentration}).

\restatelemma{sha:lem:concentration}

\begin{proof}[Proof of \cref{sha:lem:concentration}]
Recall that $W_{ij}=A_{ij}-\E A_{ij}$ for $i\neq j$, where $\E A_{ij}=\frac dn(1+\gamma x_i^*x_j^*)$, and that $W_{ii}=0$.
Recall also that $T_G=\max_{X\in\cK}\bigl|\sum_{i<j}W_{ij}X_{ij}\bigr|$.
We fix $s,t\in\{\pm 1\}^n$.
Since $W$ is symmetric with zero diagonal, we have
\[
  \sum_{i,j}W_{ij}s_it_j=\sum_{i<j}W_{ij}(s_it_j+s_jt_i).
\]
The right-hand side is a sum of independent centered random variables, each of absolute value at most two.
Since $\E A_{ij}\leq(1+\gamma)d/n\leq2d/n$, the total variance of this sum is at most
\[
  4\sum_{i<j}\E A_{ij}\leq4d(n-1)\leq4dn.
\]
By Bernstein's inequality, for every $u>0$,
\[
  \Pr\Bigl[\Bigl|\sum_{i,j}W_{ij}s_it_j\Bigr|\geq u\Bigr]
  \leq2\exp\Bigl(-\frac{u^2}{8dn+4u/3}\Bigr).
\]
We take $u=n(2\sqrt{6d}+4)$.
A direct computation shows that $u^2-3n(8dn+4u/3)=8n^2\sqrt{6d}\geq0$.
Therefore, $u^2/(8dn+4u/3)\geq3n$.
A union bound over the $4^n$ pairs $(s,t)$ shows that, with probability at least $1-2e^{-(3-\log4)n}$,
\[
  \max_{s,t\in\{\pm 1\}^n}\Bigl|\sum_{i,j}W_{ij}s_it_j\Bigr|\leq n(2\sqrt{6d}+4).
\]
Every $X\in\cK$ is the Gram matrix of $n$ unit vectors, since $X\succeq0$ and $X_{ii}=1$.
By the real Grothendieck inequality with constant $K_{\mathrm G}<1.8$ \cite{pisier2011grothendieck}, we have
\[
  2T_G=\max_{X\in\cK}\Bigl|\sum_{i,j}W_{ij}X_{ij}\Bigr|
  \leq K_{\mathrm G}\max_{s,t\in\{\pm 1\}^n}\Bigl|\sum_{i,j}W_{ij}s_it_j\Bigr|.
\]
The equality follows from the symmetry of $W$ and $X$ together with $W_{ii}=0$.
On the high-probability event $\max_{s,t\in\{\pm 1\}^n}\bigl|\sum_{i,j}W_{ij}s_it_j\bigr|\leq n(2\sqrt{6d}+4)$, we obtain $T_G\leq1.8\,n(\sqrt{6d}+2)$.
In particular, if $d\geq1$, then $2\leq2\sqrt d$, and this bound is at most $1.8(\sqrt6+2)\,n\sqrt d<9n\sqrt d$.
\end{proof}

\par\endgroup

\section{Private Weak Recovery above the Kesten--Stigum Threshold}
\label{sec:sbm-ks}

In this section, we prove \cref{thm:weak-recovery-ks}, which states that for any fixed privacy parameter $\eps > 0$ and any fixed parameters $d > 0$ and $\gamma \in (0, 1)$ above the Kesten--Stigum threshold ($\gamma^2 d > 1$), there is an $\eps$-DP algorithm that achieves weak recovery.

\restatetheorem{thm:weak-recovery-ks}

\begin{remark}[Nearly balanced communities]\label{ks:rem:nearly-balanced}
For even $n \ge n_0$, the same algorithm achieves weak recovery with exponentially small failure probability whenever $\abs{\sum_i x_i^*} \le \delta n$ for a sufficiently small constant $\delta > 0$ depending only on $d,\gamma,\eps$.
Fix such a labeling $x^*$ and flip $k = \frac12\abs{\sum_i x_i^*}$ majority labels to obtain a balanced labeling $y$.
On a graph drawn with planted labeling $y$, \cref{thm:weak-recovery-ks} guarantees that the output has normalized absolute overlap at least $c_0$ with $y$ except with probability at most $e^{-c_1 n}$.
We now change the planted labeling to $x^*$ while continuing to measure overlap with $y$.
This keeps the failure event fixed, so we can apply group privacy to bound how much its probability increases.
Each edge change costs a factor of at most $e^\eps$.
We couple the two graphs so that the cumulative factor is at most $e^{c_1 n/2}$ except with exponentially small probability.
Thus, even on a graph planted with $x^*$, the probability that the output has overlap less than $c_0$ with $y$ remains exponentially small.
Finally, since $y$ differs from $x^*$ on only $k$ vertices, replacing $y$ by $x^*$ in the overlap costs at most $2k/n$.

To couple $G_x \sim \operatorname{SBM}(d,\gamma,x^*)$ and $G_y \sim \operatorname{SBM}(d,\gamma,y)$, draw an independent uniform random variable on $[0,1]$ for each vertex pair and include the edge in each graph if the draw is below its edge probability.
Only the $k(n-k)$ pairs with exactly one flipped endpoint have different edge probabilities, so the number $H$ of edges on which the graphs differ has distribution $\operatorname{Bin}(k(n-k),2\gamma d/n)$.
Choose $\delta \le c_0/4$ sufficiently small that $\eps\gamma d\delta \le c_1/4$.
Since $\E[H] \le \gamma d\delta n$, a Chernoff bound gives $\Pr[\eps H > c_1 n/2] \le e^{-\Omega(n)}$.

Let $\cA$ be the algorithm of \cref{thm:weak-recovery-ks} and consider the failure event $F_y = \{\widehat x \in \{\pm1\}^n : \abs{\iprod{\widehat x,y}} < c_0 n\}$.
Applying group privacy to each coupled pair with $\eps H \le c_1 n/2$ and averaging, we obtain \[ \Pr[\cA(G_x) \in F_y] \le e^{c_1 n/2}\Pr[\cA(G_y) \in F_y] + \Pr[\eps H > c_1 n/2] \le e^{-\Omega(n)}, \] where the last inequality uses $\Pr[\cA(G_y) \in F_y] \le e^{-c_1 n}$ from~\cref{thm:weak-recovery-ks} and the Chernoff bound above.
Replacing $y$ by $x^*$ changes the normalized absolute overlap by at most $2k/n \le \delta$, so the overlap with $x^*$ is at least $c_0 - \delta \ge c_0/2 > \delta$ except with exponentially small probability.

For odd $n$, we delete vertex $n$ and let $n'=n-1$.
We run the same algorithm of \cref{thm:weak-recovery-ks} on the subgraph induced by the remaining $n'$ vertices, keeping the public parameters $d,\gamma,\eps$ unchanged.
We extend the resulting labeling by assigning vertex $n$ the label $+1$.
This preserves $\eps$-DP since deleting a fixed vertex maps neighboring graphs to identical or neighboring graphs.
If $\abs{\sum_{i=1}^n x_i^*} \le \delta n/2$, then $\abs{\sum_{i=1}^{n'} x_i^*} \le \delta n/2+1 \le \delta n'$ for all sufficiently large $n$.

The remaining labels therefore satisfy the near-balance condition for the even case.
Let $P_p$ denote the law of the SBM on $n'$ vertices with these labels and parameters $d,\gamma$, and let $P_q$ denote the law of the induced graph.
Deleting vertex $n$ leaves the probabilities of the remaining edges unchanged.
Thus, under $P_q$, the degree parameter changes from $d$ to $d\,n'/n=(1-1/n)d$, while the bias parameter remains $\gamma$.
For $i<j<n$, the edge probabilities under $P_p$ and $P_q$ are respectively
\[
  p_{ij}=\tfrac{d}{n'} (1+\gamma x_i^*x_j^*)
  \qquad\text{and}\qquad
  q_{ij}=\tfrac{d}{n}(1+\gamma x_i^*x_j^*) = \left(1-\tfrac1n\right)p_{ij} \,.
\]

To transfer the recovery guarantee from $P_p$ to $P_q$, we show that every graph $G$ is at most $e^{2d}$ times as likely under $P_q$ as under $P_p$.
By independence of the edges, the likelihood ratio $P_q(G)/P_p(G)$ is a product over all vertex pairs.
Each edge of $G$ contributes a factor $q_{ij}/p_{ij} \le 1$, while each missing edge contributes a factor \[ \frac{1-q_{ij}}{1-p_{ij}} = 1+\frac{p_{ij}}{n(1-p_{ij})} \le 1+\frac{4d}{n(n-1)}, \] since $p_{ij}\le 2d/(n-1)\le 1/2$ for all sufficiently large $n$.
There are at most $\binom{n-1}{2}$ missing edges, so \[ \frac{P_q(G)}{P_p(G)} \le \left(1+\frac{4d}{n(n-1)}\right)^{\binom{n-1}{2}} \le e^{2d}. \]

For each fixed graph $G$, let $f(G)$ be the probability over the randomness of $\cA$ that its output on $G$ has normalized absolute overlap less than $c_0/2$ with the remaining labels.
Averaging over the input graph gives \[ \sum_G P_q(G)f(G) \le e^{2d}\sum_G P_p(G)f(G) \le e^{2d}e^{-\Omega(n')} = e^{-\Omega(n)}, \] where the second inequality follows from the recovery guarantee for nearly balanced communities on an even number of vertices proved above.
The last equality uses that $n'=n-1$ and $d$ is fixed.
Adding back vertex $n$ changes the normalized absolute overlap by at most $2/n$, so on the success event the overlap with $x^*$ is at least $c_0/2-2/n \ge c_0/4 > \delta/2$ for all sufficiently large $n$.
Thus, setting $\delta' = \delta/2$, the guarantee holds for all sufficiently large $n$ (even or odd) and every planted labeling satisfying $\abs{\sum_{i=1}^n x_i^*} \le \delta' n$, with overlap at least $c_0/4 > \delta'$.

Finally, if the planted labels are independent uniform signs, Hoeffding's inequality gives $\Pr[\abs{\sum_{i=1}^n x_i^*} > \delta n/2] \le 2e^{-\delta^2 n/8}$, so the guarantee holds for both even and odd $n$.
\end{remark}

\paragraph{Organization.}
In \cref{sec:ks-constant-privacy}, we construct the Bethe--Hessian certificate matrix and a penalized SDP, and use them to obtain a polynomial-time weak-recovery algorithm with a fixed constant privacy parameter $\eps_0 = \eps_0(\gamma, d)$. Combining this mechanism with the privacy amplification method of \cref{sec:priv-amp} gives an information-theoretic algorithm for every $\eps > 0$. In \cref{sec:sbm-ks-efficient}, we build a strongly concave latent score from the same penalized SDP and implement smoothing and flattening in polynomial time, proving \cref{thm:weak-recovery-ks}.
Finally, in \cref{ks:sec:quadratic-failure}, we show that for a reasonable matrix $M$, the one-shot exponential mechanism with score $x^\top M x$ over $\signs^n$ fails to achieve weak recovery at sufficiently small fixed privacy parameters, providing evidence for the necessity of the privacy amplification technique.
In \cref{sec:ks-deferred}, we present the deferred proofs for this section.

\subsection{Weak Recovery with Constant Privacy}
\label{sec:ks-constant-privacy}

We first construct an efficient weak recovery algorithm above the Kesten--Stigum threshold with a privacy parameter $\eps_0 = \eps_0(\gamma, d)$.

\begin{theorem}[Private weak recovery above the Kesten--Stigum threshold with constant privacy]
  \label{thm:ks-constant-privacy}
  Fix public constants $d > 0$ and $\gamma \in (0, 1)$ satisfying $\gamma^2 d > 1$.
  There exist constants $\eps_0, c_0, c_1 > 0$ and a positive integer $n_0$, all depending only on $d$ and $\gamma$, and an $\eps_0$-edge-DP algorithm that, given an $n$-vertex graph, outputs $\widehat{x} \in \{-1, 1\}^n$ with the following guarantee.
  For every even $n \ge n_0$ and every balanced labeling $x^* \in \{-1, 1\}^n$ (i.e., $\sum_{i=1}^n x_i^* = 0$), on input $G \sim \operatorname{SBM}(d, \gamma, x^*)$,
  \[
    \Pr\bigl[\tfrac{1}{n}\abs{\iprod{\widehat{x}, x^*}} \ge c_0\bigr] \ge 1 - e^{-c_1 n} \,.
  \]
  The algorithm runs in time polynomial in $n$.
  The degree and coefficients of the polynomial may depend only on $d$ and $\gamma$.
\end{theorem}

To prove \cref{thm:ks-constant-privacy}, we follow the sketch-and-decode paradigm of \cref{sad:section}.
We first construct a low-sensitivity matrix $Q_G$ based on the Bethe--Hessian that captures the community signal down to the Kesten--Stigum threshold (\cref{bhc:prop:certificate}), and then apply sketch-and-decode to a diagonally penalized SDP with objective matrix $Q_G$.
We outline the construction of $Q_G$ below and defer its explicit formulas and formal proof to \cref{bhc:sec:certificate}.

\paragraph{The Bethe--Hessian certificate.}
Our goal is to obtain an SDP relaxation that achieves weak recovery anywhere above the Kesten--Stigum threshold $\gamma^2 d > 1$.
As noted in the technical overview, the centered adjacency matrix is not sufficient near the Kesten--Stigum threshold. Specifically, in the sparse constant-degree regime, high-degree vertices create spurious large eigenvalues that break adjacency-based spectral methods, while centered-adjacency SDPs are only known to work when $\gamma^2 d$ exceeds a sufficiently large constant~\cite{MR3520025-Guedon16} and approach the Kesten--Stigum threshold only as $d \to \infty$~\cite{montanari2016semidefinite}.
We therefore start from the rescaled Bethe--Hessian matrix of Saade, Krzakala, and Zdeborov{\'a}~\cite{saade2014spectral},\footnote{$\mathcal H_G(t)$ is $t^2$ times the Bethe--Hessian at parameter $1 / t$ in~\cite[Eq.~(2)]{saade2014spectral}.}
\[
  \mathcal H_G(t) = I - t\,\operatorname{Adj}(G) + t^2 (D_G - I),
\]
where $\operatorname{Adj}(G)$ and $D_G$ are the adjacency and degree matrices of $G$.
The degree-dependent diagonal term $t^2(D_G - I)$ penalizes vectors concentrated on high-degree vertices and suppresses the spurious eigenvalues.
For any $t \in (1/(d\gamma), 1/\sqrt d)$ (an interval that is nonempty precisely when $\gamma^2 d > 1$), the nonbacktracking spectral bounds of~\cite{bordenave2015nonbacktracking}, together with the Ihara--Bass argument of~\cite[Lemma~5.4]{mohanty2024robustrecovery}, imply that $-\mathcal H_G(t)$ has at most two positive eigenvalues on a typical SBM graph. Roughly speaking, the two eigendirections corresponding to these eigenvalues are an uninformative direction correlated with the all-ones vector, and an informative direction correlated with the planted labels $x^*$.

Non-privately, nonbacktracking spectral methods~\cite{bordenave2015nonbacktracking} already achieve weak recovery down to the threshold, and~\cite{saade2014spectral} proposed a spectral method based on the positive eigenvectors of $-\mathcal H_G(t)$.
Privately, however, eigenvectors do not admit worst-case edge-sensitivity bounds, because on arbitrary graphs with a small spectral gap, a single edge change can change an eigenvector arbitrarily.
Instead, we want to build a symmetric matrix $Q_G$ for an SDP maximizing $\iprod{Q_G, X}$ over trace-one positive semidefinite matrices with bounded entries $\abs{X_{ij}} = O(1/n)$.
For any matrix $M$, let $\norm{M}_{\infty \to \infty} = \max_i \sum_j \abs{M_{ij}}$ denote its maximum absolute row sum and $\norm{M}_{1,1} = \sum_{i,j} \abs{M_{ij}}$ its entrywise $\ell_1$ norm.
If $Q_G$ has entrywise edge sensitivity $\norm{Q_G - Q_{G'}}_{1,1} \le L$, then $\iprod{Q_G, X}$ has edge sensitivity $O(1/n)$ on \emph{every} pair of neighboring graphs.
Moreover, if $Q_G$ satisfies $\lambda_2(Q_G) \le 0$ (so it has at most one positive eigenvalue $\lambda_1$, with unit eigenvector $u$), a positive planted score $(v^*)^\top Q_G v^* \ge \eta > 0$ for $v^* = x^*/\sqrt n$, and bounded row sums $\norm{Q_G}_{\infty \to \infty} \le K$, then
\[
  \eta \le (v^*)^\top Q_G v^* \le \lambda_1 \iprod{u, v^*}^2 \le \norm{Q_G}_{\infty \to \infty} \iprod{u, v^*}^2 \le K \iprod{u, v^*}^2,
\]
forcing the top direction $u$ (and, by the same argument applied to the diagonally penalized SDP defined below, the SDP optimizer) to have constant correlation with $v^*$.

We turn $-\mathcal H_G(t)$ into such a matrix $Q_G$ in three steps.
\begin{enumerate}
  \item \emph{Bounded row sums via degree truncation.} The row sums of $-\mathcal H_G(t)$ grow with vertex degrees. We therefore delete edges incident to vertices of degree exceeding a constant cutoff $B$, obtaining a truncated matrix $H_G$ that retains at most two positive eigenvalues on typical SBM graphs while satisfying constant row-sum and $\ell_{1,1}$ edge-sensitivity bounds on every graph.
  \item \emph{Positive planted score via walk filtering.} Near the threshold, $(v^*)^\top H_G v^*$ can be negative because $v^*$ has a large component in the negative eigenspace of $H_G$. Following~\cite{mohanty2024robustrecovery}, we conjugate $H_G$ by the matrix $W_G$ counting fixed-length nonbacktracking walks in the truncated graph, which amplifies the planted signal relative to noise whenever $\gamma^2 d > 1$ without increasing the number of positive eigenvalues or breaking the row-sum and edge-sensitivity bounds.
  \item \emph{Removing the second positive eigenvalue stably.} Even after filtering, $W_G H_G W_G$ can have two positive eigenvalues, and projecting out an eigenvector would break worst-case sensitivity. Instead, working on $H_G$ prior to conjugating by $W_G$, we apply a constant number of steps of shifted power iteration to $\mathbf 1 / \sqrt n$ to obtain a low-sensitivity vector $w_G$ with $q_G = w_G^\top H_G w_G = \Omega(1)$ on typical graphs. We then deflate one positive eigenvalue of $H_G$ via a rank-one Schur-complement subtraction---flooring the denominator by a positive constant so the ratio remains well-behaved on arbitrary graphs---and conjugate the result by $W_G$. Community-exchange symmetry ensures that this deflation removes at most $o(1)$ of the planted score for balanced labelings.
\end{enumerate}
The proposition below summarizes the resulting matrix $Q_G$ and its guarantees.

\begin{proposition}[Bethe--Hessian certificate]
\torestate{\label{bhc:prop:certificate}
  Fix public constants $d > 0$ and $\gamma \in (0, 1)$ satisfying $\gamma^2 d > 1$.
  There exist constants $K, L, \eta > 0$, depending only on $d$ and $\gamma$, and a deterministic algorithm that, given an $n$-vertex graph $G$, outputs a symmetric matrix $Q_G \in \R^{n \times n}$ with the following properties.
  For every $n$-vertex graph $G$ and every neighboring pair $G \sim G'$,
  \begin{equation}\label{bhc:eq:certificate-bounds}
    \norm{Q_G}_{\infty \to \infty} \le K,
    \qquad
    \norm{Q_G - Q_{G'}}_{1,1} \le L.
  \end{equation}
  Moreover, for even $n$ and every balanced labeling $x^* \in \{-1, 1\}^n$, a graph $G \sim \operatorname{SBM}(d, \gamma, x^*)$ satisfies
  \begin{equation}\label{bhc:eq:certificate-event}
    \lambda_2(Q_G) \le 0,
    \qquad
    \tfrac{1}{n} (x^*)^\top Q_G x^* \ge \eta
  \end{equation}
  with probability $1 - o(1)$ as $n \to \infty$, uniformly over $x^*$.
  The algorithm runs in time polynomial in $n$; the degree and coefficients of the polynomial may depend only on $d$ and $\gamma$.
}
\end{proposition}

With \cref{bhc:prop:certificate} in hand, we now present the $\eps_0$-DP algorithm.

\paragraph{Algorithm.}

For $n < n_0$, we output independent uniform signs.
For $n \ge n_0$, we perform the following steps:

\begin{enumerate}
  \item \textbf{Construct the Bethe--Hessian certificate.}
  Let $K, L, \eta > 0$ be the constants from \cref{bhc:prop:certificate}.
  We run the deterministic polynomial-time algorithm of \cref{bhc:prop:certificate} on $G$ to obtain the symmetric matrix $Q_G$, which satisfies \eqref{bhc:eq:certificate-bounds} on every graph and \eqref{bhc:eq:certificate-event} with probability $1 - o(1)$ under the balanced SBM.

  \item \textbf{Define the penalized SDP.}
  We set $\Gamma := 2 + 4K / \eta$ and define
  \begin{equation}\label{bh:eq:penalized-sdp}
    \begin{aligned}
      \mathcal K &= \Set{X \succeq 0 : \Tr(X) = 1,\ X_{ii} \le \Gamma / n \text{ for every } i \in [n]}, \\
      s_G(X) &= \iprod{Q_G, X} - \frac{\eta n}{4} \sum_{i=1}^n X_{ii}^2,
      \qquad V_G = \max_{X \in \mathcal K} s_G(X).
    \end{aligned}
  \end{equation}
  The diagonal cap $X_{ii} \le \Gamma / n$ forces every entry of $X \in \mathcal K$ to satisfy $\abs{X_{ij}} \le \sqrt{X_{ii} X_{jj}} \le \Gamma / n$, ensuring $O(1/n)$ edge sensitivity on every graph. Every $X \in \mathcal K$ is positive semidefinite with trace one, so its diagonal $(X_{11}, \ldots, X_{nn})$ forms a probability distribution on $[n]$. The quadratic term $\sum_{i=1}^n X_{ii}^2$ penalizes the collision probability (equivalently, encouraging large R\'enyi-$2$ entropy) so that on typical graphs the optimizer spreads its mass across vertices, automatically satisfies the diagonal cap, and remains rank-one.
  Setting $\rho := \sqrt{\eta / (2K)}$, we show below that on the event of \eqref{bhc:eq:certificate-event}, the unique optimizer of this SDP is $w w^\top$ for a unit vector $w$ satisfying
  \begin{equation}\label{bh:eq:rank-one-gap}
    \abs{\iprod{w, v^*}}^2 \ge \rho^2,
    \qquad
    V_G - s_G(X) \ge \frac{\eta}{2} (1 - w^\top X w)
    \quad (X \in \mathcal K).
  \end{equation}

  \item \textbf{Privately sample a sketch.}
  For a sufficiently large constant $C_{\scrA}$ depending only on $d$ and $\gamma$, let $m = \lceil C_{\scrA} n \rceil = O(n)$ be the sketch dimension.
  Let $\scrA$ be a graph-independent linear map from real symmetric $n \times n$ matrices to $\R^m$.
  Define its coordinates using independent uniform signs $\xi_{kij}$:
  \[
    \scrA(X)_k = \frac{1}{\sqrt m} \sum_{i,j=1}^n \xi_{kij} X_{ij},
    \qquad k \in [m].
  \]
  For sufficiently large $n \ge n_0$, the map $\scrA$ satisfies RIP at rank $2$ with constant $\delta = \rho^2 / 4096$, except with probability at most $e^{-n}$~\cite[Theorem~2.3]{candes2011tight}.
  This means that the following inequalities hold for every symmetric matrix $H$ of rank at most two:
  \begin{equation}\label{bh:eq:rip}
    (1 - \delta) \norm{H}_F^2 \le \norm{\scrA(H)}_2^2 \le (1 + \delta) \norm{H}_F^2.
  \end{equation}
  On the fixed box $\mathcal Z = [-2, 2]^m$, we assign a sketch $z$ the score
  \begin{equation}\label{bh:eq:sketch-score}
    F_G(z) = \max_{X \in \mathcal K} \Set{s_G(X) - \norm{\scrA(X) - z}_2}.
  \end{equation}
  A high score requires both a nearly optimal SDP matrix and a small sketch residual.
  For a sufficiently large constant $\beta_0 > 0$ (chosen explicitly below), we sample $Z \in \mathcal Z$ from the exponential mechanism~\cite{mcsherry2007mechanism} with density
  \begin{equation}\label{bh:eq:sketch-density}
    p_G(z) = \frac{\exp(\beta_0 n F_G(z))}{\int_{\mathcal Z} \exp(\beta_0 n F_G(y)) \, dy},
    \qquad z \in \mathcal Z.
  \end{equation}
  The objective maximized in \eqref{bh:eq:sketch-score} is jointly concave in $(X, z)$, making the score $F_G$ concave on the convex box $\mathcal Z$ (and $1$-Lipschitz on every graph and every map outcome); hence $p_G$ is a log-concave density.

  \item \textbf{Decode and round.}
  Let $\scrA^*$ be the adjoint of $\scrA$ from $\R^m$ to the space of real symmetric $n \times n$ matrices with respect to the Frobenius inner product, given explicitly by $\scrA^*(z) = \frac{1}{\sqrt m} \sum_{k=1}^m z_k \frac{\Xi_k + \Xi_k^\top}{2}$ where $(\Xi_k)_{ij} = \xi_{kij}$.
  We compute a unit eigenvector $u$ corresponding to the largest eigenvalue of the symmetric matrix $\scrA^*(Z)$ (resolving ties and choosing the sign of $u$ by a fixed rule), set $b_i := \max\{-1, \min\{1, \rho \sqrt n\, u_i / 4\}\}$, and independently for each $i \in [n]$ output a sign $\hat x_i \in \{\pm 1\}$ with
  \begin{equation}\label{bh:eq:rounding}
    \Pr(\hat x_i = 1 \mid u) = \frac{1 + b_i}{2},
    \qquad
    \Pr(\hat x_i = -1 \mid u) = \frac{1 - b_i}{2}.
  \end{equation}
  Both decoding and rounding depend only on $\scrA$ and $Z$.
\end{enumerate}

\paragraph{Privacy analysis.}
For $n < n_0$, the algorithm outputs graph-independent uniform signs and is therefore $0$-DP.
For $n \ge n_0$, we already noted in Step~2 that every $X \in \mathcal K$ satisfies $\abs{X_{ij}} \le \Gamma / n$ for all $i, j \in [n]$.
Comparing the same feasible matrix $X \in \mathcal K$ on neighboring graphs $G \sim G'$ and using $\norm{Q_G - Q_{G'}}_{1,1} \le L$ from \cref{bhc:prop:certificate}, we obtain
\[
  \abs{s_G(X) - s_{G'}(X)}
  = \abs{\iprod{Q_G - Q_{G'}, X}}
  \le \frac{\Gamma}{n} \norm{Q_G - Q_{G'}}_{1,1}
  \le \frac{\Gamma L}{n},
  \qquad\text{and hence}\qquad
  \abs{F_G(z) - F_{G'}(z)} \le \frac{\Gamma L}{n}
\]
for every $z \in \mathcal Z$, every neighboring pair $G \sim G'$, and every realization of $\scrA$.

Setting $\eps_0 := 4 \beta_0 \Gamma L$, the exponential mechanism in \eqref{bh:eq:sketch-density} is $(\eps_0 / 2)$-DP (since its score sensitivity is $\Gamma L / n$ and inverse temperature is $\beta_0 n$). Moreover, $\scrA$ is graph-independent and Step~4 only depends on $\scrA$ and $Z$, so post-processing preserves $(\eps_0 / 2)$-DP for exact sampling on every graph (leaving budget $\eps_0 / 2$ for the finite-time sampling repair below).

\paragraph{SDP geometry.}
We now establish \eqref{bh:eq:rank-one-gap} assuming the certificate event of \eqref{bhc:eq:certificate-event} holds.

\emph{Rank-one structure of the relaxed optimizer.}
We first maximize $s_G$ over the relaxed set $\mathcal S := \{Y \succeq 0 : \Tr(Y) = 1\}$, omitting the diagonal cap.
Let $X \in \mathcal S$ be an optimizer, and let $\operatorname{diag}(X_{11}, \ldots, X_{nn})$ be the diagonal matrix with the same diagonal as $X$.
The gradient of $s_G$ at $X$ is
\[
  M := Q_G - \frac{\eta n}{2} \operatorname{diag}(X_{11}, \ldots, X_{nn}).
\]
Since $(v_i^*)^2 = 1/n$ and $\Tr(X) = 1$, we have $(v^*)^\top M v^* = (v^*)^\top Q_G v^* - \frac{\eta}{2} \ge \eta / 2 > 0$.
Meanwhile, $X_{ii} \ge 0$ gives $M \preceq Q_G$, so $\lambda_2(M) \le \lambda_2(Q_G) \le 0$ while $\lambda_1(M) \ge (v^*)^\top M v^* \ge \eta / 2 > 0$.
By first-order optimality for the concave objective $s_G$ over $\mathcal S$, $X$ maximizes $\iprod{M, Y}$ over $Y \in \mathcal S$.
The largest eigenvalue $\lambda_1(M) > 0$ is the unique positive eigenvalue of $M$ (with multiplicity one), so we must have $X = w w^\top$, where $w$ is a unit eigenvector of $M$ for $\lambda_1(M)$.

\emph{Automatic satisfaction of the diagonal cap.}
To check that $X = w w^\top$ automatically satisfies the diagonal cap, we pick a coordinate $i \in [n]$ attaining $\abs{w_i} = \norm{w}_\infty > 0$.
The $i$-th coordinate of the eigenvector equation $M w = \lambda_1(M) w$ reads $(Q_G w)_i - \frac{\eta n}{2} w_i^3 = \lambda_1(M) w_i$.
Using $\abs{(Q_G w)_i} \le \norm{Q_G}_{\infty \to \infty} \norm{w}_\infty \le K \abs{w_i}$ and dividing by $\abs{w_i}$, we obtain
\[
  \frac{\eta n}{2} \norm{w}_\infty^2 \le K - \lambda_1(M) < K.
\]
Hence $n w_j^2 < 2K / \eta < \Gamma$ for every $j \in [n]$, so $X = w w^\top$ lies in $\mathcal K$ and maximizes $s_G$ over $\mathcal K$.

\emph{Planted correlation and objective gap.}
Since $\lambda_1(M) < K$ and all remaining eigenvalues of $M$ are nonpositive, we have
\[
  \frac{\eta}{2} \le (v^*)^\top M v^* \le \lambda_1(M) \abs{\iprod{w, v^*}}^2 \le K \abs{\iprod{w, v^*}}^2,
\]
giving $\abs{\iprod{w, v^*}}^2 \ge \eta / (2K) = \rho^2$.
Finally, for every $Y \in \mathcal K$, using $w_i^4 - Y_{ii}^2 = 2 w_i^2 (w_i^2 - Y_{ii}) - (Y_{ii} - w_i^2)^2$ to expand the diagonal penalty around $X = w w^\top$ gives
\[
  V_G - s_G(Y)
  = \iprod{M, w w^\top - Y} + \frac{\eta n}{4} \sum_{i=1}^n (Y_{ii} - w_i^2)^2
  \ge \lambda_1(M) (1 - w^\top Y w)
  \ge \frac{\eta}{2} (1 - w^\top Y w),
\]
where the first inequality drops the nonnegative quadratic term and uses that all eigenvalues of $M$ on $w^\perp$ are nonpositive.
This proves \eqref{bh:eq:rank-one-gap} and uniqueness, since any $Y \in \mathcal K$ with $w^\top Y w = 1$ must equal $w w^\top$.

\paragraph{Utility analysis.}
We fix a balanced planted vector $x^* \in \{\pm 1\}^n$ (with $v^* = x^* / \sqrt n$) and draw $G \sim \operatorname{SBM}(d, \gamma, x^*)$, taking the threshold $n_0$ large enough to exceed all finite-$n$ requirements used below (including $n_0 \ge \max\{d(1 + \gamma),\, 1 / (1 - \delta),\, 8 / \rho^2\}$ as well as the thresholds for the RIP and certificate probability bounds).

\emph{1.\ Exponential-confidence SDP gaps.}
To boost the $1 - o(1)$ guarantee of \cref{bhc:prop:certificate} to exponential confidence, we express the required SDP geometry through two optimization gaps with bounded edge sensitivity.
For sufficiently large $n$, both restricted sets below contain $I / n$, and we define
\[
  \begin{aligned}
    A_G &:= V_G - \max_{\substack{X \in \mathcal K \\ X \preceq (1 - \delta) I}} s_G(X), \\
    J_G &:= V_G - \max_{\substack{X \in \mathcal K \\ (v^*)^\top X v^* \le \rho^2 / 8}} s_G(X).
  \end{aligned}
\]
Both gaps are used only in the analysis, are nonnegative, and have edge sensitivity at most $2 \Gamma L / n$ (since $s_G(X)$ has edge sensitivity at most $\Gamma L / n$ for every $X \in \mathcal K$).

On the certificate event of \eqref{bhc:eq:certificate-event}, the gap bound in \eqref{bh:eq:rank-one-gap} immediately gives $A_G \ge \eta \delta / 2$ (as $X \preceq (1 - \delta) I$ implies $1 - w^\top X w \ge \delta$).
To bound $J_G$ on the same event, let $w w^\top$ be the unique SDP optimizer.
For every $X \in \mathcal K$, since $0 \preceq X \preceq I$ (so $0 \preceq (I - X)^2 \preceq I - X$ and $0 \preceq X^2 \preceq X$), Cauchy--Schwarz gives
\[
  \rho \le \abs{\iprod{w, v^*}}
  \le \abs{w^\top (I - X) v^*} + \abs{w^\top X v^*}
  \le \sqrt{1 - w^\top X w} + \sqrt{(v^*)^\top X v^*}.
\]
Thus $(v^*)^\top X v^* \le \rho^2 / 8$ implies $\sqrt{1 - w^\top X w} \ge \rho (1 - 1 / (2\sqrt 2)) > \rho / 4$, so $1 - w^\top X w \ge \rho^2 / 16$, and \eqref{bh:eq:rank-one-gap} gives $J_G \ge \eta \rho^2 / 32$.

Since \eqref{bhc:eq:certificate-event} holds with probability $1 - o(1)$ uniformly over balanced $x^*$ and both gaps are nonnegative, for all sufficiently large $n$ we have $\E[A_G] \ge \eta \delta / 4$ and $\E[J_G] \ge \eta \rho^2 / 64$.
Applying our sparse bounded-differences inequality (\cref{bh:lem:sparse-concentration} below) to $A_G$ and $J_G$ with sensitivity constant $\Lambda = 2 \Gamma L$, deviations $t = \eta \delta / 8$ and $t = \eta \rho^2 / 128$, and edge probabilities $p_{ij} \le d(1 + \gamma) / n \le 2d / n$, we obtain
\begin{equation}\label{bh:eq:gap-event}
  A_G \ge \frac{\eta \delta}{8},
  \qquad
  J_G \ge \frac{\eta \rho^2}{128}
\end{equation}
with probability $1 - e^{-\Omega(n)}$.
Thus the objective gaps hold with exponential confidence even though the spectral certificate holds only with probability $1 - o(1)$.

\emph{2.\ Sketch sampling and near-optimal witness.}
On the RIP event of \eqref{bh:eq:rip}, every positive semidefinite trace-one matrix $X$ is a convex combination of rank-one projectors $u_j u_j^\top$ satisfying $\norm{\scrA(u_j u_j^\top)}_2 \le \sqrt{1 + \delta} < 2$, so the triangle inequality gives $\norm{\scrA(X)}_2 \le \sqrt{1 + \delta} < 2$.
Hence $\scrA(\mathcal K) \subseteq \mathcal Z = [-2, 2]^m$ and $\max_{z \in \mathcal Z} F_G(z) = V_G$.

Recall from \cref{lem:concave-em-tail} that for any concave function $F$ on a compact convex set $Q \subseteq \R^p$ of positive volume attaining its maximum $F^*$, a sample $Y$ from density proportional to $e^{\lambda F}$ on $Q$ satisfies $\Pr\bigl[F^* - F(Y) \ge \frac{2}{\lambda}(p \log 2 + t)\bigr] \le e^{-t}$ for every $t > 0$.
Conditionally on any graph $G$ and any map $\scrA$ satisfying RIP at rank $2$, we apply \cref{lem:concave-em-tail} to $F_G$ on the box $\mathcal Z \subseteq \R^m$ with $\lambda = \beta_0 n$ and $t = n$ to obtain
\[
  \Pr\Paren{V_G - F_G(Z) \ge \frac{2(m \log 2 + n)}{\beta_0 n}} \le e^{-n}.
\]
To make this score loss small enough for decoding, we set the tolerance
\begin{equation}\label{bh:eq:tolerances}
  r := \delta \min\Set{\frac{\eta}{16}, 1}.
\end{equation}
Since $m = \lceil C_{\scrA} n \rceil \le (C_{\scrA} + 1) n$, setting $\beta_0 := 4(C_{\scrA} \log 2 + 2) / r$ ensures $\frac{2(m \log 2 + n)}{\beta_0 n} \le r / 2$, giving $\eps_0 = 4 \beta_0 \Gamma L = 16 \Gamma L (C_{\scrA} \log 2 + 2) / r$.

Let $X_Z \in \mathcal K$ attain the maximum defining $F_G(Z)$.
On the sampling event, the identity
\[
  V_G - s_G(X_Z) + \norm{\scrA(X_Z) - Z}_2 = V_G - F_G(Z) \le \frac{r}{2}
\]
has two nonnegative terms on the left.
Since $r / 2 \le \delta \eta / 32 < \min\{\eta \delta / 8,\, \eta \rho^2 / 128\}$ (recalling $\delta = \rho^2 / 4096$), combining this inequality with \eqref{bh:eq:gap-event} implies $\lambda_1(X_Z) > 1 - \delta$, $(v^*)^\top X_Z v^* > \rho^2 / 8$, and $\norm{\scrA(X_Z) - Z}_2 \le r$.
Let $w_Z$ be a leading unit eigenvector of $X_Z$; since $X_Z \succeq 0$ has trace one and $\lambda_1(X_Z) > 1 - \delta$, the remaining eigenvalues sum to less than $\delta$, so $\norm{X_Z - w_Z w_Z^\top}_{\mathrm{op}} < \delta$ and
\[
  \abs{\iprod{w_Z, v^*}}^2 > (v^*)^\top X_Z v^* - \delta > \frac{\rho^2}{8} - \delta > \frac{\rho^2}{9}.
\]

\emph{3.\ Decoding via RIP.}
For any two rank-one projectors $X_1 = y_1 y_1^\top$ and $X_2 = y_2 y_2^\top$, applying \eqref{bh:eq:rip} to the rank-at-most-two matrices $X_1 \pm X_2$ and subtracting gives $\abs{\iprod{\scrA(X_1), \scrA(X_2)} - \iprod{X_1, X_2}} \le \delta$.
Expressing any $X \succeq 0$ with $\Tr(X) = 1$ as a convex combination of rank-one projectors and testing against $y y^\top$ for arbitrary unit vectors $y$, we obtain the first inequality below; the second follows from $\abs{y^\top \scrA^*(q) y} = \abs{\iprod{q, \scrA(y y^\top)}} \le \sqrt{1 + \delta}\,\norm{q}_2$ for every $q \in \R^m$:
\[
  \norm{\scrA^* \scrA(X) - X}_{\mathrm{op}} \le \delta,
  \qquad
  \norm{\scrA^*(q)}_{\mathrm{op}} \le \sqrt{1 + \delta}\, \norm{q}_2.
\]
Applying these bounds to $X_Z$ and $q = Z - \scrA(X_Z)$, together with $\norm{X_Z - w_Z w_Z^\top}_{\mathrm{op}} < \delta$, we obtain
\[
  \Delta_{\mathrm{op}}
  := \norm{\scrA^*(Z) - w_Z w_Z^\top}_{\mathrm{op}}
  \le 2 \delta + \sqrt{1 + \delta}\, r
  \le \frac{\rho^2}{1024}.
\]

Because $u$ is a unit eigenvector corresponding to the largest eigenvalue of $\scrA^*(Z)$, a Rayleigh-quotient comparison gives
\[
  \iprod{u, w_Z}^2
  \ge u^\top \scrA^*(Z) u - \Delta_{\mathrm{op}}
  \ge w_Z^\top \scrA^*(Z) w_Z - \Delta_{\mathrm{op}}
  \ge 1 - 2 \Delta_{\mathrm{op}}.
\]
Choosing $\sigma \in \{\pm 1\}$ with $\sigma \iprod{u, w_Z} = \abs{\iprod{u, w_Z}}$, we obtain
\[
  \norm{u - \sigma w_Z}_2^2
  = 2\bigl(1 - \abs{\iprod{u, w_Z}}\bigr)
  \le 2\bigl(1 - \iprod{u, w_Z}^2\bigr)
  \le 4 \Delta_{\mathrm{op}}
  \le \frac{\rho^2}{256},
\]
so $\norm{u - \sigma w_Z}_2 \le \rho / 16$ and hence $\abs{\iprod{u, v^*}} > \rho / 3 - \rho / 16 > \rho / 4$.

\emph{4.\ Clipped randomized rounding and union bound.}
The lower bound $\abs{\iprod{u,v^*}}>\rho/4$ can be too small for deterministic sign rounding to guarantee positive overlap.
We therefore apply the randomized part of \cref{lem:vector-rounding} with $x=u$, $z=x^*$, and $a=\rho/8$.
Indeed, $\norm{u}_2=1$ and $\abs{\iprod{u,x^*/\sqrt n}}=\abs{\iprod{u,v^*}}>\rho/4>a$, and the resulting means $\clip(2a\sqrt n\,u_i)=\clip(\rho\sqrt n\,u_i/4)$ are exactly those in \eqref{bh:eq:rounding}.
Taking $t=a^2/4$ in \cref{lem:vector-rounding} and using $\abs{\iprod{\hat x,x^*}}/n=1-2\err(\hat x,x^*)$, the labels satisfy $\abs{\iprod{\hat x,x^*}}/n\geq a^2/2=\rho^2/128$ except with conditional probability at most $e^{-2nt^2}=e^{-na^4/8}=e^{-n(\rho/8)^4/8}$.
Combining the graph, sketch, sampling, and rounding events gives the exponential-confidence weak-recovery guarantee of \cref{thm:ks-constant-privacy}.

For running time, we can compute $Q_G$ and evaluate the concave, $1$-Lipschitz score $F_G(z)$ in polynomial time via an SDP (introducing epigraph variables for the diagonal penalty and residual norm), and sample from the log-concave density $p_G$ on the box $\mathcal Z$ within total variation error $e^{-2n}$ in polynomial time via hit-and-run~\cite{lovasz2007geometry}.
Mixing the rounded output with uniform labels at exponentially small weight $\lambda_n = e^{-\Omega(n)}$ via \cref{lem:privacy-repair-tv} then upgrades the $(\eps_0/2)$-DP comparison law to exact $\eps_0$-DP while adding at most $e^{-\Omega(n)}$ to the failure probability.
We carry out this finite-time sampling and privacy-repair argument in full detail in \cref{sec:sbm-ks-efficient}.

We finish by proving the sparse bounded-differences inequality used in the utility analysis.

\begin{lemma}[Sparse bounded differences]\label{bh:lem:sparse-concentration}
  Let $d > 0$ and let $G$ have independent edges with probabilities $p_{ij} \le 2d / n$.
  Suppose a real-valued function $f$ has edge sensitivity at most $\Lambda / n$, where $\Lambda > 0$.
  For every $t > 0$,
  \[
    \Pr\Paren{f(G) \le \E f(G) - t}
    \le \exp\Paren{-\frac{n t^2}{2(d \Lambda^2 + \Lambda t / 3)}}.
  \]
\end{lemma}
\begin{proof}
  We fix an ordering of the $N := \binom n2$ unordered pairs of vertices and let $E_1, \ldots, E_N \in \{0, 1\}$ denote their edge indicators, with $p_k := \E[E_k]$ and $\mathcal F_k := \sigma(E_1, \ldots, E_k)$.
  Since the edges are independent, the $k$-th Doob martingale increment $D_k := \E[f(G) \mid \mathcal F_k] - \E[f(G) \mid \mathcal F_{k-1}]$ takes the form $D_k = (E_k - p_k) a_k$, where $a_k := \E[f(G) \mid \mathcal F_{k-1}, E_k = 1] - \E[f(G) \mid \mathcal F_{k-1}, E_k = 0]$ is $\mathcal F_{k-1}$-measurable.
  Coupling the remaining edges $E_{k+1}, \ldots, E_N$ identically in the two conditional expectations gives $\abs{a_k} \le \Lambda / n$.
  Consequently, $\abs{D_k} \le \Lambda / n$ and, deterministically for each $k \in [N]$,
  \[
    \E[D_k^2 \mid \mathcal F_{k-1}] = p_k (1 - p_k) a_k^2 \le \frac{\Lambda^2 p_k}{n^2}.
  \]
Since $\E[D_k \mid \mathcal F_{k-1}] = 0$ and $\abs{D_k} \le \Lambda / n$, the standard Bernstein conditional moment-generating bound gives, for every $0 < \theta < 3n / \Lambda$,
  \[
    \E[e^{-\theta D_k} \mid \mathcal F_{k-1}]
    \le \exp\Paren{\frac{\theta^2 \E[D_k^2 \mid \mathcal F_{k-1}]}{2(1 - \theta \Lambda / (3n))}}
    \le \exp\Paren{\frac{\theta^2 \Lambda^2 p_k / n^2}{2(1 - \theta \Lambda / (3n))}}.
  \]
  The right-hand side is deterministic, so we iterate this inequality using the tower property and apply $\sum_{k=1}^N p_k \le \binom n2 \cdot \frac{2d}{n} \le d n$ to obtain
  \[
    \E\Brac{e^{-\theta (f(G) - \E f(G))}}
    = \E\Brac{\prod_{k=1}^N e^{-\theta D_k}}
    \le \exp\Paren{\frac{\theta^2 d \Lambda^2 / n}{2(1 - \theta \Lambda / (3n))}}.
  \]
  Applying Markov's inequality and setting $\theta := n t / (d \Lambda^2 + \Lambda t / 3) \in (0, 3n / \Lambda)$ proves the claim.
\end{proof}

\subsection{Efficient algorithm for every $\eps > 0$ above the Kesten--Stigum threshold}
\label{sec:sbm-ks-efficient}

We now give the formal construction and proof of our polynomial-time $\eps$-DP weak-recovery algorithm for any fixed $\eps > 0$ above the Kesten--Stigum threshold, building on the high-level overview in \cref{sec:tech-overview:sbm-ks-efficient}.
We organize this subsection into four parts.
\begin{enumerate}
  \item \textbf{Certifying graphs and constructing a tractable log-concave component} (\cref{eff:sec:certified-sampler,eff:sec:localization,eff:sec:amplified-law}): We build a stable SDP score gap that identifies certified graphs with a common rank-one direction and yields a stable depth function (which is linear in $n$ on typical SBM graphs), localize the latent sketch inside a ball where the leading eigenvector varies smoothly, and show that Gaussian smoothing produces a log-concave component density whose fractional power remains log-concave.
  \item \textbf{Privacy on certified graphs} (\cref{eff:sec:orientation,eff:sec:symmetrized-privacy}): We sample an arbitrarily oriented component, apply sign-equivariant randomized rounding and sign canonicalization to erase the global sign, and prove privacy on certified graphs through the symmetrized distribution.
  \item \textbf{Utility on typical SBM graphs} (\cref{eff:sec:utility,eff:sec:output-radius}): We transfer the constant-overlap guarantee from our privacy amplification method in \cref{sec:priv-amp} to the symmetrized distribution via a two-step density comparison, and verify that the output-ball radius and smoothing scale satisfy all parameter constraints simultaneously.
  \item \textbf{Pure privacy on every graph} (\cref{eff:sec:capped-sampling,eff:sec:privacy-extension,eff:sec:final-algorithm}): We give a polynomial-time component sampler and repair sampling and RIP-failure errors using the uniform-label mixture of Balcer and Vadhan~\cite[Lemma~3.2]{balcer2019finite}, extend privacy from certified graphs to every graph by applying \cref{lem:privacy-extension}, and assemble the final algorithm to prove \cref{thm:weak-recovery-ks}.
\end{enumerate}
From \cref{eff:sec:localization} through \cref{eff:sec:output-radius}, we condition on the sketch $\scrA$ satisfying RIP at rank~$2$, and we account for RIP failure in the privacy-repair step of \cref{eff:sec:capped-sampling}.

\subsubsection{Stable depth function for certifying typical SBM graphs}
\label{eff:sec:certified-sampler}

We first construct a single SDP score gap $A_G$ that serves two purposes. Firstly, it certifies that every nearly optimal SDP matrix concentrates near one common rank-one direction (which we need for smooth eigenvector decoding under RIP), and secondly, its bounded edge sensitivity provides a stable depth function lower-bounding the number of edge changes needed to leave the certified class.

Given a graph $G$, we start from the Bethe--Hessian certificate matrix $Q_G$ and constants $K, L, \eta$ of \cref{bhc:prop:certificate}, and we work with the same penalized SDP $(\mathcal K, s_G, V_G)$ from \cref{bh:eq:penalized-sdp} (with $\Gamma = 2 + 4K/\eta$). We set $\Delta := \Gamma L$; by the privacy analysis in \cref{sec:ks-constant-privacy}, $s_G(X)$ has edge sensitivity at most $\Delta / n$ for every $X \in \mathcal K$.
Every $X \in \mathcal K$ is positive semidefinite with trace one, so having the largest eigenvalue close to one forces $X$ to be close to a rank-one projector.
Recall from \cref{bh:eq:rank-one-gap} that $\rho = \sqrt{\eta / (2K)}$ lower-bounds the planted overlap on the matrix-certificate event \eqref{bhc:eq:certificate-event}, where the SDP optimizer is $ww^\top$ for a unit vector $w$ satisfying $|\langle w, v^* \rangle| \ge \rho$ (with $v^* = x^* / \sqrt n$).
To turn this concentration into a smooth decoder, we fix a small spectral tolerance $\nu$, a localization radius $r$, and a score threshold $h$ depending only on $d$ and $\gamma$ as follows:
\begin{equation}\label{eff:eq:geometry-constants}
  b=\frac{\rho^2}{8},\qquad
  r=\frac{\sqrt b}{1000},\qquad
  \nu=\frac{r^2}{10^6},\qquad h=\frac{\eta\nu}{16}.
\end{equation}
Replacing the eigenvalue tolerance $\delta$ from \cref{sec:ks-constant-privacy} by $\nu$, we measure how much score is lost when we exclude nearly rank-one matrices via the certificate gap
\begin{equation}\label{eff:eq:certificate}
  A_G=V_G-\max_{\substack{X\in\mathcal K\\X\preceq(1-\nu)I}}s_G(X) \,.
\end{equation}
We can compute both optima in $A_G$ in polynomial time as SDPs by introducing epigraph variables for the quadratic diagonal penalty.
Now let $\mathcal C = \{G : A_G > h\}$ denote the class of certified $n$-vertex graphs.
On the matrix-certificate event \eqref{bhc:eq:certificate-event}, the score gap $V_G - s_G(X) \ge \frac{\eta}{2}(1 - w^\top X w)$ from \cref{bh:eq:rank-one-gap} implies that every $X \preceq (1 - \nu)I$ loses at least $\eta\nu/2$ in score, so $A_G \ge \eta\nu/2$.
We set $h = \eta\nu/16$ well below $\eta\nu/2$ so that passing from this $1 - o(1)$ event to expectation and applying concentration still leaves a constant margin $A_G \ge 2h$ with probability $1 - e^{-\Omega(n)}$ (\cref{eff:lem:graph-event}).
We take $n$ large enough that all capped feasible sets used below contain $I/n$.

For each certified graph $G \in \mathcal C$, we pick an optimizer $X_G \in \mathcal K$ attaining $V_G$ and let $w_G$ be a top unit eigenvector of $X_G$.
The next lemma shows that every nearly optimal matrix lies close to the single rank-one matrix $\op{w_G}$ (even though $\op{w_G}$ itself need not belong to $\mathcal K$). Intuitively, two nearly rank-one trace-one positive semidefinite matrices can have a nearly rank-one midpoint only if their leading eigenvectors nearly align up to a global sign.

\begin{lemma}[A common direction on certified graphs]\label{eff:lem:common-direction}
  If $G\in\mathcal C$ and $X\in\mathcal K$ satisfies $s_G(X)\ge V_G-h/2$, then
  \[
    {w_G}^\top Xw_G>1-5\nu,
    \qquad \|X-\op{w_G}\|_*\le2\sqrt{5\nu}.
  \]
\end{lemma}

\begin{proof}
  Concavity of $s_G$ and $A_G>h$ imply that $X$, $X_G$, and their midpoint all have largest eigenvalue greater than $1-\nu$.
  Using trace one and positive semidefiniteness gives
  \[
    (1-\nu)^2<\frac14\operatorname{Tr}(X^2+X_G^2+2XX_G)
    \le\frac12+\frac12\operatorname{Tr}(XX_G).
  \]
  Thus $\operatorname{Tr}(XX_G)>1-4\nu$.
  Since $X_G\preceq\op{w_G}+\nu I$, we obtain ${w_G}^\top Xw_G>1-5\nu$.
  A spectral decomposition of $X$ and concavity of the square root imply
  \[
    \|X-\op{w_G}\|_*
    \le2\sqrt{1-{w_G}^\top Xw_G}\le2\sqrt{5\nu}.
  \]
  Here the rank-one identity used termwise is $\|uu^\top-ww^\top\|_*=2\sqrt{1-(u^\top w)^2}$ for unit vectors $u,w$.
\end{proof}

Since $s_G(X)$ has edge sensitivity at most $\Delta / n$, both optima defining $A_G$ inherit this sensitivity bound, so $A_G$ has edge sensitivity at most $2\Delta / n$. We therefore define the depth function
\begin{equation}\label{eff:eq:depth}
  \dep(G)=\frac{n(A_G-h)_+}{2\Delta}.
\end{equation}
The next lemma shows that typical SBM graphs lie at \emph{linear} depth $\dep(G) = \Omega(n)$ inside $\mathcal C$ with exponentially small failure probability. We will need this linear depth in \cref{eff:sec:privacy-extension} so that the exponential decay $e^{-s\dep(G)}$ can overwhelm the reference-domination factor $R_{2,n} = O(e^{b_\sigma n})$ introduced there.

\begin{lemma}[Certified depth and planted signal]\label{eff:lem:graph-event}
  The function $\dep$ vanishes outside $\mathcal C$ and has edge sensitivity at most one.
  There are constants $C_g,c_g>0$ and a positive integer $n_0$, depending only on $d,\gamma$, such that the following holds for every even $n\ge n_0$ and every balanced planted vector $x^*\in\{\pm1\}^n$.
  Let $v^*=x^*/\sqrt n$.
  With probability at least $1-C_ge^{-c_gn}$ under $G\sim\operatorname{SBM}(d,\gamma,x^*)$, the following bounds hold for every SDP optimizer $X_G$:
  \begin{equation}\label{eff:eq:useful-graph}
    A_G\ge2h,\qquad (v^*)^\top X_Gv^*>b,
    \qquad \dep(G)\ge\frac{hn}{2\Delta}.
  \end{equation}
\end{lemma}

\begin{proof}
  To control the planted overlap of SDP optimizers alongside $A_G$, we introduce the auxiliary gap
  \[
    J_G=V_G-\max_{\substack{X\in\mathcal K\\(v^*)^\top Xv^*\le b}}s_G(X).
  \]
  Just like $A_G$, the auxiliary gap $J_G$ has edge sensitivity at most $2\Delta / n$. In particular, $\dep(G)$ changes by at most one per edge edit and vanishes outside $\mathcal C$, proving the first claim (and showing that $\dep(G)$ lower-bounds the number of edge edits needed to leave $\mathcal C$).

  On the matrix-certificate event \eqref{bhc:eq:certificate-event}, repeating the gap argument preceding \cref{bh:eq:gap-event} with eigenvalue tolerance $\nu$ and using \cref{bh:eq:rank-one-gap} gives $A_G \ge \eta\nu / 2$ and $J_G \ge \eta\rho^2 / 32$.
  Since both gaps are nonnegative and this event holds with probability $1 - o(1)$ uniformly over balanced $x^*$, for all sufficiently large $n$ we have $\E[A_G] \ge \eta\nu / 4$ and $\E[J_G] \ge \eta\rho^2 / 64$.
  Applying our sparse bounded-differences inequality (\cref{bh:lem:sparse-concentration}) with sensitivity constant $2\Delta$, we get $A_G \ge \eta\nu / 8 = 2h$ and $J_G \ge \eta\rho^2 / 128$ except with exponentially small probability.
  In particular, $J_G > 0$ forces every optimizer $X_G$ to satisfy $(v^*)^\top X_G v^* > b$ (otherwise $X_G$ would be feasible for both maxima in $J_G$, giving $J_G = 0$), and $A_G \ge 2h$ gives $\dep(G) \ge hn / (2\Delta)$ by \cref{eff:eq:depth}.
\end{proof}

\subsubsection{Concentrating the sketch where decoding is smooth}
\label{eff:sec:localization}

Replacing the unsquared sketch score from \cref{sec:ks-constant-privacy}, we now construct a latent sketch distribution $\mu_G$ with constant privacy whose score accomplishes two goals at once. First, a squared residual penalty concentrates nearly all of its mass in a small ball around the certified rank-one direction. Second, a graph-independent quadratic penalty makes the score strongly concave, which lets us dominate the curvature introduced by eigenvector decoding.

We draw a random sign map $\scrA : \mathbb S^n \to \R^m$ with $m = \lceil C_{\scrA} n \rceil$, choosing the constant $C_{\scrA}$ large enough that $\scrA$ satisfies RIP at rank~$2$ with constant $\delta_{\scrA} = r$ except with probability at most $e^{-12n}$~\cite[Theorem~2.3]{candes2011tight}.
We use this graph-independent RIP event throughout our analysis and emphasize that our algorithm never tests for RIP.
We choose a small quadratic regularization $a$ (so that near-optimality of $s_G$ is preserved), a large residual weight $w$ (to force localization on a ball of radius $r$), and an inverse temperature $\beta$ large enough to obtain an exponential tail in dimension $m = O(n)$:
\begin{equation}\label{eff:eq:latent-parameters}
  a=\frac{h}{100(1+\delta_{\scrA})},\qquad
  w=1+\frac{1000h}{r^2},\qquad
  \beta=\frac{200(C_{\scrA}\log2+10)}h.
\end{equation}
Fixing a realization of $\scrA$ (and suppressing $\scrA$ from the notation throughout the fixed-sketch analysis), we define the latent score and latent distribution on the public cube $\mathcal Z = [-3, 3]^m$ by
\begin{equation}\label{eff:eq:latent-score}
  F_G(z)=\max_{X\in\mathcal K}\bigl\{s_G(X)-w\|\scrA(X)-z\|_2^2\bigr\}-a\|z\|_2^2,
  \qquad \mu_G(dz)\propto e^{n\beta F_G(z)}\,dz.
\end{equation}
Since both penalties are independent of $G$, the score $F_G$ inherits edge sensitivity $\Delta / n$ for every fixed map $\scrA$, making $\mu_G$ $2\beta\Delta$-DP on every graph.
Furthermore, $F_G + a\|\cdot\|_2^2$ is the partial maximum of a jointly concave objective in $(X, z)$. Therefore, $F_G$ is $2a$-strongly concave.
For a certified graph $G \in \mathcal C$ with common direction $w_G$ from \cref{eff:lem:common-direction}, we define the localization center and ball
\begin{equation}\label{eff:eq:good-ball}
  z_G=\scrA(w_G{w_G}^{\top}),\qquad B_G=z_G+r\B_m.
\end{equation}

\begin{lemma}[Localization of the latent distribution]\label{eff:lem:localization}
  For every $G\in\mathcal C$ and every fixed map $\scrA$ that satisfies RIP at rank $2$, the ball $B_G$ is contained in $\mathcal Z$.
  Every $z\in\mathcal Z$ with $F_G(z)\ge\max_{\mathcal Z}F_G-h/100$ satisfies $\|z-z_G\|_2\le r/100$.
  Consequently,
  \begin{equation}\label{eff:eq:latent-tail}
    \mu_G(\mathcal Z\setminus B_G)\le e^{-9n}.
  \end{equation}
\end{lemma}

\begin{proof}
  By rank-$2$ RIP and spectral decomposition, every symmetric matrix $M$ satisfies $\|\scrA(M)\|_2 \le \sqrt{1 + \delta_{\scrA}}\|M\|_*$.
  In particular, $\|\scrA(X_G)\|_2 \le \sqrt{1 + \delta_{\scrA}} < 3$, so $\scrA(X_G) \in \mathcal Z$. Evaluating $F_G$ at $\scrA(X_G)$ gives $\max_{\mathcal Z} F_G \ge V_G - a(1 + \delta_{\scrA})$.
  Now take any high-scoring $z \in \mathcal Z$ with $F_G(z) \ge \max_{\mathcal Z} F_G - h/100$, and let $X_z \in \mathcal K$ attain the maximum in $F_G(z)$.
  Then the nonnegative quantities $V_G - s_G(X_z)$ and $w\|\scrA(X_z) - z\|_2^2$ are each at most $a(1 + \delta_{\scrA}) + h/100 = h/50$.
  Since $h/50 < h/2$, we can apply the common-direction lemma (\cref{eff:lem:common-direction}) to $X_z$ to bound $\|X_z - \op{w_G}\|_*$ and combine this with the residual bound to obtain
  \[
    \|z-z_G\|_2
    \le2\sqrt{5(1+\delta_{\scrA})\nu}+\sqrt{\frac{h}{50w}}
    \le\frac r{200}+\frac r{200}=\frac r{100}.
  \]
  The same RIP bound also gives us $\|z_G\|_2\le\sqrt{1+\delta_{\scrA}}$, and as a result we get that $B_G\subseteq 3\B_m\subseteq\mathcal Z$.

  To bound the latent tail, since $m = \lceil C_{\scrA} n \rceil < C_{\scrA} n + 1$, we have $m\log 2 + 9n < n(C_{\scrA}\log 2 + 10)$ for every $n \ge 1$, so \cref{eff:eq:latent-parameters} gives $\frac{2}{n\beta}(m\log 2 + 9n) < h/100$. Because every $z \in \mathcal Z \setminus B_G$ satisfies $\max_{\mathcal Z} F_G - F_G(z) > h/100$, applying \cref{lem:concave-em-tail} to the concave score $F_G$ on $\mathcal Z \subseteq \R^m$ with $\lambda = n\beta$ and $t = 9n$ directly gives $\mu_G(\mathcal Z \setminus B_G) \le e^{-9n}$.
\end{proof}

\paragraph{Smooth eigenvector.}
On the good ball, a unit top eigenvector of $\scrA^*z$ can be oriented consistently toward $w_G$.

\begin{lemma}[Smooth eigenvector]\label{eff:lem:smooth-eigenvector}
  Fix $G\in\mathcal C$ and a map $\scrA$ that satisfies RIP at rank $2$ with constant $\delta_{\scrA}$.
  For every $z\in B_G$, the top eigengap of $\scrA^*z$ exceeds $0.99$.
  There is a unique unit top eigenvector $u_G(z)$ with ${w_G}^{\top} u_G(z)>0$.
  The map $z\mapsto u_G(z)$ is smooth on a neighborhood of $B_G$.
  For every $z\in B_G$ and $v\in\R^m$, it satisfies
  \begin{equation}\label{eff:eq:eigenvector-bounds}
    \begin{gathered}
      \|u_G(z)-w_G\|_2<3r,\qquad
      \|Du_G(z)[v]\|_2\le2\|v\|_2,\\
      \|D^2u_G(z)[v,v]\|_2\le6(1+\delta_{\scrA})\|v\|_2^2.
    \end{gathered}
  \end{equation}
  If $(v^*)^\top X_Gv^*>b$, there is a fixed sign $s_*\in\{\pm1\}$ such that
  \begin{equation}\label{eff:eq:eigenvector-signal}
    \langle u_G(z),s_*v^*\rangle\ge\frac{\sqrt b}{4}
    \qquad(z\in B_G).
  \end{equation}
\end{lemma}

\begin{proof}
  Since $\scrA$ satisfies RIP at rank $2$ with constant $\delta_{\scrA}$, polarization gives $\|\scrA^*\scrA(qq^\top)-qq^\top\|_{\mathrm{op}}\le\delta_{\scrA}$ for unit $q\in\R^n$, while $\|\scrA^*v\|_{\mathrm{op}}\le\sqrt{1+\delta_{\scrA}}\|v\|_2$ for every $v\in\R^m$.
  Hence, throughout the good ball,
  \[
    \|\scrA^*z-w_G{w_G}^{\top}\|_{\mathrm{op}}
    \le\delta_{\scrA}+\sqrt{1+\delta_{\scrA}}\,r\le(2+1/1000)r.
  \]
  Since $r\le1/2000$, Weyl's inequality gives a top eigenvalue at least $1-3r$, a second eigenvalue at most $3r$, and an eigengap greater than $0.99$.
  Projecting the top-eigenvector equation onto $w_G^\perp$ shows that the sine of its angle with $w_G$ is at most $(2+1/1000)r/(1-3r)\le(2+1/50)r$.
  The orientation toward $w_G$ is therefore unique and has distance less than $3r$ from $w_G$.
  If $\Pi(z)$ is the top spectral projector, the formula $u_G(z)=\Pi(z)w_G/\|\Pi(z)w_G\|_2$ proves smoothness.

  For the derivative bounds, we restrict to the line $z + tv$ and let $E = \scrA^* v$, $u = u_G(z)$, and $\lambda$ denote the top eigenvalue.
  Differentiating $(\scrA^* z) u = \lambda u$ and projecting onto $u^\perp$ gives $\|u'\|_2 \le \|E\|_{\mathrm{op}} / \operatorname{gap}$ with $\operatorname{gap} > 0.99$.
  Differentiating a second time, we get $\|(I - uu^\top) u''\|_2 \le 4\|E\|_{\mathrm{op}}^2 / \operatorname{gap}^2$, while differentiating $\|u\|_2^2 = 1$ gives $|u^\top u''| = \|u'\|_2^2$.
  Combining the two components gives $\|u''\|_2 \le \sqrt{17}\|E\|_{\mathrm{op}}^2 / \operatorname{gap}^2$, thus proving \cref{eff:eq:eigenvector-bounds}.

  Finally, suppose $(v^*)^\top X_G v^* > b$.
  The trace of $X_G$ outside its top eigenspace is less than $\nu$, so $|{w_G}^\top v^*| > \sqrt{b - \nu}$. We pick $s_* \in \{\pm 1\}$ such that $\langle w_G, s_* v^* \rangle > \sqrt{b - \nu}$.
  Using $\nu = b / 10^{12}$, $r = \sqrt b / 1000$, and $\|u_G(z) - w_G\|_2 < 3r$, we get $\langle u_G(z), s_* v^* \rangle \ge \sqrt{b - \nu} - 3r \ge \sqrt b / 4$ uniformly over $z \in B_G$.
\end{proof}

\subsubsection{Sampling one powered component}
\label{eff:sec:amplified-law}

We now fix a certified graph $G \in \mathcal C$ and a map $\scrA$ satisfying RIP at rank~$2$.
To obtain a tractable log-concave density, we smooth the oriented decoder $u_G$ on the localization ball $B_G$ with Gaussian noise and sample a fractional power of the resulting marginal on a public output ball.
(The exponent $\alpha$ below is the flattening parameter denoted by $\theta$ in \cref{sec:tech-overview:sbm-ks-efficient}.)
We state our public parameter conditions upfront and verify in \cref{eff:sec:output-radius} that they can be satisfied simultaneously once their roles in privacy and utility are clear.

We set the flattening power and privacy-extension rate to
\begin{equation}\label{eff:eq:privacy-budget}
  \alpha=\min\Set{\frac12,\frac{\eps}{32\beta\Delta}},\qquad
  s=\frac\eps2.
\end{equation}
We then pick a sufficiently large smoothing scale $\sigma \ge 1$ and set
\begin{equation}\label{eff:eq:output-domain}
  R=4\sqrt{1+\sigma^2/\alpha},\qquad
  \cB_R=R\B_n,\qquad b_\sigma=\frac{\alpha R}{\sigma^2},
\end{equation}
so that all three inequalities hold:
\begin{equation}\label{eff:eq:scale-conditions}
  \frac{2R}{\sigma^2}\le\frac92,\qquad
  \frac{6(R+2)(1+\delta_{\scrA})}{\sigma^2}\le2\beta a,\qquad
  b_\sigma\le\frac{sh}{8\Delta}.
\end{equation}
We fix these public parameters throughout the rest of this section.

Letting $\varphi_\sigma$ denote the density of $\mathcal N(0, \sigma^2 I / n)$ and using the smooth eigenvector map $u_G$ from \cref{eff:lem:smooth-eigenvector}, we define the unnormalized smoothed component density by
\begin{equation}\label{eff:eq:localized-phases}
  J_G^{+}(y)=\int_{B_G}e^{n\beta F_G(z)}
    \varphi_\sigma(y-u_G(z))\,dz.
\end{equation}
Normalized on $\R^n$, $J^+_G$ is the density obtained by drawing the latent sketch conditional on $B_G$, decoding it with $u_G$, and adding independent Gaussian noise.
The algorithm targets its normalized fractional power on $\cB_R$:
\begin{equation}\label{eff:eq:single-phase-law}
  Z^+_G=\int_{\cB_R}(J^+_G(y))^\alpha\,dy,
  \qquad p^+_G(y)=\frac{(J^+_G(y))^\alpha}{Z^+_G}\mathbf1_{\cB_R}(y).
\end{equation}
Notice that we raise $J_G^+$ to the power $\alpha$ \emph{after} integrating out the latent sketch.
We now verify that the strong concavity of $F_G$ and wide smoothing $\sigma$ give joint log-concavity of the integrand and hence log-concavity of $J_G^+$ and $p_G^+$ on the enlarged public ball $\cB_{R+1} := (R + 1)\B_n$.

\begin{lemma}[Log-concavity of a localized component]
  \label{eff:lem:localized-phases}
  For every certified graph and every map $\scrA$ that satisfies RIP at rank $2$, the integrand defining $J^+_G$ is jointly log-concave on $B_G\times \cB_{R+1}$.
  The marginal $J^+_G$ is log-concave on $\cB_{R+1}$, and $p^+_G$ is log-concave on $\cB_R$.
\end{lemma}

\begin{proof}
  Suppressing the subscript $G$, we consider the normalized log-integrand
  \[
    \psi(z,y)=\beta F(z)-\frac{\|y-u(z)\|_2^2}{2\sigma^2}
    \qquad(z\in B_G,\ y\in \cB_{R+1}).
  \]
  The function $F(z)+a\|z\|_2^2$ is concave.
  For the remaining smooth part, the second derivative along a direction $(v,e)$ is
  \[
    -2\beta a\|v\|_2^2
    -\frac{\|e-Du(z)[v]\|_2^2}{\sigma^2}
    +\frac{\langle y-u(z),D^2u(z)[v,v]\rangle}{\sigma^2}.
  \]
  The first two terms are nonpositive, so the only potentially positive contribution is $\langle y - u(z), D^2 u(z)[v, v] \rangle / \sigma^2$.
  Since $\|y - u(z)\|_2 \le R + 2$ on $\cB_{R+1}$, combining the second-derivative bound $\|D^2 u(z)[v, v]\|_2 \le 6(1 + \delta_{\scrA})\|v\|_2^2$ from \cref{eff:eq:eigenvector-bounds} with the scale condition $6(R + 2)(1 + \delta_{\scrA}) / \sigma^2 \le 2\beta a$ from \cref{eff:eq:scale-conditions} shows that this third term is at most $2\beta a \|v\|_2^2$, which is canceled by $-2\beta a \|v\|_2^2$.
  Hence the second directional derivative is nonpositive for all $(v, e)$,
  so $\psi$ is jointly concave.
  Marginalizing its log-concave exponential over the fixed convex ball $B_G$ proves log-concavity of $J^+$.
  Taking a positive power and restricting to the convex ball $\cB_R$ preserve log-concavity, proving the assertion for $p^+_G$.
\end{proof}

Finally, note that on $B_G$ we have $\|z\|_2 < 3$ and $\|\scrA(X)\|_2 \le \sqrt{1 + \delta_{\scrA}}$ for every $X \in \mathcal K$, giving a public $O(1)$ Lipschitz bound on $F_G$.
Together with \cref{eff:eq:eigenvector-bounds}, this shows that the logarithm of the integrand defining $J_G^+$ is $O(n)$-Lipschitz in $z$ on $B_G$ (and hence varies by at most $O(n)$ across $B_G$) uniformly over $y \in \cB_{R+1}$. Differentiating the Gaussian density likewise shows that $\alpha \log J_G^+$ is $\alpha n(R + 2)/\sigma^2$-Lipschitz on $\cB_{R+1}$.
We use these regularity bounds in the proof of \cref{eff:lem:component-sampler}.

\providecommand{\bbc}{\mathbb{c}}
\providecommand{\bbr}{\mathbb{r}}

\subsubsection{Removing the arbitrary orientation}
\label{eff:sec:orientation}

Sampling from $p^+_G$ alone does not yet establish privacy, because neighboring certified graphs may choose opposite signs for their leading eigenvectors $w_G$ and $w_{G'}$.
We remove this global-sign ambiguity after rounding to binary labels.
After privacy amplification, the correlation with the planted labels can be small, so we again use clipped randomized rounding from \cref{lem:vector-rounding}.
Recall the overlap threshold $b=\rho^2/8=\eta/(16K)$ from \cref{eff:eq:useful-graph}.
We set $M=16R^2/\sqrt b$ and independently draw the labels $\widehat x_i\in\{\pm1\}$ according to
\begin{equation}\label{eff:eq:label-kernel}
  \Pr(\widehat x_i=1\mid y)
  =\frac{1+\operatorname{clip}(\sqrt n\,y_i/M)}2,
  \qquad \operatorname{clip}(u)=\max\{-1,\min\{1,u\}\}.
\end{equation}
To erase the arbitrary global orientation, we canonicalize each label vector $x \in \{\pm 1\}^n$ ($n \ge 1$) via the deterministic map $\bbc(x) := x_1 x$, which flips $x$ whenever $x_1 = -1$ so that $\bbc(s x) = \bbc(x)$ for every $s \in \{\pm 1\}$.
Canonicalization changes at most a global sign and therefore preserves absolute overlap exactly, meaning $|\langle \bbc(x), x^* \rangle| = |\langle x, x^* \rangle|$.
Let $\bbr(y)$ denote the random label vector generated by \cref{eff:eq:label-kernel}.
The function $\operatorname{clip}$ is odd and coordinates are drawn independently, so negating the input negates the rounded output distribution. Therefore, for every random vector $Y$ and any uniform sign $S \in \{\pm 1\}$ independent of $Y$ and the rounding randomness,
\begin{equation}\label{eff:eq:rounding-reflection}
  \bbr(-y) \overset{d}{=} -\bbr(y),
  \qquad S\,\bbr(Y) \overset{d}{=} \bbr(SY).
\end{equation}
Combining \cref{eff:eq:rounding-reflection} with $\bbc(Sx) = \bbc(x)$ shows that $\bbc(\bbr(Y)) \overset{d}{=} \bbc(\bbr(SY))$.
Consequently, privacy of the symmetrized rounded distribution $\bbr(SY)$ directly implies privacy of the canonicalized output $\bbc(\bbr(Y))$ by post-processing.

Now, to describe the law of $SY$, we introduce the reflected smoothed component density
\begin{equation}\label{eff:eq:reflected-phase}
  J^-_G(y)=J^+_G(-y)
  =\int_{B_G}e^{n\beta F_G(z)}\varphi_\sigma(y+u_G(z))\,dz.
\end{equation}
The two densities $J^+_G$ and $J^-_G$ correspond to the opposite decoder orientations $u_G$ and $-u_G$, and replacing $u_G$ with $-u_G$ simply swaps them.
Gaussian smoothing makes both positive throughout $\R^n$, and reflection transfers the joint log-concavity and regularity bounds of $J^+_G$ to $J^-_G$.
Since $\cB_R$ is symmetric, both $(J^+_G)^\alpha$ and $(J^-_G)^\alpha$ integrate to the same normalizer $Z^+_G$ over $\cB_R$.
For $Y \sim p^+_G$, the symmetrized vector $SY$ therefore has density
\begin{equation}\label{eff:eq:symmetrized-law}
  \begin{aligned}
    p^{\mathrm{sym}}_G(y)
      =\frac{p^+_G(y)+p^+_G(-y)}2
      =\frac{(J^+_G(y))^\alpha+(J^-_G(y))^\alpha}{2Z^+_G}\mathbf1_{\cB_R}(y),
  \end{aligned}
\end{equation}
where the second equality combines \cref{eff:eq:single-phase-law,eff:eq:reflected-phase} with the equality of normalizers.

\subsubsection{Privacy through the symmetrized distribution}
\label{eff:sec:symmetrized-privacy}

We now establish privacy of $p^{\mathrm{sym}}_G$ between neighboring certified graphs by splitting each component density into its integral over the overlap $B_G \cap B_{G'}$ of the two localization balls and its leftover tail outside that overlap.
On the overlap, the two smooth decoders agree up to a single global sign, which cancels when we sum the two powered components; outside the overlap, the exponentially small latent tails remain negligible pointwise on $\cB_R$ thanks to our wide Gaussian smoothing.
Since the latent distribution $\mu_G$ is $2\beta\Delta$-DP, flattening by the exponent $\alpha \le \eps / (32\beta\Delta)$ from \cref{eff:eq:privacy-budget} scales the idealized privacy parameter down to $\eps_{\mathrm{amp}} := 2\alpha\beta\Delta \le \eps / 16$.

\begin{lemma}[Privacy of the symmetrized distribution]\label{eff:lem:single-phase}
  Assume $n$ is large enough that $(1 + e^{2\beta\Delta}) e^{-9n} \le 1/2$.
  For every fixed map $\scrA$ that satisfies RIP at rank~$2$, the family $\{p^{\mathrm{sym}}_G : G \in \mathcal C\}$ is $\eps_{\mathrm{sym}}$-DP between adjacent certified graphs, where
  \begin{equation}\label{eff:eq:phase-privacy}
    \eps_{\mathrm{sym}}
    =\eps_{\mathrm{amp}}+2\alpha\log\bigl(1+2e^{2\beta\Delta}e^{-9n/2}\bigr).
  \end{equation}
\end{lemma}

\begin{proof}
  We fix adjacent certified graphs $G, G' \in \mathcal C$ and a map $\scrA$ satisfying RIP at rank~$2$, and denote the intersection of their localization balls by $B_{G,G'} := B_G \cap B_{G'}$.
  The latent distributions are $2\beta\Delta$-DP on every graph, and \cref{eff:eq:latent-tail} bounds the mass outside each graph's own localization ball by $\eta_n := e^{-9n}$. Combining these two facts gives
  \begin{equation}\label{eff:eq:neighboring-ball-mass}
    \mu_G(B_{G'}^c)\le e^{2\beta\Delta}\eta_n,
    \qquad
    \mu_G(B_{G,G'})\ge1-(1+e^{2\beta\Delta})\eta_n.
  \end{equation}
  The same bounds hold with $G$ and $G'$ exchanged; in particular, $B_{G,G'}$ is nonempty and convex.
  For every $z \in B_{G,G'}$, both $u_G(z)$ and $u_{G'}(z)$ are unit vectors in the same one-dimensional top eigenspace of $\scrA^* z$, so their inner product varies continuously while taking values in $\{\pm 1\}$.
  Connectedness of $B_{G,G'}$ therefore gives a single fixed sign $s_0 \in \{\pm 1\}$ such that $u_G(z) = s_0 u_{G'}(z)$ for every $z \in B_{G,G'}$.

  We let $I_G^+$ and $I_G^-$ denote the integrals defining $J_G^+$ and $J_G^-$ restricted to $B_{G,G'}$ (both are strictly positive since $\mu_G(B_{G,G'}) > 0$ and $\varphi_\sigma > 0$).
  To compare the leftover contribution outside $B_{G,G'}$ against $I_G^+$ (and identically for $I_G^-$), we note that for any unit vectors $u, v \in \R^n$ and every $y \in \cB_R$,
  \begin{equation}\label{eff:eq:gaussian-density-ratio}
    \frac{\varphi_\sigma(y-u)}{\varphi_\sigma(y-v)}
    =\exp\left(\frac{n\langle y,u-v\rangle}{\sigma^2}\right)
    \le e^{2nR/\sigma^2}
    \qquad(y\in\cB_R).
  \end{equation}
  Here the unit norms cancel the quadratic center terms, and Cauchy--Schwarz gives $|\langle y, u - v \rangle| \le \|y\|_2 \|u - v\|_2 \le 2R$.
  Consequently, the Gaussian factor at any sketch in $B_G \setminus B_{G,G'}$ is at most $e^{2nR/\sigma^2}$ times its value at any sketch in $B_{G,G'}$.
  Using our hypothesis $(1 + e^{2\beta\Delta})\eta_n \le 1/2$ (which makes the denominator at least $1/2$) together with $2R/\sigma^2 \le 9/2$ from \cref{eff:eq:scale-conditions}, we define
  \begin{equation}\label{eff:eq:phase-tail-error}
    t_n=\frac{e^{2\beta\Delta}\eta_n}{1-(1+e^{2\beta\Delta})\eta_n}
      e^{2nR/\sigma^2}
    \le2e^{2\beta\Delta}e^{-9n/2}.
  \end{equation}
  Multiplying the uniform Gaussian ratio $e^{2nR/\sigma^2}$ by the ratio of latent masses and applying \cref{eff:eq:neighboring-ball-mass} then bounds the relative tail contribution:
  \[
    0\le\frac{J_G^+(y)-I_G^+(y)}{I_G^+(y)}
    \le\frac{\mu_G(B_G\setminus B_{G,G'})}{\mu_G(B_{G,G'})}e^{2nR/\sigma^2}
    \le t_n,
  \]
  and identically for $J_G^-$ as well as for $G'$.
  Meanwhile, on $B_{G,G'}$ the aligned vectors coincide ($u_G(z) = u_{G'}(z)$ if $s_0 = 1$, and $u_G(z) = -u_{G'}(z)$ if $s_0 = -1$), while score sensitivity gives $|n\beta F_G(z) - n\beta F_{G'}(z)| \le \beta\Delta$.
  If $s_0 = 1$, we have $e^{-\beta\Delta} I_{G'}^+(y) \le I_G^+(y) \le e^{\beta\Delta} I_{G'}^+(y)$ (and identically for $I_G^-$ and $I_{G'}^-$). Combining this inequality with the tail sandwich $I_G^+(y) \le J_G^+(y) \le (1 + t_n) I_G^+(y)$ (and its counterpart for $G'$) gives
  \[
    J_G^+(y) \le (1 + t_n) I_G^+(y) \le e^{\beta\Delta}(1 + t_n) I_{G'}^+(y) \le e^{\beta\Delta}(1 + t_n) J_{G'}^+(y),
  \]
  and symmetrically $\frac{e^{-\beta\Delta}}{1 + t_n} J_{G'}^+(y) \le J_G^+(y)$, so
  \begin{equation}\label{eff:eq:aligned-phase-comparison}
    \frac{e^{-\beta\Delta}}{1+t_n}J_{G'}^+(y)
    \le J_G^+(y)
    \le e^{\beta\Delta}(1+t_n)J_{G'}^+(y),
  \end{equation}
  and identically for $J_G^-$ and $J_{G'}^-$ (while if $s_0 = -1$, the same bounds hold with $J_{G'}^+$ and $J_{G'}^-$ swapped).
  Raising \cref{eff:eq:aligned-phase-comparison} and its counterpart for $J_G^-$ to the power $\alpha$ and summing the two components eliminates the possible swap between $J_{G'}^+$ and $J_{G'}^-$, showing that the unnormalized sums $(J_G^+)^\alpha + (J_G^-)^\alpha$ and $(J_{G'}^+)^\alpha + (J_{G'}^-)^\alpha$ differ pointwise by at most $e^{\alpha\beta\Delta}(1 + t_n)^\alpha$.
  Comparing normalizers over $\cB_R$ contributes the same factor, which gives
  \[
    \frac{p_G^{\mathrm{sym}}(y)}{p_{G'}^{\mathrm{sym}}(y)}
    \le \bigl(e^{\beta\Delta}(1 + t_n)\bigr)^{2\alpha}
    = \exp\bigl(2\alpha\beta\Delta + 2\alpha\log(1 + t_n)\bigr)
    \qquad (y \in \cB_R),
  \]
  so the total privacy loss is at most $2\alpha\beta\Delta + 2\alpha\log(1 + t_n)$.
  Substituting \cref{eff:eq:phase-tail-error} and $\eps_{\mathrm{amp}} = 2\alpha\beta\Delta$ establishes \cref{eff:eq:phase-privacy}.
\end{proof}

By \cref{eff:eq:rounding-reflection,eff:eq:symmetrized-law} and post-processing, the canonicalized label distribution obtained from $p^+_G$ inherits the same $\eps_{\mathrm{sym}}$-DP guarantee on certified graphs.

\subsubsection{Preserving correlation}
\label{eff:sec:utility}

For a typical SBM graph, we transfer the full smoothing-and-flattening guarantee in two steps. Firstly, localization changes the full powered law conditioned on the output ball by a factor $1+e^{-\Omega(n)}$, and a factor-two comparison then transfers its overlap guarantee to the symmetrized distribution.
Secondly, canonicalization will give the same guarantee for the implemented orientation.

\paragraph{Localizing the comparison distribution.}
To bridge the full smoothing-and-flattening law and our symmetrized law $p^{\mathrm{sym}}_G$, we introduce the intermediate localized comparison density
\begin{equation}\label{eff:eq:localized-powered-law}
  p_G^{\mathrm{loc}}(y)\propto\bigl(J_G^+(y)+J_G^-(y)\bigr)^\alpha\mathbf1_{\cB_R}(y).
\end{equation}
Notice that swapping $u_G$ with $-u_G$ leaves $p_G^{\mathrm{loc}}$ unchanged.

For every realization of $\scrA$ and every $z \in \mathcal Z$, we let $\phi(z)$ denote a unit top eigenvector of $\scrA^* z$ (breaking ties and signs by a fixed public rule).
Drawing $Z \sim \mu_G$ and outputting $\pm \phi(Z)$ with a fair random sign gives a constant-DP distribution on unit vectors.
Keeping the unnormalized latent weights inside the Gaussian convolution integral, we define the full smoothed-and-flattened comparison law on $\R^n$ by
\begin{equation}\label{eff:eq:full-powered-law}
  \begin{aligned}
    q_G(y)
      &=\int_{\mathcal Z} e^{n\beta F_G(z)}
        \bigl[\varphi_\sigma(y-\phi(z))+\varphi_\sigma(y+\phi(z))\bigr]\,dz,\\
    p_G(y)&=\frac{q_G(y)^\alpha}{\int_{\R^n}q_G(u)^\alpha\,du}.
  \end{aligned}
\end{equation}
Both the normalizer of $\mu_G$ and the factor $1/2$ from the fair sign cancel upon normalization, so $p_G$ is precisely the flattened density obtained by smoothing the randomly signed eigenvector decoder with $\mathcal N(0, \sigma^2 I / n)$ noise. Its normalizer is positive and finite because every Gaussian center is a unit vector.
We let $p_G^{\cB_R}$ denote $p_G$ conditioned on $\cB_R$ (i.e., restricted to $\cB_R$ and renormalized).

\begin{lemma}[Localization of the powered comparison distribution]
  \label{eff:lem:localization-comparison}
  Let $\theta_n=2e^{-9n/2}$.
  For every certified graph and every map $\scrA$ that satisfies RIP at rank $2$, the following bounds hold:
  \begin{equation}\label{eff:eq:localization-comparison}
    (1+\theta_n)^{-\alpha}p_G^{\cB_R}(y)
    \le p_G^{\mathrm{loc}}(y)
    \le(1+\theta_n)^\alpha p_G^{\cB_R}(y)
    \qquad(y\in\cB_R).
  \end{equation}
\end{lemma}

\begin{proof}
  For any unit vectors $u, u' \in \R^n$, applying \cref{eff:eq:gaussian-density-ratio} to both $(u, u')$ and $(-u, -u')$ and adding the two bounds shows that the symmetrized Gaussian densities $\varphi_\sigma(y - u) + \varphi_\sigma(y + u)$ and $\varphi_\sigma(y - u') + \varphi_\sigma(y + u')$ likewise have ratio at most $e^{2nR/\sigma^2}$ for every $y \in \cB_R$.
  On $B_G$, the top eigengap of $\scrA^* z$ exceeds $0.99$ by \cref{eff:lem:smooth-eigenvector}, so $\phi(z) = \pm u_G(z)$ and the symmetrized integrands of $q_G$ and $J := J_G^+ + J_G^-$ coincide on $B_G$. Setting $\eta_G := \mu_G(\mathcal Z \setminus B_G) \le e^{-9n}$ (by \cref{eff:eq:latent-tail}), we multiply this density-ratio bound by the latent mass ratio $\eta_G / (1 - \eta_G)$ and use $2R/\sigma^2 \le 9/2$ from \cref{eff:eq:scale-conditions} to obtain
  \[
    0\le\frac{q_G(y)-J(y)}{J(y)}
    \le\frac{\eta_G}{1-\eta_G}e^{2nR/\sigma^2}
    \le2e^{-9n/2}=\theta_n.
  \]
  Raising $J \le q_G \le (1 + \theta_n) J$ to the power $\alpha$ and comparing normalizers over $\cB_R$ establishes \cref{eff:eq:localization-comparison}.
\end{proof}

\paragraph{Comparing the two powered laws.}
The algorithm powers one component density before symmetrization, whereas the comparison density powers the sum of both component densities.
The following constant-factor comparison is enough to transfer an exponentially small failure probability.

\begin{lemma}[Comparison of the two powered laws]
  \label{eff:lem:phase-utility}
  For every certified graph and every map $\scrA$ that satisfies RIP at rank $2$, the symmetrized density in \cref{eff:eq:symmetrized-law} and the localized density in \cref{eff:eq:localized-powered-law} satisfy
  \begin{equation}\label{eff:eq:phase-utility-comparison}
    2^{\alpha-1}p^{\mathrm{loc}}_G(y)
    \le p^{\mathrm{sym}}_G(y)
    \le2^{1-\alpha}p^{\mathrm{loc}}_G(y)
    \qquad(y\in\cB_R).
  \end{equation}
\end{lemma}

\begin{proof}
  For any $u, v \ge 0$ and $\alpha \in (0, 1)$, subadditivity and concavity of $t \mapsto t^\alpha$ give $(u + v)^\alpha \le u^\alpha + v^\alpha \le 2^{1 - \alpha}(u + v)^\alpha$.
  Applying these inequalities to $J^+_G(y)$ and $J^-_G(y)$ and comparing normalizers over $\cB_R$ gives \cref{eff:eq:phase-utility-comparison}.
\end{proof}
Unlike in privacy amplification (where a multiplicative factor of $2$ between densities would violate small-$\eps$ privacy), for utility this bound only multiplies the $e^{-\Omega(n)}$ \emph{failure probability} by at most $2$, which remains $e^{-\Omega(n)}$.

\paragraph{Transferring the overlap guarantee.}
We now apply the smoothing-and-flattening utility bound to the full comparison law and then use the preceding density comparisons.

\begin{lemma}[Utility of the full powered distribution]
  \label{eff:lem:amplified-law}
  On every graph satisfying the typical-graph event \cref{eff:eq:useful-graph} (in particular, $G \in \mathcal C$ with $(v^*)^\top X_G v^* > b$) and every map $\scrA$ that satisfies RIP at rank~$2$, drawing $Y \sim p_G^{\cB_R}$ and applying clipped randomized rounding $\widehat x = \bbr(Y)$ (\cref{eff:eq:label-kernel}) gives
  \begin{equation}\label{eff:eq:ideal-utility}
    \Pr\Paren{\frac{|\langle\widehat x,x^*\rangle|}{n}<\frac{b}{512R^2}}
    \le C_ue^{-c_un},
  \end{equation}
  for constants $C_u,c_u>0$ depending only on $d,\gamma,\eps$.
\end{lemma}

\begin{proof}
  By \cref{eff:lem:localization,eff:lem:smooth-eigenvector}, the randomly signed unit-vector decoder attains absolute correlation at least $\sqrt b / 4$ with $v^*$ except with probability at most $e^{-9n}$.
  We therefore apply the arbitrary-smoothing utility bound of \cref{amp:lem:utility-sigma} with flattening power $\theta = \alpha$, smoothing scale $\sigma$, good-overlap threshold $\sqrt b / 4$, and base failure bound $e^{-9n}$.
  Since $R = 4\sqrt{1 + \sigma^2/\alpha} \ge 4\max\{1, \sigma/\sqrt\alpha\}$, the first inequality of \cref{eff:eq:scale-conditions} gives
  \[
    \frac{8n}{\sigma^2}\max\Set{1,\frac{\sigma}{\sqrt\alpha}}\le\frac{2nR}{\sigma^2}\le\frac{9n}{2},
  \]
  so the bad-draw comparison factor $A_\sigma = \bigl(1 + \frac{e^{-9n}}{1 - e^{-9n}} \exp(\frac{8n}{\sigma^2}\max\{1, \sigma/\sqrt\alpha\})\bigr)^\alpha$ in the proof of \cref{amp:lem:utility-sigma} is at most $2$ for all sufficiently large $n$.
  By the norm-tail and alignment bounds in the proof of \cref{amp:lem:utility-sigma} (\cref{amp:eq:norm-tail,amp:eq:good-alignment,amp:eq:bad-mass-comparison}), together with $R \ge 4\max\{1, \sigma/\sqrt\alpha\}$ (which implies $\{\|Y\|_2 > R\} \subseteq \{\|Y\|_2 > 4\max\{1, \sigma/\sqrt\alpha\}\}$), a draw $Y \sim p_G$ satisfies
  \[
    \Pr_{p_G}\{\|Y\|_2>R\text{ or }|\langle Y,v^*\rangle|<\sqrt b/8\}
    \le e^{-n}+4e^{-\alpha n b/(128\sigma^2)}.
  \]
  Conditioning $p_G$ on $\cB_R$ multiplies this failure probability by at most $(1 - e^{-n})^{-1}$.

  Fix a draw $y$ with $\norm{y}_2\leq R$ and $\abs{\iprod{y,v^*}}\geq\sqrt b/8$.
  We apply the randomized part of \cref{lem:vector-rounding} with $x=y/(2R)$, $z=x^*$, and $a=\sqrt b/(16R)=R/M$, which satisfy $\norm{x}_2\leq1/2<1$ and $\abs{\iprod{x,z/\sqrt n}}=\abs{\iprod{y,v^*}}/(2R)\geq a$.
  Since $2a\sqrt n\,x_i=\sqrt n\,y_i/M$, this rule produces exactly the labels $\widehat x=\bbr(y)$ in \eqref{eff:eq:label-kernel}.
  Taking $t=a^2/4$ in \cref{lem:vector-rounding} and using $\abs{\iprod{\widehat x,x^*}}/n=1-2\err(\widehat x,x^*)$, the normalized overlap is at least $a^2/2=b/(512R^2)$ except with conditional probability at most $e^{-2nt^2}=e^{-na^4/8}=e^{-nb/(2048M^2)}$.
  Combining the two failure probabilities proves \cref{eff:eq:ideal-utility}.
\end{proof}

Combining the localization and powered-law comparisons \cref{eff:eq:localization-comparison,eff:eq:phase-utility-comparison} shows that $p^{\mathrm{sym}}_G \le 2(1 + \theta_n)^\alpha p_G^{\cB_R}$ pointwise on $\cB_R$, so applying clipped randomized rounding $\bbr$ (\cref{eff:eq:label-kernel}) transfers the failure bound \cref{eff:eq:ideal-utility} to $p^{\mathrm{sym}}_G$ up to this constant factor.
Canonicalization preserves absolute overlap, so the exact same guarantee holds after rounding and canonicalizing $Y \sim p^+_G$.

\subsubsection{Choosing the radius of the output ball}
\label{eff:sec:output-radius}

We now verify that the output radius $R$ and smoothing scale $\sigma$ can satisfy all constraints simultaneously, independently of $n$.
To ensure that truncating the full powered distribution to $\cB_R$ costs only exponentially small probability (as used in \cref{eff:lem:amplified-law}), we set $R = 4\sqrt{1 + \sigma^2/\alpha}$ in \cref{eff:eq:output-domain}, a constant multiple of the flattened Gaussian scale $\sqrt{1 + \sigma^2/\alpha}$.
At the same time, \cref{eff:eq:scale-conditions} imposes three upper bounds. The Gaussian density comparison used for privacy and localization requires $2R/\sigma^2 \le 9/2$, the curvature bound ensuring joint log-concavity in \cref{eff:lem:localized-phases} requires $6(R+2)(1+\delta_{\scrA})/\sigma^2 \le 2\beta a$, and the privacy-extension step in \cref{eff:sec:privacy-extension} requires $b_\sigma = \alpha R/\sigma^2 \le sh/(8\Delta)$ so that linear depth beats the reference-domination rate.
For fixed $\alpha$, increasing $\sigma$ gives $R \asymp \sigma/\sqrt{\alpha}$, so the first two ratios scale as $O(1/(\sigma\sqrt{\alpha}))$ and $b_\sigma$ scales as $O(\sqrt{\alpha}/\sigma)$; all three tend to zero as $\sigma \to \infty$.
We can therefore fix a sufficiently large public constant $\sigma \ge 1$ and the corresponding $R$, both depending only on $d, \gamma, \eps$, so that every condition in \cref{eff:eq:scale-conditions} holds simultaneously.

\subsubsection{Sampling guarantees and privacy repair}
\label{eff:sec:capped-sampling}

We now account for approximate sampling of the single flattened component $p^+_{G, \scrA}$ and for the small probability that the sketch $\scrA$ fails RIP.
Our analysis relies on the following distributional guarantee for a polynomial-time component sampler, which bounds the symmetrized sample law in total variation by a density within $e^{\pm\xi}$ of $p^{\mathrm{sym}}_{G, \scrA}$.
We then average over sketches, round to labels, and restore pure $\eps$-DP on certified graphs by mixing with uniform labels at an appropriate rate.
Conditional on $\scrA$ satisfying RIP at rank~$2$, the finite-time sampler introduces two distinct errors relative to exact sampling from $p^{\mathrm{sym}}_{G, \scrA}$. Pointwise approximation of $J^+_{G, \scrA}$ via cached grid evaluations shifts the Metropolis walk's stationary density by a multiplicative factor within $e^{\pm\xi}$, which we absorb directly into the privacy parameter of the comparison distribution $\overline P_{G, \scrA}$. Finite mixing of the walk and inaccurate integral estimates (including fallback defaults when a runtime cap is reached) contribute an exponentially small total variation error $\delta_n$; below, we combine $\delta_n$ with the exponentially small RIP-failure probability of $\scrA$ and repair the resulting total variation error by mixing with uniform labels.

\begin{lemma}[Distributional guarantee for one powered component]\label{eff:lem:component-sampler}
  Fix $0<\xi\le1$ and $A>0$, and set $\delta_n=e^{-An}$.
  There is an auxiliary sampling procedure that assigns a random vector $Y_{G,\scrA}\in\cB_R$ to every graph $G$ and sketch $\scrA$.
  Let $\widehat P_{G,\scrA}$ be the law of $SY_{G,\scrA}$, where $S$ is an independent uniform sign.
  For every certified graph $G$ and every map $\scrA$ that satisfies RIP at rank $2$, there is a symmetric probability distribution $\overline P_{G,\scrA}$, with density $\overline p_{G,\scrA}$, such that
  \[
    \|\widehat P_{G,\scrA}-\overline P_{G,\scrA}\|_{\mathrm{TV}}\le\delta_n,
    \qquad
    e^{-\xi}p^{\mathrm{sym}}_{G,\scrA}(y)\le\overline p_{G,\scrA}(y)
    \le e^\xi p^{\mathrm{sym}}_{G,\scrA}(y)\quad(y\in\cB_R).
  \]
  Here $p^{\mathrm{sym}}_{G,\scrA}$ is the symmetrization of the single powered component distribution in \cref{eff:eq:single-phase-law,eff:eq:symmetrized-law}. The procedure runs in worst-case time polynomial in $n$, where the degree and coefficients depend only on $d, \gamma, \eps, \xi, A$.
\end{lemma}

We defer the proof of \cref{eff:lem:component-sampler} to \cref{sec:sbm-ks-deferred-component-sampler}.

\paragraph{The sampled label distribution and its private comparison distribution.}
We set the pointwise approximation tolerance to $\xi := \min\{1, \eps/64\}$.
Given $G \in \mathcal C$, we draw the random map $\scrA$ and run the sampler of \cref{eff:lem:component-sampler} with parameters $\xi$ and $\delta_n = e^{-12n}$ to obtain $Y = Y_{G,\scrA}$.
For the analysis, we let $P_G$ denote the distribution of $S\widetilde x$, where $\widetilde x = \bbr(Y)$ is rounded via \cref{eff:eq:label-kernel} and $S \in \{\pm 1\}$ is an independent uniform sign; by the sign-equivariance of rounding (\cref{eff:eq:rounding-reflection}), $P_G$ coincides with the distribution on $\signs^n$ obtained by rounding the symmetrized continuous draw $SY$ analyzed in \cref{eff:lem:component-sampler}.

For each RIP sketch $\scrA$, \cref{eff:lem:component-sampler} gives a comparison density $\overline p_{G,\scrA}$ within $e^{\pm\xi}$ of $p_{G,\scrA}^{\mathrm{sym}}$.
Recall from our symmetrized-privacy lemma (\cref{eff:lem:single-phase}) that once $(1 + e^{2\beta\Delta}) e^{-9n} \le 1/2$, the family $\{p_{G,\scrA}^{\mathrm{sym}} : G \in \mathcal C\}$ is $\eps_{\mathrm{sym}}$-DP with $\eps_{\mathrm{sym}} = \eps_{\mathrm{amp}} + 2\alpha\log\bigl(1 + 2e^{2\beta\Delta} e^{-9n/2}\bigr)$ (\cref{eff:eq:phase-privacy}), where $\eps_{\mathrm{amp}} = 2\alpha\beta\Delta \le \eps/16$.
For all sufficiently large $n$ (say $n \ge n_0$, where $n_0$ depends only on $d, \gamma, \eps$), we have $(1 + e^{2\beta\Delta}) e^{-9n} \le 1/2$, $\alpha\log\bigl(1 + 2e^{2\beta\Delta} e^{-9n/2}\bigr) \le \xi$, and $\alpha\log(1 + \theta_n) \le \xi$ (where $\theta_n = 2e^{-9n/2}$ is the localization error from \cref{eff:lem:localization-comparison}, used below).
We then define $\overline P_G$ on $\signs^n$ by averaging $\overline p_{G,\scrA}$ over $\scrA$ conditional on the graph-independent RIP event and applying the randomized rounding \cref{eff:eq:label-kernel}.
We set the comparison privacy budget to $\eps_a := \eps/4$. Combining the $\eps_{\mathrm{sym}}$-DP guarantee for $p_{G,\scrA}^{\mathrm{sym}}$ with the $e^{\pm\xi}$ pointwise bound between $\overline p_{G,\scrA}$ and $p_{G,\scrA}^{\mathrm{sym}}$, we see that for every fixed RIP sketch the privacy loss of $\overline p_{G,\scrA}$ between adjacent certified graphs is at most
\[
  \eps_{\mathrm{sym}}+2\xi
  \le\eps_{\mathrm{amp}}+4\xi
  \le\frac\eps{16}+\frac\eps{16}=\frac\eps8\le\eps_a\,.
\]
Averaging over the graph-independent conditional law of $\scrA$ and rounding therefore shows that $\{\overline P_G : G \in \mathcal C\}$ is $\eps_a$-DP between adjacent certified graphs.
Meanwhile, \cref{eff:lem:component-sampler} bounds the conditional total variation error by $e^{-12n}$ on every RIP sketch, rounding cannot increase total variation distance, and $\scrA$ fails RIP with probability at most $e^{-12n}$.
Combining these two sources of error gives, for every $G \in \mathcal C$,
\begin{equation}\label{eff:eq:actual-tv-error}
  \|P_G-\overline P_G\|_{\mathrm{TV}}\le2e^{-12n}\le\tau_n,
  \qquad \tau_n=e^{-10n}.
\end{equation}

\paragraph{Repairing total variation error.}
Total variation closeness does not preserve pure $\eps$-DP, so we apply the uniform-mixture repair of Balcer and Vadhan~\cite[Lemma~3.2]{balcer2019finite} to absorb the additive error in each output probability.

\begin{lemma}[Privacy repair for total variation error]
  \label{lem:privacy-repair-tv}
  Let $\cD$ be a dataset space, and let $\Omega$ be a finite output space with $N$ elements.
  Fix $\eps_p > 0$, $0 \le \eps_a \le \eps_p$, and $\tau \in [0,1]$.
  Suppose that $\{\overline P_D\}_{D \in \cD}$ is an $\eps_a$-DP family and that the actual output distributions $P_D$ satisfy
  \[
    \|P_D-\overline P_D\|_{\mathrm{TV}}\le\tau
    \qquad(D\in\cD).
  \]
  Let $U$ be uniform on $\Omega$ and define
  \begin{equation}\label{eq:privacy-repair-tv-mixture}
    \lambda=\frac{N(1+e^{\eps_a})\tau}{e^{\eps_p}-1+N(1+e^{\eps_a})\tau},\qquad
    Q_D=(1-\lambda)P_D+\lambda U.
  \end{equation}
  Then $\{Q_D\}_{D\in\cD}$ is $\eps_p$-DP, and
  \[
    \|Q_D-P_D\|_{\mathrm{TV}}\le\lambda,\qquad
    \|Q_D-\overline P_D\|_{\mathrm{TV}}
    \le\lambda+(1-\lambda)\tau.
  \]
  The same conclusions hold for any larger mixing weight in $[\lambda,1]$, with that weight substituted in the utility bounds.
\end{lemma}

\begin{proof}
  Let $a_\tau=(1+e^{\eps_a})\tau$ denote the additive privacy error induced by the total variation comparison.
  For adjacent datasets $D,D'$ and an output $y\in\Omega$, let $P_D(y)=P_D(\{y\})$ and use the total variation bound twice to obtain
  \[
    P_D(y)
    \le\overline P_D(y)+\tau
    \le e^{\eps_a}\overline P_{D'}(y)+\tau
    \le e^{\eps_a}P_{D'}(y)+a_\tau.
  \]
  Since $\eps_a\le\eps_p$, it follows that
  \[
    Q_D(y)-e^{\eps_p}Q_{D'}(y)
    \le(1-\lambda)a_\tau-\frac{\lambda(e^{\eps_p}-1)}{N}
    =0.
  \]
  Summing over any subset of $\Omega$ proves privacy.
  This argument also covers $\tau=0$, when $a_\tau=\lambda=0$, and it does not require $\eps_a>0$.
  The utility bounds follow from $Q_D-P_D=\lambda(U-P_D)$ and
  \[
    Q_D-\overline P_D
    =(1-\lambda)(P_D-\overline P_D)+\lambda(U-\overline P_D).
  \]
  Finally, increasing the mixing weight makes the upper bound in the privacy comparison nonpositive and gives the stated utility bounds by the same identities.
\end{proof}

\begin{corollary}[Pure privacy on certified graphs]\label{eff:cor:certified-privacy}
  Let $U_{1,n}$ be the uniform distribution on $\{\pm 1\}^n$ and set the post-repair privacy budget to $\eps_p := \eps / 2$.
  For every $n \ge n_0$ and every certified graph $G \in \mathcal C$, define
  \begin{equation}\label{eff:eq:repaired-law}
    \lambda_n = \frac{2^n(1 + e^{\eps_a})\tau_n}{e^{\eps_p} - 1 + 2^n(1 + e^{\eps_a})\tau_n},
    \qquad
    P'_G = (1 - \lambda_n) P_G + \lambda_n U_{1,n},
  \end{equation}
  where $\eps_a = \eps / 4$ and $\tau_n = e^{-10n}$ from \cref{eff:eq:actual-tv-error}.
  Then the repaired family $\{P'_G : G \in \mathcal C\}$ is $\eps_p$-DP between all adjacent certified graphs, and for every $G \in \mathcal C$,
  \begin{equation}\label{eff:eq:repair-loss}
    \|P'_G - \overline P_G\|_{\mathrm{TV}}
    \le \lambda_n + (1 - \lambda_n)\tau_n,
    \qquad
    \lambda_n \le \frac{1 + e^{\eps_a}}{e^{\eps_p} - 1} e^{-(10 - \log 2)n}.
  \end{equation}
\end{corollary}

\begin{proof}
  We apply \cref{lem:privacy-repair-tv} on the certified class $\mathcal C$ with finite output space $\Omega = \{\pm 1\}^n$ (size $N = 2^n$), comparison privacy $\eps_a = \eps/4 \le \eps/2 = \eps_p$, target privacy $\eps_p$, and the uniform total variation bound $\|P_G - \overline P_G\|_{\mathrm{TV}} \le \tau_n$ from \cref{eff:eq:actual-tv-error}.
  This establishes $\eps_p$-DP for $\{P'_G : G \in \mathcal C\}$ and the total variation bound in \cref{eff:eq:repair-loss}. Dropping the nonnegative term $2^n(1 + e^{\eps_a})\tau_n$ from the denominator of $\lambda_n$ gives $\lambda_n \le \frac{1 + e^{\eps_a}}{e^{\eps_p} - 1} 2^n e^{-10n} = \frac{1 + e^{\eps_a}}{e^{\eps_p} - 1} e^{-(10 - \log 2)n}$.
\end{proof}

\subsubsection{Extending privacy to every graph}
\label{eff:sec:privacy-extension}

By \cref{eff:cor:certified-privacy}, the repaired symmetrized distribution $P'_G$ in \cref{eff:eq:repaired-law} is $\eps_p$-DP between adjacent certified graphs.
To extend this guarantee to \emph{every} graph using our privacy extension lemma (\cref{lem:privacy-extension}) and our stable depth $\dep(G)$ from \cref{eff:eq:depth}, the remaining ingredient is a public reference distribution that dominates $P'_G$ on $\mathcal C$ with an exponential factor small enough to be dominated by linear depth.
Outside $\mathcal C$, our sampler has no privacy guarantee and we must fall back to a graph-independent reference distribution $U_{2,n}$. Switching abruptly from $P'_G$ on $\mathcal C$ to $U_{2,n}$ outside $\mathcal C$ would violate pure $\eps$-DP across the boundary of $\mathcal C$, because the ratio $P'_G(x)/U_{2,n}(x)$ can be large. Smooth depth-based mixing avoids this jump whenever $P'_G \le R_{2,n} U_{2,n}$, and to keep the fallback probability $R_{2,n} e^{-s\dep(G)}$ exponentially small at linear depth $\dep(G) = \Omega(n)$ for every fixed $\eps > 0$, we need the exponential rate of $R_{2,n}$ to be smaller than $s\dep(G)/n$ (so a naive uniform reference on $\{\pm 1\}^n$, which can incur $R_{2,n} = 2^n$, fails when $\eps$ is small).

\paragraph{A Gaussian reference envelope.}
We first dominate the full comparison law $p_G^{\cB_R}$ (the restriction of the full smoothed-and-flattened law $p_G$ in \cref{eff:eq:full-powered-law} to $\cB_R$) by a centered Gaussian restricted to $\cB_R$,
\begin{equation}\label{eff:eq:gaussian-reference}
  p_{\mathrm{ref}}(y)\propto e^{-\alpha n\|y\|_2^2/(2\sigma^2)}\mathbf1_{\cB_R}(y),
\end{equation}
which is independent of $G$ and $\scrA$ and has pre-restriction covariance $\sigma^2 I / (\alpha n)$.

\begin{lemma}[Gaussian envelope of the full comparison law]
  \label{eff:lem:reference-envelope}
  Recalling $b_\sigma = \alpha R / \sigma^2$ from \cref{eff:eq:output-domain}, for every graph $G$, every fixed map $\scrA$, and every $y \in \cB_R$,
  \begin{equation}\label{eff:eq:ideal-privacy-envelope}
    e^{-b_\sigma n}p_{\mathrm{ref}}(y)
    \le p_{G}^{\cB_R}(y)
    \le e^{b_\sigma n}p_{\mathrm{ref}}(y).
  \end{equation}
\end{lemma}

\begin{proof}
  Since $\|\phi(z)\|_2=1$, the sum of Gaussian densities $\varphi_\sigma(y-\phi(z))+\varphi_\sigma(y+\phi(z))$ equals
  \[
    2\left(\frac{n}{2\pi\sigma^2}\right)^{n/2}
    e^{-n(\|y\|_2^2+1)/(2\sigma^2)}
    \cosh\left(\frac{n\langle y,\phi(z)\rangle}{\sigma^2}\right).
  \]
  On $\cB_R$, the hyperbolic cosine lies between $1$ and $e^{nR/\sigma^2}$.
  Integration over the latent distribution, powering, and normalization give \cref{eff:eq:ideal-privacy-envelope}.
\end{proof}

We next turn $p_{\mathrm{ref}}$ into an efficiently sampleable public label distribution $U_{2,n}$ that dominates the repaired certified distribution $P'_G$ everywhere on $\mathcal C$.
Let $V_{0,n}$ be the label distribution induced by $p_{\mathrm{ref}}$ followed by the randomized rounding in \cref{eff:eq:label-kernel}.
Because $R^2 > 16\sigma^2/\alpha$, a single draw $Z \sim \mathcal N(0, \sigma^2 I / (\alpha n))$ falls outside $\cB_R$ with probability at most $\Pr[\chi_n^2 > 16n] \le e^{-6n}$; running two independent rejection-sampling attempts (and falling back to uniform labels $U_{1,n}$ if both fail) produces a public, sign-invariant label distribution $V_n$ with a public failure probability $r_n \ge 0$ satisfying
\begin{equation}\label{eff:eq:reference-implementation}
  V_n = (1 - r_n) V_{0,n} + r_n U_{1,n},
  \qquad r_n \le e^{-12n},
  \qquad V_{0,n} \le 2 V_n
\end{equation}
for all $n \ge n_0$.

\begin{lemma}[Public reference domination on certified graphs]\label{eff:lem:outer-reference}
  Set $K_n := 4e^{b_\sigma n + 2\xi}$ and define the public mixture distribution $U_{2,n}$ and domination constant $R_{2,n}$ by
  \begin{equation}\label{eff:eq:outer-reference}
    \begin{gathered}
      a_{2,n} = (1 - \lambda_n) K_n,
      \qquad b_{2,n} = \lambda_n + (1 - \lambda_n)\tau_n 2^n, \\
      R_{2,n} = a_{2,n} + b_{2,n},
      \qquad U_{2,n} = \frac{a_{2,n} V_n + b_{2,n} U_{1,n}}{R_{2,n}}.
    \end{gathered}
  \end{equation}
  Then $U_{2,n}$ is efficiently sampleable, invariant under a global sign flip, and for every $n \ge n_0$ and every certified graph $G \in \mathcal C$ it dominates the repaired distribution $P'_G$ of \cref{eff:eq:repaired-law}:
  \begin{equation}\label{eff:eq:outer-envelope-rate}
    P'_G \le R_{2,n} U_{2,n},
    \qquad
    1 \le R_{2,n} \le K_n + \tau_n 2^n \le 5e^{b_\sigma n + 2\xi}.
  \end{equation}
\end{lemma}

\begin{proof}
  For each certified graph $G \in \mathcal C$ and every RIP sketch $\scrA$, combining the sampler's $e^\xi$ upper bound (\cref{eff:lem:component-sampler}) with the powered-law and localization comparisons (\cref{eff:eq:phase-utility-comparison,eff:eq:localization-comparison}) and using $\alpha\log(1 + \theta_n) \le \xi$ (valid for $n \ge n_0$), we obtain the pointwise density bound
  \begin{equation}\label{eff:eq:comparison-law}
    \overline p_{G,\scrA}(y)
    \le 2e^{2\xi} p_G^{\cB_R}(y)
    \qquad (y \in \cB_R).
  \end{equation}
  Applying the Gaussian envelope of \cref{eff:lem:reference-envelope} ($p_G^{\cB_R} \le e^{b_\sigma n} p_{\mathrm{ref}}$), averaging over $\scrA$ conditional on RIP, applying the randomized rounding \cref{eff:eq:label-kernel}, and using $V_{0,n} \le 2 V_n$ from \cref{eff:eq:reference-implementation} gives
  \begin{equation}\label{eff:eq:good-law-envelope}
    \overline P_G \le K_n V_n,
    \qquad K_n = 4e^{b_\sigma n + 2\xi}.
  \end{equation}
  Next, for every label vector $x \in \{\pm 1\}^n$, the total variation bound \cref{eff:eq:actual-tv-error} gives $P_G(x) \le \overline P_G(x) + \tau_n = \overline P_G(x) + \tau_n 2^n U_{1,n}(x)$, and hence the measure bound $P_G \le K_n V_n + \tau_n 2^n U_{1,n}$.
  Substituting this bound into $P'_G = (1 - \lambda_n) P_G + \lambda_n U_{1,n}$, we obtain
  \[
    P'_G
    \le (1 - \lambda_n) K_n V_n + \bigl(\lambda_n + (1 - \lambda_n)\tau_n 2^n\bigr) U_{1,n}
    = R_{2,n} U_{2,n}.
  \]
  Since $V_n$ and $U_{1,n}$ are each efficiently sampleable and invariant under a global sign flip, so is their fixed mixture $U_{2,n}$.
  Finally, $R_{2,n} \ge 1$ because $P'_G$ and $U_{2,n}$ are probability distributions, while $K_n \ge 4 > 1$ and $\tau_n 2^n = e^{-(10 - \log 2)n} \le 1$ imply $R_{2,n} = (1 - \lambda_n) K_n + \lambda_n + (1 - \lambda_n)\tau_n 2^n \le K_n + \tau_n 2^n \le 5e^{b_\sigma n + 2\xi}$.
\end{proof}

We now apply our privacy extension lemma (\cref{lem:privacy-extension}) to extend pure privacy from $\mathcal C$ to every $n$-vertex graph, and pass from the auxiliary symmetrized law to our canonicalized single-orientation output. For any fixed distribution $P \le R_{2,n} U_{2,n}$, the mixing weight $w_n(u)$ defined below vanishes at $u = 0$ (so uncertified graphs sample solely from $U_{2,n}$), satisfies $1 - w_n(u) \le R_{2,n} e^{-su}$, and ensures that changing $u$ by at most one changes every output probability of $(1 - w_n(u)) U_{2,n} + w_n(u) P$ by at most a factor of $e^s$.

\begin{corollary}[Pure $\eps$-DP on all graphs]\label{eff:cor:extended-privacy}
  With $s = \eps/2$ and $R_{2,n}$ from \cref{eff:eq:outer-reference}, define the mixing weight $w_n(u) := \frac{e^{su} - 1}{e^{su} + R_{2,n} - 1}$ ($u \ge 0$) and the auxiliary extended distribution
  \begin{equation}\label{eff:eq:final-law}
    P''_G =
    \begin{cases}
      (1 - w_n(\dep(G))) U_{2,n} + w_n(\dep(G)) P'_G, & G \in \mathcal C, \\
      U_{2,n}, & G \notin \mathcal C.
    \end{cases}
  \end{equation}
  Then, for every $n \ge n_0$:
  \begin{enumerate}
    \item The family $\{P''_G\}$ is $\eps$-DP across \emph{all} $n$-vertex graphs, including adjacent pairs crossing the boundary of $\mathcal C$.
    \item For every certified graph $G \in \mathcal C$,
    \[
      \|P''_G - P'_G\|_{\mathrm{TV}} \le R_{2,n} e^{-s\dep(G)}.
    \]
    \item Sampling from the single oriented component on the informative branch (without drawing the auxiliary sign $S$) using the same mixture weights $w_n(\dep(G))$ and $\lambda_n$, and applying canonicalization $\bbc$ once at the end, produces an output $\widehat x$ satisfying
    \begin{equation}\label{eff:eq:canonical-output-law}
      \Pr(\widehat x \in E \mid G)
      = P''_G\bigl(\{x \in \{\pm 1\}^n : \bbc(x) \in E\}\bigr)
      \qquad (E \subseteq \{\pm 1\}^n).
    \end{equation}
    In particular, $\widehat x$ is $\eps$-DP on every $n$-vertex graph, and every absolute-overlap event has the same probability under $\widehat x$ as under $P''_G$.
  \end{enumerate}
\end{corollary}

\begin{proof}
  All three hypotheses of \cref{lem:privacy-extension} hold on $n$-vertex graphs with certified class $\mathcal C$, base privacy $\eps_p = \eps/2$, reference $U_{2,n}$, domination constant $R_{2,n}$, stable depth $\dep$, and rate $s = \eps/2$. Specifically, $\{P'_G : G \in \mathcal C\}$ is $\eps_p$-DP between adjacent certified graphs by \cref{eff:cor:certified-privacy}, $P'_G \le R_{2,n} U_{2,n}$ on $\mathcal C$ by \cref{eff:lem:outer-reference}, and $\dep$ vanishes outside $\mathcal C$ with edge sensitivity at most one by \cref{eff:lem:graph-event}.
  \Cref{lem:privacy-extension} and \cref{eq:privacy-extension-utility} therefore give $(\eps_p + s) = \eps$-DP of $\{P''_G\}$ on all graphs as well as $\|P''_G - P'_G\|_{\mathrm{TV}} \le R_{2,n} e^{-s\dep(G)}$ for every $G \in \mathcal C$.

  For the third assertion, note first that $w_n(0) = 0$ and $\dep(G) > 0$ implies $G \in \mathcal C$, so the certified sampler is invoked only on $\mathcal C$.
  Let $\widetilde x$ be the pre-canonicalization label vector produced by the single-orientation procedure, and let $S \in \{\pm 1\}$ be an independent uniform sign.
  Multiplication by $S$ commutes with both the repair and extension mixtures and leaves the sign-invariant references $U_{1,n}$ and $U_{2,n}$ unchanged, so $S\widetilde x$ has distribution $P''_G$.
  Since $\bbc(\widetilde x) = \bbc(S\widetilde x)$, we get \cref{eff:eq:canonical-output-law}.
  Pure $\eps$-DP of $\widehat x$ on every graph then follows by post-processing, and $|\langle \bbc(x), x^* \rangle| = |\langle x, x^* \rangle|$ preserves every absolute-overlap event.
\end{proof}

\subsubsection{The final algorithm and its guarantees}
\label{eff:sec:final-algorithm}

We now put all the pieces together to complete our weak-recovery algorithm and prove its privacy and recovery guarantees below.

\begin{figure}[htbp]
\begin{algorithmbox}[Efficient private weak recovery above the Kesten--Stigum threshold]
  \label{eff:alg:recovery}
  ~\\
  \textbf{Input:} An $n$-vertex graph $G$ and public parameters $d,\gamma,\eps$.
  \begin{enumerate}
    \item If $n<n_0$, draw $\widetilde x$ as independent uniform signs and proceed to step~6.
    \item Construct the Bethe--Hessian certificate matrix $Q_G$ (\cref{bhc:prop:certificate}) and compute the certified depth $\dep(G)$ (\cref{eff:eq:depth}).
    \item With probability $1-w_n(\dep(G))$, draw $\widetilde x$ from the outer public reference $U_{2,n}$ (\cref{eff:eq:outer-reference}) and proceed to step~6.
    \item With probability $\lambda_n$, draw $\widetilde x$ from the inner reference $U_{1,n}$ (uniform on $\{\pm1\}^n$) and proceed to step~6.
    \item Draw a random sign sketch $\scrA$, run the polynomial-time component sampler of \cref{eff:lem:component-sampler} (targeting the positive flattened component $p^+_{G,\scrA}$ with tolerance $\xi = \min\{1, \eps/64\}$ and total variation error $\delta_n = e^{-12n}$) to obtain $Y = Y_{G,\scrA} \in \cB_R$, and apply clipped randomized rounding (\cref{eff:eq:label-kernel}) to obtain $\widetilde x = \bbr(Y)$.
    \item Return the canonicalized labeling $\widehat x=\widetilde x_1\widetilde x$.
  \end{enumerate}
\end{algorithmbox}
\end{figure}

\begin{proof}[Proof of \cref{thm:weak-recovery-ks}]
  We run \cref{eff:alg:recovery} with the public constants from \cref{eff:sec:certified-sampler,eff:sec:localization,eff:sec:amplified-law,eff:sec:capped-sampling}, choosing the smoothing scale $\sigma \ge 1$ and output radius $R = 4\sqrt{1 + \sigma^2/\alpha}$ to satisfy \cref{eff:eq:scale-conditions} (justified in \cref{eff:sec:output-radius}).
  We pick $n_0$ large enough to meet the size requirements of all preceding lemmas, ensure that all capped feasible sets contain $I/n$, keep all SBM edge probabilities in $[0, 1]$, and absorb the constant prefactors in \cref{eff:eq:final-failure} below into a single exponential bound $e^{-c_1 n}$.
  Every constant depends only on $d, \gamma, \eps$, and every step of \cref{eff:alg:recovery} runs in worst-case polynomial time in $n$ (using the polynomial-time component sampler of \cref{eff:lem:component-sampler} and two-attempt Gaussian rejection sampling for $U_{2,n}$).

  \paragraph{Privacy.}
  For $n < n_0$, step~1 of \cref{eff:alg:recovery} ignores the graph completely and is therefore trivially $\eps$-DP.
  For every $n \ge n_0$, \cref{eff:cor:extended-privacy} guarantees that the canonicalized output $\widehat x$ is $\eps$-DP across all neighboring $n$-vertex graphs.

  \paragraph{Utility.}
  Fix an even $n \ge n_0$ and any balanced planted labeling $x^* \in \{\pm 1\}^n$.
  We bound the probability that $\tfrac{1}{n}|\langle \widehat x, x^* \rangle| < c_0$ with $c_0 := b / (512 R^2)$ (where $b = \rho^2/8 = \eta/(16K)$ is the SDP planted-overlap threshold from \cref{eff:eq:geometry-constants} and $R$ is the output-ball radius) by combining the four sources of failure:
  \begin{enumerate}
    \item \emph{Typical graph event:} By \cref{eff:lem:graph-event}, the event \cref{eff:eq:useful-graph} (in particular, $G \in \mathcal C$, $(v^*)^\top X_G v^* > b$, and $\dep(G) \ge hn/(2\Delta)$) fails with probability at most $C_g e^{-c_g n}$.
    \item \emph{Comparison distribution:} Conditional on \cref{eff:eq:useful-graph}, combining the full-law utility bound (\cref{eff:eq:ideal-utility}) with the pointwise density upper bound $\overline p_{G,\scrA} \le 2e^{2\xi} p_G^{\cB_R}$ (\cref{eff:eq:comparison-law}) shows that a draw from $\overline P_G$ fails to achieve overlap $c_0$ with probability at most $2 e^{2\xi} C_u e^{-c_u n}$, uniformly over the averaged RIP sketches.
    \item \emph{Uniform-mixture repair:} By \cref{eff:cor:certified-privacy} (\cref{eff:eq:repair-loss}), replacing $\overline P_G$ by the repaired distribution $P'_G$ adds at most $\lambda_n + (1 - \lambda_n)\tau_n \le \bigl(1 + \frac{1 + e^{\eps_a}}{e^{\eps_p} - 1}\bigr) e^{-(10 - \log 2)n}$ to the failure probability.
    \item \emph{Privacy extension:} On \cref{eff:eq:useful-graph}, combining $\dep(G) \ge hn/(2\Delta)$, $R_{2,n} \le 5e^{b_\sigma n + 2\xi}$ (\cref{eff:eq:outer-envelope-rate}), and $b_\sigma \le sh/(8\Delta)$ (\cref{eff:eq:scale-conditions}) with \cref{eff:cor:extended-privacy} shows that passing from $P'_G$ to $P''_G$ adds at most
    \[
      R_{2,n} e^{-s\dep(G)}
      \le 5e^{2\xi} e^{-(sh/(2\Delta) - b_\sigma)n}
      \le 5e^{2\xi} e^{-3shn/(8\Delta)}.
    \]
  \end{enumerate}
  Since canonicalization preserves absolute overlap identically (\cref{eff:cor:extended-privacy}), summing the four bounds gives
  \begin{equation}\label{eff:eq:final-failure}
    \begin{aligned}
      \Pr\Paren{\frac{|\langle \widehat x, x^* \rangle|}{n} < \frac{b}{512 R^2}}
      \le{}& C_g e^{-c_g n} + 2e^{2\xi} C_u e^{-c_u n} \\
      &+ \left(1 + \frac{1 + e^{\eps_a}}{e^{\eps_p} - 1}\right) e^{-(10 - \log 2)n}
       + 5e^{2\xi} e^{-3shn/(8\Delta)}.
    \end{aligned}
  \end{equation}
  Hence, for all sufficiently large $n$, the right-hand side is at most $e^{-c_1 n}$ for a constant $c_1 > 0$ depending only on $d, \gamma, \eps$, uniformly over all balanced planted labelings $x^*$.
\end{proof}

\begingroup
\subsection{Failure of direct quadratic sampling}\label{ks:sec:quadratic-failure}

In \cref{sec:ks-constant-privacy}, our sketch-and-decode mechanism hits a constant privacy threshold $\eps_0(\gamma, d)$ because sampling an $O(n)$-dimensional sketch incurs an $O_{\gamma, d}(1/\eps)$ objective loss that must stay below the constant signal window of the penalized SDP.
One might suspect that this threshold is a computational artifact of relaxing to an SDP and sketching into continuous space, and that a computationally unconstrained one-shot exponential mechanism directly over the discrete labelings $\{\pm 1\}^n$ with quadratic score $x^\top Q_G x$ (or any other bounded-row-sum, bounded-sensitivity symmetric matrix $M_G$, such as a degree-truncated adjacency matrix) could achieve weak recovery at arbitrarily small $\eps > 0$.
We show below that this constant-$\eps$ barrier already holds information-theoretically for any such quadratic exponential mechanism over $\{\pm 1\}^n$ whenever $\eps$ lies below the ratio of the matrix's edge sensitivity to its maximum row sum.

\begin{proposition}[Failure of the quadratic exponential mechanism]\label{ks:prop:quadratic-failure}
  Let $M_G \in \R^{n \times n}$ be symmetric matrices computed from the graph and public parameters, with constants $K, L > 0$ independent of $n$ such that, for every graph $G$ and every neighboring pair $G \sim G'$,
  \begin{equation}\label{ks:eq:quadratic-matrix-bounds}
    \norm{M_G}_{\infty \to \infty} = \max_i \sum_j \abs{(M_G)_{ij}} \le K,
    \qquad
    \norm{M_G - M_{G'}}_{1,1} = \sum_{i,j} \abs{(M_G - M_{G'})_{ij}} \le L.
  \end{equation}
  Then the exponential mechanism
  \[
    \Pr[X = x \mid G] = \frac{1}{Z_G}
    \exp\Paren{\frac{\eps}{2L} x^\top M_G x},
    \qquad x \in \{\pm 1\}^n,
  \]
  is $\eps$-DP.
  Moreover, for the constant $\eps_{\mathrm{fail}} := L / K > 0$, whenever $\eps < \eps_{\mathrm{fail}}$ the mechanism fails to achieve weak recovery. Specifically, for every graph $G$ and every $z \in \{\pm 1\}^n$,
  \begin{equation}\label{ks:eq:quadratic-failure}
    \E\Brac{\frac{\iprod{X, z}^2}{n^2} \,\middle|\, G} \le \frac{1}{n(1 - \eps / \eps_{\mathrm{fail}})},
  \end{equation}
  and consequently $\Pr\Paren{\frac{1}{n}\abs{\iprod{X, z}} \ge a \mid G} \to 0$ as $n \to \infty$ for every fixed constant $a > 0$, uniformly over $G$ and $z$.
\end{proposition}

\begin{proof}
  For every $x \in \{\pm 1\}^n$ and every neighboring pair $G \sim G'$, we have $\abs{x^\top (M_G - M_{G'}) x} \le \norm{M_G - M_{G'}}_{1,1} \le L$, so the score $x \mapsto x^\top M_G x$ has edge sensitivity at most $L$.
  Comparing both the unnormalized weights and the normalizing constant $Z_G$ across neighboring graphs therefore shows that the mechanism is $\eps$-DP.

  We now fix a graph $G$, let $\theta := \eps / \eps_{\mathrm{fail}} = \eps K / L < 1$, and let $\mu$ denote the conditional distribution of $X$ given $G$.
  Since $x_i^2 = 1$ for every $x \in \{\pm 1\}^n$, the diagonal entries of $M_G$ contribute only a constant to the exponent, so
  \[
    \mu(x) \propto \exp\Paren{\sum_{i < j} J_{ij} x_i x_j},
    \qquad
    J_{ij} := \begin{cases}
      \frac{\eps}{L} (M_G)_{ij} & \text{if } i \ne j, \\
      0 & \text{if } i = j.
    \end{cases}
  \]
  Then $J$ is symmetric and satisfies $\sum_{k=1}^n \abs{J_{ik}} \le \theta$ for every $i \in [n]$.
  Conditional on all coordinates $X_{-i} = x_{-i}$ other than $i$, the probability that $X_i = 1$ is
  \[
    p_i(x) := \Pr_\mu[X_i = 1 \mid X_{-i} = x_{-i}] = \frac{1 + \tanh\Paren{\sum_{k=1}^n J_{ik} x_k}}{2},
  \]
  which depends only on $x_{-i}$ because $J_{ii} = 0$.
  Since $\tanh$ is $1$-Lipschitz and $\abs{x_k - y_k} = 2\,\mathbf 1_{\{x_k \ne y_k\}}$ for $x, y \in \{\pm 1\}^n$, we have
  \[
    \abs{p_i(x) - p_i(y)}
    \le \frac{1}{2} \sum_{k=1}^n \abs{J_{ik}} \abs{x_k - y_k}
    = \sum_{k=1}^n \abs{J_{ik}}\,\mathbf 1_{\{x_k \ne y_k\}}.
  \]

  We show that every column of the covariance matrix of $X$ under $\mu$ has $\ell_1$ norm at most $1 / (1 - \theta)$.
  By the sign symmetry $\mu(-x) = \mu(x)$, we have $\E_\mu[X] = 0$ and $\Pr_\mu[X_j = 1] = \Pr_\mu[X_j = -1] = 1/2$ for every $j \in [n]$.
  We fix $j \in [n]$ and let $\mu^+ := \mu(\cdot \mid X_j = 1)$ and $\mu^- := \mu(\cdot \mid X_j = -1)$.
  Then, for every $i \in [n]$,
  \[
    \operatorname{Cov}_\mu(X_i, X_j)
    = \E_\mu[X_i X_j]
    = \frac{1}{2}\Paren{\E_{\mu^+}[X_i] - \E_{\mu^-}[X_i]}.
  \]
  Among all couplings $(X^+, X^-)$ of $\mu^+$ and $\mu^-$, we choose one minimizing the expected Hamming distance $\sum_{i=1}^n \rho_i$, where $\rho_i := \Pr[X_i^+ \ne X_i^-]$; a minimizer exists because the couplings on the finite set $\{\pm 1\}^n \times \{\pm 1\}^n$ form a compact polytope and the objective is linear.
  Under this coupling, $\rho_j = 1$, and $\abs{\operatorname{Cov}_\mu(X_i, X_j)} = \frac{1}{2}\abs{\E[X_i^+ - X_i^-]} \le \frac{1}{2}\E\abs{X_i^+ - X_i^-} = \rho_i$ for every $i \in [n]$.

  Now we fix any $i \ne j$ and form a new pair from $(X^+, X^-)$ by leaving all coordinates other than $i$ unchanged and resampling coordinate $i$ of $X^+$ and $X^-$ from $p_i(X^+)$ and $p_i(X^-)$ via a maximal coupling of the two signs (using a single shared uniform random variable $U \sim \operatorname{Unif}([0, 1])$ independent of $(X^+, X^-)$).
  For $i \ne j$, the conditional law of $X_i$ given $X_{-i}$ is the same under $\mu^+$ and under $\mu^-$ as under $\mu$, so the resampled pair is again a valid coupling of $\mu^+$ and $\mu^-$.
  Only coordinate $i$ changes, and its new disagreement probability is
  \[
    \E\abs{p_i(X^+) - p_i(X^-)}
    \le \sum_{k=1}^n \abs{J_{ik}} \rho_k
    = \abs{J_{ij}} + \sum_{k \ne j} \abs{J_{ik}} \rho_k.
  \]
  By the minimality of our chosen coupling, we obtain $\rho_i \le \abs{J_{ij}} + \sum_{k \ne j} \abs{J_{ik}} \rho_k$.
  Summing this inequality over all $i \ne j$ and using that $J$ is symmetric (so its column sums are also at most $\theta$), we find
  \[
    \sum_{i \ne j} \rho_i \le \theta + \theta \sum_{k \ne j} \rho_k,
    \qquad\text{and hence}\qquad
    \sum_{i=1}^n \abs{\operatorname{Cov}_\mu(X_i, X_j)}
    \le 1 + \sum_{i \ne j} \rho_i
    \le 1 + \frac{\theta}{1 - \theta}
    = \frac{1}{1 - \theta}.
  \]
  Consequently, for every $z \in \{\pm 1\}^n$,
  \[
    \E_\mu\Brac{\iprod{z, X}^2}
    = \sum_{i, j = 1}^n z_i z_j \operatorname{Cov}_\mu(X_i, X_j)
    \le \sum_{j=1}^n \sum_{i=1}^n \abs{\operatorname{Cov}_\mu(X_i, X_j)}
    \le \frac{n}{1 - \theta},
  \]
  and dividing by $n^2$ proves \eqref{ks:eq:quadratic-failure}.
  By Markov's inequality, for every fixed constant $a > 0$ we have
  \[
    \Pr\Paren{\frac{1}{n}\abs{\iprod{X, z}} \ge a \,\middle|\, G}
    \le \frac{1}{a^2 n(1 - \theta)} \to 0
    \qquad \text{as } n \to \infty,
  \]
  uniformly over $G$ and $z$.
\end{proof}

In particular, taking $M_G = Q_G$ from \cref{bhc:prop:certificate} (or a degree-truncated adjacency matrix) rules out weak recovery for the corresponding one-shot quadratic exponential mechanism whenever $\eps < \eps_{\mathrm{fail}} = L/K$, whereas \cref{thm:weak-recovery-ks} achieves constant overlap for every fixed $\eps > 0$. The threshold $\eps_{\mathrm{fail}} = L/K$ is invariant under rescaling $M_G$, and the same proof works when $L$ is replaced by the exact quadratic sensitivity $\sup_{G \sim G',\, x \in \{\pm 1\}^n} \abs{x^\top (M_G - M_{G'}) x}$.
\endgroup

\subsection{Deferred proofs}
\label{sec:ks-deferred}

In this subsection, we present the deferred proofs from \cref{sec:sbm-ks}.

\subsubsection{Constructing the Bethe--Hessian certificate}
\label{bhc:sec:certificate}
In this subsubsection, we carry out the Bethe--Hessian certificate construction outlined in \cref{sec:ks-constant-privacy} and prove \cref{bhc:prop:certificate}, restated below for convenience.

\restateprop{bhc:prop:certificate}

\paragraph{Truncation and walk filtering.}
We first show that the normalized planted quadratic form of the walk-filtered Bethe--Hessian remains bounded away from zero after degree truncation (\cref{bhc:lem:published}).
We then bound the row sums and edge sensitivities of the truncated matrices on every graph (\cref{bhc:lem:local}).
For a fixed integer cutoff $B$, we obtain a new graph $G_B$ by deleting every edge incident to a vertex whose degree in $G$ exceeds $B$.
Let $(W_G)_{ij}$ be the number of nonbacktracking walks of a fixed length $\ell \ge 1$ from $i$ to $j$ in $G_B$.
For a parameter $t \in (1 / (d \gamma), 1 / \sqrt d)$, define
\begin{equation}\label{bhc:eq:local-matrices}
  \begin{aligned}
    D_G^o &= \operatorname{Diag}\Paren{\deg_G(i)\, \mathbf 1_{\{\deg_G(i) \le B\}} : i \in [n]}, \\
    H_G &= t\, \operatorname{Adj}(G_B) - I - t^2 (D_G^o - I).
  \end{aligned}
\end{equation}
Note that $W_G$ is symmetric (since reversing a nonbacktracking walk from $i$ to $j$ gives one from $j$ to $i$).
We also keep each low-degree vertex's \emph{original} degree $\deg_G(i)$ in $D_G^o$ (rather than its degree in $G_B$) so that we can compare $-H_G$ directly with $\mathcal H_G(t)$ by Cauchy interlacing below.
For comparison, let $W_G^{(\infty)}$ be the matrix counting length-$\ell$ nonbacktracking walks in the original graph $G$, and define
\[
  P_G^{(\infty)} := -W_G^{(\infty)} \mathcal H_G(t) W_G^{(\infty)},
  \qquad P_G := W_G H_G W_G.
\]
In the next lemma, we choose fixed parameters $B, \ell, t$ by combining the untruncated walk-filtered witness of~\cite[Lemma~5.11]{mohanty2024robustrecovery}, a direct truncation bound on $\norm{P_G^{(\infty)} - P_G}_{1,1}$ (\cref{bhc:lem:truncation}), and the nonbacktracking spectral bound of~\cite{bordenave2015nonbacktracking}.

\begin{lemma}[Walk-filtered witness and positive eigenvalue bound]\label{bhc:lem:published}
  There are fixed $B, \ell$, $1 / (d \gamma) < t < 1 / \sqrt d < 1$, and $\alpha_{\mathrm w} > 0$ such that the following holds:
  For independent uniform planted signs $\sigma$, conditionally draw the edges independently with probabilities $d(1 + \gamma \sigma_i \sigma_j) / n$.
  Then
  \[
    \frac{1}{n} \sigma^\top W_G H_G W_G \sigma \ge \alpha_{\mathrm w}
  \]
  with probability tending to one.
  For every fixed balanced planted vector, $H_G$ has at most two positive eigenvalues with probability tending to one.
\end{lemma}

\begin{proof}
  For the first assertion, the two-community transition matrix has nontrivial eigenvector $(1, -1)$ with eigenvalue $\gamma$, and assigning each vertex the corresponding coordinate of this eigenvector gives precisely the planted labeling $\sigma$.
  By~\cite[Lemma~5.11 and its proof]{mohanty2024robustrecovery}, for a sufficiently small fixed $\delta > 0$, parameter $t = (1 + \delta) / (d\gamma)$, and a sufficiently large fixed integer $\ell \ge 1$, there exists a constant $\alpha_{\mathrm w} > 0$ such that
  \[
    \frac{1}{n}\sigma^\top P_G^{(\infty)} \sigma \ge 2\alpha_{\mathrm w}
  \]
  with probability $1 - o(1)$, where the sign is reversed relative to~\cite{mohanty2024robustrecovery} because $P_G^{(\infty)}$ uses $-\mathcal H_G(t)$.
  Since $\gamma^2 d > 1$ and $\gamma < 1$, we take $\delta < \gamma\sqrt d - 1$ so that $1 / (d\gamma) < t < 1 / \sqrt d < 1$.

  In \cref{bhc:lem:truncation} below, we prove directly that for every fixed labeling $\sigma \in \{\pm 1\}^n$ and $G \sim \operatorname{SBM}(d, \gamma, \sigma)$, with probability $1 - O_d(1/n)$ we have $\norm{P_G^{(\infty)} - P_G}_{1,1} \le C_{d,\ell}\, n e^{-B/2}$ simultaneously for every integer cutoff $B \ge 1$, where $C_{d,\ell} > 0$ depends only on $d$ and $\ell$ (giving a self-contained proof of the truncation step in~\cite[Lemma~5.14]{mohanty2024robustrecovery}).
  We choose a fixed integer $B \ge 1$ large enough that $C_{d,\ell} e^{-B/2} \le \alpha_{\mathrm w}$.
  Because this truncation bound holds uniformly over fixed labelings, it also holds when $\sigma$ is drawn as independent uniform signs.
  On the intersection of the untruncated-witness and truncation events, we have
  \[
    \frac{1}{n}\sigma^\top P_G \sigma
    \ge \frac{1}{n}\sigma^\top P_G^{(\infty)} \sigma
        - \frac{1}{n}\norm{P_G^{(\infty)} - P_G}_{1,1}
    \ge 2\alpha_{\mathrm w} - \alpha_{\mathrm w}
    = \alpha_{\mathrm w},
  \]
  where the first inequality uses $\abs{\sigma_i \sigma_j} = 1$ for all $i, j \in [n]$.

  For the second assertion, fix any balanced planted vector $x^*$.
  The balanced two-community SBM satisfies the hypotheses of \cite[Section~3.2, Theorem~4]{bordenave2015nonbacktracking}, since the connection probabilities are strictly positive, the expected degrees are all equal to $d > 1$, and the community proportions are exactly $(1/2, 1/2)$.
  This theorem shows that with probability $1 - o(1)$, the (asymmetric) nonbacktracking matrix of $G$ has two outlier eigenvalues converging to $d$ and $d \gamma$ (where $d\gamma > \sqrt d$ holds precisely because $\gamma^2 d > 1$), while all remaining (possibly complex) eigenvalues have modulus (absolute value) at most $\sqrt d + o(1)$.
  Since $1 / t > \sqrt d$, at most two real eigenvalues of the nonbacktracking matrix exceed $1 / t$.
  By the Ihara--Bass argument in \cite[Lemma~5.4]{mohanty2024robustrecovery}, the number of negative eigenvalues of the untruncated Bethe--Hessian $\mathcal H_G(t)$ is bounded by the number of real nonbacktracking eigenvalues exceeding $1 / t$, so $\mathcal H_G(t)$ has at most two negative eigenvalues.
  Finally, $-H_G$ is block-diagonal. On the vertices of degree at most $B$, it is a principal submatrix of $\mathcal H_G(t)$, and on the remaining vertices (degree exceeding $B$) it equals $(1 - t^2) I \succ 0$ (as $t < 1$).
  By Cauchy interlacing, a principal submatrix of $\mathcal H_G(t)$ has at most two negative eigenvalues, so $-H_G$ has at most two negative eigenvalues (equivalently, $H_G$ has at most two positive eigenvalues).
\end{proof}

Having established the typical-graph spectral properties of $H_G$ and $W_G$, we now prove the worst-case row-sum, column-sum, and edge-sensitivity bounds needed for differential privacy.
Here $\norm{M}_{1 \to 1} = \max_j \sum_i \abs{M_{ij}}$ denotes the maximum absolute column sum of a matrix $M$.

\begin{lemma}[Local bounds]\label{bhc:lem:local}
  For fixed $B, \ell, t$, on every graph $G$ we have
  \[
    \norm{W_G}_{\infty \to \infty} = \norm{W_G}_{1 \to 1} \le R_{\mathrm w} := B^\ell,
    \qquad
    \norm{H_G}_{\infty \to \infty} = \norm{H_G}_{1 \to 1} \le K_0 := 1 + tB + t^2 (B + 1),
  \]
  and both $W_G$ and $H_G$ have entrywise edge sensitivity $\norm{\cdot}_{1,1}$ bounded by constants depending only on $B, \ell, t$.
  Every fixed polynomial or product in $W_G, H_G, I$ has the same row-sum, column-sum, and entrywise edge-sensitivity properties, with constants depending only on $B, \ell, t$ and the polynomial or product.
\end{lemma}

\begin{proof}
  Let $G$ and $G'$ be neighboring graphs differing by the addition or deletion of a single edge $\{u, v\}$.
  In both $G_B$ and $G'_B$, every vertex has degree at most $B$.
  Moreover, only $u$ and $v$ have their degrees changed (each by $1$), so only $u$ and $v$ can cross between degree $B$ and degree $B + 1$.
  In the truncated adjacency matrix, the edge $\{u, v\}$ itself contributes at most $2$ differing entries, and if either endpoint crosses the cutoff $B$, at most $B$ other incident edges appear or disappear, contributing at most $2B$ differing entries per endpoint.
  In the diagonal matrix $D_G^o$, only the $(u,u)$ and $(v,v)$ entries can change, each by $0$ (if both degrees exceed $B$), $1$ (if both stay at most $B$), or $B$ (if the vertex crosses between $B$ and $B + 1$).
  Thus
  \[
    \norm{\operatorname{Adj}(G_B) - \operatorname{Adj}(G'_B)}_{1,1} \le 2 + 4B,
    \qquad
    \norm{D_G^o - D_{G'}^o}_{1,1} \le 2B,
  \]
  and hence $\norm{H_G - H_{G'}}_{1,1} \le t(2 + 4B) + 2 t^2 B$.

  For the row-sum bounds, since every vertex in $G_B$ has degree at most $B$, at most $B^\ell$ walks of length $\ell$ start at any given vertex, while each row of $H_G = t\,\operatorname{Adj}(G_B) - I - t^2(D_G^o - I)$ has off-diagonal sum at most $tB$ and diagonal magnitude at most $1 + t^2(B + 1)$.
  Therefore,
  \[
    \norm{W_G}_{\infty \to \infty} \le B^\ell = R_{\mathrm w},
    \qquad
    \norm{H_G}_{\infty \to \infty} \le 1 + tB + t^2 (B + 1) = K_0.
  \]
  By symmetry of $W_G$ and $H_G$, the exact same bounds hold for their maximum column sums $\norm{\cdot}_{1 \to 1}$.

  To bound $\norm{W_G - W_{G'}}_{1,1}$, note that whether a vertex sequence $(i_0, i_1, \ldots, i_\ell)$ is nonbacktracking depends only on the vertices, not on the graph.
  Hence a length-$\ell$ nonbacktracking walk present in $G_B$ but absent from $G'_B$ must use at least one directed edge of $G_B \setminus G'_B$ at some step $r \in \{1, \ldots, \ell\}$; for each such directed edge and step $r$, both its $(r - 1)$-step prefix (ending at the tail of that edge) and its $(\ell - r)$-step suffix lie in $G_B$ (of maximum degree $B$), giving at most $B^{r - 1} \cdot B^{\ell - r} = B^{\ell - 1}$ walks.
  The symmetric count applies to walks present in $G'_B$ but absent from $G_B$ (using directed edges of $G'_B \setminus G_B$).
  Summing over $r = 1, \ldots, \ell$ and using $\norm{\operatorname{Adj}(G_B) - \operatorname{Adj}(G'_B)}_{1,1} \le 2 + 4B$ for the total number of directed edges in $(G_B \setminus G'_B) \cup (G'_B \setminus G_B)$, we obtain
  \[
    \norm{W_G - W_{G'}}_{1,1} \le \ell B^{\ell - 1} (2 + 4B).
  \]

  Finally, we extend these bounds to fixed products and polynomials in $W_G, H_G, I$ (noting that $I$ has row and column bound $1$ and edge sensitivity $0$).
  Both $\norm{\cdot}_{\infty \to \infty}$ and $\norm{\cdot}_{1 \to 1}$ are submultiplicative (i.e., $\norm{AB}_{\infty \to \infty} \le \norm{A}_{\infty \to \infty} \norm{B}_{\infty \to \infty}$ and similarly for $\norm{\cdot}_{1 \to 1}$), so any fixed product maintains constant row and column bounds even when it is not symmetric.
  For any matrices $U, V, W$, swapping the order of summation gives
  \[
    \norm{U V W}_{1,1}
    = \sum_{i, j} \Abs{\sum_{a, b} U_{ia} V_{ab} W_{bj}}
    \le \sum_{a, b} \abs{V_{ab}} \Paren{\sum_i \abs{U_{ia}}} \Paren{\sum_j \abs{W_{bj}}}
    \le \norm{U}_{1 \to 1}\, \norm{V}_{1,1}\, \norm{W}_{\infty \to \infty}.
  \]
  For a fixed product $M_1(G) \cdots M_s(G)$ of factors from $\{W_G, H_G, I\}$, telescoping the difference
  \[
    M_1(G) \cdots M_s(G) - M_1(G') \cdots M_s(G')
    = \sum_{r = 1}^s M_1(G) \cdots M_{r - 1}(G)\, \bigl(M_r(G) - M_r(G')\bigr)\, M_{r + 1}(G') \cdots M_s(G')
  \]
  and applying the $\ell_{1,1}$ product inequality to each term shows that the product has constant entrywise edge sensitivity.
  Fixed linear combinations (and hence all fixed polynomials in $W_G, H_G, I$) inherit the same properties by the triangle inequality.
\end{proof}

\paragraph{Fixed balanced labels.}
Notice that the walk-filtered lower bound in \cref{bhc:lem:published} is stated for independent uniform planted labels $\sigma \in \{\pm 1\}^n$, whereas for \cref{bhc:prop:certificate} we require a guarantee for every fixed balanced planted vector $x^* \in \{\pm 1\}^n$ (with $\sum_{i=1}^n x_i^* = 0$). Using the row-sum and edge-sensitivity bounds of \cref{bhc:lem:local}, we first transfer this lower bound to any fixed balanced labeling $x^*$ by coupling the two label models in the next lemma. We then use community-exchange symmetry and the Efron--Stein inequality to show that for any permutation-equivariant matrix map $F_G$ with constant $\ell_{1,1}$ edge sensitivity, the cross term $\frac{1}{n}(x^*)^\top F_G \mathbf 1$ has mean zero and variance $O(1/n)$, which we will use below to show that the rank-one correction built from the all-ones vector $\mathbf 1$ removes only $o(1)$ of the planted score.

\begin{lemma}[Balanced witness and cross term]\label{bhc:lem:balance-cross}
  Let $B, \ell, t$ and $\alpha_{\mathrm w} > 0$ be the fixed parameters from \cref{bhc:lem:published}, and set $\eta_{\mathrm w} := \alpha_{\mathrm w} / 2$.
  For every even $n \ge d(1 + \gamma)$ (so that all edge probabilities lie in $[0, 1]$), every fixed balanced planted vector $x^* \in \{\pm 1\}^n$ (with $v^* = x^* / \sqrt n$), and $G \sim \operatorname{SBM}(d, \gamma, x^*)$,
  \begin{equation}\label{bhc:eq:balanced-witness}
    (v^*)^\top W_G H_G W_G v^* \ge \eta_{\mathrm w}
  \end{equation}
  holds with probability $1 - o(1)$, uniformly over all balanced $x^*$.
  Moreover, for every permutation-equivariant matrix map $G \mapsto F_G$\footnote{That is, $F_{\pi(G)} = \Pi F_G \Pi^\top$ for every vertex permutation $\pi$, where $\pi(G)$ has edges $\{\pi(i), \pi(j)\}$ for $\{i, j\} \in E(G)$ and $\Pi$ is the permutation matrix with $\Pi_{\pi(i), i} = 1$ for each $i \in [n]$ (and $0$ elsewhere), so $\operatorname{Adj}(\pi(G)) = \Pi \operatorname{Adj}(G) \Pi^\top$.} with entrywise edge sensitivity $\norm{F_G - F_{G'}}_{1,1} \le L_F$ on every neighboring pair $G \sim G'$,
  \begin{equation}\label{bhc:eq:cross-term}
    \E\Brac{\frac{1}{n} (x^*)^\top F_G \mathbf 1} = 0,
    \qquad
    \operatorname{Var}\Paren{\frac{1}{n} (x^*)^\top F_G \mathbf 1} \le \frac{d L_F^2}{n}
  \end{equation}
  under $G \sim \operatorname{SBM}(d, \gamma, x^*)$.
\end{lemma}

\begin{proof}
  For the first assertion, we draw $\sigma \in \{\pm 1\}^n$ with independent uniform coordinates and let $k_{\mathrm{flip}} := \frac{1}{2}\Abs{\sum_{i=1}^n \sigma_i}$.
  Since $n$ is even, $k_{\mathrm{flip}}$ is an integer, and by Cauchy--Schwarz $\E[k_{\mathrm{flip}}] \le \frac{1}{2}\sqrt{\E\Brac{(\sum_{i=1}^n \sigma_i)^2}} = \sqrt n / 2$.
  We obtain a balanced labeling $\tilde \sigma \in \{\pm 1\}^n$ by choosing a uniformly random subset of $k_{\mathrm{flip}}$ vertices from the majority community of $\sigma$ and flipping their signs.
  By permutation symmetry of the distribution of $\sigma$ and the flipping step, $\tilde \sigma$ is uniformly distributed over all balanced vectors in $\{\pm 1\}^n$.

  We couple the conditional SBM graphs $G$ and $\tilde G$ by drawing i.i.d.\ uniform random variables $U_{ij} \in [0, 1]$ for all unordered pairs $\{i, j\}$, independently of $(\sigma, \tilde \sigma)$, and including $\{i, j\}$ in $G$ (respectively $\tilde G$) if and only if $U_{ij} \le d(1 + \gamma \sigma_i \sigma_j) / n$ (respectively $U_{ij} \le d(1 + \gamma \tilde \sigma_i \tilde \sigma_j) / n$).
  Hence, conditioned on $\sigma$, the graph $G$ follows the model of \cref{bhc:lem:published}, and conditioned on $\tilde \sigma$, we have $\tilde G \sim \operatorname{SBM}(d, \gamma, \tilde \sigma)$.
  An edge $\{i, j\}$ can differ between $G$ and $\tilde G$ only if $\sigma_i \sigma_j \neq \tilde \sigma_i \tilde \sigma_j$, which happens precisely when one endpoint is among the $k_{\mathrm{flip}}$ flipped vertices and the other is not (giving $k_{\mathrm{flip}}(n - k_{\mathrm{flip}}) \le n k_{\mathrm{flip}}$ pairs), and conditioned on $(\sigma, \tilde \sigma)$ each such pair differs with probability $2 d \gamma / n$.
  Thus the number $m_{\mathrm{edit}}$ of differing edges satisfies
  \[
    \E[m_{\mathrm{edit}}]
    = \E\Brac{\E[m_{\mathrm{edit}} \mid \sigma, \tilde \sigma]}
    \le \E\Brac{n k_{\mathrm{flip}} \cdot \frac{2 d \gamma}{n}}
    = 2 d \gamma\, \E[k_{\mathrm{flip}}]
    \le d \gamma \sqrt n.
  \]

  By \cref{bhc:lem:local}, the symmetric matrix $P_G = W_G H_G W_G$ satisfies $\norm{P_G}_{\infty \to \infty} \le K_P$ and $\norm{P_G - P_{G'}}_{1,1} \le L_P$ for constants $K_P, L_P$.
  By the triangle inequality,
  \[
    \abs{\sigma^\top P_G \sigma - \tilde \sigma^\top P_{\tilde G} \tilde \sigma}
    \le \abs{\sigma^\top P_G \sigma - \tilde \sigma^\top P_G \tilde \sigma}
      + \abs{\tilde \sigma^\top (P_G - P_{\tilde G}) \tilde \sigma}.
  \]
  By symmetry of $P_G$ and an application of H{\"o}lder's inequality, the first term satisfies $\abs{\sigma^\top P_G \sigma - \tilde \sigma^\top P_G \tilde \sigma} = \abs{(\sigma - \tilde \sigma)^\top P_G (\sigma + \tilde \sigma)} \le \norm{\sigma - \tilde \sigma}_1 \norm{P_G (\sigma + \tilde \sigma)}_\infty \le (2 k_{\mathrm{flip}})(2 K_P) = 4 K_P k_{\mathrm{flip}}$, since $\sigma - \tilde \sigma$ has $k_{\mathrm{flip}}$ nonzero entries (each $\pm 2$) and $\norm{\sigma + \tilde \sigma}_\infty \le 2$.
  For the second term, changing $G$ to $\tilde G$ one edge at a time over $m_{\mathrm{edit}}$ steps gives $\abs{\tilde \sigma^\top (P_G - P_{\tilde G}) \tilde \sigma} \le \norm{P_G - P_{\tilde G}}_{1,1} \le L_P m_{\mathrm{edit}}$.
  Dividing by $n$, we obtain
  \[
    \E\Brac{\Abs{\frac{1}{n} \sigma^\top P_G \sigma - \frac{1}{n} \tilde \sigma^\top P_{\tilde G} \tilde \sigma}}
    \le \frac{4 K_P \E[k_{\mathrm{flip}}] + L_P \E[m_{\mathrm{edit}}]}{n}
    = O(n^{-1/2}).
  \]
  By Markov's inequality, this difference is at most $\alpha_{\mathrm w} / 2$ with probability $1 - o(1)$, so combining with \cref{bhc:lem:published}, we get $\frac{1}{n} \tilde \sigma^\top P_{\tilde G} \tilde \sigma \ge \alpha_{\mathrm w} / 2 = \eta_{\mathrm w}$ with probability $1 - o(1)$.
  The matrix $P_G = W_G H_G W_G$ is permutation-equivariant (degree truncation, vertex degrees, and nonbacktracking walk counts all commute with vertex relabeling), and any two balanced labelings differ by a vertex permutation. Consequently, the conditional distribution of $\frac{1}{n} \tilde \sigma^\top P_{\tilde G} \tilde \sigma$ given $\tilde \sigma$ is the same for every balanced labeling.
  Hence $(v^*)^\top P_G v^* \ge \eta_{\mathrm w}$ holds with probability $1 - o(1)$, identically (and thus uniformly) over all fixed balanced $x^*$.

  For \eqref{bhc:eq:cross-term}, we fix a balanced $x^* \in \{\pm 1\}^n$ and let $Z(G) := \frac{1}{n} (x^*)^\top F_G \mathbf 1$.
  Since $x^*$ has equally many $+1$ and $-1$ coordinates, there is a vertex permutation $\pi$ exchanging the two communities; its permutation matrix $\Pi$ satisfies $\Pi^\top x^* = -x^*$ and $\Pi^\top \mathbf 1 = \mathbf 1$.
  Under $G \sim \operatorname{SBM}(d, \gamma, x^*)$, the relabeled graph $\pi(G)$ has the same distribution as $G$ because the edge probabilities depend on $x^*$ only through $x_i^* x_j^* = (-x_i^*)(-x_j^*)$.
  By permutation equivariance of $F_G$,
  \[
    Z(\pi(G))
    = \frac{1}{n} (x^*)^\top \Pi F_G \Pi^\top \mathbf 1
    = \frac{1}{n} (\Pi^\top x^*)^\top F_G (\Pi^\top \mathbf 1)
    = -\frac{1}{n} (x^*)^\top F_G \mathbf 1
    = -Z(G).
  \]
  Since $Z(\pi(G))$ and $Z(G)$ have the same distribution, $\E[Z(G)] = 0$.

  To bound the variance, for each unordered pair $\{i, j\}$ we let $G^{(ij)}$ be obtained from $G$ by resampling the edge indicator of $\{i, j\}$ independently with probability $p_{ij} = d(1 + \gamma x_i^* x_j^*) / n \le 2 d / n$.
  Then $G$ and $G^{(ij)}$ differ with probability $2 p_{ij} (1 - p_{ij})$, in which case they are neighboring graphs and
  \[
    \abs{Z(G) - Z(G^{(ij)})}
    = \frac{1}{n} \abs{(x^*)^\top (F_G - F_{G^{(ij)}}) \mathbf 1}
    \le \frac{1}{n} \norm{F_G - F_{G^{(ij)}}}_{1,1}
    \le \frac{L_F}{n}.
  \]
  Applying the Efron--Stein inequality over the $\binom{n}{2}$ independent edges gives
  \[
    \operatorname{Var}(Z(G))
    \le \frac{1}{2} \sum_{1 \le i < j \le n} \E\Brac{\Paren{Z(G) - Z(G^{(ij)})}^2}
    \le \frac{1}{2} \sum_{1 \le i < j \le n} 2 p_{ij} (1 - p_{ij}) \frac{L_F^2}{n^2}
    \le \binom{n}{2} \cdot \frac{2 d}{n} \cdot \frac{L_F^2}{n^2}
    \le \frac{d L_F^2}{n}. \qedhere
  \]
\end{proof}

\paragraph{Shifted power iteration and the rank-one correction.}
After truncation, $H_G$ (and likewise $W_G H_G W_G$) can still have two positive eigenvalues.
To remove one positive eigenvalue via a Schur-complement rank-one subtraction without computing an eigenvector, we need a vector $w_G$ that is computable directly from $G$ with constant edge sensitivity and whose quadratic form $w_G^\top H_G w_G$ is bounded below by a positive constant on typical graphs.
The walk-filtered planted vector $r = W_G v^*$ gives a positive quadratic form $r^\top H_G r \ge \eta_{\mathrm w}$, but it depends on the unknown planted signs $x^*$.
The next lemma shows that we can obtain a graph-computable vector $w_G$ from the normalized all-ones vector $e := \mathbf 1 / \sqrt n$ by applying a constant number $k$ of steps of shifted power iteration, $w_G = (I + H_G / K_0)^k e$.

\begin{lemma}[Positive quadratic form via shifted power iteration]\label{bhc:lem:pivot}
  Fix constants $K_0, R_{\mathrm w}, \eta_{\mathrm w} > 0$.
  There is a fixed integer $k \ge 1$, depending only on $K_0, R_{\mathrm w}, \eta_{\mathrm w}$, such that for every $n \ge 1$, every symmetric matrix $H \in \R^{n \times n}$ with nonnegative off-diagonal entries and $\norm{H}_{\infty \to \infty} \le K_0$, and every vector $r \in \R^n$ with $\norm{r}_\infty \le R_{\mathrm w} / \sqrt n$ and $r^\top H r \ge \eta_{\mathrm w}$, the vector $w := U^k e$ (with $e := \mathbf 1 / \sqrt n$ and $U := I + H / K_0$) satisfies
  \begin{equation}\label{bhc:eq:pivot}
    w^\top H w \ge \frac{K_0}{k},
    \qquad
    0 \le w_i \le \frac{2^k}{\sqrt n}
    \quad \text{for every } i \in [n].
  \end{equation}
\end{lemma}

\begin{proof}
  We set $v_i := \abs{r_i}$ for each $i \in [n]$.
  Because $H$ has nonnegative off-diagonal entries and $v_i^2 = r_i^2$, we have
  \[
    v^\top H v
    = \sum_{i=1}^n H_{ii} r_i^2 + \sum_{i \neq j} H_{ij} \abs{r_i} \abs{r_j}
    \ge r^\top H r
    \ge \eta_{\mathrm w}.
  \]
  Moreover, $0 \le v_i \le R_{\mathrm w} / \sqrt n = R_{\mathrm w} e_i$ entrywise, so $\norm{v}_2^2 \le R_{\mathrm w}^2 \norm{e}_2^2 = R_{\mathrm w}^2$.
  Since $H$ is symmetric, its operator norm satisfies $\norm{H}_{\mathrm{op}} \le \norm{H}_{\infty \to \infty} \le K_0$, which implies both $\eta_{\mathrm w} \le v^\top H v \le K_0 \norm{v}_2^2$ (giving $\norm{v}_2^2 \ge \eta_{\mathrm w} / K_0$) and that all eigenvalues of $U = I + H / K_0$ lie in $[0, 2]$; in particular, $U$ is positive semidefinite.
  Furthermore, $U$ is entrywise nonnegative (as $H_{ij} \ge 0$ for $i \neq j$ and $1 + H_{ii} / K_0 \ge 0$ since $\abs{H_{ii}} \le K_0$) and satisfies $\norm{U}_{\infty \to \infty} \le 1 + \norm{H}_{\infty \to \infty} / K_0 \le 2$.

  Entrywise nonnegativity of $U$ passes to $U^k$, so $0 \le v \le R_{\mathrm w} e$ implies $0 \le U^k v \le R_{\mathrm w} U^k e$ entrywise, and hence $\norm{U^k e}_2^2 \ge R_{\mathrm w}^{-2} \norm{U^k v}_2^2$.
  Let $\{u_j\}_{j=1}^n$ be an orthonormal eigenbasis of $U$ with eigenvalues $\mu_j \ge 0$, and define the probability weights $p_j := \iprod{u_j, v}^2 / \norm{v}_2^2$.
  Applying Jensen's inequality to the convex function $x \mapsto x^{2k}$ on $[0, \infty)$ gives
  \[
    \frac{\norm{U^k v}_2^2}{\norm{v}_2^2}
    = \sum_{j=1}^n p_j \mu_j^{2k}
    \ge \Paren{\sum_{j=1}^n p_j \mu_j}^{2k}
    = \Paren{\frac{v^\top U v}{\norm{v}_2^2}}^{2k}.
  \]
  Since $v^\top U v = \norm{v}_2^2 + v^\top H v / K_0 \ge \norm{v}_2^2 + \eta_{\mathrm w} / K_0$ and $\norm{v}_2^2 \le R_{\mathrm w}^2$, we have $v^\top U v / \norm{v}_2^2 \ge 1 + \eta_{\mathrm w} / (K_0 R_{\mathrm w}^2)$.
  Combining this bound with $\norm{v}_2^2 \ge \eta_{\mathrm w} / K_0$, we obtain
  \[
    \norm{U^k e}_2^2
    \ge R_{\mathrm w}^{-2} \norm{U^k v}_2^2
    \ge \frac{\norm{v}_2^2}{R_{\mathrm w}^2}
      \Paren{1 + \frac{\eta_{\mathrm w}}{K_0 R_{\mathrm w}^2}}^{2k}
    \ge \frac{\eta_{\mathrm w}}{K_0 R_{\mathrm w}^2}
      \Paren{1 + \frac{\eta_{\mathrm w}}{K_0 R_{\mathrm w}^2}}^{2k}.
  \]
  We choose a fixed integer $k \ge 1$ (depending only on $K_0, R_{\mathrm w}, \eta_{\mathrm w}$) large enough that the right-hand side is at least $3$, so $\norm{U^k e}_2^2 \ge 3$.

  Next, for every $x \ge 0$, we claim the scalar inequality
  \[
    x^{2k} (x - 1) \ge \frac{x^{2k} - 1}{2k}.
  \]
  Indeed, the function $g(x) := 2k x^{2k} (x - 1) - (x^{2k} - 1) = 2k x^{2k + 1} - (2k + 1) x^{2k} + 1$ has derivative $g'(x) = 2k (2k + 1) x^{2k - 1} (x - 1)$, which is negative on $(0, 1)$ and positive on $(1, \infty)$, so $g$ achieves its minimum on $[0, \infty)$ at $x = 1$ with $g(1) = 0$.
  Expanding $w^\top H w = K_0 e^\top U^{2k} (U - I) e$ in the eigenbasis $\{u_j\}$ of $U$ and applying this inequality to each $\mu_j \ge 0$, we obtain
  \[
    w^\top H w
    = K_0 \sum_{j=1}^n \iprod{u_j, e}^2 \mu_j^{2k} (\mu_j - 1)
    \ge \frac{K_0}{2k} \sum_{j=1}^n \iprod{u_j, e}^2 (\mu_j^{2k} - 1)
    = \frac{K_0}{2k} \Paren{\norm{U^k e}_2^2 - 1}
    \ge \frac{K_0}{k},
  \]
  using $\norm{e}_2^2 = 1$ and $\norm{U^k e}_2^2 \ge 3$.
  Finally, because $U$ is entrywise nonnegative with $\norm{U}_{\infty \to \infty} \le 2$, we have $\norm{U^k}_{\infty \to \infty} \le \norm{U}_{\infty \to \infty}^k \le 2^k$, and since $0 \le e_i = 1 / \sqrt n$ for every $i$, it follows that $0 \le w_i \le 2^k / \sqrt n$.
\end{proof}

Fixing the parameters $B, \ell, t, \eta_{\mathrm w}, R_{\mathrm w}, K_0, k$ from \cref{bhc:lem:published,bhc:lem:local,bhc:lem:balance-cross,bhc:lem:pivot}, we define the complete construction by
\begin{equation}\label{bhc:eq:construction}
  \begin{aligned}
    U_G &= I + H_G / K_0,
    \qquad w_G = U_G^k e,
    \qquad q_G = {w_G}^{\top} H_G w_G,
    \qquad b_G = W_G H_G w_G, \\
    \widetilde Q_G &= W_G H_G W_G - \frac{b_G b_G^\top}{\max\{K_0 / (2k),\, q_G\}}, \\
    Q_G &= \widetilde Q_G - s_0 I,
    \qquad 0 < s_0 < \eta_{\mathrm w} / 4.
  \end{aligned}
\end{equation}
Imposing the positive lower bound $K_0 / (2k)$ on the denominator ensures that the matrix is well-defined with bounded row sums and edge sensitivity on every graph.

\begin{proof}[Proof of \cref{bhc:prop:certificate}]
  We first verify the typical-graph guarantees under $G \sim \operatorname{SBM}(d, \gamma, x^*)$ for a fixed balanced $x^* \in \{\pm 1\}^n$ and $v^* = x^* / \sqrt n$.

  \emph{At most one positive eigenvalue.}
  By construction, $H_G = t\,\operatorname{Adj}(G_B) - I - t^2(D_G^o - I)$ is symmetric with nonnegative off-diagonal entries (since $t > 0$) and satisfies $\norm{H_G}_{\infty \to \infty} \le K_0$ by \cref{bhc:lem:local}.
  Setting $r := W_G v^*$, we have $\norm{r}_\infty \le \norm{W_G}_{\infty \to \infty} \norm{v^*}_\infty \le R_{\mathrm w} / \sqrt n$ by \cref{bhc:lem:local}.
  On the event of \cref{bhc:lem:balance-cross} that $(v^*)^\top W_G H_G W_G v^* \ge \eta_{\mathrm w}$ (which holds with probability $1 - o(1)$), symmetry of $W_G$ gives $r^\top H_G r \ge \eta_{\mathrm w} > 0$.
  \cref{bhc:lem:pivot} therefore applies to $H_G$ and $r$, so we get $q_G = w_G^\top H_G w_G \ge K_0 / k$.
  In particular, $q_G > K_0 / (2k)$ (so $\max\{K_0 / (2k),\, q_G\} = q_G$) and $w_G \neq 0$.

  We complete the unit vector $u_1 := w_G / \norm{w_G}_2$ to an orthonormal basis of $\R^n$.
  In this basis, $H_G$ has block form
  \[
    H_G = \begin{pmatrix} a & c^\top \\ c & D \end{pmatrix},
    \qquad a := u_1^\top H_G u_1 = \frac{q_G}{\norm{w_G}_2^2} > 0,
  \]
  and $H_G w_G = \norm{w_G}_2 \begin{pmatrix} a \\ c \end{pmatrix}$, so
  \[
    H_G - \frac{H_G w_G {w_G}^{\top} H_G}{q_G}
    = \begin{pmatrix} 0 & 0 \\ 0 & D - c c^\top / a \end{pmatrix}.
  \]
  On the other hand, conjugating $H_G$ by the invertible matrix $M := \begin{pmatrix} 1 & 0 \\ -c / a & I \end{pmatrix}$ gives
  \[
    M H_G M^\top = \begin{pmatrix} a & 0 \\ 0 & D - c c^\top / a \end{pmatrix}.
  \]
  By Sylvester's law of inertia, $H_G$ and $M H_G M^\top$ have the same number of positive eigenvalues.
  Since $a > 0$, the Schur complement $D - c c^\top / a$ (and hence $H_G - H_G w_G {w_G}^{\top} H_G / q_G$) has exactly one fewer positive eigenvalue than $H_G$.
  By \cref{bhc:lem:published}, $H_G$ has at most two positive eigenvalues with probability $1 - o(1)$, so on the intersection of these events $H_G - H_G w_G {w_G}^{\top} H_G / q_G$ has at most one positive eigenvalue.
  Since $\widetilde Q_G = W_G \bigl(H_G - H_G w_G {w_G}^{\top} H_G / q_G\bigr) W_G$, conjugating by the symmetric matrix $W_G$ cannot increase the number of positive eigenvalues. If $\widetilde Q_G$ were positive definite on a $2$-dimensional subspace $S$, then $x^\top \widetilde Q_G x > 0$ for all nonzero $x \in S$ would force $W_G x \neq 0$, making $W_G S$ a $2$-dimensional subspace on which $H_G - H_G w_G {w_G}^{\top} H_G / q_G$ is positive definite, a contradiction.
  Hence $\lambda_2(\widetilde Q_G) \le 0$.

  \emph{Planted quadratic form.}
  To bound the planted signal lost in the rank-one subtraction, we set $F_G := W_G H_G U_G^k$.
  As a fixed polynomial in $W_G, H_G, I$, the map $G \mapsto F_G$ is permutation-equivariant (since $W_G$ and $H_G$ commute with vertex relabeling), and has constant entrywise edge sensitivity $L_F$ by \cref{bhc:lem:local}.
  Applying \cref{bhc:lem:balance-cross} to $F_G$, we see that
  \[
    (v^*)^\top b_G = (v^*)^\top W_G H_G U_G^k e = \frac{1}{n} (x^*)^\top F_G \mathbf 1
  \]
  has mean zero and variance at most $d L_F^2 / n$, so $(v^*)^\top b_G \to 0$ in probability by Chebyshev's inequality.
  On the event where $(v^*)^\top W_G H_G W_G v^* \ge \eta_{\mathrm w}$ (hence $q_G \ge K_0 / k$) and $\bigl((v^*)^\top b_G\bigr)^2 \le K_0 \eta_{\mathrm w} / (2k)$, which occurs with probability $1 - o(1)$, we obtain
  \[
    (v^*)^\top \widetilde Q_G v^*
    = (v^*)^\top W_G H_G W_G v^* - \frac{\bigl((v^*)^\top b_G\bigr)^2}{q_G}
    \ge \eta_{\mathrm w} - \frac{K_0 \eta_{\mathrm w} / (2k)}{K_0 / k}
    = \frac{\eta_{\mathrm w}}{2}.
  \]
  Subtracting $s_0 I$ with $0 < s_0 < \eta_{\mathrm w} / 4$ then gives $(v^*)^\top Q_G v^* \ge \eta_{\mathrm w} / 2 - s_0 > \eta_{\mathrm w} / 4 =: \eta$ and $\lambda_2(Q_G) = \lambda_2(\widetilde Q_G) - s_0 \le -s_0 < 0$ (in particular $\lambda_2(Q_G) \le 0$) on the intersection of the $1 - o(1)$ events above.

  \emph{Worst-case row-sum and edge-sensitivity bounds.}
  On arbitrary graphs, let $C_F$ bound both $\norm{F_G}_{\infty \to \infty}$ and $\norm{F_G}_{1 \to 1}$, let $K_P, L_P$ be the row-sum and $\ell_{1,1}$ edge-sensitivity bounds for $W_G H_G W_G$, and let $L_N$ be the $\ell_{1,1}$ edge-sensitivity bound for $U_G^k H_G U_G^k$ (all constants depending only on $d, \gamma$ by \cref{bhc:lem:local}).
  Using $b_G = F_G e$, $q_G = e^\top U_G^k H_G U_G^k e$, $\norm{e}_\infty = 1 / \sqrt n$, and $\norm{e}_1 = \sqrt n$, we have on every graph $G$ and every neighboring pair $G \sim G'$:
  \[
    \begin{aligned}
      \norm{b_G}_\infty &\le \norm{F_G}_{\infty \to \infty} \norm{e}_\infty \le \frac{C_F}{\sqrt n}, &
      \norm{b_G}_1 &\le \norm{F_G}_{1 \to 1} \norm{e}_1 \le C_F \sqrt n, \\
      \norm{b_G - b_{G'}}_1 &\le \norm{F_G - F_{G'}}_{1,1} \norm{e}_\infty \le \frac{L_F}{\sqrt n}, &
      \abs{q_G - q_{G'}} &\le \norm{U_G^k H_G U_G^k - U_{G'}^k H_{G'} U_{G'}^k}_{1,1} \norm{e}_\infty^2 \le \frac{L_N}{n}.
    \end{aligned}
  \]
  We let $m_G := \max\{K_0 / (2k),\, q_G\}$, so $m_G \ge K_0 / (2k)$ and $\abs{m_G - m_{G'}} \le \abs{q_G - q_{G'}} \le L_N / n$.
  Since $\norm{b_G b_G^\top}_{\infty \to \infty} = \norm{b_G}_\infty \norm{b_G}_1 \le C_F^2$, the triangle inequality gives
  \[
    \norm{Q_G}_{\infty \to \infty}
    \le \norm{W_G H_G W_G}_{\infty \to \infty} + \frac{\norm{b_G b_G^\top}_{\infty \to \infty}}{m_G} + s_0
    \le K_P + \frac{2k C_F^2}{K_0} + s_0 =: K.
  \]
  For edge sensitivity, the constant shift $s_0 I$ cancels in $Q_G - Q_{G'} = \widetilde Q_G - \widetilde Q_{G'}$.
  Decomposing the difference of rank-one terms as
  \[
    \frac{b_G b_G^\top}{m_G} - \frac{b_{G'} b_{G'}^\top}{m_{G'}}
    = \frac{b_G (b_G - b_{G'})^\top + (b_G - b_{G'}) b_{G'}^\top}{m_G}
      + \Paren{\frac{1}{m_G} - \frac{1}{m_{G'}}} b_{G'} b_{G'}^\top
  \]
  and applying $\norm{u v^\top}_{1,1} = \norm{u}_1 \norm{v}_1$ to each term, we obtain
  \[
    \begin{aligned}
      \norm{Q_G - Q_{G'}}_{1,1}
      &\le L_P + \frac{(\norm{b_G}_1 + \norm{b_{G'}}_1)\norm{b_G - b_{G'}}_1}{m_G}
         + \frac{\abs{m_{G'} - m_G}}{m_G m_{G'}} \norm{b_{G'}}_1^2 \\
      &\le L_P + \frac{4k C_F L_F}{K_0} + \frac{4k^2 C_F^2 L_N}{K_0^2} =: L.
    \end{aligned}
  \]

  \emph{Uniformity and running time.}
  Every step of the construction commutes with vertex relabeling, so $Q_G$ is permutation-equivariant and the probability bound is identical (hence uniform) over all balanced planted vectors $x^*$.
  Finally, we can compute $Q_G$ deterministically in time polynomial in $n$. Forming $G_B$, $D_G^o$, $H_G$, and $U_G$ takes polynomial time, enumerating all length-$\ell$ nonbacktracking walks in the maximum-degree-$B$ graph $G_B$ constructs $W_G$ in $O(n B^\ell)$ time, and computing $w_G, q_G, b_G, W_G H_G W_G$, and $Q_G$ only requires a constant number of $n \times n$ matrix-vector and matrix-matrix multiplications.
\end{proof}

\paragraph{Effect of degree truncation.}
We now prove the degree-truncation estimate used in \cref{bhc:lem:published} by counting the walks removed when high-degree vertices are truncated.
The key observation is that we can organize all removed walks by the vertex of maximum degree along each walk.

\begin{lemma}[Truncation of the walk-filtered Bethe--Hessian]\label{bhc:lem:truncation}
  Fix $d > 0$, $\gamma \in (0, 1)$, an integer $\ell \ge 1$, and $t \in (0, 1)$, and let $P_G = W_G H_G W_G$ denote the truncated walk-filtered matrix at cutoff $B$.
  There is a constant $C_{d,\ell} > 0$, depending only on $d$ and $\ell$, such that for every $n \ge d(1 + \gamma)$ and every fixed labeling $\sigma \in \{\pm 1\}^n$, drawing $G \sim \operatorname{SBM}(d, \gamma, \sigma)$ gives, with probability $1 - O_d(1/n)$,
  \[
    \norm{P_G^{(\infty)} - P_G}_{1,1} \le C_{d,\ell}\, n e^{-B/2}
  \]
  simultaneously for every integer cutoff $B \ge 1$.
\end{lemma}
\begin{proof}
  Let $D_v := \deg_G(v)$ for each $v \in [n]$ and $W := W_G^{(\infty)}$.
  Expanding the matrix product $P_G^{(\infty)} = -W \mathcal H_G(t) W$ gives
  \[
    P_G^{(\infty)}
    = t W \operatorname{Adj}(G) W - (1 - t^2) W^2 - t^2 W D_G W,
  \]
  and similarly $P_G = t W_G \operatorname{Adj}(G_B) W_G - (1 - t^2) W_G^2 - t^2 W_G D_G^o W_G$.
  Each of the three matrix products in $P_G^{(\infty)}$ counts pairs of length-$\ell$ nonbacktracking walks in $G$ joined by a middle segment.
  This middle segment is a single edge for $W \operatorname{Adj}(G) W$, is empty for $W^2$, and for $W D_G W$ is a step from the shared endpoint to any neighbor in $G$ followed by a step back.
  Concatenating the three parts maps each counted triple injectively to a walk in $G$ of length $q \in \{2\ell, 2\ell + 1, 2\ell + 2\}$.

  In $P_G$, the two nonbacktracking walks and the middle adjacency edge must lie in the truncated graph $G_B$, while in the degree term $D_G^o$ allows the middle vertex to step to any neighbor in $G$ provided that the middle vertex itself has original degree at most $B$.
  Because $0 \le W_G \le W$, $0 \le \operatorname{Adj}(G_B) \le \operatorname{Adj}(G)$, and $0 \le D_G^o \le D_G$ entrywise, each of the three difference matrices $W \operatorname{Adj}(G) W - W_G \operatorname{Adj}(G_B) W_G$, $W^2 - W_G^2$, and $W D_G W - W_G D_G^o W_G$ is entrywise nonnegative, and its entrywise $\ell_1$ norm equals the number of walks removed by truncation in that term.
  Moreover, since $\ell \ge 1$, every removed walk in each of the three counts visits at least one vertex whose original degree in $G$ exceeds $B$.
  Since $t \in (0, 1)$, the three coefficients $t$, $1 - t^2$, and $t^2$ all lie in $(0, 1)$, so the triangle inequality implies that the total number of removed walks across the three counts upper bounds $\norm{P_G^{(\infty)} - P_G}_{1,1}$.

  For each removed walk of length $q$, we mark the first position along the walk at which the degree attains its maximum.
  If the marked vertex is $v$, then $D_v > B$ because the walk visits a vertex of degree exceeding $B$.
  Given the vertex $v$ and its marked position in $\{0, 1, \dots, q\}$, we count all walks attaining their maximum degree at $v$ by tracing the prefix backwards from $v$ and the suffix forwards from $v$.
  At each step there are at most $D_v$ choices, since every vertex on the walk has degree at most $D_v$.
  Summing over the $q + 1$ possible positions gives the deterministic bound
  \[
    \norm{P_G^{(\infty)} - P_G}_{1,1}
    \le \sum_{q = 2\ell}^{2\ell + 2} (q + 1) \sum_{v : D_v > B} D_v^q
    \le C_\ell e^{-B/2} \sum_{v = 1}^n e^{D_v},
  \]
  where $C_\ell := \sum_{q = 2\ell}^{2\ell + 2} (q + 1)\, 2^q\, q!$, using the inequalities $x^q \le 2^q q!\, e^{x/2}$ for all $x \ge 0$ and $e^{D_v/2} \le e^{-B/2} e^{D_v}$ whenever $D_v > B$.

  It remains to bound the random sum $S := \sum_{v = 1}^n e^{D_v}$.
  With the labeling $\sigma$ fixed, the edge indicators $A_{uv}$ ($u < v$) are independent with probabilities $p_{uv} = d(1 + \gamma \sigma_u \sigma_v) / n \le 2d / n$.
  For each vertex $v \in [n]$ and $a \in \{1, 2\}$, we have
  \[
    \E[e^{a D_v}]
    = \prod_{u \ne v} \bigl(1 + p_{uv}(e^a - 1)\bigr)
    \le \exp\bigl(2d(e^a - 1)\bigr).
  \]
  In particular, $\E[S] \le n \exp(2d(e - 1))$ and $\operatorname{Var}(e^{D_v}) \le \E[e^{2 D_v}] \le \exp(2d(e^2 - 1))$.
  For distinct vertices $u$ and $v$, the three random variables $D_u - A_{uv}$, $D_v - A_{uv}$, and $A_{uv}$ depend on pairwise disjoint sets of edges and are therefore mutually independent.
  Using $e^{D_u} = e^{D_u - A_{uv}} e^{A_{uv}}$, $e^{D_v} = e^{D_v - A_{uv}} e^{A_{uv}}$, and $\operatorname{Var}(e^{A_{uv}}) = (e - 1)^2 p_{uv}(1 - p_{uv})$, we obtain
  \[
    \operatorname{Cov}(e^{D_u}, e^{D_v})
    = \E[e^{D_u - A_{uv}}]\,\E[e^{D_v - A_{uv}}]\,(e - 1)^2 p_{uv}(1 - p_{uv})
    = O_d(1/n).
  \]
  Summing over all $n$ variance terms and $n(n - 1)$ covariance pairs gives $\operatorname{Var}(S) = O_d(n)$.
  Whenever $S > 2n \exp(2d(e - 1))$, we have $S - \E[S] > n \exp(2d(e - 1))$, so Chebyshev's inequality implies that $S \le 2n \exp(2d(e - 1))$ holds with probability $1 - O_d(1/n)$.
  Since this event does not depend on $B$, substituting this upper bound into the deterministic estimate above proves the lemma with $C_{d,\ell} := 2 C_\ell \exp(2d(e - 1))$.
\end{proof}

\subsubsection{Auxiliary component sampler}
\label{sec:sbm-ks-deferred-component-sampler}

In this subsubsection, we prove \cref{eff:lem:component-sampler}, restated below for convenience.

\begin{lemma*}[Restatement of \cref{eff:lem:component-sampler}]
  Fix $0<\xi\le1$ and $A>0$, and set $\delta_n=e^{-An}$.
  There is an auxiliary sampling procedure that assigns a random vector $Y_{G,\scrA}\in\cB_R$ to every graph $G$ and sketch $\scrA$.
  Let $\widehat P_{G,\scrA}$ be the law of $SY_{G,\scrA}$, where $S$ is an independent uniform sign.
  For every certified graph $G$ and every map $\scrA$ that satisfies RIP at rank $2$, there is a symmetric probability distribution $\overline P_{G,\scrA}$, with density $\overline p_{G,\scrA}$, such that
  \[
    \|\widehat P_{G,\scrA}-\overline P_{G,\scrA}\|_{\mathrm{TV}}\le\delta_n,
    \qquad
    e^{-\xi}p^{\mathrm{sym}}_{G,\scrA}(y)\le\overline p_{G,\scrA}(y)
    \le e^\xi p^{\mathrm{sym}}_{G,\scrA}(y)\quad(y\in\cB_R).
  \]
  Here $p^{\mathrm{sym}}_{G,\scrA}$ is the symmetrization of the single powered component distribution in \cref{eff:eq:single-phase-law,eff:eq:symmetrized-law}. The procedure runs in worst-case time polynomial in $n$, where the degree and coefficients depend only on $d, \gamma, \eps, \xi, A$.
\end{lemma*}

\begin{proof}[Proof of \cref{eff:lem:component-sampler}]
  We fix a certified graph $G \in \mathcal C$ and a map $\scrA$ satisfying RIP at rank~$2$, suppressing the subscripts $G, \scrA$ until the final step.
  Our goal is to sample from $p^+(y) \propto (J^+(y))^\alpha \mathbf 1_{\cB_R}(y)$ in worst-case polynomial time.
  By \cref{eff:lem:localized-phases} and the regularity bounds following its proof, the integrand defining $J^+$ is jointly log-concave on $B_G \times \cB_{R+1}$, its logarithm varies by at most $W = O(n)$ across $B_G$ uniformly over $y \in \cB_{R+1}$, and $\alpha \log J^+$ is $L_y$-Lipschitz on $\cB_{R+1}$ with $L_y = \alpha n(R + 2)/\sigma^2$.

  We cannot evaluate the high-dimensional integral $J^+(y)$ exactly, and any randomized integral estimator has a small failure probability. To address both obstacles, we build the sampler and comparison distribution in four steps below.

  \emph{Step~1: Estimating $\log J^+(y)$ with exponentially high confidence.}
  Fix $y \in \cB_{R+1}$ and a target additive error $\zeta \in (0, 1]$.
  Since $|s_G(X)| \le K + \eta\Gamma^2/4$ for every $X \in \mathcal K$ and $\|z\|_2 < 3$ on $B_G$, the log-integrand $n\beta F_G(z) + \log \varphi_\sigma(y - u_G(z))$ lies in an explicit public interval $[M_y - W, M_y]$ of width $W = O(n)$ (with $M_y = \frac{n}{2}\log\frac{n}{2\pi\sigma^2} + C_0 n$ for a public constant $C_0$). Subtracting this log-integrand from $M_y$ gives a convex function $g_y \colon B_G \to [0, W]$ that we can evaluate at any $z \in B_G$ by solving the SDP defining $F_G(z)$ and computing the top eigenvector $u_G(z)$ of $\scrA^* z$.
  To convert the integral $\int_{B_G} e^{-g_y(z)}\,dz$ into a convex-body volume, we set $j := \lceil \max\{2W,\, 4W^2/\zeta\} \rceil$ and define
  \[
    \mathcal L_y := \Set{(z, v) \in B_G \times \R^j : \|v\|_2 + \frac{g_y(z)}{j} \le 1}.
  \]
  For each fixed $z \in B_G$, the cross-section in $v$ is a $j$-dimensional Euclidean ball of radius $1 - g_y(z)/j$, so integrating over $v$ gives
  \[
    \frac{\operatorname{vol}(\mathcal L_y)}{\operatorname{vol}(\B_j)}
    = \int_{B_G} \Bigl(1 - \frac{g_y(z)}{j}\Bigr)^j\,dz.
  \]
  Using $0 \le g_y(z)/j \le W/j \le 1/2$, the elementary inequalities $1 - x \le e^{-x}$ and $\log(1 - x) \ge -x - x^2$ (valid for all $x \in [0, 1/2]$), and $g_y(z)^2/j \le W^2 / (4W^2/\zeta) = \zeta/4$, we obtain
  \[
    e^{-\zeta/4} e^{-M_y} J^+(y)
    \le \frac{\operatorname{vol}(\mathcal L_y)}{\operatorname{vol}(\B_j)}
    \le e^{-M_y} J^+(y).
  \]
  Moreover, since $g_y(z)/j \le 1/2$ throughout $B_G$, the product $B_G \times \frac{1}{2}\B_j$ is contained in $\mathcal L_y$, giving a known constant inradius and polynomial outer radius, while evaluating $g_y$ provides a membership oracle for $\mathcal L_y$.

  We now run the convex-body volume algorithm of~\cite[Theorem~1.1]{lovasz2006volume} with relative accuracy a small constant multiple of $\zeta$ and failure probability below $1/16$.
  To enforce a worst-case polynomial running time, we terminate any run that exceeds $16$ times its public polynomial expected-runtime bound; by Markov's inequality, early termination occurs with probability at most $1/16$.
  After restoring the offset $M_y$ and the factor $\operatorname{vol}(\B_j)$ (and clamping to public bounds containing $\log J^+(y)$), each capped run estimates $\log J^+(y)$ to within $\pm\zeta$ with probability at least $1 - 1/16 - 1/16 = 7/8$.
  Finally, taking the median of $O(1 + \log(1/\vartheta))$ independent capped runs reduces the failure probability to at most $\vartheta$ by a Chernoff bound, while keeping the worst-case running time polynomial in $n$, $\zeta^{-1}$, and $\log(1/\vartheta)$.

  \emph{Step~2: Lazy caching on a grid and pointwise accuracy.}
  If the outer walk re-estimated $\log J^+(y)$ freshly at every step, its transition probabilities would fluctuate randomly from visit to visit.
  To keep the target density fixed throughout the walk, we snap each point $y \in \cB_R$ to its nearest point $\varrho(y)$ on a fixed grid of spacing
  \[
    \ell_{\mathrm{grid}} := \min\!\Set{\frac{1}{\sqrt n},\, \frac{\xi}{64(1 + L_y)\sqrt n}},
  \]
  which satisfies $\|\varrho(y) - y\|_2 \le \ell_{\mathrm{grid}}\sqrt n \le 1$.
  Thus $\varrho(y) \in \cB_{R+1}$ for every $y \in \cB_R$, and the $L_y$-Lipschitz bound on $\alpha \log J^+$ gives
  \[
    \bigl|\alpha \log J^+(\varrho(y)) - \alpha \log J^+(y)\bigr|
    \le L_y \ell_{\mathrm{grid}}\sqrt n
    \le \frac{\xi}{64}
    < \frac{\xi}{32}.
  \]
  The number of grid points inside $\cB_{R+1}$ is at most $N_{\mathrm{grid}} := (2\lceil (R + 1)/\ell_{\mathrm{grid}}\rceil + 1)^n = \exp\bigl(O(n\log(n/\xi))\bigr)$.

  Whenever the outer walk visits a grid point for the first time, we run the estimator of Step~1 with accuracy $\zeta = \xi/32$ and failure probability $\vartheta = \delta_n / (4 N_{\mathrm{grid}})$, and cache the returned value for all subsequent visits to that point.
  Because $\log(1/\vartheta) = O(n\log(n/\xi) + An)$, each evaluation takes polynomial time, and the walk only computes values for the polynomially many grid points it actually visits.
  Since the estimator uses independent randomness at distinct grid points, this lazy caching has the exact same joint distribution as drawing all $N_{\mathrm{grid}}$ grid estimates $L_\omega$ upfront before the walk begins.
  Let $\mathcal E$ denote the event that $|L_\omega(x) - \log J^+(x)| \le \xi/32$ for every grid point $x$ in $\cB_{R+1}$. By a union bound over all $N_{\mathrm{grid}}$ points, we obtain $\Pr(\mathcal E^c) \le \delta_n/4$.

  For a realization $L_\omega$ of these cached estimates, we define the approximate weights and normalized density on $\cB_R$ by
  \[
    \widetilde J_{+,\omega}(y) := e^{L_\omega(\varrho(y))},
    \qquad
    p^+_\omega(y) := \frac{\widetilde J_{+,\omega}(y)^\alpha}{\int_{\cB_R}\widetilde J_{+,\omega}(v)^\alpha\,dv}\,\mathbf 1_{\cB_R}(y).
  \]
  On the event $\mathcal E$, combining the integration error $|\alpha L_\omega(\varrho(y)) - \alpha \log J^+(\varrho(y))| \le \alpha\xi/32 \le \xi/32$ (as $\alpha \le 1/2$) with the grid error $|\alpha \log J^+(\varrho(y)) - \alpha \log J^+(y)| \le \xi/32$ puts $\widetilde J_{+,\omega}(y)^\alpha$ within $e^{\pm\xi/16}$ of $(J^+(y))^\alpha$ everywhere on $\cB_R$.
  Normalizing over $\cB_R$ doubles the exponent to at most $\xi/8$, giving $e^{-\xi/8} p^+_{G,\scrA}(y) \le p^+_\omega(y) \le e^{\xi/8} p^+_{G,\scrA}(y)$ on $\cB_R$.
  Defining the symmetrized density $p_\omega(y) := (p^+_\omega(y) + p^+_\omega(-y))/2$ for the analysis, we immediately obtain
  \[
    e^{-\xi} p^{\mathrm{sym}}_{G,\scrA}(y)
    \le p_\omega(y)
    \le e^\xi p^{\mathrm{sym}}_{G,\scrA}(y)
    \qquad (y \in \cB_R).
  \]

  \emph{Step~3: Mixing of the lazy Metropolis ball walk.}
  Using the cached weights $\widetilde J_{+,\omega}^\alpha$, we initialize $Y_0$ uniformly on $\cB_R$ and run a lazy Metropolis ball walk with proposal radius
  \[
    \ell_{\mathrm{walk}} := \min\!\Set{\frac{1}{2(1 + L_y)},\, \frac{R}{10\sqrt n}}.
  \]
  At each step, with probability $1/2$ we stay at $Y_t$, and otherwise we draw a uniform proposal $y' \in Y_t + \ell_{\mathrm{walk}}\B_n$, rejecting if $y' \notin \cB_R$ and accepting with probability $\min\bigl\{1,\, (\widetilde J_{+,\omega}(y')/\widetilde J_{+,\omega}(Y_t))^\alpha\bigr\}$ if $y' \in \cB_R$.
  We return the final iterate $Y$ after a public polynomial number of steps $T_{\mathrm{mix}}$.

  We now verify that for every accurate realization $\omega \in \mathcal E$, this walk mixes in polynomial time even though the piecewise-constant weight $\widetilde J_{+,\omega}^\alpha$ is not itself log-concave.
  Consider first the idealized lazy Metropolis ball walk targeting the exact log-concave density $p^+_{G,\scrA}$ on $\cB_R$.
  Since $\ell_{\mathrm{walk}} \le R/(10\sqrt n)$, every proposal ball centered in $\cB_R$ places a constant fraction of its volume inside $\cB_R$; since $\alpha\log J^+$ is $L_y$-Lipschitz and $\ell_{\mathrm{walk}} \le 1/(2(1 + L_y))$, every proposal inside $\cB_R$ is accepted with probability at least $e^{-1/2}$.
  Therefore, any two points in $\cB_R$ at Euclidean distance at most $c_1 \ell_{\mathrm{walk}}/\sqrt n$ (for a small universal constant $c_1 > 0$) have transition distributions overlapping in a common component of constant mass.
  Applying the log-concave isoperimetric inequality of~\cite[Theorem~2.5]{lovasz2007geometry} to any cut of $\cB_R$ with small crossing probability (using that the cross-ratio distance in $\cB_R$ is at least Euclidean distance divided by $2R$) gives conductance $\Phi_0 \ge c_2 \ell_{\mathrm{walk}}/(R\sqrt n) = \operatorname{poly}(1/n)$.

  Comparing the actual walk (with stationary density $p^+_\omega$) against this idealized walk (with stationary density $p^+_{G,\scrA}$) for any fixed $\omega \in \mathcal E$, the pointwise $e^{\pm\xi/8}$ closeness of the two densities changes both the stationary mass of every measurable set and the symmetric Metropolis flow across every cut by at most constant factors.
  Hence the actual walk has conductance $\Phi \ge c_3 \Phi_0 = \operatorname{poly}(1/n)$.
  Furthermore, since $\alpha \log J^+$ is $L_y$-Lipschitz on the radius-$R$ ball $\cB_R$ (with $R = O(1)$), the density $p^+_{G,\scrA}$ varies by at most $e^{O(n)}$ over $\cB_R$, so the uniform starting distribution on $\cB_R$ is $M$-warm for $p^+_\omega$ with $M = e^{O(n)}$.
  By the conductance mixing bound of~\cite[Corollary~1.5]{lovasz1993random}, choosing $T_{\mathrm{mix}} \ge 2\Phi^{-2}\log(8M/\delta_n) = \operatorname{poly}(n, A)$ ensures that conditional on every $\omega \in \mathcal E$, the law of $Y$ is within $\sqrt M (1 - \Phi^2/2)^{T_{\mathrm{mix}}} \le \sqrt M \exp(-T_{\mathrm{mix}}\Phi^2/2) \le \delta_n/4$ of $p^+_\omega$ in total variation.
  Since multiplying by an independent fair sign $S \in \{\pm 1\}$ cannot increase total variation distance, we also have $\|\operatorname{Law}(SY \mid \omega) - p_\omega\|_{\mathrm{TV}} \le \delta_n/4$ for every $\omega \in \mathcal E$.
  (Neither the reflected component nor $S$ is ever computed by the procedure.)

  \emph{Step~4: Constructing $\overline P_{G,\scrA}$ and handling invalid inputs.}
  Restoring the subscripts $G, \scrA$, we define $\overline p_{G,\scrA} := \E[p_\omega \mid \mathcal E]$ and let $\overline P_{G,\scrA}$ be the corresponding distribution on $\cB_R$.
  Every $p_\omega$ with $\omega \in \mathcal E$ is symmetric and satisfies $e^{-\xi} p^{\mathrm{sym}}_{G,\scrA} \le p_\omega \le e^\xi p^{\mathrm{sym}}_{G,\scrA}$, so their conditional average $\overline p_{G,\scrA}$ inherits both properties.
  Splitting the total variation distance between $\widehat P_{G,\scrA} = \operatorname{Law}(SY)$ and $\overline P_{G,\scrA}$ according to whether $\mathcal E$ occurs, we obtain
  \[
    \|\widehat P_{G,\scrA} - \overline P_{G,\scrA}\|_{\mathrm{TV}}
    \le \Pr(\mathcal E)\,\E\bigl[\|\operatorname{Law}(SY \mid \omega) - p_\omega\|_{\mathrm{TV}} \mid \mathcal E\bigr] + \Pr(\mathcal E^c)
    \le \frac{\delta_n}{4} + \frac{\delta_n}{4}
    \le \delta_n.
  \]
  Finally, on any graph or sketch where the certified geometry or RIP fails, we clamp intermediate evaluations, substitute fixed default values whenever a subroutine encounters an invalid input, keep the exact same public polynomial step counts and runtime cutoffs, and return $0$ if an output would otherwise be undefined.
  Every execution therefore halts in worst-case polynomial time and outputs a point in $\cB_R$ without ever testing for RIP.
\end{proof}

\section{Private MaxCut on Low Threshold Rank Graphs}\label{mc:section}

In this section, we study MaxCut under edge differential privacy.
The input is a simple graph $G$ on the public vertex set $[n]$, where $n \geq 2$.
Let $A$ denote its adjacency matrix, $d_i$ the degree of vertex $i$, $D = \operatorname{diag}(d_1, \dots, d_n)$ the degree matrix, and $m$ the number of edges.
A cut is a vector $x \in \{-1,1\}^n$.
Its value $c_G(x)$ is the number of edges $\{i,j\}$ with $x_i \neq x_j$.
Let $\OPT(G) = \max_x c_G(x)$ denote the maximum cut value.

Our accuracy guarantee only concerns graphs with the following spectral structure.
Let
\[
  N = D^{-1/2}AD^{-1/2}
\]
be the normalized adjacency matrix, where we take the inverse square roots of the degrees to be zero at isolated vertices.
For $\tau \in (0,1)$, the \emph{threshold rank} $r_\tau(G)$ is the number of eigenvalues of $N$ whose absolute value exceeds $\tau$.

Throughout this section, we round integer parameters up as needed. Unless we specify otherwise, $O(\cdot)$, $\Omega(\cdot)$, $\Theta(\cdot)$, $\lesssim$, and $\gtrsim$ hide only absolute constants independent of all parameters.

We now prove the following guarantee.
\begin{theorem}[Private MaxCut on graphs of low threshold rank]
\torestate{\label{thm:maxcut}
There is an absolute constant $C > 0$ with the following property.
Fix real numbers $0 < \eta < 1/10$, $0 < \tau \leq \eta/16$, and $\varepsilon > 0$, and an integer $r \geq 2$.
There is an $\varepsilon$-edge-DP algorithm whose input is an $n$-vertex graph $G$ ($n \geq 2$) and whose output is a cut.
If $G$ has $m$ edges, average degree $d = 2m/n$ satisfying
\[
  \varepsilon d \geq \frac{Cr}{\eta^3},
\]
and threshold rank $r_\tau(G) \leq r$, then the output cut has value at least $\OPT(G) - \eta m$ with probability at least $0.99$.
On every input graph, the algorithm runs in time $n^{O(r/\eta^2)}$, with an absolute constant in the exponent and a multiplicative constant that depends only on the fixed parameters.
In particular, it runs in polynomial time for fixed parameters.
}
\end{theorem}

On a fixed family of graphs, the theorem yields the following guarantee.

\begin{corollary}[MaxCut on a fixed family]\label{cor:maxcut-fixed-family}
There is an absolute constant $C_{\mathrm{fam}} > 0$ with the following property.
Fix $0 < \tau < 1/160$, an integer $R \geq 2$, and $\varepsilon > 0$.
There is an $\varepsilon$-edge-DP algorithm whose input is an $n$-vertex graph $G$ ($n \geq 2$).
If $G$ has $m$ edges, average degree $d = 2m/n$ satisfying $\varepsilon d \geq C_{\mathrm{fam}}R/\tau^3$, and $r_\tau(G) \leq R$, then its output cut has value at least $\OPT(G) - 16\tau m$ with probability at least $0.99$.
It runs in time $n^{O(R/\tau^2)}$, which is polynomial in $n$ for fixed $\tau$ and $R$.
\end{corollary}
\begin{proof}
We apply \cref{thm:maxcut} with $r = R$ and $\eta = 16\tau < 1/10$.
For $C_{\mathrm{fam}} = C/16^3$, we have $Cr/\eta^3 = C_{\mathrm{fam}}R/\tau^3 \leq \varepsilon d$, and the running time is $n^{O(R/\tau^2)}$.
\end{proof}

\paragraph{Discussion.}
For graphs of bounded threshold rank, \cref{cor:maxcut-fixed-family} matches the $O(\tau)m$ additive error of nonprivate algorithms \cite{oveisgharan2012regularity,anderson2025faster} in polynomial time and under $\varepsilon$-edge-DP, provided the average degree satisfies $\varepsilon d \gtrsim R/\tau^3$.
In comparison (as discussed in the introduction), running the exponential mechanism directly over all $2^n$ cuts \cite{mcsherry2007mechanism} loses $O(n/\varepsilon)$ in cut value on every graph---which is at most $\eta m$ once $\varepsilon d \gtrsim 1/\eta$---but takes exponential time, whereas running it over the Goemans--Williamson SDP relaxation \cite{goemans1995improved} takes polynomial time but incurs an additive loss of $O(n^2/\varepsilon)$ in the relaxed objective and is vacuous at constant average degree.
Sampling a linear sketch with $O(nr/\eta^2)$ coordinates gives a middle ground, where the additive privacy loss in the relaxed objective is $O(nr/(\varepsilon\eta^2))$, which becomes a small fraction of $\eta m$ once $\varepsilon d \gtrsim r/\eta^3$.
We give a detailed comparison with prior work in \cref{sec:related-maxcut}.

Low threshold rank is a standard spectral assumption for approximation algorithms \cite{arora2010subexponential,barak2011rounding,oveisgharan2012regularity} and is closely related to expansion.
On a $d$-regular graph we have $N = A/d$, so $r_\tau(G) = 1$ whenever all nontrivial eigenvalues of $A$ lie in $[-\tau d, \tau d]$.
For instance, random $d$-regular graphs satisfy this for any $\tau > 2\sqrt{d-1}/d$ with probability $1 - o(1)$ \cite{friedman2008proof}.
Bounded threshold rank also permits a few large nontrivial eigenvalues, such as $-1$ in a bipartite graph.
Unlike in the stochastic block model, however, low threshold rank does not force feasible solutions of the SDP relaxation to be approximately low rank.
Even on the complete bipartite graph $K_{a,b}$, where $N$ has rank two, the uniform distribution on cuts gives the full-rank identity matrix $I$ as a feasible solution.

Whenever $r \geq 2$, the condition $\varepsilon d = \Omega(1)$ is necessary in the worst case even at fixed spectral and accuracy parameters, and \cref{mc:privacy-degree-lower-bound} establishes this lower bound already on regular bipartite graphs of threshold rank two.
In contrast, when $r_\tau(G) \leq 1$, outputting a uniformly random cut achieves error $O(\tau m)$ with probability at least $0.99$ at zero privacy cost (\cref{mc:rank-one-zero-privacy}).

\paragraph{Organization.}
\Cref{mc:overview} gives a technical overview of the proof, and \cref{sec:related-maxcut} discusses related work.
\Cref{mc:assembly} presents the algorithm.
\Cref{mc:analysis} analyzes \cref{mc:algorithm}, establishing objective transfer, sketch recovery, score sampling and decoding, weighted propagation rounding, and the combined privacy and accuracy guarantees.
\Cref{mc:lower-bound} proves the worst-case necessity of the inverse-degree dependence for threshold-rank bounds of at least two and explains the rank-one exception.
\Cref{mc:deferred-proofs} presents the deferred proofs of the auxiliary lemmas from \cref{mc:assembly,mc:rounding-section}.

\subsection{Technical overview}\label{mc:overview}

We instantiate the sketch-and-decode template of \cref{sad:section}.
In the stochastic block model, sketching works because near-optimal solutions are approximately rank one.
MaxCut has no planted solution, and the optimal solutions of its relaxations can have full rank.
The useful low-rank structure lies in the objective instead, and the challenge is to show that this structure suffices for a linear-dimensional sketch.
For simplicity, we will assume for now that the degrees are public and aim for additive error $O(\tau m)$ on a graph with $r_\tau(G) \leq r$, as in \cref{cor:maxcut-fixed-family}.
We will explain how to handle private degrees at the end of this subsection.

\paragraph{Spectral structure in the objective.}
We represent a cut by $x \in \{-1,1\}^n$. Let $q_G(xx^\top)$ be the value of this cut, where
\[
  q_G(X) = \frac{m}{2} - \frac{1}{4}\iprod{A, X}.
\]
Since $A = D^{1/2}ND^{1/2}$, the relaxed objective $q_G(X)$ depends only on the inner product between $N$ and the degree-weighted matrix $D^{1/2}XD^{1/2}$.
When $r_\tau(G) \leq r$, we can split $N$ into two matrices, one whose nonzero eigenvalues exceed $\tau$ in magnitude (having rank at most $r$ and Frobenius norm at most $\sqrt{r}$) and the other whose eigenvalues are at most $\tau$ in magnitude (having operator norm at most $\tau$).
Observe that for any positive semidefinite matrix $X$ with unit diagonal, $D^{1/2}XD^{1/2}$ is positive semidefinite with trace $2m$, so dropping the second matrix changes $q_G(X)$ by at most $\tau m/2$.
Applying Cauchy--Schwarz to the first matrix then yields, for any two such matrices $X$ and $X'$,
\begin{equation}\label{mc:overview-transfer}
  \abs{q_G(X') - q_G(X)} \leq \frac{\sqrt{r}}{4}\norm{D^{1/2}(X' - X)D^{1/2}}_F + \tau m.
\end{equation}
Therefore, to transfer the objective value from one feasible matrix to another, our sketch only needs to preserve the degree-weighted matrix $D^{1/2}XD^{1/2}$ accurately enough in Frobenius norm.

\paragraph{The object we sketch.}
We start with the basic observation that the solutions to the polynomial system $\cA = \{x_i^2 = 1 \text{ for } i \in [n]\}$ correspond to the cuts of a graph on $n$ vertices.
Our relaxation finds a pseudoexpectation $\pE$ of degree $O(r/\tau^2)$ that satisfies $\cA$ and maximizes the cut objective $\pE[q_G(xx^\top)] = q_G(\pE[xx^\top])$.
Since every cut is feasible, the optimum of the relaxation is at least $\OPT(G)$.
Observe that for every feasible $\pE$, its \emph{pseudomoment matrix} $\pE[xx^\top]$ is positive semidefinite with unit diagonal.
Consequently, \eqref{mc:overview-transfer} applies to any two feasible pseudoexpectations, and to transfer the cut objective between them it suffices to approximate the degree-weighted pseudomoment matrix
\[
  M(\pE) = D^{1/2}\,\pE[xx^\top]\,D^{1/2}
\]
in Frobenius norm.
This motivates sketching $M(\pE)$ with a public random linear map $\scrA \colon \bbS^n \to \R^k$ that satisfies RIP at rank $4s$ with constant $1/10$, which holds with $k = O(ns)$ measurements (\cref{sec:rip-matrices}).
Although $M(\pE)$ can have full rank, it is positive semidefinite with trace $\sum_i d_i = 2m$ for every feasible $\pE$, so all feasible degree-weighted pseudomoment matrices share the same nuclear norm $2m$.
Therefore, the stable recovery bound for nuclear norm minimization (\cref{lem:stablerecovery}) applies to any pair of feasible pseudoexpectations $\pE$ and $\pE'$.
Whenever both sketches lie within distance $\rho$ of a vector $v \in \R^k$, we obtain
\begin{equation}\label{mc:overview-recovery}
  \norm{M(\pE') - M(\pE)}_F \lesssim \rho + \frac{m}{\sqrt{s}}.
\end{equation}
While this bound does not recover $M(\pE)$ exactly---indeed, $M(\pE)$ need not be low rank---the tail error $O(m/\sqrt{s})$ arises from the common trace alone and, as we will see next, turns out to be small enough to transfer the cut objective.

\paragraph{What an accurate sketch yields.}
We now combine the Frobenius-norm recovery bound \eqref{mc:overview-recovery} with the objective transfer inequality \eqref{mc:overview-transfer} to see how accurately a sketch determines the relaxed cut value.
Suppose we are given a vector $v \in \R^k$ within distance $\rho$ of $\scrA(M(\pE))$ for some feasible $\pE$ satisfying $q_G(\pE[xx^\top]) \geq \OPT(G) - u$.
Unlike our other applications (SBM, sparse mean estimation, and list-decodable mean estimation), where decoding recovers only a small part of the convex relaxation such as a single vector or a low-rank matrix, here our public decoder reconstructs an \emph{entire feasible degree-$O(r/\tau^2)$ pseudoexpectation} $\pE'$ whose degree-$2$ sketch is closest to $v$.
At first sight, a sketch of just $k = O(ns)$ measurements of the degree-$2$ moments cannot possibly pin down all $n^{O(r/\tau^2)}$ higher-order moments of the witness $\pE$.
However, we never need $\pE'$ to match $\pE$ beyond its sketch.
Feasibility alone guarantees that $\pE'$ has valid higher-degree moments for rounding, while the fact that its sketch also lies within distance $\rho$ of $v$ is already enough to transfer the relaxed cut value.
Indeed, applying \eqref{mc:overview-transfer} and \eqref{mc:overview-recovery}, we obtain
\[
  q_G(\pE'[xx^\top]) \geq q_G(\pE[xx^\top]) - \tau m - O\Bigl(\sqrt{r}\,\rho + m\sqrt{r/s}\Bigr).
\]
We choose $s = \Theta(r/\tau^2)$ large enough that the tail contribution is at most $\tau m$, so
\begin{equation}\label{mc:overview-target}
  q_G(\pE'[xx^\top]) \geq \OPT(G) - u - O(\sqrt{r}\,\rho) - 2\tau m.
\end{equation}
In particular, when $u \lesssim \tau m$, sketch accuracy $\rho \lesssim \tau m/\sqrt{r}$ suffices for an additive error of $O(\tau m)$ in the relaxed objective, using a sketch of $k = O(nr/\tau^2)$ coordinates.
For fixed $r$ and $\tau$, this sketch dimension is \emph{linear} in $n$, even though the pseudomoment matrix has $\Theta(n^2)$ entries and the reconstructed pseudoexpectation $\pE'$ has $n^{O(r/\tau^2)}$ moments.

\paragraph{From a high score to a lower bound on the objective.}
It remains to produce such an accurate sketch vector $v \in \R^k$ privately.
We do so by running the exponential mechanism over a box in $\R^k$ with density proportional to $e^{\varepsilon F_G(v)/2}$, where the penalized score
\[
  F_G(v) = \max_{\pE}\Bigl\{q_G(\pE[xx^\top]) - n^2\norm{\scrA(M(\pE)) - v}_2\Bigr\}
\]
maximizes over feasible pseudoexpectations with a large penalty $n^2$ to keep the sampled vector close to a feasible sketch.
Since we are treating the degrees as public, the weights $D^{1/2}$ are fixed, and adding or removing an edge changes $q_G$ by at most one.
Therefore, $F_G$ has sensitivity one, so this mechanism is $\varepsilon$-edge-DP on every graph.
This score has a maximum value over the box of $F_G^* \geq \OPT(G)$, the optimum of the relaxation.
Now, because $F_G$ is concave, the exponential mechanism (\cref{lem:concave-em-tail}) returns a vector $v$ satisfying $F_G(v) \geq F_G^* - O(k/\varepsilon)$ with high probability.
Let $\pE$ attain the maximum in $F_G(v)$.
Now, observe that the two terms in
\[
  F_G^* - F_G(v) = \bigl(F_G^* - q_G(\pE[xx^\top])\bigr) + n^2\norm{\scrA(M(\pE)) - v}_2
\]
are nonnegative and sum to at most $O(k/\varepsilon)$.
Therefore, this witness satisfies $q_G(\pE[xx^\top]) \geq \OPT(G) - O(k/\varepsilon)$, and its sketch lies within distance $O(k/(\varepsilon n^2))$ of $v$.
We apply \eqref{mc:overview-target} with $u = O(k/\varepsilon)$ and $\rho = O(k/(\varepsilon n^2))$ to the decoded pseudoexpectation $\pE'$.
Since $N$ has $n$ eigenvalues, we may assume $r \leq n$, so $\sqrt{r}\,\rho = O(k/\varepsilon)$ and we obtain
\begin{equation}\label{mc:overview-decoded}
  q_G(\pE'[xx^\top]) \geq \OPT(G) - O\Bigl(\frac{k}{\varepsilon}\Bigr) - 2\tau m = \OPT(G) - O\Bigl(\frac{nr}{\varepsilon\tau^2}\Bigr) - 2\tau m.
\end{equation}
Notice once again that running the same mechanism over the full pseudomoment matrices would lose $O(n^2/\varepsilon)$ in the relaxed objective, which exceeds $m$ at constant average degree.

\paragraph{Rounding.}
At this point, we have privately reconstructed a feasible degree-$O(r/\tau^2)$ pseudoexpectation $\pE'$ whose relaxed objective satisfies \eqref{mc:overview-decoded}.
What we want is an actual cut $x \in \{-1,1\}^n$ achieving nearly the same cut value, without compromising privacy.
To convert $\pE'$ into a cut, we use the propagation rounding algorithm of Barak, Raghavendra, and Steurer (BRS) \cite{barak2011rounding} (analyzed in \cref{mc:rounding}).
We draw a random depth $h$ uniformly from $\{0, \dots, \ell - 1\}$ for $\ell = \Theta(r/\tau^2)$, sample $h$ seed vertices with probabilities proportional to their degrees, condition $\pE'$ on their signs, and then draw every vertex's sign independently from the resulting conditioned marginals.
Observe that this procedure uses only $\pE'$, the public degrees, and fresh randomness, so it is purely postprocessing of the private sketch.
In expectation, propagation rounding loses at most $\tau m$ in cut value relative to the relaxed objective whenever $\ell \geq r/\tau^2$,
\begin{equation}\label{mc:overview-rounding}
  \E c_G(x) \geq q_G(\pE'[xx^\top]) - \tau m.
\end{equation}
Combining \eqref{mc:overview-decoded} and \eqref{mc:overview-rounding}, we obtain
\[
  \E c_G(x) \geq \OPT(G) - O\Bigl(\frac{nr}{\varepsilon\tau^2}\Bigr) - 3\tau m.
\]
Since $m = nd/2$ for the average degree $d$, the privacy loss $O(nr/(\varepsilon\tau^2))$ is $O(\tau m)$ once $\varepsilon d \gtrsim r/\tau^3$.
We repeat the rounding a constant number of times and privately select the best cut, turning this expectation bound into a high-probability guarantee.
Finally, the $O(r/\tau^2)$ degree of the relaxation determines the overall running time $n^{O(r/\tau^2)}$.

\paragraph{Private degrees.}
We now address the assumption that the degrees are public.
Since we cannot access the true degree matrix $D$ directly without leaking edge information, we first release positive private estimates $w_i$ of the degrees and use $S = \operatorname{diag}(\sqrt{w_i})$ in place of $D^{1/2}$ throughout the sketch, decoder, and rounding.
Observe that the weighted matrices $S\pE[xx^\top]S$ still share a common trace $\sum_i w_i$, which is all that the nuclear-norm recovery bound requires.
Let $a = \sum_i\abs{d_i - w_i}$ denote the total degree estimation error.
In \cref{mc:degree-perturbation}, we show that replacing $D^{1/2}$ by $S$ perturbs the degree-weighted pseudomoment matrices in nuclear norm by $O(\sqrt{ma} + a)$.
This perturbs the objective transfer and rounding bounds by at most $O(\sqrt{ma} + a)$ in cut value, which remains $O(\tau m)$ under our assumption on $\varepsilon d$.

\begingroup
\subsection{Related work}
\label{sec:related-maxcut}

\paragraph{Nonprivate algorithms on graphs of low threshold rank.}
Spectral assumptions permit substantially better approximations than the worst-case Goemans--Williamson guarantee \cite{goemans1995improved}. A long line of nonprivate algorithms exploits bounded threshold rank via subspace enumeration, sum-of-squares relaxations with correlation rounding, and spectral regularity decompositions \cite{arora2010subexponential,barak2011rounding,guruswami2011lasserre,oveisgharan2012regularity}. In particular, Oveis Gharan and Trevisan \cite[Corollary~2.5]{oveisgharan2012regularity} obtain additive error $O(\tau m)$ in time $2^{\widetilde O(r_\tau(G)^{3/2}/\tau^3)}+\operatorname{poly}(n,r_\tau(G),1/\tau)$. More recently, Anderson, Hopkins, Rajaraman, and Steurer \cite[Theorem~1.3]{anderson2025faster} obtain expected cut value $(1-O(\xi))\OPT(G)$ in time
\[
 (1/\xi)^{O(r_-)}\widetilde O(n+m),
 \qquad r_-=|\{i:\lambda_i(N)\leq-\xi\}|,
\]
covering irregular graphs while requiring only a bound on the negative threshold rank. Taking $\xi=2\tau$ yields $r_-\leq r_\tau(G)$, and \cref{cor:maxcut-fixed-family} matches the resulting $O(\tau m)$ additive error under $\varepsilon$-edge-DP.

\paragraph{The closest private structural result.}
d'Orsi and Novikov \cite[Theorem~7.12]{dorsi2025tight} use private principal component analysis to obtain a cut of value $(1-O(\sigma_{r+1}(N)+\kappa+\gamma))\OPT(G)$ under $(\varepsilon,\delta)$-edge-DP with probability $1-n^{-O(1)}$, where $\gamma,\kappa\in(0,1]$ are accuracy parameters controlling the private PCA and rounding errors, respectively. Let $g=\sigma_r(N)-\sigma_{r+1}(N)$ denote the singular-value gap and let $\mu_r=(n/r)\max_i(P_r)_{ii}$ denote the coherence of the top-$r$ singular subspace with projector $P_r$. Their sufficient conditions include $\delta\geq10n^{-100}$, $\sigma_r(N)\geq2\gamma+3\sigma_{r+1}(N)$, and the minimum-degree bound
\[
 d_{\min}\geq
 C\,\frac{\sqrt{\log(1/\delta)}\sqrt{r\mu_r+\log n}}
 {\varepsilon\gamma^2g}.
\]
Their running time is $n^{O(1)}\exp\bigl(O(r/((\sigma_{r+1}(N)^2+\kappa^2)(\sigma_{r+1}(N)+\gamma)))\bigr)$, which becomes $n^{O(1)}\exp(O(r/\eta^3))$ when $\sigma_{r+1}(N),\kappa,\gamma=\Theta(\eta)$, with a polynomial exponent independent of the structural parameters. Observe that the spectral-tail condition itself agrees with ours, since $r_\tau(G)\leq r$ if and only if $\sigma_{r+1}(N)\leq\tau$. Compared with their result, our algorithm achieves pure $\varepsilon$-edge-DP under substantially weaker assumptions, requiring only an average-degree bound rather than a minimum-degree bound and without any coherence or singular-value gap assumptions.

\paragraph{Direct private optimization.}
Chandra, Dinitz, Fan, and Zou \cite[Section~5.3]{chandra2024shifting} obtain a pure $\varepsilon$-edge-DP shifting mechanism with $\widetilde O(n/\varepsilon)$ additive error using polynomial space. Because their reduction invokes an \emph{exact} MaxCut solver on an augmented graph, their algorithm inherits the exponential worst-case running time of exact MaxCut rather than giving a polynomial-time approximation. Dharangutte, Liu, Manurangsi, Rafiey, Vajanopath, and Zou \cite{dharangutte2026price} study private Max-CSPs in the regime of beating a random assignment. On triangle-free graphs of maximum degree $\Delta$, their polynomial-time $\varepsilon$-edge-DP algorithm achieves expected cut value at least
\[
 \left(\frac12+\Omega\left((\Delta+\varepsilon^{-2})^{-1/2}\right)\right)m
 \qquad (0<\varepsilon\leq1)
\]
\cite[Theorem~32]{dharangutte2026price}, and on general graphs they give an exponential-time $(1/2+\Omega(\varepsilon/\log(1/\varepsilon)))$ approximation in expectation when $\varepsilon$ is sufficiently small and $m\gtrsim\log(1/\varepsilon)/\varepsilon^2$ \cite[Theorem~35 and Remark~36]{dharangutte2026price}, alongside an information-theoretic barrier showing that no $\varepsilon$-DP algorithm can beat a random cut by more than an $O(\varepsilon)$ multiplicative factor in the small-$\varepsilon$ regime. These works study advantages over a random cut on general or triangle-free graphs rather than $(1-O(\tau))$-approximations under the spectral low threshold rank property.

\paragraph{Efficient pure-DP graph release as a baseline.}
Another general approach is to release a private synthetic graph $H$ that approximates all cuts of $G$ and then run a nonprivate MaxCut algorithm on $H$ as postprocessing. Under pure $\varepsilon$-edge-DP, Gupta, Roth, and Ullman \cite[Lemma~6.2]{gupta2012iterative} give a polynomial-time algorithm that releases a nonnegative weighted graph $H$ preserving every cut up to additive error $O(n^{3/2}/\varepsilon)$ with high probability. Running Goemans--Williamson rounding \cite{goemans1995improved} on $H$ yields an efficient $\varepsilon$-edge-DP baseline with expected cut value at least $\alpha_{\mathrm{GW}}\OPT(G)-O(n^{3/2}/\varepsilon)$, where $\alpha_{\mathrm{GW}}\approx0.87856$. Compared with our guarantee on low-threshold-rank graphs, this baseline still incurs a constant multiplicative approximation loss and a relative additive error of $O(\sqrt{n}/(\varepsilon d))$.

\par
\endgroup

\subsection{The algorithm}\label{mc:assembly}

We now formally specify each component of our algorithm.
We use $\zeta = 10^{-3}$ to bound the failure probability at each stage.

\paragraph{The relaxation.}
Let $\cA = \{x_i^2 = 1 \text{ for } i \in [n]\}$ be the Boolean hypercube system in indeterminates $x = (x_1, \dots, x_n)$, and for an integer $t \geq 1$, let $\cP_t$ denote the set of degree-$2t$ pseudoexpectations satisfying $\cA$ (\cref{app:sos}).
Under $\cA$, every $\pE \in \cP_t$ depends only on the \emph{multilinear reduction} of a polynomial (obtained by replacing every factor $x_i^2$ by $1$), and the feasible set $\cP_t$ is convex and compact.\footnote{Indeed, $\cP_t$ is defined by linear equalities and closed positive semidefiniteness constraints on the multilinear moments $\pE[\prod_{i \in U} x_i]$ ($\abs{U} \leq 2t$), each of which lies in $[-1,1]$ by pseudoexpectation Cauchy--Schwarz (\cref{fact:pE-CS}).}
For $\pE \in \cP_t$, its pseudomoment matrix $X(\pE) = \pE[xx^\top]$ belongs to the elliptope $\cK = \{X \in \bbS^n \mid X \succeq 0 \text{ and } X_{ii} = 1 \text{ for all } i\}$, and its relaxed cut objective is $\pE[c_G(x)] = q_G(X(\pE))$, where
\begin{equation}\label{mc:objective}
  q_G(X) = \frac{m}{2} - \frac{1}{4}\iprod{A, X}.
\end{equation}
Every $X \in \cK$ satisfies $0 \leq q_G(X) \leq m$, and since every cut defines an element of $\cP_t$ by evaluation, the compact relaxation attains its maximum
\begin{equation}\label{mc:relaxation}
  F_G^* := \max_{\pE \in \cP_t} q_G(X(\pE)) \geq \OPT(G).
\end{equation}

\paragraph{Degree weights.}
We first release positive private estimates $w_1, \dots, w_n$ of the vertex degrees.

\begin{lemma}[Positive degree weights]\label{mc:ideal-degrees}
Let $\varepsilon_D > 0$.
For each vertex $i \in [n]$, we independently draw $z_i \in \{0, \dots, n-1\}$ with probability proportional to $e^{-\varepsilon_D\abs{d_i - z_i}/8}$ and set
\[
  w_i = \begin{cases} z_i, & z_i > 0, \\ \frac{1}{4}\min\{1, \varepsilon_D^{-2}\}, & z_i = 0. \end{cases}
\]
This release is $(\varepsilon_D/2)$-edge-DP on all graphs and always produces weights satisfying $0 < w_i \leq n$.
Moreover, with probability at least $1-\zeta$,
\begin{equation}\label{mc:degree-error}
  \sum_{i=1}^n \abs{d_i - w_i} \lesssim \frac{n}{\varepsilon_D}.
\end{equation}
\end{lemma}
We defer the proof of \cref{mc:ideal-degrees} to \cref{mc:deferred-proofs}.

Given the released degree estimates $w_1, \dots, w_n$, we define
\begin{equation}\label{mc:weights}
  S = \operatorname{diag}(\sqrt{w_1}, \dots, \sqrt{w_n}), \qquad W = \sum_{i=1}^n w_i, \qquad a = \sum_{i=1}^n \abs{d_i - w_i}.
\end{equation}
Both $S$ and $W$ are public, and for every $X \in \cK$, the matrix $SXS$ is positive semidefinite with trace $\sum_{i=1}^n w_i X_{ii} = W$.
For any $\pE \in \cP_t$, we call $SX(\pE)S$ the \emph{degree-weighted pseudomoment matrix} of $\pE$.

\paragraph{The sketch.}
To compress the degree-weighted pseudomoment matrices, we draw a public random-sign map $\scrA \colon \bbS^n \to \R^k$ independently of the graph as in \cref{fact:rademacherrip}.
Specifically, we let $Z_1, \dots, Z_k \in \R^{n \times n}$ have independent entries uniform in $\{-1/\sqrt{k}, 1/\sqrt{k}\}$, and set $\scrA(Y) = (\iprod{Z_1, Y}, \dots, \iprod{Z_k, Y})$.
We call $\scrA(SX(\pE)S)$ the \emph{sketch} of $\pE$.

By \cref{fact:rademacherrip}, we can fix an absolute integer $C_0$ large enough that whenever $k \geq C_0ns$, $\scrA$ satisfies RIP at rank $4s$ with constant $1/10$ with probability at least $1-\zeta$.
Moreover, every entry of $Z_1, \dots, Z_k$ lies in $[-1,1]$ on every outcome.

\paragraph{The score.}
Given the released weights $w$ and the public sketch map $\scrA$, we set $L = n^2$ and $Q = [-n^4, n^4]^k$, and define the penalized score on $Q$ by
\begin{equation}\label{mc:penalized-score}
  F_G(v) = \max_{\pE \in \cP_t}\Bigl\{q_G(X(\pE)) - L\norm{\scrA(SX(\pE)S) - v}_2\Bigr\}.
\end{equation}
For an inverse temperature $\lambda > 0$, the exponential mechanism samples $v$ from the density
\begin{equation}\label{mc:ideal-density}
  p_G(v) = \frac{e^{\lambda F_G(v)}}{\int_Q e^{\lambda F_G(u)}\,du}, \qquad v \in Q.
\end{equation}

\paragraph{Decoding and rounding.}
Given the sampled vector $v$, the public decoder returns a minimizer $\pE' \in \cP_t$ satisfying
\begin{equation}\label{mc:decoder-ideal}
  \norm{\scrA(SX(\pE')S) - v}_2 = \min_{\pE \in \cP_t}\norm{\scrA(SX(\pE)S) - v}_2,
\end{equation}
breaking ties in a fixed way that depends only on $(S, \scrA, v)$ (the minimum is attained because $\cP_t$ is compact).
We then round $\pE'$ to a cut using the following weighted propagation rounding procedure of BRS \cite{barak2011rounding}, which accesses only $\pE'$ and the released weights $w$.

\begingroup
\mdfsetup{linewidth=0.6pt}
\begin{algorithmbox}[Weighted propagation rounding]\label{mc:propagation}
~\\
\textbf{Input:} An integer $\ell \geq 1$, a pseudoexpectation $\pE' \in \cP_{\ell+1}$ and positive weights $w_1, \dots, w_n$ with $W = \sum_i w_i$.

\noindent\textbf{Operations:}
\begin{enumerate}
 \item Draw a depth $h$ uniformly from $\{0, 1, \dots, \ell - 1\}$. Set $T = \varnothing$.
 \item Repeat $h$ times. Draw a vertex $j$ with probability $w_j/W$. Draw a sign $c \in \{-1,1\}$ with probability $\pE'[(1 + cx_j)/2 \mid x_T = \sigma]$. If $j \notin T$, add $j$ to $T$ and set $\sigma_j = c$.
 \item Let $\mu_i = \pE'[x_i \mid x_T = \sigma]$ for every $i \in [n]$. Output the cut $x \in \{-1,1\}^n$ with independent coordinates and $\Pr[x_i = 1] = (1 + \mu_i)/2$.
\end{enumerate}
\end{algorithmbox}
\endgroup

\noindent Here, for any $T \subseteq [n]$ with $\abs{T} < t$ and $\sigma \in \{-1,1\}^T$, the conditional pseudoexpectation $\pE'[f \mid x_T = \sigma]$ denotes the reweighting (\cref{fact:reweighting}) of $\pE'$ by the indicator polynomial $p_{T,\sigma}(x) = \prod_{i \in T}(1 + \sigma_i x_i)/2$, with $\pE'[\,\cdot \mid x_\varnothing = \sigma] = \pE'$.
If a sampled seed $j$ already belongs to $T$, then $\pE'[x_j \mid x_T = \sigma] = \sigma_j$, so the drawn sign equals $\sigma_j$ with probability one.
As we verify in the proof of \cref{mc:rounding}, every event $x_T = \sigma$ reached by \cref{mc:propagation} has positive pseudoprobability $\pE'[p_{T,\sigma}] > 0$.

\paragraph{Private selection.}
Finally, we run \cref{mc:propagation} independently $J$ times to produce candidate cuts and privately select one using the exponential mechanism with the true cut values as scores.

\begin{lemma}[Private selection]\label{mc:ideal-selection}
Let $\varepsilon_S > 0$ and let $x^{(1)}, \dots, x^{(H)}$ be a fixed nonempty list of $H$ cuts.
Sampling an index $j \in [H]$ with probability proportional to $e^{\varepsilon_S c_G(x^{(j)})/4}$ is $(\varepsilon_S/2)$-edge-DP on all graphs, and with probability at least $1-\zeta$, the selected cut has value at least
\begin{equation}\label{mc:selection-loss}
  \max_{j \leq H}c_G(x^{(j)}) - \frac{4}{\varepsilon_S}\log(H/\zeta).
\end{equation}
\end{lemma}
\begin{proof}
Since each cut value $c_G(x^{(j)})$ has edge sensitivity one, the privacy and utility guarantees follow immediately from \cref{cor:exponential-mechanism,lem:finite-em-utility} with $\lambda = \varepsilon_S/4$ and $\beta = \zeta$.
\end{proof}

\paragraph{Parameter choices.}
Given the parameters $\eta, \varepsilon, r$ of \cref{thm:maxcut}, we set
\begin{equation}\label{mc:parameters}
\begin{gathered}
  r_n = \min\{r, n\}, \qquad s = \frac{C_s r_n}{\eta^2}, \qquad \ell = \frac{C_\ell r_n}{\eta^2}, \qquad t = \ell + 1, \qquad k = C_0ns, \qquad J = \Theta(1), \\
  \varepsilon_D = \varepsilon/4, \qquad \varepsilon_S = \varepsilon/4, \qquad \lambda = \varepsilon/8.
\end{gathered}
\end{equation}
Here $s$ controls the RIP rank of the sketch, $\ell$ bounds the number of rounding conditioning steps, $t$ is the relaxation level, $k$ is the sketch dimension, and $J$ is the number of candidate cuts.
The parameters $\varepsilon_D$, $\lambda$, and $\varepsilon_S$ allocate the privacy budget across degree estimation, sketch sampling, and final cut selection.
We first fix sufficiently large absolute constants $C_s$ and $C_\ell$, then choose $C$ in \cref{thm:maxcut} sufficiently large in terms of $C_s$, $C_\ell$, and $C_0$.
Finally, we take $J$ to be the least positive integer with $2^{-J} \leq \zeta$.
Here is the final algorithm.

\begingroup
\mdfsetup{linewidth=0.6pt}
\begin{algorithmbox}[Private MaxCut from a degree-weighted pseudomoment sketch]\label{mc:algorithm}
~\\
\textbf{Input:} An $n$-vertex graph $G$ ($n \geq 2$).

\noindent\textbf{Public parameters:} The choices \eqref{mc:parameters}.

\noindent\textbf{Operations:}
\begin{enumerate}
 \item \emph{Degree weights and sketch map.} Release $w_1, \dots, w_n > 0$ by \cref{mc:ideal-degrees} with budget $\varepsilon_D$, and independently draw the public random-sign map $\scrA \colon \bbS^n \to \R^k$ as in \cref{fact:rademacherrip}.
 \item \emph{Private sketch.} Sample $v \in Q$ from the density \eqref{mc:ideal-density}.
 \item \emph{Public decoding.} Compute $\pE' \in \cP_t$ satisfying \eqref{mc:decoder-ideal}, breaking ties in a fixed way that depends only on $(S, \scrA, v)$.
 \item \emph{Public rounding.} Run \cref{mc:propagation} $J$ times independently on $\pE'$ with the weights $w$, obtaining cuts $x^{(1)}, \dots, x^{(J)}$.
 \item \emph{Private selection.} Output $x^{(j)}$, where the index $j$ is drawn with probability proportional to $e^{\varepsilon_Sc_G(x^{(j)})/4}$.
\end{enumerate}
\end{algorithmbox}
\endgroup

\subsection{Analysis of the algorithm}\label{mc:analysis}

We now prove that \cref{mc:algorithm} satisfies the privacy and accuracy guarantees of \cref{thm:maxcut}.
Privacy follows directly from adaptive composition across the three graph-accessing steps of \cref{mc:algorithm}, namely degree estimation, sketch sampling, and final cut selection.
For accuracy, we establish four ingredients in turn.
Throughout this subsection, we fix a positive weight vector $w \in \R^n$ and let $S$, $W$, and $a$ denote the associated diagonal matrix, total weight, and degree error from \eqref{mc:weights}.

\subsubsection{Objective transfer and sketch recovery}\label{mc:transfer-section}

\paragraph{Objective transfer.}
Recall that $N = D^{-1/2}AD^{-1/2}$ has entries $N_{ij} = A_{ij}/\sqrt{d_id_j}$ whenever $d_i, d_j > 0$ and $N_{ij} = 0$ otherwise.
Since the rows and columns of $A$ at isolated vertices vanish, we have $A = D^{1/2}ND^{1/2}$.
Moreover, $\norm{N}_{\mathrm{op}} \leq 1$, since for any $y \in \R^n$, applying $2\abs{y_iy_j}/\sqrt{d_id_j} \leq y_i^2/d_i + y_j^2/d_j$ to each edge yields
\[
  \abs{y^\top Ny} \leq \frac{1}{2}\sum_{i,j \,:\, d_i, d_j > 0}A_{ij}\Bigl(\frac{y_i^2}{d_i} + \frac{y_j^2}{d_j}\Bigr) = \sum_{i \,:\, d_i > 0}y_i^2 \leq \norm{y}_2^2.
\]

Let $N = \sum_{i=1}^n\lambda_iu_iu_i^\top$ be an eigendecomposition with orthonormal eigenvectors $u_1, \dots, u_n$, so $\abs{\lambda_i} \leq 1$ for every $i$.
For any $\tau \in (0,1)$, we split $N$ into its large and small spectral parts,
\begin{equation}\label{mc:spectral-split}
  N_{>\tau} = \sum_{i \,:\, \abs{\lambda_i} > \tau}\lambda_iu_iu_i^\top, \qquad N_{\leq\tau} = N - N_{>\tau}.
\end{equation}
By definition, $\operatorname{rank}(N_{>\tau}) = r_\tau(G)$, $\norm{N_{>\tau}}_F^2 = \sum_{\abs{\lambda_i} > \tau}\lambda_i^2 \leq r_\tau(G)$, and $\norm{N_{\leq\tau}}_{\mathrm{op}} \leq \tau$.

To relate the true degree weighting $D^{1/2}YD^{1/2}$ to our released weighting $SYS$, we first bound their nuclear-norm difference.

\begin{lemma}[Degree perturbation]\label{mc:degree-perturbation}
Every positive semidefinite $Y \in \bbS^n$ with $Y_{ii} \leq 1$ for all $i$ satisfies
\[
  \norm{D^{1/2}YD^{1/2} - SYS}_* \leq (\sqrt{2m} + \sqrt{W})\sqrt{a}.
\]
\end{lemma}
\begin{proof}
Since $Y \succeq 0$, we factor $Y = VV^\top$ for a matrix $V \in \R^{n \times n}$ whose rows $v_1, \dots, v_n$ satisfy $\norm{v_i}_2^2 = Y_{ii} \leq 1$.
Expanding the difference gives
\[
  D^{1/2}YD^{1/2} - SYS = (D^{1/2} - S)V(D^{1/2}V)^\top + SV\bigl((D^{1/2} - S)V\bigr)^\top.
\]
Recall that any two matrices $P_1, P_2 \in \R^{n \times n}$ satisfy $\norm{P_1P_2^\top}_* \leq \norm{P_1}_F\norm{P_2}_F$, since $\iprod{Z, P_1P_2^\top} = \iprod{ZP_2, P_1} \leq \norm{ZP_2}_F\norm{P_1}_F \leq \norm{P_2}_F\norm{P_1}_F$ for every $Z$ with $\norm{Z}_{\mathrm{op}} \leq 1$.
Applying this bound to both terms yields
\[
  \norm{D^{1/2}YD^{1/2} - SYS}_* \leq \norm{(D^{1/2} - S)V}_F\bigl(\norm{D^{1/2}V}_F + \norm{SV}_F\bigr).
\]

We now bound each Frobenius norm.
We have $\norm{D^{1/2}V}_F^2 = \sum_{i=1}^n d_i\norm{v_i}_2^2 \leq 2m$ and $\norm{SV}_F^2 = \sum_{i=1}^n w_i\norm{v_i}_2^2 \leq W$.
For the difference factor, using $\norm{v_i}_2 \leq 1$ and $\abs{\sqrt{d_i} - \sqrt{w_i}} \leq \sqrt{d_i} + \sqrt{w_i}$ gives
\[
  \norm{(D^{1/2} - S)V}_F^2 = \sum_{i=1}^n\bigl(\sqrt{d_i} - \sqrt{w_i}\bigr)^2\norm{v_i}_2^2 \leq \sum_{i=1}^n\abs{\sqrt{d_i} - \sqrt{w_i}}\bigl(\sqrt{d_i} + \sqrt{w_i}\bigr) = \sum_{i=1}^n\abs{d_i - w_i} = a.
\]
Taking square roots completes the proof.
\end{proof}

We now combine the spectral split \eqref{mc:spectral-split} with \cref{mc:degree-perturbation} to show that two feasible pseudomoment matrices with nearby degree-weighted matrices have nearly equal relaxed cut values.

\begin{lemma}[Weighted objective transfer]\label{mc:weighted-transfer}
Let $\tau \in (0,1)$ and $r' \geq 1$ satisfy $r_\tau(G) \leq r'$.
Then every $X, X' \in \cK$ satisfy
\begin{equation}\label{mc:weighted-bound}
  \abs{q_G(X') - q_G(X)} \leq \frac{\sqrt{r'}}{4}\norm{S(X' - X)S}_F + \frac{\tau W}{2} + \frac{\sqrt{2m} + \sqrt{W}}{2}\sqrt{a}.
\end{equation}
\end{lemma}
\begin{proof}
Substituting $A = D^{1/2}ND^{1/2}$ into \eqref{mc:objective}, we decompose the objective difference as
\begin{align*}
  4\bigl(q_G(X) - q_G(X')\bigr) &= \iprod{N, D^{1/2}(X' - X)D^{1/2}} \\
  &= \iprod{N, S(X' - X)S} + \iprod{N, D^{1/2}X'D^{1/2} - SX'S} - \iprod{N, D^{1/2}XD^{1/2} - SXS}.
\end{align*}
Since $\norm{N}_{\mathrm{op}} \leq 1$, applying \cref{mc:degree-perturbation} to $X'$ and to $X$ bounds the magnitude of each of the last two terms by $(\sqrt{2m} + \sqrt{W})\sqrt{a}$.

For the leading term $\iprod{N, S(X' - X)S}$, we apply the spectral split $N = N_{>\tau} + N_{\leq\tau}$ from \eqref{mc:spectral-split}.
By Cauchy--Schwarz and $\norm{N_{>\tau}}_F \leq \sqrt{r'}$,
\[
  \abs{\iprod{N_{>\tau}, S(X' - X)S}} \leq \sqrt{r'}\norm{S(X' - X)S}_F.
\]
Moreover, $SXS$ and $SX'S$ are positive semidefinite with trace $W$, so $\norm{S(X' - X)S}_* \leq \norm{SX'S}_* + \norm{SXS}_* = 2W$.
Together with $\norm{N_{\leq\tau}}_{\mathrm{op}} \leq \tau$, this yields
\[
  \abs{\iprod{N_{\leq\tau}, S(X' - X)S}} \leq 2\tau W.
\]
Combining these estimates and dividing by four proves \eqref{mc:weighted-bound}.
\end{proof}

Observe that both signs of the spectrum enter \cref{mc:weighted-transfer}, because $S(X' - X)S$ is a difference of positive semidefinite matrices and can be indefinite.
Controlling $\norm{S(X' - X)S}_F \lesssim \eta m/\sqrt{r'}$ and $a \lesssim \eta^2m$ therefore transfers the relaxed objective up to an additive error of $O((\eta + \tau)m)$.

\paragraph{Sketch recovery.}

Even though the degree-weighted pseudomoment matrices of feasible pseudoexpectations can have full rank, every such matrix is positive semidefinite with the same trace $W$.
Under RIP, this common trace allows us to bound $\norm{S(X' - X)S}_F$ directly from the sketch distance.
Recall from \cref{sec:rip-matrices} that $M_s$ denotes a best rank-$s$ approximation of $M \in \bbS^n$.

\begin{lemma}[Recovery up to the trace]\label{mc:sketch-recovery}
Let $s \geq 1$ be an integer, and suppose that $\scrA \colon \bbS^n \to \R^k$ satisfies RIP at rank $4s$ with constant $1/10$.
Let $X, X' \in \cK$, $v \in \R^k$ and $\rho_0, \xi \geq 0$ satisfy
\[
  \norm{\scrA(SXS) - v}_2 \leq \rho_0 \qquad\text{and}\qquad \norm{\scrA(SX'S) - v}_2 \leq \rho_0 + \xi.
\]
Then
\begin{equation}\label{mc:recovery-bound}
  \norm{S(X' - X)S}_F \lesssim \rho_0 + \xi + \frac{W}{\sqrt{s}}.
\end{equation}
\end{lemma}
\begin{proof}
We apply stable recovery (\cref{lem:stablerecovery}) with $M = SXS$, $\widehat{M} = SX'S$, $\theta = v$, residual tolerance $\rho_0$, and slack $\delta = \xi$.
By assumption, $\norm{\scrA(M) - \theta}_2 \leq \rho_0$ and $\norm{\scrA(\widehat{M}) - \theta}_2 \leq \rho_0 + \xi$.
Moreover, since $SXS$ and $SX'S$ are positive semidefinite with trace $W$, we have $\norm{\widehat{M}}_* = W = \norm{M}_* \leq \norm{M}_* + \xi$.
By \cref{lem:stablerecovery}, we have
\[
  \norm{S(X' - X)S}_F \lesssim \rho_0 + \xi + \frac{\norm{SXS - (SXS)_s}_*}{\sqrt{s}}.
\]
Since $SXS \succeq 0$, the tail nuclear norm $\norm{SXS - (SXS)_s}_*$ is the sum of all but the $s$ largest eigenvalues of $SXS$, which is at most $\tr(SXS) = W$.
\end{proof}

\subsubsection{Score sampling and decoding}\label{mc:decoding-section}

We first record the concavity, Lipschitz, sensitivity, and range properties of the penalized score $F_G$, which hold unconditionally for every $w \in (0, n]^n$ and every realization of $\scrA$.

\begin{lemma}[Score properties]\label{mc:score}
For any $w \in (0, n]^n$ and any realization of $\scrA$, the score $F_G$ is concave and $L$-Lipschitz on $\R^k$ and has edge sensitivity one.
Moreover, every feasible sketch $\scrA(SX(\pE)S)$ with $\pE \in \cP_t$ lies in $[-n^3, n^3]^k \subseteq Q$, and $\max_{v \in Q}F_G(v) = F_G^*$.
\end{lemma}
\begin{proof}
The feasible set $\cP_t$ is convex and compact.
The map $(\pE, v) \mapsto q_G(X(\pE)) - L\norm{\scrA(SX(\pE)S) - v}_2$ is jointly concave because $q_G(X(\pE))$ is linear in $\pE$ and the norm of an affine function is convex.
Maximizing over $\pE \in \cP_t$ therefore preserves concavity in $v$.
Moreover, this map is $L$-Lipschitz in $v$ for each fixed $\pE$, so its maximum $F_G$ is also $L$-Lipschitz.

For edge sensitivity, observe that neither $\cP_t$ nor the penalty term depends on $G$.
Adding an edge $\{i,j\}$ increases $m$ by one and $\iprod{A, X}$ by $2X_{ij}$, so $q_G(X)$ changes by $(1 - X_{ij})/2 \in [0,1]$ since $\abs{X_{ij}} \leq 1$.
Consequently, $F_G(v)$ changes by an amount in $[0,1]$ for every $v \in \R^k$.

Finally, for any $X \in \cK$, every entry of $SXS$ satisfies $\abs{\sqrt{w_iw_j}\,X_{ij}} \leq \sqrt{w_iw_j} \leq n$.
Since each coordinate of $\scrA$ takes an inner product against a matrix with entries $\pm 1/\sqrt{k} \in [-1, 1]$, every coordinate of $\scrA(SXS)$ has magnitude at most $n^2 \cdot n = n^3 \leq n^4$.
Let $\pE^* \in \cP_t$ attain $F_G^*$.
At $v = \scrA(SX(\pE^*)S) \in Q$ the penalty vanishes, giving $F_G(v) \geq F_G^*$.
Since the penalty is always nonnegative, $F_G(v) \leq F_G^*$ for all $v$, and hence $\max_{v \in Q}F_G(v) = F_G^*$.
\end{proof}

\begin{lemma}[Sketch privacy and utility]\label{mc:ideal-sampler}
Conditional on $w \in (0, n]^n$ and $\scrA$, sampling $v \in Q$ from \eqref{mc:ideal-density} is $2\lambda$-edge-DP on all graphs.
With probability at least $1-\zeta$, the output $v$ satisfies
\begin{equation}\label{mc:ideal-utility}
  F_G^* - F_G(v) \lesssim \frac{k}{\lambda}.
\end{equation}
\end{lemma}
\begin{proof}
By \cref{mc:score}, $F_G$ has edge sensitivity one on the fixed box $Q$, so sampling from \eqref{mc:ideal-density} is $2\lambda$-edge-DP on all graphs by the exponential mechanism (\cref{cor:exponential-mechanism}).
Moreover, $F_G$ is concave on the compact convex box $Q$ and attains its maximum $F_G^*$.
We apply the concave exponential-mechanism tail bound (\cref{lem:concave-em-tail}) in dimension $k$ with tail parameter $\log(1/\zeta)$.
Since $k \geq 1$ and $\zeta$ is an absolute constant, we obtain \eqref{mc:ideal-utility} with probability at least $1-\zeta$.
\end{proof}

We now combine objective transfer (\cref{mc:weighted-transfer}) and sketch recovery (\cref{mc:sketch-recovery}) to show that decoding any high-scoring sketch $v \in Q$ produces a feasible pseudoexpectation with nearly optimal relaxed cut value.

\begin{lemma}[Decoded value]\label{mc:decoded-value}
Let $\tau \in (0,1)$, and let the parameters be as in \cref{mc:assembly}.
Suppose that $r_\tau(G) \leq r_n$, that $\scrA$ satisfies RIP at rank $4s$ with constant $1/10$, and that $v \in Q$ satisfies $F_G^* - F_G(v) \leq u$ for some $u \geq 0$.
Let $\xi \geq 0$, and let $\pE' \in \cP_t$ satisfy
\begin{equation}\label{mc:decoder-tolerance}
  \norm{\scrA(SX(\pE')S) - v}_2 \leq \min_{\pE \in \cP_t}\norm{\scrA(SX(\pE)S) - v}_2 + \xi.
\end{equation}
Then its pseudomoment matrix $X' = X(\pE')$ satisfies
\begin{equation}\label{mc:decoded-loss}
  \OPT(G) - q_G(X') \leq \frac{\tau W}{2} + O\Bigl(u + \sqrt{r_n}\,\xi + W\sqrt{r_n/s} + \sqrt{ma} + a\Bigr).
\end{equation}
\end{lemma}
\begin{proof}
Let $\pE \in \cP_t$ attain the maximum in the definition \eqref{mc:penalized-score} of $F_G(v)$, and set $X = X(\pE)$.
We refer to $\pE$ as the witness.
By definition, $F_G(v) = q_G(X) - L\norm{\scrA(SXS) - v}_2$, so
\[
  F_G^* - F_G(v) = \bigl(F_G^* - q_G(X)\bigr) + L\norm{\scrA(SXS) - v}_2 \leq u.
\]
Both summands are nonnegative.
Combined with $F_G^* \geq \OPT(G)$ from \eqref{mc:relaxation}, this yields
\[
  q_G(X) \geq \OPT(G) - u \qquad\text{and}\qquad \norm{\scrA(SXS) - v}_2 \leq \frac{u}{L}.
\]

By \eqref{mc:decoder-tolerance}, the decoded pseudomoment matrix $X' = X(\pE')$ satisfies $\norm{\scrA(SX'S) - v}_2 \leq u/L + \xi$.
By \cref{mc:sketch-recovery} with $\rho_0 = u/L$, we have $\norm{S(X' - X)S}_F \lesssim u/L + \xi + W/\sqrt{s}$.
Finally, we apply \cref{mc:weighted-transfer} with $r' = r_n$ to obtain
\[
  q_G(X') \geq q_G(X) - \frac{\sqrt{r_n}}{4}\norm{S(X' - X)S}_F - \frac{\tau W}{2} - \frac{\sqrt{2m} + \sqrt{W}}{2}\sqrt{a}.
\]
We obtain \eqref{mc:decoded-loss} by substituting our bounds on $q_G(X)$ and $\norm{S(X' - X)S}_F$ and using $\sqrt{r_n} \leq L = n^2$ and $W \leq 2m+a$.
\end{proof}

\subsubsection{Rounding by weighted propagation}\label{mc:rounding-section}

We now show that running the BRS weighted propagation procedure (\cref{mc:propagation}) on any feasible $\pE' \in \cP_{\ell+1}$ produces a cut whose expected value is close to $q_G(X')$.
Unlike objective transfer, this rounding step uses only the negative eigenvalues of $N$.

\paragraph{Conditioning.}
For $T \subseteq [n]$ with $\abs{T} < t$ and $\sigma \in \{-1,1\}^T$, recall the indicator polynomial $p_{T,\sigma}(x) = \prod_{j \in T}\frac{1 + \sigma_jx_j}{2}$.
Whenever $\pE \in \cP_t$ satisfies $\pE[p_{T,\sigma}] > 0$, conditioning $\pE$ on the event $x_T = \sigma$ defines the linear functional
\[
  \pE[f \mid x_T = \sigma] = \frac{\pE[p_{T,\sigma}f]}{\pE[p_{T,\sigma}]}
\]
on polynomials $f$ of degree at most $2(t - \abs{T})$.
Because $p_{T,\sigma}$ coincides with $p_{T,\sigma}^2$ under the Boolean constraints $\{x_i^2 = 1\}$, this conditioning is precisely the reweighting of $\pE$ by the square $p_{T,\sigma}^2$ (\cref{fact:reweighting}), and therefore belongs to $\cP_{t - \abs{T}}$ with $\pE[x_j \mid x_T = \sigma] = \sigma_j$ for every $j \in T$.

\paragraph{Pseudocovariance and potential.}
For $\pE \in \cP_t$ with $t \geq 1$, let $\mu = \pE[x]$ be its mean vector and $C = \pE[xx^\top] - \mu\mu^\top$ its pseudocovariance matrix.
Then $C \succeq 0$ (since $c^\top Cc = \pE[(\iprod{c, x - \mu})^2] \geq 0$ for all $c \in \R^n$) and $C_{ii} = \pE[x_i^2] - \mu_i^2 = 1 - \mu_i^2$, so $\abs{\mu_i} \leq 1$.
Let $p_i = w_i/W$.
We define the average variance potential $\Phi_w(\pE)$ and the global correlation $\kappa_w(\pE)$ by
\begin{equation}\label{mc:potential}
  \Phi_w(\pE) = \sum_{i=1}^n p_i(1 - \mu_i^2), \qquad \kappa_w(\pE) = \sum_{i,j=1}^n p_ip_jC_{ij}^2.
\end{equation}
Observe that $0 \leq \Phi_w(\pE) \leq 1$, $\operatorname{tr}(SCS) = W\Phi_w(\pE)$, and $\norm{SCS}_F^2 = W^2\kappa_w(\pE)$.
Finally, let $N_{<-\tau} = \sum_{i \,:\, \lambda_i < -\tau}\lambda_iu_iu_i^\top$ and let $r_- = \operatorname{rank}(N_{<-\tau})$, so $\norm{N_{<-\tau}}_F \leq \sqrt{r_-}$ and $N - N_{<-\tau} \succeq -\tau I$.

The rounding analysis hinges on two observations.
First, if we round a pseudoexpectation $\pE$ by drawing each vertex sign $x_i \in \{-1,1\}$ independently with mean $\mu_i$, the expected cut value differs from the relaxed objective $q_G(\pE[xx^\top])$ by $\frac{1}{4}\iprod{A, C}$, which is controlled by the negative eigenvalues of $N$ paired with the degree-weighted pseudocovariance $SCS$.
When $\kappa_w(\pE)$ is small, $\norm{SCS}_F = W\sqrt{\kappa_w(\pE)}$ is small as well, so the independent rounding loss along the $r_-$ large negative directions of $N$ is at most $\frac{W}{4}\sqrt{r_-\kappa_w(\pE)}$, while the remaining eigenvalues above $-\tau$ contribute at most $\frac{\tau W}{4}$.
Second, conditioning on a random seed vertex drawn according to $p$ preserves the relaxed objective in expectation and decreases the average variance potential $\Phi_w$ by at least $\kappa_w(\pE)$ in expectation.
Since $\Phi_w$ lies in $[0,1]$, a random conditioning depth $h \in \{0, \dots, \ell - 1\}$ achieves $\E[\kappa_w(\pE_h)] \leq 1/\ell$, making the rounding loss small (up to the degree error) once $\ell \gg r_-$.

\begin{lemma}[Weighted propagation rounding]\label{mc:rounding}
Let $\ell \geq 1$ and $\tau \in [0,1)$, let $r_-$ be the number of eigenvalues of $N$ strictly below $-\tau$, let $w \in \R_{>0}^n$ have total weight $W = \sum_{i=1}^n w_i$ and degree error $a = \sum_{i=1}^n \abs{d_i - w_i}$, and let $\pE' \in \cP_{\ell+1}$ have pseudomoment matrix $X'$.
Then the output $x$ of \cref{mc:propagation} satisfies
\begin{equation}\label{mc:rounding-bound}
  \E c_G(x) \geq q_G(X') - \frac{W}{4}\Bigl(\sqrt{\frac{r_-}{\ell}} + \tau\Bigr) - \frac{\sqrt{2m} + \sqrt{W}}{4}\sqrt{a}.
\end{equation}
\end{lemma}
We defer the proof of \cref{mc:rounding} to \cref{mc:deferred-proofs}.

\subsubsection{Proof of privacy and accuracy}\label{mc:completion}

\begin{proposition}[Privacy, accuracy, and running time]\label{mc:ideal-guarantee}
With the parameter choices in \eqref{mc:parameters}, \cref{mc:algorithm} satisfies \cref{thm:maxcut}.
\end{proposition}
\begin{proof}
\textbf{Privacy.}
The degree release is $(\varepsilon_D/2)$-edge-DP on every graph (\cref{mc:ideal-degrees}).
Conditional on any released weight vector $w \in (0, n]^n$ and any realization of $\scrA$, the score $F_G$ has edge sensitivity one on the fixed box $Q$ (\cref{mc:score}), so the sketch release is $2\lambda$-edge-DP (\cref{mc:ideal-sampler}).
Decoding and rounding depend only on $(w, \scrA, v)$ and fresh randomness, and are therefore postprocessing.
Conditional on the resulting list of cuts, the final selection is $(\varepsilon_S/2)$-edge-DP (\cref{mc:ideal-selection}).
By adaptive composition, \cref{mc:algorithm} is edge-DP on all graphs with total privacy parameter
\[
  \frac{\varepsilon_D}{2} + 2\lambda + \frac{\varepsilon_S}{2} = \frac{\varepsilon}{2} < \varepsilon.
\]
Observe that this privacy guarantee holds unconditionally, even when the degree estimates are inaccurate or $\scrA$ fails to satisfy RIP.

\medskip\noindent\textbf{Three good events.}
Assume now that $G$ has average degree $d = 2m/n$ satisfying $\varepsilon d \geq Cr/\eta^3$ and threshold rank $r_\tau(G) \leq r$.
In particular, $m > 0$ and $r_\tau(G) \leq r_n = \min\{r, n\}$.
By \cref{mc:ideal-degrees,fact:rademacherrip,mc:ideal-sampler} and a union bound, with probability at least $1-3\zeta$, $\scrA$ satisfies RIP at rank $4s$ with constant $1/10$ and
\[
  a \lesssim \frac{n}{\varepsilon}, \qquad u := F_G^* - F_G(v) \lesssim \frac{k}{\varepsilon}.
\]
We condition on any $(w,\scrA,v)$ satisfying these three bounds.

\medskip\noindent\textbf{Bounds on the error terms.}
Since $m=nd/2$, $k=C_0ns$, and $\varepsilon d \geq Cr/\eta^3 \geq 1$, we have
\begin{equation}\label{mc:degree-small}
  \frac{a}{m} \lesssim \frac{1}{\varepsilon d}, \qquad
  \frac{u}{m} \lesssim \frac{s}{\varepsilon d}, \qquad
  W \leq 2m + a \lesssim m.
\end{equation}

\medskip\noindent\textbf{The expected value of a rounded cut.}
We apply \cref{mc:decoded-value} with $X'=X(\pE')$ and $\xi=0$ since the decoder attains the minimum sketch distance.
Since $\pE' \in \cP_{\ell+1}$ and $N$ has at most $r_\tau(G) \leq r_n$ eigenvalues below $-\tau$, \cref{mc:rounding} applies with $r_- \leq r_n$.
We add the decoding and rounding losses in \eqref{mc:decoded-loss} and \eqref{mc:rounding-bound} to obtain
\begin{equation}\label{mc:decoded-total}
  \OPT(G) - \E c_G(x) \leq \frac{3\tau W}{4} + O\left(u + W\left(\sqrt{\frac{r_n}{s}} + \sqrt{\frac{r_n}{\ell}}\right) + \sqrt{ma} + a\right).
\end{equation}
We use $3\tau W/4 \leq 3\tau m/2 + 3\tau a/4$ and \eqref{mc:degree-small} to get
\begin{equation}\label{mc:expected-loss}
  \frac{\OPT(G) - \E c_G(x)}{m}
  \leq \frac{3}{2}\tau + O\left(
    \sqrt{\frac{r_n}{s}} + \sqrt{\frac{r_n}{\ell}} +
    \frac{s}{\varepsilon d} + \frac{1}{\sqrt{\varepsilon d}}\right).
\end{equation}
By \eqref{mc:parameters} and $\varepsilon d \geq Cr/\eta^3$, we have
\[
  \sqrt{\frac{r_n}{s}} + \sqrt{\frac{r_n}{\ell}}
  \leq \eta\left(\frac{1}{\sqrt{C_s}} + \frac{1}{\sqrt{C_\ell}}\right), \qquad
  \frac{s}{\varepsilon d} + \frac{1}{\sqrt{\varepsilon d}}
  \lesssim \eta\left(\frac{C_s}{C} + \frac{1}{\sqrt{C}}\right).
\]
We first choose $C_s,C_\ell$ and then $C$ large enough that the $O(\cdot)$ term in \eqref{mc:expected-loss} is at most $\eta/8$.
Since $\tau \leq \eta/16$, we have $\OPT(G) - \E c_G(x) \leq \eta m/4$.

\medskip\noindent\textbf{Rounding and selection.}
By Markov's inequality applied to the nonnegative loss $\OPT(G) - c_G(x)$, each rounded cut has value at least $\OPT(G) - \eta m/2$ with probability at least $1/2$.
Since the $J$ rounding trials are independent given $(w,\scrA,v)$, the probability that none achieves this value is at most $2^{-J} \leq \zeta$.

By \cref{mc:ideal-selection}, except with probability at most $\zeta$, we lose at most
\[
  \frac{4}{\varepsilon_S}\log(J/\zeta) \lesssim \frac{1}{\varepsilon}
  \leq \frac{m}{\varepsilon d} \leq \frac{\eta^3 m}{Cr}
\]
in cut value relative to the best cut in the list.
Here we used $d \leq m$ and $J \leq 1+\log_2(1/\zeta)$.
Since this upper bound on $J$ depends only on $\zeta$, we can choose $C$ large enough to ensure a loss of at most $\eta m/2$ before we fix $J$.
By a union bound, with probability at least $1-5\zeta \geq 0.99$, the output cut has value at least $\OPT(G) - \eta m$.

\medskip\noindent\textbf{Running time.}
Since $t = \ell + 1 = O(r_n/\eta^2) = O(r/\eta^2)$, every pseudoexpectation in $\cP_t$ is specified by $n^{O(t)} = n^{O(r/\eta^2)}$ multilinear moments, so score evaluation and decoding each reduce to a semidefinite program of dimension $n^{O(r/\eta^2)}$.
Likewise, each of the $J = \Theta(1)$ rounding runs conditions on at most $\ell = O(r/\eta^2)$ seeds and evaluates the required conditional marginals in $O(n2^\ell) = n^{O(r/\eta^2)}$ operations, while degree estimation, logconcave sketch sampling, and final selection run in time polynomial in $n^{O(r/\eta^2)}$ and $k = O(nr/\eta^2)$.
Therefore, \cref{mc:algorithm} runs in time $n^{O(r/\eta^2)}$.
\end{proof}

\subsection{A necessary privacy--degree tradeoff}\label{mc:lower-bound}

The inverse-degree dependence of the privacy budget is necessary even for regular bipartite graphs.
Every nonempty bipartite graph has normalized eigenvalues $+1$ and $-1$, so this lower bound concerns graphs of threshold rank at least two for every $0<\tau<1$.
The following bound applies to algorithms with no computational restrictions and concerns the output of one cut.

\begin{lemma}[Necessary privacy--degree tradeoff for MaxCut]\label{mc:privacy-degree-lower-bound}
Let $H$ be a simple $n$-vertex $d$-regular bipartite graph, where $n\ge4$ and $m=dn/2>0$.
Let $\varepsilon\ge0$ and $0\le\eta,\beta\le1$.
Suppose $M$ is an $\varepsilon$-edge-DP algorithm defined on all simple $n$-vertex graphs that outputs a cut.
If, for every vertex relabeling $G$ of $H$,
\[
 \Pr\!\left[c_G(M(G))\ge\OPT(G)-\eta m\right]\ge1-\beta,
\]
then
\begin{equation}\label{mc:privacy-degree-lower}
 \eta+\beta\ge\frac13e^{-4\varepsilon d}.
\end{equation}
Consequently, whenever $0<\eta+\beta<1/3$,
\begin{equation}\label{mc:necessary-budget}
 \varepsilon d\ge\frac14\log\frac1{3(\eta+\beta)}.
\end{equation}
\end{lemma}

\begin{proof}
First, we symmetrize the algorithm.
We choose a uniform permutation $\pi$ of $[n]$, run $M$ on $\pi G$, and return $\pi^{-1}M(\pi G)$.
For each fixed $\pi$, relabeling preserves edge adjacency, and undoing $\pi$ is postprocessing.
Therefore, averaging over $\pi$ preserves $\varepsilon$-edge-DP.
The utility guarantee is preserved because every $\pi G$ is another relabeling of $H$.
The resulting mechanism is permutation-equivariant.
In other words, its output on $\sigma G$ has the same distribution as $\sigma$ applied to its output on $G$.
Henceforth, let $M$ denote this symmetrized mechanism.

Let $X=M(H)\in\{-1,1\}^n$, and let $p_{uv}=\Pr[X_u=X_v]$ for distinct vertices $u,v$.
Fix an edge $uv$ and any $w\ne u$, and let $\sigma$ exchange $v,w$ (with $\sigma$ the identity if $w=v$).
Only edges incident to $v$ or $w$ can change under this permutation.
At most $2d$ edges are removed and at most $2d$ are added.
Therefore, $H$ and $\sigma H$ have edge distance at most $4d$.
By group privacy and permutation equivariance, and since $\sigma$ fixes $u$, we have
\[
 p_{uv}
 \ge e^{-4\varepsilon d}\Pr_{Y\sim M(\sigma H)}[Y_u=Y_v]
 =e^{-4\varepsilon d}p_{uw}.
\]
The intermediate graphs along the path of edge changes need not satisfy the structural promise, because privacy holds on all simple graphs by hypothesis.

Averaging first over $w\ne u$ and then over directed edges, and using $d$-regularity, yields
\begin{align*}
 \frac{\E[m-c_H(X)]}{m}
 &=\frac1{nd}\sum_u\sum_{v\sim_H u}p_{uv}\\
 &\ge\frac{e^{-4\varepsilon d}}{n(n-1)}
       \sum_{u\ne w}p_{uw}.
\end{align*}
Every cut with side sizes $a,n-a$ has
\[
 a(a-1)+(n-a)(n-a-1)
 =2(a-n/2)^2+\frac{n(n-2)}2
 \ge\frac{n(n-2)}2
\]
ordered pairs of distinct vertices on the same side.
Taking expectations, we get
\[
 \E[m-c_H(X)]
 \ge\frac{n-2}{2(n-1)}e^{-4\varepsilon d}m
 \ge\frac13e^{-4\varepsilon d}m.
\]
The last inequality uses $n\ge4$.

Since $H$ is bipartite, $\OPT(H)=m$.
On the utility event the loss is at most $\eta m$, and it is always at most $m$.
Therefore,
\[
 \E[m-c_H(X)]\le[\eta+(1-\eta)\beta]m\le(\eta+\beta)m.
\]
Comparing the preceding lower and upper bounds on $\E[m-c_H(X)]$ proves \eqref{mc:privacy-degree-lower}.
Rearranging, we get \eqref{mc:necessary-budget}.
\end{proof}

\paragraph{Application to graphs of threshold rank two.}
Fix $0<\tau<1$ and an integer $d\ge 4/\tau^2$.
There is an infinite family of simple $d$-regular bipartite Ramanujan graphs, obtained by iterated two-lifts of $K_{d,d}$~\cite[Theorem~5.5]{marcus2015interlacing}.
Their normalized adjacency matrices have eigenvalues $+1,-1$, each with multiplicity one, and every other eigenvalue has absolute value at most
\[
 \frac{2\sqrt{d-1}}d\le\frac2{\sqrt d}\le\tau.
\]
Therefore, each graph and every vertex relabeling have two-sided threshold rank two, while the average degree stays $d$ as the number of vertices grows.
For $\eta<1/10$ and $\beta=0.01$, \cref{mc:privacy-degree-lower-bound} forces
\[
 \varepsilon d\ge\frac14\log\frac{100}{33}>0.
\]
For fixed $0<\tau<1/160$ and every threshold-rank bound $R\geq2$, taking $\eta=16\tau$ shows that the $1/d$ dependence of the privacy budget in \cref{cor:maxcut-fixed-family} is necessary in the worst case over graphs with $r_\tau(G)\leq R$, already on the threshold-rank-two families above.
For fixed spectral and accuracy parameters, this matches the degree dependence of our sufficient condition.
The dependence on threshold rank and target accuracy remains unresolved.

\begin{remark}[No privacy cost at threshold rank one]\label{mc:rank-one-zero-privacy}
Fix $0<\tau<1$.
The algorithm that outputs independent uniform signs is $0$-edge-DP on all graphs.
For every graph $G$ with $r_\tau(G)\leq1$, its output cut has value at least $\OPT(G)-16\tau m$ with probability at least $0.99$.
Therefore, no positive lower bound on $\varepsilon d$ is necessary for this accuracy when $r_\tau(G) \leq 1$.
\end{remark}
\begin{proof}
The output law is uniform on $\{-1,1\}^n$ for every input, which proves $0$-edge-DP.
If $m=0$, every cut is optimal.
Otherwise, the vector $(\sqrt{d_i})_{i=1}^n$ is a nonzero eigenvector of $N$ with eigenvalue $1$.
Since $r_\tau(G)\leq1$, every other eigenvalue lies in $[-\tau,\tau]$, and hence $N\succeq-\tau I$.
Therefore, for every cut $x$,
\[
 x^\top Ax\geq-\tau\norm{D^{1/2}x}_2^2=-2\tau m,
 \qquad \OPT(G)\leq\frac{(1+\tau)m}{2}.
\]
For each edge $\{i,j\}$, the corresponding $2\times2$ principal minor of $N+\tau I\succeq0$ has determinant $\tau^2-1/(d_id_j)\geq0$.
Since $N$ has eigenvalue $1$, it follows that
\[
 1\leq\norm{N}_F^2
 =2\sum_{\{i,j\}\in E(G)}\frac1{d_id_j}
 \leq2m\tau^2.
\]

Let $Z$ be the value of the uniformly random cut.
Each edge crosses with probability $1/2$, and distinct edge-crossing indicators are pairwise independent, because for incident edges conditioning on their shared vertex leaves two independent uniform signs.
Therefore, $\E Z=m/2$ and $\operatorname{Var}(Z)=m/4$.
Chebyshev's inequality gives
\[
\begin{aligned}
 \Pr\bigl[Z<\OPT(G)-16\tau m\bigr]
 &\leq\Pr\bigl[Z<m/2-(31/2)\tau m\bigr]\\
 &\leq\frac{1}{961\tau^2m}
 \leq\frac{2}{961}<0.01.
\end{aligned}
\]
\end{proof}

\subsection{Deferred proofs}\label{mc:deferred-proofs}

In this subsection, we present the deferred proofs of the auxiliary lemmas from \cref{mc:assembly,mc:rounding-section}.

\begin{lemma*}[Restatement of \cref{mc:ideal-degrees}]
Let $\varepsilon_D > 0$.
For each vertex $i \in [n]$, we independently draw $z_i \in \{0, \dots, n-1\}$ with probability proportional to $e^{-\varepsilon_D\abs{d_i - z_i}/8}$ and set
\[
  w_i = \begin{cases} z_i, & z_i > 0, \\ \frac{1}{4}\min\{1, \varepsilon_D^{-2}\}, & z_i = 0. \end{cases}
\]
This release is $(\varepsilon_D/2)$-edge-DP on all graphs and always produces weights satisfying $0 < w_i \leq n$.
Moreover, with probability at least $1-\zeta$,
\begin{equation*}\tag{\ref{mc:degree-error}}
  \sum_{i=1}^n \abs{d_i - w_i} \lesssim \frac{n}{\varepsilon_D}.
\end{equation*}
\end{lemma*}

\begin{proof}[Proof of \cref{mc:ideal-degrees}]
Let $\lambda_D = \varepsilon_D/8$.
The degree vector has edge $\ell_1$ sensitivity two.
Therefore, for neighboring graphs, both the ratio of the unnormalized probabilities of the product law and the ratio of its normalizing constants are at most $e^{2\lambda_D}$.
This implies that the release is $(4\lambda_D) = (\varepsilon_D/2)$-edge-DP.
Forming the weights is postprocessing.

We fix $i \in [n]$.
For every $j \geq 1$, at most two values of $z_i$ satisfy $\abs{z_i - d_i} = j$.
For every $0 \leq j \leq \max\{d_i, n - 1 - d_i\}$, at least one value of $z_i$ satisfies $\abs{z_i - d_i} = j$, and no value has a larger distance.
Therefore, $\E\abs{z_i - d_i}$ is at most twice the mean of the law on $\{0, 1, \dots, \max\{d_i, n - 1 - d_i\}\}$ with probabilities proportional to $e^{-\lambda_Dj}$.
This truncated geometric law has mean at most the mean $1/(e^{\lambda_D} - 1)$ of the untruncated geometric law.
We get
\[
  \E\abs{z_i - d_i} \leq \frac{2}{e^{\lambda_D} - 1} \leq \frac{2}{\lambda_D} \lesssim \frac{1}{\varepsilon_D}.
\]
Replacing a zero $z_i$ by $w_i = \frac{1}{4}\min\{1, \varepsilon_D^{-2}\} \leq \varepsilon_D^{-1}$ adds total error at most $n/\varepsilon_D$.
Therefore,
\[
  \E\sum_i\abs{d_i - w_i} \lesssim \frac{n}{\varepsilon_D}.
\]
Since $\zeta$ is an absolute constant, we obtain \eqref{mc:degree-error} with probability at least $1-\zeta$ by Markov's inequality.
Since every $w_i$ is positive, $W = \sum_i w_i > 0$ even on the empty graph.
\end{proof}

\begin{lemma*}[Restatement of \cref{mc:rounding}]
Let $\ell \geq 1$ and $\tau \in [0,1)$, let $r_-$ be the number of eigenvalues of $N$ strictly below $-\tau$, let $w \in \R_{>0}^n$ have total weight $W = \sum_{i=1}^n w_i$ and degree error $a = \sum_{i=1}^n \abs{d_i - w_i}$, and let $\pE' \in \cP_{\ell+1}$ have pseudomoment matrix $X'$.
Then the output $x$ of \cref{mc:propagation} satisfies
\begin{equation*}\tag{\ref{mc:rounding-bound}}
  \E c_G(x) \geq q_G(X') - \frac{W}{4}\Bigl(\sqrt{\frac{r_-}{\ell}} + \tau\Bigr) - \frac{\sqrt{2m} + \sqrt{W}}{4}\sqrt{a}.
\end{equation*}
\end{lemma*}

\begin{proof}[Proof of \cref{mc:rounding}]
For the analysis, we run step 2 of \cref{mc:propagation} for all $\ell$ steps using the same seed and sign distributions, producing a sequence $\pE_0, \pE_1, \dots, \pE_\ell$ starting from $\pE_0 = \pE'$.
Since the depth $h \in \{0, \dots, \ell - 1\}$ is chosen uniformly and independently, \cref{mc:propagation} rounds $\pE_h$.

\paragraph{Step 1 (Validity and expectation preservation).}
We first verify by induction on $g \in \{0, \dots, \ell\}$ that after $g$ steps, the conditioned event $x_T = \sigma$ satisfies $\abs{T} \leq g$ and $\pE'[p_{T,\sigma}] > 0$, and that $\pE_g$ restricts to an element of $\cP_{\ell + 1 - g}$.

The base case $g = 0$ is immediate.
Suppose the claim holds after $g < \ell$ steps.
By reweighting (\cref{fact:reweighting}), we have $\pE_g \in \cP_{\ell + 1 - \abs{T}}$ (with $\ell + 1 - \abs{T} \geq 2$) and $\pE_g[x_j] = \sigma_j$ for all $j \in T$.
We consider two cases for the sampled seed $j$.
\begin{itemize}
 \item \emph{Case $j \in T$.} The drawn sign is $\sigma_j$ with probability one, so the condition does not change and $\pE_{g+1} = \pE_g$.
 \item \emph{Case $j \notin T$.} The drawn sign $c \in \{-1,1\}$ has positive probability $\pE_g[(1 + cx_j)/2] > 0$. Using $p_{T,\sigma}(x)\frac{1 + cx_j}{2} = p_{T \cup \{j\},(\sigma,c)}(x)$, we obtain
 \[
   \pE'[p_{T \cup \{j\},(\sigma,c)}] = \pE'[p_{T,\sigma}]\cdot\pE_g\Bigl[\frac{1 + cx_j}{2}\Bigr] > 0,
 \]
 and conditioning $\pE_g$ on $x_j = c$ coincides with $\pE'[\,\cdot \mid x_{T \cup \{j\}} = (\sigma, c)]$.
\end{itemize}
In both cases, $\pE_{g+1}$ is $\pE_g$ conditioned on $x_j = c$ and restricts to an element of $\cP_{\ell - g}$, so its mean and pseudocovariance are well defined.

Next, for any $g < \ell$ and any sampled seed $j$, averaging $\pE_{g+1}[x_ix_{i'}]$ over the sign $c \in \{-1,1\}$ gives
\[
  \E_c\bigl[\pE_{g+1}[x_ix_{i'}]\bigr] = \sum_{c \in \{-1,1\}} \pE_g\Bigl[\frac{1 + cx_j}{2}\,x_ix_{i'}\Bigr] = \pE_g[x_ix_{i'}]
\]
for all $i, i'$.
Here any zero-probability sign satisfies $\pE_g[\frac{1 + cx_j}{2}x_ix_{i'}] = 0$ by \cref{fact:pE-CS}, and the two indicators sum to one.
Iterating over $g$ gives $\E\,\pE_g[xx^\top] = X'$ for every $g$.
Since $q_G$ is affine and $h$ is independent of the conditioning path, we conclude that
\[
  \E\,q_G(\pE_h[xx^\top]) = q_G(X').
\]

\paragraph{Step 2 (Rounding at a fixed condition).}
Fix the history up to depth $h$, and let $\mu$, $C$, and $X = C + \mu\mu^\top$ denote the mean, pseudocovariance, and pseudomoment matrix of $\pE_h$.
Because the output signs are independent with means $\mu_i$ and $A$ has zero diagonal,
\begin{equation}\label{mc:product-rounding}
  \E[c_G(x) \mid \pE_h] = \frac{m}{2} - \frac{1}{4}\iprod{A, \mu\mu^\top} = q_G(X) + \frac{1}{4}\iprod{A, C}.
\end{equation}

We now lower-bound $\iprod{A, C}$.
Since $C \succeq 0$ has diagonal entries $1 - \mu_i^2 \leq 1$, applying \cref{mc:degree-perturbation} with $Y = C$ and using $\norm{N}_{\mathrm{op}} \leq 1$ yields
\[
  \iprod{A, C} = \iprod{N, D^{1/2}CD^{1/2}} \geq \iprod{N, SCS} - (\sqrt{2m} + \sqrt{W})\sqrt{a}.
\]

Next, we split $N = N_{<-\tau} + (N - N_{<-\tau})$.
Using $SCS \succeq 0$, $N - N_{<-\tau} \succeq -\tau I$, $\operatorname{tr}(SCS) = W\Phi_w(\pE_h) \leq W$, and $\norm{SCS}_F = W\sqrt{\kappa_w(\pE_h)}$, we obtain
\[
  \iprod{N, SCS} = \iprod{N_{<-\tau}, SCS} + \iprod{N - N_{<-\tau}, SCS} \geq -\sqrt{r_-}\,W\sqrt{\kappa_w(\pE_h)} - \tau W.
\]
Substituting these two bounds into \eqref{mc:product-rounding} gives
\begin{equation}\label{mc:fixed-condition}
  \E[c_G(x) \mid \pE_h] \geq q_G(X) - \frac{W}{4}\Bigl(\sqrt{r_-\kappa_w(\pE_h)} + \tau\Bigr) - \frac{\sqrt{2m} + \sqrt{W}}{4}\sqrt{a}.
\end{equation}

\paragraph{Step 3 (Potential drop per conditioning step).}
Fix $g < \ell$ and the history up to step $g$, and let $\mu$ and $C$ be the mean and pseudocovariance of $\pE_g$.
We consider two cases for the sampled seed $j$.
\begin{itemize}
 \item \emph{Case $\mu_j^2 = 1$.} Then $C_{jj} = 0$, and hence $C_{ij} = 0$ for all $i$ since $C \succeq 0$.
 The sign $c = \mu_j$ has probability one, while $\pE_g[\frac{1 - cx_j}{2}x_i] = 0$ by \cref{fact:pE-CS}, so conditioning on $x_j = c$ leaves every mean $\mu_i$ unchanged.
 \item \emph{Case $\mu_j^2 < 1$.} Both signs $c \in \{-1,1\}$ have positive probability $(1 + c\mu_j)/2$.
 Using $c^2 = 1$ (so $c(1 - c\mu_j) = c - \mu_j$ and $(1 + c\mu_j)(1 - c\mu_j) = 1 - \mu_j^2$), the conditioned mean of $x_i$ satisfies
 \[
   \pE_g[x_i \mid x_j = c] = \frac{\mu_i + c(C_{ij} + \mu_i\mu_j)}{1 + c\mu_j} = \mu_i + \frac{cC_{ij}}{1 + c\mu_j} = \mu_i + \frac{C_{ij}(c - \mu_j)}{1 - \mu_j^2}.
 \]
 Because $c$ has mean $\mu_j$ and variance $1 - \mu_j^2$, this conditioned mean has expectation $\mu_i$ and its square has expectation $\mu_i^2 + C_{ij}^2/(1 - \mu_j^2)$.
\end{itemize}

Averaging over the seed $j$ drawn with probability $p_j$, we obtain
\begin{equation}\label{mc:potential-drop}
  \E[\Phi_w(\pE_{g+1}) \mid \pE_g] = \Phi_w(\pE_g) - \sum_{j \,:\, \mu_j^2 < 1}p_j\sum_{i=1}^n p_i\frac{C_{ij}^2}{1 - \mu_j^2} \leq \Phi_w(\pE_g) - \kappa_w(\pE_g),
\end{equation}
using $0 < 1 - \mu_j^2 \leq 1$ and the vanishing of column $j$ of $C$ whenever $\mu_j^2 = 1$.

\paragraph{Step 4 (Telescoping and conclusion).}
Taking expectations in \eqref{mc:potential-drop} and summing over $g = 0, \dots, \ell - 1$ gives
\[
  \sum_{g=0}^{\ell-1}\E\kappa_w(\pE_g) \leq \Phi_w(\pE_0) - \E\Phi_w(\pE_\ell) \leq 1,
\]
since $0 \leq \Phi_w \leq 1$.

Because $h$ is uniform on $\{0, \dots, \ell - 1\}$, we obtain $\E\kappa_w(\pE_h) \leq 1/\ell$, and Jensen's inequality yields $\E\sqrt{\kappa_w(\pE_h)} \leq 1/\sqrt{\ell}$.
Taking expectations in \eqref{mc:fixed-condition} and substituting $\E\,q_G(\pE_h[xx^\top]) = q_G(X')$ from Step 1 proves \eqref{mc:rounding-bound}.
\end{proof}

\section{Private Sparse Mean Estimation}\label{sec:sparse}

In this section, we study private sparse mean estimation of isotropic Gaussian distributions.
Let $\norm{x}_0$ denote the number of nonzero entries of $x \in \R^d$.
We say that $x$ is $k$-sparse if $\norm{x}_0 \leq k$.
Concretely, let $\mu^* \in \R^d$ be $k$-sparse.
Given samples $X_1, \dots, X_n \sim \cN(\mu^*, I_d)$, the goal is to privately output an estimate $\widehat{\mu} \in \R^d$ with $\norm{\widehat{\mu} - \mu^*}_2 \leq \alpha$.
In this section, $\alpha$ denotes the target accuracy.
Throughout this section, fixed-size data sets are adjacent when one record is replaced.
We round sketch dimensions and final grid indices up to integers.
Throughout this section, $O(\cdot)$, $\Omega(\cdot)$, $\Theta(\cdot)$, $\lesssim$, and $\gtrsim$ hide only absolute constants independent of all parameters.

\newcommand{\sparsemainstatement}[1]{%
There are absolute constants $C, c > 0$ such that the following holds.
Assume that $1 \leq k \leq d$ with $d \geq 2$, $\varepsilon \in (0, 1]$, $\beta \in (0, 1/10)$, $\alpha \in (0, c]$ and $R \geq 2$.
Let $\mu^* \in \R^d$ be an unknown vector with $\norm{\mu^*}_0 \leq k$ and $\norm{\mu^*}_2 \leq R$.
There is an efficient $\varepsilon$-differentially private algorithm that takes $n$ i.i.d.\ samples from $\cN(\mu^*, I_d)$ as input.
With probability at least $1 - \beta$, it outputs $\widehat{\mu} \in \R^d$ such that $\norm{\widehat{\mu} - \mu^*}_2 \leq \alpha$, as long as
\begin{align}
n \geq C\biggl(&\frac{k^2\log d + \log(1/\beta)}{\alpha^2} + \frac{\sqrt{\log(1/\alpha)}}{\alpha\varepsilon}\Bigl(k\log d + \log\frac{1}{\alpha\beta}\Bigr) \notag \\
&+ \frac{\log R}{\varepsilon}\Bigl(k\log d + \log\frac{1}{\beta}\Bigr)\biggr). #1
\end{align}
The algorithm runs in time $\poly(n, d, 1/\varepsilon, \log(R/\alpha))$.
It succeeds with the same accuracy even if an $\eta \leq c\alpha/\sqrt{\log(1/\alpha)}$ fraction of the samples are adversarially corrupted (\cref{def:sparse-corruption}).%
}
\begin{theorem}[Private sparse mean estimation]\label{thm:sparse-main}
\sparsemainstatement{\label{eqn:sparse-samples}}
\end{theorem}
Up to factors that are polylogarithmic in $d$ and $1/\alpha$, \cref{thm:sparse-main} requires
\begin{align}\label{eqn:sparse-samples-simple}
n = \widetilde{O}\Biggl(\underbrace{\frac{k^2 + \log(1/\beta)}{\alpha^2}}_{\text{nonprivate term}} + \underbrace{\frac{k + \log(1/\beta)}{\alpha\varepsilon} + \frac{(k + \log(1/\beta))\log R}{\varepsilon}}_{\text{privacy cost}}\Biggr)
\end{align}
samples.
The privacy cost scales linearly in $k$, while the quadratic dependence on $k$ appears only in the nonprivate term.
In contrast, the privacy cost of every previous polynomial-time pure-DP algorithm grows either superlinearly with $k$ (\cref{tab:sparse}) or linearly with the ambient dimension $d$ \cite{hopkins2023robustness}.
This yields a polynomial improvement in the high-privacy regime.
For example, at $\varepsilon = 1/k$ and constant $\beta$, \cref{thm:sparse-main} uses $\widetilde{O}(k^2/\alpha^2 + k^2\log R)$ samples.
In comparison, the polynomial-time algorithms of \cite[Theorem~9.1]{georgiev2022privacy} and \cite[Theorem~1.2]{georgiev2022privacy} require $\widetilde{O}(k^3/\alpha^2 + k^2\log R)$ and $\widetilde{O}(k^3\log R/\alpha^2)$ samples, respectively.

\begin{table}[ht]
\centering
\newcommand{\yesmark}{\textcolor{ForestGreen}{\ding{52}}}
\newcommand{\nomark}{\textcolor{BrickRed}{\ding{56}}}
\renewcommand{\arraystretch}{1.45}
\begin{tabular}{@{} l c c c c @{}}
\toprule
\textbf{Paper} & \textbf{Sample complexity} & \textbf{Poly-time?} & \textbf{All $k$?} & \textbf{Robust?} \\
\midrule
\cite[Prop.~6.1]{georgiev2022privacy} & $\frac{k}{\alpha^2} + \frac{k\log R}{\alpha\varepsilon}$ & \nomark & \yesmark & \yesmark \\
\cite{cai2021cost} & $\frac{R\,k^{1.5}}{\alpha^2} + \frac{R\,k^{1.5}}{\alpha\varepsilon}$ & \yesmark & \yesmark & \nomark \\
\cite[Thm.~9.1]{georgiev2022privacy} & $\frac{k^2}{\alpha^2\varepsilon} + \frac{k\log R}{\varepsilon}$ & \yesmark & \yesmark & \nomark \\
\cite[Thm.~1.2]{georgiev2022privacy} & $\frac{k^2\log R}{\alpha^2\varepsilon}$ & \yesmark & \nomark~($k \geq d^{0.4}$) & \yesmark \\
\midrule
\textbf{\Cref{thm:sparse-main}} & $\frac{k^2}{\alpha^2} + \frac{k}{\alpha\varepsilon} + \frac{k\log R}{\varepsilon}$ & \yesmark & \yesmark & \yesmark \\
\bottomrule
\end{tabular}
\caption{Private estimation of $k$-sparse Gaussian means with pure DP, omitting the dependence on the failure probability and factors that are polylogarithmic in $d$ and $1/\alpha$. The row of \cite{cai2021cost} is the pure variant from \cite[Section~10]{georgiev2022privacy}, with $R \geq \norm{\mu^*}_\infty$.}
\label{tab:sparse}
\end{table}

\paragraph{Comparison with prior work.}
\Cref{tab:sparse} summarizes previous pure-DP estimators for $k$-sparse Gaussian mean estimation.
Information-theoretically, linear-in-$k$ privacy cost is achievable via private hypothesis selection over a cover of $k$-sparse Gaussians \cite{bun2019private, georgiev2022privacy}, which runs in exponential time.
Among polynomial-time algorithms, the dense estimator of \cite{hopkins2023robustness} ignores sparsity and pays a privacy cost linear in $d$, whereas prior sparse estimators in \cref{tab:sparse} pay superlinearly in $k$ and face further limitations.
The pure-DP variant of \cite{cai2021cost} from \cite[Section~10]{georgiev2022privacy} and the algorithm of \cite[Theorem~9.1]{georgiev2022privacy} are not known to be robust, and the variant of \cite{cai2021cost} also has a privacy cost growing linearly with an a priori bound on $\norm{\mu^*}_\infty$.
The sum-of-squares algorithm of \cite[Theorem~1.2]{georgiev2022privacy} multiplies the $k^2/\alpha^2$ term by $1/\varepsilon$ and requires $k \geq d^{0.4}$.
Under approximate DP, the original algorithm of \cite{cai2021cost} achieves linear-in-$k$ privacy cost, but still scales linearly with an a priori bound on $\norm{\mu^*}_\infty$ and is not known to be robust.
\Cref{thm:sparse-main} is the first polynomial-time pure-DP algorithm whose privacy cost is linear in $k$, and it holds for every $1 \leq k \leq d$.

Our result makes progress on an open problem of Li \cite[Problem~2.1]{li2025openproblems}, who asks for a polynomial-time $\varepsilon$-DP sparse mean estimator with sample complexity $O(k\log d/\alpha^2 + k\log d/(\alpha\varepsilon))$ (and notes the volume-ratio obstruction in $\R^d$).
\Cref{thm:sparse-main} achieves the desired linear-in-$k$ privacy cost up to logarithmic factors (together with the unavoidable $k\log R/\varepsilon$ radius term), leaving open whether the $k^2/\alpha^2$ nonprivate term can be reduced to $k\log d/\alpha^2$ in the clean, nonrobust, low-confidence regime.

\begin{remark}[Robustness and optimality]\label{rem:sparse-optimal}\label{rem:sparse-robust}
At the largest corruption rate $\eta = c\alpha/\sqrt{\log(1/\alpha)}$ allowed in \cref{thm:sparse-main}, our algorithm achieves error $\alpha = O(\eta\sqrt{\log(1/\eta)})$, matching the error that statistical query lower bounds suggest is best possible for polynomial-time robust estimators even without sparsity \cite{diakonikolas2017statistical} (see also \cite[Conjecture~4.1]{georgiev2022privacy}).
Moreover, up to factors polylogarithmic in $d$, $R$, and $1/\alpha$, every term of the simplified sample complexity \eqref{eqn:sparse-samples-simple} other than $k^2/\alpha^2$ is necessary for every $\varepsilon$-DP algorithm, while $k^2/\alpha^2$ has strong computational lower-bound evidence for $k = o(\sqrt{d})$ for robust algorithms and for private algorithms with very small failure probability.
\begin{itemize}
\item The term $(k + \log(1/\beta))/\alpha^2$ is necessary even without privacy.
\item Every $\varepsilon$-DP algorithm requires $\Omega(k\log(d/k)/(\alpha\varepsilon))$ samples \cite{cai2021cost, georgiev2022privacy}. Coupling arguments \cite{acharya2021differentially} also give $\Omega((k + \log(1/\beta))/(\alpha\varepsilon))$ for every $k \leq d$, and the packing argument \cite{dwork2014algorithmic} gives $\Omega(k\log(R/\alpha)/\varepsilon)$. Since the remaining term $\log(1/\beta)\log R/\varepsilon$ of \eqref{eqn:sparse-samples-simple} is at most $\log R$ times $\log(1/\beta)/(\alpha\varepsilon)$, our privacy cost is optimal up to factors polylogarithmic in $d$, $R$, and $1/\alpha$.
\item Information-theoretically, $k^2/\alpha^2$ is not necessary, as the exponential-time algorithm in \cref{tab:sparse} shows. However, under the secret-leakage planted clique conjecture, $k^2/\alpha^2$ samples are necessary for polynomial-time algorithms achieving error $O(\eta\sqrt{\log(1/\eta)})$ under $\eta$-corruption, for $k = o(\sqrt{d})$ and polynomially related $n$, $k$, and $d$ under a technical condition on $n$ and $\eta$ \cite[Theorem~4]{brennan2020reducibility}. Furthermore, for $d \geq 8k^2$, every efficient statistical query algorithm for robust $k$-sparse mean estimation requires $\Omega(k^{2-c'})$ samples for every constant $c' > 0$, even under the weaker Huber contamination \cite[Theorem~6.6]{diakonikolas2017statistical} (which under mild conditions is essentially equivalent to lower bounds against low-degree polynomial tests \cite{brennan2021statistical}). Under the same conjecture and the conditions of \cite[Corollary~81]{brennan2020reducibility}, $k^2/\alpha^2$ is also necessary for polynomial-time private algorithms with small failure probability even without corruptions, since an $\varepsilon$-DP algorithm with failure probability $\beta$ is automatically robust to an $\Omega(\log(1/\beta)/(\varepsilon n))$ fraction of corruptions \cite[Theorem~3.1]{georgiev2022privacy} (which is $\Omega(\alpha)$ when $\beta = e^{-\Theta(\alpha\varepsilon n)}$ \cite[Corollary~1.1]{georgiev2022privacy}).
\end{itemize}
\end{remark}

\paragraph{Organization.}
In \cref{sec:overview-sparse}, we give an overview of our approach.
In \cref{sec:sparse-program}, we describe the robust sum-of-squares estimator.
In \cref{sec:sparse-sketch}, using the sparse-vector RIP facts from \cref{sec:rip-vectors}, we show that an $\ell_1$ constraint makes the certifiable means suitable for sketching.
In \cref{sec:sparse-radius}, we select the $\ell_1$ radius privately, and in \cref{sec:sparse-sampling}, we privately sample a sketch.
We prove \cref{thm:sparse-main} in \cref{sec:sparse-proof}, and in \cref{sec:sparse-deferred}, we present the deferred proofs.

\subsection{Technical overview}\label{sec:overview-sparse}

In this subsection, we give an overview of our algorithm for \cref{thm:sparse-main}.
We start by describing the closest prior polynomial-time pure-DP algorithm of \cite{georgiev2022privacy}.
We examine the volume obstacle that their algorithm encounters and show how this obstacle results in a large privacy cost and a restriction on the sparsity parameter.
We then explain how we overcome these issues by instead sampling a low-dimensional linear sketch of a robust sum-of-squares estimate.

\subsubsection{Private descent with sparse directions}\label{sec:overview-sparse-descent}
The algorithm of \cite{georgiev2022privacy} is a private gradient descent with $k$-sparse iterates.
Starting from $x_0 = 0$, at iteration $t$ their algorithm privately estimates the distance $\Delta_t = \norm{\mu^* - x_t}_2$ by some $\widehat{\Delta}_t$, privately samples a unit vector $v_t$ close to the direction $v_t^* = (\mu^* - x_t)/\Delta_t$, and obtains the next iterate $x_{t+1}$ by hard-thresholding $x_t + \widehat{\Delta}_t v_t$ to its $k$ entries of largest absolute value.
If $v_t$ is close enough to $v_t^*$, the distance to $\mu^*$ shrinks by a constant factor even after thresholding, so running this procedure for $O(\log R)$ iterations suffices to obtain a good estimate of the mean.
The exponential mechanism, instantiated with their score function, finds such a direction given about $\log(1/\gamma)/\varepsilon$ samples, where $\gamma$ is the fraction of the sampling domain occupied by useful directions.

Notice that this is where thresholding becomes important to reduce sample complexity.
Since $x_t$ and $\mu^*$ are $k$-sparse, $v_t^*$ is $2k$-sparse.
Among the $2k$-sparse unit vectors, $\gamma = d^{-O(k)}$, and as a result $O(k\log d/\varepsilon)$ samples suffice.
However, running the exponential mechanism directly on the set of $2k$-sparse vectors takes exponential time.
To sample efficiently, they use the sum-of-squares exponential mechanism \cite{hopkins2022efficient} on a convex domain instead.
The natural convex relaxation of the $2k$-sparse unit vectors is the $\ell_1$ ball of radius $O(\sqrt{k})$, but because most of its volume lies near the origin, $\gamma$ becomes exponentially small in $d$.
They therefore fatten this $\ell_1$ ball by a small Euclidean ball, improving $\gamma$ from $e^{-\Omega(d)}$ to $d^{-O(k^2)}e^{-O(d/\sqrt{k})}$ \cite[Lemma~8.5]{georgiev2022privacy}.
Even after fattening, they still incur a factor of $e^{-O(d/\sqrt{k})}$ because they compare volumes in $\R^d$.
Each step therefore costs $(k^2\log d + d/\sqrt{k})/\varepsilon$ samples, which is quadratic in $k$ and reduces to $O(k^2\log d/\varepsilon)$ only when $k \geq d^{0.4}$.
Because their procedure is iterative, they incur this privacy cost in each of their $O(\log R)$ iterations and require $\widetilde{O}(k^2\log R/\varepsilon)$ samples in total at constant accuracy---a multiplicative privacy cost of $\log R/\varepsilon$ instead of an additive cost.
Even such a sophisticated and careful approach for efficiency runs into these volume issues.
We now show how we overcome them by sampling a sketch of a robust estimate of $\mu^*$ only once in $\R^m$ for $m = O(k\log d)$.

\subsubsection{Our approach: one-shot sampling of a sketch}\label{sec:overview-sparse-ours}

\paragraph{The robustness-to-privacy framework.}
For one-shot private estimation, we use the framework of \cite{hopkins2023robustness}, which turns an efficient sum-of-squares robust estimator into an efficient pure-DP mechanism.
The robust estimator is an SoS program $\cP_{\cX,T}$ that may change up to $T$ input points and tolerates an $\eta$ fraction of corruptions.
We score each candidate $y \in \R^m$ by $\cS_{\cX}(y)$, the minimum number of changes $T$ after which $y$ becomes a \emph{certifiable mean}, meaning $y \approx \pE[\mu]$ for some pseudoexpectation $\pE$ satisfying $\cP_{\cX,T}$.
We can privately and efficiently sample $y$ with density proportional to $\exp(-\varepsilon\,\cS_{\cX}(y)/2)$, since this score has sensitivity one and convex sublevel sets.

For candidates in $\R^m$, \cite{hopkins2023robustness} show that on good inputs, this sampler outputs a low-scoring candidate\footnote{Throughout this overview, a low-scoring candidate means one with score $O(\eta n)$. On an $\eta$-corrupted input, changing only the $\eta n$ corrupted points already yields a feasible solution to $\cP_{\cX,T}$ at $T = O(\eta n)$, and by soundness of the robust estimator every candidate with score $O(\eta n)$ is accurate.} given
\[
n \gtrsim \frac{m}{\eta\varepsilon} + \frac{m\log R}{\varepsilon}
\]
samples.

\paragraph{Sketching robust sparse estimates.}
Our goal is to instantiate the framework above in dimension $m = O(k\log d)$ rather than $m = d$.
For robust sparse mean estimation, \cite{diakonikolas2022robust} showed that SoS can efficiently certify that samples from a Gaussian distribution have bounded variance in every $k$-sparse direction.
It is well understood that such SoS certificates lead to efficient algorithms for robust estimation \cite{kothari2018robust, kothari2022polynomial}, and by combining the certificates of \cite{diakonikolas2022robust} with the analyses of \cite{chen2025outlier, anderson2025sample}, we show that on an $\eta$-corrupted set of $n \geq \widetilde{O}(k^2/\eta^2)$ samples from $\cN(\mu^*, I_d)$, every pseudoexpectation $\pE$ satisfying $\cP_{\cX,T}$ with $T = O(\eta n)$ obeys
\[
\norm{\pE[\mu] - \mu^*}_{2,k} \leq \widetilde{O}(\eta),
\]
where $\norm{x}_{2,k}$ is the Euclidean norm of the $k$ entries of $x$ of largest absolute value.

Without privacy, truncating $\pE[\mu]$ to its $k$ entries of largest absolute value already gives an estimate with error $O(\norm{\pE[\mu] - \mu^*}_{2,k})$.
With privacy, there are two natural ways to use this guarantee.
First, we could sample truncated candidates, that is, $k$-sparse vectors close to the truncation of $\pE[\mu]$.
The exponential mechanism on this domain has a privacy cost that is linear in $k$.
However, truncation is not linear, the score no longer has convex sublevel sets, and we only know how to sample in exponential time.
Second, we could sample untruncated candidates close to $\pE[\mu]$ and truncate the output.
This is efficient, but the sampling takes place in $\R^d$ (so $m = d$), and the privacy cost is linear in $d$.

Following our sketch-and-decode framework (\cref{sad:section}), we instead choose a public linear map $\scrA \colon \R^d \to \R^m$ satisfying RIP at sparsity $2k$, with $m = O(k\log d)$.
We score candidate sketches $\theta \in \R^m$ lying close to $\scrA(\pE[\mu])$ for a feasible $\pE$, and decode the sampled sketch by basis pursuit \cite{candes2008restricted}.
Linearity and data-independence of $\scrA$ preserve sensitivity one and convex sublevel sets while reducing the sampling dimension to $m = O(k\log d)$.

\paragraph{The dense-tail obstacle.}
To prove utility in our sketch-and-decode framework (\cref{sad:section}), we need a property of the sketched vector $\pE[\mu]$ with two guarantees.
The private sampler must output a sketch $\theta$ close to $\scrA(\pE[\mu])$ for some vector with this property, and basis pursuit must recover $\mu^*$ from every such sketch.
Both the sampler's volume bound\footnote{The exponential mechanism compares the volume of a small ball of good sketches near $\scrA(\mu^*)$ against the volume of all sketches of score at most $T$. If sketches of score $O(\eta n)$ (and similarly larger scores $T$) spread far from $\scrA(\mu^*)$, this volume ratio becomes too large for the sampler to succeed.} and basis-pursuit decoding require every low-scoring vector $\pE[\mu]$ to have its sketch $\scrA(\pE[\mu])$ close to $\scrA(\mu^*)$.

Unfortunately, the robust bound $\norm{\pE[\mu] - \mu^*}_{2,k} \leq \widetilde{O}(\eta)$ alone does not guarantee this.
The reason is that $\norm{\cdot}_{2,k}$ can be much smaller than the Euclidean norm.
A $k$-sparse vector and a dense uniform vector can have the same $\norm{\cdot}_{2,k}$ norm, even though the Euclidean norm of the dense vector is $\sqrt{d/k}$ times larger.
Because the sketch $\scrA$ sees this dense error, low-scoring sketches need not lie near $\scrA(\mu^*)$, which breaks both the volume bound and decoding.
\paragraph{Bounding the $\ell_1$ norm.}
To rule out dense tails, we borrow a classical idea from the constrained Lasso and compressed sensing.
Suppose $\pE[\mu]$ satisfies both $\norm{\pE[\mu] - \mu^*}_{2,k} \leq \delta$ and the $\ell_1$ bound $\norm{\pE[\mu]}_1 \leq \norm{\mu^*}_1 + \Delta$.
By the triangle inequality, the error $u = \pE[\mu] - \mu^*$ cannot place much $\ell_1$ mass outside the support $S$ of $\mu^*$, because $\norm{u_{S^c}}_1 \leq \norm{u_S}_1 + \Delta$.

We remark that this is an approximate version of the $\ell_1$-cone condition underlying the Lasso under the restricted eigenvalue property and basis pursuit under RIP.
Whereas sparse linear regression and compressed sensing use this cone to turn small prediction or measurement error into small parameter error, we use the reverse direction.
Specifically, $\norm{u}_{2,k} \leq \delta$ controls both the $k$ largest entries of $u$ and $\norm{u_S}_1$; the cone inequality then bounds the remaining $\ell_1$ mass, and RIP implies $\norm{\scrA(u)}_2 \leq O(\delta + \Delta/\sqrt{k})$.

We therefore add the constraint $\norm{\pE[\mu]}_1 \leq L$ to our program for a radius $L$ close to $\norm{\mu^*}_1$.\footnote{Imposing this constraint directly on $\pE[\mu]$ is a simplification, since $\pE[\mu]$ can itself be dense. Even without corruptions, keeping all samples yields a feasible solution with $\pE[\mu]$ equal to the empirical mean, whose $\ell_1$ norm exceeds $\norm{\mu^*}_1$ by roughly $d/\sqrt{n}$. We therefore impose the $\ell_1$ constraint on a proxy $\tilde{\mu}$ satisfying $\norm{\tilde{\mu} - \pE[\mu]}_{2,k} \leq \widetilde{O}(\eta)$ and sample sketches of $\tilde{\mu}$ instead (\cref{def:sparse-estimates}). On good inputs, $\mu^*$ itself is such a proxy, and the argument above applies to $\tilde{\mu}$ in place of $\pE[\mu]$.}
For every low-scoring pseudoexpectation $\pE$ satisfying this constraint with $L \leq \norm{\mu^*}_1 + \Delta$, the cone bound gives
\begin{align*}
\norm{\scrA(\pE[\mu]) - \scrA(\mu^*)}_2 \leq \widetilde{O}(\eta) + O\!\left(\frac{\Delta}{\sqrt{k}}\right)
\end{align*}
(\cref{lem:sparse-sketch}).
Hence, whenever $L \leq \norm{\mu^*}_1 + \widetilde{O}(\sqrt{k}\,\alpha)$, every low-scoring vector $\pE[\mu]$ has its sketch within distance $\widetilde{O}(\eta + \alpha)$ of $\scrA(\mu^*)$.

We still have to address one key obstacle.
Notice that a priori, we only know that $\norm{\mu^*}_1 \leq R\sqrt{k}$, whereas the bound above requires $L$ to exceed $\norm{\mu^*}_1$ by at most $\widetilde{O}(\sqrt{k}\,\alpha)$.
We resolve this by first privately selecting such a radius $\widehat{L}$ with a one-dimensional exponential mechanism (\cref{sec:sparse-radius}), and then running the sketch sampler under the constraint $\norm{\pE[\mu]}_1 \leq \widehat{L}$.

\paragraph{Sampling and decoding.}
Suppose we have privately selected a radius $\widehat{L} \leq \norm{\mu^*}_1 + \widetilde{O}(\sqrt{k}\,\alpha)$ that still admits a low-scoring pseudoexpectation with $\norm{\pE[\mu]}_1 \leq \widehat{L}$.
With this constraint added to the program, a small ball of sketches near $\scrA(\mu^*)$ has low score, while every low-scoring sketch lies within distance $\widetilde{O}(\eta + \alpha)$ of $\scrA(\mu^*)$.
Applying the volume analysis of \cite{hopkins2023robustness} in $\R^m$ (\cref{sec:sparse-sampling}), given $n \gtrsim m/(\eta\varepsilon) + m\log R/\varepsilon = \widetilde{O}(k/(\alpha\varepsilon) + k\log R/\varepsilon)$ samples, the sampler outputs a sketch $\theta \in \R^m$ within distance $r = O(\alpha)$ of $\scrA(\pE[\mu])$ for some low-scoring feasible $\pE$.

On every such sketch, setting $\eta = \widetilde{\Theta}(\alpha)$ gives
\begin{align*}
\norm{\theta - \scrA(\mu^*)}_2 \leq \norm{\theta - \scrA(\pE[\mu])}_2 + \norm{\scrA(\pE[\mu]) - \scrA(\mu^*)}_2 \leq r + \widetilde{O}(\eta + \alpha) = \widetilde{O}(\alpha).
\end{align*}
Since $\mu^*$ is $k$-sparse, basis pursuit \cite{candes2008restricted} uses only $\theta$ and the public map $\scrA$ to recover $\mu^*$ up to error $\widetilde{O}(\alpha)$, incurring no additional privacy cost.
In total, our algorithm is $\varepsilon$-DP and uses
\[
\widetilde{O}\!\left(\frac{k^2}{\alpha^2} + \frac{k}{\alpha\varepsilon} + \frac{k\log R}{\varepsilon}\right)
\]
samples (\cref{thm:sparse-main}), achieving a nearly optimal privacy cost (\cref{rem:sparse-optimal}).

\paragraph{The crossing mechanism.}
Finally, we explain how we privately select $\widehat{L}$ (\cref{sec:sparse-radius}).
For each $L \geq 0$, define $f_\cX(L)$ to be the minimum number of data points that must be changed so that there is a certifiable mean of $\ell_1$ norm at most $L$.
Observe that $f_\cX(L)$ is nonincreasing in $L$, has sensitivity one, and on good inputs satisfies $f_\cX(L) \leq \eta n$ for every $L \geq \norm{\mu^*}_1$.
We cannot simply pick any $L$ with $f_\cX(L) \leq \eta n$, because $L = R\sqrt{k}$ trivially satisfies this bound.
Instead, we want the smallest radius where $f_\cX(L)$ crosses below a threshold $b$ slightly above $\eta n$.

On a public grid $L_0 < L_1 < \dots < L_J$, the crossing index $j^*$ (the smallest index where $f_\cX(L_j)$ drops to at most $b$) satisfies $f_\cX(L_{j^*}) \leq b$ and, if $j^* \geq 1$, $f_\cX(L_{j^*-1}) > b$.
We therefore score each index $j \geq 1$ by how much $j$ violates these two inequalities,
\[
\Gamma_\cX(j) = \max\Set{f_\cX(L_j) - b,\ b - f_\cX(L_{j-1}),\ 0},
\]
with $\Gamma_\cX(0) = \max\{f_\cX(L_0) - b, 0\}$.
Since $\Gamma_\cX$ has sensitivity one and vanishes at the crossing index $j^*$, the exponential mechanism over the grid outputs with high probability an index $\widehat{j}$ with $f_\cX(L_{\widehat{j}})$ small and $f_\cX(L_{\widehat{j}-1}) > \eta n$, so $L_{\widehat{j}}$ overshoots $\norm{\mu^*}_1$ by at most one grid step.
This crossing mechanism is a variant of the shifted inverse mechanism of \cite{fang2022shifted} (equivalently, the exponential-mechanism solution to the generalized interior point problem of \cite{bun2018composable}), adapted here to a general target level $b$.
Finally, to keep the dependence on $\log R$ additive, we run this mechanism twice, first on a coarse grid and then on a fine grid (\cref{sec:sparse-radius}).

\subsection{A robust sum-of-squares program}\label{sec:sparse-program}

In this subsection, we describe the sum-of-squares estimator for robust sparse mean estimation used by our algorithm and state its guarantees, deferring its utility proof to \cref{sec:sparse-robust}.
Throughout, $\eta \in (0, 1/8]$ is the fraction of corruptions that the program tolerates.\footnote{We do not optimize the constant $1/8$. The work of \cite{chen2025outlier} shows that sum-of-squares relaxations of the type we consider achieve the optimal breakdown point.} We use the notation
\begin{align*}
\psi(\eta) \coloneqq \eta\sqrt{\log(1/\eta)}
\end{align*}
to denote the error that efficient robust estimators achieve under $\eta$-corruption (\cref{rem:sparse-robust}).
We use two elementary properties of this function.
First, the function $\psi$ is increasing on $(0, 1/8]$. Second, $\psi(x)/x = \sqrt{\log(1/x)}$ is decreasing in $x$.
As in \cref{thm:sparse-main}, we assume that $d \geq 2$ and $R \geq 2$ throughout this section.
Recall that $\norm{x}_{2,k}$ is the Euclidean norm of the $k$ entries of $x \in \R^d$ of largest absolute value (\cref{sec:rip-vectors}). That is,
\begin{align*}
\norm{x}_{2,k} = \max\Set{\iprod{v, x} : \norm{v}_2 = 1,\ \norm{v}_0 \leq k}.
\end{align*}
\paragraph{Sparse directions.}
Following \cite{diakonikolas2022robust}, we encode $k$-sparse unit vectors by the system
\begin{align}\label{eqn:ksparse}
  \cA_k \coloneqq \left\{
    \begin{array}{l}
    \forall i \in [d]: z_i^2 = z_i \ \ \\
    \forall i \in [d]: v_iz_i = v_i \ \ \\
    \sum\limits_{i=1}^d z_i \leq k \ \ \\
    \sum\limits_{i=1}^d v_i^2 = 1
\end{array}\right\}
\end{align}
in the indeterminates $v, z \in \R^d$.
A unit vector $v \in \R^d$ is $k$-sparse if and only if there is a $z \in \R^d$ such that $(v, z)$ satisfies $\cA_k$.
For example, we can take $z$ to be the indicator vector of the support of $v$.
For points $Y_1, \dots, Y_n \in \R^d$, we use $\mu \coloneqq \frac1n\sum_{i=1}^n Y_i$ for their mean and $\Sigma_Y \coloneqq \frac1n\sum_{i=1}^n (Y_i - \mu)(Y_i - \mu)^\top$ for their covariance.
We say that $Y_1, \dots, Y_n$ have \emph{certifiably bounded sparse variance} if
\begin{align}\label{eqn:sparse-cert}
\cA_k \sststile{4}{v, z} \Set{ v^\top \Sigma_Y v \leq 1 + \eta\log(1/\eta) }.
\end{align}
When $Y_1, \dots, Y_n$ are indeterminates, we impose \eqref{eqn:sparse-cert} using the standard coefficient encoding of \cite[Appendix~A.2, Definition~38 and Facts~39--40]{diakonikolas2022robust}, including a sum-of-squares multiplier for the inequality $k - \sum_i z_i \geq 0$.
Let $\cV_Y$ denote the resulting system of $O(d^4)$ quadratic equations in $Y$ and $O(d^4)$ auxiliary certificate coefficients.
We use two properties of this encoding.
First, real points that satisfy \eqref{eqn:sparse-cert} extend to a solution of $\cV_Y$.
Second, for every fixed $k$-sparse unit vector $u$, the system $\cV_Y$ implies $u^\top\Sigma_Y u \leq 1 + \eta\log(1/\eta)$ with a sum-of-squares proof of degree $2$.

\paragraph{The program.}
For a data set $\cX = \{X_1, \dots, X_n\}$ and an integer $T \in \{0, 1, \dots, n\}$, let $\cP_{\cX,T}$ be the following system in the indeterminates $w = (w_1, \dots, w_n)$, $Y = (Y_1, \dots, Y_n)$ and the auxiliary indeterminates of $\cV_Y$.
\begin{align*}
\cP_{\cX,T} \coloneqq \Set{
\begin{array}{l}
w_i^2 = w_i \text{ and } w_i(Y_i - X_i) = 0 \text{ for all } i \in [n] \\
\sum_{i=1}^n w_i \geq n - T \\
Y_1, \dots, Y_n \text{ have certifiably bounded sparse variance (encoded by $\cV_Y$)}
\end{array}
}.
\end{align*}
The program is allowed to change up to $T$ input points and requires that the resulting points $Y_1, \dots, Y_n$ behave like Gaussian samples in sparse directions.
All pseudoexpectations in this section have degree $8$ in these indeterminates.
We also fix a linear map $\scrA : \R^d \to \R^m$, which will be our public sketch.

\begin{definition}[Certifiable means]\label{def:sparse-estimates}
For $T \in \{0, 1, \dots, n\}$, let $\cM_T(\cX) \subseteq \R^d$ be the set of all $\tilde{\mu} \in \R^d$ for which some pseudoexpectation $\pE$ satisfying $\cP_{\cX,T}$ has
\begin{align}\label{eqn:sparse-link}
\norm{\tilde{\mu} - \pE[\mu]}_{2,k} \leq \psi(\eta), \qquad \norm{\tilde{\mu}}_2 \leq R \qquad\text{and}\qquad \norm{\scrA(\tilde{\mu})}_2 \leq 2R.
\end{align}
We call the elements of $\cM_T(\cX)$ \emph{certifiable means}.
\end{definition}
We impose \eqref{eqn:sparse-link} on a separate candidate $\tilde{\mu}$, rather than on $\pE[\mu]$ itself.
This allows the true mean $\mu^*$ to be a certifiable mean, as the first part of \cref{lem:sparse-sound} below shows.
Note that even without corruptions, the natural solution of $\cP_{\cX,T}$, in which $Y$ consists of the samples, has $\pE[\mu]$ equal to their empirical mean.
The empirical mean differs from $\mu^*$ in all $d$ coordinates, but with high probability the empirical mean differs from $\mu^*$ by at most $\psi(\eta)$ in $\norm{\cdot}_{2,k}$.
We allow for a slack $\psi(\eta)$ in \eqref{eqn:sparse-link} to exactly deal with this difference.
We use the following basic properties of certifiable means throughout.

\begin{lemma}[Basic properties of certifiable means]\label{lem:sparse-basic}
Let $\cX$ be a data set of $n$ points in $\R^d$. Then the following hold.
\begin{enumerate}
\item \emph{(Convexity)} For every $T \in \{0, 1, \dots, n\}$, the set $\cM_T(\cX)$ is convex.
\item \emph{(Monotonicity)} For all $T \leq T'$ in $\{0, 1, \dots, n\}$, we have $\cM_T(\cX) \subseteq \cM_{T'}(\cX)$.
\item \emph{(Nonemptiness at $T = n$)} We have $0 \in \cM_n(\cX)$.
\item \emph{(Neighbor stability)} If $\cX$ and $\cX'$ are neighboring, then $\cM_T(\cX) \subseteq \cM_{T+1}(\cX')$ for every $T < n$.
\end{enumerate}
\end{lemma}
\begin{proof}
\emph{Convexity.} Let $\tilde{\mu}_1, \tilde{\mu}_2 \in \cM_T(\cX)$ be witnessed by degree-$8$ pseudoexpectations $\pE_1, \pE_2$ satisfying $\cP_{\cX,T}$, and fix $\lambda \in [0, 1]$.
The constraints defining a degree-$8$ pseudoexpectation satisfying $\cP_{\cX,T}$ are linear in the pseudoexpectation values, so $\pE \coloneqq \lambda\pE_1 + (1 - \lambda)\pE_2$ also satisfies $\cP_{\cX,T}$ and obeys $\pE[\mu] = \lambda\pE_1[\mu] + (1 - \lambda)\pE_2[\mu]$.

Set $\tilde{\mu} \coloneqq \lambda\tilde{\mu}_1 + (1 - \lambda)\tilde{\mu}_2$. By the triangle inequality for $\norm{\cdot}_{2,k}$,
\begin{align*}
\norm{\tilde{\mu} - \pE[\mu]}_{2,k} \leq \lambda\norm{\tilde{\mu}_1 - \pE_1[\mu]}_{2,k} + (1 - \lambda)\norm{\tilde{\mu}_2 - \pE_2[\mu]}_{2,k} \leq \psi(\eta).
\end{align*}
By the triangle inequality for $\norm{\cdot}_2$ and linearity of $\scrA$, we likewise have $\norm{\tilde{\mu}}_2 \leq R$ and $\norm{\scrA(\tilde{\mu})}_2 \leq 2R$. Hence $\tilde{\mu} \in \cM_T(\cX)$.

\emph{Monotonicity.} The systems $\cP_{\cX,T}$ and $\cP_{\cX,T'}$ differ only in their cardinality constraints, which are related by
\begin{align*}
\sum_{i=1}^n w_i - n + T' = \Paren{\sum_{i=1}^n w_i - n + T} + (T' - T),
\end{align*}
with $T' - T \geq 0$. For any pseudoexpectation $\pE$ satisfying $\cP_{\cX,T}$, any product $\bar{p}$ of shared constraints, and any polynomial $s$ of appropriate degree,
\begin{align*}
\pE\Brac{s^2\Paren{\sum_{i=1}^n w_i - n + T'}\bar{p}} = \pE\Brac{s^2\Paren{\sum_{i=1}^n w_i - n + T}\bar{p}} + (T' - T)\,\pE[s^2\bar{p}] \geq 0.
\end{align*}
Therefore $\pE$ also satisfies $\cP_{\cX,T'}$ with the same $\pE[\mu]$, giving $\cM_T(\cX) \subseteq \cM_{T'}(\cX)$.

\emph{Nonemptiness at $T = n$.} Consider the assignment $w = 0$ and $Y_1 = \dots = Y_n = 0$.
This assignment satisfies $w_i^2 = w_i$, $w_i(Y_i - X_i) = 0$, and $\sum_{i=1}^n w_i = 0 \geq n - n$.
Moreover, its covariance is $\Sigma_Y = 0$, so \eqref{eqn:sparse-cert} holds with the constant certificate $1 + \eta\log(1/\eta)$.
By the extension property of $\cV_Y$, this assignment extends to a solution of $\cP_{\cX,n}$ whose point-evaluation pseudoexpectation satisfies $\pE[\mu] = 0$, witnessing $0 \in \cM_n(\cX)$.

\emph{Neighbor stability.} Suppose $\cX$ and $\cX'$ differ only in the $j$-th point, and let $\tilde{\mu} \in \cM_T(\cX)$ be witnessed by $\pE$ satisfying $\cP_{\cX,T}$.
Define $\pE'$ by substituting $w_j = 0$, so that $\pE'[p] \coloneqq \pE[p|_{w_j = 0}]$ for every polynomial $p$.
Then $\pE'[1] = 1$ and $\pE'[s^2] = \pE[(s|_{w_j = 0})^2] \geq 0$, so $\pE'$ is a degree-$8$ pseudoexpectation.

We check each constraint of $\cP_{\cX',T+1}$ after substituting $w_j = 0$.
\begin{itemize}
\item For $i \neq j$, the equations $w_i^2 = w_i$ and $w_i(Y_i - X'_i) = 0$ do not involve $w_j$ and are shared with $\cP_{\cX,T}$.
\item For $i = j$, the equations $w_j^2 = w_j$ and $w_j(Y_j - X'_j) = 0$ become $0 = 0$.
\item The equations $\cV_Y$ do not involve $w$ and are unchanged.
\item The cardinality constraint becomes
\begin{align*}
\sum_{i \neq j} w_i - n + T + 1 = \Paren{\sum_{i=1}^n w_i - n + T} + (1 - w_j).
\end{align*}
Since $w_j^2 = w_j$, we have $1 - w_j = (1 - w_j)^2$. Moreover, any square $s^2$ multiplying the cardinality constraint (the only inequality in $\cP_{\cX',T+1}$) has even degree at most $6$, so $\deg(s^2(1 - w_j)^2) \leq 8$.
\end{itemize}
Therefore $\pE'$ satisfies $\cP_{\cX',T+1}$. Since $\mu = \frac1n\sum_{i=1}^n Y_i$ does not involve $w$, we have $\pE'[\mu] = \pE[\mu]$, which shows that $\tilde{\mu} \in \cM_{T+1}(\cX')$.
\end{proof}

\begin{definition}[$\eta$-corruption]\label{def:sparse-corruption}
Let $X_1^*, \dots, X_n^* \in \R^d$.
A data set $\cX = \{X_1, \dots, X_n\}$ is an \emph{$\eta$-corruption} of $X_1^*, \dots, X_n^*$ if $X_i = X_i^*$ for all but at most $\eta n$ indices $i \in [n]$.
In our setting, $X_1^*, \dots, X_n^* \sim \cN(\mu^*, I_d)$ are independent. The replaced points are chosen by an adversary who knows $\mu^*$, the samples and the algorithm.
\end{definition}
For $\gamma\in[0,1]$, we denote by $T_\gamma$ the largest integer at most $\gamma n$.
The following lemma is the core identifiability statement that we require for our result.
\begin{lemma}[Robust estimator]
\torestate{\label{lem:sparse-sound}
There are absolute constants $C, C_{\mathrm{rob}} > 0$ such that the following holds.
Let $\eta \in (0, 1/8]$ and $\beta \in (0, 1)$.
Let $\mu^* \in \R^d$ be $k$-sparse with $\norm{\mu^*}_2 \leq R$ and $\norm{\scrA(\mu^*)}_2 \leq 2R$.
Let $n \geq C(k^2\log d + \log(1/\beta))/\psi(\eta)^2$. Let $X_1^*, \dots, X_n^* \sim \cN(\mu^*, I_d)$ be independent.
Then, with probability at least $1 - \beta$ over the draw of $X_1^*, \dots, X_n^*$, the following holds for every $\eta$-corruption $\cX$ of $X_1^*, \dots, X_n^*$.
\begin{enumerate}
\item We have $\mu^* \in \cM_T(\cX)$ for every $T \in \{0, 1, \dots, n\}$ with $T \geq T_\eta$.
\item For every $T$ such that $\rho \coloneqq \eta + T/n \leq 1/8$, every $\tilde{\mu} \in \cM_T(\cX)$ satisfies $\norm{\tilde{\mu} - \mu^*}_{2,k} \leq C_{\mathrm{rob}}\psi(\rho)$.
\end{enumerate}
}
\end{lemma}
To the best of our knowledge, this lemma does not appear in the literature in this form.
We prove it in \cref{sec:sparse-robust}.
The proof combines the sum-of-squares argument of \cite{chen2025outlier} with the resilience of the uncorrupted samples.
As in \cite{anderson2025sample}, we certify this resilience inside sum-of-squares.

\subsection{Sketching certifiable means}\label{sec:sparse-sketch}

Let $L^* \coloneqq \norm{\mu^*}_1$ and $\cB_1(L) \coloneqq \{x \in \R^d : \norm{x}_1 \leq L\}$.
As discussed in \cref{sec:overview-sparse-ours}, \cref{lem:sparse-sound} controls $\tilde{\mu} - \mu^*$ only in $k$-sparse directions, which does not control the sketch $\scrA(\tilde{\mu})$ on dense tails.
Restricting certifiable means to $\cB_1(L)$ forces $\tilde{\mu} - \mu^*$ into an approximate $\ell_1$ cone.
The lemma below shows that when $L$ is close to $L^*$, the sketch of every certifiable mean in $\cB_1(L)$ lies close to $\scrA(\mu^*)$.

\begin{lemma}[Sketches of certifiable means]\label{lem:sparse-sketch}
Let $\cX$ be an $\eta$-corruption of $X_1^*, \dots, X_n^*$ for which the conclusions of \cref{lem:sparse-sound} hold.
Suppose that $\norm{\scrA(x)}_2 \leq 2\norm{x}_2$ for every $k$-sparse $x \in \R^d$.
Let $T \in \{0, 1, \dots, n\}$ be such that $\rho \coloneqq \eta + T/n \leq 1/8$, and let $0 \leq L \leq L^* + \Delta$ for some $\Delta \geq 0$.
Then every $\tilde{\mu} \in \cM_T(\cX) \cap \cB_1(L)$ satisfies
\begin{align*}
\norm{\scrA(\tilde{\mu}) - \scrA(\mu^*)}_2 \leq 6C_{\mathrm{rob}}\psi(\rho) + \frac{2\Delta}{\sqrt{k}}.
\end{align*}
\end{lemma}
\begin{proof}
Let $h \coloneqq \tilde{\mu} - \mu^*$ and let $S = \operatorname{supp}(\mu^*)$, so $\abs{S} \leq k$. Since $\tilde{\mu} \in \cM_T(\cX)$ and $\rho = \eta + T/n \leq 1/8$, the second part of \cref{lem:sparse-sound} gives $\norm{h}_{2,k} \leq C_{\mathrm{rob}}\psi(\rho)$.
Moreover, since $\tilde{\mu} \in \cB_1(L)$, we have $\norm{\tilde{\mu}}_1 \leq L \leq \norm{\mu^*}_1 + \Delta$.

\emph{Approximate $\ell_1$-cone bound.}
Since $\mu^*$ vanishes outside $S$, we have $\tilde{\mu}_S = \mu^*_S + h_S$ and $\tilde{\mu}_{S^c} = h_{S^c}$. By the triangle inequality,
\begin{align*}
\norm{\mu^*}_1 + \Delta \geq \norm{\tilde{\mu}}_1 = \norm{\mu^*_S + h_S}_1 + \norm{h_{S^c}}_1 \geq \norm{\mu^*}_1 - \norm{h_S}_1 + \norm{h_{S^c}}_1,
\end{align*}
and rearranging gives the cone inequality $\norm{h_{S^c}}_1 \leq \norm{h_S}_1 + \Delta$.
Since $\abs{S} \leq k$, Cauchy--Schwarz gives $\norm{h_S}_1 \leq \sqrt{k}\,\norm{h_S}_2 \leq \sqrt{k}\,\norm{h}_{2,k}$. Therefore
\begin{align*}
\norm{h}_1 = \norm{h_S}_1 + \norm{h_{S^c}}_1 \leq 2\norm{h_S}_1 + \Delta \leq 2\sqrt{k}\,\norm{h}_{2,k} + \Delta.
\end{align*}

\emph{Splitting $h$ into $k$-sparse blocks.}
Order the indices of $[d]$ by decreasing $\abs{h_i}$ (breaking ties arbitrarily) and partition $[d]$ into consecutive blocks $J_0, J_1, \dots, J_p$, where $J_0, \dots, J_{p-1}$ each have size $k$ and $J_p$ has size at most $k$.
Then $h = \sum_{j=0}^p h_{J_j}$ and $\norm{h_{J_0}}_2 = \norm{h}_{2,k}$.

For each $j \in \{1, \dots, p\}$ and every $i \in J_j$, we have $\abs{h_i} \leq \min_{i' \in J_{j-1}}\abs{h_{i'}} \leq \norm{h_{J_{j-1}}}_1 / k$. Since $\abs{J_j} \leq k$, it follows that
\begin{align*}
\norm{h_{J_j}}_2 \leq \sqrt{k}\cdot\frac{\norm{h_{J_{j-1}}}_1}{k} = \frac{\norm{h_{J_{j-1}}}_1}{\sqrt{k}}.
\end{align*}
Summing over $j = 0, \dots, p$ gives
\begin{align*}
\sum_{j=0}^p \norm{h_{J_j}}_2 \leq \norm{h}_{2,k} + \frac{1}{\sqrt{k}}\sum_{j=0}^{p-1}\norm{h_{J_j}}_1 \leq \norm{h}_{2,k} + \frac{\norm{h}_1}{\sqrt{k}}.
\end{align*}

\emph{Bounding the sketch.}
Each block $h_{J_j}$ is $k$-sparse, so our assumption on $\scrA$ gives $\norm{\scrA(h_{J_j})}_2 \leq 2\norm{h_{J_j}}_2$.
Applying the triangle inequality together with the two bounds above, we conclude that
\begin{align*}
\norm{\scrA(\tilde{\mu}) - \scrA(\mu^*)}_2 \leq \sum_{j=0}^p \norm{\scrA(h_{J_j})}_2 \leq 2\norm{h}_{2,k} + \frac{2\norm{h}_1}{\sqrt{k}} \leq 6\norm{h}_{2,k} + \frac{2\Delta}{\sqrt{k}} \leq 6C_{\mathrm{rob}}\psi(\rho) + \frac{2\Delta}{\sqrt{k}}.
\end{align*}
\end{proof}

Therefore, if $L$ is close to $L^*$, then the sketches of all certifiable means with small $T$ lie in a small ball around $\scrA(\mu^*)$. This yields a region of good candidates in $\R^m$ that we use in our volume arguments below.

\subsection{Privately selecting an \texorpdfstring{$\ell_1$}{l1} radius}\label{sec:sparse-radius}
For $L \leq L^* + \Delta$, \cref{lem:sparse-sketch} bounds the distance between $\scrA(\mu^*)$ and the sketch of every certifiable mean in $\cB_1(L)$ by $6C_{\mathrm{rob}}\psi(\rho) + 2\Delta/\sqrt{k}$.
Therefore, we would like to restrict the certifiable means to $\cB_1(L)$ for a radius $L \leq L^* + O(\sqrt{k}\,\psi(\eta))$ that still contains a certifiable mean with small $T$. Then the sketch of every certifiable mean in $\cB_1(L)$ with small $T$ is within distance $O(\psi(\eta))$ of $\scrA(\mu^*)$.\footnote{Given $\alpha$ as input, we will set $\eta$ as a function of $\alpha$. This choice yields the desired accuracy $\alpha$.}
We find such a radius by privately selecting $L$.

\begin{definition}[Radius profile]\label{def:sparse-profile}
For $L \geq 0$, let $f_\cX(L) \coloneqq \min\{T \in \{0, 1, \dots, n\} : \cM_T(\cX) \cap \cB_1(L) \neq \emptyset\}$.
\end{definition}
Recall from the third part of \cref{lem:sparse-basic} that $0 \in \cM_n(\cX)$.
Since $0 \in \cB_1(L)$ for every $L \geq 0$, the set in the definition of $f_\cX(L)$ contains $n$.
Therefore, the radius profile above is well defined and satisfies $f_\cX(L) \leq n$.
Moreover, $f_\cX$ is nonincreasing in $L$, since $\cB_1(L) \subseteq \cB_1(L')$ for $L \leq L'$.

\begin{lemma}[Properties of the profile]\label{lem:sparse-profile}
\begin{enumerate}
\item If $\cX$ and $\cX'$ are neighboring, then $\abs{f_\cX(L) - f_{\cX'}(L)} \leq 1$ for every $L \geq 0$.
\item If $\cX$ is an $\eta$-corruption of $X_1^*, \dots, X_n^*$ for which the conclusions of \cref{lem:sparse-sound} hold, then $f_\cX(L) \leq \eta n$ for every $L \geq L^*$.
\end{enumerate}
\end{lemma}
\begin{proof}
For the first part, let $L \geq 0$ and set $T \coloneqq f_\cX(L)$.
If $T < n$, there exists $\tilde{\mu} \in \cM_T(\cX) \cap \cB_1(L)$, and neighbor stability (the fourth part of \cref{lem:sparse-basic}) yields $\tilde{\mu} \in \cM_{T+1}(\cX') \cap \cB_1(L)$, so $f_{\cX'}(L) \leq T + 1$.
If $T = n$, then $f_{\cX'}(L) \leq n = T$.
In either case $f_{\cX'}(L) \leq f_\cX(L) + 1$, and swapping $\cX$ and $\cX'$ gives $\abs{f_\cX(L) - f_{\cX'}(L)} \leq 1$.

For the second part, let $L \geq L^*$.
Then $\mu^* \in \cB_1(L)$, and the first part of \cref{lem:sparse-sound} gives $\mu^* \in \cM_{T_\eta}(\cX)$.
Hence $f_\cX(L) \leq T_\eta \leq \eta n$.
\end{proof}

\paragraph{The crossing mechanism.}
Let $L_0 < L_1 < \dots < L_J$ be a public grid, and let $b \geq 0$ be a target number of changed data points.
We privately search for the first grid point at which the profile is at most $b$.
For $j \geq 1$, we use the score
\begin{align*}
\Gamma_\cX(j) \coloneqq \max\Set{f_\cX(L_j) - b,\ b - f_\cX(L_{j-1}),\ 0},
\end{align*}
and for $j = 0$, we set $\Gamma_\cX(0) \coloneqq \max\{f_\cX(L_0) - b, 0\}$.
This construction is a variant of the shifted inverse mechanism of \cite{fang2022shifted} (equivalently, the exponential-mechanism solution to the generalized interior point problem of \cite{bun2018composable}), adapted to an arbitrary target level $b$; we include the short proof below for the exact constants used in \cref{lem:sparse-radius}.

\begin{lemma}[Private crossing]\label{lem:sparse-crossing}
Let $\varepsilon > 0$ and $\beta \in (0, 1)$, and let $\widehat{j}$ be sampled with
\[
\Pr[\widehat{j} = j] \propto \exp(-\varepsilon\,\Gamma_\cX(j)/2) \qquad\text{for } j \in \{0, 1, \dots, J\}.
\]
Then this mechanism is $\varepsilon$-DP.
Set $\tau \coloneqq 2(\log(J+1) + \log(1/\beta))/\varepsilon$, and assume that $f_\cX(L_J) \leq b$.
Then, with probability at least $1 - \beta$,
\[
f_\cX(L_{\widehat{j}}) \leq b + \tau,
\]
and if $\widehat{j} \geq 1$, then on the same event we also have
\[
f_\cX(L_{\widehat{j}-1}) \geq b - \tau.
\]
\end{lemma}
\begin{proof}
\emph{Privacy.} Let $\cX$ and $\cX'$ be neighboring.
By the first part of \cref{lem:sparse-profile}, $\abs{f_\cX(L) - f_{\cX'}(L)} \leq 1$ for every $L \geq 0$.
Hence each argument inside the maximum defining $\Gamma_\cX(j)$ changes by at most $1$ when replacing $\cX$ by $\cX'$, which implies $\abs{\Gamma_\cX(j) - \Gamma_{\cX'}(j)} \leq 1$ for every $j$.
Therefore, sampling $\widehat{j}$ with weights $\exp(-\varepsilon\,\Gamma_\cX(j)/2)$ is an exponential mechanism of sensitivity $1$ on a public finite grid, and is $\varepsilon$-DP by \cref{cor:exponential-mechanism}.

\emph{Utility.} Since $f_\cX(L_J) \leq b$, the crossing index
\[
j^* \coloneqq \min\Set{j \in \{0, 1, \dots, J\} : f_\cX(L_j) \leq b}
\]
is well defined.
By definition, $f_\cX(L_{j^*}) \leq b$, and if $j^* \geq 1$ then $f_\cX(L_{j^*-1}) > b$.
Hence $\Gamma_\cX(j^*) = 0$, so the maximum value of $-\Gamma_\cX$ on the $(J+1)$-element grid is $0$.

By the finite exponential-mechanism utility bound (\cref{lem:finite-em-utility}, applied to $-\Gamma_\cX$ with $\lambda = \varepsilon/2$), with probability at least $1 - \beta$ we have
\[
\Gamma_\cX(\widehat{j}) \leq \frac{\log(J+1) + \log(1/\beta)}{\varepsilon/2} = \tau.
\]
Unpacking the definition of $\Gamma_\cX$ gives $f_\cX(L_{\widehat{j}}) \leq b + \tau$, and if $\widehat{j} \geq 1$, also $f_\cX(L_{\widehat{j}-1}) \geq b - \tau$.
\end{proof}

Here and in the rest of this section, we set $\delta_0 \coloneqq C_{\mathrm{rob}}\psi(7\eta)$ and $C_0 \coloneqq C_{\mathrm{rob}}\psi(1/16)$.
To locate $L^*$ accurately without multiplying $\log R$ by $1/\eta$, we run the crossing mechanism of \cref{lem:sparse-crossing} twice, each time with privacy parameter $\varepsilon/4$ and failure probability $\beta/2$.
\begin{enumerate}
\item \emph{Coarse search.} Run the crossing mechanism on the public grid $L_j \coloneqq j\sqrt{k}$ ($0 \leq j \leq J_c \coloneqq R$) with threshold $b \coloneqq n/32$ to obtain $L_c$, and set $L_- \coloneqq \max\{0, L_c - \sqrt{k}\}$.
\item \emph{Fine search.} Run the crossing mechanism on the grid $L'_j \coloneqq L_- + j\sqrt{k}\,\delta_0$ ($0 \leq j \leq J \coloneqq (1 + C_0)/\delta_0$) with threshold $b \coloneqq 2\eta n$, and output the selected grid point $\widehat{L}$.
\end{enumerate}

\begin{lemma}[Private radius selection]\label{lem:sparse-radius}
Let $\varepsilon > 0$, $\eta \in (0, 1/64]$, and $\beta \in (0, 1/2]$, and recall that $\delta_0 = C_{\mathrm{rob}}\psi(7\eta)$ and $C_0 = C_{\mathrm{rob}}\psi(1/16)$.
The two-phase algorithm above is $(\varepsilon/2)$-DP and outputs a radius $\widehat{L} \geq 0$ with the following guarantee.
Let $\cX$ be an $\eta$-corruption of $X_1^*, \dots, X_n^*$ for which the conclusions of \cref{lem:sparse-sound} hold.
Suppose that $\delta_0 \leq 1$ and
\begin{align}\label{eqn:sparse-radius-n}
n \geq C\Paren{\frac{\log R + \log(1/\beta)}{\varepsilon} + \frac{\log(1/\delta_0) + \log(1/\beta)}{\varepsilon\eta}}
\end{align}
for a sufficiently large absolute constant $C$.
Then, with probability at least $1 - \beta$,
\begin{align*}
f_\cX(\widehat{L}) \leq \tfrac52\eta n \qquad\text{and}\qquad \widehat{L} \leq L^* + \sqrt{k}\,\delta_0.
\end{align*}
\end{lemma}
\begin{proof}
\emph{Privacy.} By \cref{lem:sparse-crossing}, each phase is $(\varepsilon/4)$-DP.
Because the first grid is public and the second grid depends only on the output of the first phase, composition yields $(\varepsilon/2)$-DP.
For each phase, the slack in \cref{lem:sparse-crossing} is
\begin{align}\label{eqn:sparse-radius-tau}
\tau = \frac{2\Paren{\log(J+1) + \log(2/\beta)}}{\varepsilon/4} = \frac{8\Paren{\log(J+1) + \log(2/\beta)}}{\varepsilon}.
\end{align}
By a union bound, both phases succeed with probability at least $1 - \beta$, and we condition on this event below.

\emph{Coarse estimation.} Since $\mu^*$ is $k$-sparse with $\norm{\mu^*}_2 \leq R$, Cauchy--Schwarz gives $L^* = \norm{\mu^*}_1 \leq \sqrt{k}\,R \leq L_{J_c}$, so the second part of \cref{lem:sparse-profile} implies $f_\cX(L_{J_c}) \leq \eta n \leq n/64 \leq b$.
For $R \geq 2$ and $\beta \leq 1/2$, we have $J_c+1 \leq 2R$, $\log(J_c+1) \leq 2\log R$, and $\log(2/\beta) \leq 2\log(1/\beta)$, so $\tau \leq 16(\log R + \log(1/\beta))/\varepsilon \leq n/128$ once $C \geq 2048$.
\Cref{lem:sparse-crossing} therefore yields
\begin{align*}
f_\cX(L_c) \leq \frac{n}{32} + \frac{n}{128} \leq \frac{3n}{64},
\end{align*}
and whenever $L_c > 0$,
\begin{align*}
f_\cX(L_c - \sqrt{k}) \geq \frac{n}{32} - \frac{n}{128} = \frac{3n}{128} > \eta n.
\end{align*}

\emph{Bracketing $L^*$.} We claim that $L_- \leq L^* \leq L_c + C_0\sqrt{k}$.
For the lower bound, if $L_c = 0$ then $L_- = 0 \leq L^*$, while if $L_c > 0$ then $f_\cX(L_c - \sqrt{k}) > \eta n$ forces $L_c - \sqrt{k} < L^*$ by the second part of \cref{lem:sparse-profile}.

For the upper bound, monotonicity (the second part of \cref{lem:sparse-basic}) and $f_\cX(L_c) \leq T_{3/64}$ yield a certifiable mean $\tilde{\mu}_c \in \cM_{T_{3/64}}(\cX) \cap \cB_1(L_c)$.
At $T = T_{3/64}$, we have $\rho = \eta + T/n \leq 1/64 + 3/64 = 1/16$, so the second part of \cref{lem:sparse-sound} gives $\norm{\tilde{\mu}_c - \mu^*}_{2,k} \leq C_{\mathrm{rob}}\psi(1/16) = C_0$.
Letting $S = \operatorname{supp}(\mu^*)$ (so $\abs{S} \leq k$), the triangle inequality and Cauchy--Schwarz yield
\begin{align*}
L^* = \norm{\mu^*_S}_1 \leq \norm{(\tilde{\mu}_c)_S}_1 + \norm{(\tilde{\mu}_c - \mu^*)_S}_1 \leq \norm{\tilde{\mu}_c}_1 + \sqrt{k}\,\norm{\tilde{\mu}_c - \mu^*}_{2,k} \leq L_c + C_0\sqrt{k}.
\end{align*}

\emph{Fine estimation.} Since $L_- \geq L_c - \sqrt{k}$, the right endpoint satisfies $L'_J \geq L_- + (1 + C_0)\sqrt{k} \geq L_c + C_0\sqrt{k} \geq L^*$, so the second part of \cref{lem:sparse-profile} gives $f_\cX(L'_J) \leq \eta n \leq b$.
Moreover, $J + 1 \leq (1 + C_0)/\delta_0 + 2 \leq (3 + C_0)/\delta_0$ (as $\delta_0 \leq 1$), and absorbing $\log(3 + C_0)$ into $\log(1/\beta) \geq \log 2$ gives
\begin{align*}
\tau \leq \frac{8\Paren{\log(3 + C_0) + \log(1/\delta_0) + 2\log(1/\beta)}}{\varepsilon} \leq \frac{C'\Paren{\log(1/\delta_0) + \log(1/\beta)}}{\varepsilon}
\end{align*}
for an absolute constant $C'$.
Choosing $C \geq 2C'$ ensures $\tau \leq \eta n/2$.
Applying \cref{lem:sparse-crossing} yields $\widehat{L} \coloneqq L'_{\widehat{j}}$ with $f_\cX(\widehat{L}) \leq 2\eta n + \tfrac12\eta n = \tfrac52\eta n$.
If $\widehat{j} = 0$, then $\widehat{L} = L_- \leq L^*$.
Otherwise, $f_\cX(L'_{\widehat{j}-1}) \geq 2\eta n - \tfrac12\eta n > \eta n$, so the second part of \cref{lem:sparse-profile} forces $L'_{\widehat{j}-1} < L^*$, and hence $\widehat{L} = L'_{\widehat{j}-1} + \sqrt{k}\,\delta_0 < L^* + \sqrt{k}\,\delta_0$.
\end{proof}
\begin{remark}
The first term in the sample complexity \eqref{eqn:sparse-radius-n} comes from the coarse estimation, and the second term comes from the fine estimation.
Splitting the search into two phases keeps $\log R$ from being multiplied by $1/\eta$, and therefore $\log R$ is not multiplied by $1/\alpha$ either when we later set $\eta$ as a function of $\alpha$.
\end{remark}

\subsection{Privately sampling a sketch}\label{sec:sparse-sampling}

Now that we have privately selected a good radius $\widehat{L}$, we can run the exponential mechanism as in \cite{hopkins2023robustness} to finally obtain a good estimator.
As in their paper, the score of a candidate is the number of input points that have to be changed before it becomes certifiable.
The difference is that our candidates are approximate sketches of certifiable means in $\cB_1(\widehat{L})$.
In this subsection, $L \geq 0$ is a fixed radius. Our algorithm uses $L = \widehat{L}$.
For $x \in \R^m$ and $t \geq 0$, the set $x+t\B_m$ is the closed Euclidean ball of radius $t$ centered at $x$.
Let $r \coloneqq \delta_0$ and $\Theta \coloneqq 3R\B_m \subset \R^m$, and for $\theta \in \Theta$, define
\begin{align*}
\cS_{\cX,L}(\theta) \coloneqq \min\Paren{\{n\} \cup \Set{T \in \{0, 1, \dots, n\} : \norm{\theta - \scrA(\tilde{\mu})}_2 \leq r \text{ for some } \tilde{\mu} \in \cM_T(\cX) \cap \cB_1(L)}}.
\end{align*}
We sample $\theta \in \Theta$ from the density proportional to $\exp(-\varepsilon\,\cS_{\cX,L}(\theta)/4)$.

\begin{lemma}[Properties of the score]\label{lem:sparse-score}
For every $L \geq 0$, every linear map $\scrA$, and every input $\cX$, the score $\cS_{\cX,L}$ has sensitivity $1$ and convex sublevel sets.
Moreover, if $\delta_0 \leq 1$, then for every $T \in \{0, 1, \dots, n - 1\}$ and every $\tilde{\mu}_0 \in \cM_T(\cX) \cap \cB_1(L)$, we have $\scrA(\tilde{\mu}_0) + r\B_m \subseteq \Theta$ and $\cS_{\cX,L} \leq T$ on $\scrA(\tilde{\mu}_0) + r\B_m$.
\end{lemma}
\begin{proof}
\emph{Sensitivity.}
Let $\cX$ and $\cX'$ be neighboring, fix $\theta \in \Theta$, and set $s \coloneqq \cS_{\cX,L}(\theta)$ and $s' \coloneqq \cS_{\cX',L}(\theta)$.
By symmetry, it suffices to show that $s' \leq s + 1$.
If $s = n$, then $s' \leq n = s$ trivially.
If $s < n$, there exists a witness $\tilde{\mu} \in \cM_s(\cX) \cap \cB_1(L)$ with $\norm{\theta - \scrA(\tilde{\mu})}_2 \leq r$.
By neighbor stability (the fourth part of \cref{lem:sparse-basic}), $\tilde{\mu} \in \cM_{s+1}(\cX') \cap \cB_1(L)$, and because the distance constraint does not depend on the data, $s + 1 \leq n$ is feasible in the definition of $\cS_{\cX',L}(\theta)$, giving $s' \leq s + 1$.

\emph{Convex sublevel sets.}
For $t < 0$, the sublevel set $\{\theta \in \Theta : \cS_{\cX,L}(\theta) \leq t\}$ is empty, and for $t \geq n$ it equals $\Theta$; both are convex.
For $0 \leq t < n$, we take $j$ to be the largest integer at most $t$ and claim that
\begin{align*}
\Set{\theta \in \Theta : \cS_{\cX,L}(\theta) \leq t} = \Theta \cap \Paren{\scrA\paren{\cM_{j}(\cX) \cap \cB_1(L)} + r\B_m}.
\end{align*}
Indeed, if $\cS_{\cX,L}(\theta) = T \leq t < n$, then $T \leq j$, so monotonicity (the second part of \cref{lem:sparse-basic}) places the witness $\tilde{\mu} \in \cM_T(\cX) \cap \cB_1(L)$ inside $\cM_{j}(\cX) \cap \cB_1(L)$.
Conversely, any $\theta = \scrA(\tilde{\mu}) + y$ with $\tilde{\mu} \in \cM_{j}(\cX) \cap \cB_1(L)$ and $\norm{y}_2 \leq r$ has $\cS_{\cX,L}(\theta) \leq j \leq t$.
By the first part of \cref{lem:sparse-basic}, $\cM_{j}(\cX)$ is convex.
Intersecting with $\cB_1(L)$, applying the linear map $\scrA$, taking the Minkowski sum with $r\B_m$, and intersecting with $\Theta$ all preserve convexity.

\emph{A ball of low scores.}
Let $\theta \in \scrA(\tilde{\mu}_0) + r\B_m$.
By the third condition in \eqref{eqn:sparse-link}, $\norm{\scrA(\tilde{\mu}_0)}_2 \leq 2R$.
Since $r = \delta_0 \leq 1 \leq R$, the triangle inequality gives $\norm{\theta}_2 \leq 2R + r \leq 3R$, so $\theta \in \Theta$.
Moreover, $\tilde{\mu}_0 \in \cM_T(\cX) \cap \cB_1(L)$ and $\norm{\theta - \scrA(\tilde{\mu}_0)}_2 \leq r$, which implies $\cS_{\cX,L}(\theta) \leq T$.
\end{proof}
\begin{remark}
In contrast to \cite{hopkins2023robustness}, the minimum that defines our score also includes the value $n$.
This is because a candidate $\theta \in \Theta$ can be at distance more than $r$ from the sketches of all certifiable means in $\cB_1(L)$. This can happen even though the relaxation $\cP_{\cX,n}$ is always feasible.
For such a candidate, the minimum would otherwise be over an empty set.
\end{remark}

Now that we have defined our score function, we will argue about its utility. As in \cite{hopkins2023robustness}, the accuracy of the sampler is governed by the volumes of the sublevel sets of its score.

\begin{fact}[Accuracy of the sampler {\cite[Theorem~4.1]{hopkins2023robustness}}]\label{fact:sparse-em}
There is an absolute constant $C$ such that the following holds.
Let $\cS : \Theta \to [0, n]$ be a measurable score on a convex body $\Theta \subset \R^m$, and let $\theta$ be drawn from the density on $\Theta$ proportional to $e^{-\varepsilon\cS(\theta)}$.
Let $\eta, \beta \in (0, 1)$, and for $\eta' \geq \eta$, let $V_{\eta'}$ be the volume of the points $\theta \in \Theta$ with $\cS(\theta) \leq \eta' n$.
If $V_\eta > 0$ and
\begin{align*}
n \geq C\max_{\eta \leq \eta' \leq 1}\frac{\log(V_{\eta'}/V_\eta) + \log(1/(\beta\eta))}{\varepsilon\eta'},
\end{align*}
then $\cS(\theta) \leq 2\eta n$ with probability at least $1 - \beta$.
\end{fact}

Therefore, the sampler finds a nearly optimal candidate as long as the volume of the candidates of score at most $\eta' n$ grows by a factor of at most $e^{O(\varepsilon\eta' n)}$.
The next lemma bounds this growth. This is the step where we benefit from sketching.
Recall that \cref{lem:sparse-sketch} bounds the distance between $\scrA(\mu^*)$ and the sketches of certifiable means in $\cB_1(L)$.
Therefore, every candidate of moderate score lies in a ball around $\scrA(\mu^*)$ in $\R^m$.

\begin{lemma}[Volume growth]\label{lem:sparse-volume}
Let $\eta \in (0, 1/64]$, and suppose that $\delta_0 \leq 1$.
Let $\cX$ be an $\eta$-corruption of $X_1^*, \dots, X_n^*$ for which the conclusions of \cref{lem:sparse-sound} hold.
Suppose that $\norm{\scrA(x)}_2 \leq 2\norm{x}_2$ for every $k$-sparse $x \in \R^d$. Suppose also that $L$ satisfies $f_\cX(L) \leq \frac52\eta n$ and $L \leq L^* + \sqrt{k}\,\delta_0$.
For $\eta' > 0$, let $V_{\eta'}$ be the volume of the points $\theta \in \Theta$ with $\cS_{\cX,L}(\theta) \leq \eta' n$.
Then $V_{3\eta} \geq \vol(r\B_m)$. Moreover, for every $\eta' \geq 3\eta$, we have that
\begin{align*}
\log\frac{V_{\eta'}}{V_{3\eta}} \lesssim
\begin{cases}
  m\log(\eta'/\eta) & \text{if } \eta' \leq 1/8 - \eta,\\
  m\log(R/\delta_0) & \text{otherwise}.
\end{cases}
\end{align*}
\end{lemma}
\begin{proof}
\emph{Lower bound on $V_{3\eta}$.}
By definition of $f_\cX(L)$, there exists $\tilde{\mu}_0 \in \cM_{f_\cX(L)}(\cX) \cap \cB_1(L)$.
Because $f_\cX(L) \leq \tfrac52\eta n < n$, the last claim of \cref{lem:sparse-score} gives $\scrA(\tilde{\mu}_0) + r\B_m \subseteq \Theta$ and $\cS_{\cX,L} \leq f_\cX(L) \leq 3\eta n$ on this ball.
Hence $V_{3\eta} \geq \vol(r\B_m)$.

\emph{Upper bound for $3\eta \leq \eta' \leq 1/8 - \eta$.}
Let $\theta \in \Theta$ satisfy $\cS_{\cX,L}(\theta) \leq \eta' n$.
With $\eta' < 1$, this score is strictly less than $n$ and is witnessed by some integer $T' \leq \eta' n$ and $\tilde{\mu} \in \cM_{T'}(\cX) \cap \cB_1(L)$ with $\norm{\theta - \scrA(\tilde{\mu})}_2 \leq r$.
Setting $T \coloneqq T_{\eta'}$, monotonicity (the second part of \cref{lem:sparse-basic}) yields $\tilde{\mu} \in \cM_T(\cX) \cap \cB_1(L)$, and $\rho \coloneqq \eta + T/n \leq \eta + \eta' \leq 1/8$.
Applying \cref{lem:sparse-sketch} with $\Delta = \sqrt{k}\,\delta_0$ (using that $\psi$ is increasing on $(0, 1/8]$) together with the triangle inequality gives
\begin{align*}
\norm{\theta - \scrA(\mu^*)}_2 \leq \norm{\theta - \scrA(\tilde{\mu})}_2 + \norm{\scrA(\tilde{\mu}) - \scrA(\mu^*)}_2 \leq r + 6C_{\mathrm{rob}}\psi(\eta + \eta') + 2\delta_0.
\end{align*}

Next, we bound $C_{\mathrm{rob}}\psi(\eta + \eta') \leq (\eta'/\eta)\delta_0$.
If $\eta + \eta' \leq 7\eta$, then since $\psi$ is increasing on $(0, 1/8]$ and $\eta'/\eta \geq 3$, we have $C_{\mathrm{rob}}\psi(\eta + \eta') \leq C_{\mathrm{rob}}\psi(7\eta) = \delta_0 \leq (\eta'/\eta)\delta_0$.
Otherwise $\eta + \eta' > 7\eta$, and since $\psi(x)/x$ is decreasing and $\eta \leq \eta'/3$,
\begin{align*}
C_{\mathrm{rob}}\psi(\eta + \eta') \leq \frac{\eta + \eta'}{7\eta}\,C_{\mathrm{rob}}\psi(7\eta) \leq \frac{4\eta'/3}{7\eta}\,\delta_0 \leq \frac{\eta'}{\eta}\,\delta_0.
\end{align*}
Substituting $r = \delta_0$ and using $3\delta_0 \leq 3(\eta'/\eta)\delta_0$ (as $\eta'/\eta \geq 3$), we obtain $\norm{\theta - \scrA(\mu^*)}_2 \leq 9(\eta'/\eta)\delta_0$.
Every $\theta \in \Theta$ of score at most $\eta' n$ therefore lies in $\scrA(\mu^*) + \frac{9\eta'}{\eta}\delta_0\B_m$, and since $r = \delta_0$,
\begin{align*}
V_{\eta'} \leq \vol\Paren{\scrA(\mu^*) + \frac{9\eta'}{\eta}\delta_0\B_m} = \Paren{\frac{9\eta'}{\eta}}^m \vol(r\B_m) \leq \Paren{\frac{9\eta'}{\eta}}^m V_{3\eta}.
\end{align*}

\emph{Upper bound for $\eta' > 1/8 - \eta$.}
Since $V_{\eta'} \leq \vol(\Theta) = \vol(3R\B_m)$ and $r = \delta_0$,
\begin{align*}
V_{\eta'} \leq \vol(3R\B_m) = \Paren{\frac{3R}{r}}^m \vol(r\B_m) \leq \Paren{\frac{3R}{\delta_0}}^m V_{3\eta}.
\end{align*}
We take logarithms in the two volume bounds and use $\eta'/\eta \geq 3$ and $R/\delta_0 \geq 2$ to absorb the constant factors inside the logarithms.
\end{proof}

Combining \cref{lem:sparse-score}, \cref{fact:sparse-em}, and \cref{lem:sparse-volume} yields the privacy and accuracy guarantee of our sketch sampler.

\begin{corollary}[Private sketch sampling]\label{cor:sparse-sampling}
Let $\varepsilon > 0$, $\eta \in (0, 1/64]$, and $\beta \in (0, 1)$, and suppose $\delta_0 \leq 1$.
For every fixed linear map $\scrA \colon \R^d \to \R^m$ and fixed radius $L \geq 0$, sampling $\theta \in \Theta = 3R\B_m$ from the density proportional to $\exp(-\varepsilon\,\cS_{\cX,L}(\theta)/4)$ is $(\varepsilon/2)$-DP.

Moreover, suppose $\cX$ is an $\eta$-corruption of $X_1^*, \dots, X_n^*$ satisfying the conclusions of \cref{lem:sparse-sound}, $\norm{\scrA(x)}_2 \leq 2\norm{x}_2$ for every $k$-sparse $x \in \R^d$, and $L$ satisfies $f_\cX(L) \leq \tfrac52\eta n$ and $L \leq L^* + \sqrt{k}\,\delta_0$.
If
\begin{align}\label{eqn:sparse-sampling-n}
n \geq C\Paren{\frac{m + \log(1/(\beta\eta))}{\varepsilon\eta} + \frac{m\log(3R/\delta_0) + \log(1/(\beta\eta))}{\varepsilon}}
\end{align}
for a sufficiently large absolute constant $C$, then $\cS_{\cX,L}(\theta) \leq 6\eta n$ with probability at least $1 - \beta$.
\end{corollary}
\begin{proof}
Since $\cS_{\cX,L}$ has sensitivity $1$ (\cref{lem:sparse-score}), sampling $\theta \in \Theta$ from the density proportional to $\exp(-\varepsilon\,\cS_{\cX,L}(\theta)/4)$ is $(\varepsilon/2)$-DP by \cref{cor:exponential-mechanism}.

For accuracy, we apply \cref{fact:sparse-em} to $\cS_{\cX,L}$ on $\Theta$ with parameters $3\eta$, $\varepsilon/4$, and $\beta$.
By the bounds in the proof of \cref{lem:sparse-volume}, $V_{3\eta} \geq \vol(r\B_m) > 0$, and for every $\eta' \in [3\eta, 1]$ we bound the ratio in \cref{fact:sparse-em} in two regimes.
\begin{itemize}
\item For $3\eta \leq \eta' \leq 1/8 - \eta$, we have $V_{\eta'}/V_{3\eta} \leq (9\eta'/\eta)^m$. Since $\log(9y) \leq 2y$ for all $y \geq 3$,
\begin{align*}
\frac{\log(V_{\eta'}/V_{3\eta}) + \log(1/(3\beta\eta))}{(\varepsilon/4)\,\eta'} \leq \frac{2m\eta'/\eta}{\varepsilon\eta'/4} + \frac{\log(1/(\beta\eta))}{\varepsilon\cdot 3\eta/4} \leq \frac{8\paren{m + \log(1/(\beta\eta))}}{\varepsilon\eta}.
\end{align*}
\item For $\eta' > 1/8 - \eta$, we have $\eta' \geq 1/8 - 1/64 \geq 1/16$ and $V_{\eta'}/V_{3\eta} \leq (3R/\delta_0)^m$, so
\begin{align*}
\frac{\log(V_{\eta'}/V_{3\eta}) + \log(1/(3\beta\eta))}{(\varepsilon/4)\,\eta'} \leq \frac{64\paren{m\log(3R/\delta_0) + \log(1/(\beta\eta))}}{\varepsilon}.
\end{align*}
\end{itemize}
\eqref{eqn:sparse-sampling-n} therefore implies the hypothesis of \cref{fact:sparse-em}, giving $\cS_{\cX,L}(\theta) \leq 6\eta n$ with probability at least $1 - \beta$.
\end{proof}

\subsection{Algorithm and proof of \texorpdfstring{\cref{thm:sparse-main}}{the main theorem}}\label{sec:sparse-proof}

We now present our full algorithm (\cref{alg:sparse}) and analyze it to prove \cref{thm:sparse-main}.
In the algorithm, $c$ is a sufficiently small absolute constant, $C_A$ is the RIP constant of random-sign maps from \cref{fact:sparse-rip}, and $C_{\mathrm{rob}}$ is the constant of the robust estimator from \cref{lem:sparse-sound}.

\begin{figure}[tbp]
\begin{algorithmbox}[Private sparse mean estimation]\label{alg:sparse}
\textbf{Input:} a data set $\cX$ of $n$ points in $\R^d$, and parameters $k$, $R$, $\alpha$, $\beta$, and $\varepsilon$.
\begin{enumerate}
\item Set $\eta \coloneqq c\alpha/\sqrt{\log(1/\alpha)}$, $\delta_0 \coloneqq C_{\mathrm{rob}}\psi(7\eta)$, $r \coloneqq \delta_0$, and $m \coloneqq \min\{d, 2C_A(k\log d + \log(8/\beta))\}$.
\item If $m = d$, let $\scrA$ be the identity map.
Otherwise, draw a random-sign linear map $\scrA : \R^d \to \R^m$ with independent uniform entries in $\{\pm 1/\sqrt{m}\}$.
Publish $\scrA$.
\item Compute the radius $\widehat{L}$ via two-phase private radius selection:
\begin{enumerate}
\item Run the crossing mechanism with privacy parameter $\varepsilon/4$ on the coarse grid $L_j \coloneqq j\sqrt{k}$ ($0 \leq j \leq J_c \coloneqq R$) and threshold $b \coloneqq n/32$ to obtain $L_c$, and set $L_- \coloneqq \max\{0, L_c - \sqrt{k}\}$.
\item Run the crossing mechanism with privacy parameter $\varepsilon/4$ on the fine grid $L'_j \coloneqq L_- + j\sqrt{k}\,\delta_0$ ($0 \leq j \leq J \coloneqq (1 + C_0)/\delta_0$) and threshold $b \coloneqq 2\eta n$ to obtain $\widehat{L}$.
\end{enumerate}
\item Sample $\theta \in \Theta = 3R\B_m \subset \R^m$ from the density proportional to $\exp(-\varepsilon\,\cS_{\cX,\widehat{L}}(\theta)/4)$.
\item Output a minimizer $\widehat{\mu}$ of $\norm{z}_1$ over $z \in \R^d$ subject to $\norm{\scrA(z) - \theta}_2 \leq 10\delta_0$, or $0$ if this program is infeasible.
\end{enumerate}
\end{algorithmbox}
\end{figure}

We restate \cref{thm:sparse-main} for convenience and prove that \cref{alg:sparse} satisfies its guarantees.

\begin{theorem*}[Restatement of \cref{thm:sparse-main}]
\sparsemainstatement{\tag{\ref{eqn:sparse-samples}}}
\end{theorem*}

\begin{proof}[Proof of \cref{thm:sparse-main}]
Throughout this proof, $C$ denotes a sufficiently large absolute constant whose value may change from line to line.

\emph{Parameter scaling.}
We choose $c \leq 1/64$, so $\alpha \leq c \leq 1/7$, $\log(1/\alpha) \geq 1$, and $\eta = c\alpha/\sqrt{\log(1/\alpha)} \leq 1/64$.
Since $\log\log(1/\alpha) \leq \log(1/\alpha)$ and $\log(1/(7c)) \geq 0$, we have $\log(1/(7\eta)) \leq (\tfrac32 + \log(1/(7c)))\log(1/\alpha)$, and therefore
\begin{align*}
\delta_0 = C_{\mathrm{rob}}\psi(7\eta) \leq 7C_{\mathrm{rob}}\,c\sqrt{\frac32 + \log\frac{1}{7c}}\;\alpha.
\end{align*}
Taking $c$ sufficiently small ensures $\delta_0 < 1$ and $20C_{\mathrm{BP}}\delta_0 \leq \alpha$, where $C_{\mathrm{BP}}$ is the constant of basis pursuit (\cref{fact:sparse-bp}).
Conversely, $\log(1/\eta) \geq \log(1/\alpha)$ gives $\psi(\eta) \geq c\alpha$, and monotonicity of $\psi$ on $(0, 1/8]$ gives $\delta_0 = C_{\mathrm{rob}}\psi(7\eta) \geq C_{\mathrm{rob}}\,c\alpha$.
Using $R \geq 2$ and $\beta < 1/10$, we obtain the scaling bounds
\begin{align}\label{eqn:sparse-proof-logs}
\log\frac1\eta,\ \log\frac{1}{\delta_0} \leq C\log\frac1\alpha,
\qquad
\log\frac{3R}{\delta_0} \leq C\Paren{\log R + \log\frac1\alpha},
\qquad
m \leq C\Paren{k\log d + \log\frac1\beta}.
\end{align}

\emph{Privacy.}
Since $\scrA$ is independent of the data and step~5 post-processes only $\theta$ and $\scrA$, it suffices to show that steps~3 and~4 together are $\varepsilon$-DP for every fixed $\scrA$.
Since $\eta \leq 1/64$ and $\delta_0 < 1$, step~3 is $(\varepsilon/2)$-DP by \cref{lem:sparse-radius}, and for every fixed $\scrA$ and $\widehat{L}$, step~4 is $(\varepsilon/2)$-DP by \cref{cor:sparse-sampling}.
Composition then yields $\varepsilon$-DP on every input.

\emph{Accuracy.}
Let $\cX$ be an $\eta_0$-corruption of $X_1^*, \dots, X_n^*$ with $\eta_0 \leq \eta$ (so $\cX$ is also an $\eta$-corruption; because \cref{lem:sparse-sound} holds simultaneously for all $\eta$-corruptions, the adversary may depend on $X_1^*, \dots, X_n^*$ and $\scrA$).
Consider the four events
\begin{enumerate}
\item[(E1)] $\scrA$ satisfies RIP at sparsity $2k$ with constant $1/10$ (\cref{def:sparse-rip});
\item[(E2)] the conclusions of \cref{lem:sparse-sound} hold for $\cX$;
\item[(E3)] the radius $\widehat{L}$ of step~3 satisfies $f_\cX(\widehat{L}) \leq \tfrac52\eta n$ and $\widehat{L} \leq L^* + \sqrt{k}\,\delta_0$;
\item[(E4)] the sketch $\theta$ of step~4 satisfies $\cS_{\cX,\widehat{L}}(\theta) \leq 6\eta n$.
\end{enumerate}
Observe that (E1) implies $\norm{\scrA(x)}_2 \leq \sqrt{11/10}\,\norm{x}_2 \leq 2\norm{x}_2$ for every $k$-sparse $x \in \R^d$, and in particular $\norm{\scrA(\mu^*)}_2 \leq 2R$.

Assume (E1)--(E4).
By (E4) and $\eta \leq 1/64$, we have $\cS_{\cX,\widehat{L}}(\theta) \leq 6\eta n < n$, so there exist an integer $T' \leq 6\eta n$ and $\tilde{\mu} \in \cM_{T'}(\cX) \cap \cB_1(\widehat{L})$ with $\norm{\theta - \scrA(\tilde{\mu})}_2 \leq r$.
Setting $T \coloneqq T_{6\eta}$, monotonicity (the second part of \cref{lem:sparse-basic}) gives $\tilde{\mu} \in \cM_T(\cX) \cap \cB_1(\widehat{L})$ with $\rho \coloneqq \eta + T/n \leq 7\eta \leq 1/8$.
Applying \cref{lem:sparse-sketch} with $L = \widehat{L}$ and $\Delta = \sqrt{k}\,\delta_0$ (using (E1)--(E3) and monotonicity of $\psi$) together with the triangle inequality and $r = \delta_0$ yields
\begin{align*}
\norm{\theta - \scrA(\mu^*)}_2 \leq r + 6C_{\mathrm{rob}}\psi(7\eta) + 2\delta_0 = 9\delta_0 \leq 10\delta_0.
\end{align*}
Hence $z = \mu^*$ is feasible in step~5, so basis pursuit (\cref{fact:sparse-bp}, with $E = 10\delta_0$) outputs $\widehat{\mu}$ satisfying $\norm{\widehat{\mu} - \mu^*}_2 \leq 10C_{\mathrm{BP}}\delta_0 \leq \alpha$.

We now check that under \eqref{eqn:sparse-samples}, each event fails with conditional probability at most $\beta/4$ given the preceding events, so all four hold with probability at least $1 - \beta$ by a union bound.
\begin{itemize}
\item \emph{(E1).} If $m = d$ (which holds automatically when $2k > d$, since $2C_Ak\log d \geq 4k\log 2 > 2k > d$ as $C_A \geq 2$ and $d \geq 2$), then $\scrA = I_d$ satisfies (E1) deterministically. Otherwise $m \geq C_A(2k\log d + \log(8/\beta))$, and \cref{fact:sparse-rip} (with $s = 2k$ and failure probability $\beta/8$) gives failure probability at most $\beta/8 \leq \beta/4$.
\item \emph{(E2) given (E1).} Since $\norm{\scrA(\mu^*)}_2 \leq 2R$, $\scrA$ is independent of the samples, and $\psi(\eta) \geq c\alpha$, \cref{lem:sparse-sound} with failure probability $\beta/4$ requires $n \geq C(k^2\log d + \log(4/\beta))/(c\alpha)^2$, which follows from the first term of \eqref{eqn:sparse-samples}.
\item \emph{(E3) given (E1)--(E2).} \Cref{lem:sparse-radius} with failure probability $\beta/4 \leq 1/2$ requires
\[
n \geq C\Paren{\frac{\log R + \log(4/\beta)}{\varepsilon} + \frac{\log(1/\delta_0) + \log(4/\beta)}{\varepsilon\eta}}.
\]
Using $1/\eta = \sqrt{\log(1/\alpha)}/(c\alpha)$ and \eqref{eqn:sparse-proof-logs}, this bound follows from the second and third terms of \eqref{eqn:sparse-samples}.
\item \emph{(E4) given (E1)--(E3).} \Cref{cor:sparse-sampling} with $L = \widehat{L}$ and failure probability $\beta/4$ requires
\[
n \geq C\Paren{\frac{m + \log(4/(\beta\eta))}{\varepsilon\eta} + \frac{m\log(3R/\delta_0) + \log(4/(\beta\eta))}{\varepsilon}}.
\]
Substituting $1/\eta = \sqrt{\log(1/\alpha)}/(c\alpha)$ and \eqref{eqn:sparse-proof-logs}, and noting that $\log(1/\alpha) \leq \sqrt{\log(1/\alpha)}/\alpha$, shows that both terms are dominated by the second and third terms of \eqref{eqn:sparse-samples}.
\end{itemize}

\emph{Running time.}
Steps~1 and~2 take $O(md) = O(d^2)$ time because $m \leq d$.
In step~3, since $f_\cX$ is nonincreasing and $\{0, 1, \dots, n\}$-valued, every sublevel set $\{j : \Gamma_\cX(j) \leq s\}$ is a contiguous interval of indices; locating all $O(n)$ intervals by binary search requires $O(n\log(R/\delta_0)) = O(n\log(R/\alpha))$ evaluations of the degree-$8$ sum-of-squares program using the polynomial-time implementation of \cite{hopkins2023robustness}.
In step~4, $\cS_{\cX,\widehat{L}}$ takes values in $\{0, \dots, n\}$, has convex sublevel sets on $\Theta = 3R\B_m$, and every nonempty sublevel set contains a ball of radius $r = \delta_0 = \Omega(\alpha)$ (\cref{lem:sparse-score}), so the sampler of \cite{hopkins2023robustness} runs in time $\poly(n, d, 1/\varepsilon, \log(R/\alpha))$.
Finally, step~5 solves a second-order cone program in $d$ variables in time $\poly(d, \log(R/\alpha))$.

\end{proof}

\subsection{Deferred details and proofs}\label{sec:sparse-deferred}

In this subsection, we prove the soundness guarantee of \cref{lem:sparse-sound} in two steps.
First, we introduce a deterministic resilience condition on the uncorrupted samples---bounding their sparse mean error, sparse variance, and subset tails, and providing a sum-of-squares certificate of bounded sparse variance---and show that Gaussian samples satisfy this condition with high probability.
Second, we use a sum-of-squares argument to show that on any resilient sample, every certifiable mean from an $\eta$-corrupted dataset lies within $\ell_{2,k}$ distance $O(\psi(\eta + T/n))$ of $\mu^*$.

\subsubsection{Gaussian samples are resilient}\label{sec:sparse-regular}

As usual, the proof of \cref{lem:sparse-sound} only uses the following deterministic conditions on the uncorrupted samples \cite{balakrishnan2017computationally, diakonikolas2019outlier}.

\begin{definition}[Resilient samples]\label{def:sparse-regular}
Let $\eta \in (0, 1/8]$.
Points $X_1^*, \dots, X_n^* \in \R^d$ are \emph{$\eta$-resilient around $\mu^*$} if the following four conditions hold. Here $C_{\mathrm{res}}$ is the absolute constant of \cref{lem:sparse-regular}.
\begin{enumerate}
\item \emph{Mean.} The empirical mean is close to $\mu^*$ in sparse directions. That is,
\begin{align*}
\Norm{\frac1n\sum_{i=1}^n X_i^* - \mu^*}_{2,k} \leq \psi(\eta).
\end{align*}
\item \emph{Variance.} For every $k$-sparse unit vector $u \in \R^d$, we have that
\begin{align*}
\frac1n\sum_{i=1}^n \iprod{X_i^* - \mu^*, u}^2 \geq 1 - \eta\log(1/\eta).
\end{align*}
\item \emph{Tails.} For every $\rho \in [\eta, 1/8]$, every $k$-sparse unit vector $u \in \R^d$ and every set $B \subseteq [n]$ with $\abs{B} \leq \rho n$, we have that
\begin{align*}
\frac1n\sum_{i \in B}\iprod{X_i^* - \mu^*, u}^2 \leq C_{\mathrm{res}}\,\rho\log(1/\rho).
\end{align*}
\item \emph{Certificate.} The points $X_1^*, \dots, X_n^*$ have certifiably bounded sparse variance \eqref{eqn:sparse-cert}.
\end{enumerate}
\end{definition}

Throughout this subsection, we set $G_i \coloneqq X_i^* - \mu^* \sim \cN(0, I_d)$ for $i \in [n]$, let $G \in \R^{n \times d}$ have rows $G_1, \dots, G_n$, and set $K \coloneqq G^\top G/n$ and $s \coloneqq \eta\log(1/\eta)/2$.
For any matrix $M$, we denote the entrywise $\ell_1$ norm by $\norm{M}_{1,1} \coloneqq \sum_{i,j}\abs{M_{ij}}$.

We separate the standard resilience bounds (Conditions~1--3, which need only $k\log d$ samples; see \cite[Section~3.6]{diakonikolas2023algorithmic} and \cite[Theorems~3.4.5 and~3.4.6]{li2018principled}) from the sum-of-squares variance certificate (Condition~4, the only step requiring $k^2\log d$ samples).

\begin{lemma}[Standard resilience of Gaussian samples]\label{lem:sparse-regular-basic}
There are absolute constants $C, C_{\mathrm{res}} > 0$ such that for every $\eta \in (0, 1/8]$, $\beta \in (0, 1)$, and $n \geq C(k\log d + \log(1/\beta))/\psi(\eta)^2$, independent samples $X_1^*, \dots, X_n^* \sim \cN(\mu^*, I_d)$ satisfy Conditions~1--3 of \cref{def:sparse-regular} with probability at least $1 - 3\beta/4$.
\end{lemma}
\begin{proof}
We show that each of the three conditions fails with probability at most $\beta/4$.
Recall that $d \geq 2$ and $\psi(\eta) \leq \eta\log(1/\eta)$ for $\eta \leq 1/8$.

\paragraph{Condition~1 (mean).}
Fix a support $S \subseteq [d]$ of size $k$.
The restriction of $\frac1n\sum_{i=1}^n G_i$ to $S$ is distributed as $\cN(0, I_k/n)$, so for every $t > 0$,
\begin{align*}
\Pr\Brac{\Norm{\Paren{\frac1n\sum_{i=1}^n G_i}_S}_2 > \sqrt{\frac kn} + \sqrt{\frac{2t}{n}}} \leq e^{-t}.
\end{align*}
Setting $t = k\log d + \log(4/\beta)$ and taking a union bound over all $\binom{d}{k} \leq d^k$ subsets $S$ yields Condition~1 with probability at least $1 - \beta/4$, since $n \geq C(k\log d + \log(1/\beta))/\psi(\eta)^2$.

\paragraph{Condition~2 (lower variance).}
For a fixed $S \subseteq [d]$ of size $k$, the $k \times k$ principal submatrix $K_{S,S}$ satisfies
\begin{align*}
\Pr\Brac{\lambda_{\min}(K_{S,S}) < 1 - C_1\Paren{\sqrt{\frac{k+t}{n}} + \frac{k+t}{n}}} \leq 2e^{-t}
\end{align*}
for an absolute constant $C_1 > 0$ \cite{vershynin2018high}.
Choosing $t = k\log d + \log(8/\beta)$ and taking a union bound over all $\binom{d}{k} \leq d^k$ supports $S$ ensures that $\frac1n\sum_{i=1}^n \iprod{G_i, u}^2 \geq 1 - \eta\log(1/\eta)$ for every $k$-sparse unit vector $u$, with probability at least $1 - \beta/4$, because $\psi(\eta) \leq \eta\log(1/\eta)$.

\paragraph{Condition~3 (subset tails).}
Fix $S \subseteq [d]$ of size $k$, a point $u$ from a $1/4$-net of the unit sphere in $\R^S$ of size at most $9^k$, an integer $1 \leq j \leq n/4$, and a subset $B \subseteq [n]$ of size $j$.
Because $\sum_{i \in B}\iprod{G_i, u}^2$ is $\chi^2$-distributed with $j$ degrees of freedom, we have
\begin{align*}
\Pr\Brac{\sum_{i \in B}\iprod{G_i, u}^2 > 2j + 3t} \leq e^{-t}
\end{align*}
for every $t > 0$ \cite{vershynin2018high}.
We set $t = 3j\log(n/j) + k\log(9d) + \log(8/\beta)$ and take a union bound over all $\binom{n}{j} \leq (n/j)^{2j}$ sets $B$, all net points $u$, all supports $S$, and all $1 \leq j \leq n/4$; the failure probability is at most $\sum_{j \geq 1} 4^{-j}\beta/8 \leq \beta/4$.
Since the maximum of a positive semidefinite quadratic form on the unit sphere is at most twice its maximum on a $1/4$-net \cite{vershynin2018high}, there is an absolute constant $C' > 0$ such that, with probability at least $1 - \beta/4$, every $1 \leq j \leq n/4$, every $B \subseteq [n]$ of size $j$, and every $k$-sparse unit vector $u$ satisfy
\begin{align*}
\frac1n\sum_{i \in B}\iprod{G_i, u}^2 \leq C'\Paren{\frac jn\log\frac nj + \frac{k\log d + \log(1/\beta)}{n}}.
\end{align*}

Now let $\rho \in [\eta, 1/8]$, let $u$ be a $k$-sparse unit vector, and let $B \subseteq [n]$ be nonempty with $\abs{B} \leq \rho n$ (for $B = \emptyset$, the left-hand side vanishes).
Then $j = \abs{B} \leq n/8$, and monotonicity of $x \mapsto x\log(1/x)$ on $(0, 1/8]$ gives $\frac jn\log\frac nj \leq \rho\log(1/\rho)$.
Our sample-size assumption also gives $(k\log d + \log(1/\beta))/n \leq \psi(\eta)^2 \leq \eta\log(1/\eta) \leq \rho\log(1/\rho)$, proving Condition~3 with $C_{\mathrm{res}} = 2C'$.
\end{proof}

We now add Condition~4 to complete the proof of Gaussian resilience, combining an $\ell_1$ relaxation of $k$-sparse directions \cite[Theorem~G.1]{balakrishnan2017computationally}, \cite[Section~3.4]{li2018principled}, sparse PCA duality \cite{daspremont2007direct}, and a sum-of-squares identity over $\cA_k$ similar to \cite[Lemma~3.4]{diakonikolas2022robust} (see also \cite[Lemma~8.3]{georgiev2022privacy}).

\begin{lemma}[Gaussian samples are resilient]\label{lem:sparse-regular}
There are absolute constants $C, C_{\mathrm{res}} > 0$ such that the following holds.
Let $\eta \in (0, 1/8]$, $\beta \in (0, 1)$ and $n \geq C(k^2\log d + \log(1/\beta))/\psi(\eta)^2$.
Then independent samples $X_1^*, \dots, X_n^* \sim \cN(\mu^*, I_d)$ are $\eta$-resilient around $\mu^*$ with probability at least $1 - \beta$.
\end{lemma}

\begin{proof}[Proof of \cref{lem:sparse-regular}]
By \cref{lem:sparse-regular-basic}, Conditions~1--3 of \cref{def:sparse-regular} hold with probability at least $1 - 3\beta/4$.
It remains to establish Condition~4 with probability at least $1 - \beta/4$.

\paragraph{Entrywise relaxation.}
We first show that, with probability at least $1 - \beta/4$,
\begin{align}\label{eqn:sparse-entrywise}
\iprod{K - (1 + s)I_d, M} \leq \frac{s}{k}\norm{M}_{1,1} \qquad\text{for all } M \succeq 0.
\end{align}
By homogeneity, we may restrict to $\Tr M = 1$, for which $\iprod{K, M} = \norm{GM^{1/2}}_F^2/n$.
Consequently, \eqref{eqn:sparse-entrywise} is equivalent to $F(G) \leq 0$, where
\begin{align*}
F(G) \coloneqq \sup_{M \succeq 0,\ \Tr M = 1}\Paren{\frac{\norm{GM^{1/2}}_F}{\sqrt{n}} - \sqrt{1 + s + \frac{s}{k}\norm{M}_{1,1}}}.
\end{align*}
Since $\norm{(G - G')M^{1/2}}_F \leq \norm{G - G'}_F$ whenever $\Tr M = 1$, the function $F$ is $(1/\sqrt{n})$-Lipschitz in the Frobenius norm.

\paragraph{Median and concentration.}
For $n \geq Ck^2\log d/s^2$, Bernstein's inequality and a union bound over all $d^2$ entries yield $\norm{K - I_d}_{\max} \leq s/(4k)$ with probability at least $3/4$.
On this event, every $M \succeq 0$ with $\Tr M = 1$ satisfies
\begin{align*}
\frac{\norm{GM^{1/2}}_F^2}{n} = \iprod{K, M} \leq 1 + \frac{s}{4k}\norm{M}_{1,1}.
\end{align*}
For every $x \geq 0$ and $s = \eta\log(1/\eta)/2 \in (0, 1)$, we have
\begin{align*}
\sqrt{1 + s + x} - \sqrt{1 + \frac{x}{4}} = \frac{s + \tfrac34 x}{\sqrt{1 + s + x} + \sqrt{1 + x/4}} \geq \frac{s + \tfrac34 x}{2\sqrt{2 + x}} \geq \frac{s}{8},
\end{align*}
using $2\sqrt{2 + x} \leq 4$ for $x \leq 2$ and $x \geq \sqrt{2 + x}$ for $x > 2$.
Setting $x = \frac{s}{k}\norm{M}_{1,1}$ shows that the median of $F(G)$ is at most $-s/8$.
Gaussian concentration for Lipschitz functions therefore yields $F(G) \leq 0$ with probability at least $1 - \beta/4$ provided $n \geq C\log(1/\beta)/s^2$.
Since $s \geq \psi(\eta)/2$, both sample-size bounds follow from our hypothesis on $n$.

\paragraph{Duality and sum-of-squares certificate.}
Given \eqref{eqn:sparse-entrywise}, we apply the minimax theorem to $(M, Z) \mapsto \iprod{K - (1 + s)I_d - Z, M}$ on the compact convex sets $\{M \succeq 0 : \Tr M = 1\}$ and $\{Z \text{ symmetric} : \norm{Z}_{\max} \leq s/k\}$.
This produces a symmetric matrix $Z$ with $\norm{Z}_{\max} \leq s/k$ and $K \preceq (1 + s)I_d + Z$, so $v^\top((1 + s)I_d + Z - K)v$ is a sum of squares of linear polynomials in $v$.

Recall that the empirical covariance of $X_1^*, \dots, X_n^*$ equals $K - \bigl(\frac1n\sum_{i=1}^n G_i\bigr)\bigl(\frac1n\sum_{i=1}^n G_i\bigr)^\top$. Together with $\norm{v}_2^2 = 1$ from $\cA_k$, we obtain
\begin{align}\label{eqn:sparse-cert-proof}
&1 + 2s - v^\top\Paren{K - \Paren{\frac1n\sum_{i=1}^n G_i}\Paren{\frac1n\sum_{i=1}^n G_i}^\top}v \notag \\
&\qquad = v^\top\Paren{(1 + s)I_d + Z - K}v + \Iprod{\frac1n\sum_{i=1}^n G_i, v}^2 + \Paren{s - v^\top Zv}.
\end{align}
Using the equations of $\cA_k$, we decompose the last term as
\begin{align*}
s - v^\top Zv &= \sum_{i=1}^d\Paren{\frac{s}{k} - Z_{ii}}v_i^2 + \frac12\sum_{i < j}\Paren{\frac{s}{k} - Z_{ij}}(z_iv_j + z_jv_i)^2 \\
&\quad + \frac12\sum_{i < j}\Paren{\frac{s}{k} + Z_{ij}}(z_iv_j - z_jv_i)^2 + \frac{s}{k}\Paren{k - \sum_{i=1}^d z_i}.
\end{align*}
Expanding the squares verifies this identity via the $\cA_k$ relations
\begin{align*}
z_i^2 = z_i, \qquad z_iz_jv_iv_j = v_iv_j, \qquad \sum_{i \neq j} z_iv_j^2 = \sum_{j=1}^d\Paren{\sum_{i=1}^d z_i - z_j}v_j^2 = \sum_{i=1}^d z_i - 1.
\end{align*}
Every coefficient is nonnegative because $\abs{Z_{ij}} \leq s/k$, and $k - \sum_{i=1}^d z_i \geq 0$ is an inequality constraint of $\cA_k$.
Since $2s = \eta\log(1/\eta)$, combining both identities gives a sum-of-squares proof of \eqref{eqn:sparse-cert} for $X_1^*, \dots, X_n^*$.
\end{proof}

\subsubsection{Proof of the robust estimator}\label{sec:sparse-robust}

We now prove \cref{lem:sparse-sound}, following the proof presentation of \cite{chen2025outlier} together with the sum-of-squares resilience certification of \cite{anderson2025sample}.
First, we relate the program indicators $w_1, \dots, w_n$ to the indicators of the uncorrupted samples.
Next, we derive a single sum-of-squares error bound along every fixed $k$-sparse direction, applying pseudoexpectations only in the final rounding step.

For an $\eta$-corruption $\cX = \{X_1, \dots, X_n\}$ of $X_1^*, \dots, X_n^*$, let $w_i^* \coloneqq \Ind[X_i = X_i^*]$ for $i \in [n]$ be the indicators of the uncorrupted points, so that $\sum_{i=1}^n (1 - w_i^*) \leq \eta n$ (\cref{def:sparse-corruption}).
The next lemma is the analogue of \cite[Lemma~2.1]{chen2025outlier} for our program.

\begin{lemma}[Overlap with the uncorrupted samples]\label{lem:sparse-overlap}
Let $\cX$ be an $\eta$-corruption of $X_1^*, \dots, X_n^*$, and let $T \in \{0, 1, \dots, n\}$. Then
\begin{align*}
\cP_{\cX,T} \sststile{2}{w, Y} \Set{
\begin{array}{l}
\forall i \in [n]: w_iw_i^*(Y_i - X_i^*) = 0 \\
\forall i \in [n]: (1 - w_iw_i^*)^2 = 1 - w_iw_i^* \\
\forall i \in [n]: 0 \leq 1 - w_iw_i^* \leq 1 \\
\sum_{i=1}^n (1 - w_iw_i^*) \leq T + \sum_{i=1}^n (1 - w_i^*)
\end{array}
}.
\end{align*}
\end{lemma}
\begin{proof}
We verify each of the four relations.
\begin{enumerate}
\item Since $w_i(Y_i - X_i) = 0$ is an axiom of $\cP_{\cX,T}$ and $w_i^*(X_i - X_i^*) = 0$ identically, we have
\begin{align*}
w_iw_i^*(Y_i - X_i^*) = w_i^* \cdot w_i(Y_i - X_i) + w_i \cdot w_i^*(X_i - X_i^*) = 0.
\end{align*}
\item Expanding via $(w_i^*)^2 = w_i^*$ and $w_i^2 = w_i$ gives $(w_iw_i^*)^2 = w_iw_i^*$, and hence $(1 - w_iw_i^*)^2 = 1 - 2w_iw_i^* + (w_iw_i^*)^2 = 1 - w_iw_i^*$.
\item Since $1 - w_iw_i^* = (1 - w_iw_i^*)^2$ and $w_iw_i^* = (w_iw_i^*)^2$ are both squares, we have $0 \leq 1 - w_iw_i^* \leq 1$.
\item Observe that
\begin{align*}
\sum_{i=1}^n (1 - w_iw_i^*) = \Paren{n - \sum_{i=1}^n w_i} + \sum_{i=1}^n (1 - w_i^*)\,w_i.
\end{align*}
The first term is at most $T$ by the cardinality constraint of $\cP_{\cX,T}$.
For the second term, $1 - w_i = (1 - w_i)^2 \geq 0$ gives $w_i \leq 1$, and multiplying by the nonnegative real numbers $1 - w_i^*$ yields $\sum_{i=1}^n (1 - w_i^*)w_i \leq \sum_{i=1}^n (1 - w_i^*)$. \qedhere
\end{enumerate}
\end{proof}

Next, we transfer the subset tail bound of \cref{def:sparse-regular} for a fixed direction into sum-of-squares using a variant of the selector lemma of \cite{anderson2025sample}.
We include the short proof because we need the version with an inequality constraint on $\sum_{i=1}^n b_i$.

\begin{lemma}[Certifying resilience inside sum-of-squares]\label{lem:sparse-selector}
Let $q < n$ be a nonnegative integer, and let $a_1, \dots, a_n \geq 0$ and $\kappa \geq 0$ be real numbers.
Suppose that $\sum_{i \in B} a_i \leq \kappa$ for every set $B \subseteq [n]$ with $\abs{B} \leq q$.
Then
\begin{align*}
\Set{\forall i \in [n]: b_i^2 = b_i,\ \ \sum_{i=1}^n b_i \leq q} \sststile{2}{b} \Set{\sum_{i=1}^n a_ib_i \leq \kappa}.
\end{align*}
\end{lemma}
\begin{proof}
By relabeling the indices, we may assume $a_1 \geq a_2 \geq \dots \geq a_n$.
We verify the linear identity
\begin{align}\label{eqn:sparse-selector}
\kappa - \sum_{i=1}^n a_ib_i &= a_{q+1}\Paren{q - \sum_{i=1}^n b_i} + \sum_{i=1}^{q}(a_i - a_{q+1})(1 - b_i) \notag \\
&\quad + \sum_{i=q+2}^{n}(a_{q+1} - a_i)\,b_i + \Paren{\kappa - \sum_{i=1}^{q} a_i}.
\end{align}
Checking coefficients confirms \eqref{eqn:sparse-selector} directly.
The constant terms sum to $a_{q+1}q + \sum_{i=1}^q (a_i - a_{q+1}) + \kappa - \sum_{i=1}^q a_i = \kappa$, and the coefficient of $b_i$ equals $-a_i$ in all three regimes $i \leq q$, $i = q + 1$, and $i \geq q + 2$.

Each term on the right-hand side of \eqref{eqn:sparse-selector} is nonnegative in sum-of-squares.
\begin{itemize}
\item The first term multiplies $a_{q+1} \geq 0$ by the axiom $q - \sum_{i=1}^n b_i \geq 0$.
\item For $i \leq q$, we have $a_i - a_{q+1} \geq 0$ and $1 - b_i = (1 - b_i)^2$; for $i \geq q + 2$, we have $a_{q+1} - a_i \geq 0$ and $b_i = b_i^2$.
\item The final constant term $\kappa - \sum_{i=1}^q a_i$ is nonnegative by hypothesis with $B = \{1, \dots, q\}$. \qedhere
\end{itemize}
\end{proof}

Next, we use \cref{lem:sparse-overlap,lem:sparse-selector} to bound the directional variance of both the discarded uncorrupted samples and the replaced program points inside sum-of-squares.

\begin{lemma}[Sum-of-squares variance bounds for discarded and replaced points]\label{lem:sparse-variance-sos}
Let $\eta \in (0, 1/8]$, and suppose $X_1^*, \dots, X_n^* \in \R^d$ are $\eta$-resilient around $\mu^*$ (\cref{def:sparse-regular}).
Let $\cX$ be an $\eta$-corruption of $X_1^*, \dots, X_n^*$, and let $T \in \{0, 1, \dots, n\}$ satisfy $\rho \coloneqq \eta + T/n \leq 1/8$.
Then for every $k$-sparse unit vector $u \in \R^d$,
\begin{align}
\cP_{\cX,T} &\sststile{2}{w} \Set{\frac1n\sum_{i=1}^n (1 - w_iw_i^*)\iprod{X_i^* - \mu^*, u}^2 \leq C_{\mathrm{res}}\,\rho\log(1/\rho)}, \label{eqn:sparse-sound-tails} \\
\cP_{\cX,T} &\sststile{4}{w, Y} \Set{\frac1n\sum_{i=1}^n (1 - w_iw_i^*)\iprod{Y_i - \mu^*, u}^2 \leq \iprod{\mu - \mu^*, u}^2 + 2\eta\log(1/\eta) + C_{\mathrm{res}}\,\rho\log(1/\rho)}, \label{eqn:sparse-sound-replaced}
\end{align}
where the second proof may also use the auxiliary indeterminates of $\cV_Y$.
\end{lemma}
\begin{proof}
We establish the two bounds in turn.

\paragraph{Proof of \eqref{eqn:sparse-sound-tails} (discarded uncorrupted tails).}
We apply \cref{lem:sparse-selector} with
\begin{align*}
a_i = \iprod{X_i^* - \mu^*, u}^2, \qquad b_i = 1 - w_iw_i^*, \qquad q = T + \sum_{i=1}^n (1 - w_i^*), \qquad \kappa = C_{\mathrm{res}}\,\rho\log(1/\rho)\,n.
\end{align*}
Here $q$ is an integer satisfying $0 \leq q \leq T + \eta n = \rho n < n$, and every set $B \subseteq [n]$ with $\abs{B} \leq q \leq \rho n$ obeys $\sum_{i \in B} a_i \leq \kappa$ by Condition~3 of \cref{def:sparse-regular} (since $\rho \in [\eta, 1/8]$).
By the second and fourth relations of \cref{lem:sparse-overlap}, $\cP_{\cX,T}$ derives the axioms of \cref{lem:sparse-selector}, and composing with \cref{lem:sparse-selector} yields \eqref{eqn:sparse-sound-tails}.

\paragraph{Proof of \eqref{eqn:sparse-sound-replaced} (replaced program points).}
By the first relation of \cref{lem:sparse-overlap}, we have $w_iw_i^*\iprod{Y_i - \mu^*, u}^2 = w_iw_i^*\iprod{X_i^* - \mu^*, u}^2$, and therefore
\begin{align}\label{eqn:sparse-sound-replaced-split}
\frac1n\sum_{i=1}^n (1 - w_iw_i^*)\iprod{Y_i - \mu^*, u}^2 &= \frac1n\sum_{i=1}^n \iprod{Y_i - \mu^*, u}^2 - \frac1n\sum_{i=1}^n \iprod{X_i^* - \mu^*, u}^2 \notag \\
&\quad + \frac1n\sum_{i=1}^n (1 - w_iw_i^*)\iprod{X_i^* - \mu^*, u}^2.
\end{align}
We bound each of the three terms on the right-hand side.
\begin{itemize}
\item For the first term, $\sum_{i=1}^n (Y_i - \mu) = 0$ gives
\begin{align*}
\frac1n\sum_{i=1}^n \iprod{Y_i - \mu^*, u}^2 = u^\top\Sigma_Y u + \iprod{\mu - \mu^*, u}^2,
\end{align*}
and the encoding property of $\cV_Y$ (stated after \eqref{eqn:sparse-cert}) derives $u^\top\Sigma_Y u \leq 1 + \eta\log(1/\eta)$.
\item For the second term, Condition~2 of \cref{def:sparse-regular} gives the scalar lower bound $\frac1n\sum_{i=1}^n \iprod{X_i^* - \mu^*, u}^2 \geq 1 - \eta\log(1/\eta)$.
\item For the third term, \eqref{eqn:sparse-sound-tails} bounds the sum by $C_{\mathrm{res}}\,\rho\log(1/\rho)$.
\end{itemize}
Combining all three bounds in \eqref{eqn:sparse-sound-replaced-split} gives \eqref{eqn:sparse-sound-replaced}.
\end{proof}

Combining \cref{lem:sparse-overlap,lem:sparse-variance-sos} gives the directional sum-of-squares error bound for $\mu - \mu^*$.

\begin{lemma}[Directional sum-of-squares error bound]\label{lem:sparse-directional-sos}
Under the assumptions of \cref{lem:sparse-variance-sos}, there is an absolute constant $C_{\mathrm{dir}}>0$ such that for every $k$-sparse unit vector $u \in \R^d$,
\begin{align}\label{eqn:sparse-sound-sos}
\cP_{\cX,T} \sststile{6}{w, Y} \Set{\iprod{\mu - \mu^*, u}^2 \leq C_{\mathrm{dir}}\psi(\rho)^2},
\end{align}
where the sum-of-squares proof may also use the auxiliary indeterminates of $\cV_Y$.
\end{lemma}
\begin{proof}
Since $\mu = \frac1n\sum_{i=1}^n Y_i$ and the first relation of \cref{lem:sparse-overlap} gives $Y_i - X_i^* = (1 - w_iw_i^*)(Y_i - X_i^*)$, decomposing $Y_i - X_i^* = (Y_i - \mu^*) - (X_i^* - \mu^*)$ yields
\begin{align}\label{eqn:sparse-sound-split}
\iprod{\mu - \mu^*, u} &= \Iprod{\frac1n\sum_{i=1}^n X_i^* - \mu^*, u} + \frac1n\sum_{i=1}^n (1 - w_iw_i^*)\iprod{Y_i - \mu^*, u} \notag \\
&\quad - \frac1n\sum_{i=1}^n (1 - w_iw_i^*)\iprod{X_i^* - \mu^*, u}.
\end{align}
Applying the sum-of-squares inequality $(a + b + c)^2 \leq 3(a^2 + b^2 + c^2)$ (\cref{app:sostool}) gives
\begin{align}\label{eqn:sparse-sound-three}
\iprod{\mu - \mu^*, u}^2 &\leq 3\Iprod{\frac1n\sum_{i=1}^n X_i^* - \mu^*, u}^2 + 3\Paren{\frac1n\sum_{i=1}^n (1 - w_iw_i^*)\iprod{Y_i - \mu^*, u}}^2 \notag \\
&\quad + 3\Paren{\frac1n\sum_{i=1}^n (1 - w_iw_i^*)\iprod{X_i^* - \mu^*, u}}^2.
\end{align}

To bound the second term, we combine sum-of-squares Cauchy--Schwarz (\cref{app:sostool}) with $(1 - w_iw_i^*)^2 = 1 - w_iw_i^*$ (the second relation of \cref{lem:sparse-overlap}), obtaining
\begin{align*}
\Paren{\frac1n\sum_{i=1}^n (1 - w_iw_i^*)\iprod{Y_i - \mu^*, u}}^2 \leq \Paren{\frac1n\sum_{i=1}^n (1 - w_iw_i^*)} \cdot \Paren{\frac1n\sum_{i=1}^n (1 - w_iw_i^*)\iprod{Y_i - \mu^*, u}^2}.
\end{align*}
By the fourth relation of \cref{lem:sparse-overlap}, the first factor is at most $T/n + \frac1n\sum_{i=1}^n (1 - w_i^*) \leq T/n + \eta = \rho$.
Because the second factor equals $\frac1n\sum_{i=1}^n ((1 - w_iw_i^*)\iprod{Y_i - \mu^*, u})^2$, which is a sum of squares, we may replace the first factor by $\rho$.
Applying the identical step with $X_i^*$ in place of $Y_i$ and substituting into \eqref{eqn:sparse-sound-three} yields
\begin{align}\label{eqn:sparse-sound-sum}
\iprod{\mu - \mu^*, u}^2 &\leq 3\Iprod{\frac1n\sum_{i=1}^n X_i^* - \mu^*, u}^2 + 3\rho \cdot \frac1n\sum_{i=1}^n (1 - w_iw_i^*)\iprod{Y_i - \mu^*, u}^2 \notag \\
&\quad + 3\rho \cdot \frac1n\sum_{i=1}^n (1 - w_iw_i^*)\iprod{X_i^* - \mu^*, u}^2.
\end{align}

Finally, we bound the first term by $3\psi(\eta)^2$ via Condition~1 of \cref{def:sparse-regular}, and bound the second and third terms via \eqref{eqn:sparse-sound-replaced} and \eqref{eqn:sparse-sound-tails} of \cref{lem:sparse-variance-sos}.
Substituting these bounds into \eqref{eqn:sparse-sound-sum} gives
\begin{align*}
\iprod{\mu - \mu^*, u}^2 \leq 3\psi(\eta)^2 + 3\rho\Paren{\iprod{\mu - \mu^*, u}^2 + 2\eta\log(1/\eta) + C_{\mathrm{res}}\,\rho\log(1/\rho)} + 3C_{\mathrm{res}}\,\rho^2\log(1/\rho),
\end{align*}
and we rearrange to obtain
\begin{align*}
(1 - 3\rho)\iprod{\mu - \mu^*, u}^2 \leq 3\psi(\eta)^2 + 6\rho\,\eta\log(1/\eta) + 6C_{\mathrm{res}}\,\rho^2\log(1/\rho).
\end{align*}
Since $\eta \leq \rho \leq 1/8$, we have $1 - 3\rho \geq 5/8$, $\psi(\eta)^2 \leq \psi(\rho)^2$, and $\eta\log(1/\eta) \leq \rho\log(1/\rho)$.
We divide by $1 - 3\rho$ to obtain \eqref{eqn:sparse-sound-sos} with $C_{\mathrm{dir}} = 15 + 10C_{\mathrm{res}}$, since $\tfrac85(9 + 6C_{\mathrm{res}}) \leq C_{\mathrm{dir}}$.
\end{proof}

We are now ready to prove \cref{lem:sparse-sound}. We restate it for convenience.
\restatelemma{lem:sparse-sound}

\begin{proof}[Proof of \cref{lem:sparse-sound}]
By \cref{lem:sparse-regular}, the uncorrupted samples $X_1^*, \dots, X_n^*$ are $\eta$-resilient around $\mu^*$ with probability at least $1 - \beta$.
Condition on this event, and let $\cX$ be any $\eta$-corruption of $X_1^*, \dots, X_n^*$ with uncorrupted indicators $w_i^* = \Ind[X_i = X_i^*]$.

\paragraph{Feasibility of $\mu^*$ (first part).}
Setting $w_i = w_i^*$ and $Y_i = X_i^*$, together with the auxiliary values provided by the extension property of $\cV_Y$ applied to Condition~4 of \cref{def:sparse-regular}, yields a feasible assignment for $\cP_{\cX,T}$ whenever $T \geq \sum_{i=1}^n (1 - w_i^*)$, and in particular whenever $T \geq T_\eta$.
Its empirical mean is $\mu = \frac1n\sum_{i=1}^n X_i^*$, which satisfies $\norm{\mu^* - \mu}_{2,k} \leq \psi(\eta)$ by Condition~1 of \cref{def:sparse-regular}.
Since $\norm{\mu^*}_2 \leq R$ and $\norm{\scrA(\mu^*)}_2 \leq 2R$, this point-mass pseudoexpectation witnesses $\mu^* \in \cM_T(\cX)$.

\paragraph{Error bound for certifiable means (second part).}
Let $T \in \{0, 1, \dots, n\}$ satisfy $\rho = \eta + T/n \leq 1/8$, and let $\pE$ be a pseudoexpectation witnessing $\tilde{\mu} \in \cM_T(\cX)$.
By the first condition of \eqref{eqn:sparse-link}, we have $\norm{\tilde{\mu} - \pE[\mu]}_{2,k} \leq \psi(\eta) \leq \psi(\rho)$, so by the triangle inequality it suffices to bound $\norm{\pE[\mu] - \mu^*}_{2,k}$.

Fix any $k$-sparse unit vector $u \in \R^d$.
Applying \cref{fact:pseudo} to \eqref{eqn:sparse-sound-sos} (\cref{lem:sparse-directional-sos}) for $\pE \models \cP_{\cX,T}$ and combining with the pseudoexpectation Cauchy--Schwarz inequality (\cref{fact:pE-CS}) gives
\begin{align*}
\iprod{\pE[\mu] - \mu^*, u}^2 \leq \pE\Brac{\iprod{\mu - \mu^*, u}^2} \leq C_{\mathrm{dir}}\psi(\rho)^2.
\end{align*}
We take the supremum over all $k$-sparse unit vectors $u$ to obtain $\norm{\pE[\mu] - \mu^*}_{2,k} \leq \sqrt{C_{\mathrm{dir}}}\,\psi(\rho)$.
The triangle inequality proves the second part with $C_{\mathrm{rob}} = 1 + \sqrt{C_{\mathrm{dir}}}$.
\end{proof}

\section{Private List-decodable Mean Estimation}\label{sec:ldme}

In this section, we present our $\eps$-DP algorithm for list-decodable mean estimation. Our algorithm has two stages. In the first stage, we privately release a low-dimensional subspace that contains every plausible mean up to the target error. In the second stage, we project the data onto the released subspace, run a nonprivate list decoding algorithm on random subsamples of the projected data, and aggregate the resulting candidates privately using the DensestBall algorithm of \cite{ghazi2020differentially}.

We begin by fixing the setting, including the two contamination models, our moment conditions, and our privacy convention. We state our main results in \cref{sec:mainresults}, give an overview of our techniques in \cref{sec:techniques}, and prove these results in the remaining subsections.

\paragraph{Contamination models.}\label{sec:models}
Throughout this section, we denote the input data points by $\cX \coloneqq \{X_1, \dots, X_n\} \subset \R^d$.
We will consider list-decodable mean estimation in the following two contamination models. In both models, $\cD$ is a distribution over $\R^d$ with mean $\mu^*$, and $\alpha \in (0, 1]$ is the fraction of inliers. The goal is to output a short list of vectors, one of which is close to $\mu^*$. Our algorithms receive a bound $R$ with $\norm{\mu^*}_2 \leq R$. To keep the exposition clean, we omit ceilings and floors for integer-valued parameters such as subset sizes, ranks, and list lengths. Moreover, throughout this section, ordinary asymptotic notation ($O(\cdot)$, $\Omega(\cdot)$, $\Theta(\cdot)$, $\lesssim$, $\gtrsim$) hides only absolute constants independent of $t$ and all other parameters (whereas $\widetilde{O}$ in \cref{sec:mainresults} additionally hides polylogarithmic and $t$-dependent factors as specified there).

\begin{definition}[Additive contamination]\label{def:additivemodel}
The input $\cX$ consists of $\alpha n$ i.i.d.\ samples from $\cD$, the inliers, together with $(1 - \alpha)n$ arbitrary points chosen by an adversary who may know the inliers.
\end{definition}

\begin{definition}[Strong contamination]\label{def:strongmodel}
First, $n$ i.i.d.\ samples $X_1^*, \dots, X_n^*$ are drawn from $\cD$. An adversary inspects them and replaces any $(1 - \alpha)n$ of them by arbitrary points. The input $\cX$ is the resulting data set, and the $\alpha n$ remaining samples are the inliers. 
\end{definition}

Under strong contamination, the remaining inliers form an adversarially chosen subset of the uncorrupted samples, so they may no longer be independent and may be biased.

\paragraph{Certifiably bounded moments.}
We now state the moment conditions that we use throughout this section.

\begin{definition}[Certifiably bounded moments \cite{hopkins2018mixture}]\label{def:certmoments}
Let $t \geq 2$ be an even integer. A distribution $\cD$ over $\R^d$ with mean $\mu$ has \emph{certifiably bounded $t$-th moments} if for every even $s \leq t$,
\begin{align*}
\sststile{s}{v} \Set{ \E_{X \sim \cD} \iprod{X - \mu, v}^s \leq s^{s/2} \norm{v}_2^s }.
\end{align*}
\end{definition}

As in prior work, we state our guarantees under deterministic conditions on the samples. After \cref{assump:strong}, we recall when these conditions hold for i.i.d.\ samples. For the additive contamination model, we make the following assumption on the input $\cX$.

\begin{assumption}[Certifiably bounded moments \cite{hopkins2018mixture}]\label{assump:moments}
Let $t \geq 2$ be an even integer. The input $\cX$ contains a subset of indices $\cI \subseteq [n]$ of cardinality $\alpha n$ for which there exists a vector $\mu^* \in \R^d$ such that for $s \in \{2, t\}$,
\begin{align*}
\sststile{s}{v} \left\{ \frac{1}{\alpha n} \sum_{i \in \cI} \iprod{X_i - \mu^*, v}^s \leq s^{s/2} \norm{v}_2^s \right\}.
\end{align*}
\end{assumption}
Many natural distributions have higher moments whose boundedness can be certified by a low-degree SoS proof \cite{kothari2018robust}.
For the strong contamination model, we instead assume that the samples before the corruption satisfy the analogous condition.

\begin{assumption}[Certifiably bounded moments under strong contamination]
  \label{assump:strong}
Let $t \geq 2$ be an even integer. There are points $X_1^*, \dots, X_n^* \in \R^d$ and a vector $\mu^* \in \R^d$ such that $X_i = X_i^*$ for at least $\alpha n$ indices $i \in [n]$, and for $s \in \{2, t\}$,
\begin{align*}
\sststile{s}{v} \left\{ \frac{1}{n} \sum_{i=1}^n \iprod{X_i^* - \mu^*, v}^s \leq s^{s/2} \norm{v}_2^s \right\}.
\end{align*}
\end{assumption}
Under \cref{assump:strong}, let $\cI$ be any set of $\alpha n$ indices such that $X_i = X_i^*$ for all $i \in \cI$. Since every term $\iprod{X_i^* - \mu^*, v}^s$ is a square for even $s$, we have
\begin{align}\label{eqn:strong-inlier-moments}
\sststile{s}{v} \left\{ \frac{1}{\alpha n} \sum_{i \in \cI} \iprod{X_i - \mu^*, v}^s \leq \frac{1}{\alpha} \cdot s^{s/2} \norm{v}_2^s \right\}.
\end{align}
Therefore, the inliers have certifiably bounded moments as in \cref{assump:moments}, up to an additional factor of $1/\alpha$. This loss is responsible for the worse error rate under strong contamination.

\paragraph{Samples from a distribution.}
Our guarantees concern the vector $\mu^*$ in \cref{assump:moments,assump:strong}, and we now recall when these assumptions hold for i.i.d.\ samples. For $s = t$, we use \cite[Lemma~4.1]{hopkins2018mixture}. Let $t \geq 4$ be a power of two, let $\cD$ be a distribution on $\R^d$ with mean $\mu$ satisfying \cref{def:certmoments} with $10t$ in place of $t$, and let $X_1, \dots, X_m$ be i.i.d.\ samples from $\cD$ with $m \geq 2d^{100t}$ and empirical mean $\bar{X} = \frac{1}{m}\sum_{i=1}^m X_i$. Provided $d$ is sufficiently large as a function of $t$, with probability at least $1 - d^{-8}$ we have
\begin{align*}
\sststile{t}{v} \left\{ \frac{1}{m}\sum_{i=1}^m \iprod{X_i - \bar{X}, v}^t \leq 2\, t^{t/2} \norm{v}_2^t \right\}.
\end{align*}

The case $s = 2$ bounds the empirical covariance. By the cases $s = 2$ and $s = 4$ of \cref{def:certmoments}, any $X \sim \cD$ satisfies $\E\norm{X - \mu}_2^2 \leq 2d$ and $\E\norm{X - \mu}_2^4 \leq 16d^2$. By Chebyshev's inequality and $m \geq 16d^{10}$, with probability at least $1 - 2d^{-8}$ the empirical covariance of $X_1, \dots, X_m$ is at most $3 \cdot I_d$ and $\norm{\bar{X} - \mu}_2 \leq 1$. On these events, the rescaled points $X_1/2, \dots, X_m/2$ satisfy both $s = 2$ and $s = t$ of \cref{assump:moments,assump:strong} around $\bar{X}/2$, with $\norm{\bar{X}/2}_2 \leq (R + 1)/2 \leq R$ whenever $\norm{\mu}_2 \leq R$ and $R \geq 1$. We apply this bound to the $\alpha n$ inliers in the additive model and to $X_1^*, \dots, X_n^*$ in the strong model. Dividing all input points by $2$, running our algorithms, and multiplying the returned vectors by $2$ therefore at most doubles our error bounds and adds $1$ to the distance from the population mean $\mu$.

\paragraph{Differential privacy.}
Throughout this section, fixed-size data sets are adjacent when one record is replaced. We state explicitly when a subroutine instead uses addition--deletion adjacency.

\subsection{Main results}\label{sec:mainresults}
Our main results are the following.

\begin{theorem}[Private list-decodable mean estimation under additive contamination]
\torestate{\label{thm:mainadditive}
Let $t \geq 2$ be even, and assume that $\alpha, \varepsilon \in (0, 1]$, $\beta \in (0, 1/2]$ and $R \geq 2$. There is an $\eps$-DP algorithm that takes as input a data set $\cX$ of $n$ points in $\R^d$ and outputs a list $L$ of $O(1/\alpha)$ vectors. Suppose that $\cX$ satisfies \cref{assump:moments} with a vector $\mu^*$ such that $\norm{\mu^*}_2 \leq R$. Then with probability at least $1 - \beta$, the list $L$ contains some $\widehat{\mu}$ with
\begin{align*}
\norm{\widehat{\mu} - \mu^*}_2 \leq O\left(\sqrt{t}\, \alpha^{-1/t}\right),
\end{align*}
as long as
\begin{align*}
n \geq \widetilde{O}\left(\frac{d\log R}{\varepsilon\,\alpha^{7-4/t}} + \frac{\log R}{\varepsilon\,\alpha^{t+4-2/t}}\right).
\end{align*}
The algorithm runs in time $(n + d^t)^{O(t)} \cdot \poly(1/\beta)$.
}
\end{theorem}

\begin{theorem}[Private list-decodable mean estimation under strong contamination]
\torestate{\label{thm:mainstrong}
Let $t \geq 2$ be even, and assume that $\alpha, \varepsilon \in (0, 1]$, $\beta \in (0, 1/2]$ and $R \geq 2$. There is an $\eps$-DP algorithm that takes as input a data set $\cX$ of $n$ points in $\R^d$ and outputs a list $L$ of $O(1/\alpha)$ vectors. Suppose that $\cX$ satisfies \cref{assump:strong} with a vector $\mu^*$ such that $\norm{\mu^*}_2 \leq R$. Then with probability at least $1 - \beta$, the list $L$ contains some $\widehat{\mu}$ with
\begin{align*}
\norm{\widehat{\mu} - \mu^*}_2 \leq O\left(\sqrt{t}\, \alpha^{-2/t}\right),
\end{align*}
as long as
\begin{align*}
n \geq \widetilde{O}\left(\frac{d\log R}{\varepsilon\,\alpha^{7-4/t}} + \frac{\log R}{\varepsilon\,\alpha^{t+4-2/t}}\right).
\end{align*}
The algorithm runs in time $(n + d^t)^{O(t)} \cdot \poly(1/\beta)$.
}
\end{theorem}
Here $\widetilde{O}$ hides factors that are polylogarithmic in $\log R$, $1/\alpha$, $1/\varepsilon$ and $1/\beta$, as well as $t$-dependent factors, with no logarithmic dependence on $d$. We provide the precise conditions in \cref{thm:privatesubspace,thm:mainprecise}. The first term comes from privately estimating a subspace through a sketch of the pseudo-moment matrix. The second term comes from aggregating with DensestBall inside this subspace, whose dimension is $O(\alpha^{-2+2/t})$. For i.i.d.\ samples and $t$ a power of two, the assumptions hold with high probability given $d^{O(t)}$ samples from distributions with certifiably bounded moments of order $10t$ (see the paragraph after \cref{assump:strong}). This $d^{O(t)}$ sample dependence already occurs in the nonprivate acquisition of empirical moment certificates. Statistical-query lower bounds provide evidence for a $d^{\Omega(t)}$ sample dependence for computationally efficient algorithms at comparable error, even for Gaussian inliers, for fixed $t$, sufficiently small $\alpha$ depending on $t$, and sufficiently large $d$ depending on these parameters \cite{diakonikolas2018list}.

We record two special cases, namely bounded covariance ($t = 2$) and Gaussian inliers ($\alpha \leq 1/2$ and $t = \Theta(\log(1/\alpha))$).

\begin{corollary}[Bounded covariance]\label{cor:ldme-boundedcov}
Assume that $\alpha, \varepsilon \in (0, 1]$, $\beta \in (0, 1/2]$ and $R \geq 2$. Let $\cD$ be a distribution on $\R^d$ with covariance at most $I_d$ and unknown mean $\mu^*$, where $\norm{\mu^*}_2 \leq R$. There is an $\eps$-DP algorithm that takes $n$ samples following the additive contamination model with distribution $\cD$ and with probability at least $1 - \beta$ outputs a list $L$ of $O(1/\alpha)$ vectors that contains some $\widehat{\mu}$ with $\norm{\widehat{\mu} - \mu^*}_2 \leq O(\alpha^{-1/2})$, as long as
\begin{align*}
n \geq \widetilde{O}\left(\frac{d}{\alpha} + \frac{d\log R}{\varepsilon\,\alpha^{5}}\right).
\end{align*}
Under the strong contamination model, the same holds with error $O(\alpha^{-1})$ as long as $n \geq \widetilde{O}\bigl(\frac{d\log d}{\alpha} + \frac{d\log R}{\varepsilon\,\alpha^5}\bigr)$. The algorithm runs in time $\poly(n, 1/\beta)$.
\end{corollary}
\begin{proof}[Proof of \cref{cor:ldme-boundedcov}]
We split the failure probability evenly between the concentration event on the uncorrupted samples and the private algorithm ($\beta/2$ each).

In the additive model, when $n \geq C(d + \log(2/\beta))/\alpha$ for a sufficiently large absolute constant $C$, \cite[Proposition~1.3]{charikar2017learning} guarantees that with probability at least $1 - \beta/2$, the $\alpha n$ inliers contain a subset $\cI'$ of size at least $\alpha n/2$ whose empirical second moment around $\mu^*$ satisfies $\frac{1}{|\cI'|}\sum_{i \in \cI'}(X_i - \mu^*)(X_i - \mu^*)^\top \preceq C_0 I_d$ for an absolute constant $C_0 \geq 2$. Keeping $\alpha n/2$ points of $\cI'$ inflates the empirical second moment by at most $|\cI'|/(\alpha n/2) \leq 2$ (to at most $2C_0 I_d$). Rescaling every input point by $1/\sqrt{C_0}$ therefore keeps $\norm{\mu^*/\sqrt{C_0}}_2 \leq R$ and gives a data set satisfying \cref{assump:moments} with $t = 2$ and inlier fraction $\alpha/2$. Running the algorithm of \cref{thm:mainadditive} with $t = 2$, inlier fraction $\alpha/2$, and failure probability $\beta/2$, and multiplying the returned list by $\sqrt{C_0}$, gives error $O(\alpha^{-1/2})$ with probability at least $1 - \beta$.

In the strong model, when $n \geq C(d\log d + \log(2/\beta))/\alpha$, \cite[Theorem~1.4]{diakonikolas2020outlier} guarantees that with probability at least $1 - \beta/2$, the uncorrupted sample $X_1^*, \dots, X_n^*$ contains a subset $J \subseteq [n]$ of size at least $(1 - \alpha/2)n$ with $\frac{1}{|J|}\sum_{i \in J}(X_i^* - \mu^*)(X_i^* - \mu^*)^\top \preceq C_0 I_d$ for an absolute constant $C_0 \geq 2$. At least $\alpha n$ clean points survive corruption, so at least $\alpha n/2$ surviving observations belong to $J$. Defining $\widetilde{X}_i^* \coloneqq X_i^*$ for $i \in J$ and $\widetilde{X}_i^* \coloneqq \mu^*$ for $i \notin J$, we have $\frac{1}{n}\sum_{i=1}^n (\widetilde{X}_i^* - \mu^*)(\widetilde{X}_i^* - \mu^*)^\top \preceq C_0 I_d$, and $\widetilde{X}_i^* = X_i$ on at least $\alpha n/2$ indices. Rescaling every input point by $\sqrt{2/C_0}$, running the algorithm of \cref{thm:mainstrong} with $t = 2$, inlier fraction $\alpha/2$, and failure probability $\beta/2$, and multiplying the returned list by $\sqrt{C_0/2}$ gives error $O(\alpha^{-1})$ with probability at least $1 - \beta$.

In both models, for $t = 2$, the second-stage term $\widetilde{O}(\log R/(\varepsilon\,\alpha^5))$ of \cref{thm:mainadditive,thm:mainstrong} is absorbed into $\widetilde{O}(d\log R/(\varepsilon\,\alpha^5))$.
\end{proof}

\begin{corollary}[Gaussian inliers]\label{cor:ldme-gaussian}
Assume that $\alpha \in (0, 1/2]$, $\varepsilon \in (0, 1]$, $\beta \in (0, 1/2]$ and $R \geq 2$, and let $\mu^* \in \R^d$, where $\norm{\mu^*}_2 \leq R$, be unknown. Suppose that $d$ is large enough as a function of $\log(1/\alpha)$. There is an $\eps$-DP algorithm that takes $n$ samples following the additive or the strong contamination model with distribution $\cN(\mu^*, I_d)$ and with probability at least $1 - \beta - 3d^{-8}$ outputs a list $L$ of $O(1/\alpha)$ vectors that contains some $\widehat{\mu}$ with $\norm{\widehat{\mu} - \mu^*}_2 \leq O(\sqrt{\log(1/\alpha)})$, as long as
\begin{align*}
n \geq \widetilde{O}\left(\frac{d^{O(\log(1/\alpha))}}{\alpha} + \frac{d\log R}{\varepsilon\,\alpha^{7}} + \frac{\log R}{\varepsilon\,\alpha^{O(\log(1/\alpha))}}\right).
\end{align*}
The algorithm runs in time $n^{O(\log(1/\alpha))} \cdot \poly(1/\beta)$, which is quasi-polynomial.
\end{corollary}
Gaussian distributions have certifiably bounded moments of every order \cite{hopkins2018mixture,kothari2018robust}, so \cref{cor:ldme-gaussian} follows by taking $t=\Theta(\log(1/\alpha)) \geq 4$ to be a power of two in \cref{thm:mainadditive,thm:mainstrong}.
The error $O(\sqrt{\log(1/\alpha)})$ in \cref{cor:ldme-gaussian} is optimal for lists of size $\poly(1/\alpha)$ \cite{diakonikolas2018list}. As for Gaussians, for $\alpha \leq 1/2$, the same choice of $t$ gives error $O(\sqrt{\log(1/\alpha)})$ for sub-Gaussian distributions. Their moments of every order are certifiably bounded, up to a factor that depends on their sub-Gaussian norm \cite[Theorem~1.6]{diakonikolas2024sos}. Therefore, the paragraph after \cref{assump:strong} applies to them after rescaling.

The error rate $\alpha^{-1/t}$ under additive contamination is optimal for every fixed $t$, by the information-theoretic lower bounds of \cite{diakonikolas2018list} (see also \cite[Proposition~5.12]{diakonikolas2023algorithmic}). In \cref{app:lowerbounds}, we show that the error rate $\alpha^{-2/t}$ under strong contamination is optimal for every fixed $t$ as well, so that the additional factor of $\alpha^{-1/t}$ is necessary, and that the linear dependence of the sample complexity on $d$ is necessary under $\eps$-DP.

\subsection{Technical overview}\label{sec:techniques}

To the best of our knowledge, there is no known differentially private algorithm---not even an \emph{information-theoretic one}---for list-decodable mean estimation with a short list of size $\mathrm{poly}(1/\alpha)$. We first design a simple, computationally efficient $\eps$-DP baseline based on subsample-and-aggregate, and then show how to improve its privacy cost to be additive and linear in the dimension $d$.

\subsubsection{An efficient baseline based on subsample-and-aggregate}\label{sec:overview-baseline}
A key respect in which list decoding differs from other private estimation tasks is
that it lacks the type of stability that private aggregation algorithms usually rely on. 
This is because a list decoder can only guarantee that some element of the output list is close to $\mu^*$ and provides no other information about the elements in the list. Consequently, typical subsample-and-aggregate approaches whose aggregators rely on a large fraction of the subsample outputs to concentrate around $\mu^*$ \cite{nissim2007smooth, tsfadia2022friendlycore, ashtiani2021private} cannot be applied directly. That said, list decoding guarantees a weaker notion of agreement across subsamples. The output list of every subsample on which the decoder succeeds contains a candidate close to $\mu^*$. Therefore, across the subsamples, these candidates are mutually close, even though the lists as a whole might be arbitrarily far apart.

Our first observation is that this weak form of stability already suffices for private aggregation. It can be viewed as the presence of a \emph{dense} region around $\mu^*$. If the list decoder achieves error $\Delta$, then the ball of radius $\Delta$ around $\mu^*$ contains at least one candidate from the list of every successful subsample. Aggregation thus reduces to privately finding a ball of radius $O(\Delta)$ that contains many candidates. This reduction ignores how the remaining candidates are arranged, and they may be arranged arbitrarily. Our second observation is that this arrangement does not matter. The simple algorithm that repeatedly finds and removes a dense ball succeeds regardless, since one of the balls it removes is always close to $\mu^*$.

    While this procedure is nonprivate, finding a dense ball privately is well understood. Ghazi, Kumar, and Manurangsi \cite{ghazi2020differentially} give an efficient $\eps$-DP algorithm for DensestBall, which we use as our aggregation subroutine. Given points in the unit ball $\B_d$ and a radius $\rho$, DensestBall returns, with probability $1 - \beta$, a ball of radius $(1+\gamma)\rho$ containing at least $N - t_{\mathrm{DB}}$ points whenever some ball of radius $\rho$ contains $N$ points, where $t_{\mathrm{DB}} = \widetilde{O}_\gamma((d/\varepsilon)\log(1/\rho))$.
    This suggests the following algorithm, which can be seen as generalizing the approach of \cite[Section 6]{kamath2019differentially} for mixtures to list decoding. We randomly split the data into $m$ subsamples and run the nonprivate decoder on every subsample. This gives $m$ lists of $S = O(1/\alpha)$ candidates, and with high probability at least $9m/10$ of them contain a candidate within distance $\Delta$ of $\mu^*$. We take the union of the lists, run DensestBall on it $2S$ times, and each time remove the candidates within distance $(1+\gamma)\Delta$\footnote{In our case we take $\gamma$ to be a sufficiently small absolute constant.} of the returned center. Replacing one input point changes the $S$ candidates of one subsample, so group privacy and composition show that privacy parameter $\varepsilon/(4S^2)$ per call suffices. As long as $t_{\mathrm{DB}} \leq 2m/5$, some returned center is within distance $O(\Delta)$ of $\mu^*$. 
    
While this is a good first algorithm, the sample complexity it incurs for privacy can be much larger than the nonprivate sample complexity. Since DensestBall runs in dimension $d$ with privacy parameter $\varepsilon/(4S^2)$, the procedure needs $m = \widetilde{\Omega}(dS^2\log R/\varepsilon) = \widetilde{\Omega}(d\log R/(\alpha^2 \varepsilon))$ successful subsamples, and each subsample must itself be large enough for the nonprivate decoder to succeed.
    For the simplest case of bounded covariance distributions, it is well understood that $O(d/\alpha)$ samples suffice for nonprivate list decoding \cite{cherapanamjeri2020list}. However, the above private mechanism will incur a sample complexity of $\widetilde{O}(d^2\log R/(\alpha^3 \varepsilon))$, which is an additional factor of at least $d$ even for constant $\alpha$ and $\varepsilon$. 
    In contrast, a one-shot information-theoretic mechanism gives private list decoding of bounded covariance distributions with $\widetilde O(d/\alpha + d\log R/(\alpha\varepsilon))$ samples, error $O(1/\sqrt{\alpha})$, and a list of size $O(1/\alpha)$ (\cref{rem:ldme-information-theoretic}).\footnote{The cost of privacy is the term depending on $\varepsilon$.} More generally, for distributions with bounded $t$-th moments, one can hope to efficiently achieve error $O(\alpha^{-1/t})$ with a list of size $O(1/\alpha)$ using $\widetilde{O}(d^{O(t)}/\mathrm{poly}(\alpha) + d\log R/(\alpha \varepsilon))$ samples. Efficient nonprivate algorithms achieve sample complexity $d^{O(t)}/\mathrm{poly}(\alpha)$ \cite{kothari2017better,raghavendra2020list,diakonikolas2022list}, and computational lower bounds \cite{diakonikolas2018list,diakonikolas2022list} suggest that this is necessary for efficient algorithms. Thus for $t \geq 4$, one might even hope that privacy comes for free, as the more dominant term is the nonprivate term.\footnote{For constant $\alpha$ and $t \geq 4$, the sample complexity is $\widetilde{O}(d^{O(t)} + d\log R/\varepsilon)$; once the nonprivate term is at least $d^2$, privacy comes for free whenever $\varepsilon \geq (\log R)/d$.} %
The baseline, however, \emph{always} incurs a privacy cost, even in this regime, because it needs $m$ times the nonprivate sample complexity, that is, $d^{O(t)}\log R/(\mathrm{poly}(\alpha)\,\varepsilon)$ samples for $t \geq 4$. The extra factor of $d$ and the multiplicative dependence on $1/\varepsilon$ both come from aggregating candidates in $\R^d$.

\subsubsection{Improving the cost of privacy}
To reduce this cost of privacy, we therefore seek a private mechanism that avoids aggregation.\footnote{We do not claim that \emph{all} aggregation methods incur a large privacy cost; we are simply not aware of one that avoids it for private list decoding.}
A starting point for us is to privatize mechanisms that are potentially one-shot and can directly output a list of vectors. However, existing nonprivate algorithms, including the ones based on sum-of-squares (SoS), are both iterative and intricate \cite{kothari2017better,raghavendra2020list, cherapanamjeri2020list,diakonikolas2022list}, making them not easily amenable to privatization. In contrast, in the identifiable setting, a one-shot SoS SDP was the key to near-optimal privacy cost \cite{hopkins2023robustness}. 
As a first step, we revisit the canonical SoS program for list-decodable mean estimation and give a simple nonprivate algorithm based on the rounding scheme of \cite{karmalkar2019list}. Our analysis is short and achieves information-theoretically optimal error for every fixed $t$.
On the other hand, even this simpler algorithm requires a \emph{data-dependent} rounding scheme that cannot be privatized directly, unlike the \emph{data-independent} rounding scheme that works for SoS SDPs in the identifiable setting. 
This is because the data set in list decoding could have multiple plausible clusters, and any reasonable approach has to maintain information about all plausible clusters simultaneously. Since our relaxation is convex, a feasible pseudodistribution can mix plausible clusters (and hence their means). Rounding by conditioning on individual data points breaks this symmetry, but its candidates are then indexed by the data. Privacy therefore requires a data-independent rounding scheme that can still give us good utility. Before we describe such a scheme, we start by describing the simpler nonprivate algorithm.

\paragraph{A simple nonprivate algorithm.}
Recall that the input is $\cX = \{X_1, \dots, X_n\} \subseteq \R^d$, where an unknown subset $\cI$ of $\alpha n$ inliers has certifiably bounded $t$-th moments around $\mu^*$. The canonical SoS relaxation $\cA$ (\eqref{eqn:np-system} in \cref{sec:nonprivateld}) uses Boolean selectors $w = (w_1, \dots, w_n)$ selecting $\alpha n$ points whose empirical mean $\mu = \frac{1}{\alpha n}\sum_{i=1}^n w_i X_i$ satisfies a degree-$t$ SoS $t$-th moment bound; every integral solution $(w^*, \mu^*)$ identifies a \emph{plausible mean} $\mu^*$. %
Our nonprivate algorithm (\cref{alg:nonprivateld}) solves this relaxation once by minimizing $\norm{\pE[w]}_2^2$ over all feasible degree-$O(t)$ pseudoexpectations. It then applies the rounding scheme of \cite{karmalkar2019list}, repeating $O(1/\alpha)$ times the step of drawing $i \in [n]$ with probability $\pE[w_i]/(\alpha n)$ and outputting the conditioned mean $\pE[w_i \mu]/\pE[w_i]$.
With probability $99/100$, the output list contains a vector within distance $O(\sqrt{t}\,\alpha^{-1/t})$ of $\mu^*$, which is optimal for every fixed $t$. The objective in the first step is what makes this rounding work. Since $\cA$ can have many integral solutions, a pseudodistribution only satisfying $\cA$ may put all of its mass on a cluster planted by the outliers and ignore the inliers. Minimizing $\norm{\pE[w]}_2^2$, a convex proxy for maximizing the entropy of the pseudodistribution \cite{hopkins2017efficient, raghavendra2020list}, rules this out by spreading out the mass of the pseudodistribution over \emph{all} integral solutions, in the sense that $\pE[\frac{1}{\alpha n}\sum_{i=1}^n w_i w^*_i] \geq \alpha$ for every integral solution $(w^*, \mu^*)$ \cite{raghavendra2020list}. 

Compared with previous approaches to privatizing SoS SDPs \cite{hopkins2022efficient,hopkins2023robustness}, two features of list decoding are new. There are now many answers to output, and a feasible pseudoexpectation is no longer enough, because we also need an entropy-maximizing one in the above sense.

\paragraph{The failure of the sum-of-squares exponential mechanism.}
The first feature already breaks the sum-of-squares exponential mechanism, which gives efficient $\eps$-DP estimators in the identifiable setting \cite{hopkins2022efficient,hopkins2023robustness}. For list decoding, the natural score based on the inverse sensitivity mechanism \cite{asi2020instance,asi2023robustness} as instantiated in \cite{hopkins2023robustness} counts how many input points have to be changed before a candidate $\theta$ becomes a plausible mean. %
This score is zero at every plausible mean. When the plausible means are far apart, the sublevel sets of this score are unions of up to $1/\alpha$ disjoint regions, whereas the samplers of \cite{hopkins2023robustness}, which rely on volume estimation and uniform sampling, need convex sublevel sets. Moreover, the convex relaxation used by \cite{hopkins2023robustness} only asks for a pseudoexpectation satisfying $\cA$ with $\pE[\mu]$ close to $\theta$. While the sublevel sets are convex in this case, there is still an issue. A pseudodistribution can mix plausible clusters, so the relaxed score is also zero at averages of plausible means, and the output may lie between clusters.

Furthermore, we cannot release what our rounding uses, namely $\pE[w]$ and $\pE[\mu w^\top]$. Changing $\alpha n$ points can plant a new plausible mean and remove $\mu^*$, so a score based on the inverse sensitivity mechanism for list decoding can only range between $0$ and $\alpha n$. Since the volume argument in the standard analysis of the exponential mechanism requires about $\log(R)/\varepsilon$ points per released dimension, we can only release objects of dimension $O(\varepsilon\alpha n/\log R)$, far fewer than $(d+1)n$, the size of $\pE[w]$ and $\pE[\mu w^\top]$. Releasing a subset of the columns chosen randomly does not help either, since the guarantee of the mechanism concerns a data set that may differ from the input in every point indexed by those columns.

In private graphon estimation, \cite{chen2024private} face a similar multimodality caused by permutation symmetry, and handle this multimodality by brute force over a discretized parameter space. In our case, however, brute force would take time exponential in $d$. We therefore seek a polynomial readout of the pseudodistribution that is not indexed by data points but still retains information about all plausible means.

\paragraph{Localizing all plausible means.}
Our main structural result is that the pseudo-moment matrix $\pE[\mu\mu^\top]$ is such a readout. For every pseudoexpectation that approximately maximizes entropy, the span of the top $\mathrm{poly}(1/\alpha)$ eigenvectors of $\pE[\mu\mu^\top]$ contains every plausible mean simultaneously, up to the optimal error.

\begin{lemma}[Localization in a low-dimensional subspace, informal]\label{lem:overview-subspace}
Let $\pE$ be a pseudoexpectation of degree $O(t)$ satisfying $\cA$ that approximately minimizes $\norm{\pE[w]}_2^2$, and let $\Pi$ be the orthogonal projector onto the top-$r$ eigenspace of $\pE[\mu\mu^\top]$, where $r = O(\alpha^{-2+2/t})$. Then every plausible mean $\mu^*$ satisfies
\begin{align*}
\norm{(I - \Pi)\mu^*}_2 \leq O\left(\sqrt{t}\,\alpha^{-1/t}\right).
\end{align*}
\end{lemma}
\begin{remark}
Such a statement need not be true a priori, especially in the presence of an overwhelming fraction of outliers. The outliers are arbitrary and can occupy all $d$ dimensions, and the relaxation is free to mix exponentially many subsets of the data. 
The entropy maximization step in fact deliberately spreads the pseudodistribution over all of them. 
\end{remark}
Our analysis proceeds by decomposing the component of $\mu^*$ outside the subspace into a bias term and a variance term. Since an approximately maximum-entropy pseudodistribution has overlap $\Omega(\alpha)$ with every integral solution, the moment constraints bound the bias term by $O(t\,\alpha^{-2/t})$, the square of the target error. The variance term is $O(1/\alpha)$ times the $(r+1)$-th eigenvalue of $\pE[\mu\mu^\top]$, and we bound it by showing that $\pE[\mu\mu^\top]$ is \emph{always} approximately low rank. Since $\mu$ is the average of the selected points, $\pE[\mu\mu^\top] = \frac{1}{\alpha^2 n^2}\, X\, \pE[ww^\top] X^\top$, where $X \in \R^{d \times n}$ has the data points as its columns. %
After normalizing by its row sums, the pseudo-weight matrix $\pE[ww^\top]$ has eigenvalues in $[0,1]$ that sum to at most $1/\alpha$. Therefore, only $O(1/\alpha)$ of its eigenvalues exceed $1/2$. The data matrix $X$ could still stretch the remaining eigenvalues in every direction. %
However, because we have the bounded covariance constraint, we can rule this out. Points that are selected together have bounded variance, so the remaining eigenvalues contribute a PSD matrix of trace $O(1/\alpha)$, \emph{independently} of $d$ and $R$. This allows us to show that the variance term is at most of the order of the bias.

Low-dimensional subspaces have appeared in list decoding before, but as the outcome of iterative procedures. The filtering algorithm of \cite{diakonikolas2021list} reweights the data until the weighted covariance only has $O(1/\alpha)$ large eigenvalues, and the descent method of \cite{cherapanamjeri2020list} recomputes such an eigenspace at every iterate. Both algorithms are tailored for the special case of bounded covariance distributions. The subspace used in high-accuracy list decoding of \cite{chen2025high}, for independent Gaussian inliers, is local because it requires $\norm{\mu}_2 = O(\sqrt{\log(1/\alpha)})$, which they obtain by recentering at the outputs of a coarse list decoder. Under privacy, recentering would itself require private list decoding. In contrast, \cref{lem:overview-subspace} reads off a global subspace directly. %
Since our analysis only uses certified moment bounds, it also applies under strong contamination, where already at the population level high-accuracy list decoding as in \cite{chen2025high} is impossible unless the list size is exponential in $d$ (\cref{rem:ldme-strong-highaccuracy}).

Now that we have a strong structural result, a natural algorithm is to privately output the subspace and then run subsample-and-aggregate in this low-dimensional subspace. This second step is now much more sample efficient, since the privacy cost of DensestBall no longer grows with the dimension $d$. %
Assuming that we can read off $\pE[\mu \mu^\top]$ privately, we obtain an algorithm that uses about $d^2$ samples for the privacy cost, and this cost now adds to the nonprivate sample complexity, whereas in our baseline algorithm the privacy cost multiplied the nonprivate cost. %
Thus, for fixed $\alpha$ and $\varepsilon = \Omega((\log R)/d)$, privacy comes for free once the nonprivate sample complexity dominates $d^2\log R/\varepsilon$ (for instance, from $t \geq 6$ onwards under the typical $d^{\Omega(t)}$ computational sample complexity, and in particular for Gaussian distributions, for which we take $t = O(\log(1/\alpha))$). While this still does not give a privacy cost linear in $d$ for bounded covariance distributions, we will get there after discussing how to efficiently obtain a privatized version of our pseudo-moment matrix.

\paragraph{Efficiently privatizing the pseudo-moment matrix.}
For privacy reasons, we consider a slightly modified program, for which \cref{lem:overview-subspace} continues to hold (\cref{lem:subspace}). For a level $k \in [\alpha n]$\footnote{Here $k$ is the number of data points selected from the data set.}, our modified program $\cA_{\cX,k}$ replaces the constraint $\mu = \frac{1}{\alpha n}\sum_{i=1}^n w_i X_i$ in $\cA$ by auxiliary points $Y_1, \dots, Y_n$ with $w_i(X_i - Y_i) = 0$, imposes the moment constraints on the $Y_i$ around $\mu$, and requires that $\alpha n \geq \sum_{i=1}^n w_i \geq k$. 
So far, we have dealt with the first feature, since $\pE[\mu\mu^\top]$ is a readout that is not indexed by data points and still retains information about all plausible means. %
The second feature of having to deal with entropy-regularized convex relaxations still remains. For a candidate $\theta \in \bbS^d$, the score of \cite{hopkins2023robustness} counts how many input points must be changed before some feasible pseudoexpectation has $\pE[\mu\mu^\top]$ within a small tolerance $\eta$ of $\theta$. This score only certifies feasibility, which is not enough here. Instead, we start with a slight modification of their score that will motivate our final score. To favor well-spread pseudoexpectations, we can add the entropy objective as a regularizer to their score and trade it off against the number of changed points by setting
\begin{align*}
\cS^{\mathrm{reg}}_{\cX}(\theta) = \min_{T \geq 0} \left( T + \min\left\{ \lambda \cdot \norm{\pE[w]}_2^2 : \pE \models \cA_{\cX, \alpha n - T},\ \norm{\pE[\mu\mu^\top] - \theta}_F \leq \eta \right\} \right),
\end{align*}
for some appropriately chosen $\lambda > 0$.

For each fixed $T$, the inner minimum is a convex function of $\theta$. The outer minimum over $T$, however, is a minimum of convex functions, and in general it need not be quasi-convex. In particular, its sublevel sets are unions of convex sets and hence need not be convex themselves. The sampler of \cite{hopkins2023robustness} requires convex sublevel sets. The way in which we get around this issue is to stop optimizing over the number of changed points inside the score. Instead, we keep one score per level $k \in [\alpha n]$,
\begin{align*}
\cS_{\cX,k}(\theta) = \max\left\{ k - \lambda \cdot \norm{\pE[w]}_2^2 : \pE \models \cA_{\cX,k},\ \norm{\pE[\mu\mu^\top] - \theta}_F \leq \eta \right\},
\end{align*}
which is $\alpha n$ minus the regularized objective above with the number of changed points fixed to $\alpha n - k$. For a fixed level, this score is concave in $\theta$, so its superlevel sets are convex.\footnote{In the formal definition (\cref{def:score}), we handle infeasibility by taking the maximum of this score with $-2/\varepsilon$ so that every score has a bounded range. Taking the maximum with a constant breaks concavity, but every superlevel set remains convex, so the resulting score is quasi-concave. Convexity of the superlevel sets is all that the convex-body sampler of \cite{hopkins2023robustness} requires.} No single level has bounded sensitivity, since on worst-case inputs the program can be feasible at level $k$ for one data set and infeasible for a neighboring one. However, zeroing out the selector of the changed point turns a witness at level $k$ for $\cX$ into a witness at level $k-1$ for the neighboring data set $\cX'$, with the same pseudo-moment matrix and no larger $\norm{\pE[w]}_2^2$. Therefore we get the one-sided level-wise sensitivity bound
\begin{align*}
\cS_{\cX,k}(\theta) \leq \cS_{\cX',k-1}(\theta) + 1.
\end{align*}

In terms of exponential weights, we have $e^{\varepsilon \cS_{\cX,k}(\theta)/2} \leq e^{\varepsilon/2} \cdot e^{\varepsilon \cS_{\cX',k-1}(\theta)/2}$. While this inequality alone does not yet give us privacy, summing over all levels does. Accordingly, we sample $\theta$ from the density proportional to the mixture
\begin{align*}
P_{\cX}(\theta) = \sum_{k \leq \alpha n} \exp\left(\frac{\varepsilon}{2}\, \cS_{\cX,k}(\theta)\right),
\end{align*}
where we set $\cS_{\cX,k} \equiv k$ for $k \leq 0$. Summing the inequality above over all levels then gives $P_{\cX}(\theta) \leq e^{\varepsilon/2} P_{\cX'}(\theta)$ for every $\theta$. Swapping $\cX$ and $\cX'$ proves that the mechanism is $\varepsilon$-DP. Moreover, $P_{\cX}$ is a mixture of components whose scores have convex superlevel sets, so we can sample each component efficiently and pick the component using the volume estimation algorithms of \cite{hopkins2023robustness}.

\begin{remark}[On the score formulation]
A natural way around using the above mixture formulation is to drop the minimum cardinality constraint and modify the objective instead, as in the private algorithms for mixture models of \cite{chen2023private}. Unfortunately, we cannot do this in our case. The minimum cardinality constraint is crucial for the proof of \cref{lem:overview-subspace}, and is critical in making $\pE[\mu\mu^\top]$ approximately low rank. %
We emphasize that this requirement arises solely from our subspace argument for privacy. The nonprivate argument can proceed even without this requirement.
\end{remark}

For utility, we show that a score within $O(\alpha^3 n)$ of the maximum implies overlap with every plausible cluster, and derive the localization of \cref{lem:overview-subspace} from there (\cref{sec:utility}). Now that we can efficiently sample from this distribution, we turn to a sample complexity that is linear in $d$, matching the information-theoretic rate in its dependence on $d$.

\paragraph{A privacy cost linear in $d$ via sketching.}
The structural argument also bounds the nuclear tail of every feasible pseudo-moment matrix $M=\pE[\mu\mu^\top]$. At every level $k\geq 9\alpha n/10$, we have $\norm{M-M_s}_*=O(1/\alpha)$ for $s=\Omega(1/\alpha)$, independently of $d$ and $R$ (\cref{lem:nucleartail}). We can therefore apply the sketch-and-decode construction of \cref{sec:overview}, running the mixture above with candidates $\theta\approx\scrA(M)$ for a public random-sign map. Since $\scrA$ is linear, every per-level score still has convex superlevel sets. Moreover, zeroing out the selector of the changed point leaves the pseudo-moment matrix $M$ unchanged, and hence also its sketch. Therefore, the level-wise privacy argument above continues to hold.

We choose $r_0=\Theta(\alpha^{-4+4/t})$ and sketch tolerance $\eta=\Theta(t\alpha^{1-2/t})$. Uniform stable recovery then bounds the nuclear-norm decoder's Frobenius error by $O(\eta+1/(\alpha\sqrt{r_0}))=O(t\alpha^{1-2/t})$. This accuracy suffices for its top-$r$ eigenspace to retain the localization error $O(\sqrt{t}\,\alpha^{-1/t})$. We give the parameter calculation and subspace guarantee in \cref{sec:rip,thm:privatesubspace}.

The sketch dimension is $p=O(d\alpha^{-4+4/t}+\log(1/\beta))$. With score gap $\Theta(\alpha^3n)$, the mixture volume bound (\cref{lem:badpoints}) gives first-stage sample complexity $\widetilde{O}(d\log R/(\varepsilon\alpha^{7-4/t}))$. %
For bounded covariance, the total privacy cost is $\widetilde{O}(d\log R/(\varepsilon\alpha^5))$, improving on the baseline $\widetilde{O}(d^2\log R/(\varepsilon\alpha^3))$ when $d\gg\alpha^{-2}$ (\cref{cor:ldme-boundedcov,cor:baseline}), the typical regime of interest in list decoding. %
For $R$ sufficiently larger than the target error and $d\gtrsim\log(1/\alpha)$, the packing bound matches the linear dependence on $d$ and $1/\varepsilon$, which leaves a factor of $\alpha^{-4}$ gap for bounded covariance (and $\alpha^{-6+4/t}$ for general $t$) up to logarithmic factors (\cref{prop:packinglb}).

\paragraph{Organization of the proofs.} We discuss related work in \cref{sec:ldme-related-work}. In \cref{sec:nonprivateld}, we give the optimal nonprivate list decoder that our second stage runs on every subsample. In \cref{sec:privatesubspace}, we describe and analyze our private subspace estimator under additive contamination, and in \cref{sec:strong} we explain the changes for strong contamination. In \cref{sec:aggregation}, we project the data onto the released subspace and output a list using subsample-and-aggregate with DensestBall, which proves \cref{thm:mainadditive,thm:mainstrong}. In \cref{sec:efficient-sampling}, we explain how to sample efficiently from our leveled mixture mechanism using the convex volume estimation and sampling tools of \cite{hopkins2023robustness}. We present the deferred proofs in \cref{sec:ldme-deferred}. There, we also prove our lower bounds (\cref{app:lowerbounds}).

\subsection{Related work}
\label{sec:ldme-related-work}

The closest private estimation literature studies learning Gaussian mixture models, where samples from a component of weight at least $\alpha$ play the role of inliers. Below, $\xi$ denotes total variation (TV) accuracy and $\delta$ denotes the additive privacy parameter in $(\varepsilon,\delta)$-DP. Existing private mixture-learning work falls into two branches, both under $(\varepsilon,\delta)$-DP, namely TV density estimation without separation (which either uses exponential-size lists or is not polynomial-time) and efficient parameter recovery (which requires component separation and uncorrupted mixture samples).

\paragraph{Private list decoding for axis-aligned mixtures.}
Aden-Ali, Ashtiani, and Liaw~\cite{aden2021privately} reduce private mixture density estimation to private list decoding and learn unbounded axis-aligned Gaussian mixtures without separation. For $k$ identity-covariance components, they achieve TV error $\xi$ with
$\widetilde{O}(kd/\xi^2+kd\log(1/\delta)/(\varepsilon\xi))$ samples.
Their underlying identity-covariance Gaussian list decoder, with inlier mass $\alpha$, uses
$O(d\log(d/(\beta\delta))/(\alpha\varepsilon))$ samples and returns
$(O(d/(\alpha\xi)))^d$ candidate distributions~\cite[Corollary~E.2]{aden2021privately}.
This $(\varepsilon,\delta)$-DP list decoder applies to independent samples from a contaminated mixture, and its exponential list size and TV objective differ from our $O(1/\alpha)$-size Euclidean mean list.

\paragraph{Unrestricted Gaussian mixtures and private aggregation of lists.}
Afzali, Ashtiani, and Liaw~\cite{afzali2024mixtures} show that mixtures of $k$ Gaussians in $\R^d$ are learnable to TV error $\xi$ under $(\varepsilon,\delta)$-DP with a polynomial number of samples, without any separation or parameter bounds. Their algorithm runs a nonprivate list learner on disjoint batches of samples and aggregates the resulting lists with a private common-member selector. The selector scores each point of a locally small cover by the number of lists containing a nearby candidate, so replacing one batch changes every score by at most one, and private selection then releases a high-scoring candidate. The selector only needs each successful list to contain some candidate near the target, which is exactly the structure that list decoding guarantees. However, the construction is information-theoretic and does not give a finite-time algorithm.

Their subsequent work~\cite{afzali2025agnostic} extends this approach to the agnostic setting through \emph{list global stability}, a stronger property that requires a fixed candidate to recur in the lists with high probability. At constant confidence, their algorithm uses $\widetilde{O}(k^2d^4\log(1/\delta)/(\varepsilon\xi^2))$ samples and achieves TV error at most $21\,\mathrm{OPT}+\xi$, where $\mathrm{OPT}$ is the TV distance to the nearest $k$-component mixture. In the uncorrupted setting, Ashtiani, Majid, and Narayanan~\cite{ashtiani2024sample} improve the sample complexity of $(\varepsilon,\delta)$-DP density estimation for arbitrary $k$-component Gaussian mixtures (to roughly $\widetilde{O}(kd^2 + k^{1.5}d^{1.75} + k^2 d)$ in $k$ and $d$). All three constructions are information-theoretic and output a single distribution in TV under $(\varepsilon,\delta)$-DP rather than an efficient short list of means under $\varepsilon$-DP. Our aggregation step rests on the same principle of agreement across lists, but uses the efficient DensestBall algorithm~\cite{ghazi2020differentially} repeatedly so that the returned short list covers the target mean even in the presence of spurious dense regions.

\paragraph{Efficient private parameter recovery for mixtures.}
Kamath, Sheffet, Singhal, and Ullman~\cite{kamath2019differentially} give $(\varepsilon,\delta)$-DP algorithms for separated Gaussian mixtures. For balanced spherical components, they require a separation of $\widetilde{\Omega}(\sqrt{k})$. Chen et al.~\cite{chen2023private} handle uniform identity-covariance Gaussian mixtures at separation $C\sqrt{t}\,k^{1/t}$, using $k^{O(1)}d^{O(t)}$ samples and time $(nd)^{O(t)}$, without a mean-radius bound under $(\varepsilon,\delta)$-DP.
Arbas, Ashtiani, and Liaw~\cite{arbas2023polynomial} give a general $(\varepsilon,\delta)$-DP reduction from nonprivate parameter estimation with polynomial overhead. %
However, none of these techniques apply directly to private list-decodable mean estimation because we do not assume separation and the adversary may corrupt a majority of the samples.

\subsection{Optimal nonprivate list-decodable mean estimation}\label{sec:nonprivateld}
In this subsection, we present a simple nonprivate list decoding algorithm that achieves the optimal error rates under \cref{assump:moments,assump:strong}. In the second stage of our private algorithm, we run this decoder on each subsample after projecting onto the private subspace.

To handle additive contamination, strong contamination, and projected subsamples in a single framework, we parameterize our nonprivate decoder by an arbitrary moment scale $M > 0$.

\begin{definition}[Moment certificate]\label{def:momentcertificate}
Let $t \geq 2$ be even, and let $M > 0$. A finite set of points $\{z_i\}_{i \in I} \subseteq \R^q$ has a \emph{degree-$t$ moment certificate of scale $M$ around $\vartheta \in \R^q$} if
\begin{align}\label{eqn:momentcertificate}
\sststile{t}{v} \left\{ \frac{1}{|I|} \sum_{i \in I} \iprod{z_i - \vartheta, v}^t \leq M^t \norm{v}_2^t \right\}.
\end{align}
\end{definition}

Under \cref{assump:moments}, the inliers have a degree-$t$ moment certificate of scale $\sqrt{t}$ around $\mu^*$; under \cref{assump:strong}, \eqref{eqn:strong-inlier-moments} gives scale $\sqrt{t}\,\alpha^{-1/t}$ around $\mu^*$. For our nonprivate decoder, let $w_i^* \in \{0,1\}$ indicate membership in the inlier set $\cI$ of size $\alpha n$, and suppose that $\{X_i\}_{i \in \cI}$ has a degree-$t$ moment certificate of scale $M$ around its empirical mean $\mu^* = \frac{1}{\alpha n}\sum_{i \in \cI} X_i$, that is,
\begin{align}\label{eqn:np-certificate}
\sststile{t}{v} \left\{ \frac{1}{\alpha n}\sum_{i=1}^n w_i^* \iprod{X_i - \mu^*, v}^t \leq M^t \norm{v}_2^t \right\}.
\end{align}
(When a moment certificate of scale $M$ holds around a different target mean $\mu_0$, recentering at the empirical mean $\mu^*$ at most doubles the scale to $2M$ and shifts the target by at most $M$, as in the proof of \cref{cor:np-strong}.)

To find a candidate list, we relax the search for an $\alpha n$-sized subset with bounded $t$-th moments using the polynomial system $\cA$ in indeterminates $w = (w_1, \dots, w_n)$ and $\mu$, defined by
\begin{align}\label{eqn:np-system}
\cA \coloneqq \left\{
\begin{array}{l}
\forall i \in [n]: w_i^2 = w_i \\
\frac{1}{n}\sum_{i=1}^n w_i = \alpha \\
\mu = \frac{1}{\alpha n}\sum_{i=1}^n w_i X_i \\
\forall v \in \R^d: \frac{1}{\alpha n}\sum_{i=1}^n w_i \iprod{X_i - \mu, v}^t \leq M^t \norm{v}_2^t
\end{array}
\right\}.
\end{align}
As in \cref{sec:privatesubspace}, the $t$-th moment constraint in \eqref{eqn:np-system} requires a degree-$t$ sum-of-squares proof in the indeterminate $v$, imposed via the standard auxiliary-variable encoding of \cite[Section~4, Eq.~(4.2) and Fact~4.2]{kothari2017outlier} (see also \cite[Appendix~A.2, Facts~39--40]{diakonikolas2022robust}). This encoding allows us to substitute polynomial expressions such as $v = \mu - \mu^*$ in \cref{lem:np-moment} and produces a semidefinite program of size $(nd)^{O(t)}$, giving the running time in \cref{thm:nonprivateld}. Because the inliers satisfy \eqref{eqn:np-certificate} around their empirical mean $\mu^*$, the true assignment $(w^*, \mu^*)$ is a feasible solution to $\cA$.

\begin{algorithmbox}[Nonprivate list decoding]\label{alg:nonprivateld}
\textbf{Input:} a data set $\cX = \{X_1, \dots, X_n\} \subseteq \R^d$, an inlier fraction $\alpha$, an even integer $t$, a moment scale $M > 0$, and a list size $S_0 = \Theta(1/\alpha)$ (chosen as a sufficiently large constant multiple of $1/\alpha$).
\begin{enumerate}
\item Find a pseudoexpectation $\pE$ of degree $O(t)$ satisfying $\cA$ (with moment scale $M$) that minimizes $\norm{\pE[w]}_2^2$.
\item Let $\cL = \emptyset$, and let $\cD_\mathrm{LD}$ be the distribution over $[n]$ with $\cD_\mathrm{LD}(i) = \pE[w_i]/(\alpha n)$. Repeat $S_0$ times: draw $i \sim \cD_\mathrm{LD}$, and add $\widehat{\mu}_i \coloneqq \pE[w_i \mu]/\pE[w_i]$ to $\cL$. Output $\cL$.
\end{enumerate}
\end{algorithmbox}

Minimizing $\norm{\pE[w]}_2^2$ makes the pseudodistribution ``high entropy'', so that it does not collapse to a cluster of outliers that also satisfies $\cA$. For such a pseudoexpectation,
\begin{align*}
\pE\left[\frac{1}{\alpha n}\sum_{i=1}^n w_i w_i^*\right] \geq \alpha,
\end{align*}
a fact from \cite{yaudefenses, raghavendra2020list} that we prove at the end of this subsection (\cref{lem:np-correlation}). This bound says that \emph{on average}, the overlap of the pseudodistribution with the inliers is at least $\alpha$. In our second step we round by conditioning the pseudodistribution on $w_i = 1$ for a random index $i$.

\begin{theorem}[Optimal nonprivate list decoding]\label{thm:nonprivateld}
Let $t \geq 2$ be even and $M > 0$, and suppose that the inliers satisfy the moment certificate \eqref{eqn:np-certificate} of scale $M$ around their empirical mean $\mu^*$. Then with probability at least $99/100$, the list $\cL$ of $O(1/\alpha)$ vectors output by \cref{alg:nonprivateld} (run with moment scale $M$) contains some $\widehat{\mu}$ with
\begin{align*}
\norm{\widehat{\mu} - \mu^*}_2 \lesssim M\, \alpha^{-1/t}.
\end{align*}
In particular, taking $M = \sqrt{t}$ gives $\norm{\widehat{\mu} - \mu^*}_2 \lesssim \sqrt{t}\,\alpha^{-1/t}$.
The algorithm runs in time $(nd)^{O(t)}$.
\end{theorem}

\begin{proof}
Since $w_i^2 = w_i$ and $\frac{1}{n}\sum_{i=1}^n w_i = \alpha$, we have $\pE[w_i] = \pE[w_i^2] \geq 0$ for every $i \in [n]$ and $\sum_{i=1}^n \pE[w_i] = \alpha n$. Thus $\cD_\mathrm{LD}$ is a valid probability distribution over $[n]$, and every index $i$ in its support satisfies $\pE[w_i] > 0$. For $i$ with $\pE[w_i] > 0$, let $\pE_i[p] \coloneqq \pE[w_i p]/\pE[w_i]$ denote the pseudoexpectation conditioned on $w_i = 1$, for polynomials $p$ of degree at most $2$ less than the degree of $\pE$. Since $w_i^2 = w_i$, the variable $w_i$ is equal to the square $w_i^2$. Since moreover $\pE[w_i] > 0$, $\pE_i$ is a valid pseudoexpectation by reweighting (\cref{fact:reweighting}). We now define the conditional mean $\widehat{\mu}_i = \pE_i[\mu]$. We first show that it suffices to prove
\begin{align}\label{eqn:np-goal}
\E_{i \sim \cD_\mathrm{LD}}\left[\norm{\widehat{\mu}_i - \mu^*}_2 \;\middle|\; i \in \cI\right] \lesssim M\,\alpha^{-1/t}.
\end{align}
Indeed, if this conditional expectation is at most $C_1 M\alpha^{-1/t}$, then Markov's inequality gives
\begin{align*}
\Pr_{i \sim \cD_\mathrm{LD}}\left[\norm{\widehat{\mu}_i - \mu^*}_2 \leq 2C_1 M\,\alpha^{-1/t} \;\middle|\; i \in \cI\right] \geq \frac{1}{2}.
\end{align*}
By \cref{lem:np-correlation}, $\Pr_{i \sim \cD_\mathrm{LD}}[i \in \cI] = \pE\left[\frac{1}{\alpha n}\sum_{i=1}^n w_i w_i^*\right] \geq \alpha$, so the law of total probability gives $\Pr_{i \sim \cD_\mathrm{LD}}\left[\norm{\widehat{\mu}_i - \mu^*}_2 \leq 2C_1 M\,\alpha^{-1/t}\right] \geq \alpha/2$. Hence all $S_0 = C_0/\alpha$ independent draws fail with probability at most $(1 - \alpha/2)^{C_0/\alpha} \leq e^{-C_0/2} \leq 1/100$ for a sufficiently large absolute constant $C_0$, so with probability at least $99/100$ some $\widehat{\mu}_i \in \cL$ satisfies $\norm{\widehat{\mu}_i - \mu^*}_2 \lesssim M\,\alpha^{-1/t}$.

It remains to prove \eqref{eqn:np-goal}. By Jensen's inequality, and by its pseudoexpectation version $\norm{\pE_i[\mu - \mu^*]}_2^t \leq \pE_i\left[\norm{\mu - \mu^*}_2^t\right]$, which follows from pseudoexpectation Cauchy--Schwarz (\cref{fact:pE-CS}) and \Hoelder (\cref{fact:pE-holder}), we have
\begin{align*}
\E_{i \sim \cD_\mathrm{LD}}\left[\norm{\widehat{\mu}_i - \mu^*}_2 \;\middle|\; i \in \cI\right]^t
&\leq \E_{i \sim \cD_\mathrm{LD}}\left[\norm{\pE_i[\mu - \mu^*]}_2^t \;\middle|\; i \in \cI\right]
\leq \E_{i \sim \cD_\mathrm{LD}}\left[\pE_i\left[\norm{\mu - \mu^*}_2^t\right] \;\middle|\; i \in \cI\right] \\
&= \sum_{i \in \cI : \pE[w_i] > 0} \frac{\pE[w_i]/(\alpha n)}{\sum_{j \in \cI} \pE[w_j]/(\alpha n)} \cdot \frac{\pE\left[w_i\norm{\mu - \mu^*}_2^t\right]}{\pE[w_i]} \\
&= \frac{1}{\pE\left[\frac{1}{\alpha n}\sum_{i=1}^n w_i w_i^*\right]} \cdot \pE\left[\frac{1}{\alpha n}\sum_{i=1}^n w_i w_i^* \norm{\mu - \mu^*}_2^t\right],
\end{align*}
where the last equality uses that $\pE[w_i\norm{\mu - \mu^*}_2^t] = 0$ whenever $\pE[w_i] = 0$ (by $w_i = w_i^2$ and pseudoexpectation Cauchy--Schwarz, \cref{fact:pE-CS}). Taking $t$-th roots and applying \cref{lem:np-moment} to the second factor and $\pE\left[\frac{1}{\alpha n}\sum_{i=1}^n w_i w_i^*\right] \geq \alpha$ (\cref{lem:np-correlation}) to the first factor gives \eqref{eqn:np-goal}.
\end{proof}
Notably, our SoS analysis achieves the optimal exponent $\alpha^{-1/t}$ using only $t$-th moments (with list size $O(1/\alpha)$). In contrast, prior higher-moment SoS and filtering algorithms lose a constant factor in the exponent of $1/\alpha$ for fixed $t$. For example, the algorithms of Kothari, Steinhardt, and Steurer~\cite{kothari2018robust} and Diakonikolas et al.~\cite{diakonikolas2024sos} require $2t$-th moment bounds to achieve error $\alpha^{-1/t}$ (getting $\alpha^{-2/t}$ under $t$-th moments), while Diakonikolas and Kane~\cite[Section~6.4]{diakonikolas2023algorithmic} obtain $\alpha^{-6/t}$ and Diakonikolas et al.~\cite{diakonikolas2022list} obtain $\alpha^{-O(1)/t}$.

\begin{lemma}[Moment bound]\label{lem:np-moment}
Every pseudoexpectation $\pE$ of degree $O(t)$ satisfying $\cA$ (with moment scale $M > 0$) satisfies
\begin{align*}
\pE\left[\frac{1}{\alpha n}\sum_{i=1}^n w_i w_i^* \cdot \norm{\mu - \mu^*}_2^t\right]^{1/t} \lesssim M.
\end{align*}
\end{lemma}
\begin{proof}
Since $\norm{\mu - \mu^*}_2^2 = \iprod{\mu - X_i, \mu - \mu^*} + \iprod{X_i - \mu^*, \mu - \mu^*}$ for every $i \in [n]$, we have
\begin{align*}
&\cA \sststile{O(t)}{w, \mu} \frac{1}{\alpha n}\sum_{i=1}^n w_i w_i^* \cdot \norm{\mu - \mu^*}_2^{2t} \\
&\qquad = \frac{1}{\alpha n}\sum_{i=1}^n w_i w_i^* \left(\iprod{\mu - X_i, \mu - \mu^*} + \iprod{X_i - \mu^*, \mu - \mu^*}\right)^t \\
&\qquad \leq 2^{t-1}\left(\frac{1}{\alpha n}\sum_{i=1}^n w_i w_i^* \iprod{\mu - X_i, \mu - \mu^*}^t + \frac{1}{\alpha n}\sum_{i=1}^n w_i w_i^* \iprod{X_i - \mu^*, \mu - \mu^*}^t\right) \\
&\qquad \leq 2^{t-1}\left(\frac{1}{\alpha n}\sum_{i=1}^n w_i \iprod{\mu - X_i, \mu - \mu^*}^t + \frac{1}{\alpha n}\sum_{i=1}^n w_i^* \iprod{X_i - \mu^*, \mu - \mu^*}^t\right) \\
&\qquad \leq (2M)^t \cdot \norm{\mu - \mu^*}_2^t,
\end{align*}
where we used the SoS triangle inequality, the facts that $w_i \leq 1$ and $w_i^* \leq 1$ in SoS, and the encoded moment constraint of $\cA$ together with the moment certificate \eqref{eqn:np-certificate} of the inliers, both substituted at $v = \mu - \mu^*$.

Since $\frac{1}{\alpha n}\sum_{i=1}^n w_i w_i^* = \frac{1}{\alpha n}\sum_{i=1}^n (w_i w_i^*)^2$ is a sum of squares under $\cA$, we can multiply both sides of the derivation above by $\frac{1}{\alpha n}\sum_{i=1}^n w_i w_i^*$ to obtain
\begin{align*}
\cA \sststile{O(t)}{w, \mu} \left(\frac{1}{\alpha n}\sum_{i=1}^n w_i w_i^* \cdot \norm{\mu - \mu^*}_2^t\right)^2 \leq (2M)^t \left(\frac{1}{\alpha n}\sum_{i=1}^n w_i w_i^* \cdot \norm{\mu - \mu^*}_2^t\right).
\end{align*}
Applying pseudoexpectation Cauchy--Schwarz (\cref{fact:pE-CS}) to the polynomial $\frac{1}{\alpha n}\sum_{i=1}^n w_i w_i^* \cdot \norm{\mu - \mu^*}_2^t$ and taking pseudoexpectations gives
\begin{align*}
\pE\left[\frac{1}{\alpha n}\sum_{i=1}^n w_i w_i^* \cdot \norm{\mu - \mu^*}_2^t\right]^2
&\leq \pE\left[\left(\frac{1}{\alpha n}\sum_{i=1}^n w_i w_i^* \cdot \norm{\mu - \mu^*}_2^t\right)^2\right] \\
&\leq (2M)^t \cdot \pE\left[\frac{1}{\alpha n}\sum_{i=1}^n w_i w_i^* \cdot \norm{\mu - \mu^*}_2^t\right].
\end{align*}
Since $\pE\left[\frac{1}{\alpha n}\sum_{i=1}^n w_i w_i^* \cdot \norm{\mu - \mu^*}_2^t\right] \geq 0$, canceling this factor when it is positive (and noting that the bound is trivial when it is zero) and taking $t$-th roots gives $\pE\left[\frac{1}{\alpha n}\sum_{i=1}^n w_i w_i^* \cdot \norm{\mu - \mu^*}_2^t\right]^{1/t} \leq 2M$.
\end{proof}
This proof closely follows \cite{chen2025outlier}. In \cite{chen2025outlier}, the overlap $\frac{1}{n}\sum_{i=1}^n w_i w_i^*$ has SoS-certifiable upper and lower bounds, which is not the case here.

\begin{lemma}[Near-minimal selector norm implies overlap]\label{lem:np-correlation}
Let $\cK$ be a convex set of pseudoexpectations over variables including $w \in \R^n$ that contains a point-mass expectation $\pE_P$ with $\pE_P[w] = w^* \in \{0, 1\}^n$ and $\norm{w^*}_1 = \alpha n$. Suppose $\pE \in \cK$ satisfies
\[
\norm{\pE[w]}_2^2 \leq \min_{\pE' \in \cK} \norm{\pE'[w]}_2^2 + \delta
\]
for some $\delta \in [0, \alpha n/4]$. Then
\[
\iprod{w^*, \pE[w]} \geq \norm{\pE[w]}_2^2 - 2\sqrt{\delta \alpha n}.
\]
In particular, under the assumption of \cref{thm:nonprivateld}, the minimizer $\pE$ in step 1 of \cref{alg:nonprivateld} satisfies $\pE\left[\frac{1}{\alpha n}\sum_{i=1}^n w_i w_i^*\right] \geq \alpha$.
\end{lemma}
\begin{proof}
Following \cite{raghavendra2020list}, for any $\lambda \in (0, 1)$, the convex combination $\pE_R \coloneqq \lambda\,\pE_P + (1-\lambda)\,\pE$ lies in $\cK$, so $\norm{\pE_R[w]}_2^2 \geq \norm{\pE[w]}_2^2 - \delta$. Expanding $\norm{\lambda w^* + (1-\lambda)\pE[w]}_2^2$, using $\norm{w^*}_2^2 = \alpha n$, and rearranging gives
\begin{align*}
\iprod{w^*, \pE[w]} \geq \frac{(2-\lambda)\norm{\pE[w]}_2^2 - \lambda\alpha n - \delta/\lambda}{2(1-\lambda)} \geq \norm{\pE[w]}_2^2 - \frac{\lambda\alpha n + \delta/\lambda}{2(1-\lambda)},
\end{align*}
where the second inequality uses $\frac{2-\lambda}{2(1-\lambda)} \geq 1$. When $\delta = 0$, letting $\lambda \to 0^+$ gives $\iprod{w^*, \pE[w]} \geq \norm{\pE[w]}_2^2$. When $\delta \in (0, \alpha n/4]$, setting $\lambda = \sqrt{\delta/(\alpha n)} \leq 1/2$ gives $2(1-\lambda) \geq 1$ and $\lambda\alpha n + \delta/\lambda = 2\sqrt{\delta\alpha n}$, proving the general bound.

For \cref{alg:nonprivateld}, taking $\cK = \{\pE' \models \cA\}$ and $\delta = 0$ gives $\iprod{w^*, \pE[w]} \geq \norm{\pE[w]}_2^2 \geq \frac{1}{n}\left(\sum_{i=1}^n \pE[w_i]\right)^2 = \alpha^2 n$ by Cauchy--Schwarz, and dividing by $\alpha n$ gives the claimed correlation.
\end{proof}

\begin{corollary}[Optimal nonprivate list decoding under strong contamination]\label{cor:np-strong}
Let $t \geq 2$ be even, and suppose that $\cX$ satisfies \cref{assump:strong}. Then with probability at least $99/100$, \cref{alg:nonprivateld}, run with moment scale $M = 2\sqrt{t}\,\alpha^{-1/t}$, outputs a list of $O(1/\alpha)$ vectors containing some $\widehat{\mu}$ with
\begin{align*}
\norm{\widehat{\mu} - \mu^*}_2 \lesssim \sqrt{t}\, \alpha^{-2/t}.
\end{align*}
The dependence $\alpha^{-2/t}$ is optimal under strong contamination for every fixed $t$ (see \cref{prop:errorlb}).
\end{corollary}
\begin{proof}
Let $\cI$ be a set of $\alpha n$ surviving inliers with empirical mean $\bar{\mu}_{\cI}$. By \eqref{eqn:strong-inlier-moments} with $s = t$, the points in $\cI$ have a degree-$t$ moment certificate of scale $\sqrt{t}\,\alpha^{-1/t}$ around $\mu^*$. Evaluating this bound at $v = \bar{\mu}_{\cI} - \mu^*$ and applying Jensen's inequality gives $\norm{\bar{\mu}_{\cI} - \mu^*}_2 \leq \sqrt{t}\,\alpha^{-1/t}$. By the SoS triangle inequality, the points in $\cI$ therefore have a degree-$t$ moment certificate of scale $M = 2\sqrt{t}\,\alpha^{-1/t}$ around $\bar{\mu}_{\cI}$. Applying \cref{thm:nonprivateld} directly with this scale gives, with probability at least $99/100$, a list element within distance $O(M\alpha^{-1/t}) = O(\sqrt{t}\,\alpha^{-2/t})$ of $\bar{\mu}_{\cI}$. Combining this with $\norm{\bar{\mu}_{\cI} - \mu^*}_2 \leq \sqrt{t}\,\alpha^{-1/t} \leq \sqrt{t}\,\alpha^{-2/t}$ by the triangle inequality gives the claim.
\end{proof}

\subsection{Privately estimating a subspace}\label{sec:privatesubspace}

We first describe the polynomial systems that take as input the data set $\cX$. As described in the technical overview, we use a family of polynomial systems indexed by $k$, the number of data points that each system picks. The polynomial system $\cA_{\cX, k}$ has indeterminates $\{w_i\}_{i=1}^n$, $\{Y_i\}_{i=1}^n$ and $\mu$ and is defined as follows.
\begin{align}\label{eqn:system}
    \cA_{\cX, k}(w, Y, \mu) \coloneqq \left\{
    \begin{array}{l}
    \forall i \in [n]: w_i^2 = w_i, \ \         0 \leq w_i \leq 1 \\
       k \leq \sum_{i=1}^n
         w_i \leq  \alpha n  \\
        \forall i \in [n]: w_i \cdot (X_i - Y_i) = 0 \\
        \frac{1}{\alpha n}\sum_{i=1}^n\left(Y_i - \mu\right)        \left(Y_i - \mu\right)^\top \preceq 2 \cdot I_d \\
        \forall v \in \R^d:  \frac{1}{\alpha n} \sum_{i=1}^n \iprod{Y_i - \mu, v}^t \leq t^{t/2} \norm{v}_2^t \\
        \norm{\mu}_2^2 \leq R^2
        \end{array}
    \right\}.
\end{align}
We note that the Boolean indeterminates $w$ select at least $k$ of the input data points and we call $k$ the level of the polynomial system. The auxiliary vectors $Y_i$ together with $\mu$ give us our moment constraints, and the $Y_i$ agree with the input data set on the selected points.

As mentioned earlier, the moment constraint above requires a degree-$t$ sum-of-squares proof in $v$, and we impose both the moment and covariance constraints through the standard auxiliary-variable encoding of \cite[Section~4, Eq.~(4.2) and Fact~4.2]{kothari2017outlier} (see also \cite[Appendix~A.2, Facts~39--40]{diakonikolas2022robust}).
These auxiliary constraints involve neither $w$ nor the input data.
An \emph{integral solution} of $\cA_{\cX, k}$ is a real assignment of $(w,Y,\mu)$ satisfying \eqref{eqn:system} with this certificate requirement. We call a vector $\mu' \in \R^d$ a \emph{plausible mean} if there exist $w'$ and $Y'$ such that $(w', Y', \mu')$ is an integral solution of $\cA_{\cX, \alpha n}$ (that is, some $\alpha n$ input points have certifiably bounded moments around $\mu'$ in the sense of \eqref{eqn:system}). Throughout this subsection, all pseudoexpectations have degree $O(t)$, chosen large enough for the sum-of-squares proofs below.

\begin{observation}[Inliers give a plausible mean]\label{obs:inliers-plausible}
Suppose that $\cX$ satisfies \cref{assump:moments} with inlier set $\cI$ and mean $\mu^*$ satisfying $\norm{\mu^*}_2 \leq R$. Then the assignment $w_i = \mathbb{1}[i \in \cI]$, $Y_i = \mathbb{1}[i \in \cI] X_i + \mathbb{1}[i \notin \cI]\mu^*$, and $\mu = \mu^*$ is an integral solution of $\cA_{\cX, \alpha n}$. In particular, $\mu^*$ is a plausible mean.
\end{observation}

\paragraph{Organization of this subsection.} In \cref{sec:spectral}, we show that every feasible pseudo-moment matrix $\pE[\mu\mu^\top]$ at level $k \geq \frac{9}{10}\alpha n$ is dominated by a low-rank matrix plus a small-trace remainder, which bounds both its eigenvalue decay and its nuclear tail. In \cref{sec:rip}, we introduce the random-sign sketch and nuclear-norm decoder. In \cref{sec:scores-privacy}, we define our level-wise score functions and the leveled mixture mechanism, and prove $\varepsilon$-DP. In \cref{sec:utility}, we show via a volume argument that the mechanism outputs a high-scoring candidate with high probability, and that every such candidate has a well-spread witness overlapping every integral solution. Finally, in \cref{sec:localization,sec:puttingtogether}, we prove our localization lemma and assemble the full private subspace algorithm and its guarantee.

\subsubsection{Spectral structure of feasible pseudo-moment matrices}\label{sec:spectral}

In this subsubsection, we show that for every pseudoexpectation $\pE \models \cA_{\cX, k}$ at level $k \geq \frac{9}{10}\alpha n$, the pseudo-moment matrix $M = \pE[\mu\mu^\top]$ is approximately low rank, independently of the dimension $d$ and the mean radius $R$. We state and prove the two elementary linear algebra facts used below in \cref{app:linalg}.

We fix $k$ and $\pE \models \cA_{\cX,k}$, and let $X \in \R^{d \times n}$ be the matrix whose columns are the data points. In our system, $\mu$ is not the average of the selected points. The following lemma shows that $\mu$ is close to this average in a strong sense, and thereby relates $\pE[\mu\mu^\top]$ to the pseudo-weight matrix $\pE[ww^\top]$.

\begin{lemma}[Decomposition of the pseudo-moment matrix]\label{lem:decomposition}
Let $\pE \models \cA_{\cX,k}$, and let $\xi \coloneqq \frac{1}{\alpha n}\sum_{i=1}^n w_i(\mu - Y_i)$. Then
\[
\left(\frac{k}{\alpha n}\right)^2 \pE[\mu\mu^\top] \preceq 2\,\pE[\xi\xi^\top] + \frac{2}{\alpha^2n^2}\, X\, \pE[ww^\top]\, X^\top \qquad \text{and} \qquad \Tr\left(\pE[\xi\xi^\top]\right) \leq 2.
\]
\end{lemma}
\begin{proof}
By the definition of $\xi$ and the agreement constraints $w_i Y_i = w_i X_i$, we have
\[
\cA_{\cX,k} \sststile{}{w, Y, \mu} \left(\frac{1}{\alpha n}\sum_{i=1}^n w_i\right)\mu = \xi + \frac{1}{\alpha n}\sum_{i=1}^n w_i X_i .
\]
We fix $u \in \R^d$ and apply the SoS inequality $(a + b)^2 \leq 2a^2 + 2b^2$ to $a = \iprod{u, \xi}$ and $b = \frac{1}{\alpha n}\sum_{i=1}^n w_i \iprod{u, X_i}$. Moreover, the cardinality constraint gives $\left(\frac{1}{\alpha n}\sum_{i=1}^n w_i\right)^2 \geq \left(\frac{k}{\alpha n}\right)^2$ in SoS, and we multiply this by the square $\iprod{u, \mu}^2$. Together, we get
\[
\cA_{\cX,k} \sststile{}{w, Y, \mu} \left(\frac{k}{\alpha n}\right)^2 \iprod{u, \mu}^2 \leq 2\iprod{u, \xi}^2 + 2\left(\frac{1}{\alpha n}\sum_{i=1}^n w_i \iprod{u, X_i}\right)^2.
\]
Taking pseudoexpectations and using $\pE\left[\left(\sum_{i=1}^n w_i \iprod{u, X_i}\right)^2\right] = u^\top X\, \pE[ww^\top]\, X^\top u$ gives the first claim, since $u$ is arbitrary.

For the second claim, let $a_i \coloneqq \iprod{\mu - Y_i, \xi}$, so that $\norm{\xi}_2^2 = \frac{1}{\alpha n}\sum_{i=1}^n w_i a_i$. By SoS Cauchy--Schwarz (\cref{app:sostool}), the Booleanity and cardinality constraints $\sum_{i=1}^n w_i^2 = \sum_{i=1}^n w_i \leq \alpha n$, and the encoded covariance constraint of $\cA_{\cX,k}$ evaluated at $v = \xi$ (justified by polynomial substitution \cite[Section~3.2]{kothari2017outlier}), we have
\[
\cA_{\cX,k} \sststile{O(1)}{w, Y, \mu} \norm{\xi}_2^4 = \left(\frac{1}{\alpha n}\sum_{i=1}^n w_i a_i\right)^2 \leq \left(\frac{1}{\alpha n}\sum_{i=1}^n w_i^2\right)\left(\frac{1}{\alpha n}\sum_{i=1}^n a_i^2\right) \leq \frac{1}{\alpha n}\sum_{i=1}^n \iprod{Y_i - \mu, \xi}^2 \leq 2\norm{\xi}_2^2.
\]
Applying SoS cancellation (\cref{app:sostool}), which derives $X \leq C$ from $X^2 \leq CX$, to $X = \norm{\xi}_2^2$ and $C = 2$ gives $\norm{\xi}_2^2 \leq 2$. Taking pseudoexpectations gives $\Tr\left(\pE[\xi\xi^\top]\right) = \pE\left[\norm{\xi}_2^2\right] \leq 2$.
\end{proof}

Since the first term has trace $\Tr(2\pE[\xi\xi^\top]) \leq 4$ by \cref{lem:decomposition}, we next analyze the spectrum of the second term. Without its factor $2$, we can rewrite the second term as
\[
\left(\underbrace{XD^{1/2} \cdot \frac{1}{\sqrt{\alpha n}}}_{\coloneqq A}\right) \cdot \underbrace{D^{-1/2} \frac{\pE[ww^\top]}{\alpha n}D^{-1/2}}_{\coloneqq T} \cdot \left(D^{1/2}X^\top \cdot \frac{1}{\sqrt{\alpha n}}\right),
\]
where $D$ is the diagonal matrix with $D_{ii} = \frac{1}{\alpha n}\sum_{j=1}^n \pE[w_i w_j]$, and $D^{-1/2}$ denotes the pseudoinverse acting on the nonzero entries. We note that $D_{ii} > 0$ exactly when $\pE[w_i] > 0$. Indeed, by the cardinality constraint we have in SoS that $w_i \left(\sum_{j=1}^n w_j - k\right) = \left(\sum_{j=1}^n w_j - k\right) w_i^2 \geq 0$, which gives
\[
\frac{k}{\alpha n}\pE[w_i] \leq D_{ii}.
\]
Moreover, if $\pE[w_i] = 0$, then $\pE[w_i^2] = \pE[w_i] = 0$, so the $i$-th row of $\pE[ww^\top]$ is the vector of all zeros by pseudoexpectation Cauchy--Schwarz (\cref{fact:pE-CS}). We will now state all the properties of $A$ and $T$ that we will use.
\begin{enumerate}
  \item[\textbf{(P1)}] $0 \preceq T \preceq I_n$. The lower bound holds since $\pE[ww^\top] \succeq 0$, as $x^\top \pE[ww^\top] x = \pE[\iprod{x, w}^2] \geq 0$ for every $x \in \R^n$. For the upper bound we use diagonal dominance. Every entry $\pE[w_iw_j] = \pE[(w_iw_j)^2]$ is nonnegative and $D$ is the diagonal matrix of row sums of $\frac{\pE[ww^\top]}{\alpha n}$, so for every $x \in \R^n$
  \[
  x^\top\left(D - \frac{\pE[ww^\top]}{\alpha n}\right)x = \frac{1}{2\alpha n}\sum_{i=1}^n\sum_{j=1}^n \pE[w_iw_j]\,(x_i - x_j)^2 \geq 0 .
  \]
  Conjugating $D - \frac{\pE[ww^\top]}{\alpha n} \succeq 0$ by $D^{-1/2}$ (\cref{fact:congruence}) gives $T \preceq D^{-1/2} D D^{-1/2} \preceq I_n$, where $D^{-1/2} D D^{-1/2}$ is the orthogonal projector onto the support of $D$.
  \item[\textbf{(P2)}] $\Tr(T) \leq n/k$. Indeed, by the lower bound on $D_{ii}$,
  \[
  \Tr(T) = \sum_{i : \pE[w_i] > 0} \frac{\pE[w_i]}{\alpha n \cdot D_{ii}} \leq \sum_{i=1}^n \frac{1}{k} = \frac{n}{k}.
  \]
  \item[\textbf{(P3)}] $A(I_n - T)A^\top \preceq 2 \cdot I_d$. We fix a unit vector $u \in \R^d$. Using the identity in (P1) with $x_i = \iprod{X_i, u}$, and using the fact that $w_iw_jX_i = (w_i X_i) w_j = (w_i Y_i) w_j = w_i w_j Y_i$ in SoS, we have
  \[
  u^\top A(I_n - T)A^\top u = \frac{1}{2\alpha^2n^2}\sum_{i=1}^n\sum_{j=1}^n \pE[w_iw_j]\iprod{X_i - X_j, u}^2 = \frac{1}{2\alpha^2n^2}\,\pE\left[\sum_{i=1}^n\sum_{j=1}^n w_iw_j\iprod{Y_i - Y_j, u}^2\right].
  \]
  Let $b_i \coloneqq \iprod{Y_i - \mu, u}$ for every $i \in [n]$, so that $\iprod{Y_i - Y_j, u} = b_i - b_j$. Expanding the square, we have the following polynomial identity in the indeterminates $w, Y, \mu$:
  \begin{align*}
  \frac{1}{2}\sum_{i=1}^n\sum_{j=1}^n w_iw_j\left(b_i - b_j\right)^2 &= \frac{1}{2}\sum_{i=1}^n\sum_{j=1}^n w_iw_j b_i^2 + \frac{1}{2}\sum_{i=1}^n\sum_{j=1}^n w_iw_j b_j^2 - \sum_{i=1}^n\sum_{j=1}^n w_iw_j b_ib_j \\
  &= \left(\sum_{j=1}^n w_j\right) \cdot \left(\sum_{i=1}^n w_i b_i^2\right) - \left(\sum_{i=1}^n w_i b_i\right)^2 .
  \end{align*}
  Dividing by $\alpha^2 n^2$ and taking pseudoexpectations, we obtain
  \begin{align*}
  u^\top A(I_n - T)A^\top u &= \pE\left[\left(\frac{1}{\alpha n}\sum_{j=1}^n w_j\right) \cdot \left(\frac{1}{\alpha n}\sum_{i=1}^n w_i b_i^2\right)\right] - \pE\left[\left(\frac{1}{\alpha n}\sum_{i=1}^n w_i b_i\right)^2\right] \\
  &\leq \pE\left[\left(\frac{1}{\alpha n}\sum_{j=1}^n w_j\right) \cdot \left(\frac{1}{\alpha n}\sum_{i=1}^n w_i b_i^2\right)\right],
  \end{align*}
  where the inequality holds since the pseudoexpectation of a square is nonnegative. Next, by the Booleanity constraints we have $w_i b_i^2 = (w_i b_i)^2$ and $(1 - w_i) b_i^2 = ((1 - w_i) b_i)^2$ in SoS. Combining the first identity with the cardinality constraint $\frac{1}{\alpha n}\sum_{j=1}^n w_j \leq 1$, and then using the second identity, we have
  \begin{align*}
  \cA_{\cX, k} \sststile{}{w, Y, \mu} \left(\frac{1}{\alpha n}\sum_{j=1}^n w_j\right) \cdot \left(\frac{1}{\alpha n}\sum_{i=1}^n w_i b_i^2\right) &\leq \frac{1}{\alpha n}\sum_{i=1}^n w_i b_i^2 \leq \frac{1}{\alpha n}\sum_{i=1}^n b_i^2 \\
  &= u^\top \left(\frac{1}{\alpha n}\sum_{i=1}^n (Y_i - \mu)(Y_i - \mu)^\top\right) u \leq 2,
  \end{align*}
  where the last inequality is the covariance constraint of $\cA_{\cX, k}$. Taking pseudoexpectations gives $u^\top A(I_n - T)A^\top u \leq 2$ for every unit vector $u$, which is the desired statement.
\end{enumerate}

Intuitively, (P3) says little about $Av_i$ along eigenvectors of $T$ whose eigenvalue $\lambda_i$ is close to $1$, since $1 - \lambda_i$ is then small. Splitting $T$ at threshold $1/2$ isolates all such uncontrolled directions into a low-rank piece (controlled by (P2)) while keeping the trace of the remaining piece dimension-free (controlled by (P3)). Combining this split with \cref{lem:decomposition} gives the following structural bound on $M = \pE[\mu\mu^\top]$.

\begin{lemma}[Low-rank plus small-trace decomposition]\label{lem:spectral-split}
Let $\pE \models \cA_{\cX, k}$ for some $k \in [\alpha n]$, and let $M \coloneqq \pE[\mu\mu^\top]$. There exist positive semidefinite matrices $L, N \in \bbS^d$ such that
\[
M \preceq L + N, \qquad \rank(L) \leq \frac{2n}{k}, \qquad \Tr(N) \leq \left(\frac{\alpha n}{k}\right)^2 \left(4 + \frac{8n}{k}\right).
\]
In particular, whenever $k \geq \frac{9}{10}\alpha n$, we have $\rank(L) = O(1/\alpha)$ and $\Tr(N) = O(1/\alpha)$.
\end{lemma}
\begin{proof}
Let $T = \sum_{i=1}^n \lambda_i v_i v_i^\top$ be an eigendecomposition with $\{v_i\}_{i=1}^n$ orthonormal and $\lambda_i \in [0, 1]$ by (P1). We set $S_{\mathrm{high}} \coloneqq \{i : \lambda_i > 1/2\}$, $S_{\mathrm{low}} \coloneqq \{i : \lambda_i \leq 1/2\}$, $T_{\mathrm{high}} \coloneqq \sum_{i \in S_{\mathrm{high}}} \lambda_i v_i v_i^\top$, and $T_{\mathrm{low}} \coloneqq \sum_{i \in S_{\mathrm{low}}} \lambda_i v_i v_i^\top$, so that $T = T_{\mathrm{high}} + T_{\mathrm{low}}$.

By \cref{lem:decomposition} and the identity $\frac{1}{\alpha^2 n^2}\, X\, \pE[ww^\top]\, X^\top = ATA^\top$, we obtain $M \preceq L + N$ with positive semidefinite matrices
\[
L \coloneqq 2\left(\frac{\alpha n}{k}\right)^2 A T_{\mathrm{high}} A^\top, \qquad N \coloneqq \left(\frac{\alpha n}{k}\right)^2 \left(2\pE[\xi\xi^\top] + 2 A T_{\mathrm{low}} A^\top\right).
\]
By (P2), $\frac{1}{2}\,|S_{\mathrm{high}}| \leq \sum_{i \in S_{\mathrm{high}}} \lambda_i \leq \Tr(T) \leq n/k$, so $\rank(L) \leq |S_{\mathrm{high}}| \leq \frac{2n}{k}$.

To bound $\Tr(A T_{\mathrm{low}} A^\top)$, note that $(I_n - T)^{1/2} v_i = \sqrt{1-\lambda_i}\, v_i$ for every $i \in [n]$, so (P3) gives
\[
(1-\lambda_i)\norm{A v_i}_2^2 = \norm{A(I_n - T)^{1/2} v_i}_2^2 \leq \norm{A(I_n - T)A^\top}_{\mathrm{op}} \leq 2.
\]
Hence $\norm{A v_i}_2^2 \leq 4$ for every $i \in S_{\mathrm{low}}$, and therefore
\[
\Tr(A T_{\mathrm{low}} A^\top) = \sum_{i \in S_{\mathrm{low}}} \lambda_i \norm{A v_i}_2^2 \leq 4\,\Tr(T_{\mathrm{low}}) \leq \frac{4n}{k}.
\]
Combining this with $\Tr(\pE[\xi\xi^\top]) \leq 2$ from \cref{lem:decomposition} gives the stated bound on $\Tr(N)$.

When $k \geq \frac{9}{10}\alpha n$, we have $n/k = O(1/\alpha)$ and $\alpha n/k = O(1)$, so $\rank(L) = O(1/\alpha)$ and $\Tr(N) = O(1/\alpha)$ (using $\alpha \leq 1$).
\end{proof}

From \cref{lem:spectral-split}, we immediately obtain both the eigenvalue bound needed for localization and the nuclear-tail bound needed for sketch recovery. Here, for a positive semidefinite matrix $M \in \bbS^d$ and $s \in \N$, $M_s$ denotes the truncation of $M$ to its top $s$ eigenvalues, so that $\norm{M - M_s}_*$ is the sum of all but the $s$ largest eigenvalues of $M$. By convention, we set $M_s = M$ for $s \geq d$ and pad the eigenvalue sequence of a positive semidefinite matrix in $\bbS^d$ with zeros for indices exceeding $d$.

\begin{corollary}[Eigenvalue and nuclear-tail bounds]\label{lem:nucleartail}
There exists an absolute constant $C_0 \geq 1$ such that the following holds. Let $\pE \models \cA_{\cX, k}$ for some $k \geq \frac{9}{10}\alpha n$, and let $M \coloneqq \pE[\mu\mu^\top]$. Then for every integer $s \geq C_0/\alpha$,
\[
\lambda_{s+1}(M) \lesssim \frac{1}{\alpha s} \qquad \text{and} \qquad \norm{M - M_s}_* \lesssim \frac{1}{\alpha}.
\]
In particular, for $r \coloneqq C_0 \alpha^{-2+2/t}$, we have $\lambda_{r+1}(M) \lesssim \alpha^{1-2/t}$.
\end{corollary}
\begin{proof}
Let $M \preceq L + N$ be the decomposition from \cref{lem:spectral-split}, so that $L, N \succeq 0$, $q \coloneqq \rank(L) = O(1/\alpha)$, and $\Tr(N) = O(1/\alpha)$. Choosing $C_0$ large enough that $q \leq C_0/(2\alpha)$, every integer $s \geq C_0/\alpha$ satisfies $s + 1 - q \geq s/2$. By Courant--Fischer monotonicity and Weyl's inequality,
\[
\lambda_{s+1}(M) \leq \lambda_{s+1}(L + N) \leq \lambda_{s+1-q}(N) \leq \frac{\Tr(N)}{s + 1 - q} = O\left(\frac{1}{\alpha s}\right).
\]
Taking $s = r = C_0\alpha^{-2+2/t}$ (which is at least $C_0/\alpha$ since $t \geq 2$ and $\alpha \leq 1$) gives $\lambda_{r+1}(M) = O(\alpha^{1-2/t})$.

For the nuclear-tail bound, let $P$ be the orthogonal projector onto the range of $L$ and set $Q = I_d - P$. Then $\rank(P) = q \leq s$ and $QLQ = 0$, so congruence (\cref{fact:congruence} in \cref{app:linalg}) gives $QMQ \preceq QNQ$. By \cref{lem:compression} in \cref{app:linalg} (which bounds $\norm{M - M_s}_*$ by $\Tr(QMQ)$ for any projector $P$ of rank at most $s$),
\[
\norm{M - M_s}_* \leq \Tr(QMQ) \leq \Tr(QNQ) \leq \Tr(N) = O\left(\frac{1}{\alpha}\right). \qedhere
\]
\end{proof}

\subsubsection{Sketching and decoding}\label{sec:rip}
We sample a linear sketch of $\pE[\mu\mu^\top]$ and recover a subspace by nuclear norm minimization. We draw the random-sign map $\scrA : \bbS^d \to \R^p$ of \cref{fact:rademacherrip} independently of the data and make it public, with
\begin{align}\label{eqn:ripparameters}
r_0 \coloneqq C_0\,\alpha^{-4 + 4/t}, \qquad p \coloneqq C_{\mathrm{RIP}}'\left(d r_0 + \log\frac{1}{\beta}\right),
\end{align}
where $C_0$ is the absolute constant from \cref{lem:nucleartail} and $C_{\mathrm{RIP}}'$ is a sufficiently large absolute constant (from \cref{fact:rademacherrip}), so that $p = O(d\, \alpha^{-4 + 4/t} + \log(1/\beta))$.

Let $\cE_{\mathrm{RIP}}$ be the event that $\scrA$ satisfies RIP at rank $4r_0$ with constant $1/10$. By \cref{fact:rademacherrip} and our choice of $p$, this event has probability at least $1 - \beta/2$.

The recovery rank $r_0$ differs from the output rank $r = C_0\alpha^{-2+2/t}$ used below. Since $r_0 \geq C_0/\alpha$, \cref{lem:nucleartail} gives $\norm{M - M_{r_0}}_* = O(1/\alpha)$ for every witness $M = \pE[\mu\mu^\top]$ at level $k \geq \frac{9}{10}\alpha n$. Its contribution to the recovery error in \cref{lem:stablerecovery} (namely $O(\norm{M - M_{r_0}}_*/\sqrt{r_0})$) is therefore $O(\alpha^{1-2/t})$, matching the scale needed to preserve the subspace guarantee. In particular, $r_0 = \Theta(r^2)$.

Our decoder minimizes the nuclear norm and outputs the top eigenspace of the solution.

\begin{algorithmbox}[Decoding]\label{alg:decoding}
\textbf{Input:} a vector $\theta \in \R^p$, a tolerance $\eta > 0$ and a rank $r \in \N$.
\begin{enumerate}
\item Compute a minimizer $\widehat{M}$ of $\norm{X}_*$ over $X \in \bbS^d$ subject to $\norm{\scrA(X) - \theta}_2 \leq \eta$. If there is no such $X$, output $\widehat{\Pi} = 0$.
\item Let $U$ be a $d \times \min\{r, d\}$ matrix whose columns are orthonormal eigenvectors of $\widehat{M}$ for its $\min\{r, d\}$ largest eigenvalues. Output the orthogonal projector $\widehat{\Pi} = UU^\top$ and $U$.
\end{enumerate}
\end{algorithmbox}
We use the following consequences of \cref{lem:ripnuclear,lem:stablerecovery}. Both hold uniformly over witnesses, including those chosen after observing $\scrA$ and the released sketch.

\begin{lemma}[Consequences of the RIP event]\label{lem:ripconsequences}
Suppose that $\cE_{\mathrm{RIP}}$ holds. Then the following hold.
\begin{enumerate}
\item For every pseudoexpectation $\pE$ satisfying $\cA_{\cX, k}$, we have $\norm{\scrA(\pE[\mu\mu^\top])}_2 \leq 2R^2$.
\item Let $\eta > 0$, let $M \in \bbS^d$, and let $\theta \in \R^p$ satisfy $\norm{\scrA(M) - \theta}_2 \leq \eta$. Let $\widehat{\Pi}$ be the output of \cref{alg:decoding} on input $\theta$, tolerance $\eta$ and rank $r$. Then $\widehat{\Pi} \neq 0$. Moreover, every unit vector $v \in \R^d$ with $\widehat{\Pi} v = 0$ satisfies
\begin{align*}
v^\top M v \leq \lambda_{r+1}(M) + O\left(\eta + \frac{\norm{M - M_{r_0}}_*}{\sqrt{r_0}}\right).
\end{align*}
\end{enumerate}
\end{lemma}
\begin{proof}[Proof of \cref{lem:ripconsequences}]
For the first item, let $M = \pE[\mu\mu^\top]$. Since $u^\top M u = \pE[\iprod{u,\mu}^2] \geq 0$ for every $u$, we have $M \succeq 0$ and hence $\norm{M}_* = \Tr(M) = \pE[\norm{\mu}_2^2] \leq R^2$. %
The bound follows from \cref{lem:ripnuclear} (which bounds $\norm{\scrA(M)}_2 \leq \sqrt{11/10}\,\norm{M}_*$ whenever $\scrA$ satisfies RIP at rank~$1$ with constant $1/10$), since $\cE_{\mathrm{RIP}}$ implies that $\scrA$ satisfies RIP at rank~$1$ with constant $1/10$.

For the second item, $M$ is feasible for the decoding program, whose minimum is attained because the nuclear norm has compact sublevel sets. Thus $\widehat{\Pi} \neq 0$, and \cref{lem:stablerecovery} with $s = r_0$ and $\delta = 0$ gives
\begin{align*}
\norm{\widehat{M} - M}_{\mathrm{op}} \leq \norm{\widehat{M} - M}_F \leq \gamma \coloneqq 6\eta + \frac{2\norm{M - M_{r_0}}_*}{\sqrt{r_0}}.
\end{align*}
If $r \geq d$, then $\widehat{\Pi} = I_d$ and there is no unit vector orthogonal to its range. Otherwise, every such vector $v$ satisfies $v^\top\widehat{M}v \leq \lambda_{r+1}(\widehat{M})$, so Weyl's inequality gives
\begin{align*}
v^\top M v \leq v^\top\widehat{M}v + \gamma \leq \lambda_{r+1}(\widehat{M}) + \gamma \leq \lambda_{r+1}(M) + 2\gamma,
\end{align*}
as claimed.
\end{proof}

\subsubsection{Scores and privacy}\label{sec:scores-privacy}
Let $\eta>0$ be a tolerance to be specified later. Our sampling domain is the following ball in $\R^p$, for our choice of $p$ in \eqref{eqn:ripparameters},
\[
\Theta=(2R^2+\eta)\B_p\subseteq\R^{p}.
\]
Our mechanism has to be private for every realization of $\scrA$, including those for which $\cE_{\mathrm{RIP}}$ fails. The deterministic bound in \eqref{eqn:detbound} (in \cref{sec:rip-matrices}) only guarantees that sketches of feasible pseudo-moment matrices have norm at most $dR^2$; using this radius would introduce an additional $\log d$ term in the volume argument. Instead, in \cref{def:score} we require witnesses to have sketches of norm at most $2R^2$, which ensures for every realization of $\scrA$ that $\Theta$ contains the entire ball of radius $\eta$ around each witness's sketch.

\begin{definition}[Score at level $k$]\label{def:score}
Let $\cX$ be a data set, let $k \in [\alpha n]$, and let $\theta \in \Theta$. A \emph{witness} for $\theta$ at level $k$ is a pseudoexpectation $\pE \models \cA_{\cX,k}$ such that $\norm{\scrA(\pE[\mu\mu^\top])}_2 \leq 2R^2$ and $\norm{\scrA(\pE[\mu\mu^\top]) - \theta}_2 \leq \eta$. The \emph{score} of $\theta$ at level $k$ is
\begin{equation}\label{eqn:SoSLDMEScorek}
\cS_{\cX,k}(\theta) \coloneqq \max\left\{-\frac{2}{\varepsilon},\ \sup\left\{k - \frac{1}{16}\norm{\pE[w]}_2^2 \ :\ \pE \text{ is a witness for } \theta \text{ at level } k\right\}\right\},
\end{equation}
where the supremum of the empty set is $-\infty$.
\end{definition}
The supremum in \eqref{eqn:SoSLDMEScorek} is attained whenever $\theta$ has a witness at level $k$.\footnote{The constraints of $\cA_{\cX,k}$ bound the norms of $w$, $Y$, and $\mu$. Bounding the trace of the auxiliary Gram matrix in the moment certificate by $(t(d+t))^{t/2}$ (or $(t(d+t))^{t/2}/\alpha$ under strong contamination) preserves every integral solution and makes the set of feasible degree-$O(t)$ pseudoexpectations compact (proved in \cref{app:alg:list-attainment}). Since the witness constraints are closed and the objective $k - \frac{1}{16}\norm{\pE[w]}_2^2$ is continuous, both the supremum in \eqref{eqn:SoSLDMEScorek} and the global maximum $\cS_{\cX}^*$ defined in \cref{sec:utility} are attained whenever feasible.} By definition, $\cS_{\cX,k}(\theta) \in [-2/\varepsilon, k]$ and $\cS_{\cX,k}(\theta) = -2/\varepsilon$ if $\theta$ has no witness at level $k$. Moreover, every $\pE \models \cA_{\cX,k}$ with $\norm{\scrA(\pE[\mu\mu^\top])}_2 \leq 2R^2$ is a witness for its own sketch $\scrA(\pE[\mu\mu^\top])$, which lies in $\Theta$. %
Under $\cE_{\mathrm{RIP}}$, this norm condition holds for every $\pE \models \cA_{\cX,k}$ by the first item of \cref{lem:ripconsequences}. Therefore, under $\cE_{\mathrm{RIP}}$, if $\cA_{\cX,k}$ is feasible, then
\[
\max_{\theta \in \Theta} \cS_{\cX,k}(\theta) = \max\left\{-\frac{2}{\varepsilon},\ k - \frac{1}{16}\min_{\pE \models \cA_{\cX,k}} \norm{\pE[w]}_2^2\right\}.
\]
The lower bound $-2/\varepsilon$ gives every score a bounded range, including on inputs for which the system at level $k$ is infeasible. We now prove the one-sided level-shifted sensitivity bound.

\begin{lemma}[Removing one point costs one level]\label{lem:zero-out}
Let $\cX$ and $\cX'$ be neighboring data sets that differ in the $j$-th point, and let $2 \leq k \leq \alpha n$. 
Let $\pE \models \cA_{\cX,k}$. 
Define $\pE'$ by substituting $w_j = 0$, that is, $\pE'[p] \coloneqq \pE\bigl[p|_{w_j = 0}\bigr]$ for every polynomial $p$. Then $\pE' \models \cA_{\cX',k-1}$. Moreover, $\pE'[\mu\mu^\top] = \pE[\mu\mu^\top]$, $\pE'[w_i] = \pE[w_i]$ for $i \neq j$, and $\pE'[w_j] = 0$.
\end{lemma}
\begin{proof}
For a polynomial $f$, let $f|$ denote $f|_{w_j = 0}$. The substitution preserves sums and products and does not increase degrees. Hence $\pE'[1] = 1$, and $\pE'[s^2\, \bar p] = \pE[(s|)^2\, \bar p|]$ for every polynomial $s$ and every product $\bar p$ of constraints of $\cA_{\cX',k-1}$. It therefore suffices to show that the substitution maps every constraint of $\cA_{\cX',k-1}$ to a nonnegative constant, to a constraint of $\cA_{\cX,k}$, or to a sum of two constraints of $\cA_{\cX,k}$. Then $\bar p|$ is a sum of products of constraints of $\cA_{\cX,k}$, and $\pE'[s^2\, \bar p] \geq 0$ follows from $\pE \models \cA_{\cX,k}$.
The constraints that involve neither $w_j$ nor the $j$-th point are the same in both systems, since $X'_i = X_i$ for $i \neq j$, and the substitution does not change them. %
The polynomials $w_j$, $w_j^2 - w_j$ and $w_j(X'_j - Y_j)$ become $0$, and $1 - w_j$ becomes $1$. This is exactly where the changed point $X'_j$ disappears. Finally, the two cardinality constraints of level $k-1$ become
\begin{align*}
\sum_{i \neq j} w_i - (k-1) = \left(\sum_{i=1}^n w_i - k\right) + (1 - w_j), \qquad \alpha n - \sum_{i \neq j} w_i = \left(\alpha n - \sum_{i=1}^n w_i\right) + w_j,
\end{align*}
and each of them is a sum of two constraints of $\cA_{\cX,k}$. The remaining claims hold since $\mu\mu^\top$ and $w_i$ for $i \neq j$ do not involve $w_j$.
\end{proof}
As a direct consequence we obtain the following lemma. 
\begin{lemma}[Shifted sensitivity]\label{lem:shiftedsensitivity}
Let $\cX$ and $\cX'$ be neighboring data sets. For every $\theta \in \Theta$ and every integer $k \in \{2, 3, \dots, \alpha n\}$, 
\[
\cS_{\cX, k}(\theta) \leq \cS_{\cX', k-1}(\theta) + 1.
\]
\end{lemma}
\begin{proof}
Let $j$ be the index of the point in which $\cX$ and $\cX'$ differ. If $\cS_{\cX,k}(\theta) = -2/\varepsilon$, the claim holds since every score is at least $-2/\varepsilon$. Otherwise, $\cS_{\cX,k}(\theta) > -2/\varepsilon$, so $\theta$ has a witness at level $k$ with respect to $\cX$, and since the supremum in the score \eqref{eqn:SoSLDMEScorek} is attained, there is a witness $\pE$ with $\cS_{\cX,k}(\theta) = k - \frac{1}{16}\norm{\pE[w]}_2^2$. We form $\pE'$ from $\pE$ by substituting $w_j = 0$. By \cref{lem:zero-out}, $\pE' \models \cA_{\cX',k-1}$ and $\pE'[\mu\mu^\top] = \pE[\mu\mu^\top]$, so $\pE'$ is a witness for $\theta$ at level $k-1$ with respect to $\cX'$. Moreover, $\norm{\pE'[w]}_2^2 \leq \norm{\pE[w]}_2^2$, since $\pE'[w]$ is $\pE[w]$ with its $j$-th entry replaced by $0$, again by \cref{lem:zero-out}. Therefore
\begin{align*}
\cS_{\cX',k-1}(\theta) \geq k - 1 - \frac{1}{16}\norm{\pE'[w]}_2^2 \geq k - 1 - \frac{1}{16}\norm{\pE[w]}_2^2 = \cS_{\cX,k}(\theta) - 1,
\end{align*}
where the first inequality holds since $\pE'$ is a witness for $\theta$ at level $k-1$ with respect to $\cX'$.
\end{proof}

To turn this one-sided level-shifted bound into $\varepsilon$-DP, we mix the exponential-mechanism densities across all levels. For every $\theta \in \Theta$, consider the following unnormalized density,
\begin{equation}\label{eqn:mixture-density}
P_\cX(\theta) = \frac{1}{1 - e^{-\varepsilon/2}} + \sum_{k=1}^{\alpha n} e^{\varepsilon \cS_{\cX, k}(\theta)/2}.
\end{equation}
Equivalently, since
\[
\sum_{k \leq 0} e^{\varepsilon k/2} = \frac{1}{1 - e^{-\varepsilon/2}},
\]
setting $\cS_{\cX, k} \equiv k$ for $k \leq 0$ gives $P_{\cX}(\theta) = \sum_{k \leq \alpha n} e^{\varepsilon \cS_{\cX, k}(\theta)/2}$. Now, let $\cM(\cX)$ be a sample from the density on $\Theta$ proportional to $P_{\cX}$. Since $\Theta$ is bounded and $P_{\cX}$ is positive and bounded, the normalization constant $Z_{\cX} = \int_{\Theta} P_{\cX}(\theta)\, d\theta$ is finite and positive. We will now show that $\cM$ is $\varepsilon$-DP. 
\begin{lemma}[Privacy of the mechanism]\label{lem:privacy}
The mechanism $\cM$ is $\varepsilon$-DP.
\end{lemma}
\begin{proof}
Under the convention $\cS_{\cX, k} \equiv k$ for $k \leq 0$, the shifted bound $\cS_{\cX, k}(\theta) \leq \cS_{\cX', k-1}(\theta) + 1$ holds for every integer $k \leq \alpha n$, by \cref{lem:shiftedsensitivity} for $k \geq 2$, because $\cS_{\cX, 1}(\theta) \leq 1 = \cS_{\cX', 0}(\theta) + 1$ for $k = 1$, and trivially for $k \leq 0$. Summing over $k \leq \alpha n$ gives, for every $\theta \in \Theta$,
\[
P_{\cX}(\theta) = \sum_{k \leq \alpha n} e^{\varepsilon \cS_{\cX, k}(\theta)/2} \leq e^{\varepsilon/2} \sum_{k \leq \alpha n} e^{\varepsilon \cS_{\cX', k-1}(\theta)/2} = e^{\varepsilon/2} \sum_{j \leq \alpha n - 1} e^{\varepsilon \cS_{\cX', j}(\theta)/2} \leq e^{\varepsilon/2} P_{\cX'}(\theta).
\]
Swapping $\cX$ and $\cX'$ gives $e^{-\varepsilon/2} P_{\cX'}(\theta) \leq P_{\cX}(\theta) \leq e^{\varepsilon/2} P_{\cX'}(\theta)$ pointwise, and integrating over $\Theta$ gives $e^{-\varepsilon/2} Z_{\cX'} \leq Z_{\cX} \leq e^{\varepsilon/2} Z_{\cX'}$. Hence for every measurable $E \subseteq \Theta$,
\[
\Pr[\cM(\cX) \in E] = \frac{1}{Z_{\cX}} \int_E P_{\cX}(\theta)\, d\theta \leq e^{\varepsilon} \cdot \frac{1}{Z_{\cX'}} \int_E P_{\cX'}(\theta)\, d\theta = e^{\varepsilon}\Pr[\cM(\cX') \in E]. \qedhere
\]
\end{proof}
Now that we have established privacy, we briefly note how to sample efficiently from $\cM(\cX)$ before turning to utility. Each per-level score $\cS_{\cX, k}$ is quasi-concave, so its superlevel sets are convex; discretizing each level into nested convex superlevel sets expresses the mechanism as a mixture of uniform distributions over convex bodies, which we can sample from using the convex volume estimation and convex-body sampling algorithms of \cite{hopkins2023robustness}. We give more details on this reduction towards the end of this section (\cref{sec:efficient-sampling}). We next prove utility guarantees for the mechanism, along with a concrete volume argument.

\subsubsection{Good candidates have well-spread witnesses}\label{sec:utility}
Throughout this subsubsection and the next, we condition on the RIP event $\cE_{\mathrm{RIP}}$ (\cref{sec:rip}). We show that whenever $\cA_{\cX, \alpha n}$ admits an integral solution, the mechanism outputs a high-scoring candidate $\theta$ with high probability, and every such candidate admits a witness with $\Omega(\alpha)$ overlap with every integral solution.

\begin{claim}\label{claim:feasiblesolutionhavehighscore}
If $\cA_{\cX, \alpha n}$ admits an integral solution $(w', Y', \mu')$, then under $\cE_{\mathrm{RIP}}$ we have $\theta' \coloneqq \scrA(\mu' {\mu'}^{\top}) \in \Theta$ and $\cS_{\cX, \alpha n}(\theta') \geq \frac{15}{16} \alpha n$.
\end{claim}
\begin{proof}
The point-mass expectation $\pE$ on $(w', Y', \mu')$ satisfies $\cA_{\cX, \alpha n}$, so $\norm{\theta'}_2 \leq 2R^2$ by the first item of \cref{lem:ripconsequences} (hence $\theta' \in \Theta$). Thus $\pE$ is a witness for $\theta'$ at level $\alpha n$, and its objective value is $\alpha n - \frac{1}{16}\norm{\pE[w]}_2^2 = \frac{15}{16}\alpha n$, since $\norm{\pE[w]}_2^2 = \norm{\pE[w]}_1 = \alpha n$.
\end{proof}
Now we define the maximum possible score across all candidates and all levels,
\[
\cS^*_{\cX}  = \max_{k \in [\alpha n], \ \  \theta \in \Theta} \cS_{\cX, k}(\theta).
\]
In particular, by \cref{claim:feasiblesolutionhavehighscore}, whenever $\cA_{\cX, \alpha n}$ admits an integral solution we have $\cS_{\cX}^* \geq \frac{15}{16}\alpha n$. Our goal will be to understand what a near-optimal score of $\cS_{\cX}^* - \Delta$ gives us in terms of utility. This slack of $\Delta$ to optimality is analogous to the slack/loss that one incurs while running the exponential mechanism. We now state the guarantees provided by such a high score for an appropriately chosen value of $\Delta$.

\begin{lemma}[High score implies overlap]\label{lem:highscoreimpliesoverlap}
There exists an absolute constant $c_0 > 0$ such that the following holds. Suppose that $\cA_{\cX, \alpha n}$ admits an integral solution, and suppose there exist $k \in \{1, 2, \dots, \alpha n\}$ and $\theta \in \Theta$ satisfying $\cS_{\cX, k}(\theta) > \cS_{\cX}^* - \Delta$ for $\Delta \coloneqq c_0\alpha^3 n$. Then the witness $\pE \models \cA_{\cX, k}$ achieving $\cS_{\cX, k}(\theta)$ satisfies $k \geq \frac{9}{10}\alpha n$, and for every integral solution $(w^*, Y^*, \mu^*)$ of $\cA_{\cX, \alpha n}$ with inlier set $\cI = \{i : w_i^* = 1\}$,
\[
\frac{1}{\alpha n} \sum_{i \in \cI} \pE[w_i] > \frac{\alpha}{2}.
\]
\end{lemma}
\begin{proof}
By \cref{claim:feasiblesolutionhavehighscore}, we have $\cS^*_{\cX} \geq \frac{15}{16}\alpha n$. Choosing $c_0$ sufficiently small ensures $\Delta = c_0\alpha^3 n \leq (\frac{15}{16} - \frac{9}{10})\alpha n$, so $\cS_{\cX,k}(\theta) > \cS^*_{\cX} - \Delta \geq \frac{9}{10}\alpha n > 0 > -2/\varepsilon$. Hence $\theta$ has a witness at level $k$, and since the supremum in \eqref{eqn:SoSLDMEScorek} is attained, there is a witness $\pE \models \cA_{\cX, k}$ achieving $\cS_{\cX, k}(\theta) = k - \frac{1}{16}\norm{\pE[w]}_2^2$. In particular, $k \geq \cS_{\cX, k}(\theta) \geq \frac{9}{10}\alpha n$.

Next, comparing $\cS_{\cX, k}(\theta)$ with the formula for $\max_{\theta' \in \Theta}\cS_{\cX, k}(\theta')$ given after \cref{def:score} (in which the maximum with $-2/\varepsilon$ is attained by the second term because it is positive), we get
\begin{align*}
k - \frac{1}{16}\norm{\pE[w]}_2^2 > \cS_{\cX}^* - \Delta \geq \max_{\theta' \in \Theta}\cS_{\cX, k}(\theta') - \Delta = k - \frac{1}{16}\min_{\pE' \models \cA_{\cX, k}} \norm{\pE'[w]}_2^2 - \Delta.
\end{align*}
Canceling $k$ and multiplying by $16$ gives $\norm{\pE[w]}_2^2 \leq \min_{\pE' \models \cA_{\cX, k}} \norm{\pE'[w]}_2^2 + \delta$ with $\delta \coloneqq 16\Delta = 16c_0\alpha^3 n$.

Since $k \leq \alpha n = \sum_{i=1}^n w_i^*$, the point-mass expectation on $(w^*, Y^*, \mu^*)$ belongs to the convex set $\cK \coloneqq \{\pE' \models \cA_{\cX, k}\}$. Taking $c_0$ small enough that $\delta \leq \alpha n/4$ and applying \cref{lem:np-correlation} together with Cauchy--Schwarz ($\norm{\pE[w]}_2^2 \geq \frac{1}{n}(\sum_{i=1}^n \pE[w_i])^2 \geq k^2/n \geq (\frac{9}{10})^2\alpha^2 n$), we obtain
\[
\sum_{i \in \cI} \pE[w_i] = \iprod{w^*, \pE[w]} \geq \norm{\pE[w]}_2^2 - 2\sqrt{\delta \alpha n} \geq \left(\left(\frac{9}{10}\right)^2 - 8\sqrt{c_0}\right)\alpha^2 n > \frac{1}{2}\alpha^2 n
\]
for a sufficiently small absolute constant $c_0 > 0$. Dividing by $\alpha n$ gives the claim.
\end{proof}

We now show via a volume argument that the mechanism outputs a high-scoring candidate with high probability. For $\Delta = c_0\alpha^3 n$ as in \cref{lem:highscoreimpliesoverlap}, we define the good set of candidates $\cG_{\cX}$ and its complement $\cB_\cX$ in $\Theta$ by
\[
\cG_{\cX} \coloneqq \bigcup_{k = 1}^{\alpha n} \left\{\theta \in \Theta : \cS_{\cX, k}(\theta) > \cS_{\cX}^* - \Delta \right\}, \qquad \cB_\cX \coloneqq \bigcap_{k = 1}^{\alpha n} \left\{\theta \in \Theta : \cS_{\cX, k}(\theta) \leq \cS_{\cX}^* - \Delta \right\}.
\]
Every point in $\cB_\cX$ has score at most $\cS_\cX^* - \Delta$ at every level. The following lemma shows that our mechanism rarely outputs such a point.

\begin{lemma}[Bad points are unlikely]\label{lem:badpoints}
Let $\Delta = c_0\alpha^3 n$ be as in \cref{lem:highscoreimpliesoverlap}, and suppose that $\cS_\cX^* - \Delta > 0$. Then
\[
\Pr[\theta \in \cB_\cX] \leq \left(\frac{1}{1 - e^{-\varepsilon/2}} + \alpha n\right) \cdot e^{-\varepsilon\Delta/2} \cdot \left(\frac{2R^2 + \eta}{\eta}\right)^p.
\]
In particular, there exists an absolute constant $C > 0$ such that if $\varepsilon \leq 1$, then $\Pr[\theta \in \cB_\cX] \leq \beta$ whenever
\begin{align*}
n \geq \frac{C}{\varepsilon\alpha^3}\left(p\log\frac{2R^2+\eta}{\eta} + \log\frac{1}{\beta} + \log\frac{2}{\varepsilon\alpha}\right).
\end{align*}
\end{lemma}
\begin{proof}
Recalling our unnormalized density \eqref{eqn:mixture-density}, we have for $\theta \in \cB_\cX$ that
\[
P_\cX(\theta) = \frac{1}{1 - e^{-\varepsilon/2}} + \sum_{k=1}^{\alpha n} e^{\varepsilon \cS_{\cX, k}(\theta)/2} \leq \frac{1}{1 - e^{-\varepsilon/2}} + \alpha n\, e^{\varepsilon\left(\cS_{\cX}^* - \Delta \right)/2} \leq \left(\frac{1}{1 - e^{-\varepsilon/2}} + \alpha n \right)e^{\varepsilon\left(\cS_{\cX}^* - \Delta \right)/2},
\]
where the final inequality holds since $\cS_\cX^* - \Delta > 0$. Therefore
\[
\Pr[\theta \in \cB_\cX] = \frac{1}{Z_\cX}\int_{\cB_\cX} P_\cX(\theta)\, d\theta \leq \frac{1}{Z_\cX} \left(\frac{1}{1 - e^{-\varepsilon/2}} + \alpha n \right) \cdot e^{\varepsilon\left(\cS_{\cX}^* - \Delta \right)/2} \cdot \mathrm{Vol}(\Theta).
\]
To bound the failure probability, it suffices to lower bound $Z_\cX$. Since $\cS_\cX^* > 0 > -2/\varepsilon$, there is a maximizing pair $(k^*, \pE^*)$ achieving $\cS_\cX^*$. We note that this witness need not be the actual feasible solution which gave us the lower bound of $\frac{15}{16} \alpha n$ on $\cS_\cX^*$.\footnote{This is due to the fact that list decoding data sets, even in the utility case, can be very different and still be valid inputs---they could vary all the way from having only one plausible cluster to a well-separated mixture of clusters---and our algorithm has to succeed knowing only that an $\alpha$ fraction of the data set is good.} Now consider the ball
\[
\cT = \scrA\left(\pE^*[\mu \mu^\top]\right) + \eta\B_p \subseteq \Theta,
\]
where the inclusion holds since $\norm{\scrA(\pE^*[\mu \mu^\top])}_2 \leq 2R^2$ by the norm condition of \cref{def:score}, as $\pE^*$ is a witness. Since $\pE^*$ is a witness at level $k^*$ for every $\theta \in \cT$, every point in $\cT$ attains the maximum score $\cS_\cX^*$, and hence
\[
Z_\cX = \int_\Theta P_\cX(\theta)\, d\theta \geq \int_\cT e^{\varepsilon \cS_{\cX, k^*}(\theta)/2}\,d\theta = e^{\varepsilon\cS_\cX^*/2} \cdot \mathrm{Vol}(\cT).
\]
Since $\Theta$ and $\cT$ are balls of radii $2R^2 + \eta$ and $\eta$ in $\R^p$, we have $\mathrm{Vol}(\Theta)/\mathrm{Vol}(\cT) = \left(\frac{2R^2 + \eta}{\eta}\right)^p$. Therefore,
\[
\Pr[\theta \in \cB_\cX] \leq \left(\frac{1}{1 - e^{-\varepsilon/2}} + \alpha n\right) \cdot e^{-\varepsilon\Delta/2} \cdot \left(\frac{2R^2 + \eta}{\eta}\right)^p,
\]
which is the first claim. Since $\varepsilon\Delta/2 = \frac{c_0\varepsilon\alpha^3 n}{2}$, the failure probability is at most $\beta$ as long as
\begin{align*}
\frac{c_0\varepsilon\alpha^3 n}{2} \geq \log \frac{1}{\beta} + \log\left( \frac{1}{1 - e^{-\varepsilon/2}} + \alpha n\right) + p \log  \frac{2R^2 + \eta}{\eta}.
\end{align*}
Since $\frac{1}{1 - e^{-x}} \leq 1 + \frac{1}{x}$ for every $x > 0$ and $\varepsilon \leq 1$, we have $\frac{1}{1 - e^{-\varepsilon/2}} \leq \frac{3}{\varepsilon}$, and hence $\frac{1}{1 - e^{-\varepsilon/2}} + \alpha n \leq \frac{3}{\varepsilon}(1 + \alpha n)$. Therefore it suffices that both
\begin{align*}
\frac{c_0\varepsilon\alpha^3 n}{4} \geq \log \frac{1}{\beta} + \log\frac{3}{\varepsilon} + p \log \frac{2R^2 + \eta}{\eta} \qquad \text{and} \qquad \frac{c_0\varepsilon\alpha^3 n}{4} \geq \log(1 + \alpha n)
\end{align*}
hold. The first inequality follows directly from our lower bound on $n$ for a sufficiently large absolute constant $C$, since $\log\frac{3}{\varepsilon} = O(\log\frac{2}{\varepsilon\alpha})$. For the second, set $c \coloneqq \frac{c_0\varepsilon\alpha^2}{4} \in (0,1]$ and $x \coloneqq 1 + \alpha n$, so that we need $c(x-1) \geq \log x$. By concavity of the logarithm, $\log x \leq \log\frac{2}{c} - 1 + \frac{cx}{2}$, so $c(x-1) - \log x \geq \frac{cx}{2} - \log\frac{2}{c} \geq 0$ whenever $\alpha n \geq \frac{2}{c}\log\frac{2}{c} = O\bigl(\frac{1}{\varepsilon\alpha^2}\log\frac{2}{\varepsilon\alpha}\bigr)$, which again follows from our lower bound on $n$ for $C$ sufficiently large.
\end{proof}

Combining \cref{claim:feasiblesolutionhavehighscore,lem:highscoreimpliesoverlap,lem:badpoints}, we obtain the following corollary.

\begin{corollary}[Good candidates have well-spread witnesses]\label{lem:good-witness}
Condition on $\cE_{\mathrm{RIP}}$, suppose that $\cA_{\cX, \alpha n}$ admits an integral solution, and suppose that $\varepsilon \leq 1$ and
\[
n \geq \frac{C}{\varepsilon\alpha^3}\left(p\log\frac{2R^2+\eta}{\eta} + \log\frac{2}{\beta} + \log\frac{2}{\varepsilon\alpha}\right)
\]
for a sufficiently large absolute constant $C$. Then with probability at least $1 - \beta/2$, the sampled candidate $\theta \sim \cM(\cX)$ lies in $\cG_{\cX}$. Moreover, every $\theta \in \cG_{\cX}$ has a witness $\pE \models \cA_{\cX, k}$ at some level $k \geq \frac{9}{10}\alpha n$ satisfying $\norm{\scrA(\pE[\mu\mu^\top]) - \theta}_2 \leq \eta$ and
\[
\frac{1}{\alpha n}\sum_{i=1}^n \pE[w_i w'_i] > \frac{\alpha}{2}
\]
for every integral solution $(w', Y', \mu')$ of $\cA_{\cX, \alpha n}$.
\end{corollary}
\begin{proof}
By \cref{claim:feasiblesolutionhavehighscore}, $\cS_{\cX}^* \geq \frac{15}{16}\alpha n > \Delta$. Applying \cref{lem:badpoints} with $\beta/2$ in place of $\beta$ gives $\Pr[\theta \in \cG_{\cX}] \geq 1 - \beta/2$. For any $\theta \in \cG_{\cX}$, there is a level $k$ with $\cS_{\cX,k}(\theta) > \cS_{\cX}^* - \Delta$, and by \cref{lem:highscoreimpliesoverlap} its achieving witness $\pE \models \cA_{\cX,k}$ satisfies $k \geq \frac{9}{10}\alpha n$ and has overlap more than $\alpha/2$ with every integral solution of $\cA_{\cX, \alpha n}$.
\end{proof}

\subsubsection{Localization}\label{sec:localization}
Now that we have established overlap, we show why spectral properties of the pseudo-moment matrix $\pE[\mu\mu^\top]$ suffice to place \emph{all} plausible means close to a low-dimensional subspace. Our starting point is a directional bias--variance decomposition, which holds for every fixed vector $v \in \R^d$.

\begin{lemma}[A bias--variance decomposition of the subspace error]\label{lem:biasvariance}
Let $(w^*, Y^*, \mu^*)$ be an integral solution of $\cA_{\cX, \alpha n}$, and let $\cI = \{ i : w_i^* = 1\}$ be the corresponding inlier set, so that $|\cI| = \alpha n$. Let $\pE \models \cA_{\cX, k}$ be any pseudoexpectation with overlap $\frac{1}{\alpha n}\sum_{i \in \cI}\pE[w_i] > \frac{\alpha}{2}$. Then for every fixed vector $v \in \R^d$ (not an indeterminate),
\[
\iprod{\mu^*, v}^2 \leq \frac{2}{\pE\left[\frac{1}{\alpha n}\sum_{i=1}^n w_i w_i^*\right]} \cdot \pE\left[\frac{1}{\alpha n}\sum_{i=1}^n w_iw_i^* \iprod{\mu^* - \mu, v}^2\right] + \frac{4}{\alpha} \cdot v^\top \pE[\mu\mu^\top]\, v .
\]
\end{lemma}
The first (bias) term measures how far $\mu$ is from $\mu^*$ along $v$, averaged over the weights placed on the inlier set. The second (variance) term measures how much mass $\pE[\mu\mu^\top]$ puts in the direction $v$.

\begin{proof}
For any fixed vector $v \in \R^d$ (not an indeterminate), we have the SoS derivation
\[
\cA_{\cX, k} \sststile{}{w, \mu} w_i \iprod{\mu^*, v}^2 \leq 2 w_i \iprod{\mu^* - \mu, v}^2 + 2 w_i \iprod{\mu, v}^2,
\]
where we used that $\sststile{}{a, b} 2a^2 + 2b^2 - (a+b)^2 \geq 0$. 
Now we also have in SoS that $w_i \iprod{\mu, v}^2  \leq \iprod{\mu, v}^2$ by using the constraint that $w_i \leq 1$. Thus we have 
\[
\cA_{\cX, k} \sststile{}{w, \mu}  w_i \iprod{\mu^*, v}^2 \leq 2 w_i \iprod{\mu^* - \mu, v}^2 + 2 \iprod{\mu, v}^2.
\]
Multiplying by $w_i^*/(\alpha n)$ on both sides and summing over all the indices gives
\[
\frac{1}{\alpha n} \sum_{i=1}^n w_i w_i^* \iprod{\mu^*, v}^2 \leq  \frac{2}{\alpha n} \sum_{i=1}^n  w_i w_i^*\iprod{\mu^* - \mu, v}^2 + 2 \cdot  \iprod{\mu, v}^2.
\]
Taking pseudoexpectations on both sides gives
\[
\pE\left[\frac{1}{\alpha n} \sum_{i=1}^n w_i w_i^* \iprod{\mu^*, v}^2 \right] \leq 2 \cdot \pE\left[\frac{1}{\alpha n} \sum_{i=1}^n  w_i w_i^*\iprod{\mu^* - \mu, v}^2 \right] + 2 \cdot \pE\left[  \iprod{\mu, v}^2 \right].
\]
Since $\iprod{\mu^*, v}^2$ is a constant for the system and $\pE\left[\iprod{\mu, v}^2\right] = v^\top \pE[\mu\mu^\top]\, v$, dividing both sides by $\pE\left[\frac{1}{\alpha n}\sum_{i=1}^n w_i w_i^*\right]$ gives
\begin{align*}
\iprod{\mu^*, v}^2 &\leq \frac{2}{\pE\left[\frac{1}{\alpha n}\sum_{i=1}^n w_i w_i^*\right]} \cdot \pE\left[\frac{1}{\alpha n}\sum_{i=1}^n w_iw_i^* \iprod{\mu^* - \mu, v}^2\right] + \frac{2}{\pE\left[\frac{1}{\alpha n}\sum_{i=1}^n w_i w_i^*\right]} \cdot v^\top \pE[\mu\mu^\top]\, v \\
&\leq \frac{2}{\pE\left[\frac{1}{\alpha n}\sum_{i=1}^n w_i w_i^*\right]} \cdot \pE\left[\frac{1}{\alpha n}\sum_{i=1}^n w_iw_i^* \iprod{\mu^* - \mu, v}^2\right] + \frac{4}{\alpha} \cdot v^\top \pE[\mu\mu^\top]\, v,
\end{align*}
where in the last inequality we used the overlap hypothesis $\pE\left[\frac{1}{\alpha n}\sum_{i=1}^n w_i w_i^*\right] = \frac{1}{\alpha n}\sum_{i \in \cI}\pE[w_i] > \frac{\alpha}{2}$.
\end{proof}
We next bound the normalized bias term using SoS.

\begin{lemma}[Normalized bias is small]\label{lem:biasbound}
Let $(w^*, Y^*, \mu^*)$ be an integral solution of $\cA_{\cX, \alpha n}$ with $\cI = \{i : w_i^* = 1\}$, and let $\pE \models \cA_{\cX, k}$ satisfy $\frac{1}{\alpha n}\sum_{i \in \cI}\pE[w_i] > \frac{\alpha}{2}$. Then for every fixed unit vector $v \in \R^d$,
\[
\frac{\pE\left[\frac{1}{\alpha n}\sum_{i =1}^n w_iw_i^* \iprod{\mu^* - \mu, v}^2\right]}{\pE\left[\frac{1}{\alpha n}\sum_{i=1}^n w_i w_i^*\right]} \lesssim \frac{t}{\alpha^{2/t}}.
\]
\end{lemma}
\begin{proof}
Let $\ell$ be the degree of $\pE$. For every polynomial $p$ of degree at most $\ell - 2$, we define the linear functional
\[
\pE'[p(w, Y, \mu)] \coloneqq \frac{\pE\left[\left(\frac{1}{\alpha n}\sum_{i=1}^n w_i w_i^*\right) \cdot p(w, Y, \mu) \right]}{\pE\left[\frac{1}{\alpha n} \sum_{i=1}^n w_i w_i^* \right]}.
\]
Since $w_i^2 = w_i$ and $w_i^* \in \{0,1\}$, the reweighting polynomial $\frac{1}{\alpha n}\sum_{i=1}^n w_i w_i^*$ is equal to the sum of squares $\frac{1}{\alpha n}\sum_{i=1}^n (w_i w_i^*)^2$. Its pseudoexpectation is positive by the overlap hypothesis. Hence, by reweighting (\cref{fact:reweighting}), $\pE'$ is a pseudoexpectation that satisfies $\cA_{\cX, k}$. Therefore we have, by pseudoexpectation \Hoelder (\cref{fact:pE-holder}) applied to $h = \iprod{\mu - \mu^*, v}$, that
\begin{align*}
  \frac{\pE\left[\frac{1}{\alpha n}\sum_{i =1}^n w_iw_i^* \iprod{\mu^* - \mu, v}^2\right]}{\pE\left[\frac{1}{\alpha n}\sum_{i=1}^n w_i w_i^*\right]} = \pE'\left[ \iprod{\mu - \mu^*, v}^2\right] \leq \pE'\left[ \iprod{\mu - \mu^*, v}^t\right]^{2/t}.
\end{align*}
Therefore it suffices to bound
\[
\frac{\pE\left[\frac{1}{\alpha n}\sum_{i =1}^n w_iw_i^* \iprod{\mu^* - \mu, v}^t\right]^{2/t}}{\pE\left[\frac{1}{\alpha n}\sum_{i=1}^n w_i w_i^*\right]^{2/t}}.
\]
For the numerator, we have
\begin{align*}
\cA_{\cX, k} &\sststile{}{} \frac{1}{\alpha n}\sum_{i =1}^n w_iw_i^* \iprod{\mu^* - \mu, v}^t = \frac{1}{\alpha n}\sum_{i =1}^n w_iw_i^* \iprod{\mu^* - X_i + X_i - \mu, v}^t  \\
&\leq 2^t \cdot \left( \frac{1}{\alpha n} \sum_{i=1}^n w_i w_i^* \iprod{\mu^* - X_i, v}^t +  \frac{1}{\alpha n} \sum_{i=1}^n w_i w_i^* \iprod{X_i - \mu, v}^t\right) \\
&= 2^t \cdot \left( \frac{1}{\alpha n} \sum_{i=1}^n \left( w_i w_i^* \cdot \iprod{\mu^* - X_i, v} \right)^t +  \frac{1}{\alpha n} \sum_{i=1}^n \left(w_i w_i^*  \cdot \iprod{X_i - \mu, v} \right)^t \right)\\
&\leq 2^t \cdot \left( \frac{1}{\alpha n} \sum_{i=1}^n \left( w_i^* \cdot \iprod{\mu^* - X_i, v} \right)^t +  \frac{1}{\alpha n} \sum_{i=1}^n \left(w_i w_i^*  \cdot \iprod{Y_i - \mu, v} \right)^t \right)\\
&\leq 2^t \cdot \left( \frac{1}{\alpha n} \sum_{i=1}^n \left( w_i^* \cdot \iprod{\mu^* - X_i, v} \right)^t +  \frac{1}{\alpha n} \sum_{i=1}^n \iprod{Y_i - \mu, v}^t \right)\\
&= 2^t \cdot \left( \frac{1}{\alpha n} \sum_{i=1}^n w_i^* \cdot \iprod{\mu^* - X_i, v}^t +  \frac{1}{\alpha n} \sum_{i=1}^n \iprod{Y_i - \mu, v}^t \right) \\
&\leq 2^{t+1} \cdot t^{t/2},
\end{align*}
where the first inequality is the SoS triangle inequality, and the second equality uses $(w_i w_i^*)^t = w_i w_i^*$, which follows from the Booleanity constraints, as in \cite{chen2025outlier}. In the second inequality, we used $w_i w_i^* \leq w_i^*$ in SoS in the first sum, and the agreement constraints $w_i(X_i - Y_i) = 0$ to replace $X_i$ by $Y_i$ in the second sum. The third inequality uses $(w_i w_i^*)^t = w_i w_i^* \leq 1$ in SoS, and the following equality uses $(w_i^*)^t = w_i^*$. %
Finally, the first sum is at most $t^{t/2}$ by the moment constraint of $\cA_{\cX, \alpha n}$ for the integral solution $(w^*, Y^*, \mu^*)$, for which $Y_i^* = X_i$ whenever $w_i^* = 1$, and the second sum is at most $t^{t/2}$ by the moment constraint of $\cA_{\cX, k}$, since $v$ is a unit vector. Combining this bound $2^{t+1} t^{t/2}$ on the numerator with the overlap hypothesis $\pE\left[\frac{1}{\alpha n}\sum_{i=1}^n w_i w_i^*\right] > \frac{\alpha}{2}$ on the denominator, we get
\[
\frac{\pE\left[\frac{1}{\alpha n}\sum_{i =1}^n w_iw_i^* \iprod{\mu^* - \mu, v}^t\right]^{2/t}}{\pE\left[\frac{1}{\alpha n}\sum_{i=1}^n w_i w_i^*\right]^{2/t}} \leq \frac{\left(2^{t+1}\, t^{t/2}\right)^{2/t}}{(\alpha/2)^{2/t}} = \frac{2^{2+4/t}\, t}{\alpha^{2/t}} \leq \frac{16t}{\alpha^{2/t}},
\]
where the last inequality uses $t \geq 2$.
\end{proof}

Combining \cref{lem:biasvariance,lem:biasbound}, we obtain the following localization bound for any orthogonal projector $\Pi$.

\begin{lemma}[Localization in a low-dimensional subspace]\label{lem:subspace}
Let $(w^*, Y^*, \mu^*)$ be an integral solution of $\cA_{\cX, \alpha n}$ with $\cI = \{i : w_i^* = 1\}$, let $\pE \models \cA_{\cX, k}$ satisfy $\frac{1}{\alpha n}\sum_{i \in \cI}\pE[w_i] > \frac{\alpha}{2}$, and let $M \coloneqq \pE[\mu\mu^\top]$. Let $\Pi$ be any orthogonal projector on $\R^d$ (not an indeterminate) such that $v^\top M v \leq \gamma$ for every unit vector $v \in \R^d$ with $\Pi v = 0$. Then
\[
\norm{(I - \Pi)\mu^*}_2^2 \lesssim \frac{t}{\alpha^{2/t}} + \frac{\gamma}{\alpha}.
\]
\end{lemma}
\begin{proof}
If $(I - \Pi)\mu^* = 0$, the bound is trivial. Otherwise, let $v = (I - \Pi)\mu^* / \norm{(I - \Pi)\mu^*}_2$, so that $\Pi v = 0$ and $\iprod{\mu^*, v} = \norm{(I - \Pi)\mu^*}_2$. Applying \cref{lem:biasvariance}, bounding the normalized bias by $O(t\,\alpha^{-2/t})$ using \cref{lem:biasbound}, and using $v^\top M v \leq \gamma$ gives
\[
\norm{(I - \Pi)\mu^*}_2^2 = \iprod{\mu^*, v}^2 \lesssim \frac{t}{\alpha^{2/t}} + \frac{\gamma}{\alpha}. \qedhere
\]
\end{proof}

\subsubsection{The private subspace estimator}\label{sec:puttingtogether}
We now combine the above into our private subspace estimator and prove its guarantee.

\begin{algorithmbox}[Private subspace estimation]\label{alg:privatesubspace}
\textbf{Input:} a data set $\cX = \{X_1, \dots, X_n\} \subseteq \R^d$ and parameters $\alpha, \varepsilon, \beta, R, t$.
\begin{enumerate}
\item Sample the public random-sign map $\scrA$ with $p$ chosen as in \eqref{eqn:ripparameters}, and set $\eta = t\, \alpha^{1-2/t}$ and $r = C_0\alpha^{-2 + 2/t}$ (where $C_0$ is the constant from \cref{lem:nucleartail}).
\item Sample $\theta \in \Theta$ from the density proportional to $P_\cX$ in \eqref{eqn:mixture-density}.
\item Output the projector $\widehat{\Pi}$ and the matrix $U$ computed by \cref{alg:decoding} on input $\theta$, tolerance $\eta$ and rank $r$.
\end{enumerate}
\end{algorithmbox}

\begin{theorem}[Privately estimating a subspace]\label{thm:privatesubspace}
Let $t \geq 2$ be even, and let $\alpha, \varepsilon \in (0, 1]$, $\beta \in (0, 1/2]$ and $R \geq 1$. Then \cref{alg:privatesubspace} is $\varepsilon$-DP. Moreover, there exists an absolute constant $C > 0$ such that if
\begin{align*}
n \geq \frac{C}{\varepsilon\alpha^3}\left(p\log\frac{2R^2+\eta}{\eta} + \log\frac{2}{\beta} + \log\frac{2}{\varepsilon\alpha}\right),
\end{align*}
then with probability at least $1 - \beta$, the output $\widehat{\Pi}$ is an orthogonal projector of rank at most $r = O(\alpha^{-2 + 2/t})$ such that every plausible mean $\mu'$ satisfies
\begin{align*}
\norm{(I - \widehat{\Pi})\mu'}_2 \lesssim \sqrt{t}\, \alpha^{-1/t}.
\end{align*}
In particular, if $\cX$ satisfies \cref{assump:moments} with mean $\mu^*$ satisfying $\norm{\mu^*}_2 \leq R$, then $\norm{(I - \widehat{\Pi})\mu^*}_2 \lesssim \sqrt{t}\, \alpha^{-1/t}$ with probability at least $1 - \beta$.
\end{theorem}
Since $p = O\left(d\, \alpha^{-4+4/t} + \log(1/\beta)\right)$ and $\log\frac{2R^2+\eta}{\eta} = O\left(\log\frac{2R}{\alpha}\right)$ for our choice of $\eta$, the condition on $n$ is satisfied if $n \geq C \cdot \left(d\, \alpha^{-7+4/t} + \alpha^{-3}\log(1/\beta)\right) \cdot \log\left(\frac{2R}{\varepsilon\alpha}\right) / \varepsilon$ for a sufficiently large absolute constant $C$.

\begin{proof}
\emph{Privacy.} By \cref{lem:privacy}, the sampled sketch $\theta$ is $\varepsilon$-DP. The random-sign map $\scrA$ is independent of the data, and the output $\widehat{\Pi}$ is computed from $\theta$ and $\scrA$ by post-processing (\cref{alg:decoding}). Hence \cref{alg:privatesubspace} is $\varepsilon$-DP.

\emph{Utility.} If $\cA_{\cX, \alpha n}$ has no integral solution, then there are no plausible means and the utility claim holds vacuously. Assume therefore that $\cA_{\cX, \alpha n}$ admits at least one integral solution. By our choice of $p$ in \eqref{eqn:ripparameters}, the RIP event $\cE_{\mathrm{RIP}}$ holds with probability at least $1 - \beta/2$. Conditioned on $\cE_{\mathrm{RIP}}$, \cref{lem:good-witness} guarantees that with probability at least $1 - \beta/2$ the sampled candidate $\theta$ lies in $\cG_{\cX}$ and therefore admits a witness $\pE \models \cA_{\cX, k}$ with $k \geq \frac{9}{10}\alpha n$, $\norm{\scrA(M) - \theta}_2 \leq \eta$ for $M \coloneqq \pE[\mu\mu^\top]$, and overlap $\frac{1}{\alpha n}\sum_{i=1}^n \pE[w_i w'_i] > \frac{\alpha}{2}$ with every integral solution $(w', Y', \mu')$ of $\cA_{\cX, \alpha n}$. By a union bound, both events hold simultaneously with probability at least $1 - \beta$.

On this combined event, since $k \geq \frac{9}{10}\alpha n$ and $r_0 = C_0\alpha^{-4+4/t} \geq C_0/\alpha$, \cref{lem:nucleartail} gives $\lambda_{r+1}(M) = O(\alpha^{1-2/t})$ and $\norm{M - M_{r_0}}_* = O(1/\alpha)$. By the second item of \cref{lem:ripconsequences}, together with our choices $\eta = t\,\alpha^{1-2/t}$ and $\sqrt{r_0} = \Omega(\alpha^{-2+2/t})$ in \eqref{eqn:ripparameters}, every unit vector $v \in \R^d$ with $\widehat{\Pi}v = 0$ satisfies
\[
v^\top M v \leq \lambda_{r+1}(M) + O\left(\eta + \frac{\norm{M - M_{r_0}}_*}{\sqrt{r_0}}\right) = O\left(t\,\alpha^{1-2/t}\right).
\]
Finally, applying \cref{lem:subspace} with $\Pi = \widehat{\Pi}$ and $\gamma = O(t\,\alpha^{1-2/t})$ gives $\norm{(I - \widehat{\Pi})\mu'}_2^2 = O(t\,\alpha^{-2/t})$, and taking square roots gives the first claim. The final claim follows immediately because $\mu^*$ is a plausible mean by \cref{obs:inliers-plausible}.
\end{proof}

\subsection{Strong contamination}\label{sec:strong}
We now explain what changes under strong contamination. Suppose that $\cX$ satisfies \cref{assump:strong} with mean $\mu^*$ satisfying $\norm{\mu^*}_2 \leq R$, and let $\cI$ be a set of $\alpha n$ indices with $X_i = X_i^*$ for all $i \in \cI$. Applying the surviving-inlier moment bound \eqref{eqn:strong-inlier-moments} with $s = t$, together with \Hoelder's inequality for the uniform distribution over $\cI$, gives for every unit vector $v$ that
\begin{align*}
\frac{1}{\alpha n} \sum_{i \in \cI} \iprod{X_i - \mu^*, v}^2 \leq \left(\frac{1}{\alpha n} \sum_{i \in \cI} \iprod{X_i - \mu^*, v}^t\right)^{2/t} \leq \left(\frac{t^{t/2}}{\alpha}\right)^{2/t} = \kappa, \qquad \text{where } \kappa \coloneqq t\,\alpha^{-2/t}.
\end{align*}
Thus the inliers have covariance at most $\kappa \cdot I_d$ and $t$-th moments larger by a factor of $1/\alpha$. Accordingly, we let $\cA^{\mathrm{str}}_{\cX, k}$ be the polynomial system obtained from the system $\cA_{\cX, k}$ in \eqref{eqn:system} by replacing the covariance bound $2 \cdot I_d$ with $\kappa \cdot I_d$, and the moment bound $t^{t/2}\norm{v}_2^t$ with $\frac{1}{\alpha}\, t^{t/2}\norm{v}_2^t$. The integral solution supported on $\cI$, with $Y_i = \mu^*$ for $i \notin \cI$ and $\mu = \mu^*$, is feasible for $\cA^{\mathrm{str}}_{\cX, \alpha n}$ by the moment and covariance bounds above. We define plausible means with respect to $\cA^{\mathrm{str}}_{\cX, \alpha n}$.

We run the mechanism of \cref{alg:privatesubspace} with $\cA^{\mathrm{str}}_{\cX, k}$ in place of $\cA_{\cX, k}$, with the same rank parameters $r = C_0\alpha^{-2+2/t}$ and $r_0 = C_0\alpha^{-4+4/t}$ (and $p$ as in \eqref{eqn:ripparameters}), and with the tolerance
\begin{align}\label{eqn:strongparameters}
\eta \coloneqq \kappa\, \alpha^{1-2/t} = t\,\alpha^{1-4/t}.
\end{align}
The privacy analysis of \cref{lem:zero-out,lem:shiftedsensitivity,lem:privacy} only uses the selection and agreement constraints, which are unchanged. Hence the mechanism is again $\varepsilon$-DP. In the utility analysis, the following changes occur.
\begin{itemize}
    \item \cref{lem:highscoreimpliesoverlap,lem:biasvariance} and \cref{lem:good-witness} only use the selection constraints and the existence of the integral solution, so they hold verbatim.
    \item In the proof of the bias bound of \cref{lem:biasbound}, both moment terms (for the integral solution and for $(Y, \mu)$) are now bounded by $\frac{1}{\alpha}\, t^{t/2}$ instead of $t^{t/2}$, so the moment transfer multiplies the numerator by $1/\alpha$. Dividing by the overlap $\alpha/2$ and taking the $(2/t)$-th power bounds the normalized bias by $O(t\,\alpha^{-4/t})$. Consequently, the localization bound of \cref{lem:subspace} holds with $\norm{(I - \Pi)\mu^*}_2^2 \lesssim t\,\alpha^{-4/t} + \gamma/\alpha$.
    \item In \cref{lem:decomposition}, the covariance constraint of $\cA^{\mathrm{str}}$ gives $\norm{\xi}_2^4 \leq \kappa\norm{\xi}_2^2$, and hence $\Tr(\pE[\xi\xi^\top]) \leq \kappa$. By the same covariance constraint, property (P3) becomes $A(I_n - T)A^\top \preceq \kappa \cdot I_d$, so the trace step in the proof of \cref{lem:spectral-split} gives $\Tr(AT_{\mathrm{low}}A^\top) \leq 2\kappa\,\Tr(T_{\mathrm{low}})$ in place of $4\,\Tr(T_{\mathrm{low}})$.
    \item Consequently, in \cref{lem:spectral-split}, for $k \geq \frac{9}{10}\alpha n$ we still have $\rank(L) = O(1/\alpha)$ while $\Tr(N) = O(\kappa/\alpha)$. The proof of \cref{lem:nucleartail} with the same constant $C_0$ therefore gives $\lambda_{s+1}(M) \lesssim \kappa/(\alpha s)$ and $\norm{M - M_s}_* \lesssim \kappa/\alpha$ for every integer $s \geq C_0/\alpha$; in particular, $\lambda_{r+1}(M) \lesssim \kappa\alpha^{1-2/t}$ and $\norm{M - M_{r_0}}_* \lesssim \kappa/\alpha$.
\end{itemize}

\begin{theorem}[Privately estimating a subspace under strong contamination]\label{thm:privatesubspacestrong}
Let $t \geq 2$ be even, and let $\alpha, \varepsilon \in (0, 1]$, $\beta \in (0, 1/2]$ and $R \geq 1$. Then the mechanism above is $\varepsilon$-DP. Moreover, if $n$ satisfies the condition of \cref{thm:privatesubspace} with $\eta$ as in \eqref{eqn:strongparameters}, then with probability at least $1 - \beta$, the output $\widehat{\Pi}$ is an orthogonal projector of rank at most $r = O(\alpha^{-2+2/t})$ such that every plausible mean $\mu'$ satisfies
\begin{align*}
\norm{(I - \widehat{\Pi})\mu'}_2 \lesssim \sqrt{t}\, \alpha^{-2/t}.
\end{align*}
In particular, if $\cX$ satisfies \cref{assump:strong} with mean $\mu^*$ satisfying $\norm{\mu^*}_2 \leq R$, then $\norm{(I - \widehat{\Pi})\mu^*}_2 \lesssim \sqrt{t}\, \alpha^{-2/t}$ with probability at least $1 - \beta$.
\end{theorem}
\begin{proof}
We follow the proof of \cref{thm:privatesubspace} with the changes listed above. If $\cA^{\mathrm{str}}_{\cX, \alpha n}$ has no integral solution, the first claim holds vacuously. Otherwise, conditioned on $\cE_{\mathrm{RIP}}$ (which holds with probability at least $1 - \beta/2$), \cref{lem:good-witness} gives with probability at least $1 - \beta/2$ a candidate $\theta \in \cG_{\cX}$ with a witness $\pE \models \cA^{\mathrm{str}}_{\cX, k}$ at some level $k \geq \frac{9}{10}\alpha n$ whose overlap with every integral solution of $\cA^{\mathrm{str}}_{\cX, \alpha n}$ exceeds $\alpha/2$. Let $M = \pE[\mu\mu^\top]$. By the last item above, $\lambda_{r+1}(M) = O(\kappa\alpha^{1-2/t})$ and $\norm{M - M_{r_0}}_* = O(\kappa/\alpha)$. With $\eta = \kappa\alpha^{1-2/t}$ and $\sqrt{r_0} = \Omega(\alpha^{-2+2/t})$, the second item of \cref{lem:ripconsequences} shows that every unit vector $v$ with $\widehat{\Pi}v = 0$ satisfies
\begin{align*}
v^\top M v \leq \lambda_{r+1}(M) + O\left(\eta + \frac{\norm{M - M_{r_0}}_*}{\sqrt{r_0}}\right) = O\left(\kappa\,\alpha^{1-2/t}\right) = O\left(t\,\alpha^{1-4/t}\right).
\end{align*}
Applying the strong-contamination version of \cref{lem:subspace} (from the second item above) with $\Pi = \widehat{\Pi}$ and $\gamma = O(t\,\alpha^{1-4/t})$ gives $\norm{(I - \widehat{\Pi})\mu'}_2^2 = O(t\,\alpha^{-4/t})$, and taking square roots gives the first claim. The last claim follows since $\mu^*$ is a plausible mean under \cref{assump:strong}. As shown at the beginning of this subsection, the integral solution supported on $\cI$ is feasible for $\cA^{\mathrm{str}}_{\cX, \alpha n}$.
\end{proof}

\subsection{From a subspace to a list}\label{sec:aggregation}
In this subsection, we turn the subspace released by the first stage into a short list of candidate means. Let $\widehat{\Pi}$ be the projector output by the first stage. Recall that \cref{alg:decoding} outputs either $0$ or an orthogonal projector of rank $\min\{r, d\}$, where $r = C_0\alpha^{-2+2/t} = O(\alpha^{-2+2/t})$ is the rank parameter of the first stage (\cref{thm:privatesubspace,thm:privatesubspacestrong}). If $\widehat{\Pi} = 0$, our algorithm outputs $\{0\}$. Otherwise, we assume for simplicity that $\widehat{\Pi}$ has rank exactly $r$; the case $d < r$ is identical because every sample-size condition below becomes weaker when the dimension decreases, and all algorithmic parameters below are computed from the public rank parameter $r$ rather than the rank of $\widehat{\Pi}$.

Let $U \in \R^{d \times r}$ be the matrix with orthonormal columns returned by \cref{alg:decoding} so that $\widehat{\Pi} = UU^\top$, and let $\vartheta \coloneqq U^\top \mu^* \in \R^r$ be the coordinates of $\widehat{\Pi}\mu^* = U\vartheta$. For every $c \in \R^r$, decomposing $Uc - \mu^* = U(c - \vartheta) - (I - \widehat{\Pi})\mu^*$ into its components in the range of $\widehat{\Pi}$ and its orthogonal complement and using $\norm{U(c - \vartheta)}_2 = \norm{c - \vartheta}_2$, we have
\begin{align}\label{eqn:pythagoras}
\norm{Uc - \mu^*}_2^2 = \norm{c - \vartheta}_2^2 + \norm{(I - \widehat{\Pi})\mu^*}_2^2.
\end{align}
The second term is the squared distance from $\mu^*$ to the released subspace, which with probability at least $1 - \beta$ is $O(t\,\alpha^{-2/t})$ in the additive model (\cref{thm:privatesubspace}) and $O(t\,\alpha^{-4/t})$ in the strong model (\cref{thm:privatesubspacestrong}). %
It therefore remains to privately output a short list of vectors in $\R^r$ containing a point close to $\vartheta$, a list decoding problem in dimension $r = O(\alpha^{-2+2/t})$ instead of $d$. We solve this low-dimensional problem by subsample-and-aggregate, splitting the projected points into random subsamples, running our nonprivate list decoder on each subsample, and privately aggregating the resulting candidates with DensestBall. We defer the proofs of the intermediate lemmas in this subsection to \cref{sec:aggregation-proofs}.

\subsubsection{Certified subsamples after a private projection}
Recall from \cref{def:momentcertificate} that the inliers have a degree-$t$ moment certificate of scale $M = \sqrt{t}$ around $\mu^*$ under \cref{assump:moments}, and of scale $M = \sqrt{t}\,\alpha^{-1/t}$ under \cref{assump:strong}. The next lemma shows that projecting the points preserves such a certificate.

\begin{lemma}[Projection preserves certificates]
\torestate{\label{lem:projectedcertificate}
Let $U \in \R^{d \times r}$ have orthonormal columns.
Suppose that $\{x_i\}_{i \in I} \subseteq \R^d$ has a degree-$t$ moment certificate of scale $M$ around $\mu \in \R^d$.
Then $\{U^\top x_i\}_{i \in I}$ has a degree-$t$ moment certificate of scale $M$ around $U^\top \mu$.
}
\end{lemma}

\Cref{lem:projectedcertificate} holds deterministically for every matrix $U$ with orthonormal columns, so it applies to the output of the first stage even though $U$ depends on the data. That data dependence does matter for the next step, since the projected inliers are no longer independent samples even when the original inliers were. We bypass this dependence by conditioning on the data and on $U$, and using fresh randomness only to partition the projected points into subsamples. The following lemma shows, via matrix concentration for sampling without replacement \cite{tropp2012user, gross2010note} applied to $r^{t/2} \times r^{t/2}$ tensor matrices, that every random subsample inherits a moment certificate from the inliers. Moreover, $r$ only depends on $\alpha$ and $t$, making the required subsample size completely independent of $d$ and $R$ (whereas the unprojected baseline of \cref{cor:baseline} has $r = d$).

\begin{lemma}[Subsampling preserves certificates]
\torestate{\label{lem:certifiedsubsamples}
Let $z_1, \dots, z_n \in \R^r$, let $\vartheta \in \R^r$, and let $\beta \in (0, 1)$.
Suppose that a set $I \subseteq [n]$ of size $\alpha n$ has a degree-$t$ moment certificate of scale $M$ around $\vartheta$.
Suppose we draw a uniformly random permutation of $[n]$ independently of the points and use it to partition $[n]$ into $T$ subsamples of $n/T$ indices each, where $T$ divides $n$.
There exist absolute constants $C, C_1 > 0$ such that if
\begin{align*}
\frac{n}{T} \geq \frac{C\, r^{t/2}}{\alpha} \log\left(\frac{2T\, r^{t/2}}{\beta}\right),
\end{align*}
then with probability at least $1 - \beta$, every subsample contains a set $G$ of $\alpha n/(4T)$ indices whose points have a degree-$t$ moment certificate of scale $C_1 M$ around $\vartheta$.
Moreover, the empirical mean $\bar{z}_G$ of these points satisfies $\norm{\bar{z}_G - \vartheta}_2 \leq C_1 M$, and these points also have a degree-$t$ moment certificate of scale $2 C_1 M$ around $\bar{z}_G$.
}
\end{lemma}

\subsubsection{Nonprivate list decoding on a subsample}
On each subsample, we run our nonprivate list decoder (\cref{alg:nonprivateld} of \cref{sec:nonprivateld}), with the certified subset $G$ from \cref{lem:certifiedsubsamples} playing the role of the inliers and its empirical mean $\bar{z}_G$ playing the role of $\mu^*$. Adjusting the parameters of \cref{alg:nonprivateld} to the subsample size, we get the following guarantee.

\begin{lemma}[Decoding a certified subsample]
\torestate{\label{lem:subsampledecoding}
Let $t \geq 2$ be even, and let $M > 0$ and $\vartheta \in \R^r$.
Let $n$ and $T$ be positive integers such that $T$ divides $n$ and $\alpha n \geq 4T$, and let $B$ be a multiset of $n/T$ points in $\R^r$.
Let $C_1$ be the absolute constant of \cref{lem:certifiedsubsamples}.
There exist absolute constants $C_S, C_{\mathrm{dec}} > 0$ such that if we run \cref{alg:nonprivateld} on $B$ with inlier fraction $\alpha/4$, moment scale $2C_1 M$, and list size $S \coloneqq C_S/\alpha$ (returning $S$ copies of the zero vector if the relaxation is infeasible), then the output is always a list of $S$ vectors, counted with multiplicity.
Moreover, if $B$ contains a set $G$ of $\alpha n/(4T)$ points whose empirical mean $\bar{z}_G$ satisfies $\norm{\bar{z}_G - \vartheta}_2 \leq C_1 M$ and which have a degree-$t$ moment certificate of scale $2C_1 M$ around $\bar{z}_G$, then with probability at least $99/100$, one of the output vectors lies within distance $C_{\mathrm{dec}} M \alpha^{-1/t}$ of $\vartheta$.
}
\end{lemma}

The decoder does not need to know $G$; we note that $G$ is used only in the analysis.

\subsubsection{Private aggregation with DensestBall}
We aggregate the candidates from the subsamples using the private DensestBall algorithm of \cite{ghazi2020differentially}. This subroutine uses addition--deletion adjacency, under which two multisets are neighboring if one is obtained from the other by adding or deleting a single point.

\begin{fact}[Private DensestBall \cite{ghazi2020differentially}]\label{fact:densestball}
For every $\gamma \in (0,1)$, there is a constant $C_\gamma$ such that the following holds.
There is an algorithm whose input is a multiset of points in the unit ball $\B_r$, a radius $\rho \in (0,1)$, a privacy parameter $\varepsilon \in (0, 1]$ and a failure probability $\beta \in (0,1)$.
This algorithm is $\varepsilon$-DP with respect to addition--deletion adjacency.
With probability at least $1 - \beta$, it outputs a center $c$ with the following property.
If some ball of radius $\rho$ contains $N$ of the points, then the ball of radius $(1+\gamma)\rho$ around $c$ contains at least
\begin{align*}
N - C_\gamma \cdot \frac{r}{\varepsilon} \log\left(2 + \frac{r}{\beta\rho}\right)
\end{align*}
of the points.
Its running time is polynomial in the number of points, $r$, $1/\beta$ and $\log(1/\rho)$.
\end{fact}

A single call to DensestBall finds one dense region, whereas the subsample candidates may form up to $S$ dense clusters (where $S$ is the list length per subsample), only one of which is guaranteed to lie near $\vartheta$. We therefore run DensestBall repeatedly, pruning all points inside each returned ball before the next round.

\begin{algorithmbox}[DensestBall-and-prune]\label{alg:aggregation}
\textbf{Input:} positive integers $T$ and $S$, a multiset $\cY_0 \subseteq \R^r$ of $TS$ points of norm at most $R$, a radius $\Delta > 0$, a privacy parameter $\varepsilon \in (0, 1]$ and a failure probability $\beta \in (0,1)$.
\begin{enumerate}
\item If $\Delta \geq R$, output $\{0\}$. Otherwise, fix a constant $\gamma \in (0, 1)$ (say $\gamma = 1/2$).
\item For $j = 1, \dots, 2S$, run the algorithm of \cref{fact:densestball} on $\cY_{j-1}/R$ with radius $\Delta/R$, privacy parameter $\varepsilon/(4S^2)$ and failure probability $\beta/(2S)$, let $c_j$ be its output center multiplied by $R$, and set $\cY_j = \{y \in \cY_{j-1} : \norm{y - c_j}_2 > (1+\gamma)\Delta\}$.
\item Output $\{c_1, \dots, c_{2S}\}$.
\end{enumerate}
\end{algorithmbox}

\begin{theorem}[Guarantees of DensestBall-and-prune]
\torestate{\label{thm:aggregation}
Let $\varepsilon \in (0, 1]$ and $\beta \in (0, 1)$, and let $\cY_0$ be the union, as a multiset, of $T$ lists of exactly $S$ candidates each, all of norm at most $R$.
Suppose that the partition of the data set into $T$ subsamples is drawn independently of the data, and that each list is computed from its subsample by a fixed, possibly randomized, procedure.
Then \cref{alg:aggregation} is $\varepsilon$-DP with respect to the data set.
Moreover, let $\vartheta \in \R^r$, and suppose that $\norm{\vartheta}_2 \leq R$, that at least $9T/10$ of the lists contain a candidate within distance $\Delta$ of $\vartheta$, and that
\[
T \geq C \cdot \frac{S^2 r}{\varepsilon} \log\left(2 + \frac{rSR}{\beta\Delta}\right)
\]
for a sufficiently large absolute constant $C$.
Then with probability at least $1 - \beta$, the output contains some $c_j$ with $\norm{c_j - \vartheta}_2 \lesssim \Delta$.
}
\end{theorem}

\subsubsection{The complete algorithm}\label{sec:completealgorithm}
We now combine the two stages into our complete algorithm. We set $M \coloneqq \sqrt{t}$ in the additive model and $M \coloneqq \sqrt{t}\,\alpha^{-1/t}$ in the strong model, which is the scale of the inlier moment certificate around $\mu^*$ noted after \cref{def:momentcertificate}. In both models, the first-stage guarantee reads $\norm{(I - \widehat{\Pi})\mu^*}_2 \lesssim M\alpha^{-1/t}$. We set the per-subsample list length to $S \coloneqq C_S/\alpha$, the aggregation radius to $\Delta \coloneqq C_{\mathrm{dec}} M\alpha^{-1/t}$ (where $C_S, C_{\mathrm{dec}}$ are the absolute constants of \cref{lem:subsampledecoding}), and the number of subsamples to $T$ (chosen in \cref{thm:mainprecise}). All of these parameters are public.

\begin{algorithmbox}[Private list-decodable mean estimation]\label{alg:complete}
\textbf{Input:} a data set $\cX = \{X_1, \dots, X_n\} \subseteq \R^d$ and parameters $\alpha, \varepsilon, \beta, R, t$.
\begin{enumerate}
\item \textbf{Private projection.} Run the private subspace estimator with privacy parameter $\varepsilon/2$ and failure probability $\beta/4$ (\cref{alg:privatesubspace} in the additive model, or its variant from \cref{sec:strong} in the strong model), and let $\widehat{\Pi}$ be its output. If $\widehat{\Pi} = 0$, output $\{0\}$. Otherwise, let $U$ be the matrix with orthonormal columns from the second step of \cref{alg:decoding}, satisfying $\widehat{\Pi} = UU^\top$.
\item \textbf{Fresh random subsamples.} Draw a uniformly random permutation of $[n]$, independently of everything else, and use it to partition $[n]$ into $T$ subsamples of $n/T$ indices each.
\item \textbf{Nonprivate decoding.} On each subsample, run the decoder of \cref{lem:subsampledecoding} on the projected points $\{U^\top X_i\}$ of that subsample using independent randomness, and project every output candidate onto the ball $R\B_r$. Let $\cY_0$ be the union of the $T$ resulting lists as a multiset.
\item \textbf{Private aggregation.} Run \cref{alg:aggregation} on $T$, $S$ and $\cY_0$ with radius $\Delta$, privacy parameter $\varepsilon/2$ and failure probability $\beta/4$, and let $\cL_{\mathrm{agg}}$ be its output.
\item \textbf{Lift.} Output the list $\{Uc : c \in \cL_{\mathrm{agg}}\}$.
\end{enumerate}
\end{algorithmbox}

\begin{theorem}[Private list-decodable mean estimation, precise version]\label{thm:mainprecise}
Let $t \geq 2$ be even, and let $\alpha, \varepsilon \in (0, 1]$, $\beta \in (0, 1/2]$ and $R \geq 1$.
Let $\cX \subseteq \R^d$ be a data set of size $n$, and let $T \leq \alpha n/4$ be a positive integer that divides $n$.
Then \cref{alg:complete} with $T$ subsamples is $\varepsilon$-DP, and its output is a list of $O(1/\alpha)$ vectors.
Moreover, let $r = O(\alpha^{-2+2/t})$ be the rank parameter of \cref{thm:privatesubspace}.
Suppose that $\cX$ satisfies \cref{assump:moments} in the additive model or \cref{assump:strong} in the strong model, with a vector $\mu^*$ satisfying $\norm{\mu^*}_2 \leq R$.
Suppose that $n$ satisfies the sample-size condition of \cref{thm:privatesubspace} with privacy parameter $\varepsilon/2$ and failure probability $\beta/4$ (using $\eta$ from \eqref{eqn:strongparameters} in the strong model), and that
\begin{align*}
T \geq \frac{C\, r}{\varepsilon\alpha^2} \log\frac{2rR}{\alpha\beta} \qquad \text{and} \qquad \frac{n}{T} \geq \frac{C\, r^{t/2}}{\alpha} \log\frac{8T\, r^{t/2}}{\beta}
\end{align*}
for a sufficiently large absolute constant $C$.
Then with probability at least $1 - \beta$, the output contains some $\widehat{\mu}$ with $\norm{\widehat{\mu} - \mu^*}_2 \lesssim M\alpha^{-1/t}$, that is, $\lesssim \sqrt{t}\,\alpha^{-1/t}$ in the additive model and $\lesssim \sqrt{t}\,\alpha^{-2/t}$ in the strong model.
\end{theorem}

\begin{proof}
\emph{Privacy and list size.}
The first stage is $(\varepsilon/2)$-DP by \cref{thm:privatesubspace,thm:privatesubspacestrong}, and the same holds for the matrix $U$ because \cref{alg:decoding} computes $U$ from the private sketch by post-processing. If $\widehat{\Pi} = 0$, the algorithm outputs $\{0\}$ by post-processing $\widehat{\Pi}$.

Otherwise, fix any outcome $U$ of the first stage. Every record belongs to exactly one subsample, every subsample contributes exactly $S$ candidates (counted with multiplicity) by \cref{lem:subsampledecoding}, and both the partition and the nonprivate decoders use randomness independent of the data. Hence \cref{thm:aggregation} guarantees that steps 2--4 are $(\varepsilon/2)$-DP with respect to the input data set. Since step 5 post-processes $U$ and the output of step 4, adaptive composition implies that \cref{alg:complete} is $\varepsilon$-DP.

For the list size, \cref{alg:aggregation} outputs at most $2S = O(1/\alpha)$ vectors.

\emph{The good events.}
We consider the first-stage event
\begin{enumerate}
\item[(E1)] The first stage outputs $\widehat{\Pi}$ satisfying $\norm{(I - \widehat{\Pi})\mu^*}_2 \lesssim M\alpha^{-1/t}$.
\end{enumerate}
If (E1) holds and $\widehat{\Pi} = 0$, the output vector $0$ already satisfies $\norm{0 - \mu^*}_2 = \norm{(I - \widehat{\Pi})\mu^*}_2 \lesssim M\alpha^{-1/t}$.

We now assume that $\widehat{\Pi} \neq 0$. Letting $\widehat{\Pi} = UU^\top$ as in \cref{alg:complete} with $\vartheta = U^\top\mu^*$, we condition on the data and on $U$, and we consider the following three events for the second stage.
\begin{enumerate}
\item[(E2)] Every subsample contains a set $G$ of $\alpha n/(4T)$ indices with the properties of \cref{lem:certifiedsubsamples}. In particular, the empirical mean $\bar{z}_G$ of the projected points in $G$ lies within distance $C_1 M$ of $\vartheta$, and these points have a degree-$t$ moment certificate of scale $2C_1 M$ around $\bar{z}_G$.
\item[(E3)] At least $9T/10$ of the subsample lists contain a candidate within distance $\Delta$ of $\vartheta$.
\item[(E4)] Some center $c \in \cL_{\mathrm{agg}}$ output by step 4 satisfies $\norm{c - \vartheta}_2 \lesssim \Delta$.
\end{enumerate}
We show that each event fails with probability at most $\beta/4$ conditioned on the preceding events, and that all four events together imply the claimed error bound.

\emph{Failure probability of (E1).}
Applying \cref{thm:privatesubspace} in the additive model or \cref{thm:privatesubspacestrong} in the strong model with privacy parameter $\varepsilon/2$ and failure probability $\beta/4$ shows that (E1) fails with probability at most $\beta/4$.

\emph{Failure probability of (E2), given (E1).}
The inliers have a degree-$t$ moment certificate of scale $M$ around $\mu^*$, so \cref{lem:projectedcertificate} guarantees that the projected inliers $\{U^\top X_i\}_{i \in \cI}$ have a degree-$t$ moment certificate of scale $M$ around $\vartheta$. Applying \cref{lem:certifiedsubsamples} with failure probability $\beta/4$ requires
\[
\frac{n}{T} \geq \frac{C_0\, r^{t/2}}{\alpha}\log\frac{8T\, r^{t/2}}{\beta},
\]
where $C_0$ is the absolute constant of \cref{lem:certifiedsubsamples}. This holds directly by our hypothesis on $n/T$ whenever $C \geq C_0$, so (E2) fails with probability at most $\beta/4$.

\emph{Failure probability of (E3), given (E1) and (E2).}
Since $T \leq \alpha n/4$ and $T$ divides $n$, \cref{lem:subsampledecoding} applies to every subsample and shows that each subsample list contains a candidate within distance $\Delta = C_{\mathrm{dec}}M\alpha^{-1/t}$ of $\vartheta$ with probability at least $99/100$, independently across subsamples. Projecting each candidate onto $R\B_r$ does not increase its distance to $\vartheta$, because $\norm{\vartheta}_2 \leq \norm{\mu^*}_2 \leq R$.

By a Chernoff bound, (E3) fails with probability at most $\exp(-cT)$ for an absolute constant $c > 0$. Since $r, R \geq 1$, $\alpha, \varepsilon \leq 1$, and $\beta \leq 1/2$, we have $\log(2rR/(\alpha\beta)) = \Omega(\log(4/\beta))$, so our lower bound on $T$ ensures $\exp(-cT) \leq \beta/4$ for a sufficiently large absolute constant $C$.

\emph{Failure probability of (E4), given (E1) to (E3).}
We have $\Delta = \Omega(M) = \Omega(1)$ and $S = O(1/\alpha)$. With $\varepsilon/2$ and $\beta/4$ in place of $\varepsilon$ and $\beta$, the right-hand side of the condition on $T$ in \cref{thm:aggregation} is
\[
O\left(\frac{S^2 r}{\varepsilon}\log\left(2 + \frac{rSR}{\beta\Delta}\right)\right) = O\left(\frac{r}{\varepsilon\alpha^2}\log\frac{2rR}{\alpha\beta}\right),
\]
so our lower bound on $T$ implies the hypothesis of \cref{thm:aggregation} for a sufficiently large absolute constant $C$. Since $\norm{\vartheta}_2 \leq R$ and at least $9T/10$ lists contain a candidate within distance $\Delta$ of $\vartheta$ under (E3), \cref{thm:aggregation} shows that (E4) fails with probability at most $\beta/4$.

\emph{Conclusion.}
By the chain rule, with probability at least $1 - \beta$, either (E1) holds with $\widehat{\Pi} = 0$ (in which case the output $0$ satisfies the claim), or all four events hold simultaneously.

In the latter case, let $c \in \cL_{\mathrm{agg}}$ be the center guaranteed by (E4). By the Pythagorean identity \eqref{eqn:pythagoras} and events (E1) and (E4), the lifted vector $\widehat{\mu} = Uc$ in the output satisfies
\begin{align*}
\norm{\widehat{\mu} - \mu^*}_2 \leq \norm{c - \vartheta}_2 + \norm{(I - \widehat{\Pi})\mu^*}_2 \lesssim \Delta + M\alpha^{-1/t} \lesssim M\alpha^{-1/t}.
\end{align*}
This concludes the proof.
\end{proof}

We deduce \cref{thm:mainadditive,thm:mainstrong} from \cref{thm:mainprecise} in \cref{sec:aggregation-proofs} by choosing $T$ and translating the conditions of \cref{thm:mainprecise} into the sample complexity bounds of our main theorems.

\begin{remark}[Subsample-and-aggregate without projection]\label{cor:baseline}
Skipping the first stage of \cref{alg:complete} (setting $U = I_d$, $r = d$, and running step 4 with privacy parameter $\varepsilon$) gives the unprojected baseline discussed in \cref{sec:overview-baseline}. Repeating the privacy and utility bounds for (E2)--(E4) in the proof of \cref{thm:mainprecise} with $r = d$ shows that this algorithm is $\varepsilon$-DP and outputs $O(1/\alpha)$ vectors containing some $\widehat{\mu}$ with $\norm{\widehat{\mu} - \mu^*}_2 \lesssim M\alpha^{-1/t}$ with probability at least $1 - \beta$, provided that $\cX$ satisfies \cref{assump:moments} (with $M = \sqrt{t}$) or \cref{assump:strong} (with $M = \sqrt{t}\,\alpha^{-1/t}$) for a vector $\mu^*$ with $\norm{\mu^*}_2 \leq R$, $T \mid n$ with $T \leq \alpha n/4$, and
\[
T \geq \frac{C\, d}{\varepsilon\alpha^2} \log\frac{2dR}{\alpha\beta}, \qquad \frac{n}{T} \geq \frac{C\, d^{t/2}}{\alpha} \log\frac{8T\, d^{t/2}}{\beta}
\]
for a sufficiently large absolute constant $C$.
\end{remark}

\begin{remark}[High-accuracy list decoding]\label{rem:highaccuracy}
The aggregation step relies on the nonprivate decoder as a black box. Any nonprivate algorithm that outputs $S$ vectors on each subsample, one of which lies within distance $\Delta$ of the inlier mean with probability at least $1 - \beta/(4T)$ (or with probability at least $99/100$ independently across subsamples conditioned on the data, as in \cref{lem:subsampledecoding}), can be plugged in so that DensestBall-and-prune privately outputs $2S$ vectors with one within distance $O(\Delta)$ of the mean.

In particular, combining subsample-and-aggregate without projection (\cref{cor:baseline}) with the high-accuracy list decoder of \cite{chen2025high}, we get an $\varepsilon$-DP algorithm for high-accuracy list decoding of identity-covariance Gaussians with error $O(\Delta)$ and list size $L = \exp(O(\log^2(1/\alpha)/\Delta^2))$. However, for lists of size $L$, the nonprivate algorithm of \cite{chen2025high} uses $d^{O(\log L)} + \exp\exp(\widetilde{O}(\log L))$ samples, and subsample-and-aggregate multiplies this sample bound by the number of subsamples, which is at least $\Omega(L^2 d/\varepsilon)$.
\end{remark}

\subsection{Computationally efficient sampling}\label{sec:efficient-sampling}

In this subsection, we explain at a high level how to implement the sampling step of \cref{alg:privatesubspace} in polynomial time while preserving $\varepsilon$-DP, using the convex volume estimation and convex-body sampling tools of \cite[Section~4]{hopkins2023robustness}. Recall that our target mechanism samples $\theta \in \Theta = (2R^2 + \eta)\B_p$ from the unnormalized mixture density
\[
P_{\cX}(\theta) = \frac{1}{1 - e^{-\varepsilon/2}} + \sum_{k=1}^{\alpha n} e^{\varepsilon \cS_{\cX, k}(\theta)/2}.
\]

\paragraph{Convex superlevel sets and inner balls.}
For each level $k \in \{1, \dots, \alpha n\}$ and threshold $u \in [0, k + 2/\varepsilon]$, consider the superlevel set
\[
K_{k, u} \coloneqq \left\{\theta \in \Theta : \cS_{\cX, k}(\theta) \geq k - u\right\}.
\]
Every nonempty set $K_{k, u}$ satisfies the three geometric properties needed by \cite{hopkins2023robustness}.
\begin{itemize}
\item \emph{Convexity.} Each set $K_{k, u}$ is convex (so $\cS_{\cX, k}$ is quasi-concave). For $u = k + 2/\varepsilon$, we have $K_{k, u} = \Theta$. For $u < k + 2/\varepsilon$, a convex combination of witnesses for $\theta_1, \theta_2 \in K_{k, u}$ gives a witness for the convex combination of $\theta_1$ and $\theta_2$, since the feasible set of $\cA_{\cX, k}$ is convex, $\scrA$ is linear, and the norm constraints are convex.
\item \emph{Computable inner ball.} At each level $k$, we minimize $\frac{1}{16}\norm{\pE[w]}_2^2$ over all $\pE \models \cA_{\cX, k}$ with $\norm{\scrA(\pE[\mu\mu^\top])}_2 \leq 2R^2$ using a single semidefinite program of size $(n + d^t)^{O(t)}$. We let $u_k^*$ be the minimum capped at $k + 2/\varepsilon$ (taking $u_k^* = k + 2/\varepsilon$ if infeasible). Whenever $u_k^* < k + 2/\varepsilon$, letting $c_k^* \coloneqq \scrA(\pE_k^*[\mu\mu^\top])$ for a minimizer $\pE_k^*$, the set $K_{k, u}$ is empty for $u < u_k^*$ and satisfies $c_k^* + \eta\B_p \subseteq K_{k, u} \subseteq \Theta$ for every $u \in [u_k^*, k + 2/\varepsilon)$. At the top threshold $u = k + 2/\varepsilon$, the lower bound $-2/\varepsilon$ in \eqref{eqn:SoSLDMEScorek} gives $K_{k, k + 2/\varepsilon} = \Theta$ regardless of feasibility.
\item \emph{Membership oracle.} Testing $\theta \in K_{k, u}$ reduces to checking feasibility of a degree-$O(t)$ sum-of-squares semidefinite program of size $(n + d^t)^{O(t)}$.
\end{itemize}

\paragraph{Decomposing the mixture into uniform components over convex bodies.}
Following \cite[Lemma~4.7]{hopkins2023robustness}, for each level $k$ we discretize $k - \cS_{\cX, k}(\theta) \in [0, k + 2/\varepsilon]$ onto the unit grid $u_{k, 0} = 0, u_{k, 1} = 1, \dots, u_{k, m_k - 1} = m_k - 1$ together with the endpoint $u_{k, m_k} = k + 2/\varepsilon$, where $m_k = O(n + 1/\varepsilon)$ is the least integer at least $k + 2/\varepsilon$. Let $\widetilde{\cS}_{\cX, k}(\theta)$ be the score obtained by rounding $k - \cS_{\cX, k}(\theta)$ up to the next grid point, and define
\[
\widetilde{P}_{\cX}(\theta) \coloneqq \frac{1}{1 - e^{-\varepsilon/2}} + \sum_{k=1}^{\alpha n} e^{\varepsilon \widetilde{\cS}_{\cX, k}(\theta)/2}.
\]
Since $\cS_{\cX, k}(\theta) - 1 \leq \widetilde{\cS}_{\cX, k}(\theta) \leq \cS_{\cX, k}(\theta)$, we have $e^{-\varepsilon/2} P_{\cX}(\theta) \leq \widetilde{P}_{\cX}(\theta) \leq P_{\cX}(\theta)$ everywhere on $\Theta$.

We define the positive weights $a_{k, m_k} \coloneqq e^{-1}$ and $a_{k, j} \coloneqq e^{\varepsilon(k - u_{k, j})/2} - e^{\varepsilon(k - u_{k, j+1})/2}$ for $0 \leq j \leq m_k - 1$. The sets $K_{k, u_{k, j}}$ are nested, so the telescoping sum $\sum_{j=0}^{m_k} a_{k, j}\,\mathbb{1}[\theta \in K_{k, u_{k, j}}]$ equals $e^{\varepsilon \widetilde{\cS}_{\cX, k}(\theta)/2}$ for every $\theta \in \Theta$. Since $K_{k, u_{k, m_k}} = \Theta$ for every level $k$, the $j = m_k$ terms fold into the uniform baseline on $\Theta$. Dropping the empty sets with $u_{k, j} < u_k^*$ and summing over $k$ expresses $\widetilde{P}_{\cX}$ as a nonnegative combination of at most $O(n(n + 1/\varepsilon))$ convex-body indicators,
\[
\widetilde{P}_{\cX}(\theta) = \left(\frac{1}{1 - e^{-\varepsilon/2}} + \alpha n e^{-1}\right)\mathbb{1}[\theta \in \Theta] + \sum_{k=1}^{\alpha n} \sum_{\substack{0 \leq j \leq m_k-1 \\ u_{k, j} \geq u_k^*}} a_{k, j}\,\mathbb{1}[\theta \in K_{k, u_{k, j}}].
\]
Sampling from the density proportional to $\widetilde{P}_{\cX}$ therefore reduces to two steps. First, we pick a component $(k, j)$ (or the baseline $\Theta$) with probability proportional to $a_{k, j}\,\mathrm{Vol}(K_{k, u_{k, j}})$ (respectively $\left(\frac{1}{1 - e^{-\varepsilon/2}} + \alpha n e^{-1}\right)\mathrm{Vol}(\Theta)$). Second, we draw $\theta$ uniformly from the chosen convex body.

\paragraph{Volume estimation and convex-body sampling via \cite{hopkins2023robustness}.}
Every remaining body $K_{k, u_{k, j}}$ in the inner sum satisfies $u_k^* \leq u_{k, j} < k + 2/\varepsilon$, so it contains the known inner ball $c_k^* + \eta\B_p$ and lies inside $\Theta = (2R^2 + \eta)\B_p$, with aspect ratio $(2R^2 + \eta)/\eta = O(R^2 \alpha^{-1+2/t})$. We can therefore apply the convex volume estimation and convex-body sampling framework of \cite[Section~4]{hopkins2023robustness}.

Concretely, we first estimate the volume of each body $K_{k, u_{k, j}}$ up to a multiplicative factor $1 \pm O(\varepsilon)$ (\cite[Lemma~4.5]{hopkins2023robustness}) and pick a component with probability proportional to its weight times its estimated volume. We then sample $\theta$ from the chosen convex body using the convex-body sampler of \cite[Lemma~4.4]{hopkins2023robustness}, whose output distribution is $(1 \pm O(\varepsilon))$-pointwise close to uniform. The uniform baseline on $\Theta$ gives every point a positive lower bound on its target weight. Setting the volume-estimation failure probability sufficiently small (which only enters logarithmically in the runtime) and returning a fallback output on timeout therefore absorbs failed volume estimates into an unconditional $(1 \pm O(\varepsilon))$-pointwise closeness to the discretized target. Together with the discretization bound and \cref{lem:privacy}, these multiplicative guarantees preserve $\varepsilon$-DP (after rescaling $\varepsilon$ by a constant factor) and the utility bound of \cref{lem:badpoints} up to constant factors, in total time $(n + d^t)^{O(t)} \cdot \poly(1/\varepsilon, 1/\alpha, \log((2R^2 + \eta)/\eta), \log(1/\beta))$ (see \cite[Theorem~4.1 and Lemma~4.7]{hopkins2023robustness}). The same reduction applies under strong contamination with $\cA^{\mathrm{str}}_{\cX, k}$.

\subsection{Missing proofs and information-theoretic results}\label{sec:ldme-deferred}
In this subsection, we present the proofs and supporting results deferred from this section. \cref{sec:aggregation-proofs} proves the intermediate lemmas for the aggregation stage together with \cref{thm:mainadditive,thm:mainstrong}. In \cref{app:lowerbounds}, we establish our information-theoretic upper and lower bounds. The linear algebra facts used in this section appear in \cref{app:linalg}.

\subsubsection{Proofs for the aggregation stage}\label{sec:aggregation-proofs}

\restatelemma{lem:projectedcertificate}
\begin{proof}
Substituting $v = Uu$ into the moment certificate of $\{x_i\}_{i \in I}$ gives a degree-$t$ SoS proof in the indeterminates $u$. For every $i \in I$, we have $\iprod{x_i - \mu, Uu} = \iprod{U^\top x_i - U^\top\mu, u}$, and because $U$ has orthonormal columns, $\norm{Uu}_2^2 = \norm{u}_2^2$ identically as polynomials in $u$. Therefore,
\begin{align*}
\sststile{t}{u} \left\{ \frac{1}{|I|} \sum_{i \in I} \iprod{U^\top x_i - U^\top \mu, u}^t = \frac{1}{|I|} \sum_{i \in I} \iprod{x_i - \mu, Uu}^t \leq M^t \norm{Uu}_2^t = M^t \norm{u}_2^t \right\},
\end{align*}
which is a degree-$t$ moment certificate of scale $M$ around $U^\top\mu$.
\end{proof}

Before we prove \cref{lem:certifiedsubsamples}, we state the matrix concentration inequality that we use.

\begin{fact}[Matrix concentration for sampling without replacement]\label{fact:matrixconcentration}
Let $A_1, \dots, A_N$ be positive semidefinite $m \times m$ matrices with $\norm{A_i}_{\mathrm{op}} \leq L$, let $\overline{A}$ be their average, and let $G$ be a uniformly random subset of $[N]$ of size $s$. Then for every $\delta > 0$,
\begin{align}\label{eqn:matrixhoeffding}
\Pr\left[\Norm{\frac{1}{s}\sum_{i \in G} A_i - \overline{A}}_{\mathrm{op}} > \delta\right] \leq 2m\exp\left(-\frac{s \delta^2}{8L^2}\right).
\end{align}
If moreover $\norm{\overline{A}}_{\mathrm{op}} \leq L'$, then the right-hand side can be replaced by $2m\exp\left(-\frac{s\delta^2}{2LL' + 2L\delta/3}\right)$.
\end{fact}

For sampling with replacement, these are the matrix Hoeffding and matrix Bernstein inequalities \cite{tropp2012user}. Sampling without replacement follows by comparing matrix Laplace transforms as in \cite{gross2010note}, after which the same argument applies.

\restatelemma{lem:certifiedsubsamples}
\begin{proof}
\emph{Few large points.}
Let $J \coloneqq \{i \in I : \norm{z_i - \vartheta}_2^t \leq 100\, r^{t/2}M^t\}$. Evaluating the moment certificate \eqref{eqn:momentcertificate} of $I$ at each standard basis vector gives $\frac{1}{|I|}\sum_{i \in I} (z_i - \vartheta)_j^t \leq M^t$ for every coordinate $j \in [r]$. Since $\norm{u}_2^t \leq r^{t/2-1}\sum_{j=1}^r u_j^t$ for every $u \in \R^r$, summing over $j$ gives
\[
\frac{1}{|I|}\sum_{i \in I}\norm{z_i - \vartheta}_2^t \leq r^{t/2}M^t.
\]
By Markov's inequality, $|J| \geq \frac{99}{100}|I|$. Dropping terms from a sum of even powers only removes squares, so $J$ still admits a degree-$t$ moment certificate around $\vartheta$ with $\frac{100}{99}M^t$ in place of $M^t$.

\emph{A large subset of $J$ in every subsample.}
We fix a subsample $B$. Its index set is a uniformly random subset of $[n]$ of size $n/T$, so $|B \cap J|$ is hypergeometric with mean at least $\frac{99}{100}\cdot\frac{\alpha n}{T}$. By the Chernoff bound for hypergeometric random variables, $|B \cap J| \geq \frac{\alpha n}{2T}$ with probability at least $1 - \exp(-c\,\alpha n/T)$ for an absolute constant $c > 0$.

On this event, we let $G$ consist of the first $\alpha n/(4T)$ elements of $B \cap J$ in the random permutation order. Conditioned on $|B \cap J|$, the set $G$ is a uniformly random subset of $J$ of size $\alpha n/(4T)$.

\emph{Matrix concentration.}
Let $m \coloneqq r^{t/2}$, let $A_i \coloneqq (z_i - \vartheta)^{\otimes t/2}\big((z_i - \vartheta)^{\otimes t/2}\big)^\top$ for each $i \in J$, let $\overline{A}_J \coloneqq \frac{1}{|J|}\sum_{i \in J} A_i$, and define the $m \times m$ matrices $\Gamma \coloneqq \overline{A}_J + M^t I_m$ and $H_i \coloneqq \Gamma^{-1/2} A_i \Gamma^{-1/2}$ for each $i \in J$. Because $\overline{A}_J \succeq 0$ and $\Gamma \succeq M^t I_m \succ 0$, every $H_i$ is positive semidefinite and their average $\overline{H}_J \coloneqq \frac{1}{|J|}\sum_{i \in J} H_i = \Gamma^{-1/2}\overline{A}_J \Gamma^{-1/2}$ satisfies $\overline{H}_J \preceq \Gamma^{-1/2} \Gamma \Gamma^{-1/2} = I_m$, so $\norm{\overline{H}_J}_{\mathrm{op}} \leq 1$. Moreover, every $i \in J$ satisfies $\norm{A_i}_{\mathrm{op}} = \norm{z_i - \vartheta}_2^t \leq 100\, m M^t$, and since $\Gamma^{-1} \preceq M^{-t} I_m$, we get $\norm{H_i}_{\mathrm{op}} \leq M^{-t}\norm{A_i}_{\mathrm{op}} \leq 100\, m$. Applying the matrix Bernstein bound of \cref{fact:matrixconcentration} to $\{H_i\}_{i \in J}$ with $L = 100\, m$, $L' = 1$, and $\delta = 1/2$, we get
\begin{align*}
\Norm{\frac{1}{|G|}\sum_{i \in G} H_i - \overline{H}_J}_{\mathrm{op}} \leq \frac{1}{2}
\end{align*}
with probability at least $1 - \beta/(2T)$, provided that $|G| \geq C_0\, r^{t/2}\log(2T\, r^{t/2}/\beta)$ for a sufficiently large absolute constant $C_0$.

Choosing $C$ sufficiently large guarantees both the requirement on $|G| = \alpha n/(4T)$ and $\exp(-c\,\alpha n/T) \leq \beta/(2T)$. By a union bound over all $T$ subsamples, both events hold simultaneously for every subsample with probability at least $1 - \beta$.

\emph{The certificate of $G$ around $\vartheta$.}
Assume these events hold. The concentration bound above gives $\frac{1}{|G|}\sum_{i \in G} H_i \preceq \overline{H}_J + \frac{1}{2}I_m$. Conjugating both sides by $\Gamma^{1/2}$ (\cref{fact:congruence}), we obtain
\begin{align*}
\frac{1}{|G|}\sum_{i \in G} A_i \preceq \overline{A}_J + \frac{1}{2}\Gamma = \frac{3}{2}\overline{A}_J + \frac{1}{2}M^t I_m.
\end{align*}
For every $i \in G$ and $v \in \R^r$, we have $\iprod{z_i - \vartheta, v}^t = (v^{\otimes t/2})^\top A_i\, v^{\otimes t/2}$ and $\norm{v}_2^t = \norm{v^{\otimes t/2}}_2^2$. Hence the polynomial
\begin{align*}
\frac{1}{2}M^t\norm{v}_2^t + (v^{\otimes t/2})^\top \left(\frac{3}{2}\overline{A}_J - \frac{1}{|G|}\sum_{i \in G} A_i\right) v^{\otimes t/2}
\end{align*}
has a positive semidefinite Gram matrix and is therefore a sum of squares in $v$. Adding $\frac{3}{2}$ times the degree-$t$ moment certificate of $J$ gives a degree-$t$ SoS proof of
\begin{align*}
\frac{1}{|G|}\sum_{i \in G}\iprod{z_i - \vartheta, v}^t \leq \left(\frac{3}{2}\cdot\frac{100}{99} + \frac{1}{2}\right)M^t\norm{v}_2^t \leq 3M^t\norm{v}_2^t \leq (C_1 M)^t\norm{v}_2^t
\end{align*}
for $C_1 \coloneqq 2$ (since $3 \leq 2^t$ for all $t \geq 2$), so $G$ has a degree-$t$ moment certificate of scale $C_1 M$ around $\vartheta$.

\emph{The empirical mean of $G$.}
For every $v \in \R^r$, Jensen's inequality and the certificate of $G$ around $\vartheta$ give
\begin{align*}
\iprod{\bar{z}_G - \vartheta, v}^t = \left(\frac{1}{|G|}\sum_{i \in G}\iprod{z_i - \vartheta, v}\right)^t \leq \frac{1}{|G|}\sum_{i \in G}\iprod{z_i - \vartheta, v}^t \leq (C_1 M)^t\norm{v}_2^t.
\end{align*}
Evaluating at $v = \bar{z}_G - \vartheta$ gives $\norm{\bar{z}_G - \vartheta}_2^{2t} \leq (C_1 M)^t\norm{\bar{z}_G - \vartheta}_2^t$, and hence $\norm{\bar{z}_G - \vartheta}_2 \leq C_1 M$.

\emph{The certificate of $G$ around $\bar{z}_G$.}
For every $i \in G$, the SoS triangle inequality gives
\begin{align*}
\sststile{t}{v} \left\{ \iprod{z_i - \bar{z}_G, v}^t \leq 2^{t-1}\left(\iprod{z_i - \vartheta, v}^t + \iprod{\bar{z}_G - \vartheta, v}^t\right) \right\}.
\end{align*}
By SoS Cauchy--Schwarz and the empirical-mean bound above, we also have
\begin{align*}
\sststile{t}{v} \left\{ \iprod{\bar{z}_G - \vartheta, v}^t \leq \norm{\bar{z}_G - \vartheta}_2^t\norm{v}_2^t \leq (C_1 M)^t\norm{v}_2^t \right\}.
\end{align*}
Averaging the SoS triangle inequality over $i \in G$ and combining the certificate of $G$ around $\vartheta$ with the bound on $\iprod{\bar{z}_G - \vartheta, v}^t$, we get
\begin{align*}
\sststile{t}{v} \left\{ \frac{1}{|G|}\sum_{i \in G}\iprod{z_i - \bar{z}_G, v}^t \leq 2^{t-1}\cdot 2(C_1 M)^t\norm{v}_2^t = (2 C_1 M)^t \norm{v}_2^t \right\},
\end{align*}
which establishes the claimed certificate.
\end{proof}

\restatelemma{lem:subsampledecoding}
\begin{proof}
\emph{List size and inlier fraction.}
If the relaxation is infeasible, the procedure outputs $S = C_S/\alpha$ copies of the zero vector; otherwise, \cref{alg:nonprivateld} outputs $S$ vectors. In both cases, the output consists of $S$ vectors, counted with multiplicity. Moreover, the points of $G$ form a fraction $\alpha/4$ of the subsample $B$.

\emph{Decoder guarantee and distance to $\vartheta$.}
By assumption, the points of $G$ have a degree-$t$ moment certificate of scale $2C_1 M$ around their empirical mean $\bar{z}_G$. Applying \cref{thm:nonprivateld} directly with inlier fraction $\alpha/4$, moment scale $2C_1 M$, and a sufficiently large absolute constant $C_S$ gives, with probability at least $99/100$, a vector $c$ in the output list satisfying
\begin{align*}
\norm{c - \bar{z}_G}_2 \lesssim M\,(\alpha/4)^{-1/t} \lesssim M\,\alpha^{-1/t}.
\end{align*}
Combining this bound with $\norm{\bar{z}_G - \vartheta}_2 \leq C_1 M \leq C_1 M\alpha^{-1/t}$ by the triangle inequality gives $\norm{c - \vartheta}_2 \leq C_{\mathrm{dec}} M\alpha^{-1/t}$ for a sufficiently large absolute constant $C_{\mathrm{dec}}$.
\end{proof}

\restatetheorem{thm:aggregation}
\begin{proof}
\emph{Privacy.}
If $\Delta \geq R$, the output $\{0\}$ is constant and trivially $\varepsilon$-DP. Otherwise, we condition on the partition and the internal randomness of the list-computing procedure, both of which are independent of the data. %
Replacing a single record only changes the subsample containing that record, and hence changes at most $S$ candidates; equivalently, the multisets $\cY_0$ and $\cY'_0$ differ by at most $S$ deletions and $S$ insertions.

Conditioned on the previous centers $c_1, \dots, c_{j-1}$, we obtain the filtered multisets $\cY_{j-1}$ and $\cY'_{j-1}$ by applying the same deterministic filter to $\cY_0$ and $\cY'_0$, so they still differ by at most $2S$ additions or deletions. By group privacy, each call to DensestBall is $(2S \cdot \varepsilon/(4S^2))$-DP, that is, $(\varepsilon/(2S))$-DP with respect to the input data set. Adaptive composition over all $2S$ calls implies that \cref{alg:aggregation} is $\varepsilon$-DP.

\emph{Utility.}
If $\Delta \geq R$, the output $0$ satisfies $\norm{0 - \vartheta}_2 \leq R \leq \Delta$. Otherwise, by a union bound, the utility guarantees of all $2S$ calls to DensestBall hold simultaneously with probability at least $1 - \beta$; we condition on this event.

In each round, DensestBall runs with privacy parameter $\varepsilon/(4S^2)$, failure probability $\beta/(2S)$, and radius $\Delta/R$. Whenever some ball of radius $\Delta$ contains $N$ points of the current multiset, \cref{fact:densestball} guarantees that the ball of radius $(1+\gamma)\Delta$ around the returned center contains at least $N - \delta_{\mathrm{DB}}$ points, where
\begin{align*}
\delta_{\mathrm{DB}} \coloneqq C_\gamma \cdot \frac{4S^2 r}{\varepsilon} \log\left(2 + \frac{2rSR}{\beta\Delta}\right) \leq \frac{2}{5}\, T.
\end{align*}
Here we used $\log(2 + 2x) \leq 2\log(2 + x)$ for $x \geq 0$ together with our lower bound on $T$, provided that $C \geq 20C_\gamma$.

Suppose for contradiction that $\norm{c_j - \vartheta}_2 > (2+\gamma)\Delta$ for every $j \in [2S]$. Then every candidate $y$ with $\norm{y - \vartheta}_2 \leq \Delta$ satisfies
\begin{align*}
\norm{y - c_j}_2 \geq \norm{c_j - \vartheta}_2 - \norm{y - \vartheta}_2 > (2+\gamma)\Delta - \Delta = (1+\gamma)\Delta
\end{align*}
for every $j$, so no candidate inside the ball of radius $\Delta$ around $\vartheta$ is ever pruned. By hypothesis, this ball contains at least $9T/10$ points of $\cY_0$, and hence at least $9T/10$ points of $\cY_{j-1}$ in every round $j$.

Applying the DensestBall guarantee to this ball shows that every round prunes at least $\frac{9}{10}T - \frac{2}{5}T = \frac{1}{2}T$ points. After $2S$ rounds, at least $TS$ points have been removed from the multiset $\cY_0$ of size $TS$, contradicting the fact that at least $9T/10 > 0$ good candidates remain unpruned. Hence some output center $c_j$ satisfies $\norm{c_j - \vartheta}_2 \leq (2 + \gamma)\Delta = O(\Delta)$.
\end{proof}

\restatetheorem{thm:mainadditive}
\restatetheorem{thm:mainstrong}
\begin{proof}[Proof of \cref{thm:mainadditive,thm:mainstrong}]
\emph{Rescaling.}
We run our algorithm on the rescaled points $X_i/2$ with the same radius $R$, and multiply every output vector by $2$. The rescaled points satisfy the moment assumptions around $\mu^*/2$ (which still has norm at most $R$) with an extra slack factor of $2^s \geq 4$ for $s \in \{2, t\}$. This rescaling acts record-by-record, so privacy is unaffected and the error bounds only multiply by $2$.

\emph{Choosing $T$ and trimming to a multiple of $T$.}
Let $r = O(\alpha^{-2+2/t})$ be the rank parameter of the first stage for inlier fraction $\alpha/2$, and choose
\[
T \coloneqq \frac{C_1\, r}{\varepsilon\alpha^2}\log\frac{2rR}{\alpha\beta}
\]
for a sufficiently large absolute constant $C_1$. We discard fewer than $T$ trailing points to obtain a data set of size $n' \leq n$ divisible by $T$. Since the discarded indices do not depend on the data, privacy is unaffected.

The conditions on $n$ below imply $T \leq \alpha n/10$, so we discard fewer than $\alpha n/10$ points, leaving $n' \geq 9n/10$ points and at least $9\alpha n/10$ inliers. Setting $\alpha' \coloneqq \alpha/2$, we have $\alpha' n' \leq \alpha n/2 \leq 9\alpha n/10$, so under \cref{assump:moments} we can retain $\alpha' n'$ of the surviving inliers (removing squares inflates their moment averages by at most $\alpha n/(\alpha' n') \leq 20/9 < 3$), while under \cref{assump:strong} discarding the trailing $n - n'$ clean points inflates the clean-sample moment averages by at most $n/n' \leq 10/9 < 3$ and leaves at least $\alpha' n'$ uncorrupted points. In both models, the rescaling $X_i/2$ (leaving slack $2^s \geq 4$) absorbs this inflation.

We now apply \cref{thm:mainprecise} to the $n'$ points with $\alpha'$ in place of $\alpha$. Both $T \mid n'$ and $T \leq \alpha n/10 \leq \frac{9}{80}\alpha n \leq \alpha' n'/4$ hold, and our choice of $T$ satisfies the lower bound on $T$ in \cref{thm:mainprecise}. Replacing $(n, \alpha)$ by $(n', \alpha')$ only changes absolute constants and $t$-dependent factors, so we verify the remaining conditions in terms of $n, \alpha, \beta$.

\emph{The first stage.}
As noted after \cref{thm:privatesubspace}, the sample-size condition of \cref{thm:privatesubspace} (and of \cref{thm:privatesubspacestrong} with $\eta$ as in \eqref{eqn:strongparameters}) with privacy parameter $\varepsilon/2$ and failure probability $\beta/4$ holds whenever
\begin{align*}
n \geq \frac{C}{\varepsilon}\left(d\,\alpha^{-7+4/t} + \alpha^{-3}\log\frac{1}{\beta}\right)\log\frac{2R}{\varepsilon\alpha}
\end{align*}
for a large enough absolute constant $C$. Since $R \geq 2$, $\log\frac{2R}{\varepsilon\alpha}$ is at most $\log R$ times a factor logarithmic in $1/\alpha$ and $1/\varepsilon$.

\emph{The subsamples.}
The condition on $n/T$ in \cref{thm:mainprecise} reads $n \geq T \cdot C\, r^{t/2}\log(8T\, r^{t/2}/\beta)/\alpha$. By our choice of $T$ (which is independent of both $d$ and $n$), this holds whenever
\begin{align*}
n \geq \frac{2C\,C_1\, r^{1+t/2}}{\varepsilon\alpha^3} \log\frac{2rR}{\alpha\beta} \log\frac{8T\, r^{t/2}}{\beta},
\end{align*}
which also ensures $n/T \geq 10/\alpha$ as used above.

In both models we have $r = O(\alpha^{-2+2/t})$, so $r^{1+t/2}/\alpha^3 = O(1)^t \cdot \alpha^{-(t+4-2/t)}$ for every even $t \geq 2$. Since $R \geq 2$, we have $\log(2rR/(\alpha\beta)) \leq 3\log R \cdot \log(2r/(\alpha\beta))$, and since $T = O\bigl(r\log(2rR/(\alpha\beta))/(\varepsilon\alpha^2)\bigr)$, we have
\[
\log\frac{8T\, r^{t/2}}{\beta} = O\left(t\log\frac{2}{\alpha} + \log\frac{2}{\varepsilon\beta} + \log\log R\right).
\]
Thus the subsample condition contributes $\log R$ times a $t$-dependent factor that is polylogarithmic in $\log R$, $1/\alpha$, $1/\varepsilon$ and $1/\beta$, with no dependence on $d$. Combining the first-stage and subsample conditions gives the sample-size bounds of \cref{thm:mainadditive,thm:mainstrong}.

\emph{Running time.}
If the public parameters fail to satisfy the sample-size conditions above, we immediately return $\{0\}$ in $O(1)$ time, which is data-independent and preserves $\varepsilon$-DP. Otherwise, the sample-size conditions imply that $1/\varepsilon$, $1/\alpha$, $\log R$, $r$, $r_0$, $p$, $T$, and $S$ are all bounded by $O(n)$, and that $\log((2R^2 + \eta)/\eta) = O(\log(2R/\alpha)) = O(n)$. In the first stage, sampling the random-sign map $\scrA$ takes $O(pd^2) = \poly(n, d)$ time, sampling $\theta$ from the discretized mixture (\cref{sec:efficient-sampling}) runs in time $(n + d^t)^{O(t)}$, and decoding $\theta$ via nuclear-norm minimization and eigendecomposition (\cref{alg:decoding}) runs in time $\poly(n, d)$. In the second stage, projecting the data onto $\R^r$ and partitioning into $T \leq n$ subsamples takes $\poly(n, d)$ time. Running \cref{alg:nonprivateld} on each of the $T$ subsamples of size at most $n$ in dimension $r = O(n)$ takes time $T \cdot (nr)^{O(t)} = n^{O(t)}$ by \cref{thm:nonprivateld}. Finally, \cref{alg:aggregation} makes $2S = O(n)$ calls to DensestBall (\cref{fact:densestball}) on at most $TS = O(n^2)$ points in $\B_r$ with failure probability $\beta/(2S)$ and radius $\Delta/R$ (when $\Delta < R$), running in time $\poly(TS, r, S/\beta, \log(R/\Delta)) = \poly(n, 1/\beta)$ since $\Delta = \Omega(1)$, and lifting the $O(S)$ returned vectors to $\R^d$ takes $O(Sdr) = \poly(n, d)$ time. Combining both stages gives the claimed total running time $(n + d^t)^{O(t)} \cdot \poly(1/\beta)$.
\end{proof}

\subsubsection{Information-theoretic results}\label{app:lowerbounds}
In this subsection, we prove a population lower bound matching the $\alpha^{-2/t}$ error rate of \cref{thm:mainstrong} for every fixed $t$, showing that the extra factor of $\alpha^{-1/t}$ lost under strong contamination is unavoidable (while the $\alpha^{-1/t}$ optimality under additive contamination is known \cite{diakonikolas2018list}). We then show that linear sample dependence on $d$ is necessary under $\varepsilon$-DP (\cref{prop:packinglb}), and that the dimension-free high-accuracy Gaussian trade-off of \cite{chen2025high} fails under population strong contamination (\cref{rem:ldme-strong-highaccuracy}). We conclude with an information-theoretic upper bound matching \cref{prop:packinglb} up to logarithmic factors (\cref{rem:ldme-information-theoretic}).

All lower bounds in this subsection hold for computationally unbounded algorithms, and except for \cref{prop:packinglb}, they apply even without privacy.

\paragraph{Error under strong contamination.}
We first formulate the strong-contamination lower bound at the population level using total variation distance \cite{diakonikolas2023algorithmic}. An observed distribution $Q$ is compatible with a clean distribution $\cD$ under population strong contamination if $\cD$ and $Q$ share a subprobability measure of mass at least $\alpha$ (the adversary retains this shared mass and replaces the rest), or equivalently $\mathrm{TV}(\cD,Q) \leq 1-\alpha$. We construct clean distributions with far-apart means that all satisfy the stronger bound $\mathrm{TV}(\cD,Q) \leq 1-2\alpha$ for a single observed distribution $Q$, so even exact knowledge of $Q$ cannot identify the clean mean with a short list.

These population bounds transfer directly to the finite-sample model of \cref{def:strongmodel}. %
By independently and maximally coupling each clean sample with a draw from $Q$, the adversary replaces the mismatched coordinates whenever at least $\alpha n$ coordinates agree and falls back to any valid corruption otherwise. The number of agreements stochastically dominates $\mathrm{Bin}(n,2\alpha)$, so the fallback probability is at most $e^{-\alpha n/4}$, placing the corrupted law within total variation distance $e^{-\alpha n/4}$ of $Q^n$. Hence every population list-size lower bound below holds in the finite-sample model with $1-\beta$ replaced by $1-\beta-e^{-\alpha n/4}$.

\begin{proposition}[Error lower bound under strong contamination]\label{prop:errorlb}
Let $t \geq 2$ be even, let $\alpha \in (0, 1/4]$, let $b \coloneqq \frac{1}{2}(2\alpha)^{-2/t}$, and suppose $R \geq b$ and $\beta \in [0, 1)$. Then there exist distributions $\cD_1, \dots, \cD_d$ and $Q$ on $\R^d$ such that every $\cD_i$ has certifiably bounded $t$-th moments (\cref{def:certmoments}), mean $\mu_i = b e_i$ (with $\norm{\mu_i}_2 = b \leq R$), and $\mathrm{TV}(\cD_i, Q) \leq 1 - 2\alpha$. Consequently, any algorithm that receives $Q$ and outputs a (possibly randomized) list of at most $L$ vectors achieving error $\Delta < b/\sqrt{2}$ with probability at least $1 - \beta$ for every clean distribution compatible with $Q$ under population strong contamination must satisfy $L \geq d(1-\beta)$.
\end{proposition}
\begin{proof}
\emph{Construction.}
Let $Q$ be the product distribution on $\{-b, 0, b\}^d$ whose coordinates independently take $b$ and $-b$ with probability $2\alpha$ each and $0$ with probability $1 - 4\alpha$ (note $4\alpha \leq 1$ because $\alpha \leq 1/4$). For each $i \in [d]$, let $Q^{(i)}$ be $Q$ conditioned on the event that the $i$-th coordinate equals $b$. Then $Q^{(i)}$ has mean $\mu_i = b e_i$, with $\norm{\mu_i}_2 = b$ and $\norm{\mu_i - \mu_j}_2 = \sqrt{2}\,b$ for $i \neq j$.

\emph{A moment certificate for $Q^{(i)}$.}
We first show that for every $i \in [d]$ and every even $s \leq t$,
\begin{align}\label{eqn:lbcertificate}
\sststile{s}{v} \left\{ \E_{x \sim Q^{(i)}} \iprod{x - \mu_i, v}^s \leq 4\alpha\, b^s\, (s-1)!!\, \norm{v}_2^s \right\}.
\end{align}
Under $Q^{(i)}$, the vector $x - \mu_i$ has $i$-th coordinate $0$, while its remaining coordinates are independent, symmetric, and equal to $\pm b$ with probability $2\alpha$ each. When we expand $\E\iprod{x - \mu_i, v}^s$, only even-degree monomials $\prod_j v_j^{2h_j}$ with $\sum_j h_j = s/2$ have nonzero coefficients.

If such a monomial involves $q \geq 1$ coordinates, its coefficient is
\[
\frac{s!}{\prod_j (2h_j)!}(4\alpha)^q b^s \leq 4\alpha\, b^s \cdot \frac{s!}{\prod_j (2h_j)!},
\]
since $4\alpha \leq 1$. Meanwhile, the coefficient of the same monomial in $(s-1)!!\,\norm{v}_2^s = (s-1)!!\,(\sum_j v_j^2)^{s/2}$ is $(s-1)!! \frac{(s/2)!}{\prod_j h_j!}$. Using $s! = (s-1)!!\, 2^{s/2} (s/2)!$ and $(2h)! \geq 2^h h!$ for every $h \geq 0$, we get $\frac{s!}{\prod_j (2h_j)!} \leq (s-1)!!\frac{(s/2)!}{\prod_j h_j!}$. Hence the difference between the right- and left-hand sides of \eqref{eqn:lbcertificate} is a nonnegative combination of square monomials $\prod_j v_j^{2h_j}$, which proves \eqref{eqn:lbcertificate}.

\emph{The inlier distributions and total variation bound.}
Let $R_i$ denote $Q$ conditioned on the event that its $i$-th coordinate is not $b$, and for each $i \in [d]$, define $\cD_i \coloneqq 2\alpha\, Q^{(i)} + (1 - 2\alpha)\,\delta_{\mu_i}$, where $\delta_{\mu_i}$ is the point mass at $\mu_i$. Then $\cD_i$ has mean $\mu_i$, and the point mass contributes nothing to centered moments, so \eqref{eqn:lbcertificate} gives, for every even $s \leq t$,
\begin{align*}
\sststile{s}{v} \left\{ \E_{x \sim \cD_i} \iprod{x - \mu_i, v}^s \leq 8\alpha^2 b^s (s-1)!!\, \norm{v}_2^s \right\}.
\end{align*}
Since $8\alpha^2 b^s = 2^{1-s}(2\alpha)^{2(1 - s/t)} \leq 1$ (as $2\alpha \leq 1$ and $2 \leq s \leq t$) and $(s-1)!! \leq s^{s/2}$, every $\cD_i$ has certifiably bounded $t$-th moments. Moreover, since the $i$-th coordinate of a draw from $Q$ equals $b$ with probability $2\alpha$, we have $Q = 2\alpha\,Q^{(i)} + (1 - 2\alpha)R_i$, which shares the component $2\alpha\,Q^{(i)}$ with $\cD_i$. Hence $\mathrm{TV}(\cD_i, Q) \leq 1 - 2\alpha$, and every $\cD_i$ is compatible with the same observed distribution $Q$ under population strong contamination.

\emph{List-size lower bound.}
For $i \neq j$, we have $\norm{\mu_i - \mu_j}_2 = \sqrt{2}\,b$, so any single vector in $\R^d$ lies within distance $\Delta < b/\sqrt{2}$ of at most one $\mu_i$, and any list $\cL(Q)$ of at most $L$ vectors covers at most $L$ of them. Because the law of $\cL(Q)$ does not depend on $i$, summing over $i \in [d]$ gives
\[
L \geq \sum_{i=1}^d \Pr\left[\exists u\in\cL(Q):\ \norm{u-\mu_i}_2 \leq \Delta\right] \geq d(1-\beta),
\]
which completes the proof.
\end{proof}

For any dimension-free list size $L$, taking $d > L/(1-\beta)$ in \cref{prop:errorlb} forces error $\Omega(b) = \Omega(\alpha^{-2/t})$ whenever $R \geq b$. This matches the $\alpha$-dependence of \cref{thm:mainstrong} for every fixed $t$ and shows that the extra factor $\alpha^{-1/t}$ over additive contamination is unavoidable (in particular, $\Omega(1/\alpha)$ versus $O(1/\sqrt{\alpha})$ for bounded covariance, $t = 2$).

\paragraph{Sample complexity under $\varepsilon$-DP}
The next lower bound is the standard packing argument \cite{dwork2014algorithmic}, adjusted for the list size $L$.

\begin{proposition}[$\varepsilon$-DP packing lower bound]\label{prop:packinglb}
Suppose that an $\varepsilon$-DP algorithm $\cM$, given data sets of size $n$, outputs a list of at most $L$ vectors and achieves error $\Delta$ with probability at least $1 - \beta$ for every data set that satisfies \cref{assump:moments} (or every data set that satisfies \cref{assump:strong}) with a corresponding vector $\mu^*$ such that $\norm{\mu^*}_2 \leq R$. Then
\begin{align*}
n \geq \frac{d\log\frac{R}{3\Delta} - \log L + \log(1-\beta)}{\varepsilon\alpha}.
\end{align*}
In particular, if $\Delta \leq R/6$, $\beta \leq 1/2$ and $d \geq C\log(2L)$ for a sufficiently large absolute constant $C$, then $n = \Omega(d/(\varepsilon\alpha))$.
\end{proposition}
\begin{proof}
Let $\mu_1, \dots, \mu_N$ be a maximal $3\Delta$-separated subset of $R\B_d$. By maximality, the balls $\mu_j + 3\Delta\B_d$ cover $R\B_d$, so comparing volumes gives $N \geq (R/(3\Delta))^d$. Moreover, every vector in $\R^d$ lies within distance $\Delta$ of at most one $\mu_j$.

Let $\cX_0$ consist of $n$ copies of $0$, and let $\cX_j$ consist of $\alpha n$ copies of $\mu_j$ together with $(1-\alpha)n$ copies of $0$. The $\alpha n$ copies of $\mu_j$ have zero centered moments, so $\cX_j$ satisfies both \cref{assump:moments} (with $\mu^* = \mu_j$) and \cref{assump:strong} (with $n$ clean copies of $\mu_j$).

Let $A_j$ be the event that the mechanism's output contains a vector within distance $\Delta$ of $\mu_j$. Since $\cX_j$ and $\cX_0$ differ in $\alpha n$ records, group privacy gives
\begin{align*}
\Pr[\cM(\cX_0) \in A_j] \geq e^{-\varepsilon\alpha n}\Pr[\cM(\cX_j) \in A_j] \geq (1-\beta)\, e^{-\varepsilon\alpha n}.
\end{align*}
Every output list of size $L$ covers at most $L$ of the centers $\mu_j$, so summing over $j \in [N]$ gives $L \geq \sum_{j=1}^N \Pr[\cM(\cX_0) \in A_j] \geq N(1-\beta)e^{-\varepsilon\alpha n}$. Taking logarithms completes the proof.
\end{proof}

Comparing \cref{prop:packinglb} with \cref{thm:mainadditive,thm:mainstrong}, we see that our linear sample dependence on $d$ is optimal (with no logarithmic overhead in $d$) and our dependence on $R$ is optimal up to a $\log\log R$ factor in the second stage, while our $\alpha$-dependence in the first term $d\,\alpha^{-7+4/t}/\varepsilon$ exceeds the $d/(\varepsilon\alpha)$ lower bound by a factor of $\alpha^{-6+4/t}$.

\begin{remark}[High accuracy under strong contamination]\label{rem:ldme-strong-highaccuracy}
The Gaussian high-accuracy trade-off of \cite{chen2025high} relies on additive contamination. Under population strong contamination, no such guarantee with a dimension-free list size is possible even for identity-covariance Gaussian inliers, without privacy or computational restrictions.

Indeed, fix $\alpha \in (0, 1/2)$ and set $\rho_\alpha \coloneqq 2\bar\Phi^{-1}(\alpha) = (1-o(1))\sqrt{8\log(1/\alpha)}$ (as $\alpha \to 0$), where $\bar\Phi$ is the standard Gaussian tail, and assume $R \geq \rho_\alpha$ (so every $\mu \in \rho_\alpha\B_d$ satisfies $\norm{\mu}_2 \leq R$). For every $\mu \in \rho_\alpha\B_d$, we have
\[
\mathrm{TV}\bigl(\cN(0, I_d), \cN(\mu, I_d)\bigr) = 1 - 2\bar\Phi(\norm{\mu}_2/2) \leq 1 - 2\alpha,
\]
so every clean Gaussian $\cN(\mu, I_d)$ with $\mu \in \rho_\alpha\B_d$ is compatible at the population level with the single observed distribution $Q = \cN(0, I_d)$.

We consider any algorithm that receives $Q$ exactly and, for every $\mu \in \rho_\alpha\B_d$, outputs a list containing a vector within distance $\Delta$ of $\mu$ with probability at least $1-\beta$. The output distribution does not depend on $\mu$. Averaging over $\mu \sim \mathrm{Unif}(\rho_\alpha\B_d)$---where any fixed vector covers $\mu$ with probability at most $(\Delta/\rho_\alpha)^d$---therefore shows that the expected list size is at least $(1 - \beta)(\rho_\alpha/\Delta)^d$. Whenever $\Delta \leq \rho_\alpha/2$ and $1 - \beta = \Omega(1)$, this list size is $\Omega(2^d)$.

Thus, for sufficiently small $\alpha$, beating a small constant multiple of $\sqrt{\log(1/\alpha)}$ requires exponentially many candidates in $d$ under population strong contamination, whereas under additive contamination \cite{chen2025high} achieves error $\Delta$ with lists of size $\exp(O(\log^2(1/\alpha)/\Delta^2))$, independent of $d$.
\end{remark}

\begin{proposition}[Information-theoretic private list decoding]\label{rem:ldme-information-theoretic}
Let $d \geq 1$, $\alpha \in (0, 1]$, $\varepsilon > 0$, $\beta \in (0, 1/2]$, and $R \geq 2$. There is an $\varepsilon$-DP (computationally inefficient) mechanism that outputs a list of size $O(1/\alpha)$ with the following guarantee. %
Suppose $\cX = (X_1, \dots, X_n) \in (\R^d)^n$ is generated under additive contamination (\cref{def:additivemodel}) from a distribution $\cD$ with mean $\mu^* \in R\B_d$ and covariance at most $I_d$. Whenever
\begin{align*}
n \geq C\left(\frac{d + \log(1/\beta)}{\alpha} + \frac{d\log R + \log(1/(\alpha\beta))}{\varepsilon\alpha}\right)
\end{align*}
for a sufficiently large absolute constant $C$, the output list contains a vector within Euclidean distance $O(1/\sqrt{\alpha})$ of $\mu^*$ with probability at least $1 - \beta$.
\end{proposition}
\begin{proof}
We fix a public $1$-net $\cN \subset R\B_d$ of size $N \leq (3R)^d$, so that $\log N \leq d\log(3R)$. We set $k \coloneqq 8/\alpha$, let $C_0 \geq 1$ be the absolute constant from \cite[Proposition~1.3]{charikar2017learning}, and set $C_1 \coloneqq 2C_0 + 2$.

\emph{The one-shot mechanism and privacy.}
For any data set $\cX = (X_1, \dots, X_n) \in (\R^d)^n$ and any list $q = (q_1, \dots, q_k) \in \cN^k$, we define the score
\begin{align*}
\mathrm{score}_{\cX}(q) \coloneqq \max\left\{\sum_{j=1}^k \abs{S_j}\right\},
\end{align*}
where the maximum is taken over all pairwise disjoint subsets $S_1, \dots, S_k \subseteq [n]$ satisfying
\begin{align*}
\sum_{i \in S_j} \iprod{X_i - q_j, v}^2 \leq C_1\alpha n\norm{v}_2^2 \qquad \text{for all } j \in [k] \text{ and all } v \in \R^d.
\end{align*}
Choosing $S_1 = \dots = S_k = \emptyset$ is always feasible, so $\mathrm{score}_{\cX}(q) \in \{0, 1, \dots, n\}$ is well-defined. The mechanism samples a list $q \in \cN^k$ with probability proportional to $\exp\bigl(\frac{\varepsilon}{2}\mathrm{score}_{\cX}(q)\bigr)$.

To verify $\varepsilon$-DP, let $\cX$ and $\cX'$ be neighboring data sets differing at a single index $i_0 \in [n]$, and let $S_1, \dots, S_k$ achieve $\mathrm{score}_{\cX}(q)$. The subsets $S_1, \dots, S_k$ are pairwise disjoint, so $i_0$ belongs to at most one $S_j$. Replacing every $S_j$ by $S_j \setminus \{i_0\}$ decreases $\sum_{j=1}^k \abs{S_j}$ by at most $1$. Moreover, because the budget $C_1\alpha n\norm{v}_2^2$ does not depend on $\abs{S_j}$, dropping index $i_0$ only removes a nonnegative term $\iprod{X_{i_0} - q_j, v}^2$ and therefore preserves every second-moment constraint on $\cX'$. Thus $\mathrm{score}_{\cX'}(q) \geq \mathrm{score}_{\cX}(q) - 1$. By symmetry, $\mathrm{score}_{\cX}$ has sensitivity at most $1$, so the exponential mechanism is $\varepsilon$-DP.

\emph{A good core of inliers.}
By \cite[Proposition~1.3]{charikar2017learning}, whenever $\alpha n \geq C_{\mathrm{core}}(d + \log(2/\beta))$ for an absolute constant $C_{\mathrm{core}}$, with probability at least $1 - \beta/2$ there is a subset $G$ of the $\alpha n$ inliers with $\abs{G} \geq \alpha n / 2$ satisfying
\begin{align*}
\frac{1}{\abs{G}}\sum_{i \in G}\iprod{X_i - \mu^*, v}^2 \leq C_0\norm{v}_2^2 \qquad \text{for all } v \in \R^d,
\end{align*}
and hence $\sum_{i \in G}\iprod{X_i - \mu^*, v}^2 \leq C_0\alpha n\norm{v}_2^2$ because $\abs{G} \leq \alpha n$. We condition on this event for the remainder of the proof.

Since $\mu^* \in R\B_d$ and $\cN$ is a $1$-net of $R\B_d$, we can pick $q^* \in \cN$ with $\norm{q^* - \mu^*}_2 \leq 1$. For every $v \in \R^d$, the inequality $(a+b)^2 \leq 2a^2 + 2b^2$ gives
\begin{align*}
\sum_{i \in G}\iprod{X_i - q^*, v}^2
\leq 2\sum_{i \in G}\iprod{X_i - \mu^*, v}^2 + 2\abs{G}\iprod{\mu^* - q^*, v}^2
\leq (2C_0 + 2)\alpha n\norm{v}_2^2
= C_1\alpha n\norm{v}_2^2.
\end{align*}

\emph{Exchange argument for bad lists.}
Set $A \coloneqq \sqrt{72(2C_1 + 2C_0)}$, and let $\cB \subseteq \cN^k$ be the set of bad lists $q = (q_1, \dots, q_k)$ satisfying $\norm{q_j - \mu^*}_2 > A/\sqrt{\alpha}$ for every $j \in [k]$. Take any $q \in \cB$, and let $S_1, \dots, S_k \subseteq [n]$ achieve $\mathrm{score}_{\cX}(q)$.

For each $j \in [k]$, let $v_j \coloneqq (q_j - \mu^*)/\norm{q_j - \mu^*}_2$. Every $i \in S_j \cap G$ satisfies
\begin{align*}
\norm{q_j - \mu^*}_2^2 = \iprod{q_j - \mu^*, v_j}^2 \leq 2\iprod{X_i - q_j, v_j}^2 + 2\iprod{X_i - \mu^*, v_j}^2.
\end{align*}
Summing this inequality over $i \in S_j \cap G$ and applying the second-moment bounds on $S_j$ and $G$, we get
\begin{align*}
\abs{S_j \cap G}\,\norm{q_j - \mu^*}_2^2 \leq (2C_1 + 2C_0)\alpha n.
\end{align*}
Since $\norm{q_j - \mu^*}_2^2 > A^2/\alpha$ for every $j \in [k]$ and $k \leq 9/\alpha$, summing over $j \in [k]$ gives
\begin{align*}
\sum_{j=1}^k \abs{S_j \cap G} < \frac{9(2C_1 + 2C_0)}{A^2}\,\alpha n = \frac{\alpha n}{8}.
\end{align*}

Because $S_1, \dots, S_k$ are pairwise disjoint subsets of $[n]$, we can choose the smallest index $j^* \in [k]$ with $\abs{S_{j^*}} \leq n/k \leq \alpha n/8$. We define $\Phi(q) \in \cN^k$ by replacing the $j^*$-th entry $q_{j^*}$ of $q$ with $q^*$ while keeping all other entries unchanged. To lower bound $\mathrm{score}_{\cX}(\Phi(q))$, we pair $q^*$ with the subset $S^* \coloneqq G \setminus \bigcup_{j \neq j^*} S_j$ and keep $S_j$ unchanged for all $j \neq j^*$. These $k$ subsets are pairwise disjoint, and because $S^* \subseteq G$, dropping terms preserves the second-moment constraint $\sum_{i \in S^*}\iprod{X_i - q^*, v}^2 \leq C_1\alpha n\norm{v}_2^2$. Moreover,
\begin{align*}
\abs{S^*} \geq \abs{G} - \sum_{j \neq j^*} \abs{S_j \cap G} \geq \frac{\alpha n}{2} - \frac{\alpha n}{8} = \frac{3\alpha n}{8}.
\end{align*}
Comparing total sizes before and after the replacement gives
\begin{align*}
\mathrm{score}_{\cX}(\Phi(q)) \geq \mathrm{score}_{\cX}(q) + \abs{S^*} - \abs{S_{j^*}} \geq \mathrm{score}_{\cX}(q) + \frac{\alpha n}{4}.
\end{align*}

\emph{Utility bound.}
Each list $q' \in \cN^k$ differs from any preimage $q \in \Phi^{-1}(q') \cap \cB$ in at most one of the $k$ coordinates, where the replaced coordinate took one of $N$ values in $\cN$. Hence $\abs{\Phi^{-1}(q') \cap \cB} \leq kN$ for every $q' \in \cN^k$. Letting $Z \coloneqq \sum_{q' \in \cN^k} \exp\bigl(\frac{\varepsilon}{2}\mathrm{score}_{\cX}(q')\bigr)$, we obtain
\begin{align*}
\Pr[q \in \cB]
&= \frac{1}{Z}\sum_{q \in \cB} \exp\left(\frac{\varepsilon}{2}\mathrm{score}_{\cX}(q)\right)
\leq e^{-\varepsilon\alpha n/8}\,\frac{1}{Z}\sum_{q \in \cB} \exp\left(\frac{\varepsilon}{2}\mathrm{score}_{\cX}(\Phi(q))\right) \\
&\leq kN\, e^{-\varepsilon\alpha n/8}.
\end{align*}
For $k \leq 9/\alpha$ and $\log N \leq d\log(3R)$, choosing $n \geq \frac{8}{\varepsilon\alpha}\log\frac{2kN}{\beta}$ makes this failure probability at most $\beta/2$. By a union bound with the good-core event, the output list contains a vector within distance $A/\sqrt{\alpha} = O(1/\sqrt{\alpha})$ of $\mu^*$ with probability at least $1 - \beta$.
\end{proof}

Whenever $R \geq C'/\alpha$ and $d \geq C'$ for a sufficiently large constant $C'$, the privacy sample complexity $O\bigl((d\log R + \log(1/(\alpha\beta)))/(\varepsilon\alpha)\bigr)$ of \cref{rem:ldme-information-theoretic} matches the lower bound of \cref{prop:packinglb} up to logarithmic factors.

\subsubsection{Linear algebra}\label{app:linalg}
In this subsection, we state the two linear algebra facts used in this section (where, for $H \succeq 0$, $H_s$ denotes its truncation to its top $s$ eigenvalues as in \cref{sec:privatesubspace}).

\begin{fact}[Congruence]\label{fact:congruence}
Let $X, Y \in \R^{n \times n}$ be symmetric matrices with $X \preceq Y$, and let $C \in \R^{d\times n}$. Then $C X C^\top \preceq C Y C^\top$.
\end{fact}

\begin{lemma}[Compression controls the eigenvalue tail]\label{lem:compression}
Let $H \in \R^{d \times d}$ be positive semidefinite, let $P$ be an orthogonal projector of rank at most $s$, and let $Q = I_d - P$. Then $\norm{H - H_s}_* \leq \Tr(QHQ)$.
\end{lemma}
\begin{proof}
Let $H = \sum_{i=1}^d h_i u_i u_i^\top$ be an eigendecomposition with $h_1 \geq h_2 \geq \dots \geq h_d \geq 0$ and $\{u_i\}$ orthonormal. The numbers $p_i \coloneqq u_i^\top P u_i$ satisfy $0 \leq p_i \leq 1$ and $\sum_{i=1}^d p_i = \Tr(P) \leq s$, so $\Tr(PH) = \sum_{i=1}^d h_i p_i \leq \sum_{i=1}^s h_i$. Using $\Tr(QHQ) = \Tr(QH) = \Tr(H) - \Tr(PH)$, we get $\Tr(QHQ) \geq \Tr(H) - \sum_{i=1}^s h_i = \norm{H - H_s}_*$.
\end{proof}

\subsubsection{Attainment of the ideal list-decoding score}\label{app:alg:list-attainment}
We use the standard Gram-matrix encoding of the covariance and moment constraints from \cite[Section~4.3.4]{fleming2019semialgebraic} and \cite[Section~7.3]{hopkins2018mixture}.
The proof of \cref{lem:badpoints} uses a maximizer of the ideal score of \cref{def:score}. To justify this choice, we bound all coordinates of the moment vector, including those involving auxiliary indeterminates.
Throughout, let $t \ge 2$ be an even integer, let $\alpha \in (0, 1]$, and let $d, n, R \ge 1$.
Let $m(v)$ be the vector of all distinct monomials $v^a$ of degree $|a| = t/2$ in $v \in \R^d$, let $N_t = \binom{d + t/2 - 1}{t/2}$ be its length, and let $c_t = (t(d+t))^{t/2}$.
For auxiliary matrices $Q \in \R^{N_t \times N_t}$ and $U \in \R^{d \times d}$, we impose
\begin{align}\label{eq:formal-list-gram}
\begin{split}
t^{t/2}\norm{v}_2^t - \frac{1}{\alpha n}\sum_{i=1}^n \iprod{Y_i - \mu, v}^t &= c_t \cdot m(v)^\top QQ^\top m(v), \\
2 \cdot I_d - \frac{1}{\alpha n}\sum_{i=1}^n (Y_i - \mu)(Y_i - \mu)^\top &= UU^\top, \\
\norm{Q}_F^2 &\leq 1.
\end{split}
\end{align}
We impose the first identity coefficientwise in $v$ and the second entrywise, and denote these constraints by $\cG$.
They involve neither $w$ nor the data, as required when zeroing a selector in \cref{lem:zero-out}.
For strong contamination, we replace $t^{t/2}$ by $t^{t/2}/\alpha$, $2$ by the covariance bound $\kappa=t\alpha^{-2/t}$ of \cref{sec:strong}, and $c_t$ by $c_t/\alpha$.
The conclusions below then hold with $8\kappa\,dnR^2$ in place of $16\,dnR^2$.

\begin{lemma}[The encoding bounds all indeterminates]\label{cor:formal-list-moments}
The following hold for every level $k \in [\alpha n]$ and every even degree $\bar t \ge 2$.
\begin{enumerate}
\item Let $(w, Y, \mu)$ be an integral solution. Then there are matrices $Q$ and $U$ such that $(w, Y, \mu, Q, U)$ satisfies $\cG$.
\item The constraints of $\cA_{\cX,k}$, imposed with the encoding $\cG$, imply in degree $2$ that
\begin{align*}
\norm{w}_2^2 + \sum_{i=1}^n \norm{Y_i}_2^2 + \norm{\mu}_2^2 + \norm{Q}_F^2 + \norm{U}_F^2 \leq 16\, d n R^2.
\end{align*}
\item Every pseudoexpectation $\pE$ of even degree $\bar t \ge 2$ that satisfies $\cA_{\cX,k}$ satisfies $\abs{\pE[x^a]} \leq (16\, dnR^2)^{|a|/2}$ for every monomial $x^a$ of degree $|a| \leq \bar t$ in the indeterminates $w$, $Y$, $\mu$, $Q$ and $U$.
\end{enumerate}
\end{lemma}
\begin{proof}
\emph{Integral solutions.}
The moment slack $p(v) = t^{t/2}\norm{v}_2^t - \frac{1}{\alpha n}\sum_i\iprod{Y_i-\mu,v}^t$ of an integral solution is a homogeneous sum of squares, so $p(v)=m(v)^\top Gm(v)$ for some $G\succeq0$.
For $g\sim\cN(0,I_d)$, we have $H\coloneqq\E[m(g)m(g)^\top]\succeq I$.
Indeed, for $h(v)=\sum_{|a|=t/2}c_av^a$, monicity of the multivariate probabilists' Hermite polynomials implies that its degree-$t/2$ Hermite component is $\sum_a c_a\mathrm{He}_a$.
Orthogonality and $\E[\mathrm{He}_a(g)^2]=a!\coloneqq\prod_j a_j!\geq1$ give $\E[h(g)^2]\geq\sum_a a!c_a^2\geq\norm{c}_2^2$.
Consequently,
\begin{align*}
\Tr G \leq \Tr(GH)=\E p(g) \leq t^{t/2}\E\norm{g}_2^t
= t^{t/2}\prod_{j=0}^{t/2-1}(d+2j) \leq c_t.
\end{align*}
Taking $Q=G^{1/2}/\sqrt{c_t}$ gives $c_tQQ^\top=G$ and $\norm{Q}_F^2\leq1$.
We take $U$ to be the positive semidefinite square root of the covariance slack.
For strong contamination, the same argument gives $\Tr G\leq c_t/\alpha$, so the stated normalization again preserves every integral solution.

\emph{The bound in degree $2$.}
Booleanity and cardinality give $\norm{w}_2^2=\sum_iw_i\leq n$.
Taking the trace of the covariance identity gives
\begin{align*}
\norm{U}_F^2+\frac1{\alpha n}\sum_i\norm{Y_i-\mu}_2^2=2d.
\end{align*}
Both terms are sums of squares, so $\norm{U}_F^2\leq2d$ and $\sum_i\norm{Y_i-\mu}_2^2\leq2dn$.
Together with $\norm{Y_i}_2^2\leq2\norm{Y_i-\mu}_2^2+2\norm{\mu}_2^2$, $\norm{\mu}_2^2\leq R^2$ and $\norm{Q}_F^2\leq1$, this bounds the sum of squared indeterminates by
\begin{align*}
n+4dn+2nR^2+R^2+1+2d\leq16\,dnR^2,
\end{align*}
since $d,n,R\geq1$.
Replacing $2d$ by $\kappa d$ gives the bound $8\kappa\,dnR^2$ in the strong model, since $\kappa\geq2$.

\emph{Bounded moments.}
Let $B=16\,dnR^2$ and let $x_j$ be any indeterminate.
The degree-$2$ bound implies $\pE[(B-x_j^2)h^2]\geq0$ whenever $\deg h\leq\bar t/2-1$.
Applying this successively to monomials $h$ gives $\pE[(x^a)^2]\leq B^{|a|}$ for $|a|\leq\bar t/2$.
Since $\bar t$ is even, every monomial $x^a$ with $|a|\leq\bar t$ factors as $x^a=x^b x^{b'}$ with $|b|,|b'|\leq\bar t/2$, and pseudoexpectation Cauchy--Schwarz (\cref{fact:pE-CS}) gives
\begin{align*}
\abs{\pE[x^a]}\leq\pE[(x^b)^2]^{1/2}\pE[(x^{b'})^2]^{1/2}\leq B^{|a|/2}.
\end{align*}
\end{proof}

\begin{remark}[Attainment of the ideal score]\label{rem:formal-list-attainment}
Fix an even relaxation degree $\bar t \ge 2$.
By \cref{cor:formal-list-moments}, the feasible degree-$\bar t$ moment vectors form a bounded set.
Normalization, the polynomial equations, and the positive semidefinite moment and localizing conditions are closed in the finite-dimensional moment coordinates. The feasible set is therefore compact.
For fixed $\theta$, the additional witness constraints of \cref{def:score} are closed as well.
The objective $k-\|\pE[w]\|_2^2/16$ is continuous in these coordinates. Consequently, whenever a witness exists, the supremum in \eqref{eqn:SoSLDMEScorek} is attained.
Since $\Theta$ is compact, the same argument applies to pairs of a candidate and its witness.
Taking the maximum over the finitely many levels shows that, whenever $\cS^*_{\cX} \coloneqq \max_{k \in [\alpha n]} \sup_{\theta \in \Theta} \cS_{\cX,k}(\theta) > -2/\varepsilon$, there are a level and a witness that achieve $\cS^*_{\cX}$.
\end{remark}

\section{Private Query Release}\label{sec:query-release}

Private query release is a central problem in differential privacy with an extensive literature (see, e.g., \cite{blum2008learning,hardt2010geometry,dwork2010boosting,gupta2012iterative,nikolov2013geometry,bun2014fingerprinting,edmonds2020power,lyu2025fingerprinting,fitzsimons2026pure,zou2026laplace}).
In this section, we recover Nikolov's optimal pure-DP guarantees~\cite{nikolov2023private} for general query workloads, workloads of small Gaussian width, and polynomial-time release of two-way marginals using our sketch-and-decode framework.

Fix a data universe $\cX$ of size $m$, and let $q_1, \dots, q_k \colon \cX \to [-1,1]$ be a workload of $k$ bounded queries.
Each record $x \in \cX$ defines a query-value vector $v_x = (q_1(x), \dots, q_k(x)) \in [-1,1]^k$, and a dataset $D = (x_1, \dots, x_n) \in \cX^n$ has empirical answer vector $\mu_D = \frac{1}{n}\sum_{i=1}^n v_{x_i}$.
Notice that $\mu_D$ always lies in the feasible answer polytope $K \coloneqq \conv\Set{v_x : x \in \cX} \subseteq [-1,1]^k$.
Two datasets in $\cX^n$ are neighboring if they differ in one record.
Our goal is to design an $\eps$-differentially private algorithm that, on every dataset $D \in \cX^n$, outputs an estimate $\widehat\mu \in \R^k$ with small expected root mean squared error $\E \tfrac{1}{\sqrt{k}} \norm{\widehat\mu - \mu_D}_2$ across the $k$ queries.\footnote{Another common criterion is the maximum absolute error across the workload, $\norm{\widehat\mu-\mu_D}_\infty$. See Dwork and Roth~\cite[Chapter~4]{dwork2014algorithmic} for an overview of mechanisms that control $\ell_\infty$ error.}
Nikolov established the following minimax-optimal guarantee~\cite[Theorem~1]{nikolov2023private}.

\begin{theorem}[{\cite[Theorem~1]{nikolov2023private}}]\label{sad:thm:query-release}
  For any $k$ bounded queries on a data universe $\cX$ of size $m$, there is an $\eps$-differentially private algorithm which on every dataset $D \in \cX^n$ outputs $\widehat{\mu} \in \R^k$ satisfying
  \begin{equation}\label{sad:eq:query-error}
    \E \tfrac{1}{\sqrt{k}} \norm{\widehat\mu - \mu_D}_2
    \lesssim
    \min\Set{ \frac{k}{n\eps},\, \frac{\sqrt{k\log m}}{n\eps},\, \sqrt{\frac{\log m}{n\eps}} } \,.
  \end{equation}
  Moreover, the algorithm runs in time polynomial in $k$, $m$, $n$, and $1/\eps$.
\end{theorem}

Nikolov also showed that \cref{sad:eq:query-error} is tight up to constant factors for both random queries~\cite[Theorem~24]{nikolov2023private} and constant-width marginal queries~\cite[Theorem~25]{nikolov2023private}.
To see when sketching helps in \cref{sad:eq:query-error}, consider three regimes.
\begin{itemize}
  \item When $n\eps \ge k$, the smaller of the first two terms gives the rate $\frac{\min\bigset{k, \sqrt{k\log m}}}{n\eps}$, and no dimension reduction is needed.
  \item When $\log m < n\eps < k$, the square-root rate $\sqrt{\tfrac{\log m}{n\eps}}$ is strictly smaller than the first two terms and can be achieved using $p \asymp n\eps$ linear measurements of the answer vector.
  \item When $n\eps \le \min\{k, \log m\}$, all three terms in \cref{sad:eq:query-error} are at least $1$, so the bound is achieved trivially by outputting any fixed vector in $K \subseteq [-1,1]^k$.
\end{itemize}
In Nikolov's construction, the first two terms are obtained by perturbing $\mu_D$ directly with Laplace or $K$-norm noise.
To achieve the third term, his algorithm draws a public random projection $T \colon \R^k \to \R^p$, releases $T\mu_D + Z$ with $K$-norm noise $Z$ calibrated to the projected sensitivity, and projects back onto $K$.
His decoding analysis relies on a uniform Johnson--Lindenstrauss bound due to Liaw, Mehrabian, Plan, and Vershynin~\cite{liaw2017simple}, which shows that $p = O(\log(m) / \alpha^2)$ random measurements preserve all pairwise distances in $K$ up to additive error $O(\alpha\sqrt{k})$ with constant probability.

\subsection{General query workloads via dictionary RIP}\label{qr:sec:general-workloads}

We now give an alternative proof of \cref{sad:thm:query-release} via sketch-and-decode.
We focus on the regime $\log m < n\eps < k$.
Let $T \colon \R^k \to \R^p$ be a public random-sign map and let $\eta > 0$ be the tolerance for fitting a sketch.
Following \cref{sad:thm:concave-sketch}, we score a candidate sketch $y$ by how close a feasible answer $u \in K$ can be to $\mu_D$ subject to $\norm{Tu-y}_2 \le \eta$.
We privately sample a sketch $Y$ using the exponential mechanism.
The public decoder returns any answer $\widehat\mu \in K$ satisfying $\norm{T\widehat\mu-Y}_2 \le \eta$.

The difficulty is that at the desired sketch dimension $p \asymp n\eps$, the generic score loss of $O(p/\eps)$ from \cref{sad:thm:concave-sketch} gives only a constant bound on the root mean squared error.
To improve this bound, we exploit the fact that every sketch in the ball of radius $\eta$ around $T\mu_D$ receives the maximum score.
Choosing $\eta$ according to the Gaussian width of $T(K)$ reduces the expected score loss to $O(1/\eps)$.
Thus a witness attaining the score of $Y$ has expected root mean squared error $O(1/(n\eps))$.

How close is the decoder's answer to this witness?
Increasing the sketch dimension improves the accuracy of decoding at a fixed tolerance but increases the tolerance required for private sampling.
Using the restricted isometry property (RIP) for the dictionary of single-record query vectors, we obtain the following bound for $p \ge C\log m$ with a sufficiently large absolute constant $C$:
\[
  \E \tfrac{1}{\sqrt{k}} \norm{\widehat\mu - \mu_D}_2
  \lesssim
  \underbrace{\sqrt{\frac{\log m}{p}}}_{\text{sparse approximation}}
  + \underbrace{\vphantom{\sqrt{\frac{\log m}{p}}}\frac{\sqrt{p\log m}}{n\eps}}_{\text{sketch tolerance}}
  + \underbrace{\vphantom{\sqrt{\frac{\log m}{p}}}\frac{1}{n\eps}}_{\text{witness error}} \,.
\]
Balancing the first two terms gives $p \asymp n\eps$ and recovers the rate $\sqrt{\log m/(n\eps)}$ in \eqref{sad:eq:query-error}.

\paragraph{Sparse approximation of query answers.}
Although an answer vector $u \in K$ can be dense in $\R^k$, every point of $K$ admits a sparse approximation over the public dictionary of single-record query vectors.
Let $V\in[-1,1]^{k\times m}$ be the public dictionary matrix whose column indexed by $x\in\cX$ is $v_x=(q_1(x),\ldots,q_k(x))$.
If $h_D(x)$ is the fraction of records in $D$ equal to $x$, then $\mu_D=Vh_D$.
More generally, $K = \conv\{v_x : x \in \cX\}$ consists of the vectors $u=Vh$ as $h$ ranges over probability distributions on $\cX$.

Fix such a distribution $h$ and draw $X_1,\ldots,X_s$ independently from it.
Their empirical distribution $h_s$ has at most $s$ nonzero entries, and $u_s=Vh_s=s^{-1}\sum_{i=1}^s v_{X_i}$ is the answer vector of this $s$-record dataset.
The approximate Carath\'eodory theorem, also known as Maurey's empirical method, bounds the mean squared error of $u_s$ by summing the coordinate variances; see, e.g.,~\cite[Theorem~0.0.2]{vershynin2018high}.
Since each query is averaged over $s$ independent draws and $\|v_x\|_2^2\le k$ for every $x\in\cX$, we obtain 
\[ 
  \E\Brac{\tfrac1k\|u_s-u\|_2^2} 
  = \frac{1}{ks}\sum_{j=1}^k\operatorname{Var}_{X\sim h}(q_j(X)) 
  = \frac{1}{ks}\left(\sum_{x\in\cX}h(x)\|v_x\|_2^2-\|u\|_2^2\right) \le \frac1s \,. 
\]
Thus for every feasible answer vector $u\in K$ there is an $s$-sparse probability vector $h_s$ on $\cX$ such that $\norm{Vh_s-u}_2/\sqrt{k}\le 1/\sqrt{s}$.
We note that Blum, Ligett, and Roth~\cite{blum2008learning} used the same idea to show that a small synthetic dataset can approximate all counting queries in a workload simultaneously.

Consider two $s$-sparse vectors $h_s$ and $h'_s$.
The difference between their answer vectors $V(h_s - h'_s)$ lies in the span of at most $2s$ columns of $V$.
A sketch that preserves norms on every such span has the restricted isometry property for the dictionary $V$~\cite{candes2011coherent,baraniuk2008simple}:
for a sufficiently large universal constant $C_0 > 0$, if $T\in\R^{p\times k}$ has independent uniform entries in $\{\pm1/\sqrt p\}$ with $p \ge C_0 s\log m$, then with probability at least $1-e^{-\Omega(p)}$, every $2s$-sparse $z\in\R^m$ satisfies
\begin{equation}\label{qr:eq:dict-rip}
  \tfrac12\norm{Vz}_2^2 \le \norm{TVz}_2^2 \le 2\norm{Vz}_2^2 \,.
\end{equation}

Fix a map $T$ satisfying these bounds.
We need the same sparse approximation to be accurate both before and after sketching.
Since $h-h_s$ need not be sparse, \eqref{qr:eq:dict-rip} alone does not control $\norm{TV(h-h_s)}_2$.
We therefore apply the preceding sparse approximation argument to the joint vectors $(v_x,Tv_x)$.
By the upper isometry bound, each such vector has squared norm $\|v_x\|_2^2+\|Tv_x\|_2^2\le 3\|v_x\|_2^2\le 3k$.
Thus for every probability vector $h$ there is an $s$-sparse probability vector $h_s$ with the following joint error bound:
\[ 
  \|V(h-h_s)\|_2^2+\|TV(h-h_s)\|_2^2\le\frac{3k}{s} \,. 
\]
In particular, each of the two norms is at most $\delta=\sqrt{3k/s}$.
For any two probability vectors $h,h'$, since $h_s-h'_s$ is $2s$-sparse, applying the lower isometry bound gives
\begin{equation}\label{sad:eq:query-rip} 
\begin{aligned} 
  \|Vh-Vh'\|_2 
  &\le \|V(h_s-h'_s)\|_2+2\delta \\ 
  &\le \sqrt{2}\,\|TV(h_s-h'_s)\|_2+2\delta \\ 
  &\le \sqrt{2}\,\|TVh-TVh'\|_2+2(1+\sqrt{2})\delta \,. 
\end{aligned}
\end{equation}
If $TVh$ and $TVh'$ are both within distance $\eta$ of the released sketch, then $\|TVh-TVh'\|_2\le 2\eta$, so their answer vectors differ by $O(\eta/\sqrt{k}+1/\sqrt{s})$ in root mean squared error.
Taking $s=\lceil\alpha^{-2}\rceil$ and $\eta\le\alpha\sqrt{k}$ thus lets the decoder return any feasible answer that fits the sketch within $\eta$, incurring at most $O(\alpha)$ additional root mean squared error relative to any compatible witness.

\paragraph{A sketch-and-decode algorithm for private query release.}
To use \eqref{sad:eq:query-rip}, it suffices to sample a sketch within distance $\eta$ of $Tu$ for some feasible answer $u$ close to $\mu_D$.
Replacing a record $x$ by $x'$ changes the empirical answer $\mu_D$ by $(v_{x'} - v_{x}) / n$.
The convex hull of the differences $v_x-v_{x'}$ is $H=K-K$, which is a symmetric, compact, convex set in $\R^k$.
Let \(\|\cdot\|_H\) denote the norm on \(\operatorname{span}(H)\) induced by \(H\), namely \(\|b\|_H=\inf\{t\ge 0:b\in tH\}\).
We give a candidate answer $u\in K$ the score\footnote{
  The Euclidean score $-n\|u-\mu_D\|_2/\diam(K)$ is also concave and has sensitivity at most one, but it uses the same scale in every direction and can give a suboptimal error bound.
  The $H$-norm captures how much a single record can change the query answers in each direction, which lets us exploit the workload's geometry to obtain the optimal error bound.
}
\begin{equation}
  s_D(u) = -n \norm{u-\mu_D}_H \,.
\end{equation}
The score is concave, and the triangle inequality gives sensitivity at most one because $n(\mu_D-\mu_{D'})\in H$ for neighboring datasets $D,D'$.

Fix a public sketch map $T\colon\R^k\to\R^p$ and a tolerance $\eta > 0$.
Following \cref{sad:thm:concave-sketch}, we score each sketch $y\in T(K)+\eta\B_p$ by the maximum score of a feasible answer whose sketch lies within $\eta$ of $y$,
\begin{equation}\label{sad:eq:query-score}
  f_D(y)=\max\bigl\{s_D(u):u\in K,\ \|Tu-y\|_2\le\eta\bigr\} \,.
\end{equation}
We sample $Y$ on $T(K)+\eta\B_p$ with density proportional to $\exp(\eps f_D(y)/2)$ and return any feasible answer $\widehat\mu \in K$ with $\|T\widehat{\mu} - Y\|_2 \le \eta$.
For every fixed map $T$, the exponential mechanism and post-processing (\cref{cor:exponential-mechanism,fact:dp-closure}) ensure that $\widehat{\mu}$ is $\eps$-differentially private.
Consequently, when $T$ is drawn from a data-independent distribution, the mechanism remains $\eps$-differentially private by \cref{fact:dp-closure} even on realizations of $T$ that fail RIP, without testing whether RIP holds.

\paragraph{Utility analysis.}
Let $u_Y\in K$ be a witness attaining the maximum in \eqref{sad:eq:query-score} for the sampled sketch $Y$, so its distance from $\mu_D$ is given by $f_D(Y)=s_D(u_Y)=-n\|u_Y-\mu_D\|_H$.
Applying the generic contraction bound of \cref{sad:thm:concave-sketch} directly would only give $-f_D(Y)\lesssim p/\eps$, and hence $\|u_Y-\mu_D\|_H\lesssim p/(n\eps)$---which is vacuous in the sketching regime $p\asymp n\eps$ and misses the $\sqrt{k\log m}/(n\eps)$ rate when $T=\id$.
That bound shrinks the domain uniformly in all $p$ coordinates and ignores the size of the tolerance ball $\eta\B_p$ relative to $T(H)$.

Instead, observe that the empirical answer $\mu_D$ assigns score zero to the entire ball $T\mu_D + \eta\B_p$, whereas sketches of score $-t$ lie in $T\mu_D + (t/n)T(H) + \eta\B_p$ and receive weight $e^{-\eps t/2}$.
Using Urysohn's inequality, we choose $\eta$ in terms of the Gaussian width $w(S)=\E_g\sup_{v\in S}\langle g,v\rangle$ (where $g$ is a standard Gaussian vector in the ambient space of $S$) so that adding $(t/n)T(H)$ expands the volume of $\eta\B_p$ by at most $e^{\eps t/4}$.
The density decay $e^{-\eps t/2}$ then dominates this volume growth, keeping the witness score loss at $O(1/\eps)$---independent of $p$---and shifting the geometric cost of privacy into the tolerance $\eta$.

\begin{lemma}\label{sad:lem:query-sampling}
  Let $\cK \subseteq \R^N$ be a nonempty compact convex set, let $\cH = \cK - \cK$, and let $\norm{\cdot}_{\cH}$ denote the norm on $\operatorname{span}(\cH)$ induced by $\cH$.
  Fix $\mu \in \cK$, $\lambda > 0$, a linear map $T \colon \R^N \to \R^p$, and a tolerance $\eta > 0$.
  For each $y \in T(\cK) + \eta\B_p$, define
  \[
    f(y) = \max\bigl\{-\norm{u - \mu}_{\cH} : u \in \cK,\ \norm{Tu - y}_2 \le \eta\bigr\} \,,
  \]
  and draw $Y$ on $T(\cK) + \eta\B_p$ with density proportional to $\exp(\lambda f(y))$.
  If $\eta \ge \sqrt{2\pi p}\,\tfrac{w(T(\cH))}{\lambda}$, then any witness $u_Y \in \cK$ attaining $f(Y)$ satisfies
  \[
    \E_Y\bigl[\norm{u_Y - \mu}_{\cH}\bigr] \le \frac{4}{\lambda} \,.
  \]
\end{lemma}
\begin{proof}
  For $t \ge 0$, let $S_t$ be the set of sketches $y \in T(\cK) + \eta\B_p$ with $f(y) \ge -t$.
  These are precisely the sketches compatible with some witness $u \in \cK$ satisfying $\norm{u - \mu}_{\cH} \le t$, i.e., $u - \mu \in t\cH$.
  As $y - Tu \in \eta\B_p$, linearity of $T$ gives $y = T\mu + T(u - \mu) + (y - Tu) \in T\mu + t\,T(\cH) + \eta\B_p$.
  When $t = 0$, the only compatible witness is $\mu$, so
  \[
    S_0 = T\mu + \eta\B_p, \qquad
    S_t \subseteq T\mu + t\,T(\cH) + \eta\B_p \,.
  \]
  We bound $\vol(S_t)/\vol(S_0)$ using Urysohn's inequality.
  For a convex body $L \subseteq \R^p$, let $h_L(z) = \sup_{v \in L}\iprod{z, v}$ be its support function, and let $\theta$ be uniform on the unit sphere.
  Urysohn's inequality states that among convex bodies of a given volume, a Euclidean ball minimizes the spherical average of the support function; see, e.g.,~\cite[Proposition~4.15]{aubrun2017alice}.
  The support function of this ball equals its radius in every unit direction, so
  \begin{equation}\label{sad:eq:urysohn}
    \left(\frac{\vol(L)}{\vol(\B_p)}\right)^{1/p}
    \le \E_\theta h_L(\theta) \,.
  \end{equation}
  Writing a standard Gaussian vector as $g = \norm{g}_2 \theta$ with $\norm{g}_2$ independent of $\theta$ gives $w(L) = \E[\norm{g}_2]\,\E_\theta[h_L(\theta)]$, and dividing by $w(\B_p) = \E[\norm{g}_2]$ yields
  \begin{equation}\label{sad:eq:spherical-gaussian-width}
    \E_\theta h_L(\theta) = \frac{w(L)}{w(\B_p)} \,.
  \end{equation}

  Set $L_t = t\,T(\cH) + \eta\B_p$.
  Since support functions add under Minkowski addition, $h_{L_t}(g) = t\,h_{T(\cH)}(g) + \eta\norm{g}_2$, and hence $w(L_t) = t\,w(T(\cH)) + \eta\,w(\B_p)$.
  Using $S_t \subseteq T\mu + L_t$, $\vol(S_0) = \eta^p\vol(\B_p)$, and \cref{sad:eq:urysohn,sad:eq:spherical-gaussian-width},
  \[
    \left(\frac{\vol(S_t)}{\vol(S_0)}\right)^{1/p}
    \le \frac{1}{\eta}\left(\frac{\vol(L_t)}{\vol(\B_p)}\right)^{1/p}
    \le \frac{w(L_t)}{\eta\,w(\B_p)}
    = 1 + \frac{w(T(\cH))}{\eta\,w(\B_p)} \cdot t \,.
  \]
  Raising both sides to the $p$th power and using $1 + a \le e^a$ gives
  \[
    \frac{\vol(S_t)}{\vol(S_0)}
    \le \exp\left(\frac{p\,w(T(\cH))}{\eta\,w(\B_p)} \cdot t\right) \,.
  \]
  Since $w(\B_p) = \E\norm{g}_2 \ge \sqrt{2p/\pi}$, any $\eta \ge \sqrt{2\pi p}\,w(T(\cH))/\lambda$ gives
  \[
    \frac{p\,w(T(\cH))}{\eta\,w(\B_p)}
    \le \frac{\lambda}{2}\,\frac{\sqrt{2p/\pi}}{w(\B_p)}
    \le \frac{\lambda}{2} \,,
  \]
  and therefore $\vol(S_t)/\vol(S_0) \le e^{\lambda t / 2}$.

  Let $Z = \int_{T(\cK)+\eta\B_p} e^{\lambda f(y)}\,dy$ be the normalizing constant.
  Using $e^{\lambda f(y)} = \int_{-f(y)}^\infty \lambda e^{-\lambda r}\,dr$, Fubini's theorem, $Z \ge \vol(S_0)$, and $\vol(S_r)/\vol(S_0) \le e^{\lambda r / 2}$, we obtain for every $t \ge 0$,
  \[
    \begin{aligned}
      \Pr_Y\bigbrac{f(Y) < -t}
      &= \frac{1}{Z}\int_{f(y) < -t} e^{\lambda f(y)}\,dy \\
      &= \frac{1}{Z}\int_t^\infty \lambda e^{-\lambda r}\vol(S_r \setminus S_t)\,dr \\
      &\le \int_t^\infty \lambda e^{-\lambda r}\frac{\vol(S_r)}{\vol(S_0)}\,dr \\
      &\le \int_t^\infty \lambda e^{-\lambda r / 2}\,dr
      = 2e^{-\lambda t / 2} \,.
    \end{aligned}
  \]
  Integrating this tail over $t \ge 0$ yields $\E_Y\bigl[\norm{u_Y - \mu}_{\cH}\bigr] = -\E_Y[f(Y)] \le 4/\lambda$.
\end{proof}

\begin{proof}[Proof of \cref{sad:thm:query-release}]
  Based on the public parameters $(k, m, n, \eps)$, the algorithm branches as follows:
  \begin{enumerate}
    \item If $n\eps \le \min\{k, \log m\}$, output an arbitrary public vector $\widehat\mu \in K$.
    \item If $n\eps \ge k$, run the sketch-and-decode mechanism~\eqref{sad:eq:query-score} with $T = \id$.
    \item If $\log m < n\eps < k$, run the sketch-and-decode mechanism~\eqref{sad:eq:query-score} with a random-sign sketch $T \in \{\pm 1/\sqrt{p}\}^{p\times k}$ of dimension $p \asymp n\eps$.
  \end{enumerate}

  The first branch is trivial.
  For the remaining two branches, let $u_Y \in K$ be a witness attaining the maximum in \eqref{sad:eq:query-score} for the sampled sketch $Y$.
  For sufficiently large $\eta$, applying \cref{sad:lem:query-sampling} with $\cK = K$, $\mu = \mu_D$, and $\lambda = n\eps/2$ implies $\E \Brac{\|u_Y - \mu_D\|_H \mid T} \le 8 / (n \eps)$.
  We convert the witness error $\|u_Y - \mu_D\|_H$ to Euclidean distance $\|u_Y - \mu_D\|_2$, by $\|u_Y-\mu_D\|_2 \le \diam(K) \|u_Y-\mu_D\|_H$ where $\diam(\cdot)$ denotes Euclidean diameter.
  To see this, take any $t \ge 0$ such that $u_Y - \mu_D \in tH$.
  Since $H=K-K$, there exist $a,b\in K$ such that $u_Y - \mu_D = t(a-b)$, so $\|u_Y-\mu_D\|_2=t\|a-b\|_2\le t\diam(K)$.
  Taking the infimum over all such $t$ gives $\|u_Y-\mu_D\|_2\le\diam(K)\|u_Y-\mu_D\|_H$.
  Since $K\subseteq[-1,1]^k$, $\diam(K) \le 2\sqrt{k}$.
  Therefore,
    \begin{equation}\label{sad:eq:query-witness}
    \E\Brac{\tfrac{1}{\sqrt{k}}\norm{u_Y-\mu_D}_2 \mid T}
    \le \frac{8\diam(K)}{\sqrt{k}\,n\eps}
    \le \frac{16}{n\eps} \,.
  \end{equation}
  For every sampled sketch $Y$, the decoder chooses $\widehat\mu \in K$ satisfying $\norm{T\widehat{\mu} - Y}_2 \le \eta$.
  As $u_Y$ satisfies the same constraint in \eqref{sad:eq:query-score}, the triangle inequality gives
  \begin{equation}\label{sad:eq:query-fit}
    \|T\widehat\mu-Tu_Y\|_2 \le \|T\widehat\mu-Y\|_2 + \|Y-Tu_Y\|_2 \le 2\eta \,. 
  \end{equation}
  We now bound $\|\widehat\mu - u_Y\|_2$ for different choices of $T$.

  When $n\eps \ge k$, we have $\frac{\min\{k,\sqrt{k\log m}\}}{n\eps} \le \sqrt{\frac{\log m}{n\eps}}$, and we take $T = \id$ (so $p = k$).
  Then \eqref{sad:eq:query-fit} gives $\|\widehat\mu-u_Y\|_2\le2\eta$ directly.
  Here $w(H)=2w(K)$, and $K\subseteq[-1,1]^k$ gives $w(K)\le\E\|g\|_1\lesssim k$.
  We also have $w(K)=\E\max_{x\in\cX}\langle g,v_x\rangle\lesssim\sqrt{k\log m}$, since each of these $m$ Gaussian variables has variance at most $k$.
  Thus $\eta=C\sqrt k\min\{k,\sqrt{k\log m}\}/(n\eps)$ meets the sampling lemma's condition for sufficiently large $C$.
  Dividing the decoding error by $\sqrt{k}$ and adding the witness error from \eqref{sad:eq:query-witness} gives
  \[
    \E \tfrac{1}{\sqrt{k}}\norm{\widehat\mu-\mu_D}_2
    \le \frac{2\eta}{\sqrt{k}} + \frac{16}{n\eps}
    \lesssim \frac{\min\{k,\sqrt{k\log m}\}}{n\eps} \,.
  \]

  When $\log m < n\eps < k$, set $\alpha = \sqrt{\log m / (n\eps)} < 1$, $s = \lceil \alpha^{-2} \rceil$, and $p = \lceil C_0 s \log m \rceil \asymp n\eps = O(k)$, and draw $T \in \{\pm 1/\sqrt{p}\}^{p\times k}$ uniformly at random.
  With probability at least $1 - e^{-\Omega(p)}$, $T$ satisfies \eqref{qr:eq:dict-rip} for every $2s$-sparse $z \in \R^m$.
  Fix a map $T$ with this property.
  The upper isometry bound gives $\max_{x\in\cX}\|Tv_x\|_2\le\sqrt{2k}$, so the Gaussian maximum bound yields $w(T(H))=2\E_g\max_{x\in\cX}\langle g,Tv_x\rangle\le 2\sqrt{2\log m}\max_{x\in\cX}\|Tv_x\|_2\le 4\sqrt{k\log m}$.
  Thus the public tolerance $\eta=8\sqrt{2\pi}\,\sqrt{pk\log m}/(n\eps)$ suffices to apply \cref{sad:lem:query-sampling} at $\lambda = n\eps/2$.

  Since $u_Y, \widehat{\mu} \in K$, there are probability vectors $h_Y$ and $\widehat h$ on $\cX$ such that $u_Y=Vh_Y$ and $\widehat\mu=V\widehat h$.
  Applying \eqref{sad:eq:query-rip} to $h_Y$ and $\widehat h$ and using $\|Tu_Y-T\widehat\mu\|_2\le 2\eta$ from \eqref{sad:eq:query-fit} gives
  \[
    \frac{1}{\sqrt{k}} \|u_Y-\widehat\mu\|_2
    \lesssim \frac{\eta}{\sqrt k} + \frac1{\sqrt s} \,.
  \]
  Combining this bound and \eqref{sad:eq:query-witness} gives
  \[ 
    \E\Brac{\tfrac{1}{\sqrt k} \|\widehat\mu-\mu_D\|_2 \mid T}
    \lesssim \frac{\eta}{\sqrt k}+\frac1{\sqrt s}+\frac1{n\eps}\lesssim\alpha \,, 
  \] 
  where the last inequality uses $p\asymp n\eps$ and $s\ge\alpha^{-2}$.
  The probability that $T$ fails the dictionary RIP of order $2s$ is at most $e^{-\Omega(p)}$.
  Since $\widehat\mu, \mu_D \in K \subseteq [-1,1]^k$, the normalized error is always at most two, so these maps contribute at most $2e^{-\Omega(p)}\lesssim\alpha$ to the expected normalized error.

  Finally, a vector $u \in \R^k$ lies in $K$ if and only if $u = Vh$ for some $h \in \R_{\ge 0}^m$ with $\sum_{x \in \cX} h(x) = 1$, and satisfies $\|u - \mu_D\|_H \le t/n$ ($t \ge 0$) if and only if $u - \mu_D = V(q^+ - q^-)$ for some $q^+, q^- \in \R_{\ge 0}^m$ with $\sum_{x \in \cX} q^+(x) = \sum_{x \in \cX} q^-(x) = t/n$.
  Evaluating $f_D(y)$ in \eqref{sad:eq:query-score} and finding a compatible $\widehat\mu \in K$ with $\|T\widehat\mu - Y\|_2 \le \eta$ therefore reduce to second-order cone programs of size $\poly(k, m)$.
  Since $f_D$ is concave on $T(K) + \eta\B_p \subseteq \R^p$ with $p = O(k)$, log-concave sampling of $Y$ and public decoding run in $\poly(k, m, n, 1/\eps)$ time.
\end{proof}

\begin{remark}[Workload-dependent bounds via Johnson--Lindenstrauss maps]\label{qr:rem:workload-width}
  The same sketch-and-decode mechanism with the score in \eqref{sad:eq:query-score} and public decoding in $K$ also recovers Nikolov's workload-dependent guarantee~\cite[Theorem~2]{nikolov2023private}.
  For every dataset $D \in \cX^n$, the expected root mean squared error satisfies the following bound:
  \[
    \E \tfrac{1}{\sqrt{k}} \norm{\widehat\mu - \mu_D}_2
    \lesssim
    \min\Set{ \frac{\diam(K)}{\sqrt{k}},\, \frac{w(K)}{n\eps},\, \frac{w(K)}{\sqrt{k n\eps}} } \,.
  \]
  which refines \cref{sad:eq:query-error} whenever $w(K) \ll \sqrt{k\log m}$.
  Indeed, outputting a fixed point of $K$ achieves $\diam(K)/\sqrt{k}$, and $\diam(K) \le \sqrt{2\pi}\,w(K)$ sharpens \eqref{sad:eq:query-witness} so that $T = \id$ gives $O(w(K)/(n\eps))$.
  For the third term (when $n\eps \ge 1$), taking $T \in \R^{p \times k}$ with i.i.d.\ $\cN(0, 1/p)$ entries for $p = \lceil n\eps \rceil$ and $\eta \asymp \sqrt{p}\,w(T(H))/(n\eps)$ gives $\E_T[w(T(H))] \le 2w(K)$, and replacing \eqref{sad:eq:query-rip} with the uniform JL bound $\E_T\sup_{b \in H}\abs{\norm{Tb}_2 - \norm{b}_2} \lesssim w(K)/\sqrt{p}$~\cite{liaw2017simple,nikolov2023private} yields $O\bigl(w(K)/\sqrt{k n\eps}\bigr)$.
\end{remark}

\subsection{Polynomial-time release of two-way marginals}\label{qr:sec:two-way-marginals}

Two-way marginals are an important special case of private query release (see, e.g.,~\cite{barak2007privacy,thaler2012faster,dwork2015efficientmarginals,nikolov2023private,dorsi2026covariance}).
Let $\cX = \{0,1\}^d$, and for every $i < j$, define the two-way marginal query $q_{ij}(x) = x_i x_j$.
For a dataset $D=(x_1,\ldots,x_n)$, the goal is to release answers to all the $\binom{d}{2}$ two-way marginal queries $(q_{ij})_{i<j}$.
With $k=\binom d2$ and $m=2^d$, the bound \eqref{sad:eq:query-error} simplifies to $O\bigl(\min\bigl\{d^{3/2}/(n\eps), \sqrt{d/(n\eps)}\bigr\}\bigr)$, which the algorithm of \cref{sad:thm:query-release} achieves in time polynomial in the universe size $2^d$.
For $i < j$, the answer $\mu_{D, ij}$ is the $(i,j)$ entry of the empirical second-moment matrix $M_D = \tfrac{1}{n} \sum_{\ell=1}^{n} \op{x_\ell}$.
Using this representation, Nikolov gave an $\eps$-differentially private algorithm that achieves this bound in $\poly(d,n,1/\eps)$ time~\cite[Theorem~23]{nikolov2023private}.
His algorithm draws a public random linear map $T \colon \bbS^d \to \R^p$ and adds noise to $T(M_D)$ calibrated to how much replacing one record can change the measurements.
It splits $\R^p$ into orthogonal subspaces, draws an independent $K$-norm noise vector $Z_j$ on each subspace, and releases $Y=T(M_D)+n^{-1}\sum_j Z_j$.
The decoder finds a positive semidefinite matrix $M$ with $\tr(M)\le d$ minimizing $\norm{T(M)-Y}_2$ and returns its off-diagonal entries.

Here we present an alternative sketch-and-decode algorithm that achieves Nikolov's error bound in $\poly(d,n,1/\eps)$ time without splitting the sketch space into subspaces.
We relax the exponential-size hull $\conv\{\op{x} : x \in \{0,1\}^d\}$ to the symmetric nuclear-norm ball
\[
  \cC_d = \bigl\{M \in \bbS^d : \norm{M}_* \le d\bigr\} \,,
\]
which contains $M_D$ since $\norm{\op{x}}_* = \norm{x}_2^2 \le d$ for every $x \in \{0,1\}^d$.
This relaxation makes both score evaluation and public decoding tractable via semidefinite programming.
For sampling, the projected Gaussian width still satisfies $w(T(2\cC_d)) \lesssim d^{3/2}$ under rank-$1$ RIP, matching the $\sqrt{k\log m} \asymp d^{3/2}$ bound for the original polytope.
For decoding, we replace sparse approximation over the dictionary by low-rank approximation of the witness.
The nuclear-norm bound controls the approximation error even when the witness has full rank.
In particular, the rank-$s$ approximation term in \cref{lem:stablerecovery} is at most $2d/\sqrt{s}$.

Because $\cC_d - \cC_d = 2\cC_d$, the norm induced by the difference body is $\norm{M}_{2\cC_d} = \tfrac{1}{2d}\norm{M}_*$, giving the matrix score
\[
  s_D(M) = -\frac{n}{2d}\norm{M - M_D}_* \,.
\]
This score is concave and has sensitivity at most one because $\norm{M_D - M_{D'}}_* \le 2d/n$ for neighboring datasets $D, D'$.
For a public linear map $T \colon \bbS^d \to \R^p$ and tolerance $\eta > 0$, let $\cF_y = \{M \in \cC_d : \norm{T(M) - y}_2 \le \eta\}$ be the set of witnesses compatible with a sketch $y \in T(\cC_d) + \eta\B_p$, and assign $y$ the score
\[
  f_D(y) = \max_{M \in \cF_y} s_D(M) \,.
\]
The exponential mechanism draws $Y$ on $T(\cC_d) + \eta\B_p$ with density proportional to $\exp(\eps f_D(y)/2)$.
The public decoder computes a minimum-nuclear-norm compatible matrix $\widehat M \in \arg\min_{M \in \cF_Y} \norm{M}_*$ and outputs its strictly upper-triangular entries $\widehat\mu = (\widehat M_{ij})_{i<j}$.

\begin{theorem}[Two-way marginals via sketch-and-decode]\label{qr:thm:two-way}
  For every $d \ge 2$, $n \ge 1$, and $\eps > 0$, there is an $\eps$-differentially private algorithm that, on every dataset $D \in (\{0,1\}^d)^n$, outputs $\widehat\mu \in \R^{\binom{d}{2}}$ satisfying
  \begin{equation}\label{qr:eq:two-way-error}
    \E \tfrac{1}{\sqrt{\binom{d}{2}}} \norm{\widehat\mu - \mu_D}_2
    \lesssim \min\Set{\frac{d^{3/2}}{n\eps},\, \sqrt{\frac{d}{n\eps}}} \,.
  \end{equation}
  Moreover, the algorithm runs in time polynomial in $d$, $n$, and $1/\eps$.
\end{theorem}

\begin{proof}
  For every fixed map $T$, the score $f_D$ has sensitivity at most one on the data-independent domain $T(\cC_d) + \eta\B_p$, so privacy follows from \cref{cor:exponential-mechanism,fact:dp-closure}.
  Note also that each off-diagonal entry appears twice in the Frobenius norm, so for any $\widehat M \in \cC_d$,
  \begin{equation}\label{qr:eq:frob-to-rmse}
    \frac{1}{\sqrt{\binom{d}{2}}}\norm{\widehat\mu - \mu_D}_2
    \le \frac{1}{\sqrt{d(d-1)}}\norm{\widehat M - M_D}_F
    \le \frac{\sqrt{2}}{d}\norm{\widehat M - M_D}_F \,.
  \end{equation}
  In particular, since $\widehat M, M_D \in \cC_d$ satisfy $\norm{\widehat M - M_D}_F \le \norm{\widehat M}_* + \norm{M_D}_* \le 2d$, the normalized error in \eqref{qr:eq:frob-to-rmse} is always at most $2\sqrt{2}$.

  Next, suppose $T \colon \bbS^d \to \R^p$ satisfies rank-$1$ RIP with constant $1/10$ (\cref{def:rip}).
  For $g \sim \cN(0, I_p)$, let $A_g \in \bbS^d$ be the symmetric matrix satisfying $\iprod{A_g, M} = \iprod{g, T(M)}$ for all $M \in \bbS^d$, so $\iprod{g, T(\op{u})} = u^\top A_g u$.
  Taking a $1/4$-net $\cN$ of the unit sphere $S^{d-1}$ of size $\abs{\cN} \le 9^d$, we have $\norm{A_g}_{\mathrm{op}} \le 2\max_{u \in \cN}\abs{u^\top A_g u}$; see, e.g.,~\cite[Section~4.4]{vershynin2018high}.
  Since $\cC_d = \conv\{\pm d\,\op{u} : u \in S^{d-1}\}$ and each Gaussian $\iprod{g, T(\op{u})}$ has variance $\norm{T(\op{u})}_2^2 \le 11/10$ by rank-$1$ RIP,
  \[
    w(T(2\cC_d))
    = 2d\,\E_g \sup_{\norm{u}_2 = 1} \abs{u^\top A_g u}
    \le 4d\,\E_g \max_{u \in \cN} \abs{\iprod{g, T(\op{u})}}
    \lesssim d\sqrt{\log(2\abs{\cN})}
    \lesssim d^{3/2} \,.
  \]
  Consequently, for a sufficiently large absolute constant $C > 0$, the public tolerance $\eta = C\sqrt{p}\,d^{3/2}/(n\eps)$ meets the hypothesis of \cref{sad:lem:query-sampling} (with $\cK = \cC_d$, $\mu = M_D$, and $\lambda = n\eps/2$), so any maximizing witness $M_Y \in \cF_Y$ satisfies
  \begin{equation}\label{qr:eq:two-way-witness}
    \E\bigl[\norm{M_Y - M_D}_F \mid T\bigr]
    \le \E\bigl[\norm{M_Y - M_D}_* \mid T\bigr]
    = 2d\,\E\bigl[\norm{M_Y - M_D}_{2\cC_d} \mid T\bigr]
    \le \frac{16d}{n\eps} \,.
  \end{equation}

  Based on the public parameters $(d, n, \eps)$, we proceed in three cases:
  \begin{itemize}
    \item If $n\eps \le d$, output the all-zero vector.
      Every true marginal lies in $[0,1]$, so the error is at most $1$, giving \eqref{qr:eq:two-way-error} since both terms in the minimum are at least $1$.
    \item If $n\eps \ge d^2$, identify $(\bbS^d, \iprod{\cdot,\cdot}_F)$ isometrically with $\R^p$ for $p = \binom{d+1}{2} \asymp d^2$, take $T = \id$ (which trivially satisfies rank-$1$ RIP), and set $\eta = C\sqrt{p}\,d^{3/2}/(n\eps) \asymp d^{5/2}/(n\eps)$.
      Since $\norm{\widehat M - M_Y}_F \le 2\eta$, combining with \eqref{qr:eq:two-way-witness} and \eqref{qr:eq:frob-to-rmse} yields error $O(\eta/d + 1/(n\eps)) = O(d^{3/2}/(n\eps))$.
    \item If $d < n\eps < d^2$, let $\alpha = \sqrt{d/(n\eps)} \in (d^{-1/2}, 1)$, set $s = \lceil \alpha^{-2} \rceil$, $p = \lceil 4 C_{\mathrm{RIP}}\, ds \rceil \asymp n\eps$, and $\eta = C\sqrt{p}\,d^{3/2}/(n\eps)$, and draw a random-sign map $T \colon \bbS^d \to \R^p$ as in \cref{fact:rademacherrip}.
      With probability at least $1 - 2e^{-c_{\mathrm{RIP}} p}$, $T$ satisfies RIP at rank $4s$ (and hence rank $1$) with constant $1/10$.
      On this event, because $\widehat M \in \cF_Y$ minimizes $\norm{M}_*$ over $\cF_Y$ and $M_Y \in \cF_Y$, we have $\norm{\widehat M}_* \le \norm{M_Y}_*$ and $\norm{T(\widehat M) - Y}_2, \norm{T(M_Y) - Y}_2 \le \eta$.
      Applying \cref{lem:stablerecovery} (with $\delta = 0$) and $\norm{M_Y - (M_Y)_s}_* \le \norm{M_Y}_* \le d$ yields
      \[
        \norm{\widehat M - M_Y}_F
        \le 6\eta + \frac{2\norm{M_Y - (M_Y)_s}_*}{\sqrt{s}}
        \le 6\eta + \frac{2d}{\sqrt{s}} \,.
      \]
      Combining this with \eqref{qr:eq:two-way-witness} via \eqref{qr:eq:frob-to-rmse} gives conditional expected error $O(\eta/d + 1/\sqrt{s} + 1/(n\eps)) = O(\alpha)$, since $p \asymp n\eps$ and $s \ge \alpha^{-2}$.
      When RIP fails (probability at most $2e^{-\Omega(n\eps)}$), the deterministic bound $2\sqrt{2}$ contributes at most $O(e^{-\Omega(n\eps)}) \lesssim \alpha$ to the expectation.
  \end{itemize}

  Finally, the nuclear-norm constraint $\norm{M}_* \le t$ is equivalent to the existence of $U \in \bbS^d$ with $-U \preceq M \preceq U$ and $\tr(U) \le t$.
  Thus evaluating $f_D(y)$ and computing $\widehat M$ reduce to semidefinite programs of size $\poly(d)$.
  Since $f_D$ is concave with range $[-n, 0]$ on $T(\cC_d) + \eta\B_p \subseteq \R^p$ ($p = O(d^2)$), and this domain contains the $\eta$-ball around $T(M_D)$ inside a ball of radius $d^2 + \eta$ (by \eqref{eqn:detbound}), log-concave sampling of $Y$~\cite{lovasz2007geometry,bassily2014differentially} and public decoding run in time $\poly(d, n, 1/\eps)$.\footnote{For a finite-bit pure-DP implementation, one extends $f_D$ to the public ball $(d^2 + \eta)\B_p$ by penalizing $\max\{0, \norm{T(M) - y}_2 - \eta\}$ (as in \cref{app:formal:partial}) and applies the grid sampler of~\cite[Theorem~4.1]{hopkins2023robustness} at a suitably rescaled privacy parameter.}
\end{proof}

\section*{AI methodology}
\phantomsection
\label{sec:ai-methodology}
\addcontentsline{toc}{section}{AI methodology}

AI tools contributed substantively to the research and preparation of this paper.

\subsection*{Tools used}
We used GPT~5.6 Sol, GPT~6 Astra, and Claude Opus~5.5, including in Codex and Claude Code for agentic workflows, for proof development, checking, formalization, and writing. We used Gemini~4 Neon for editing, proofreading, and typesetting.
Below, ``Astra'' refers to the GPT~6 Astra series across different thinking levels, and ``Claude'' refers to Claude Opus~5.5 across different thinking levels. 

\subsection*{Contributions and verification}

\paragraph{Private list-decodable mean estimation.}
We had independently developed a high-level approach to private list-decodable mean estimation before using AI tools.
In particular, we already had preliminary ideas for the localization lemma and had identified the strategy of applying the DensestBall algorithm in the resulting low-dimensional space for private aggregation.
Under substantial human guidance, we used GPT~5.6 Sol to help develop proofs for the localization lemma, which places all plausible means near a low-dimensional subspace.
One of us drew on earlier research notes, suggested using a bias--variance decomposition, and guided the subsequent proof development.
We then designed the shifted level-set score through multiple interactions with GPT~5.6 Sol agents over several weeks.

\paragraph{RIP maps and the broader framework.}
While we were working to improve the sample complexity of private list-decodable mean estimation, Astra proposed an iterative algorithm for distributions with bounded covariance that used maps satisfying the restricted isometry property (RIP) to privately refine a list of candidate means, shrinking the localization radius by a constant factor in each iteration.
This proposal did not identify the approximate low-rank structure of the pseudo-moment matrix in our formulation.
We observed and then proved that this pseudo-moment matrix is close to a low-rank matrix in nuclear norm independently of the localization radius, and recognized how to exploit this structure to obtain a one-shot private subspace recovery algorithm by sampling in the sketch space.

We then recognized that this idea could be abstracted to reduce the privacy cost across several problems we were already studying, including recovery in the stochastic block model under pure edge differential privacy, private sparse mean estimation, and private MaxCut. This led to the sketch-and-decode framework in \cref{sad:section}. We describe the development of its applications below.

\paragraph{Private partial recovery in the SBM}
We proposed using RIP maps to obtain a computationally efficient counterpart of the existing exponential-mechanism-based algorithm for private recovery in the SBM.
We then used Astra to draft an initial proof and simplified both the algorithm and its analysis.

\paragraph{Recovery above the Kesten--Stigum threshold.}
Following our partial recovery result for the SBM, we identified the limitations of our formulations of the exponential mechanism in achieving weak recovery for arbitrarily small privacy parameters. We used Astra agents to develop an initial proof of weak recovery above the Kesten--Stigum threshold under pure edge differential privacy for every fixed \(\varepsilon>0\).
Over the subsequent several weeks, we simplified and refined this approach and abstracted its underlying ideas into the general privacy amplification and extension lemmas presented in this paper.

\paragraph{Private MaxCut.}
We proposed combining the sum-of-squares exponential mechanism with RIP maps to obtain efficient pure edge-private algorithms for MaxCut, and suggested applying this approach to match nonprivate approximation guarantees on graphs of low threshold rank.
We used Astra to produce an initial proof draft and then simplified the construction and analysis.

\paragraph{Private sparse mean estimation.}
We proposed using RIP maps to overcome the volume obstruction encountered by existing efficient algorithms for private sparse mean estimation.
In developing a one-shot algorithm, we suggested directly controlling the \(\ell_1\) norm of the candidate mean being sketched, drawing a connection to the cone condition underlying fast-rate analyses of the Lasso. We then used both Claude and Astra to draft initial proofs under our guidance.

\paragraph{Private query release.}
We observed that Nikolov's results on private query release could potentially be recovered within our sketch-and-decode framework by exploiting a sparse representation of query answers.
We asked Astra agents to explore this connection and used them to draft initial proofs of the results presented here.

\paragraph{Formal verification.}
We used Codex and Claude Code to develop, under our guidance, Lean~4 formalizations of finite-bit versions of our main results on stochastic block models, MaxCut, and mean estimation, as well as our two general privacy lemmas. We present the formalization details in \cref{app:formal}.

\paragraph{Human verification and responsibility.} We have carefully checked all the results and their proofs in the paper, including those generated by AI tools, and we take full responsibility for their correctness.

\section*{Acknowledgements}
\phantomsection
\label{sec:acks}
\addcontentsline{toc}{section}{Acknowledgements}

We thank Jingqiu Ding for enlightening conversations and insightful discussions at many stages of this work. We also thank Pravesh Kothari and Manuel Wiedmer for helpful discussions during the early stages of this work.

\newpage
\phantomsection
\addcontentsline{toc}{section}{References}
\bibliographystyle{amsalpha}
\bibliography{refs}

\appendix

\section{Computational model and formal verification}
\label{app:formal}

In the main text, we analyze our algorithms in an idealized real-number model.
In this appendix, we specify the finite bit-complexity models behind our main theorems, explain why pure $\eps$-DP requires analyzing the output law of the implemented bit machine directly, and document our Lean~4 formalization at \url{https://github.com/sdeepaknarayanan/pure-privacy-lean/}.
For each theorem, we state what Lean verifies, list all external hypotheses, and note where the implemented machine differs from the idealized algorithm.
We also give the three paper proofs that connect the Lean statements to the main theorems, namely privacy-budget uniformity for partial recovery (\cref{app:formal:partial}), the sparse-mean record-length bound (\cref{app:formal:sparse}), and the Turing-machine equivalence of $\mathsf{PolyBit}$ (\cref{app:formal:turing}).
The paper proof of ideal score attainment for list decoding appears in \cref{app:alg:list-attainment}.
\Cref{tab:formal-summary} summarizes the formalized results.

\begin{table}[ht]
\centering
\caption{Results formally verified in Lean~4. Every listed declaration uses no axioms beyond Lean's three standard axioms (\texttt{propext}, \texttt{Classical.choice}, and \texttt{Quot.sound}).}
\label{tab:formal-summary}
\small
\setlength{\tabcolsep}{5pt}
\renewcommand{\arraystretch}{1.2}
\begin{tabular}{@{}p{.24\linewidth}p{.24\linewidth}p{.18\linewidth}p{\dimexpr.34\linewidth-6\tabcolsep\relax}@{}}
\hline
\rule{0pt}{2.4ex}\textbf{Result} & \textbf{Lean declaration} & \textbf{Model} & \textbf{External hypotheses}\rule[-1.2ex]{0pt}{0pt} \\
\hline
\rule{0pt}{2.4ex}\raggedright Privacy amplification\par (\cref{lem:privacy_amplification})
& \raggedright\texttt{PurePrivacy1694.}\par\texttt{lemma4\_1},\par\texttt{lemma4\_1\_exponential}
& \raggedright probability laws
& \raggedright none \tabularnewline[4pt]
\raggedright Privacy extension\par (\cref{lem:privacy-extension})
& \raggedright\texttt{PurePrivacy1694.}\par\texttt{lemma\_5\_1}
& \raggedright probability laws
& \raggedright none \tabularnewline[4pt]
\raggedright SBM partial recovery\par (\cref{thm:sbm-partial})
& \raggedright\texttt{PurePrivacy1694.}\par\texttt{theorem7\_1}
& \raggedright randomized bit model
& \raggedright four~\cite{grotschel1993geometric,candes2011tight,ferone2012weightedpoincare,pisier2011grothendieck} \tabularnewline[4pt]
\raggedright SBM weak recovery above~KS\par (\cref{thm:weak-recovery-ks})
& \raggedright\texttt{PurePrivacy1694.}\par\texttt{theorem8\_1\_seven}
& \raggedright randomized bit model
& \raggedright seven~\cite{mohanty2024robustrecovery,bordenave2015nonbacktracking,candes2011tight,lovasz2007geometry,grotschel1993geometric,lovasz2006volume} (two from~\cite{lovasz2007geometry}) \tabularnewline[4pt]
\raggedright Private MaxCut\par (\cref{thm:maxcut})
& \raggedright\texttt{MaxCut.theorem9\_1}
& \raggedright multitape Turing machines
& \raggedright two~\cite{ferone2012weightedpoincare,candes2011tight} \tabularnewline[4pt]
\raggedright Sparse mean estimation\par (\cref{thm:sparse-main})
& \raggedright\texttt{SparseMean.}\par\texttt{theorem10\_1\_bit}
& \raggedright multitape Turing machines
& \raggedright two~\cite{baraniuk2008simple,hopkins2023robustness}, and the probabilistic part of \cref{lem:sparse-regular} \tabularnewline[4pt]
\raggedright List-decodable mean estimation\par (\cref{thm:mainadditive,thm:mainstrong})\rule[-1.2ex]{0pt}{0pt}
& \raggedright\texttt{ListDecoding.}\par\texttt{theorem11\_6},\par\texttt{theorem11\_7}
& \raggedright multitape Turing machines
& \raggedright five~\cite{candes2011tight,tropp2012user,gross2010note,ghazi2020differentially,hopkins2023robustness} \tabularnewline
\hline
\end{tabular}
\end{table}

With these, every main theorem of the paper has a formal counterpart.
The theorem for sparse mean estimation differs from the others in one respect: one of its hypotheses is not a result from the literature, but the probabilistic part of our own \cref{lem:sparse-regular} (\cref{app:formal:sparse}).

\subsection{The computational model}
\label{app:formal:model}

\paragraph{Two models and why pure privacy is brittle.}
In the main text, we use an idealized real-number model with exact arithmetic, exact convex and eigenvector solvers, and exact continuous sampling.
Our formal theorems instead interpret polynomial time in the standard randomized bit model.
A single deterministic machine reads an encoded input and a tape of independent fair coins, and halts within polynomially many bit operations and fair coins on \emph{every} input and \emph{every} coin sequence.
Small numerical errors barely affect utility, but they can destroy pure $\eps$-DP.
If an implemented law $P_D$ lies within total variation distance $\tau$ of an $\eps$-DP law $\overline P_D$, an additive error of $\tau$ breaks the multiplicative $e^\eps$ ratio on events of probability much smaller than $\tau$.
We therefore prove pure $\eps$-DP for the \emph{exact} unconditioned output distribution of the bit machine (induced by uniform fair coins) on every input, with no conditioning on events such as sketch RIP or numerical accuracy.
For our finite-grid mechanisms (partial recovery, MaxCut, sparse mean, and list decoding), we prove multiplicative pointwise bounds directly for the implemented finite laws.
For weak recovery on $n$-vertex graphs, we bound the total variation simulation error on canonical labels by $2^{-30n}$ and absorb this error into an exact $29n$-bit uniform repair branch.

\paragraph{The formal bit models.}
Our formalization is split across two Lean~4 packages.
In \texttt{sbm} (the two SBM theorems), we define $\mathsf{PolyBit}$ as the class of string maps generated from six linear-time base operations and closed under pairing, composition, branching, and polynomially bounded iteration.
A randomized algorithm in $\mathsf{RandAlg}$ applies a $\mathsf{PolyBit}$ map to an input $w$ paired with $b(|w|)$ independent fair bits for a polynomial $b$.
We prove in \cref{app:formal:turing} that $\mathsf{PolyBit}$ and $\mathsf{RandAlg}$ coincide with deterministic and fair-coin polynomial-time multitape Turing machines (\cref{app:lem:polybit-tm,app:cor:randalg-tm}).
We leave this equivalence outside Lean because Mathlib does not yet formalize Turing-machine composition.
In \texttt{sos} (MaxCut, sparse mean, and list decoding), we work directly with deterministic multitape Turing machines from CSLib paired with fair coin strings of prescribed polynomial length.
The abstract \texttt{RunsWithin} predicate in \texttt{sos} bounds this prescribed coin length polynomially without requiring inside the predicate that the coin-count function itself be efficiently computable.
In all three concrete constructions, however, each stage slices its own coin prefix of efficiently computable length directly from the input (using explicit polynomial formulas in MaxCut and list decoding, and the computable coin-count routine assumed in \texttt{HKMNPure} for sparse mean) and ignores all trailing bits of the coin string.
Replacing the prescribed coin count by any efficiently computable polynomial upper bound, or reading bits on demand from an infinite fair-coin tape, therefore leaves the output distribution unchanged.
In both packages, we verify exact distributional equality between the bit machine and the analyzed law, enforce worst-case bit-time and coin bounds in each statement, and pass every external result as an explicit parameter.
Where an external result is stated in real arithmetic in the literature, we explicitly flag its assumed bit-model counterpart.
Each formal statement matches the quantifier order of the corresponding main theorem, except in \cref{app:formal:partial}, where Lean fixes $\eps$ per machine and our paper proof extends the bound uniformly across $\eps$.

\subsection{Privacy amplification and privacy extension}
\label{app:formal:lemmas}

We formalize both general privacy tools for probability laws with no external hypotheses.
The declarations \texttt{lemma4\_1} and \texttt{lemma4\_1\_exponential} prove \cref{lem:privacy_amplification} and its $\beta = e^{-bn}$ consequence for arbitrary dataset spaces and adjacency relations, and \texttt{lemma\_5\_1} proves \cref{lem:privacy-extension} together with its total variation bound \eqref{eq:privacy-extension-utility}.
Our formal proof of \cref{thm:weak-recovery-ks} reuses the privacy-extension construction from \texttt{PrivacyExtension.lean} together with our formalization of the smoothing utility bound (\cref{amp:lem:utility-sigma}) underlying \texttt{lemma4\_1}.

\subsection{Private partial recovery}
\label{app:formal:partial}

Our Lean theorem \texttt{theorem7\_1} formalizes \cref{thm:sbm-partial} in $\mathsf{RandAlg}$ for each fixed privacy budget $\eps > 0$.
There is an absolute constant $C>0$ such that, for every $\eps>0$, a single machine $A\in\mathsf{RandAlg}$ handles all accuracies $\alpha\in(0,1/2)$ and all graphs on $n \ge 2$ vertices.
The machine reads the encoded graph (unary $n$, separator, and $n^2$ adjacency bits) paired with the unary accuracy word $1^m$, where $m$ is the unique power of two satisfying $\alpha/4<1/m\le\alpha/2$.
Because $m < 4/\alpha$, the machine's worst-case bit-time and coin bounds are jointly polynomial in $n$ and $1/\alpha$ for fixed $\eps$, without access to $d$, $\gamma$, or the community sizes.
On every graph with $n \ge 2$ and every prescribed coin tape, $A$ outputs $n$ bits, and its output distribution over uniform fair coins satisfies pure edge $\eps$-DP.
Whenever $d>0$, $\gamma\in(0,1]$, $d(1+\gamma)\le n$ (so every edge probability lies in $[0,1]$), and \cref{sha:eq:partial-conditions} holds, $A$ achieves misclassification error at most $\alpha$ with probability at least $1-10e^{-n}$ for every planted labeling $x\in\signs^n$.

\paragraph{Implementation differences and hypotheses.}
The bit machine uses power-of-two working parameters $\eps_0 \in (\eps/4, \eps/2]$ and $\alpha_0 = 1/m$, and implements the private edge-count and optimum releases of \cref{sha:sec:unknown-degree} via exact power-of-two ticket tables.
It draws an unnormalized integer sign sketch $T = \sqrt{p}\,\scrA$ of dimension $p = C_0 n$ (\eqref{sha:eq:known-parameters}, with absolute constant $C_0$).
Let $\cK = \{X \succeq 0 : X_{ii} = 1\}$ be the elliptope and let $\bar A = M/\binom{n}{2}$ be the observed edge density.
On the box $[-n^3, n^3]^p$, the machine replaces the hard-tolerance score with the concave Lipschitz penalty $\max_{X\in\cK}\bigl\{\sum_{i<j}(A_{ij}-\bar A)X_{ij}-\Lambda(\|T(X)-w\|_2/\sqrt p - 1/2)_+\bigr\}$ for $w \in [-n^3, n^3]^p$ and $\Lambda = 128(C_0+1)n/\eps_0$.
It samples $w$ with a lazy nearest-neighbor grid walk at inverse temperature $\lambda = \eps_0/8$ using dyadic transition tickets, repairs the decoded elliptope matrix to exact feasibility, and rounds with rational power iteration.
We prove pure $\eps$-DP directly for these implemented finite laws on every graph and sign realization.

The theorem assumes four explicit hypotheses, namely the bit-model weak-optimization reduction \texttt{GLSWeakOptimization} (\cite[Corollary~(4.2.7)]{grotschel1993geometric}, shared with \cref{app:formal:ks}), \texttt{RandomSignRIP} (\cite[Theorem~2.3]{candes2011tight}, used at rank~$4$), \texttt{WeightedPoincare} (\cite[Theorem~1.1]{ferone2012weightedpoincare} for $p=2$, used for the grid-walk spectral gap), and \texttt{RealGrothendieck} (\cite[Theorem~1.1 and (4.1)]{pisier2011grothendieck}, used for the uniform noise bound).
We prove everything else in Lean, including the Dirichlet gap, finite-law privacy, feasible SDP repair, rational spectral rounding, and exact distributional equality with the bit machine.
We do not formalize the elliptope lower bounds of \cref{sha:sec:elliptope-lower-bounds}.

\paragraph{Uniformity in the privacy budget (paper proof).}
While \texttt{theorem7\_1} fixes $\eps$, a single machine suffices for all $\eps>0$ by taking the power-of-two budget $\eps_0\in(\bar\eps/4,\bar\eps/2]$ as an additional input, where $\bar\eps=\min\{\eps,1\}$ (so the encoding length of $\eps_0$ is $O(L)$).
Capping the budget at $1$ preserves \cref{sha:eq:partial-conditions} since $\gamma d\ge\gamma^2d\ge C/\alpha^4$.
Let $L=1+\log(1/\bar\eps)$. Each scalar release uses $O(n^2+L)$ fair bits.
The grid mesh is independent of $\eps_0$, and with $\lambda=\eps_0/8$ and $\Lambda=128(C_0+1)n/\eps_0$, the log-weight oscillation due to the score is at most $2\lambda\Lambda n^3=32(C_0+1)n^4$.
For pointwise log error $\omega=\min\{\eps_0/32,1/1000\}$, the walk length and the bit precision of the transition probabilities and SDP queries are polynomial in $n$ and $\log(1/\omega)=O(L)$.
On every graph and every tape, the running time and coin count are therefore bounded by a single polynomial in $n$, $1/\alpha$, and $L$, as claimed in \cref{thm:sbm-partial}.

\subsection{Weak recovery above the Kesten--Stigum threshold}
\label{app:formal:ks}

\paragraph{Numerical certification, cached sampling, and privacy repair.}
In the bit model, we compute the walk-filtered Bethe--Hessian matrix $Q_G$ (\cref{eff:lem:graph-event}) in rational arithmetic.
We then call \texttt{GLSWeakOptimization} with rational weak separation to obtain one-sided certified lower optima $\ell_V$ and $\ell_W$ within $\min\{\Delta/n, h/4\}$ of the two SDP values $V_G$ and $\max_{X\in\cK, X\preceq(1-\nu)I} s_G(X)$ of \cref{eff:sec:certified-sampler}, where $\Delta/n$ bounds each optimum's edge sensitivity and $h > 0$ is the public gap threshold.
From these lower optima, we define the sensitivity-$1$ numerical depth $t_G = \tfrac{n}{4\Delta}(\ell_V - \ell_W - h - \Delta/n)_+$.
On the certified branch, a lazy Metropolis ball walk estimates $\log J^+_{G,\scrA}$ via \texttt{LVVolume} on the first visit to each grid key and caches that value for all later visits.
On the reference branch, we draw bounded Gaussian proposals and round them coordinatewise into canonical labels.
We couple the finite proposals and extension coin to obtain a canonical-label law within total variation distance $\tau = 2^{-30n}$ of the $\bar\eps$-DP comparison law ($2\bar\eps \le \eps$).
Finally, the machine flips an exact $29n$-bit repair coin with probability $u = 2q_0\,2^{-29n}$ for a positive integer $q_0 \ge 2/\bar\eps$ (with $u \le 1$ for $n \ge n_0$).
On the repair branch, the machine draws a uniform canonical labeling using $n-1$ fair bits, which absorbs the entire additive error $(1-u)(1+e^{\bar\eps})\tau$ and gives pure $\eps$-DP on all $2^{n-1}$ canonical outputs.

\paragraph{What Lean proves.}
The formal predicate \texttt{WeakRecoveryAboveKS}$(d,\gamma,\eps)$ asserts the existence of a single algorithm $A \in \mathsf{RandAlg}$, constants $c_0, c_1 > 0$, and an integer $n_0 \ge d(1 + \gamma)$ such that:
\begin{enumerate}
  \item on every $n$-vertex graph and every random tape, $A$ outputs exactly $n$ bits;
  \item for every $n$, the output label distribution of $A$ satisfies pure $\eps$-DP under edge adjacency on every event; and
  \item for every even $n \ge n_0$ and every fixed balanced labeling $x \in \{\pm 1\}^n$, the output achieves absolute overlap at least $c_0$ with $x$ except with probability at most $e^{-c_1 n}$ over $G \sim \operatorname{SBM}(d, \gamma, x)$ and the random tape.
\end{enumerate}
This matches \cref{thm:weak-recovery-ks}, with polynomial running time interpreted as $A \in \mathsf{RandAlg}$ and with the same quantifier order: we fix the algorithm and constants before $n$, the graph, and the planted labeling, making no uniformity claim as $d\gamma^2 \downarrow 1$ or $\eps \downarrow 0$.

Our Lean theorem \texttt{theorem8\_1\_seven} proves \texttt{WeakRecoveryAboveKS}$(d, \gamma, \eps)$ for all $\eps > 0$, $\gamma \in (0, 1)$, and $d\gamma^2 > 1$, conditional on the following seven explicit hypotheses.
\begin{itemize}
  \item \texttt{WalkWitness} asserts that for some fixed integers $B, \ell \ge 1$, parameter $t \in (1 / (d\gamma), 1 / \sqrt d)$, and constant $\alpha_{\mathrm w} > 0$, independent uniform planted signs $\sigma \in \{\pm 1\}^n$ satisfy $\sigma^\top W_G H_G W_G \sigma \ge \alpha_{\mathrm w} n$ with probability tending to one as $n \to \infty$. On paper, we derive this guarantee in \cref{bhc:lem:published} from the untruncated witness of~\cite[Lemma~5.11]{mohanty2024robustrecovery} together with our self-contained truncation bound in \cref{bhc:lem:truncation}.
  \item \texttt{BetheHessianInertia} (\cite[Theorem~4]{bordenave2015nonbacktracking} and \cite[Lemma~5.4]{mohanty2024robustrecovery}): for every $t$ in the same interval, with probability tending to one as $n \to \infty$, the untruncated Bethe--Hessian has at most two negative eigenvalues.
  \item \texttt{RandomSignRIP} (\cite[Theorem~2.3]{candes2011tight}): once $m \ge Cn$, the random sign map satisfies RIP at rank~$2$ except with probability $e^{-cn}$.
  \item \texttt{PrekopaMarginal} and \texttt{LV07Isoperimetry} (\cite[Theorems~5.1 and~2.5]{lovasz2007geometry}): marginals of log-concave functions remain log-concave, and log-concave densities satisfy the stated isoperimetric inequality.
  \item \texttt{GLSWeakOptimization} (\cite[Corollary~(4.2.7)]{grotschel1993geometric}): weak optimization over a circumscribed convex body reduces to weak separation in polynomial bit-time.
  \item \texttt{LVVolume} (\cite[Theorem~1.1]{lovasz2006volume}): the volume of a convex body given by a weak membership oracle can be estimated to arbitrary relative error and confidence using worst-case polynomially many bit operations and fair coins.
\end{itemize}
Because the last two hypotheses are algorithmic, we state them directly in the bit model using the standard translation from their source oracle models, recorded explicitly in the Lean statements.
We prove everything built on top of these seven hypotheses in full inside Lean.
On the mathematical side, this includes the deterministic bounds on the truncated matrices in \cref{bhc:lem:local}, the passage from the untruncated positive-eigenvalue bound to the truncated matrix $H_G$, the choice of a rational parameter $t$, and the coupling from uniformly random labels to fixed balanced labelings.
For the ball walk, we prove an $s$-conductance mixing estimate directly in Lean for lazy walks with an atom-free stationary law and $0 < s \le 1/4$, which holds from arbitrary starting distributions and avoids the warm-start bound of~\cite[Corollary~1.5]{lovasz1993random}.
We identify the law of the finite tape computation, including the certificate, integral estimates, cache, and repair coin, with the law analyzed in the privacy and recovery proofs.

We do not formalize the quadratic-sampling impossibility of \cref{ks:sec:quadratic-failure}.
Likewise, the standalone constant-privacy algorithm of \cref{sec:ks-constant-privacy} does not sit on the formal path: our Lean development instead obtains the constant-privacy statement (\texttt{theorem8\_2}) by instantiating \cref{thm:weak-recovery-ks} at $\eps = 1$, while formalizing all shared ingredients from \cref{sec:ks-constant-privacy} that \cref{sec:sbm-ks-efficient} reuses (namely the SDP geometry, the objective-gap argument, and the sparse concentration inequality).

\subsection{Private MaxCut}
\label{app:formal:maxcut}

Our Lean theorem \texttt{MaxCut.theorem9\_1} formalizes \cref{thm:maxcut} directly on deterministic multitape Turing machines (without relying on \cref{app:formal:turing}).
We express the condition $\eps(2m/n) \ge Cr/\eta^3$ through a lower bound $d_0$ on the average degree.
There exist absolute constants $C, c > 0$ such that, for all $d_0 > 0$, $0 < \eta < 1/10$, $0 < \tau \le \eta/16$, integers $r \ge 2$, and $\eps \ge Cr/(\eta^3 d_0)$, there exist a constant $K > 0$ and a multitape machine computing a map $A$ on encoded graphs $x$ ($n$ in binary followed by $n^2$ adjacency bits, so $|x| \ge n^2$) and coin strings of prescribed length.
The machine uses at most $K(|x|+1)^{\lceil cr/\eta^2\rceil}$ steps, tape cells, and fair coins.
For every $n \ge 2$, $A$ outputs $n$ bits, satisfies pure edge $\eps$-DP on all $n$-vertex graphs, and returns a cut of value at least $\OPT(G) - \eta m$ with probability at least $0.99$ whenever $G$ has $m$ edges, average degree $2m/n \ge d_0$, and $r_\tau(G) \le r$.

\paragraph{Implementation differences and hypotheses.}
The formalized machine implements the five stages of \cref{mc:algorithm} in rational arithmetic with exact dyadic draws.
The degree-release stage draws private integer degrees $z_i \in \{0,\dots,n-1\}$ using rational exponential weights and sets $b_i = \lfloor q\sqrt{z_i}\rfloor/q$ for a public integer denominator $q$, while the sketch uses a perfect-square dimension $k$ so that the sign-map entries $\pm 1/\sqrt{k}$ are rational.
In the sketch-sampling stage, we replace the $\ell_2$ penalty in \eqref{mc:penalized-score} with a squared residual penalty $l_p^2\norm{\cdot}_2^2$ (for $l_p = \lceil 180r/\eta \rceil$) on $[-n^3,n^3]^k$ at relaxation degree $6 + 2s_{\mathrm{deg}}$, where $s_{\mathrm{deg}}$ is the smallest power of two at least $225r/\eta^2$, and sample the sketch with a finite-grid Metropolis walk.
To finish, we mix the decoded pseudomoments with uniform-cut moments to restore exact feasibility, run $16$ propagation-rounding trials, and select the final cut using a dyadic ticket table.

The theorem assumes two external hypotheses shared with \texttt{theorem7\_1}, namely \texttt{WeightedPoincare} (\cite[Theorem~1.1]{ferone2012weightedpoincare}) and \texttt{RandomSignRIP} (\cite[Theorem~2.3]{candes2011tight}; \cref{fact:rademacherrip}).
Rather than assuming a sum-of-squares solver as a hypothesis, we use the Lean-verified solver for quadratic sum-of-squares programs of~\cite{buhai2026soslean}, together with its polynomial-time multitape Turing machine.

\subsection{Private sparse mean estimation}
\label{app:formal:sparse}

\paragraph{What Lean proves.}
Our Lean theorem \texttt{SparseMean.theorem10\_1\_bit} proves the predicate \texttt{SparseMean.Bit.Theorem10\_1}, which asserts that there are absolute constants $C, c > 0$, an algorithm $A$, which maps an encoded input and a string of coins to a list of rational numbers, a coin count, and constants $K$ and $D$ with the following properties.
The input consists of $k$ and $d$ in binary, rational parameters $R$, $\eps$, $\alpha$, and $\beta$, an integer $\ell_0 \ge 0$, and $n$ records.
A record is a list of signed integers $z$, representing coordinates $z2^{-\ell_0}$ with $\ell_0$ fractional binary digits as specified in \cref{def:formal-sparse-record-map} below.
\begin{enumerate}
  \item One deterministic multitape Turing machine computes $A$ within $K(|x|+1)^{D}$ steps and tape cells on every encoded input $x$ and every coin string of the prescribed length, and the coin count satisfies the same bound.
  \item For all $1 \le k \le d$ with $d \ge 2$, $\eps \in (0,1]$, $\beta \in (0,1/10)$, $\alpha \in (0,c]$, and $R \ge 2$, and for all $n$ and $\ell_0$, the output distribution of $A$ satisfies pure $\eps$-DP under replacement of one record on all data sets of $n$ records with $d$ integer coordinates.
  \item For such parameters, suppose that $n$ satisfies \eqref{eqn:sparse-samples} with the constant $C$, and let $\mu^* \in \R^d$ be $k$-sparse with $\norm{\mu^*}_2 \le R$.
  Then there is a set of probability at least $1 - \beta/2$ under $\cN(\mu^*, I_d)^{\otimes n}$ such that the following holds for all samples $X_1^*, \dots, X_n^*$ in this set and every $\eta$-corruption $\cX$ of them with $\eta \le c\alpha/\sqrt{\log(1/\alpha)}$.
  On the records of $\cX$ (\cref{def:formal-sparse-record-map}), the output $\widehat{\mu}$ of $A$ satisfies $\norm{\widehat{\mu} - \mu^*}_2 \le \alpha$ with probability at least $1 - \beta/2$ over the coins.
\end{enumerate}
This is \cref{thm:sparse-main} for the algorithm that first applies the record map and then runs $A$.
We fix the constants $K$ and $D$ before all parameters, so the first item gives a polynomial bound in the encoded input length on every input, whether or not $n$ satisfies \eqref{eqn:sparse-samples}.
For the records of real points, the \hyperref[app:sparse-record-length]{record-length proof below} bounds the encoded input length by a polynomial in $n, d$ and the bit lengths of $R, \eps, \alpha, \beta$ under \eqref{eqn:sparse-samples}.
As for \cref{thm:maxcut}, the statement is phrased directly on multitape Turing machines, and the resource bound is required on coin strings of exactly the prescribed length.

In the third item, we apply the record map of \cref{def:formal-sparse-record-map}, whose mesh $2^{-\ell_0}$ is determined by $k$ and the rational approximation $\widehat{\eta} \in [\eta, 2\eta]$ computed from $\alpha$ (where $\eta = c\alpha/\sqrt{\log(1/\alpha)}$).
The machine reads $\ell_0$ from its input without receiving $\bar R$, and the utility guarantee holds for every admissible rational $\bar R$.
Privacy in the second item holds for every $\ell_0$ and for all integer records, not only for those in the image of the record map.
Since the record map acts on each point separately, the composition is $\eps$-DP on all data sets of $n$ points in $\R^d$ (\texttt{dp\_records}).
In the third item, the corruption may depend on the uncorrupted samples, but not on the coins of the algorithm, which include the signs of the sketch $\scrA$.

A second Lean theorem, \texttt{SparseMean.theorem10\_1\_bit\_publicSketch}, also allows the corruption to depend on the sketch, which \cref{alg:sparse} publishes.
It has the same hypotheses, the same sample-size condition, and the same first item, and its proof constructs the same algorithm $A$.
The coin string of $A$ starts with the signs of the sketch, and their number is a function of the parameters, $\ell_0$, and $n$.
The theorem states that, for every fixed value of these coins, the output distribution of $A$ over its remaining coins satisfies pure $\eps$-DP on the data sets of the second item.
For utility, it gives a set of sketch coins of probability at least $1 - \beta/8$, which does not depend on $\mu^*$, and a set of samples of probability at least $1 - \beta/2$, which does not depend on the sketch.
For all sketch coins and all samples in these sets, and for every $\eta$-corruption $\cX$ of the samples as in the third item, the output on the records of $\cX$ satisfies $\norm{\widehat{\mu} - \mu^*}_2 \le \alpha$ with probability at least $1 - \beta/4$ over the remaining coins.
Thus, the corruption may depend on both the uncorrupted samples and the sketch, and the total failure probability is at most $7\beta/8$.

Separately, the Lean theorem \texttt{SparseMean.theorem10\_1} proves the privacy and utility claims of \cref{thm:sparse-main} for \cref{alg:sparse} itself, in exact real arithmetic and without the running time.
Its hypotheses are \cref{fact:sparse-rip,lem:sparse-regular}, and its utility statement also covers corruptions that depend on the sketch.

\paragraph{The hypotheses.}
Our theorem \texttt{SparseMean.theorem10\_1\_bit} is conditional on three explicit hypotheses.
\begin{itemize}
  \item \texttt{SparseRIP} (\cite[Theorem~5.2]{baraniuk2008simple}; \cref{fact:sparse-rip}), which we use for the random-sign sketch.
  \item \texttt{GaussianCore}, the probabilistic part of \cref{lem:sparse-regular}.
  It states that, under the sample-size condition of that lemma, with probability at least $1 - \beta$ the samples satisfy conditions~1 to~3 of \cref{def:sparse-regular}, and there is a symmetric matrix $Z$ with $\norm{Z}_{\max} \le s/k$ and $K \preceq (1+s)I_d + Z$, in the notation of \cref{sec:sparse-regular}.
  This is \cref{lem:sparse-regular-basic} together with the first part of our proof of \cref{lem:sparse-regular}, up to and including the minimax step.
  Unlike our other hypotheses, \texttt{GaussianCore} is not a published result in this form; our paper proof uses Gaussian concentration and the minimax theorem, which Lean does not check.
  Given \texttt{GaussianCore}, Lean proves the rest of \cref{lem:sparse-regular} by constructing the degree-$4$ certificate \eqref{eqn:sparse-cert} from $Z$ and bounding its coefficients.
  \item \texttt{HKMNPure} (\cite[Theorem~4.1 and Lemma~4.7]{hopkins2023robustness}). This hypothesis states a bit-model counterpart of the real-arithmetic private grid sampler of~\cite{hopkins2023robustness}, which we assume explicitly rather than deriving from the source.
  Consider any score family $\sigma(\theta,\cY)$ on $\Theta = \rho\B_D \subseteq \R^D$ with range $[0,B]$, sensitivity~$1$, quasi-convexity, a polynomial-time approximate evaluator, and a polynomial-time routine that finds a radius-$r$ ball inside $\Theta$ whose scores lie within $1$ of the minimum, where $0<\eps<1/2$, $0<r<1<\rho$, and all resource bounds depend on the bit lengths of the encoded inputs and queries.
  Under these assumptions, \texttt{HKMNPure} gives an absolute constant $C_p > 0$ and a multitape machine with a computable polynomial coin count, supported on $a\Z^D \cap \Theta$ for a public mesh $2D^3 a \le r$, whose atom probabilities lie within $e^{\pm C_p \eps}$ of the normalized Gibbs weights proportional to $e^{-\eps\sigma(\theta,\cY)}$.
\end{itemize}
Using the verified sum-of-squares solver of \cref{app:formal:maxcut}, we prove all remaining ingredients in Lean, including \cref{lem:sparse-sound}, stability of resilience and degree-$4$ certificates under rounding, basis-pursuit recovery (\cref{fact:sparse-bp}), and exponential-mechanism accuracy (\cref{fact:sparse-em}) on the grid.
In our rational-arithmetic implementation, the machine checks public parameter ranges and replaces any row having a coordinate above a public cutoff by the zero vector.
We then define a degree-$8$ approximate-SoS score whose relative solver slack grows geometrically in the real threshold $T \in [0, n]$, which preserves sensitivity~$1$ under row replacement.
The machine evaluates both the score and the radius profile by binary search with the verified solver, selects the coarse and fine $\ell_1$-radii with fixed-length dyadic draws, calls \texttt{HKMNPure}, and decodes with a bounded degree-$2$ basis-pursuit program.

\begin{definition}[Record map for sparse mean estimation]\label{def:formal-sparse-record-map}
Let $\eta=c\alpha/\sqrt{\log(1/\alpha)}$ and let $\widehat\eta\in[\eta,2\eta]$ be the public rational approximation used by the machine. Let $\ell_0$ be the least nonnegative integer with $2^{-\ell_0}\le \widehat\eta/(20k)$, and choose any rational $\bar R\in[H,H+1]$, where $H=R+2\sqrt d+\sqrt{2\log(8n/\beta)}$. For $x\in\R^d$, the encoded integer vector is
\[
 z(x)_j=
 \begin{cases}
  \lfloor2^{\ell_0}x_j\rfloor, & \|x\|_\infty\le\bar R,\\
  0, & \|x\|_\infty>\bar R,
 \end{cases}
 \qquad \pi(x)=2^{-\ell_0}z(x).
\]
\end{definition}

\phantomsection\label{app:sparse-record-length}
\paragraph{Length of the records (paper proof).}
Each recorded coordinate has magnitude at most $\bar R+1$ after scaling back, so its signed framed encoding uses $O(1+\ell_0+\log_2(2+\bar R))$ bits.
Because the record encoder applies a fixed number of nested framings (each mapping a word of length $b$ to length $2b+1$), encoding all $n$ rows costs $O(nd(1+\ell_0+\log_2(2+\bar R)))$ bits, while $k$, $d$, and $\ell_0$ add $O(\log d + \log(\ell_0+1))$ bits.
Under \eqref{eqn:sparse-samples} (taking $C \ge 1$ and $c < 1$ without loss of generality), we have $\alpha\ge n^{-1/2}$ and $\log R,\log(1/\beta)=O(n)$.
Since $\sqrt{\log(1/\alpha)}\le 1/\alpha$, we get $\widehat\eta\ge c\alpha^2\ge c/n$, so $\ell_0\le\lceil\log_2(20kn/c)\rceil$ and $\log_2(2+\bar R)=O(n+\log(d+1))$.
The encoded input length is therefore polynomial in $n$, $d$, and the bit lengths of the rational parameters $R,\eps,\alpha,\beta$.
To match the running-time claim of \cref{thm:sparse-main} (polynomial in $n$, $d$, $1/\eps$, and $\log(R/\alpha)$) even when the input rationals have long binary representations, we first round the public parameters to power-of-two working surrogates, namely $R' = 2^{\lceil\log_2 R\rceil} \in [R, 2R]$, $\eps' = 2^{\lfloor\log_2 \eps\rfloor} \in (\eps/2, \eps]$, $\alpha' = 2^{\lfloor\log_2 \alpha\rfloor} \in (\alpha/2, \alpha]$, and $\beta' = 2^{\lfloor\log_2 \beta\rfloor} \in (\beta/2, \beta]$.
These surrogates remain in the valid parameter domain, preserve pure $\eps$-DP (since $\eps' \le \eps$), preserve $\norm{\mu^*}_2 \le R'$ and accuracy $\alpha' \le \alpha$ at failure probability at most $\beta' \le \beta$, and affect \eqref{eqn:sparse-samples} and the corruption bound $c\alpha/\sqrt{\log(1/\alpha)}$ only through their absolute constants.
Each surrogate has binary encoding length $O(1 + \log R)$, $O(1 + \log(1/\eps))$, $O(1 + \log(1/\alpha))$, or $O(1 + \log(1/\beta)) = O(n)$ (using \eqref{eqn:sparse-samples} for the last bound).
Running Lean's machine on these power-of-two surrogates and the rounded records therefore takes time polynomial in $n$, $d$, $1/\eps$, and $\log(R/\alpha)$.

\subsection{Private list-decodable mean estimation}
\label{app:formal:listdecoding}

\paragraph{What Lean proves.}
Our Lean theorems \texttt{theorem11\_6} and \texttt{theorem11\_7} (in the namespace \texttt{ListDecoding}) prove bit-model versions of \cref{thm:mainadditive,thm:mainstrong} for rational inputs, subject to the three qualifications noted right below (in particular, a weaker subsample exponent for even $t \ge 4$).
Each asserts that there are an absolute constant $C > 0$ and a single algorithm $A$, which maps an encoded input and a string of coins to a list of rational vectors, with the following properties.
The input consists of the dimension $d$, the contamination model, an even integer $t \ge 2$, rational parameters $\alpha, \eps \in (0,1]$, $\beta \in (0,1/2]$, and $R \ge 2$, and a dataset of $n$ records in $\mathbb{Q}^d$ such that $\alpha n$ is an integer.
\begin{enumerate}
  \item One deterministic multitape Turing machine computes $A$ on every such input and every coin string of the prescribed length.
  Its number of steps, its number of tape cells, and the number of coins are at most $K(n + d^t + 1)^{ct}(\ell+1)^b(\lceil 1/\beta\rceil + 1)^b$ for absolute constants $K, c, b$, where $\ell$ is the bit length of the encoded input.
  \item For all $n, d \ge 1$ and all such parameters, the output distribution of $A$ satisfies pure $\eps$-DP under replacement of one record on all datasets in $(\mathbb{Q}^d)^n$, and every output is a list of at most $324/\alpha$ vectors in $\mathbb{Q}^d$.
  \item Suppose that the dataset satisfies \cref{assump:moments} in the additive model, or \cref{assump:strong} in the strong model, with a vector $\mu^* \in \R^d$ such that $\norm{\mu^*}_2 \le R$, and that
  \[
    n \ge \frac{C(t+1)^2\log R\cdot\Lambda^2}{\eps}\Bigl(d\,\alpha^{-7+4/t} + B_t(\alpha)\Bigr),
  \]
  where $\Lambda = 1 + \log 2 + \log(1+\log R) + \log(1/\alpha) + \log(1/\eps) + \log(1/\beta)$, $B_2(\alpha) = 70^2\alpha^{-5}$, and $B_t(\alpha) = 70^{t+1}\alpha^{-2t-3+2/t}$ for $t \ge 4$.
  Then, with probability at least $1-\beta$, the output list contains a vector within distance $258\sqrt{t}\,\alpha^{-1/t}$ of $\mu^*$ in the additive model, and within distance $364\sqrt{t}\,\alpha^{-2/t}$ in the strong model.
\end{enumerate}
These theorems formalize \cref{thm:mainadditive,thm:mainstrong} with explicit constants, subject to three differences.
The machine reads rational records and rational public parameters, and its time bound includes the displayed polynomial factor in their encoding length $\ell$.
In addition, for even $t \ge 4$, the Lean formalization uses the matrix-Hoeffding subsample bound $r^t$ (giving $B_t(\alpha) = 70^{t+1}\alpha^{-2t-3+2/t}$, which at $t = 4$ scales as $\alpha^{-21/2}$) rather than the sharper matrix-Bernstein bound $r^{t/2}$ (improving the exponent to $\alpha^{-(t+4-2/t)}$, or $\alpha^{-15/2}$ at $t = 4$) proved in \cref{sec:aggregation-proofs}.
The same program $A$ and the same constant $C$ work for both contamination models.
As for \cref{thm:maxcut}, the statement is phrased directly on multitape Turing machines, and the resource bound is required on coin strings of exactly the prescribed length.

For the precise theorem \texttt{theorem11\_58} (\cref{thm:mainprecise}), the input allows $R \ge 1$ and includes a block count $T$ with $T\mid n$ and $1\le T\le\alpha n/4$. For every valid shape the mechanism satisfies pure $\eps$-DP and returns at most $162/\alpha$ vectors.
For an absolute constant $C > 0$, whenever
\begin{equation}\label{app:eq:list-subspace-size}
  n \ge \frac{32768}{\eps\alpha^3}\!\left(p\log\frac{2R^2+\eta}{\eta}+\log\frac{12}{\beta}+\log\frac{32768}{\eps\alpha^2}\right),
  \quad
  T \ge \frac{Cr}{\eps\alpha^2}\log\frac{2ndR}{\alpha\beta},
  \quad
  \frac{n}{T} \ge \frac{C D_t^{\mathrm{Lean}}(r)}{\alpha}\log\frac{3n}{\beta},
\end{equation}
the machine obeys the same polynomial resource bound as above; moreover, if the dataset satisfies \cref{assump:moments} (additive) or \cref{assump:strong} (strong) for a vector $\mu^* \in \R^d$ with $\norm{\mu^*}_2 \le R$, then with probability at least $1-\beta$ the output list contains a vector within distance $91\sqrt t\,\alpha^{-1/t}$ (additive) or $91\sqrt t\,\alpha^{-2/t}$ (strong) of $\mu^*$.
Here the Lean formalization instantiates the absolute constants of \cref{thm:privatesubspace,thm:privatesubspacestrong,thm:mainprecise} explicitly. Specifically, $r = \lceil 12\alpha^{-2+2/t}\rceil$ (additive) or $\lceil 17\alpha^{-2+2/t}\rceil$ (strong) is the subspace rank, $p$ is the least perfect square satisfying the rank-$O(\alpha^{-4+4/t})$ RIP requirement, $\eta$ is the largest power of two at most $\min\{t\alpha^{1-2j/t}/6, R^2\}$ ($j=1$ additive, $j=2$ strong), and $D_2^{\mathrm{Lean}}(r)=r$ and $D_t^{\mathrm{Lean}}(r)=r^t$ for even $t\ge 4$ (using the matrix-Hoeffding bound rather than the sharpened $r^{t/2}$ bound of \cref{lem:certifiedsubsamples}).
The algorithm of \texttt{theorem11\_6} and \texttt{theorem11\_7} calls the same program after the public reduction of \cref{sec:aggregation-proofs}, which chooses $T$ and rescales the data.
The finite implementation uses the block logarithm $\log(xnd)$ with $x=2R/(\alpha\beta)$. The sample bound implies $d\le n$, so $\log(xnd)\le 2\log(xn)$. It therefore suffices to verify the block-count inequality for every $n$ above the cutoff obtained by setting $d=1$, with twice the absolute coefficient.

\paragraph{The hypotheses.}
The three theorems are conditional on five explicit hypotheses.
Two of them are mathematical:
\begin{itemize}
  \item \texttt{RandomSignRIP} (\cite[Theorem~2.3]{candes2011tight}; \cref{fact:rademacherrip}), also used by \texttt{theorem7\_1} and \texttt{MaxCut.theorem9\_1}.
  \item \texttt{MatrixSamplingWithoutReplacement} (\cite[Theorems~1.3 and~1.4]{tropp2012user} with \cite{gross2010note}; \cref{fact:matrixconcentration}): the matrix Hoeffding and Bernstein inequalities for a uniformly random subset of fixed size.
\end{itemize}
The other three are algorithmic:
\begin{itemize}
  \item \texttt{PrivateDensestBall} (\cite[Theorem~62]{ghazi2020differentially}; \cref{fact:densestball}). For every fixed $\gamma \in (0,1)$, there exist constants $K, D > 0$ and a multitape Turing machine with fair coins that solves DensestBall on arbitrary finite rational multisets in $\B_q$ (including the empty multiset) for $\eps \in (0,1]$ and failure probability $\beta \in (0,1)$.
  On inputs of encoded length $\ell$, the machine's time, space, and coin counts are bounded by $K(\ell + q + 1)^D(\lceil 1/\beta\rceil + 1)^D$.
  This bound includes the output dimension $q$ even on an empty multiset and imposes no fixed public cap on the multiset size.
  \item \texttt{HKMNConvexBodySampling} and \texttt{HKMNConvexBodyCounting} (\cite[Lemmas~4.4 and~4.5]{hopkins2023robustness}). Both hypotheses assume oracle multitape Turing machines with fair coins for convex bodies in $\R^D$ satisfying $r_{\mathrm{in}}\B_D \subseteq K \subseteq \rho\B_D$ with $0 < r_{\mathrm{in}} < 1 < \rho$, given accuracy parameters $0 < \gamma_6 \le D^{-100}$, $0 < \zeta < 1/2$, and $0 < \beta_0 < 1$.
  We let $S = 1 + D + \lceil\log_2(\rho/r_{\mathrm{in}})\rceil + \lceil\log_2(1/\gamma_6)\rceil$.
  For absolute constants $C, c > 0$ and any Boolean approximate membership oracle with shell tolerance $2^{-CS^c}$, the sampler outputs a grid point in $(r_{\mathrm{in}}\gamma_6/D^3)\Z^D$ accepted by the oracle with pointwise multiplicative accuracy $1\pm\gamma_6$, and returns the inner-ball center $0$ on timeout.
  Under the same oracle promise, the counter estimates the number of accepted grid points to relative accuracy $1\pm\zeta$ with failure probability at most $\beta_0$, allowing any mesh finer than the source threshold.
  The running-time bounds of both machines also depend on the bit lengths of all rational parameters.
\end{itemize}
We assume these three bit-model counterparts directly rather than deriving them from their real-arithmetic sources.
For all certificate tests, block decoders, and spectral Gram decompositions, we use the verified sum-of-squares solver of \cref{app:formal:maxcut}, together with rational Jacobi orthogonalization, finite random-key block partitioning, and conservative rational radial projection.
We prove attainment of the ideal score of \cref{def:score} on paper in \cref{app:alg:list-attainment}.

\paragraph{Samples from a distribution.}
Four further Lean theorems treat real-valued samples.
In each corollary, a public map divides every record by a public scale and rounds it down to a dyadic grid of mesh $2^{-(d+4)}$.
We then run the algorithm $A$ above on the rounded records (returning $[0]$ when $\alpha n < 2$ in \texttt{corollaryB}) and rescale the output back.
Privacy and the list-size bound hold for this composition on all real datasets, and the resource bound is that of $A$ on the rounded input.
Each utility guarantee bounds the probability of a bad clean sample and, for every corruption of a good sample, bounds the failure probability over the algorithm's coins.
\begin{itemize}
  \item \texttt{corollaryA} formalizes the paragraph after \cref{assump:strong} for a power of two $t \ge 4$, sufficiently large $d \ge d_0(t)$ with $d \ge 2$, and a distribution with certifiably bounded moments of order $10t$, with sampling failure probability $3d^{-8}$.
  Beyond the five base hypotheses, \texttt{corollaryA} assumes \texttt{HopkinsLiEmpiricalMoments} \cite[Lemma~4.1]{hopkins2018mixture}.
  \item \texttt{corollaryB} formalizes \cref{cor:ldme-boundedcov} in both models, with lists of at most $1296/\alpha$ vectors and a $\log^2(d+1)$ factor in the sample threshold in both models.
  When $\alpha n \ge 2$, the wrapper calls $A$ at $\alpha' = \lfloor \alpha n/2\rfloor/n$ and $\beta' = \beta/2$, and otherwise returns $[0]$.
  Beyond the five base hypotheses, \texttt{corollaryB} assumes \texttt{DiakonikolasKanePensiaStability} \cite[Theorem~1.4]{diakonikolas2020outlier} restricted to confidence parameters at most $1/2$.
  \item \texttt{corollaryC} formalizes \cref{cor:ldme-gaussian} in both models for $\alpha \le 1/2$ and sufficiently large $d \ge d_0(t)$, where $t$ is the least power of two at least $\max\{4, 2\lceil\log_2(1/\alpha)\rceil\}$.
  This theorem adds \texttt{HopkinsLiEmpiricalMoments}, while Lean proves the sum-of-squares moment certificate of the Gaussian distribution.
  \item \texttt{corollaryD} formalizes the extension to $K$-sub-Gaussian distributions stated after \cref{cor:ldme-gaussian}, under the same $\alpha \le 1/2$ and dimension conditions, with the input radius parameter bounding $\norm{\mu^*}_2/S$ for a public dyadic scale $S = \Theta(K)$.
  Beyond the five base hypotheses, \texttt{corollaryD} assumes both \texttt{HopkinsLiEmpiricalMoments} and \texttt{DiakonikolasHopkinsPensiaTiegelCertifiability} \cite[Theorem~1.6]{diakonikolas2024sos}.
\end{itemize}

\subsection{Equivalence of \texorpdfstring{$\mathsf{PolyBit}$}{PolyBit} with Turing machines}
\label{app:formal:turing}

To connect our formal bit model of \cref{app:formal:model} with the standard Turing-machine notion of randomized polynomial time, we prove that $\mathsf{PolyBit}$ coincides with polynomial time on deterministic multitape Turing machines and that $\mathsf{RandAlg}$ coincides with worst-case polynomial-time fair-coin machines.

Let $W=\{0,1\}^*$, and denote by $|w|$ the length of a string $w\in W$.
We define the class $\mathsf{PolyBit}$ of total functions $W\to W$ as the smallest class containing six base operations---the identity, constant functions, prepending a bit, deleting the first bit (mapping the empty string to itself), and the two projections of the self-delimiting pairing $\langle u,v\rangle = 1^{|u|}0uv$ (extended to total maps on $W$ by counting the leading $1$s to obtain $k$, dropping $k+1$ bits, and taking or dropping $k$ bits, stopping at the end of the string)---and closed under pairing, composition, branching on the leading bit of a computed string (with a separate branch for the empty string), and bounded iteration: for $g\in\mathsf{PolyBit}$ and polynomials $p,q\in\mathbb N[X]$, the iterate $w\mapsto g^{p(|w|)}(w)$ belongs to $\mathsf{PolyBit}$ whenever
\[
  |g^j(w)|\le q(|w|)
  \qquad
  \text{for every } w\in W \text{ and every } j\in\mathbb N \text{ with } j\le p(|w|),
\]
where $g^j$ denotes $j$-fold composition of $g$.

\begin{lemma}[Equivalence of $\mathsf{PolyBit}$ with deterministic Turing machines]
\label{app:lem:polybit-tm}
For every total function $f\colon W\to W$, we have $f\in\mathsf{PolyBit}$ if and only if there exist a deterministic multitape Turing machine $M$ and a polynomial $t\in\mathbb N[X]$ such that, on every input $w\in W$, the machine $M$ halts within $t(|w|)$ steps with output $f(w)$.
\end{lemma}

\begin{proof}
We first prove by structural induction on the construction of $f$ that every function in $\mathsf{PolyBit}$ is computable in polynomial time by a deterministic multitape Turing machine.
Each of the six base operations runs in $O(1+|w|)$ time.
Pairing, composition, and branching preserve polynomial running time because a machine can emit at most one output symbol per step, so intermediate string lengths stay polynomially bounded.
For bounded iteration on an input of length $N$, we choose a nondecreasing polynomial $T\in\mathbb N[X]$ bounding the cost of a single call to $g$ together with copying its input and output.
Because every intermediate iterate has length at most $q(N)$, the $p(N)$ calls take at most $p(N)\,T(q(N))$ steps in total, and computing and maintaining the loop counter also takes polynomial time in $N$.

Conversely, suppose $M$ is a deterministic multitape Turing machine computing $f$ within polynomial time $t(|w|)$.
We simulate each tape of $M$ using two stacks while keeping its scanned symbol in the finite control: a head move pushes one symbol onto one stack and pops a symbol from the other, reading a blank whenever the popped stack is empty.
We encode the finite tape alphabet with fixed-width binary codes, and we keep separate binary input and output stacks so that loading the input and arranging the output in reading order take linear time in their lengths.
Let $p\in\mathbb N[X]$ be a nondecreasing polynomial bounding the total number of steps of this simulation, including these input and output transfers.

We represent a configuration---consisting of the finite control and the fixed number of stacks---by nested pairings.
The initial configuration map $I(w)$ pairs $w$ with fixed initial fields, so $I\in\mathsf{PolyBit}$ and $|I(w)|\ge |w|$.
A single transition step $g$ applies projections, finitely many leading-bit tests, pushes and pops, and pairings, so $g\in\mathsf{PolyBit}$; we make halting configurations fixed points of $g$ and send any invalid control tag directly to a halting state.

To invoke the bounded-iteration rule, the length bound must hold even when the input is an arbitrary string $u\in W$, not only a valid configuration encoding.
For an arbitrary string $u\in W$, each projection extracts at most $|u|$ bits, so the fixed number of decoded stacks initially have total length $O(1+|u|)$.
Each transition increases this total length by at most a constant number of bits, even for malformed stack contents (treating any short pop or unused alphabet code as blank).
For every $j\ge 1$, unless $u$ already carries a halting tag (in which case $g^j(u)=u$), the iterate $g^j(u)$ is a well-formed nested pairing whose projections recover the fields losslessly, so the total stack length grows by at most $O(1)$ per step.
Because $|\langle a,b\rangle| = 2|a| + 1 + |b|$, re-encoding a fixed number of fields via nested pairings produces a string of length linear in their total length.
Hence there is a constant $C\in\mathbb N$, independent of $u$ and $j$, such that $|g^j(u)| \le C(1 + |u| + j)$ for all $u\in W$ and $j\in\mathbb N$.
Taking $q(N) = C(1 + N + p(N))$ therefore verifies the bounded-iteration condition on all of $W$, so the iterated map $u\mapsto g^{p(|u|)}(u)$ belongs to $\mathsf{PolyBit}$.
Finally, we compose this iterator with $I$ and project onto the output stack: starting from $I(w)$, the $p(|I(w)|)$ rounds suffice because $p$ is nondecreasing, $|I(w)|\ge |w|$, and halting configurations are absorbing, so the output projection returns $f(w)$.
\end{proof}

\begin{corollary}[Equivalence of $\mathsf{RandAlg}$ with fair-coin Turing machines]
\label{app:cor:randalg-tm}
For every family $(\mu_w)_{w\in W}$ of probability laws on $W$, the following two conditions are equivalent:
\begin{enumerate}
  \item[\emph{(i)}] There exist $F\in\mathsf{PolyBit}$ and $b\in\mathbb N[X]$ such that, for every $w\in W$, the random string $F(\langle w,U_{b(|w|)}\rangle)$ has law $\mu_w$, where $U_m$ is uniform on $\{0,1\}^m$ (this is the formalization's $\mathsf{RandAlg}$ model).
  \item[\emph{(ii)}] There exist a fair-coin multitape Turing machine $A$ and a polynomial $t\in\mathbb N[X]$ such that $A$ halts within $t(|w|)$ steps for every input $w\in W$ and every coin tape, and its output on independent fair bits has law $\mu_w$ for every $w\in W$.
\end{enumerate}
\end{corollary}

\begin{proof}
To see that~(i) implies~(ii), given $F\in\mathsf{PolyBit}$ and $b\in\mathbb N[X]$, we construct a fair-coin multitape Turing machine that draws exactly $b(|w|)$ fair bits on input $w$, forms the paired input $\langle w, U_{b(|w|)}\rangle$ of length $2|w| + 1 + b(|w|)$, and runs the deterministic polynomial-time machine for $F$ given by \cref{app:lem:polybit-tm}.
Its running time is bounded by a polynomial in $|w|$ on every input and every coin tape, and its output has law $\mu_w$.

Conversely, suppose~(ii) holds for a fair-coin machine $A$ halting within $t(|w|)$ steps.
Because $A$ reads at most one coin per step, its execution on input $w$ can only depend on the first $t(|w|)$ bits of the coin tape.
We define a deterministic evaluator on every string $z\in W$ by taking its two projections as an input $w$ and a finite coin prefix, padding the prefix with zeros if it runs out, and simulating $A$ for at most $t(|w|)$ steps.
Both decoded projections have length at most $|z|$, so this evaluator runs in polynomial time in $|z|$ and therefore belongs to $\mathsf{PolyBit}$ by \cref{app:lem:polybit-tm}.
Taking $b = t$ provides a uniform coin prefix $U_{t(|w|)}$ at least as long as the prefix $A$ can read; on every infinite coin tape, evaluating this $\mathsf{PolyBit}$ map on $\langle w, U_{t(|w|)}\rangle$ returns the same output as $A$, so the output laws agree on every input $w\in W$.
\end{proof}

\subsection{Reproducing the verification}
\label{app:formal:check}

Our Lean~4 repository consists of two self-contained Lake packages with $828$ Lean files and $211{,}859$ lines in total.
Inside the repository, \texttt{sbm/} pins Lean~\texttt{v4.33.1} and Mathlib to verify \cref{lem:privacy_amplification,lem:privacy-extension,thm:sbm-partial,thm:weak-recovery-ks}, while \texttt{sos/} pins Lean~\texttt{v4.37.0-rc1}, \texttt{sos-lean}~\cite{buhai2026soslean}, CSLib, and Mathlib to verify \cref{thm:maxcut,thm:sparse-main,thm:mainadditive,thm:mainstrong} and their corollaries.
We list every specification file, hypothesis file, and bit-model implementation detail in the top-level \texttt{README.md} and the per-package maps (\texttt{THEOREM\_7\_1\_STATEMENT.md}, \texttt{THEOREM\_8\_1\_MAP.md}, \texttt{SparseMean/README.md}, and \texttt{STATEMENT\_NOTES.md}).

After installing \texttt{elan}, we can reproduce the entire verification by running \texttt{./verify.sh -{}-all} from the repository root (or \texttt{-{}-sbm} or \texttt{-{}-sos} for one package).
This script checks all $828$ files for \texttt{sorry}, \texttt{admit}, custom \texttt{axiom}, \texttt{native\_decide}, and kernel-bypass attributes, builds all headline modules using the pinned toolchains and remote artifact caches, and runs \texttt{\#print axioms} to verify that every listed declaration uses no axioms beyond Lean's three standard axioms (\texttt{propext}, \texttt{Classical.choice}, and \texttt{Quot.sound}).

\end{document}